\documentclass[acmsmall,nonacm]{acmart}

\setcopyright{none}              
\authorsaddresses{}              
\renewcommand\footnotetextcopyrightpermission[1]{} 

\usepackage{amsmath}
\usepackage{amsthm}
\usepackage{enumitem}
\usepackage{booktabs}
\usepackage{hyperref}
\usepackage[svgnames]{xcolor}

\providecommand{\E}{\mathbb{E}}
\providecommand{\N}{\mathbb{N}}
\providecommand{\R}{\mathbb{R}}

\providecommand{\cA}{\mathcal{A}}
\providecommand{\cB}{\mathcal{B}}
\providecommand{\cM}{\mathcal{M}}
\providecommand{\cN}{\mathcal{N}}
\providecommand{\cP}{\mathcal{P}}
\providecommand{\I}{\mathcal{I}}
\providecommand{\V}{\mathcal{V}}
\providecommand{\TF}{\mathcal{T}}
\providecommand{\Univ}{\mathcal{U}}
\providecommand{\calU}{\mathcal{U}}

\providecommand{\CComp}{\mathcal C_{\mathrm{comp}}}
\providecommand{\CDP}{\mathcal C_{\mathrm{DP}}}
\providecommand{\CMech}{\mathcal C_{\mathrm{mech}}}

\providecommand{\extconcomp}{\mathsf{ExtConComp}}
\providecommand{\hflag}{\mathsf{hflag}}
\providecommand{\lastans}{\mathsf{last}}
\providecommand{\msgs}{\mathsf{msgs}}
\providecommand{\queries}{\mathsf{queries}}
\providecommand{\St}{\mathsf{St}}
\providecommand{\Trans}{\mathsf{Trans}}
\providecommand{\upb}{\mathsf{u}}
\providecommand{\varhalt}{\mathsf{halt}}

\providecommand{\dd}{\mathrm{d}}
\providecommand{\FL}{\mathrm{FL}}
\providecommand{\init}{\mathrm{init}}
\providecommand{\val}{\mathrm{val}}
\providecommand{\SMech}{S_{\mathrm{mech}}}

\providecommand{\ttL}{\mathtt{L}}
\providecommand{\ttR}{\mathtt{R}}

\providecommand{\Ans}{\operatorname{Ans}}

\providecommand{\HS}{\operatorname{HS}}
\providecommand{\hsc}[1]{\operatorname{HS}_{#1}}
\providecommand{\Law}{\operatorname{Law}}
\providecommand{\lev}{\operatorname{lev}}
\providecommand{\mechs}{\operatorname{mechs}}
\providecommand{\nextQ}{\operatorname{NextQ}}
\providecommand{\Prob}{\operatorname{Prob}}
\providecommand{\View}{\operatorname{View}}

\providecommand{\circstar}{\mathbin{\circ^{*}}}
\providecommand{\eps}{\varepsilon}
\providecommand{\mhalt}{m_\bot}
\providecommand{\zo}{\{0,1\}}

\makeatletter
\@ifundefined{theorem}{\newtheorem{theorem}{Theorem}[section]}{}
\@ifundefined{lemma}{\newtheorem{lemma}[theorem]{Lemma}}{}
\@ifundefined{corollary}{\newtheorem{corollary}[theorem]{Corollary}}{}
\theoremstyle{definition}
\@ifundefined{definition}{\newtheorem{definition}[theorem]{Definition}}{}
\@ifundefined{notation}{\newtheorem{notation}[theorem]{Notation}}{}
\theoremstyle{remark}
\@ifundefined{remark}{\newtheorem{remark}[theorem]{Remark}}{}
\theoremstyle{plain}
\@ifundefined{observation}{\newtheorem{observation}[theorem]{Observation}}{}
\makeatother

\newtheorem*{lemma*}{Lemma}
\newtheorem*{observation*}{Observation}
\newtheorem*{claim}{Claim}

\allowdisplaybreaks
\title{Concurrent Parallel Composition of Continual Mechanisms under f-DP}
\author{Monika Henzinger}
\affiliation{%
  \institution{Institute of Science and Technology}
  \city{Klosterneuburg}
  \country{Austria}
}

\author{Roodabeh Safavi}
\affiliation{%
  \institution{Institute of Science and Technology}
  \city{Klosterneuburg}
  \country{Austria}
}
\begin{document}

\begin{abstract}
We study the concurrent parallel composition (CPC) of differentially private continual mechanisms. In CPC, an adversary creates mechanisms over time and adaptively interleaves messages to them, but only one of the created mechanisms, chosen adaptively, may receive messages that differ between the two neighboring inputs. Henzinger, Safavi, and Vadhan stated that if the created mechanisms are $(\varepsilon,\delta_j)$-differentially private with adaptively chosen $\delta_j$ satisfying $\prod_j(1-\delta_j)\geq1-\delta$, then CPC is $(\varepsilon,\delta)$-differentially private. We identify a gap in one step of their proof, but show that the statement is nevertheless true, and generalize it to $f$-differential privacy. In the general result, we use the \emph{privacy level}, the absolute value of the privacy loss. For a symmetric tradeoff function $f$, the privacy level has a distribution $\lambda_f$ on $[0,\infty]$ that depends only on $f$ and uniquely represents it: $f$ is the tradeoff function of exactly one  generalized randomized response mechanism, namely the one with level distribution $\lambda_f$. We distinguish two settings, analogous to standard composition and to composition with privacy filters. (1) If the mechanisms are fixed in advance and the $j$-th one is $f_j$-DP, we prove a tight theorem: CPC is at least as private as generalized randomized response whose privacy level is the maximum of independent levels drawn from $\lambda_{f_1},\dots,\lambda_{f_n}$. (2) If the mechanisms and their privacy guarantees are chosen adaptively, we show that CPC is $f$-DP as long as, after every creation, the privacy level of $f$ is stochastically at least the maximum of the privacy levels of the mechanisms created so far. Unlike prior work, our results allow infinite interactions and continuous distributions, such as Gaussian noise.
\end{abstract}

\maketitle

\section{Introduction}\label{sec:intro}
Differential privacy (DP)~\cite{dwork2006calibrating} is the de-facto standard framework for protecting privacy in data analysis where statistics are computed from sensitive data. A randomized mechanism $\cM$ is DP if, for every two \emph{neighboring} datasets $x$ and $x'$, the output distributions $\cM(x)$ and $\cM(x')$ are close. The neighboring relation is part of the privacy definition, and what DP protects is the difference between two neighboring datasets. A common choice is that $x$ and $x'$ are neighboring if they differ in one record. A popular formalization of ``closeness'' for output distributions is $(\eps,\delta)$-DP~\cite{dwork2006calibrating,dwork2006our}, where closeness means $\Pr[\cM(x)\in E]\leq e^\eps\Pr[\cM(x')\in E]+\delta$ for every event $E$.
In this paper, we use $f$-DP~\cite{dong2022gaussian}, which takes a hypothesis-testing point of view for formalizing the closeness of the output distributions: an adversary observes the output and tests whether the input is $x$ or $x'$.
Here, a \emph{test} is any rule, possibly randomized, that the adversary uses to decide between $x$ and $x'$ based on the output. The \emph{type~I error} of a test is the probability that it decides $x'$ although the input is $x$, and its \emph{type~II error} is the probability that it decides $x$ although the input is $x'$. The two errors pull in opposite directions: The test that always decides $x'$ has type~I error~$1$ and type~II error~$0$, the test that always decides $x$ has the reverse errors, and allowing a smaller type~I error can only increase the smallest achievable type~II error.
The \emph{tradeoff function} $T(\cM(x),\cM(x'))$ describes this tradeoff exactly: it maps every bound on the type~I error to the smallest type~II error that a test with this bound can achieve (Definition~\ref{def:tradeoff}). If $x=x'$, then $T(\cM(x),\cM(x'))(\alpha)=1-\alpha$ for every $\alpha\in[0,1]$, which represents perfect indistinguishability: the easier it is to distinguish two distributions, the farther their tradeoff function falls below this line.
Throughout, without loss of generality, we take every dataset to be neighboring to itself. 

A mechanism $\cM$ is \emph{$f$-DP} if $T(\cM(x),\cM(x'))\geq f$ pointwise for all neighboring $x$ and $x'$, i.e., if for every $\alpha$, every test distinguishing $\cM(x)$ from $\cM(x')$ with type~I error at most $\alpha$ has type~II error at least $f(\alpha)$. Unlike a single pair $(\eps,\delta)$, a tradeoff function captures how distinguishable the two output distributions are at every type~I error, which yields lossless composition theorems and tight privacy analyses of mechanisms such as the Gaussian mechanism~\cite{dong2022gaussian}. 
If the neighboring relation is symmetric, as all common ones are, $f$-DP also requires $T(\cM(x'),\cM(x))=T(\cM(x),\cM(x'))^{-1}\geq f$, so every $f$-DP mechanism is also $\max\{f,f^{-1}\}$-DP~\cite{dong2022gaussian}. As is standard, we therefore assume without loss of generality that $f$ is \emph{symmetric}, i.e., $f=f^{-1}$.

\paragraph{Continual mechanisms.}
The mechanisms considered so far are \emph{non-interactive}: they receive a dataset and produce a single output. Many uses of DP, however, involve mechanisms that interact over multiple rounds. An \emph{interactive mechanism (IM)}~\cite{vadhan2021concurrent} holds a dataset and responds to a sequence of messages from an adversary, who may choose each message adaptively based on the answers so far. In \emph{DP under continual observation}~\cite{dwork2010differential,chan2011private}, the dataset arrives over time as a stream of updates, and the mechanism releases statistics after each update, where the updates may also be chosen adaptively~\cite{jain2023price,denisov2022improved}. Henzinger, Safavi, and Vadhan~\cite{henzinger2026concurrent} unify these settings with \emph{continual mechanisms (CMs)}. A CM is a randomized, stateful mechanism with a fixed, public initial state that receives a sequence of messages and responds to each one based on the message and its current state, updating its state as it goes (Definition~\ref{def:cm}). A message can be, for example, an initial dataset, an update to the dataset, a question about the current dataset, or a more general instruction, such as a request to run a given mechanism on a dataset.
Since private data enters a CM through messages, there are no two fixed neighboring datasets as in the definition of $f$-DP above. Instead, DP for a CM $\cM$ is defined through an interaction with an adversary $\cA$ that sends \emph{pairs} of messages $(m_0,m_1)$~\cite{henzinger2026concurrent}. A pair describes the next message in two possible \emph{worlds}: in world $b\in\zo$, the CM receives $m_b$. A pair $(m,m)$ with identical components is a message that is the same in both worlds, e.g., the same question is asked or the same data record is inserted in both worlds, whereas a pair $(m_0,m_1)$ with $m_0\neq m_1$ is a message that depends on the world.

As for datasets, what DP protects is the difference between the two worlds, e.g., one record in the dataset that the CM holds in each world, so the worlds may differ only in messages that carry this difference. Formally, the first components of the pairs form the sequence of messages that the CM receives in world~$0$, and the second components form the sequence it receives in world~$1$. Just as for datasets, a neighboring relation on message sequences specifies how these two sequences may differ, and $\cA$ must choose its pairs, adaptively based on the answers so far, so that the two sequences are neighboring. As for datasets, identical sequences are neighboring, and the relation depends on the application. For an IM, the first message is the dataset and all later messages are questions, and two sequences are neighboring if their first messages are neighboring datasets and all later messages are identical. In this case, $\cA$ sends one pair $(x,x')$ of neighboring datasets followed only by pairs $(q,q)$, which recovers DP for IMs~\cite{vadhan2021concurrent}. For \emph{event-level} privacy under continual observation, every message is a data update, and two streams are neighboring if they differ in at most one update. In this case, all pairs are of the form $(m,m)$ except for at most one pair $(m_0,m_1)$ with $m_0\neq m_1$, whose position and content $\cA$ chooses adaptively. The adversary does not know the world $b$ and tries to guess it.

~\cite{henzinger2026concurrent} formalizes this interaction with two so-called \emph{interactive post-processing mechanisms}, which pass messages between the adversary and the CM: (1) a \emph{verifier} $\V[\phi]$ with a \emph{verification function} $\phi$ to check, every time the adversary sends a pair, whether the adversary behaves honestly in the sense that the sequences formed by the first and by the second components of the pairs sent by the adversary so far are neighboring, and to halt the communication if not; and (2) an \emph{identifier} $\I(b)$ to hold the secret bit $b$ indicating the world and, upon receiving a pair $(m_0,m_1)$, to forward $m_b$ to $\cM$. Thus, a pair sent by the adversary first goes to the verifier, which either halts or passes it on to the identifier, which in turn sends one of its two components to $\cM$; the answer of $\cM$ goes back to the adversary along the same path unchanged. We write $\V[\phi]\circstar\I(b)\circstar\cM$ for this chain. DP for $\cM$ is then defined by how well an adversary $\cA$ that interacts with $\V[\phi]\circstar\I(b)\circstar\cM$ can tell whether $b=0$ or $b=1$. Let $V^b$ denote the \emph{view} of $\cA$ in this interaction, i.e., the messages it sends and receives. (The formal definition of view also includes the internal states of $\cA$ throughout the interaction, see Definition~\ref{def:view}.) The CM $\cM$ is \emph{$f$-DP w.r.t.~$\phi$} if $T(V^0,V^1)\geq f$ for every adversary $\cA$ (Definition~\ref{def:fdp-cm}). This is the guarantee of $f$-DP for two fixed neighboring datasets, except that here the two neighboring sequences are built adaptively.
For event-level privacy, for example, this limits how well $\cA$ can tell which of two values the one differing update has, although $\cA$ chooses these two values and all other updates itself and observes all answers.

\paragraph{Concurrent composition.}
The \emph{(sequential) composition} of non-interactive mechanisms $\cM_1,\dots,\cM_n$ is the mechanism that, on input $x$, runs every $\cM_j$ on $x$, where $\cM_j$ may be chosen based on the outputs of $\cM_1,\dots,\cM_{j-1}$, and returns all outputs. Thus, on neighboring inputs $x$ and $x'$, every $\cM_j$ runs on the neighboring datasets $x$ and $x'$, and composition theorems bound the privacy of the composition in terms of the privacy guarantees of $\cM_1,\dots,\cM_n$~\cite{dwork2006our,dwork2010boosting,KairouzOV15,dong2022gaussian}.
Since a non-interactive mechanism produces its output at once, these mechanisms run one after another. Interactive mechanisms, in contrast, run over many rounds, so several of them may be active at the same time. For example, private systems often run several IMs or CMs, and an adversary may interleave its messages to them, choosing each message based on all answers so far. The \emph{concurrent composition} of these mechanisms is the single mechanism that runs all of them and forwards each message of the adversary to the mechanism it is addressed to. For IMs with fixed datasets, Vadhan and Wang~\cite{vadhan2021concurrent}, Lyu~\cite{lyu2022composition}, and Vadhan and Zhang~\cite{vadhan2022concurrent} showed that the composition theorems for non-interactive mechanisms extend to concurrent composition for $(\eps,0)$-DP (called \emph{pure} DP), $(\eps,\delta)$-DP (called \emph{approximate} DP), and $f$-DP, respectively, and Haney et al.~\cite{haney2023concurrent} handled adaptively chosen privacy parameters.
Henzinger et al.~\cite{henzinger2026concurrent} extended these results to CMs by modeling concurrent composition as a single CM $\extconcomp$ (Definition~\ref{def:extconcomp}), which receives two kinds of messages: (1) A \emph{creation message} $c=(\cM',s_{\cM'},f_{\cM'},\phi_{\cM'})$, which requests the creation of the CM $\cM'$ with initial state $s_{\cM'}$ and claims that $\cM'$ is $f_{\cM'}$-DP w.r.t.~$\phi_{\cM'}$, and (2) a \emph{query-index pair} $(q,j)$, which requests that the message $q$ be sent to the $j$-th created mechanism. For readability, we call such a message $q$ a \emph{query}, although it can be any message to the created mechanism, e.g., an update to its dataset, not only a question about the dataset. Upon receiving the former, $\extconcomp$ returns an acknowledgment message $\top$, and upon receiving the latter, it forwards $q$ to the $j$-th created mechanism and returns its answer.

As above, the adversary sends pairs of messages, and the identifier forwards one component of each pair to $\extconcomp$. To ensure that both worlds create the same mechanisms and send queries to the same mechanism, that each created mechanism satisfies the privacy guarantee claimed for it, and that this guarantee applies to the interactions it takes part in,~\cite{henzinger2026concurrent} defines a \emph{suitability} condition (Definition~\ref{def:suitable}). It requires that every pair is either a \emph{creation pair} $(c,c)$ of identical creation messages $c=(\cM',s_{\cM'},f_{\cM'},\phi_{\cM'})$ such that $\cM'$ is indeed $f_{\cM'}$-DP w.r.t.~$\phi_{\cM'}$, or a \emph{query pair} $((q_0,j),(q_1,j))$ with the same index $j$ in both components, so that the query is sent to the same mechanism in both worlds. Such a pair \emph{assigns} the pair $(q_0,q_1)$ to the $j$-th created mechanism, i.e., this mechanism receives $q_b$ in world $b$. Moreover, the sequence of pairs assigned to each created mechanism $\cM'$ must be accepted by $\phi_{\cM'}$. Every verification function $\phi$ for $\extconcomp$ that we consider rejects every sequence of pairs that is not suitable, so the verifier halts the communication as soon as the pairs sent so far are not suitable.

For example, consider the scenario in which the adversary interleaves its queries to $n$ fixed CMs $\cM_1,\dots,\cM_n$.
\cite{henzinger2026concurrent} models this scenario by a verification function $\phi^{c_1,\dots,c_n}_{\mathrm{seq}}$ for $\extconcomp$ that, in addition to suitability, requires the first $n$ pairs to be creation pairs $(c_1,c_1),\dots,(c_n,c_n)$, where $c_j=(\cM_j,s_{\cM_j},f_{\cM_j},\phi_{\cM_j})$ creates $\cM_j$, and allows no further creation pairs. They show that if each $\cM_j$ is $f_{\cM_j}$-DP and the composition of any $n$ non-interactive mechanisms, the $j$-th of which is $f_{\cM_j}$-DP, is $f$-DP, then $\extconcomp$ is $f$-DP w.r.t.~$\phi^{c_1,\dots,c_n}_{\mathrm{seq}}$, i.e., the concurrent composition of $\cM_1,\dots,\cM_n$ is also $f$-DP. More generally, any scenario in which an adversary creates mechanisms and interleaves its queries to them while satisfying certain conditions can be modeled by a verification function $\phi$ for $\extconcomp$ that enforces these conditions. Such a $\phi$ may, for example, impose a condition on the tradeoff functions $f_{\cM'}$ of the mechanisms created so far, or bound the number of mechanisms that may be assigned pairs $(q_0,q_1)$ with $q_0\neq q_1$. Instead of saying that the concurrent composition in this scenario is $f$-DP,~\cite{henzinger2026concurrent} says that $\extconcomp$ is $f$-DP w.r.t.~$\phi$, or, for short, that the \emph{$\phi$-concurrent composition} is $f$-DP.

\paragraph{Concurrent parallel composition.}
In this paper, we study concurrent parallel composition. In the standard parallel composition theorem for non-interactive mechanisms, the mechanisms run on disjoint parts of a dataset, so each record reaches only one mechanism, and the composition is as private as the least private mechanism. In concurrent parallel composition, an adversary adaptively and concurrently interacts with many CMs and, at some point, selects one of them to access the data that differs between the two worlds. Formally, we call a pair $(q_0,q_1)$ \emph{diagonal} if $q_0=q_1$ and \emph{nondiagonal} otherwise. A $\phi$-concurrent composition is a \emph{concurrent parallel composition (CPC)} if $\phi$ requires that nondiagonal pairs are assigned to at most one created mechanism, which the adversary selects adaptively. 
We say that the adversary \emph{attacks} this mechanism. More generally, Henzinger et al.~\cite{henzinger2026concurrent} study \emph{$k$-sparse} CPC, in which nondiagonal pairs may be assigned to up to $k$ created mechanisms. CPC is the case $k=1$, on which we focus. Mechanisms assigned only diagonal pairs receive the same sequence of queries in both worlds, but, as we will see, their presence still affects the privacy of the composition. By analogy with the sequential composition of non-interactive mechanisms, we call a $\phi$-concurrent composition a \emph{concurrent sequential composition} if $\phi$ allows nondiagonal pairs to be assigned to all created mechanisms, as $\phi^{c_1,\dots,c_n}_{\mathrm{seq}}$ does.

For $(\eps, 0)$-DP,~\cite{henzinger2026concurrent} shows that CPC behaves in the same way as its non-interactive counterpart: the privacy loss equals the privacy loss of the attacked mechanism and does \textit{not} accumulate over all created mechanisms. For $(\eps, \delta)$-DP, however, CPC behaves differently.~\cite{henzinger2026concurrent} shows that, if the adversary may create arbitrarily many $(0,\delta)$-DP CMs for some $\delta>0$, the composition is not $(\eps',\delta')$-DP for any $\eps'\geq0$ and $\delta'<1$: the privacy loss accumulates over the created mechanisms, even though only one of them is attacked. Intuitively, a $(0,\delta)$-DP mechanism may enter a bad state with probability $\delta$, and once it is in a bad state, it reveals the secret bit when it is attacked. Before a mechanism is attacked, its answers have the same distribution in both worlds, but they can still disclose whether it has entered a bad state. Hence, the adversary can keep creating mechanisms and assigning diagonal pairs to them until one of them enters a bad state, and then attack this one. Thus, CPC needs to spend a privacy budget on each created mechanism, but not necessarily as much as the mechanism would spend if it were attacked.

\cite{henzinger2026concurrent} states that
\textit{if the adversary adaptively creates $(\eps,\delta_\cM)$-DP mechanisms $\cM$ such that $\prod_\cM(1-\delta_\cM)\geq1-\delta$, for a fixed $\delta\in [0,1]$, then the CPC is $(\eps,\delta)$-DP.}\footnote{\cite{henzinger2026concurrent} allows $(\eps_\cM,\delta_\cM)$-DP mechanisms with arbitrary $\eps_\cM$ and only requires $\eps_\cM=\eps$ for the attacked mechanism. This is equivalent to the version above (Section~\ref{subsec:adaptive-hsv}). A mechanism with $\eps_\cM\neq\eps$ is only assigned diagonal pairs, so it receives the same queries in both worlds, and the adversary can run it internally instead of creating it. Removing such mechanisms preserves $\prod_\cM(1-\delta_\cM)\geq1-\delta$, since it only removes factors that are at most $1$.}
Their proof follows the \emph{post-processing approach} of~\cite{lyu2022composition,vadhan2022concurrent}: it simulates each created mechanism by an interactive post-processing of non-interactive randomized response (RR), then applies non-interactive composition to the RR mechanisms, and finally applies a so-called \textit{interactive post-processing lemma} (which shows that interactive post-processing preserves $f$-DP). However, the step of their proof showing that such a simulation always exists is false; we give a counterexample in Appendix~\ref{app:counterexample}. This error affects only their $k$-sparse CPC theorem for $(\eps,\delta)$-DP CMs with $\delta>0$, whose case $k=1$ is the statement above. Their $k$-sparse CPC theorem for $(\eps,0)$-DP CMs is correctly proven, and so is their separately proven $k$-sparse CPC theorem for $(\eps,\delta)$-DP IMs, i.e., for CMs whose first assigned pair is a pair of identical or neighboring datasets and whose later assigned pairs are diagonal.

Our counterexample shows a general limitation of their approach. To benefit from the fact that only one mechanism is attacked, the simulation of a mechanism must spend only part of its privacy budget as long as the mechanism is only assigned diagonal pairs, and the rest once it is attacked. If the simulation spent the whole budget of the mechanism at its creation, the argument would only give the guarantee of concurrent sequential composition, in which every created mechanism may be attacked, so that each one costs its full privacy budget. Inspired by their lower bound,~\cite{henzinger2026concurrent} spends the first part of the budget of an $(\eps,\delta)$-DP mechanism on a sample from $(0,\delta)$-DP RR, which only reveals whether a privacy failure occurs. Our counterexample is a 2-step $(\eps,\delta)$-DP CM whose answer to a diagonal pair is so correlated with its answer after the attack that this is impossible: if the simulation spends only this little budget on the first answer, then it cannot simulate the second answer, conditioned on the first one, within the remaining privacy budget, which is essentially a sample from $(\eps, 0)$-DP RR.

This raises the question, already for $k=1$, \textit{whether the statement is false, or whether it is true and only its proof is wrong.} We show that the statement is true and prove CPC theorems not only for $(\eps,\delta)$-DP but also for the more general notion of $f$-DP.

\paragraph{\textbf{This paper.}}
Composition theorems for the sequential composition of non-interactive mechanisms are studied in two settings. (a) In the \emph{fixed} setting, the mechanisms and their privacy guarantees are fixed in advance~\cite{KairouzOV15,dong2022gaussian}.\footnote{This is equivalent to fixing in advance only the privacy guarantee $f_j$ of the $j$-th mechanism and choosing $\cM_j$ itself adaptively: Let the universal mechanism $\calU_j$ receive a dataset $x$ and the description of a mechanism $\cM_j$, and return $\cM_j(x)$ if $\cM_j$ is $f_j$-DP and $\bot$ otherwise. For every fixed description, $\calU_j$ is $f_j$-DP in $x$, so adaptively choosing $\cM_j$ is equivalent to running the fixed mechanism $\calU_j$ with an adaptively chosen description. Haney et al.~\cite{haney2023concurrent} use a similar universal mechanism for R\'enyi DP.} (b) In the \emph{adaptive} setting, the privacy guarantees may also be chosen adaptively, and a so-called \emph{privacy filter}~\cite{rogers2016privacy,whitehouse2023fully} enforces a privacy budget: given the privacy guarantees of the mechanisms run so far and of the next one, it decides whether running the next mechanism would exceed the budget, in which case the composition halts. We distinguish the same two settings for CPC. In the fixed setting, the adversary interacts with fixed CMs $\cM_1,\dots,\cM_n$ and adaptively decides which of them to attack, so the verification function is $\phi^{c_1,\dots,c_n}_{\mathrm{seq}}$ extended by the CPC condition. For this setting, we prove a tight CPC theorem. In the adaptive setting, the adversary creates mechanisms with adaptively chosen privacy guarantees, and the verification function modeling it, like a privacy filter, enforces a privacy budget condition on these guarantees: it rejects a creation that would exceed the budget.~\cite{henzinger2026concurrent} only studies this setting, with $(\eps,\delta_\cM)$-DP mechanisms $\cM$ and the budget condition $\prod_\cM(1-\delta_\cM)\geq1-\delta$. We prove their statement and generalize it to $f$-DP: the created mechanisms may have arbitrary symmetric tradeoff functions $f_\cM$, and we give a budget condition on these functions under which the CPC in the adaptive setting is $f$-DP.

Additionally, our results are more general than prior concurrent composition theorems in two regards: (1) the interaction need not be finite, i.e., the communication may continue forever, and (2) messages, answers, and states may be sampled from continuous distributions, e.g., when mechanisms add Gaussian noise. In contrast, Vadhan and Zhang~\cite{vadhan2022concurrent} assume finite communication, and Henzinger, Safavi, and Vadhan~\cite{henzinger2026concurrent} assume finite communication for their $f$-DP results and discrete answer spaces for their $(\eps,\delta)$-DP results. In Appendix~\ref{sec:measurability-assumptions}, we formalize the standard measurability assumptions under which the view of an adversary used to define DP is a well-defined random variable and basic probabilistic operations, such as conditioning the view on a history of the interaction, are possible.

All our results use the \emph{privacy level}, which is the absolute value of the privacy loss. For the output distributions $\mu^0=\cM(x)$ and $\mu^1=\cM(x')$ of a non-interactive mechanism $\cM$ on neighboring datasets, the \emph{privacy loss} of an output $y$ is the log-likelihood ratio of $\mu^0$ to $\mu^1$ at $y$, and the \emph{privacy-loss random variable} is the privacy loss of $y\sim\mu^0$~\cite{dwork2016concentrated,sommer2019privacy,zhu2022optimal}. The \emph{privacy level} is the absolute value of the privacy-loss random variable. For a symmetric tradeoff function $f=T(\mu^0,\mu^1)$, the distribution of the privacy level depends only on $f$, which follows from a formula of Zhu et al.~\cite{zhu2022optimal} for the distribution of the privacy loss. We denote this distribution by $\lambda_f$. We show that $\lambda_f$ also determines $f$, and we use privacy levels as the main tool for our CPC theorems.

\paragraph{\textbf{Our contributions.}}
For $l\in[0,\infty]$, the \emph{$l$-randomized response} $\mathrm{RR}_l$ (or \emph{randomized response at level $l$})~\cite{warner1965randomized} takes a bit $b$ as input and outputs $b$ with probability $e^l/(1+e^l)$ and $1-b$ otherwise, where $e^\infty/(1+e^\infty):=1$. For convenience, we use $-1$ and $+1$ instead of the output bits $0$ and $1$, respectively. This mechanism is $(l,0)$-DP, and $l$ measures how much its output reveals about $b$: nothing (a fair coin flip) for $l=0$, and everything (the output determines $b$) for $l=\infty$. 
Regehr et al.~\cite{regehr2026residues} generalize this mechanism by sampling the level $l$ at random from finitely many values. We use the same mechanism with an arbitrary level distribution: for a probability distribution $\lambda$ on $[0,\infty]$, the \emph{$\lambda$-generalized randomized response (GRR)} $\mathrm{GRR}_\lambda$ takes a bit $b$, samples a level $\Lambda\sim\lambda$ independently of $b$, and outputs the pair of $\Lambda$ and $\mathrm{RR}_\Lambda(b)$ (Definition~\ref{def:grr}). Thus, $\mathrm{GRR}_\lambda$ reveals its (public) level $\Lambda$ (i.e.,~how private its answer is) and the answer of RR at that level on $b$. 
We write $f_{\mathrm{GRR},\lambda}$ for the tradeoff function between its outputs for $b=0$ and $b=1$. To bound a symmetric privacy-loss distribution from above and below, Regehr et al.\ round the privacy level up or down to finitely many values, which gives GRRs that are less or more private than the given pair of distributions, respectively. Fernandes, McIver and Sadeghi~\cite{fernandes2025composition} show that every symmetric tradeoff function whose graph consists of finitely many line segments is the tradeoff function of a GRR with finitely many levels.

\smallskip\noindent\textbf{Contribution 1: Representing tradeoff functions by privacy levels.}
For two probability measures $\mu^0$ and $\mu^1$ with symmetric tradeoff function $T(\mu^0,\mu^1)$, the \emph{privacy level} is the absolute value of the log-likelihood ratio of $\mu^1$ to $\mu^0$ at an output $y\sim\mu^0$, where this ratio is $+\infty$ if $y$ has positive density under $\mu^0$ but density zero under $\mu^1$ (Definitions~\ref{def:llr} and~\ref{def:privacy-level}). Its distribution is called the \emph{privacy-level distribution}. We extend the result of~\cite{fernandes2025composition} to every symmetric tradeoff function (without any restrictions) and point out  additionally that the privacy level is unique:
\begin{theorem}[Informal version of Theorems~\ref{thm:level-unique} and~\ref{thm:grr-representation}]\label{thm:informal-levels}
    Let $f$ be a symmetric tradeoff function. All pairs $(\mu^0,\mu^1)$ with $T(\mu^0,\mu^1)=f$ have the same privacy-level distribution $\lambda_f$, whose CDF has an explicit formula in terms of the hockey-stick curve of $f$. Moreover, $f=f_{\mathrm{GRR},\lambda_f}$, and $\lambda_f$ is the only distribution $\lambda$ with $f=f_{\mathrm{GRR},\lambda}$, i.e., $f$ is the tradeoff function of exactly one GRR, namely $\mathrm{GRR}_{\lambda_f}$.
\end{theorem}
We write $\Lambda_f$ for a random variable with distribution $\lambda_f$. The proof of  Theorem~\ref{thm:informal-levels} combines known facts about log-likelihood ratios~\cite{zhu2022optimal,pandey2025infinitely,regehr2026residues}, and special cases of it were known, as discussed above. We show it in this general form as it allows us to prove our general composition results.

By Blackwell's theorem~\cite{blackwell1951comparison}, this implies that for every $f$-DP non-interactive mechanism $\cM$ with outputs in a standard Borel space and every pair of neighboring datasets $x$ and $x'$, there exists a randomized post-processing function that maps $\mathrm{GRR}_{\lambda_f}(0)$ to $\cM(x)$ and $\mathrm{GRR}_{\lambda_f}(1)$ to $\cM(x')$. This generalizes the result of Kairouz, Oh, and Viswanath~\cite{KairouzOV15} that, for every $(\eps,\delta)$-DP mechanism and every pair of neighboring datasets, the two output distributions of the mechanism can be obtained by post-processing $(\eps,\delta)$-RR, which is $\mathrm{GRR}_\lambda$ with $\lambda$ taking the level $\eps$ with probability $1-\delta$ and the level $\infty$ with probability $\delta$. This post-processing property underlies the concurrent composition theorems of~\cite{lyu2022composition,vadhan2022concurrent}, which extend it to interactive mechanisms: an interactive post-processing mechanism can simulate every $(\eps,\delta)$-DP IM using one sample from $(\eps,\delta)$-RR. This reduces concurrent composition to an interactive post-processing of the composition of non-interactive mechanisms. As discussed above, for CPC, to get a bound better than the composition of the guarantees of all created mechanisms, the simulation of a mechanism needs two samples, one for its answers before it is attacked and one for its answers afterwards, and our counterexample in Appendix~\ref{app:counterexample} shows that such a simulation does not always exist. Therefore, our proofs do not simulate mechanisms; instead, they use a supermartingale argument with \emph{hockey-stick curves}: the hockey-stick curve of a tradeoff function $f$ maps every $\gamma\geq1$ to the smallest $\delta$ such that $f$-DP implies $(\ln\gamma,\delta)$-DP.

One can compare tradeoff functions using privacy levels: $f\leq f'$ if and only if $\E[\hsc{\mathrm{RR},\Lambda_{f'}}(\gamma)]\leq\E[\hsc{\mathrm{RR},\Lambda_f}(\gamma)]$ for every $\gamma\geq1$, where $\hsc{\mathrm{RR},l}$ is the hockey-stick curve of $\mathrm{RR}_l$, $\Lambda_f\sim\lambda_f$, and $\Lambda_{f'}\sim\lambda_{f'}$ (Lemma~\ref{lem:level-order}). In particular, if $\Lambda_f$ is stochastically larger than or equal to $\Lambda_{f'}$, i.e., the CDF of the former is pointwise at most the CDF of the latter, then $f\leq f'$ (Corollary~\ref{cor:stochastic-order}). (However, the converse does not hold (Lemma~\ref{lem:stochastic-converse}).)

\smallskip\noindent\textbf{Contribution 2: Tight CPC theorem for fixed mechanisms.}
In the fixed setting, the CMs $\cM_1,\dots,\cM_n$ and their privacy guarantees are fixed in advance, and the adversary adaptively chooses the pairs assigned to them (i.e., the neighboring sequences) and the attacked mechanism.

\begin{theorem}[Informal version of Theorem~\ref{thm:parallel-comp-fixed-mechs}]\label{thm:informal-fixed}
Let $\cM_1,\dots,\cM_n$ be CMs, where $\cM_j$ is $f_{\cM_j}$-DP for a symmetric tradeoff function $f_{\cM_j}$, and let $\lambda_{\max}$ be the distribution of $\max_j\Lambda_{f_{\cM_j}}$ for independent $\Lambda_{f_{\cM_j}}\sim\lambda_{f_{\cM_j}}$. Then the CPC of $\cM_1,\dots,\cM_n$ is $f_{\mathrm{GRR},\lambda_{\max}}$-DP.
\end{theorem}
This bound is tight: for all symmetric tradeoff functions $f_1,\dots,f_n$, there are CMs $\cM_j$ with $f_{\cM_j}=f_j$ and an adversary for their CPC whose views have tradeoff function exactly $f_{\mathrm{GRR},\lambda_{\max}}$ (Theorem~\ref{thm:lower-bound}).

For example, for $(\eps,\delta_{\cM_j})$-DP mechanisms, the level of $\cM_j$ is $\eps$ with probability $1-\delta_{\cM_j}$ and $\infty$ otherwise, so the maximum level is $\eps$ with probability $\prod_j(1-\delta_{\cM_j})$ and $\infty$ otherwise, and the CPC is $(\eps,1-\prod_j(1-\delta_{\cM_j}))$-DP. In particular, the CPC of $(\eps,0)$-DP mechanisms is $(\eps,0)$-DP~\cite{henzinger2026concurrent}, regardless of their number.

\smallskip\noindent\textbf{Contribution 3: CPC theorem for adaptively created mechanisms.}
In the adaptive setting, the adversary additionally chooses the mechanisms and their privacy guarantees adaptively.
\begin{theorem}[Informal version of Theorem~\ref{thm:parallel-lev}]\label{thm:informal-adaptive}
Let $f$ be a symmetric tradeoff function, and consider the CPC in the adaptive setting where the adversary creates mechanisms such that, after every creation, $\Lambda_f$ remains stochastically larger than or equal to $\max\Lambda_{f_\cM}$, where the maximum is over all mechanisms $\cM$ created so far and the levels $\Lambda_{f_\cM}\sim\lambda_{f_\cM}$ are independent. Then this CPC is $f$-DP.
\end{theorem}
This adaptive analogue of Contribution~2 proves, in particular, the statement of~\cite{henzinger2026concurrent} and answers the open question above. If $f$ corresponds to $(\eps,\delta)$-DP and each $f_\cM$ to $(\eps,\delta_\cM)$-DP, then $\Lambda_f$ is $\eps$ with probability $1-\delta$ and $\infty$ otherwise, and $\max_\cM\Lambda_{f_\cM}$ is $\eps$ with probability $\prod_\cM(1-\delta_\cM)$ and $\infty$ otherwise. Hence, the condition holds if and only if $\prod_\cM(1\!-\!\delta_\cM)\geq1-\delta$, which is exactly their budget condition. For $\delta\!=\!\delta_\cM\!=\!0$, the condition always holds, and we recover the result for $(\eps,0)$-DP.

\smallskip\textit{Applications and other related work.}
Henzinger, Safavi, and Vadhan~\cite{henzinger2026concurrent} show how $\phi$-concurrent composition theorems, including CPC theorems, simplify the privacy analysis of CMs with a modular design, i.e., CMs that run other CMs internally, and of multi-round local protocols, in which an untrusted server queries client mechanisms. For example, the continual histogram mechanism of Henzinger, Sricharan and Steiner~\cite{henzinger2023differentially} runs instances of the sparse vector technique for disjoint intervals of the input stream, and only one of these instances receives different inputs in the two worlds;~\cite{henzinger2026concurrent} analyzes these instances by CPC of $(\eps,0)$-DP CMs. In the core decomposition protocol of Dhulipala et al.~\cite{dhulipala2025near}, every vertex is a client, and neighboring graphs differ in one edge, which changes the inputs of at most two clients;~\cite{henzinger2026concurrent} analyzes it by $2$-sparse CPC of $(\eps,0)$-DP mechanisms. Cohen et al.~\cite{cohen2026online} use CPC in an online private clustering algorithm that maintains one continual counter per center: when a point arrives, only the counter of its closest center receives different inputs in the two worlds, so CPC of $(\eps,0)$-DP CMs gives a privacy guarantee that does not degrade with the number of centers. Aden-Ali et al.~\cite{aden2026node} use $k$-sparse CPC of $(\eps,0)$-DP CMs to analyze node-private graph projections, whose privacy analysis involves one sparse-vector threshold detector per vertex.
All these applications compose $(\eps,0)$-DP mechanisms, for which the theorem of~\cite{henzinger2026concurrent} has a correct proof. With our results, the $1$-sparse applications can instead use sub-mechanisms with approximate DP or general $f$-DP guarantees, e.g., Gaussian DP: Contribution~3 applies in general, and if the sub-mechanisms are fixed in advance, Contribution~2 gives a tight guarantee. Extending our results to $k>1$ is an interesting direction for future work.

\subsection{Technical overview}\label{subsec:intro-overview}
We now sketch the proofs of Theorems~\ref{thm:informal-levels}, \ref{thm:informal-fixed}, and~\ref{thm:informal-adaptive}. Instead of working with tradeoff functions $f$ directly, all proofs work with the privacy level $\Lambda_f$ and hockey-stick curve $\hsc{f}$:
For probability distributions $\mu^0$ and $\mu^1$ and $\gamma\geq1$, the \emph{hockey-stick divergence} of order $\gamma$ is $\HS_\gamma(\mu^0\Vert\mu^1):=\sup_E(\mu^0(E)-\gamma\mu^1(E))$, where the supremum is over all events $E$. The hockey-stick curve of a tradeoff function $f$ is $\hsc{f}(\gamma)=\sup_{\alpha\in[0,1]}(1-f(\alpha)-\gamma\alpha)$. For symmetric $f$, we have $T(\mu^0,\mu^1)\geq f$ if and only if $\HS_\gamma(\mu^0\Vert\mu^1)\leq\hsc{f}(\gamma)$ and $\HS_\gamma(\mu^1\Vert\mu^0)\leq\hsc{f}(\gamma)$ for every $\gamma\geq1$ (Lemma~\ref{lem:symmetric-fdp-hs}). Thus, to prove $f$-DP, it suffices to bound hockey-stick divergences.

For RR, $\hsc{\mathrm{RR},l}(\gamma)=(e^l-\gamma)_+/(1+e^l)$ for $l<\infty$ and $\hsc{\mathrm{RR},\infty}(\gamma)=1$, which is nondecreasing in $l$ (Lemma~\ref{lem:rr}). Since the output of $\mathrm{GRR}_\lambda$ includes its level, which has the same distribution for both input bits, a conditioning property of the hockey-stick divergence (Lemma~\ref{lem:hs-conditioning}) gives $\hsc{f_{\mathrm{GRR},\lambda}}(\gamma)=\E_{\Lambda\sim\lambda}[\hsc{\mathrm{RR},\Lambda}(\gamma)]$, i.e., the hockey-stick curve of $\mathrm{GRR}_\lambda$ is the expected hockey-stick curve of RR at the random level $\Lambda$ (Lemma~\ref{lem:grr}).

\paragraph{\textbf{Proof sketch of Theorem~\ref{thm:informal-levels}.}}
Let $\mu^0$ and $\mu^1$ be probability measures with densities $p^0$ and $p^1$ and symmetric tradeoff function $f=T(\mu^0,\mu^1)$. The reader may think of discrete distributions, where densities are probabilities. The \emph{extended log-likelihood ratio} of $(\mu^0,\mu^1)$ is the function $\ell$ that maps every outcome $x$ to $\ell(x):=\log\frac{p^1(x)}{p^0(x)}$ if $p^0(x),p^1(x)>0$, to $\ell(x):=-\infty$ if $p^1(x)=0<p^0(x)$, and to $\ell(x):=+\infty$ if $p^0(x)=0<p^1(x)$ (Definition~\ref{def:llr}). Let $\nu^b$ be the distribution of $\ell(X)$ for $X\sim\mu^b$, and let $\lambda$ be the distribution of the privacy level $|\ell(X)|$ for $X\sim\mu^0$.
Pandey, Maleki, and Kulkarni~\cite{pandey2025infinitely} show that $f=T(\nu^0,\nu^1)$. 
An outcome $x$ with finite $\ell(x)=t$ satisfies $p^1(x)=e^tp^0(x)$; hence, $\Pr_{X\sim\mu^1}[\ell(X)=t]=e^t\Pr_{X\sim\mu^0}[\ell(X)=t]$ (Lemma~\ref{lem:tilt}). Moreover, since $f$ is symmetric, one can show that $\ell(X)$ for $X\sim\mu^1$ has the same distribution as $-\ell(X)$ for $X\sim\mu^0$, i.e., $\Pr_{X\sim\mu^1}[\ell(X)=t]=\Pr_{X\sim\mu^0}[\ell(X)=-t]$ (Lemma~\ref{lem:nu-reflection}). Combining both gives $\Pr_{X\sim\mu^0}[\ell(X)=-t]=e^t\Pr_{X\sim\mu^0}[\ell(X)=t]$, which means, for $X\sim\mu^0$, given that the privacy level $|\ell(X)|$ equals $t$, the log-likelihood ratio $\ell(X)$ is $-t$ with probability $e^t/(1+e^t)$ and $+t$ otherwise. For $X\sim\mu^1$, the two signs are swapped. This is exactly how $R\cdot\Lambda$ behaves for the output $(\Lambda,R)$ of $\mathrm{GRR}_\lambda$ on input $b$, and $R\cdot\Lambda$ is the log-likelihood ratio of $\mathrm{GRR}_\lambda$. A direct computation shows that the extended log-likelihood ratio of $\mathrm{GRR}_\lambda$ maps every output $(l,r)$ to $r\cdot l$ (Lemma~\ref{lem:grr-llr}).
So $(\mathrm{GRR}_\lambda(0), \mathrm{GRR}_\lambda(1))$ and $(\mu^0,\mu^1)$ have the same log-likelihood-ratio distributions, and $f=T(\nu^0,\nu^1)=f_{\mathrm{GRR},\lambda}$ (Theorem~\ref{thm:grr-representation}). Hence, the hockey-stick curves $\hsc{f}$ and $\hsc{f_{\mathrm{GRR},\lambda}}$ are equal, and, by the formula for the hockey-stick curve of $\mathrm{GRR}_\lambda$ above, for every $\gamma\geq1$,
\begin{equation}\label{eq:in-hs-level}
\hsc{f}(\gamma)=\E\bigl[\hsc{\mathrm{RR},\Lambda}(\gamma)\bigr]=\lambda(\{\infty\})+\int_{[0,\infty)}\frac{(e^l-\gamma)_+}{1+e^l}\,\lambda(\dd l).
\end{equation}
Taking the right derivative in $\gamma$ yields the CDF of $\lambda$ in terms of $\hsc{f}$ (Lemma~\ref{lem:hs-level}), so $\lambda$ depends only on $f$, as also follows from~\cite{zhu2022optimal}. The same computation applies to every $\lambda'$ with $f_{\mathrm{GRR},\lambda'}=f$, so $\lambda'=\lambda$ (Theorem~\ref{thm:level-unique}).

\paragraph{\textbf{Proof sketch of Theorem~\ref{thm:informal-fixed}.}}
Let $\cM_1,\ldots,\cM_n$ be CMs, where $\cM_j$ with initial state $s_{\cM_j}$ is $f_{\cM_j}$-DP w.r.t.~$\phi_{\cM_j}$, let $c_j:=(\cM_j,s_{\cM_j},f_{\cM_j},\phi_{\cM_j})$, and let $\lambda_j:=\lambda_{f_{\cM_j}}$. The CPC of $\cM_1,\dots,\cM_n$ is modeled by the verification function $\phi:=\phi^{c_1,\ldots,c_n}_{\mathrm{par}}$ (Definition~\ref{def:ver-func-parallel-fixed-mechs}), which accepts a sequence of pairs if and only if (i) it is suitable, (ii) nondiagonal pairs are assigned to at most one created mechanism, and (iii) its first $n$ pairs are $(c_1,c_1),\ldots,(c_n,c_n)$ and no further mechanism is created.
For $f:=f_{\mathrm{GRR},\lambda_{\max}}$, we must show that $\extconcomp$ is $f$-DP w.r.t.~$\phi$, i.e., that $T(V^0,V^1)\geq f$ for the views $V^b$ of every adversary $\cA$ in its interaction with $\V[\phi]\circstar\I(b)\circstar\extconcomp$. We may assume that $\cA$ is deterministic (Lemma~\ref{lem:deterministic-suffice}). Since $f$ is symmetric, by Lemmas~\ref{lem:symmetric-fdp-hs} and~\ref{lem:grr}, it suffices to show that, for every $\gamma\geq1$,
\begin{equation}\label{eq:in-goal}
\HS_\gamma(V^0\Vert V^1)\leq\hsc{f}(\gamma)=\E_{\Lambda_{\max}}\bigl[\hsc{\mathrm{RR},\Lambda_{\max}}(\gamma)\bigr],
\end{equation}
and the same bound for $\HS_\gamma(V^1\Vert V^0)$, which follows by an identical argument. We fix $\cA$ and $\gamma$ and prove~\eqref{eq:in-goal} in six steps. Wherever the argument does not use that the mechanisms are fixed, we write $\cM$ for an arbitrary created mechanism, so that these parts carry over to Theorem~\ref{thm:informal-adaptive}.

\emph{Step 1: Histories and future loss.}
Every message of $\cA$ that the verifier accepts is a pair $(m_0,m_1)$, of which the identifier $\I(b)$ forwards $m_b$. We split the view $V^b$ into two parts: $D^b$, consisting of the messages and answers before the first message that is not a diagonal pair accepted by the verifier, and $P^b$, consisting of the rest. We call a finite sequence of accepted diagonal pairs, each followed by its answer, an \emph{accepted diagonal history}, or a \emph{history} for short. As long as $\cA$ only sends diagonal pairs, the identifier forwards the same messages for both values of $b$. Hence, $D^0$ and $D^1$ have the same distribution $\mathcal D$ (Lemma~\ref{lem:diagonal-part-identical}), and, by the conditioning property of the hockey-stick divergence (Lemma~\ref{lem:hs-conditioning}),
\begin{equation}\label{eq:in-hs-average}
\HS_\gamma(V^0\Vert V^1)=\E_{h\sim\mathcal D}\bigl[\HS_\gamma\bigl((P^0\mid D^0=h)\Vert(P^1\mid D^1=h)\bigr)\bigr].
\end{equation}
If $h$ ends with the answer $\varhalt$, if the next message of $\cA$ after $h$ is rejected, or if the diagonal phase never ends, then the distribution of $(P^b\mid D^b=h)$ is independent of $b$, and the divergence inside the expectation in~\eqref{eq:in-hs-average} is $0$. Otherwise, the next message of $\cA$ is an accepted query pair $((q_0,j^*),(q_1,j^*))$ with $q_0\neq q_1$, and we say that $\cA$ \emph{attacks} the $j^*$-th created mechanism, denoted by $\cM^*$. By the definition of CPC, all later nondiagonal pairs are assigned to $\cM^*$, so the other mechanisms receive only diagonal pairs. 
Hence, the remaining interaction can be simulated by an adversary that only interacts with a mechanism acting as $\V[\phi_{\cM^*}]\circstar\I(b)\circstar\cM^*$ after $\pi_{\cM^*}(h)$ (Lemma~\ref{lem:simulation-adversary}), where $\pi_{\cM^*}(h)$ is defined as follows. For the $j$-th mechanism $\cM$ created in $h$, its \emph{local history} $\pi_\cM(h)$ is obtained from $h$ by keeping only the query pairs $((q,j),(q,j))$, each with its answer, and replacing each such pair by $(q,q)$.

For a history $h'$ of a mechanism $\cM$ with verification function $\phi_\cM$, let $V^b(h';\cB,\cM,\phi_\cM)$ denote the view of an adversary $\cB$ interacting with a mechanism acting as $\V[\phi_\cM]\circstar\I(b)\circstar\cM$ after the history $h'$. We next introduce an important concept: We define the \emph{future loss}
\[
\FL_\gamma(h';\cM,\phi_\cM):=\sup_\cB\HS_\gamma\bigl(V^0(h';\cB,\cM,\phi_\cM)\Vert V^1(h';\cB,\cM,\phi_\cM)\bigr),
\]
which is the largest hockey-stick divergence that any adversary can achieve after $h'$ in the future.
A crucial observation is that the divergence inside the expectation in~\eqref{eq:in-hs-average} is at most $\FL_\gamma(\pi_{\cM^*}(h);\cM^*,\phi_{\cM^*})$. Let $\mechs(h)$ be the set of mechanisms created in $h$,\footnote{Without loss of generality, the created mechanisms are distinct, so that $\mechs(h)$ contains every created mechanism: if a mechanism is created several times, each instance encodes a different identifier in its description.} and define the \emph{largest future loss}
\[
\upb_\gamma(h):=\max_{\cM\in\mechs(h)}\FL_\gamma(\pi_\cM(h);\cM,\phi_\cM),
\]
where $\upb_\gamma(h):=0$ if $\mechs(h)=\emptyset$ or if $h$ has infinite length. Since $\cM^*\in\mechs(h)$,
\begin{equation}\label{eq:in-reduction}
\HS_\gamma(V^0\Vert V^1)\leq\E_{h\sim\mathcal D}\bigl[\upb_\gamma(h)\bigr].
\end{equation}
We use the following properties of the future loss of a created mechanism $\cM$.
\begin{enumerate}[label=(F\arabic*)]
    \item \label{it:in-F1} If the next message after $h$ assigns a diagonal pair $(q,q)$ to $\cM$, and $a$ is the random answer, then $\E_a[\FL_\gamma(\pi_\cM(h)\cdot((q,q),a);\cM,\phi_\cM)]\leq\FL_\gamma(\pi_\cM(h);\cM,\phi_\cM)$. Intuitively, an adversary in the supremum defining $\FL_\gamma(\pi_\cM(h);\cM,\phi_\cM)$ can first send $(q,q)$ and then, upon observing the response $a$, continue with an adversary that (approximately) achieves the supremum defining $\FL_\gamma(\pi_\cM(h)\cdot((q,q),a);\cM,\phi_\cM)$ (Corollary~\ref{cor:bellman-fl}).
    \item \label{it:in-F2} If the next message after $h$ creates another mechanism or assigns a pair to another mechanism, then $\pi_\cM(h)$, and hence the future loss of $\cM$, does not change.
\end{enumerate}
Thus, our goal is now to upper bound $\E_{h\sim\mathcal D}\bigl[\upb_\gamma(h)\bigr]$ using these properties of future loss. Recall that $\mathcal D$ is the distribution of $D^0$ and $D^1$, the view of the adversary before the first message that is not a diagonal pair accepted by the verifier.
In the next steps, we generate $D\sim\mathcal D$ step by step as a Markov process, helping us in upper bounding $\upb_\gamma(D)$.

\emph{Step 2: Histories as a Markov process.} Let $D\sim\mathcal D$, and let $\tau\in\N\cup\{0,\infty\}$ be the number of exchanges in $D$, where an exchange is a message together with its answer. Let $H_0:=(\,)$, let $H_t$ be $D$ truncated right after its $t$-th exchange if $0<t<\tau$, and let $H_t:=D$ for all $t\geq\tau$. Since $\cA$ is deterministic, its next message after $H_{t-1}$ is determined by $H_{t-1}$, and $H_t$ is obtained from $H_{t-1}$ by one of the following transitions, none of which depends on $b$ (Observation~\ref{obs:transitions}).
\begin{itemize}
    \item \textbf{Creation transition.} If the next message is an accepted creation pair $(c,c)$, then $H_t=H_{t-1}\cdot((c,c),\top)$.
    \item \textbf{Query transition.} If the next message is an accepted query pair $((q,j),(q,j))$, assigning $(q,q)$ to the $j$-th created mechanism $\cM$, then $H_t=H_{t-1}\cdot(((q,j),(q,j)),a)$, where $a$ is drawn from the answer distribution of $\V[\phi_\cM]\circstar\I(b)\circstar\cM$ to $(q,q)$ after $\pi_\cM(H_{t-1})$.
    \item \textbf{Stop transition.} If $H_{t-1}$ ends with $\varhalt$ or the next message is not an accepted diagonal pair, then $H_t=H_{t-1}$.
\end{itemize}
In the next steps, we design a function $\hat\upb_\gamma$ on histories satisfying the following properties:
\begin{enumerate}[label=(S\arabic*)]
    \item \label{it:in-S1} $\upb_\gamma(h)\leq\hat\upb_\gamma(h)$ for every history $h$.
    \item \label{it:in-S2} The sequence $\hat\upb_\gamma(H_0),\hat\upb_\gamma(H_1),\ldots$ is a \emph{supermartingale}, i.e., $\E[\hat\upb_\gamma(H_t)\mid H_0,\ldots,H_{t-1}]\leq\hat\upb_\gamma(H_{t-1})$ for every $t\in\N$. Since the transition only depends on $H_{t-1}$, and stop transitions do not change $H_{t-1}$, it suffices to show the following:
    \begin{enumerate}[label=(S2-\alph*)]
        \item \label{it:in-S2a} For every query transition after a history $h$ with the next message $((q,j),(q,j))$, $\E_a[\hat\upb_\gamma(h\cdot(((q,j),(q,j)),a))]\leq\hat\upb_\gamma(h)$.
        \item \label{it:in-S2b} For every creation transition after a history $h$ with the next message $(c,c)$, $\hat\upb_\gamma(h\cdot((c,c),\top))\leq\hat\upb_\gamma(h)$.
    \end{enumerate}
    \item \label{it:in-S3} $\hat\upb_\gamma((\,))\leq\E[\hsc{\mathrm{RR},\Lambda_{\max}}(\gamma)]$.
\end{enumerate}
For such a function, by induction, $\E[\upb_\gamma(H_t)]\leq\E[\hat\upb_\gamma(H_t)]\leq\hat\upb_\gamma((\,))\leq\E[\hsc{\mathrm{RR},\Lambda_{\max}}(\gamma)]$ for every $t$. Since $\upb_\gamma\geq0$, $H_t=D$ if $\tau\leq t$, and $\upb_\gamma(D)=0$ if $\tau=\infty$, we have $\E[\upb_\gamma(D)\,\mathbf 1\{\tau\leq t\}]\leq\E[\upb_\gamma(H_t)]$, and letting $t\to\infty$, by monotone convergence, $\E_{h\sim\mathcal D}[\upb_\gamma(h)]\leq\E[\hsc{\mathrm{RR},\Lambda_{\max}}(\gamma)]$. Together with~\eqref{eq:in-reduction}, this proves~\eqref{eq:in-goal}.

\emph{Step 3: A special case.}
To see how to define $\hat\upb_\gamma$, we first consider a special choice of $\cM_1, \dots, \cM_n$ from our lower bound construction. For them, we compute $\upb_\gamma$ exactly and find a function satisfying~\ref{it:in-S1}--\ref{it:in-S3}, which suggests defining $\hat\upb_\gamma(h)$ in general as the expectation of the maximum of independent random variables.

Let each $\cM_j$ be the \emph{2-step GRR mechanism} with level distribution $\lambda_j:=\lambda_{f_{\cM_j}}$: upon its first query, $\cM_j$ returns a level $\Lambda_j\sim\lambda_j$, and upon receiving a bit as its second query, it returns the output of $\Lambda_j$-RR on this bit. By Theorem~\ref{thm:informal-levels}, $\cM_j$ is $f_{\cM_j}$-DP (Observation~\ref{obs:2grr-dp}). Let $\cA^*$ be the adversary that creates $\cM_1,\ldots,\cM_n$, assigns $(0,0)$ to each of them, and then assigns $(0,1)$ to a mechanism whose revealed level is maximal. By design, the views $V_*^0$ and $V_*^1$ of $\cA^*$ satisfy
\[
\HS_\gamma(V_*^0\Vert V_*^1)=\E_{\Lambda_1,\ldots,\Lambda_n}\Bigl[\max_{1\leq j\leq n}W_j\Bigr],\qquad\text{where }W_j:=\hsc{\mathrm{RR},\Lambda_j}(\gamma).
\]
Since $\hsc{\mathrm{RR},l}(\gamma)$ is nondecreasing in $l$, $\max_jW_j=\hsc{\mathrm{RR},\Lambda_{\max}}(\gamma)$, so~\eqref{eq:in-goal} holds with equality for $\cA^*$, which shows that Theorem~\ref{thm:informal-fixed} is tight (Theorem~\ref{thm:lower-bound}).

We next compute $\upb_\gamma(h)$ exactly for these mechanisms. For a history $h$, let $W_j(h):=0$ if $\cM_j$ has answered two queries in $h$, let $W_j(h):=\hsc{\mathrm{RR},l_j}(\gamma)$ if $\cM_j$ has answered exactly one query in $h$, revealing its level $l_j$, and let $W_j(h):=W_j$ otherwise, where $W_1(h),\ldots,W_n(h)$ are independent. Then $\FL_\gamma(\pi_{\cM_j}(h);\cM_j,\phi_{\cM_j})=\E[W_j(h)]$, and thus $\upb_\gamma(h)=\max_{\cM_j\in\mechs(h)}\E[W_j(h)]$.
The function $\upb_\gamma$ itself does not satisfy~\ref{it:in-S2a}.\footnote{For example, let $n=2$, let $\lambda_1$ put probability $\frac12$ on each of the levels $0$ and $\infty$, and let $\lambda_2$ put all probability on $\log(2\gamma+1)$, so that $\hsc{\mathrm{RR},0}(\gamma)=0$, $\hsc{\mathrm{RR},\infty}(\gamma)=1$, and $\hsc{\mathrm{RR},\log(2\gamma+1)}(\gamma)=\frac12$. After both mechanisms are created, $\upb_\gamma=\frac12$. If $(0,0)$ is then assigned to $\cM_1$, revealing its level, the expectation of $\upb_\gamma$ becomes $\frac12\max\{0,\frac12\}+\frac12\max\{1,\frac12\}=\frac34>\frac12$.}
Since the expectation of a maximum is at least the maximum of the expectations, a first guess for a function satisfying~\ref{it:in-S1}--\ref{it:in-S3} is $\hat\upb_\gamma(h):=\E[\max_{\cM_j\in\mechs(h)}W_j(h)]$. However, this maximum can increase when a new mechanism is created, violating~\ref{it:in-S2b}. To fix this, we also include the mechanisms that are not yet created, which is possible because they are fixed in advance, and set
\[
\hat\upb_\gamma(h):=\E\Bigl[\max_{1\leq j\leq n}W_j(h)\Bigr].
\]
It is easy to check that this function satisfies~\ref{it:in-S1}--\ref{it:in-S3}.

In general, we cannot assume that each $\cM_j$ is the 2-step GRR mechanism. Thus, for a general $\cM$, we will define random variables $W_\gamma(\pi_\cM(h);\cM,\phi_\cM)$ with expectation $\FL_\gamma(\pi_\cM(h);\cM,\phi_\cM)$, which have the same distribution as $W_j(h)$ for the above mechanisms $\cM_j$, and set
\begin{equation}\label{eq:in-hat-upb}
\hat\upb_\gamma(h):=\E\Bigl[\max_{1\leq j\leq n}W_\gamma\bigl(\pi_{\cM_j}(h);\cM_j,\phi_{\cM_j}\bigr)\Bigr],
\end{equation}
where the random variables in the maximum are independent, and $\pi_{\cM_j}(h):=(\,)$ if $\cM_j\notin\mechs(h)$. We do not construct $W_\gamma(\pi_\cM(h);\cM,\phi_\cM)$ directly. Instead, we start from an inequality that every function $\hat\upb_\gamma$ satisfying~\ref{it:in-S1} and~\ref{it:in-S2a} must satisfy, and we develop the ideas for designing a function that satisfies this inequality. These ideas lead to the definition of $W_\gamma(\pi_\cM(h);\cM,\phi_\cM)$ in Step~5.

\emph{Step 4: Excess future loss.}
Consider a query transition after $h$ that assigns $(q,q)$ to the $j$-th created mechanism $\cM$, and let
\[
k_\cM(h):=\max_{\cM'\in\mechs(h)\setminus\{\cM\}}\FL_\gamma(\pi_{\cM'}(h);\cM',\phi_{\cM'})
\]
be the largest future loss of the other mechanisms, where the maximum of the empty set is $0$. By~\ref{it:in-F2}, $k_\cM$ does not change in this transition.
Thus, $\upb_\gamma(h\cdot(((q,j),(q,j)),a))=\max\bigl\{k_\cM(h),\FL_\gamma(\pi_\cM(h)\cdot((q,q),a);\cM,\phi_\cM)\bigr\}$, where $a$ is the random answer to this query transition.
Hence, every function $\hat\upb'_\gamma$ satisfying~\ref{it:in-S1} and~\ref{it:in-S2a} satisfies
\[
\E_a\bigl[\max\bigl\{k_\cM(h),\FL_\gamma(\pi_\cM(h)\cdot((q,q),a);\cM,\phi_\cM)\bigr\}\bigr]\leq\E_a[\hat\upb'_\gamma(h\cdot(((q,j),(q,j)),a))]\leq\hat\upb'_\gamma(h).
\]
As the example in the footnote of Step~3 shows, the left-hand side can exceed $\upb_\gamma(h)$; therefore, we cannot take $\hat\upb'_\gamma=\upb_\gamma$.
To understand the left-hand side, consider $\max\{k',\FL_\gamma(h';\cM,\phi_\cM)\}$ for $k'\in[0,1]$. This is what an adversary obtains if it decides right after $h'$ whether to take $k'$ or to interact with $\cM$ and obtain the divergence between its views. An adversary $\cB$ that may first assign diagonal pairs to $\cM$ and then decide, based on the answers, whether to attack $\cM$ or to take $k'$ can obtain more. Let $\mathrm{Att}^b(h';\cB,\cM,\phi_\cM)\in\zo$ indicate whether $\cB$ attacks $\cM$. Its distribution does not depend on $b$, since $\cB$ only sends diagonal pairs before it decides (Lemma~\ref{lem:attack-prob}). Thus, using the conditioning property of the hockey-stick divergence (Lemma~\ref{lem:hs-conditioning}), we can show that $\cB$ obtains
\begin{align*}
&\Pr[\mathrm{Att}^0(h';\!\cB,\!\cM,\!\phi_\cM)\!=\!1]\cdot\HS_\gamma\bigl((V^0(h';\!\cB,\!\cM,\!\phi_\cM)\!\mid\!\mathrm{Att}^0(h';\!\cB,\!\cM,\!\phi_\cM)\!=\!1)\\
&\qquad\Vert\,(V^1(h';\!\cB,\!\cM,\!\phi_\cM)\!\mid\!\mathrm{Att}^1(h';\!\cB,\!\cM,\!\phi_\cM)\!=\!1)\bigr)+(1-\Pr[\mathrm{Att}^0(h';\!\cB,\!\cM,\!\phi_\cM)\!=\!1])\,k'\\
&=\HS_\gamma\bigl(V^0(h';\!\cB,\!\cM,\!\phi_\cM)\Vert V^1(h';\!\cB,\!\cM,\!\phi_\cM)\bigr)+(1-\Pr[\mathrm{Att}^0(h';\!\cB,\!\cM,\!\phi_\cM)\!=\!1])\,k'.
\end{align*}
The equality holds by the conditioning property of the hockey-stick divergence (Lemma~\ref{lem:hs-conditioning}) together with the fact that the views conditioned on no attack have the same distribution in both worlds and thus divergence $0$. We call the supremum of this quantity over $\cB$, minus $k'$, the \emph{excess future loss} of $\cM$ at $h'$ over $k'$:
\[
\FL_\gamma\!(h',k';\!\cM,\phi_\cM)
\!:=\sup_\cB\!\Bigl(
  \HS_\gamma\!\bigl(
    V^0(h';\!\cB,\!\cM,\phi_\cM)\Vert
    V^1(h';\!\cB,\!\cM,\phi_\cM)
  \bigr)
  -k'\Pr\!\bigl[\mathrm{Att}^0(h';\!\cB,\!\cM,\phi_\cM)\!=\!1\bigr]
\Bigr).
\]
It satisfies the following properties (Lemmas~\ref{lem:excess-basic} and~\ref{lem:bellman-excess}).
\begin{enumerate}[label=(E\arabic*)]
    \item \label{it:in-E1} $\max\{k',\FL_\gamma(h';\cM,\phi_\cM)\}\leq k'+\FL_\gamma(h',k';\cM,\phi_\cM)$.
    \item \label{it:in-E2} $\FL_\gamma(h',0;\cM,\phi_\cM)=\FL_\gamma(h';\cM,\phi_\cM)$.
    \item \label{it:in-E3} For every diagonal pair $(q,q)$ accepted by $\phi_\cM$ after $h'$, where $a$ is the random answer,
    \[
    \E_a\bigl[\FL_\gamma(h'\cdot((q,q),a),k';\cM,\phi_\cM)\bigr]\leq\FL_\gamma(h',k';\cM,\phi_\cM).
    \]
\end{enumerate}
Let $\hat\upb_{\gamma,\cM}(h):=k_\cM(h)+\FL_\gamma(\pi_\cM(h),k_\cM(h);\cM,\phi_\cM)$. By~\ref{it:in-E1}, $\hat\upb_{\gamma,\cM}\geq\upb_\gamma$, i.e.,~\ref{it:in-S1} holds. For a query transition that assigns a pair to $\cM$, $k_\cM$ does not change, so~\ref{it:in-E3} gives~\ref{it:in-S2a}. However, a query transition that assigns a pair to another mechanism $\cM'$ changes the future loss of $\cM'$ and therefore possibly $k_\cM$. Hence, we cannot be sure that \ref{it:in-S2a} holds. For example, if exactly two mechanisms $\cM_1$ and $\cM_2$ are created in $h$, then
\begin{equation}\label{eq:in-two}
\hat\upb_{\gamma,\cM_1}(h)=x+\FL_\gamma(\pi_{\cM_1}(h),x;\cM_1,\phi_{\cM_1}),\qquad\text{where }x:=\FL_\gamma(\pi_{\cM_2}(h);\cM_2,\phi_{\cM_2}).
\end{equation}
\sloppy
If the next query transition assigns a pair to $\cM_2$, then $x$ changes, and since $x\mapsto x+\FL_\gamma(\pi_{\cM_1}(h),x;\cM_1,\phi_{\cM_1})$ is convex (Lemma~\ref{lem:excess-stop-loss}), the expectation of $\hat\upb_{\gamma,\cM_1}$ after the transition can exceed $\hat\upb_{\gamma,\cM_1}(h)$, for the same reason as for $\upb_\gamma$. The same holds for $\hat\upb_{\gamma,\cM_2}$ on a query transition to $\cM_1$. Since~\ref{it:in-S2a} must hold for all query transitions, we need an upper bound that is symmetric in the mechanisms.

\emph{Step 5: Randomized excess future loss.} The function $k'\mapsto\FL_\gamma(h',k';\cM,\phi_\cM)$ on $[0,1]$ is convex, nonincreasing and $1$-Lipschitz, and it vanishes at $k'=1$ (Lemma~\ref{lem:excess-stop-loss}).
For every such function $g$, there exists a unique distribution $\omega$ on $[0,1]$ such that $g(k')=\E_{W\sim\omega}[(W-k')_+]$ for every $k'\in[0,1]$ (Lemma~\ref{lem:stop-loss-char}). We denote a random variable with this distribution by $W_\gamma(h';\cM,\phi_\cM)$ and call it the \emph{randomized excess future loss}. By definition and~\ref{it:in-E2},
\begin{equation}\label{eq:in-W}
\begin{aligned}
\E\bigl[(W_\gamma(h';\cM,\phi_\cM)-k')_+\bigr]&=\FL_\gamma(h',k';\cM,\phi_\cM)\qquad\text{for every }k'\in[0,1],\\
\E\bigl[W_\gamma(h';\cM,\phi_\cM)\bigr]&=\FL_\gamma(h';\cM,\phi_\cM).
\end{aligned}
\end{equation}
For the 2-step GRR mechanisms $\cM_j$ of Step~3,
consider the adversary that assigns $(0,0)$ to $\cM_j$ if its level is not yet revealed, and then attacks $\cM_j$ if and only if the revealed level $l$ satisfies $\hsc{\mathrm{RR},l}(\gamma)\geq k'$, i.e., if attacking $\cM_j$ yields at least $k'$; if $\cM_j$ has already answered two queries, it cannot be attacked, and the adversary takes $k'$. In all cases, it obtains $\E[\max\{k',W_j(h)\}]=k'+\E[(W_j(h)-k')_+]$, and one can show that no adversary obtains more.
Since the excess future loss subtracts $k'$ from the obtained value, we get $\FL_\gamma(\pi_{\cM_j}(h),k';\cM_j,\phi_{\cM_j})=\E[(W_j(h)-k')_+]$ for every $k'\in[0,1]$, so, by the uniqueness of $\omega$, $W_\gamma(\pi_{\cM_j}(h);\cM_j,\phi_{\cM_j})$ has the same distribution as $W_j(h)$, as promised.

Now, for general mechanisms $\cM_1$ and $\cM_2$, consider the independent random variables $W_\gamma(\pi_{\cM_1}(h);\cM_1,\phi_{\cM_1})$ and $W_\gamma(\pi_{\cM_2}(h);\cM_2,\phi_{\cM_2})$. By~\eqref{eq:in-W}, the right-hand side of~\eqref{eq:in-two} equals
\begin{align*}
\hat\upb_{\gamma,\cM_1}(h) = &\E\bigl[W_\gamma(\pi_{\cM_2}(h);\cM_2,\phi_{\cM_2})\bigr]+\E\Bigl[\bigl(W_\gamma(\pi_{\cM_1}(h);\cM_1,\phi_{\cM_1})-\E\bigl[W_\gamma(\pi_{\cM_2}(h);\cM_2,\phi_{\cM_2})\bigr]\bigr)_+\Bigr]\\
&\leq\E\bigl[W_\gamma(\pi_{\cM_2}(h);\cM_2,\phi_{\cM_2})\bigr]+\E\Bigl[\bigl(W_\gamma(\pi_{\cM_1}(h);\cM_1,\phi_{\cM_1})-W_\gamma(\pi_{\cM_2}(h);\cM_2,\phi_{\cM_2})\bigr)_+\Bigr]\\
&=\E\Bigl[\max\bigl\{W_\gamma(\pi_{\cM_1}(h);\cM_1,\phi_{\cM_1}),W_\gamma(\pi_{\cM_2}(h);\cM_2,\phi_{\cM_2})\bigr\}\Bigr],
\end{align*}
where the inequality is Jensen's inequality for the convex function $w\mapsto(W_\gamma(\pi_{\cM_1}(h);\cM_1,\phi_{\cM_1})-w)_+$, and the equation uses $\max\{w,\bar w\}=\bar w+(w-\bar w)_+$. By symmetry, the same maximum also upper bounds $\hat\upb_{\gamma,\cM_2}(h)$. This is the symmetric upper bound we were looking for, which equals definition~\eqref{eq:in-hat-upb} for $n=2$. For a general history $h$ and an arbitrary number of mechanisms, we define $\hat\upb_\gamma(h)$ by~\eqref{eq:in-hat-upb}.

\emph{Step 6: Proof of Properties~\ref{it:in-S1}--\ref{it:in-S3}.} 
Let $\cM\in\mechs(h)$. The maximum in~\eqref{eq:in-hat-upb} is at least $W_\gamma(\pi_\cM(h);\cM,\phi_\cM)$, whose expectation is $\FL_\gamma(\pi_\cM(h);\cM,\phi_\cM)$ by~\eqref{eq:in-W}. Taking the maximum over all $\cM\in\mechs(h)$ gives~\ref{it:in-S1}.

For~\ref{it:in-S2a}, consider a query transition after $h$ that assigns $(q,q)$ to the $j$-th created mechanism $\cM$. Let $\overline W$ be the maximum of the randomized excess future losses of the other mechanisms in~\eqref{eq:in-hat-upb}. Then $\overline W$ is independent of $W_\gamma(\pi_\cM(h);\cM,\phi_\cM)$, and, by~\ref{it:in-F2}, its distribution does not change in the transition. Since $\max\{w,\bar w\}=\bar w+(w-\bar w)_+$, \eqref{eq:in-W}, applied for each value of $\overline W$, gives
\[
\hat\upb_\gamma(h)=\E\bigl[\overline W\bigr]+\E_{\overline W}\bigl[\FL_\gamma(\pi_\cM(h),\overline W;\cM,\phi_\cM)\bigr],
\]
and in the same way, for every answer $a$,
\[
\hat\upb_\gamma\bigl(h\cdot(((q,j),(q,j)),a)\bigr)=\E\bigl[\overline W\bigr]+\E_{\overline W}\bigl[\FL_\gamma(\pi_\cM(h)\cdot((q,q),a),\overline W;\cM,\phi_\cM)\bigr].
\]
By~\ref{it:in-E3}, applied for each value of $\overline W$, the average of the latter over $a$ is at most $\hat\upb_\gamma(h)$, which shows~\ref{it:in-S2a}.
A creation transition does not change the local history of any mechanism, since the created mechanism has the empty local history before and after its creation. Hence, it does not change $\hat\upb_\gamma$, and~\ref{it:in-S2b} holds.
For~\ref{it:in-S3}, all local histories are empty at $h=(\,)$, so $\hat\upb_\gamma((\,))=\E[\max_{1\leq j\leq n}W_\gamma((\,);\cM_j,\phi_{\cM_j})]$. If each $\cM_j$ is the 2-step GRR mechanism of Step~3, then, by Step~5, $W_\gamma((\,);\cM_j,\phi_{\cM_j})$ has the same distribution as $W_j=\hsc{\mathrm{RR},\Lambda_j}(\gamma)$, and thus $\hat\upb_\gamma((\,))=\E[\max_{1\leq j\leq n}\hsc{\mathrm{RR},\Lambda_j}(\gamma)]=\E[\hsc{\mathrm{RR},\Lambda_{\max}}(\gamma)]$, since $\hsc{\mathrm{RR},l}(\gamma)$ is nondecreasing in $l$.

For general $f_{\cM_j}$-DP mechanisms $\cM_j$, we upper bound $\hat\upb_\gamma((\,))$ by replacing $W_\gamma((\,);\cM_j,\phi_{\cM_j})$ with $W_j$, one mechanism at a time. For the first mechanism, let $W:=W_\gamma((\,);\cM_1,\phi_{\cM_1})$ and $\overline W:=\max_{2\leq j\leq n}W_\gamma((\,);\cM_j,\phi_{\cM_j})$. Since $\max\{w,\bar w\}=\bar w+(w-\bar w)_+$,
\begin{equation*}
\hat\upb_\gamma((\,))=\E\bigl[\max\{W,\overline W\}\bigr]=\E[\overline W]+\E\bigl[(W-\overline W)_+\bigr]=\E[\overline W]+\E_{\overline W}\Bigl[\E_W\bigl[(W-\overline W)_+\bigr]\Bigr].
\end{equation*}
To replace $W$ with $W_1$, it thus suffices to show $\E\bigl[(W-k)_+\bigr]\leq\E\bigl[(W_1-k)_+\bigr]$ for every fixed $k\in[0,1]$. We prove this in Lemma~\ref{lem:excess-empty}:
\begin{enumerate}[label=(E\arabic*),start=4]
    \item \label{it:in-E4} If $\cM$ is $f_\cM$-DP w.r.t.\ $\phi_\cM$ for a symmetric tradeoff function $f_\cM$, then, for every $k\in[0,1]$,
    \[
    \E\bigl[(W_\gamma((\,);\cM,\phi_\cM)-k)_+\bigr]\leq\E\bigl[(\hsc{\mathrm{RR},\Lambda_{f_\cM}}(\gamma)-k)_+\bigr].
    \]
\end{enumerate}
By~\ref{it:in-E4} with $k$ equal to each value of $\overline W$,
\[
\hat\upb_\gamma((\,))=\E[\overline W]+\E_{\overline W}\bigl[\E_W[(W-\overline W)_+]\bigr]\leq\E[\overline W]+\E_{\overline W}\bigl[\E_{W_1}[(W_1-\overline W)_+]\bigr]=\E\bigl[\max\{W_1,\overline W\}\bigr].
\]
Repeating this for all $n$ mechanisms gives $\hat\upb_\gamma((\,))\leq\E[\max_{1\leq j\leq n}W_j]=\E[\hsc{\mathrm{RR},\Lambda_{\max}}(\gamma)]$, which is~\ref{it:in-S3}.

\paragraph{\textbf{Proof sketch of Theorem~\ref{thm:informal-adaptive}.}}
Let $f$ be a symmetric tradeoff function. The verification function $\phi^f_{\mathrm{par},\mathrm{ad}}$ (Definition~\ref{def:ver-func-lev}) keeps Conditions~(i) and~(ii) of $\phi^{c_1,\ldots,c_n}_{\mathrm{par}}$ and replaces Condition~(iii) by the condition that, after every creation, $F_f\leq\prod_{\cM\in\mechs(h)}F_{f_\cM}$, i.e., $\Lambda_f$ is stochastically larger than or equal to the maximum of the independent levels of the mechanisms created so far. To reuse the proofs above, we also write $\phi:=\phi^f_{\mathrm{par},\mathrm{ad}}$. Steps~1, 2, 4 and~5 only use Conditions~(i) and~(ii) and properties of an arbitrary created mechanism, so they hold without change. We replace~\ref{it:in-S3}, which gives the guarantee $f_{\mathrm{GRR},\lambda_{\max}}$, by the following property, which gives the guarantee $f$:
\begin{enumerate}[label=(S3$'$)]
    \item \label{it:in-S3p} $\hat\upb_\gamma((\,))\leq\hsc{f}(\gamma)$.
\end{enumerate}
What changes is the definition of $\hat\upb_\gamma$. To motivate the new definition, we first reformulate the definition from the fixed setting: Let $\mathcal N(h)$ be the set of mechanisms among $\cM_1,\ldots,\cM_n$ that are not yet created in $h$. Since their local histories are empty, \eqref{eq:in-hat-upb} can be written as
\[
\hat\upb_\gamma(h)=\E\Bigl[\max\Bigl\{\max_{\cM\in\mechs(h)}W_\gamma\bigl(\pi_\cM(h);\cM,\phi_\cM\bigr),\,\max_{\cM\in\mathcal N(h)}W_\gamma\bigl((\,);\cM,\phi_\cM\bigr)\Bigr\}\Bigr].
\]
The second term ensures~\ref{it:in-S2b}. In the adaptive setting, the mechanisms that will be created are not known in advance, and we replace this term by a random variable based on the remaining budget. To see how, consider the second term in the special case of Step~3, where each $\cM_j$ is the 2-step GRR mechanism with level distribution $\lambda_j=\lambda_{f_{\cM_j}}$. Recall that $W_\gamma((\,);\cM_j,\phi_{\cM_j})$ has the same distribution as $\hsc{\mathrm{RR},\Lambda_j}(\gamma)$, and thus the second term is $\hsc{\mathrm{RR},\Lambda_{\mathcal N(h)}}(\gamma)$, where $\Lambda_{\mathcal N(h)}$ is the maximum of the independent levels of the mechanisms in $\mathcal N(h)$. Hence, the mechanisms that are not yet created give a single random level, whose CDF is the product of their CDFs, $\prod_{j:\cM_j\in\mathcal N(h)}F_{f_{\cM_j}}$.
For $f=f_{\mathrm{GRR},\lambda_{\max}}$, which is the privacy guarantee of Theorem~\ref{thm:informal-fixed}, we have $F_f=\prod_jF_{f_{\cM_j}}$, so this CDF times $\prod_{\cM\in\mechs(h)}F_{f_\cM}$ is $F_f$. Hence, this CDF equals $F_f/\prod_{\cM\in\mechs(h)}F_{f_\cM}$ when the denominator is positive, and at the empty history, it is $F_f$.

In the adaptive setting, we are given $f$, and we would like to replace the second term by $\hsc{\mathrm{RR},\Lambda^{\mathrm{rem}}_h}(\gamma)$, where the \emph{remaining privacy level} $\Lambda^{\mathrm{rem}}_h$ has the CDF
\[
\widetilde F_h:=F_f/P_h,\qquad
\text{where }P_h:=\prod\nolimits_{\cM\in\mechs(h)}F_{f_\cM}.
\]
with $\widetilde F_h(x):=0$ where $F_f(x)=0$. The condition of $\phi$ guarantees $P_h\geq F_f$, so $\widetilde F_h$ is well defined and at most $1$. However, in some pathological cases, $\widetilde F_h$ is not nondecreasing,\footnote{For $\eps\geq0$ and $\delta\in[0,1]$, let $f_{\eps,\delta}$ be the tradeoff function of $(\eps,\delta)$-DP~\cite{dong2022gaussian}, whose privacy level is $\eps$ with probability $1-\delta$ and $\infty$ otherwise. Let $0<\eps<\eps'$ and $f:=f_{\eps,1/2}$, so $F_f(x)=\frac12\mathbf 1\{x\geq\eps\}$. Let $\cM$ have the level $\eps$ with probability $\frac34$ and $\eps'$ with probability $\frac14$. Then $F_{f_\cM}\geq F_f$, so $\cM$ may be created. If only $\cM$ is created in $h$, then $\widetilde F_h$ is $0$ on $[0,\eps)$, $\frac23$ on $[\eps,\eps')$ and $\frac12$ on $[\eps',\infty)$, and $\widetilde F_h^\uparrow$ is $\frac23$ on $[\eps,\infty)$.} and hence it is not a CDF and $\Lambda^{\mathrm{rem}}_h$ is not defined. In the fixed setting, $\widetilde F_h$ equals the product of the CDFs of the mechanisms in $\mathcal N(h)$ wherever $P_h$ is positive; in the adaptive setting, the created mechanisms need not be such factors of $F_f$, and $\widetilde F_h$ can decrease even where $P_h$ is positive, as in the footnote.

To fix this, we let $\Lambda^{\mathrm{rem}}_h$ have the CDF $F^{\mathrm{rem}}_h:=\widetilde F_h^\uparrow$, the smallest nondecreasing right-continuous function that is at least $\widetilde F_h$, which exists and is a CDF (Lemmas~\ref{lem:envelope} and~\ref{lem:tilde-F}). To adapt the proof of the fixed setting, we only need two properties of the remaining level:
\begin{enumerate}[label=(R\arabic*)]
    \item \label{it:in-R1} At the empty history, $\Lambda^{\mathrm{rem}}_{(\,)}\sim\lambda_f$. This holds, since $\widetilde F_{(\,)}=F_f$ is a CDF, and hence $F_f^\uparrow=F_f$ (Lemma~\ref{lem:envelope}).
    \item \label{it:in-R2} After a creation transition from $h$ to $h'$ that creates $\cM$, $F_{f_\cM}\cdot F^{\mathrm{rem}}_{h'}\geq F^{\mathrm{rem}}_h$. Indeed, $P_{h'}=F_{f_\cM}\cdot P_h$ gives $F_{f_\cM}\cdot\widetilde F_{h'}=\widetilde F_h$, and $F_{f_\cM}\cdot F^{\mathrm{rem}}_{h'}$ is nondecreasing, right-continuous and at least $\widetilde F_h$, so it is at least $\widetilde F_h^\uparrow$. That $\widetilde F_h^\uparrow$ is the smallest such function proves the claim.
\end{enumerate}
The remaining privacy level resembles the residues of privacy filters~\cite{regehr2026residues}. We define
\begin{equation}\label{eq:in-hat-upb-ad}
\hat\upb_\gamma(h):=\E\Bigl[\max\Bigl\{\max_{\cM\in\mechs(h)}W_\gamma\bigl(\pi_\cM(h);\cM,\phi_\cM\bigr),\,\hsc{\mathrm{RR},\Lambda^{\mathrm{rem}}_h}(\gamma)\Bigr\}\Bigr],
\end{equation}
where the random variables in the maximum are independent.
Property~\ref{it:in-S1} holds as in Step~6. For~\ref{it:in-S3p}, $\mechs((\,))=\emptyset$, so, by~\ref{it:in-R1} and~\eqref{eq:in-hs-level}, we get $\hat\upb_\gamma((\,))=\E[\hsc{\mathrm{RR},\Lambda_f}(\gamma)]=\hsc{f}(\gamma)$. For~\ref{it:in-S2a}, the proof of Step~6 works with
\[
\overline W:=\max\Bigl\{\max_{\cM'\in\mechs(h)\setminus\{\cM\}}W_\gamma\bigl(\pi_{\cM'}(h);\cM',\phi_{\cM'}\bigr),\,\hsc{\mathrm{RR},\Lambda^{\mathrm{rem}}_h}(\gamma)\Bigr\},
\]
since it only uses that $\overline W$ is independent of $W_\gamma(\pi_\cM(h);\cM,\phi_\cM)$ and that its distribution does not change in the transition, and $\Lambda^{\mathrm{rem}}_h$ only changes at creations.

It remains to show~\ref{it:in-S2b}. Let $(c,c)$ be a creation pair accepted after $h$, let $\cM$ be the mechanism created by $c$, and let $h':=h\cdot((c,c),\top)$. Let $W_{\max}:=\max_{\cM'\in\mechs(h)}W_\gamma(\pi_{\cM'}(h);\cM',\phi_{\cM'})$, with $W_{\max}:=0$ if $\mechs(h)=\emptyset$. The local histories of the mechanisms in $\mechs(h)$ do not change, so we must show
\begin{equation}\label{eq:in-S2b-goal}
\hat\upb_\gamma(h')=\E\!\Bigl[
  \max\!\bigl\{W_{\max},\!W_\gamma((\,);\!\cM,\!\phi_\cM),\!
  \hsc{\mathrm{RR},\!\Lambda^{\mathrm{rem}}_{h'}}(\gamma)\bigr\}
\Bigr]
\!\leq\!
\E\!\Bigl[
  \max\!\bigl\{W_{\max},\!
  \hsc{\mathrm{RR},\!\Lambda^{\mathrm{rem}}_h}(\gamma)\bigr\}
\Bigr]=\hat\upb_\gamma(h).
\end{equation}
By suitability, $\cM$ is $f_\cM$-DP w.r.t.\ $\phi_\cM$. Let $\Lambda_{f_\cM}\sim\lambda_{f_\cM}$ be independent of the other random variables. Applying~\ref{it:in-E4} with $k$ equal to each value of the independent random variable $\max\{W_{\max},\hsc{\mathrm{RR},\Lambda^{\mathrm{rem}}_{h'}}(\gamma)\}$, as in Step~6, the left-hand side of~\eqref{eq:in-S2b-goal} is at most
\begin{equation}\label{eq:in-S2b-step1}
\E\Bigl[\max\bigl\{W_{\max},\hsc{\mathrm{RR},\Lambda_{f_\cM}}(\gamma),\hsc{\mathrm{RR},\Lambda^{\mathrm{rem}}_{h'}}(\gamma)\bigr\}\Bigr]=\E\Bigl[\max\bigl\{W_{\max},\hsc{\mathrm{RR},L}(\gamma)\bigr\}\Bigr],
\end{equation}
where $L:=\max\{\Lambda_{f_\cM},\Lambda^{\mathrm{rem}}_{h'}\}$, and the equation holds since $\hsc{\mathrm{RR},l}(\gamma)$ is nondecreasing in $l$. Since $\Lambda_{f_\cM}$ and $\Lambda^{\mathrm{rem}}_{h'}$ are independent, by~\ref{it:in-R2}, for every $x\in[0,\infty)$,
\[
\Pr[L\leq x]=F_{f_\cM}(x)\,F^{\mathrm{rem}}_{h'}(x)\geq F^{\mathrm{rem}}_h(x)=\Pr\bigl[\Lambda^{\mathrm{rem}}_h\leq x\bigr],
\]
i.e., $L$ is stochastically smaller than or equal to $\Lambda^{\mathrm{rem}}_h$. Hence, the expectation of every bounded nondecreasing function at $L$ is at most its expectation at $\Lambda^{\mathrm{rem}}_h$ (Lemma~\ref{lem:stochastic-order}). For every $w\in[0,1]$, the function $l\mapsto\max\{w,\hsc{\mathrm{RR},l}(\gamma)\}$ is such a function, so
\(
\E_L\bigl[\max\{w,\hsc{\mathrm{RR},L}(\gamma)\}\bigr]\leq\E_{\Lambda^{\mathrm{rem}}_h}\bigl[\max\{w,\hsc{\mathrm{RR},\Lambda^{\mathrm{rem}}_h}(\gamma)\}\bigr].
\)
Since $W_{\max}$ is independent of $L$ and of $\Lambda^{\mathrm{rem}}_h$, applying this inequality with $w$ equal to each value of $W_{\max}$ shows that the right-hand side of~\eqref{eq:in-S2b-step1} is at most the right-hand side of~\eqref{eq:in-S2b-goal}, which proves~\ref{it:in-S2b}.

\subsection{Organization}\label{subsec:intro-organization}
Section~\ref{sec:preliminaries} gives preliminaries on tradeoff functions, hockey-stick divergences, CMs and concurrent composition. Section~\ref{sec:privacy-level} defines privacy levels. Section~\ref{sec:parallel-fixed} proves the tight CPC theorem for fixed mechanisms, and Section~\ref{sec:parallel-adaptive} proves the CPC theorem for adaptively created mechanisms and the statement of~\cite{henzinger2026concurrent}. Appendix~\ref{sec:measure-theory} gives the measure-theoretic background, and Appendix~\ref{sec:measurability-assumptions} states the measurability assumptions. Appendices~\ref{sec:measurable-compositions} and~\ref{sec:measurable-verification} show the measurability of $\extconcomp$ and of the composition verification functions, respectively. Appendices~\ref{app:missing-prelim}, \ref{app:missing-proofs-privacy-level}, \ref{app:fixed-measurability} and~\ref{app:parallel-adaptive} contain the missing proofs of Sections~\ref{sec:preliminaries}, \ref{sec:privacy-level}, \ref{sec:parallel-fixed} and~\ref{sec:parallel-adaptive}, respectively. Finally, Appendix~\ref{app:counterexample} gives a counterexample to the simulation lemma of~\cite{henzinger2026concurrent}.
\section{Preliminaries}\label{sec:preliminaries}
In this paper, we study differential privacy (DP) for scenarios where mechanisms interact with each other through message passing. Since a set of all possible messages does not exist, we assume that all messages are elements of a fixed universal set $\Univ$~\cite{henzinger2026concurrent}, which includes the special messages we later use, such as $\varnothing$, $\varhalt$, $\mhalt$ and $\top$. Unlike prior works, we allow messages to be sampled from non-discrete distributions. Preliminaries on measure theory are provided in Section~\ref{sec:measure-theory}. In the next subsections, we formally define the interaction of a mechanism holding secret data with an adversary, and then we define DP for it. The definition of DP uses the transcript of the messages exchanged in the interaction between the mechanism and the adversary. In order (i) for this transcript to be a well-defined random variable, (ii)  to be able to do simple operations such as conditioning the transcript on a fixed prefix, and (iii) for DP for concurrent composition to be well defined, we need to make some basic standard measure-theoretic assumptions. These are explained in detail in Section~\ref{sec:measurability-assumptions}. 

In Subsection~\ref{subsec:prelim-notation}, we give basic notation from measure theory that we use throughout the paper. In Subsection~\ref{subsec:prelim-fdp}, we define tradeoff functions and overview their properties. In Subsection~\ref{subsec:prelim-hs}, we define the hockey-stick divergence and overview its properties. In Subsection~\ref{subsec:prelim-dp-cm}, we define continual mechanisms and give the general definition of DP for them, introduced by Henzinger et al.~\cite{henzinger2026concurrent}. In Subsection~\ref{subsec:prelim-concurrent}, we overview the framework of Henzinger et al.~\cite{henzinger2026concurrent} for modeling different types of concurrent composition and defining DP for them. In Subsection~\ref{subsec:prelim-grr}, we define generalized randomized response, introduced by Regehr et al.~\cite{regehr2026residues}. Finally, in Subsection~\ref{subsec:prelim-stochastic}, we recall cumulative distribution functions and the stochastic order of random variables with values in $[0,\infty]$.

\subsection{Basic notation}\label{subsec:prelim-notation}
In this subsection, we give a summary of notation from measure theory repeatedly used in the next section. We refer the readers to Section~\ref{sec:measure-theory} for a more thorough preliminaries on measure theory, including definitions such as measurable spaces, measures, measurable functions, standard Borel spaces, kernels and universally measurable functions that are omitted here. 

\paragraph{Random variables and expectations.}
We write $\Law(X)$ for the distribution of a random variable $X$, write $X\sim\mu$ if $\Law(X)=\mu$, and call $X$ and $Y$ \textsl{identically distributed} if $\Law(X)=\Law(Y)$. We write $\Pr$ and $\E$ for probabilities and expectations. Let $\mu$ be a measure on a measurable space $\mathcal X$, let $E\subseteq\mathcal X$ be a measurable set, and let $g:\mathcal X\to[0,\infty]$, or $g:\mathcal X\to\R$ bounded if $\mu$ is a probability measure. We write
\[
\int_{x\in E}g(x)\,\mu(\dd x),\qquad\text{or equivalently}\qquad\int_Eg\,\dd\mu,
\]
for the integral of $g$ over $E$ with respect to $\mu$. If $E=\mathcal X$, we omit $E$ and write $\int g(x)\,\mu(\dd x)$ or $\int g\,\dd\mu$. If $\mu$ is a probability measure, then $\int g\,\dd\mu$ is the expectation of $g(X)$ for $X\sim\mu$, and we also write $\E_{x\sim\mu}[g(x)]$, $\E_X[g(X)]$, or $\E[g(X)]$ for it. 

For the integral to be defined, $g$ must be measurable, or at least universally measurable. Universally measurable functions, defined in Section~\ref{sec:measure-theory}, form a slightly larger class than measurable functions, and, on standard Borel spaces, bounded universally measurable functions can be integrated with respect to every probability measure (Lemma~\ref{lem:universally-measurable}). We need them because some of our functions, e.g., the future loss in Section~\ref{sec:parallel-fixed}, are suprema over the uncountable set of all adversaries, and such suprema need not be measurable. Whenever we take the expectation of such a function later in the paper, we show that it is universally measurable.

\paragraph{Indicators and null sets.}
For a set $E$, the \emph{indicator function} $\mathbf 1_E$ is $1$ on $E$ and $0$ outside $E$. For a condition $C$, we write $\mathbf 1\{C\}$ for the number that is $1$ if $C$ holds and $0$ otherwise. For $y\in\R$, we write $(y)_+:=\max\{y,0\}$. A measurable set $E$ with $\mu(E)=0$ is a \emph{$\mu$-null set}. A property holds for \emph{$\mu$-almost every} $x$ if it fails only on a subset of a $\mu$-null set. For random variables, we say that a property holds \emph{almost surely} if it holds with probability~$1$.

\paragraph{Pushforward and densities.}
The following two definitions describe the distribution of a function of a random variable and the relation of two measures by a density.

\begin{definition}[Pushforward]\label{def:pushforward}
Let $\mu$ be a probability measure on a measurable space $\mathcal X$, and let $g:\mathcal X\to\mathcal Y$ be a measurable function to a measurable space $\mathcal Y$. The \emph{pushforward} of $\mu$ under $g$ is the probability measure $\mu\circ g^{-1}$ on $\mathcal Y$ given by
\[
(\mu\circ g^{-1})(F):=\mu\bigl(g^{-1}(F)\bigr)\qquad\text{for every measurable set }F\subseteq\mathcal Y,
\]
where $g^{-1}(F):=\{x\in\mathcal X:g(x)\in F\}$ is the preimage of $F$.
\end{definition}

In other words, $\mu\circ g^{-1}$ is the distribution of $g(X)$ for $X\sim\mu$. The notation $\mu\circ g^{-1}$ uses preimages only, so it does not require $g$ to be invertible. For example, the distribution of $|X|$ for a real-valued random variable $X\sim\mu$ is $\mu\circ|\cdot|^{-1}$.

\begin{definition}[Density]\label{def:density}
Let $\mu$ and $\nu$ be measures on a measurable space $\mathcal X$ such that $\mu(\mathcal X)<\infty$ and $\nu(\mathcal X)<\infty$, e.g., probability measures. A measurable function $p:\mathcal X\to[0,\infty)$ is a \emph{density} of $\mu$ with respect to $\nu$ if
\[
\mu(E)=\int_{x\in E}p(x)\,\nu(\dd x)\qquad\text{for every measurable set }E\subseteq\mathcal X.
\]
\end{definition}

By the Radon--Nikodym theorem, a density of $\mu$ with respect to $\nu$ exists if every $\nu$-null set is a $\mu$-null set, and any two such densities agree outside a $\nu$-null set~\cite{kallenberg2021foundations}. For example, measures $\mu^0$ and $\mu^1$ have densities with respect to $\frac12(\mu^0+\mu^1)$, since a null set of $\frac12(\mu^0+\mu^1)$ is a null set of both $\mu^0$ and $\mu^1$. 

\paragraph{Kernels and conditional distributions.}
Randomized functions are modeled by kernels:

\begin{definition}[Kernel and joint law]\label{def:prelim-kernel}
Let $\mathcal X$ and $\mathcal Y$ be measurable spaces. A \emph{kernel} $K$ from $\mathcal X$ to $\mathcal Y$ assigns a probability measure $K(x,\cdot)$ on $\mathcal Y$ to every $x\in\mathcal X$ such that $x\mapsto K(x,F)$ is measurable for every measurable set $F\subseteq\mathcal Y$. For a random variable $X$ with values in $\mathcal X$, we write $K(X)$ for a random variable that, conditioned on $X=x$, has the distribution $K(x,\cdot)$. For a probability measure $\mu$ on $\mathcal X$, the \emph{joint law} $\mu\otimes K$ is the distribution of $(X,K(X))$ for $X\sim\mu$ (Definition~\ref{def:joint-law}).
\end{definition}

In other words, $K(x,\cdot)$ is the output distribution of a randomized function on input $x$, and $K(X)$ is the output of running this function on a random input $X$. A measurable function $g:\mathcal X\to\mathcal Y$ is indeed a special case, where the function is deterministic. We can represent $g$ with the kernel that assigns to $x$ the point mass at $g(x)$, so that $K(X)=g(X)$ and $\Law(K(X))=\Law(X)\circ g^{-1}$.

Conversely, the conditional distribution of a random variable $Y$ given a random variable $Z$ is a kernel. We write $(Y\mid Z=z)$ for a random variable whose distribution is the conditional distribution of $Y$ given $Z=z$. If $Z$ is discrete, this is the elementary conditional distribution for every $z$ with $\Pr[Z=z]>0$. In the non-discrete case, $Z=z$ may have probability $0$ for every $z$, and the conditional distribution is defined by a kernel that is called a regular conditional distribution. It exists if $Y$ takes values in a standard Borel space, and it is unique for $\Law(Z)$-almost every $z$ (Theorem~\ref{thm:rcd}). Similarly, for a bounded real-valued random variable $Y$, we write $\E[Y\mid Z]$ for the conditional expectation of $Y$ given $Z$, which is unique up to almost sure equality (Section~\ref{sec:measure-theory}).

\subsection{Tradeoff functions}\label{subsec:prelim-fdp}
Throughout the rest of the preliminaries section, $\mu^0$ and $\mu^1$ are probability measures on a common measurable space $\mathcal X$. A \emph{test} is a measurable function $\psi:\mathcal X\to[0,1]$, which rejects the null hypothesis $\mu^0$ with probability $\psi(x)$ on outcome $x$. Its \emph{type~I error} is $\int\psi(x)\,\mu^0(\dd x)$.

\begin{definition}[Tradeoff function~\cite{dong2022gaussian}]\label{def:tradeoff}
The \emph{tradeoff function} of $\mu^0$ and $\mu^1$ is the function $T(\mu^0,\mu^1):[0,1]\to[0,1]$ given by
\[
T(\mu^0,\mu^1)(\alpha):=\inf\Bigl\{1-\textstyle\int\psi(x)\,\mu^1(\dd x):\psi\text{ is a test with }\int\psi(x)\,\mu^0(\dd x)\leq \alpha\Bigr\}.
\]
A function $f:[0,1]\to[0,1]$ is called a \emph{tradeoff function} if $f=T(\mu^0,\mu^1)$ for some probability measures $\mu^0$ and $\mu^1$. For random variables $X^0\sim\mu^0$ and $X^1\sim\mu^1$, we also write $T(X^0,X^1):=T(\mu^0,\mu^1)$.
\end{definition}

\begin{lemma}[Characterization of tradeoff functions~{\cite{dong2022gaussian}}]\label{lem:tradeoff-characterization}
A function $f:[0,1]\to[0,1]$ is a tradeoff function if and only if $f$ is convex, continuous and nonincreasing, and $f(x)\leq1-x$ for every $x\in[0,1]$. In particular, $f(1)=0$ for every tradeoff function $f$.
\end{lemma}

\begin{definition}[Symmetric tradeoff function~\cite{dong2022gaussian}]\label{def:symmetric}
The \emph{inverse} of a tradeoff function $f$ is $f^{-1}(y):=\inf\{x\in[0,1]:f(x)\leq y\}$, $y\in[0,1]$. A tradeoff function $f$ is \emph{symmetric} if $f=f^{-1}$.
\end{definition}

\begin{lemma}[Inverse of a symmetric tradeoff function~{\cite{dong2022gaussian}}]\label{lem:inverse}
For probability measures $\mu^0$ and $\mu^1$, $T(\mu^1,\mu^0)=T(\mu^0,\mu^1)^{-1}$. Therefore, if $f:=T(\mu^0,\mu^1)$ is a symmetric tradeoff function, then $f=T(\mu^1,\mu^0)$.
\end{lemma}

\subsection{Hockey-stick divergence}\label{subsec:prelim-hs}
The hockey-stick divergence gives a dual description of tradeoff functions, which is convenient for adaptive arguments.

\begin{definition}[Hockey-stick divergence]\label{def:hs}
Let $\gamma\geq0$. The \emph{hockey-stick divergence} of order $\gamma$ is
\[
\HS_\gamma(\mu^0\Vert\mu^1):=\sup_E\bigl(\mu^0(E)-\gamma\mu^1(E)\bigr),
\]
where the supremum is over all measurable sets $E\subseteq\mathcal X$. For random variables $X^0\sim\mu^0$ and $X^1\sim\mu^1$, we also write $\HS_\gamma(X^0\Vert X^1):=\HS_\gamma(\mu^0\Vert\mu^1)$.
\end{definition}

\begin{lemma}[Folklore]\label{lem:hs-forms}
Let $\HS_\gamma(\mu^0\Vert\mu^1)$ be the hockey-stick divergence in Definition~\ref{def:hs}, let $\mu_+:=\frac{\mu^0+\mu^1}{2}$, and let $p^0$ and $p^1$ be densities of $\mu^0$ and $\mu^1$ with respect to $\mu_+$. Then
\[
\HS_\gamma(\mu^0\Vert\mu^1)=\int(p^0-\gamma p^1)_+\,\dd\mu_+=\sup_\psi\Bigl(\int\psi\,\dd\mu^0-\gamma\int\psi\,\dd\mu^1\Bigr),
\]
where the supremum is over all tests $\psi$ and $(y)_+:=\max\{y,0\}$. The supremum in Definition~\ref{def:hs} is attained at $E=\{p^0>\gamma p^1\}$.
\end{lemma}
The following lemma converts a tradeoff function into a function that bounds hockey-stick divergences.

\begin{lemma}[Hockey-stick divergence and tradeoff functions~{\cite{zhu2022optimal}}]\label{lem:hs-tradeoff}
For every $\gamma>0$,
\[
\HS_\gamma(\mu^1\Vert\mu^0)=\sup_{x\in[0,1]}\bigl(1-T(\mu^0,\mu^1)(x)-\gamma x\bigr).
\]
\end{lemma}

\begin{notation}[Hockey-stick curve $\hsc{f}$]\label{not:hs-curve}
For a tradeoff function $f$, we denote by $\hsc{f}:[0,\infty)\to[0,1]$ the function
\[
\hsc{f}(\gamma):=\sup_{x\in[0,1]}\bigl(1-f(x)-\gamma x\bigr),
\]
and call it the \emph{hockey-stick curve} of $f$.
\end{notation}

\begin{observation}[Properties of hockey-stick curves]\label{obs:hs-curve}
Let $f$ and $g$ be tradeoff functions. Then the following hold.
\begin{enumerate}[label=(\roman*)]
    \item\label{it:hsc-hs} For every $\gamma>0$, $\HS_\gamma(\mu^1\Vert\mu^0)=\hsc{T(\mu^0,\mu^1)}(\gamma)$ and $\HS_\gamma(\mu^0\Vert\mu^1)=\hsc{T(\mu^0,\mu^1)^{-1}}(\gamma)$.
    \item\label{it:hsc-convex} The function $\hsc{f}$ is convex and nonincreasing.
    \item\label{it:hsc-mono} If $f\geq g$, then $\hsc{f}\leq\hsc{g}$.
    \item\label{it:hsc-bounds} We have $0\leq\hsc{f}\leq1$.
\end{enumerate}
\end{observation}
\begin{proof}
Part~\ref{it:hsc-hs} is Lemma~\ref{lem:hs-tradeoff}, applied once to $(\mu^0,\mu^1)$ and once to $(\mu^1,\mu^0)$, together with $T(\mu^1,\mu^0)=T(\mu^0,\mu^1)^{-1}$ (Lemma~\ref{lem:inverse}). For~\ref{it:hsc-convex}, for every $x\in[0,1]$, the function $\gamma\mapsto1-f(x)-\gamma x$ is affine and nonincreasing, and a supremum of such functions is convex and nonincreasing. Part~\ref{it:hsc-mono} holds since $1-f(x)-\gamma x\leq1-g(x)-\gamma x$ for every $x$. For~\ref{it:hsc-bounds}, the term for $x=0$ is $1-f(0)\geq0$, and every term is at most $1$, since $f\geq0$ and $\gamma x\geq0$.
\end{proof}

\begin{lemma}[Hockey-stick curves determine tradeoff functions]\label{lem:fdp-hs}
Let $f$ be a tradeoff function. Then, for probability measures $\mu^0$ and $\mu^1$, we have $T(\mu^0,\mu^1)\geq f$ if and only if $\HS_\gamma(\mu^1\Vert\mu^0)\leq\hsc{f}(\gamma)$ for every $\gamma>0$. Moreover,
\begin{align*}
f(x)=\sup_{\gamma>0}\bigl(1-\gamma x-\hsc{f}(\gamma)\bigr)\qquad\text{for every }x\in[0,1].
\end{align*}
\end{lemma}

In other words, a tradeoff function is determined by its hockey-stick curve on $(0,\infty)$. We prove Lemma~\ref{lem:fdp-hs} in Appendix~\ref{app:missing-prelim}.

\begin{lemma}[Swapping the arguments]\label{lem:hs-swap}
For every $\gamma>0$,
\[
\HS_\gamma(\mu^0\Vert\mu^1)=1-\gamma+\gamma\,\HS_{1/\gamma}(\mu^1\Vert\mu^0).
\]
Consequently, for every tradeoff function $f$ and $\gamma>0$, $\hsc{f^{-1}}(\gamma)=1-\gamma+\gamma\,\hsc{f}(1/\gamma)$, and if $f$ is symmetric, then $\hsc{f}(\gamma)=1-\gamma+\gamma\,\hsc{f}(1/\gamma)$.
\end{lemma}

\begin{proof}
For every measurable set $E$, $\mu^0(E)-\gamma\mu^1(E)=1-\gamma+\gamma\bigl(\mu^1(E^c)-\gamma^{-1}\mu^0(E^c)\bigr)$, and taking the supremum over $E$ gives the first claim. Note that taking supremum over all measurable sets $E$ is the same as taking it over $E^c$ since if $E$ is a measurable set, then its complement $E^c$ is also a measurable set.  The second claim follows by applying the first one to a pair $(\mu^0,\mu^1)$ with $T(\mu^0,\mu^1)=f$ and using Observation~\ref{obs:hs-curve}~\ref{it:hsc-hs}.
\end{proof}

For symmetric tradeoff functions, it suffices to consider orders $\gamma\geq1$, in both directions.

\begin{lemma}[Symmetric tradeoff functions~{\cite{dong2022gaussian}}]\label{lem:symmetric-fdp-hs}
Let $f$ be a symmetric tradeoff function. Then $T(\mu^0,\mu^1)\geq f$ if and only if $\HS_\gamma(\mu^b\Vert\mu^{1-b})\leq\hsc{f}(\gamma)$ for every $\gamma\geq1$ and both $b\in\zo$.\footnote{Dong et al.~\cite{dong2022gaussian} state this result for mechanisms and the orders $\gamma=e^\eps$ with $\eps>0$. Applying it to a mechanism with two inputs whose outputs have the distributions $\mu^0$ and $\mu^1$ gives the statement for $\gamma>1$. The case $\gamma=1$ follows by letting $\gamma\downarrow1$, since $\gamma\mapsto\HS_\gamma(\mu^b\Vert\mu^{1-b})$ and $\hsc{f}$ are convex and finite on $(0,\infty)$, and hence continuous.}
\end{lemma}

\begin{lemma}[Post-processing~\cite{dong2022gaussian}]\label{lem:hs-post}
Let $X^0$ and $X^1$ be random variables with values in the same measurable space, and let $K$ be a kernel, e.g., a measurable function. Then $\HS_\gamma(K(X^0)\Vert K(X^1))\leq\HS_\gamma(X^0\Vert X^1)$ for every $\gamma>0$. In particular, if $Y^b=G(X^b)$ and $X^b=G'(Y^b)$ for measurable functions $G$ and $G'$ and both $b\in\zo$, then $\HS_\gamma(Y^0\Vert Y^1)=\HS_\gamma(X^0\Vert X^1)$.\footnote{This lemma follows from the post-processing inequality $T(K(X^1),K(X^0))\geq T(X^1,X^0)$ for tradeoff functions in~\cite{dong2022gaussian} together with Observation~\ref{obs:hs-curve}~\ref{it:hsc-hs} and~\ref{it:hsc-mono}.}
\end{lemma}

The next lemma states that if two pairs of random variables share the distribution of their first components, then the hockey-stick divergence of the pairs is the expectation of the hockey-stick divergences of the conditional distributions of their second components.

\begin{lemma}[Expectation over a common part]\label{lem:hs-conditioning}
Let $(X^0,Y^0)$ and $(X^1,Y^1)$ be random variables with values in $\mathcal X\times\mathcal Y$, where $\mathcal Y$ is standard Borel, such that $X^0$ and $X^1$ are identically distributed as $\mu$. Then, for every $\gamma\geq0$,\footnote{In other words, for $b\in\zo$, let $K^b$ be a regular conditional distribution of $Y^b$ given $X^b$. Then the function $x\mapsto\HS_\gamma(K^0(x,\cdot)\Vert K^1(x,\cdot))$ is measurable, and $\HS_\gamma((X^0,Y^0)\Vert(X^1,Y^1))=\int_{x\in\mathcal X}\HS_\gamma(K^0(x,\cdot)\Vert K^1(x,\cdot))\,\mu(\dd x)$.}
\[
\HS_\gamma\bigl((X^0,Y^0)\Vert(X^1,Y^1)\bigr)=\E_{x\sim\mu}\Bigl[\HS_\gamma\bigl((Y^0\mid X^0=x)\Vert(Y^1\mid X^1=x)\bigr)\Bigr].
\]
\end{lemma}
Polyanskiy and Wu~\cite{polyanskiy2025information} state Lemma~\ref{lem:hs-conditioning} for $f$-divergences. In Appendix~\ref{app:missing-prelim}, we recall their definition and show how Lemma~\ref{lem:hs-conditioning} follows from it.

\subsection{Differential privacy for interactive and continual mechanisms}\label{subsec:prelim-dp-cm}
The original definition of DP~\cite{dwork2006calibrating} addresses randomized functions that map a secret dataset to a value sampled from a distribution. Such functions are referred to as \textit{non-interactive} mechanisms. They are extended to interactive mechanisms, which start from an initial secret state (which is a more general notion than a dataset), receive adaptive queries over time, update its state, and answer them using its current state.

\begin{definition}[Interactive mechanism (IM)~\cite{henzinger2026concurrent}]\label{def:im}
An \emph{interactive mechanism (IM)} is a randomized mapping $\cM:S_\cM\times Q_\cM\to S_\cM\times A_\cM$ with the \emph{state space} $S_\cM$, the \emph{query space} $Q_\cM\subseteq\Univ$ (which includes all possible incoming messages, called \emph{queries}), and the \emph{answer space} $A_\cM\subseteq\Univ$ (which includes all possible outgoing messages, called \emph{answers}). Let $s\in S_\cM$ be the current state of $\cM$. Then, upon receiving a query $q\in Q_\cM$, this mechanism updates its state to a new state $s'\in S_\cM$ and generates an answer $a\in A_\cM$ according to a distribution $\cM(s,q;\cdot)$ on $S_\cM\times A_\cM$, which we write as $(s',a)\gets\cM(s,q)$. The set $S^\init_\cM\subseteq S_\cM$ is the set of possible initial states, and, for $s\in S^\init_\cM$, $\cM(s)$ denotes the IM $\cM$ with initial state $s$.
\end{definition}

A query is any input message that requires a response, not necessarily a question about a dataset. Two IMs $\cM_1$ and $\cM_2$ with $Q_{\cM_1}=A_{\cM_2}$ and $Q_{\cM_2}=A_{\cM_1}$ \emph{interact} by message passing: $\cM_1$ sends the first message, which it computes from its initial state and the empty message $\varnothing$, $\cM_2$ responds, $\cM_1$ responds to this response, and so on, until one of them \emph{halts} the communication by sending the special message $\varhalt$. Whenever we discuss the interaction of two IMs, we implicitly assume that their query and answer sets match. The sequence of exchanged messages is called the \emph{transcript} of the interaction. In DP, we are interested in what one of the two IMs, later the adversary, observes in the interaction. This is captured by its view.

\begin{definition}[View]\label{def:view}
For $i\in\{1,2\}$, let $\cM_i$ be an IM with initial state $s_i$, and suppose that $\cM_1(s_1)$ and $\cM_2(s_2)$ interact. Let $m_1,m_2,\ldots$ be the exchanged messages, where $\cM_1$ sends $m_1,m_3,\ldots$ and $\cM_2$ sends $m_2,m_4,\ldots$. Let $s^0:=s_1$, and, for $k\geq1$, let $s^k$ be the state of $\cM_1$ after it has sent its $k$-th message $m_{2k-1}$. Then the \emph{view} of $\cM_1(s_1)$ in its interaction with $\cM_2(s_2)$ is
\[
\View(\cM_1(s_1),\cM_2(s_2)):=\bigl((s^0,s^1,s^2,\ldots),\,(m_1,m_2,m_3,\ldots)\bigr).
\]
If the communication halts, both sequences are finite.\footnote{Prior works~\cite{vadhan2021concurrent,henzinger2026concurrent} put the internal randomness $r_{\cM_1}$ of $\cM_1$ in the view instead of its state sequence. Both choices lead to the same notion of DP: the states of $\cM_1$ are determined by its randomness and the messages it receives, and, conversely, an adversary can store the randomness it uses in its state. Hence each of the two notions of view is a post-processing of the other.}
\end{definition}

Vadhan and Wang~\cite{vadhan2021concurrent} take the initial state of an IM $\cM$ to represent a secret dataset held by $\cM$, and they consider the view of a so-called adversary, which is also an IM, in its interaction with $\cM$. Given a neighboring relation on $S^\init_\cM$, the IM $\cM$ is $f$-DP if, for every pair $(s^0,s^1)$ of neighboring initial states and every adversary $\cA$, the views $\View^0:=\View(\cA,\cM(s^0))$ and $\View^1:=\View(\cA,\cM(s^1))$ satisfy $T(\View^0,\View^1)\geq f$~\cite{vadhan2021concurrent,vadhan2022concurrent}.

Henzinger et al.~\cite{henzinger2026concurrent} generalize this definition to continual mechanisms (CMs), so that it also covers settings where the secret data is collected over time through an interaction. A CM is an IM with a fixed, non-secret initial state. Neighboring is a relation on streams of messages, which may contain secrets, and the adversary sends pairs of messages such that the sequence of first components and the sequence of second components are neighboring, trying to guess which of the two sequences is used. Two interactive post-processing mechanisms (IPMs), defined below, stand between the adversary and the CM. The first one is a \emph{verifier}, which checks whether the adversary is honest, i.e., whether its pairs form two neighboring sequences. This is checked by a \emph{verification function} $\phi$, which maps a stream of pairs to $\top$ if the sequence of first components and the sequence of second components are neighboring, and to $\bot$ otherwise. The verifier $\V[\phi]$ halts the communication as soon as $\phi$ outputs $\bot$ on the stream of messages of the adversary so far. The second one is an \emph{identifier} $\I(b)$, which holds a secret bit $b$, and, from every pair of the adversary, forwards only the first component if $b=0$ and only the second one if $b=1$ to the CM. A CM $\cM$ is then $f$-DP if, for every adversary $\cA$, the views of $\cA$ in its interactions with $\V[\phi]\circstar\I(b)\circstar\cM$ for $b=0$ and $b=1$, denoted by $\View(\cA,\V[\phi]\circstar\I(0)\circstar\cM)$ and $\View(\cA,\V[\phi]\circstar\I(1)\circstar\cM)$, have a tradeoff function at least $f$. Next, we formally define each of these notions.

\begin{definition}[Continual mechanism (CM)~\cite{henzinger2026concurrent}]\label{def:cm}
A \emph{continual mechanism (CM)} is an IM $\cM$ with a singleton initial state space $S^\init_\cM=\{s_\cM\}$. We write $\cM$ instead of $\cM(s_\cM)$.
\end{definition}

\begin{definition}[Interactive post-processing mechanism (IPM)~\cite{haney2023concurrent}]\label{def:ipm}
An \emph{interactive post-processing mechanism (IPM)} $\cP$ is a randomized state function that stands between two IMs, called the \emph{left} and the \emph{right} mechanism, and communicates with both of them by message passing. Upon receiving a message $m$ from the left or the right mechanism, the IPM $\cP$ with the current state $s$ draws a new state $s'$, a direction $v'\in\{\ttL,\ttR\}$, and a message $m'$, and sends $m'$ to the left mechanism if $v'=\ttL$ and to the right mechanism if $v'=\ttR$.
\end{definition}

For an IM $\cM$ and an IPM $\cP$ whose right messages match the messages of $\cM$, the post-processing of $\cM$ by $\cP$, denoted by $\cP\circstar\cM$, is an IM that runs $\cP$ and $\cM$ internally and acts as follows~\cite{haney2023concurrent}: it forwards every incoming message to $\cP$ as a left message, lets $\cP$ and $\cM$ (as the right mechanism of $\cP$) exchange messages until $\cP$ sends a message to the left, and returns this message.\footnote{We only consider post-processings $\cP\circstar\cM$ such that, in all states of $\cP$ and $\cM$ and on every incoming message, $\cP$ sends a message to the left after finitely many exchanges with $\cM$ with probability $1$, so that $\cP\circstar\cM$ is an IM. Every IPM defined in this paper satisfies this for every IM $\cM$: upon a message from the left, $\V[\phi]$ and $\I(b)$ send at most one message to the right before they send a message to the left.} Similarly, two IPMs $\cP_1$ and $\cP_2$ can be chained into an IPM $\cP_1\circstar\cP_2$, in which $\cP_2$ is the right mechanism of $\cP_1$~\cite{henzinger2026concurrent}. We write $\cP_1\circstar\cP_2\circstar\cM$ for $\cP_1\circstar(\cP_2\circstar\cM)$.

\begin{definition}[Verification function~\cite{henzinger2026concurrent}]\label{def:ver-func}
A \emph{verification function} $\phi$ maps every finite sequence of messages to $\top$ (accept) or $\bot$ (reject). A message sequence $m_1,\ldots,m_t$ is \emph{$\phi$-valid} if $\phi(m_1,\ldots,m_t)=\top$. By convention, we take the empty sequence $(\,)$ to be $\phi$-valid.
\end{definition}

\begin{definition}[Verifier~\cite{henzinger2026concurrent}]\label{def:verifier}
For a verification function $\phi$, the \emph{verifier} $\V[\phi]$ is an IPM whose state is the sequence of messages it has received from its left mechanism, initially empty. Upon receiving a message $m$ from the left mechanism, $\V[\phi]$ appends $m$ to its state. If the resulting sequence is $\phi$-valid, it forwards $m$ to its right mechanism; otherwise, it halts the communication by sending $\varhalt$ to the left mechanism. It forwards every message from its right mechanism unchanged to its left mechanism.
\end{definition}

\begin{definition}[Identifier~\cite{henzinger2026concurrent}]\label{def:identifier}
An \emph{identifier} $\I$ is an IPM with initial state space $\zo$. For $b\in \zo$, upon receiving a message $(m_0,m_1)$ from its left mechanism, $\I(b)$ forwards $m_b$ to its right mechanism. Upon receiving a message from its right mechanism, it forwards this message unchanged to its left mechanism.
\end{definition}

For a CM $\cM$ with query set $Q_\cM$, we assume that every verification function $\phi$ used together with $\cM$ rejects every sequence containing a message that is not in $Q_\cM\times Q_\cM$~\cite{henzinger2026concurrent}. Hence $\V[\phi]\circstar\I(b)\circstar\cM$ is an IM that can interact with arbitrary adversaries.

\begin{definition}[Adversary~\cite{henzinger2026concurrent}]\label{def:adversary}
An \emph{(adaptive) adversary} $\cA$ is a CM, i.e., an IM with a singleton initial state space $\{s_\cA\}$, that sends the first message in every interaction. As for every CM, we drop the initial state of $\cA$ and simply write $\cA$. An adversary is \emph{deterministic} if its new state and its next message are deterministic functions of its current state and the last message it received.
\end{definition}

The view of an adversary $\cA$ interacting with $\V[\phi]\circstar\I(b)\circstar\cM$ is $\View(\cA,\V[\phi]\circstar\I(b)\circstar\cM)$ (Definition~\ref{def:view}), which consists of the sequence of states of $\cA$ and the transcript of the messages exchanged between $\cA$ and $\V[\phi]\circstar\I(b)\circstar\cM$.

\begin{remark}[Views of deterministic adversaries]\label{rem:deterministic-view}
Let $\cA$ be a deterministic adversary. Since its initial state is fixed, its state after each of its messages and its next message are deterministic functions of the messages it has received so far. Hence the sequence of states in the view of $\cA$ can be computed from the transcript of exchanged messages (by a Borel function, see Lemma~\ref{lem:app-deterministic}~\ref{it:ad-next}). Therefore, we take the view of a deterministic adversary to be just the transcript of exchanged messages.
\end{remark}

\begin{remark}[Halting]\label{rem:halting}
Throughout this paper, we assume without loss of generality that, in the interaction between an adversary and $\V[\phi_\cM]\circstar\I(b)\circstar\cM$ for a CM $\cM$ (with $\extconcomp$ as a special case) and a verification function $\phi_\cM$, only $\V[\phi_\cM]\circstar\I(b)\circstar\cM$ halts the communication, and that it sends the response $\varhalt$ when it does. Indeed, an adversary that wants to halt can instead send a message that is not a pair, e.g., $\mhalt$, and that no verification function accepts, and the communication halts immediately after. Thus the transcript of exchanged messages is either infinite or ends with the response $\varhalt$.
\end{remark}

\begin{remark}[Measurability]\label{rem:measurability-convention}
In the rest of this paper, we assume, without saying so explicitly, that all mechanisms, adversaries and verification functions satisfy the measurability assumptions of Section~\ref{sec:measurability-assumptions}. All functions, distributions and kernels that we define are measurable, or at least universally measurable, so that the integrals and conditional expectations that we use are well defined. These measurability properties are shown in Sections~\ref{sec:measurable-compositions},~\ref{sec:measurable-verification},~\ref{app:fixed-measurability} and~\ref{app:parallel-adaptive}.
\end{remark}

\begin{definition}[$f$-DP for CMs~\cite{henzinger2026concurrent}]\label{def:fdp-cm}
Let $\cM$ be a CM, $\phi_\cM$ a verification function for $\cM$, and $f$ a tradeoff function. The CM $\cM$ is \emph{$f$-differentially private} (or \emph{$f$-DP}) w.r.t.\ $\phi_\cM$ against adaptive adversaries if, for every adversary $\cA$,
\[
T\bigl(\View(\cA,\V[\phi_\cM]\circstar\I(0)\circstar\cM),\ \View(\cA,\V[\phi_\cM]\circstar\I(1)\circstar\cM)\bigr)\geq f.
\]
\end{definition}

The notion of $f$-DP~\cite{dong2022gaussian} is more general than the original notion of $(\eps,\delta)$-DP introduced by Dwork et al.~\cite{dwork2006calibrating,dwork2006our}, which is the special case $f=f_{\eps,\delta}$ below.

\begin{definition}[$(\eps,\delta)$-DP for CMs~\cite{dong2022gaussian,henzinger2026concurrent}]\label{def:eps-delta-dp}
Let $\eps\geq0$ and $0\leq\delta\leq1$. A CM $\cM$ is \emph{$(\eps,\delta)$-differentially private (or $(\eps,\delta)$-DP)} w.r.t.\ a verification function $\phi_\cM$ against adaptive adversaries if it is $f_{\eps,\delta}$-DP w.r.t.\ $\phi_\cM$ against adaptive adversaries, where
\[
f_{\eps,\delta}(x):=\max\bigl\{0,\ 1-\delta-e^\eps x,\ e^{-\eps}(1-\delta-x)\bigr\},\qquad x\in[0,1],
\]
is a symmetric tradeoff function.
\end{definition}

\begin{lemma}[Deterministic adversaries suffice~{\cite{vadhan2022concurrent}}]\label{lem:deterministic-suffice}
Let $\cM$ be a CM, $\phi_\cM$ a verification function for $\cM$, and $f$ a tradeoff function. If the condition of Definition~\ref{def:fdp-cm} holds for every deterministic adversary $\cA$, then $\cM$ is $f$-DP w.r.t.\ $\phi_\cM$.
\end{lemma}

Vadhan and Zhang~\cite{vadhan2022concurrent} prove Lemma~\ref{lem:deterministic-suffice} in a discrete setting. We prove it in our setting, where messages and states may have non-discrete distributions, in Appendix~\ref{app:missing-prelim}.

\subsection{Concurrent composition}\label{subsec:prelim-concurrent}
Henzinger et al.~\cite{henzinger2026concurrent} propose a general framework to formalize different kinds of concurrent composition of CMs. Their framework uses a CM $\extconcomp$, which creates CMs on request and forwards queries to them. Specifically, $\extconcomp$ accepts two kinds of messages: creation messages and query-index pairs. A \emph{creation message} is a tuple $c=(\cM,s_\cM,f_\cM,\phi_\cM)$, where $\cM$ is a CM with initial state $s_\cM$, $\phi_\cM$ is a verification function for $\cM$, and $f_\cM$ is a tradeoff function. Such a tuple requests the creation of the CM $\cM(s_\cM)$, or simply $\cM$, and it claims that $\cM$ is $f_\cM$-DP w.r.t.\ $\phi_\cM$ against adaptive adversaries. A \emph{query-index pair} is a message $(q,j)$ with $q\in\Univ$ and $j\in\N$, which requests that $q$ is sent to the $j$-th created mechanism. A created mechanism may itself be an instance of $\extconcomp$.

\begin{definition}[$\extconcomp$~\cite{henzinger2026concurrent}]\label{def:extconcomp}
The CM $\extconcomp$ has the empty list as its initial state. Upon receiving a creation message $c=(\cM,s_\cM,f_\cM,\phi_\cM)$, it appends the pair $(c,s_\cM)$ of the creation message and the initial state of $\cM$ to its state and returns the acknowledgment message $\top$, which indicates that $\cM$ has been created. Upon receiving a query-index pair $(q,j)$ such that at least $j$ mechanisms have been created, $\extconcomp$ forwards $q$ to the $j$-th created mechanism, updates the state of this mechanism in its list, and returns the answer of this mechanism.
\end{definition}
The state space of $\extconcomp$, its transition kernel, and the measurability of its verification functions are discussed in Section~\ref{sec:measurable-verification}.

Checking a neighboring relation is not the only role of verification functions. They can also be used to model certain scenarios, or to force the adversary to behave well in other senses, e.g., not to send a query-index pair $(q,j)$ when fewer than $j$ mechanisms have been created. Henzinger et al.~\cite{henzinger2026concurrent} use this flexibility and model different kinds of concurrent composition by different verification functions $\phi$ for $\extconcomp$, called $\phi$-concurrent composition. While the verification functions $\phi$ differ for different types of composition, they all reject message sequences that are not suitable.

\begin{definition}[Suitable message sequence~\cite{henzinger2026concurrent}]\label{def:suitable}
A message sequence is \emph{suitable} if the following hold.
\begin{enumerate}[label=(\roman*)]
    \item Every message is either a \emph{creation pair} $(c,c)$ for a creation message $c=(\cM,s_\cM,f_\cM,\phi_\cM)$ such that $\cM$ is $f_\cM$-DP w.r.t.\ $\phi_\cM$ against adaptive adversaries, or a \emph{query pair} $((q_0,j),(q_1,j))$ that is preceded by at least $j$ creation pairs.
    \item For every $j$, the sequence of the pairs $(q_0,q_1)$ taken from the query pairs $((q_0,j),(q_1,j))$ is $\phi_{\cM_j}$-valid, where $\cM_j$ is the CM requested by the $j$-th creation pair, and $\phi_{\cM_j}$ is its verification function.
\end{enumerate}
\end{definition}

In words, both values of the secret bit create the same mechanisms, whose privacy claims are correct, every query is addressed to an existing mechanism, and the pairs addressed to each created mechanism respect its verification function.

\begin{definition}[$\phi$-concurrent composition~\cite{henzinger2026concurrent}]\label{def:phi-concurrent}
Let $\phi$ be a verification function for $\extconcomp$ that rejects every message sequence that is not suitable, and let $f$ be a tradeoff function. The \emph{$\phi$-concurrent composition of CMs is $f$-DP} if $\extconcomp$ is $f$-DP w.r.t.\ $\phi$ against adaptive adversaries.
\end{definition}

\subsection{Generalized randomized response}\label{subsec:prelim-grr}
For $l\in[0,\infty]$, the \emph{$l$-randomized response} $\mathrm{RR}_l$ is originally defined as a randomized mapping that takes a bit $b$ as input and outputs $b$ with probability $e^l/(1+e^l)$ and $1-b$ otherwise~\cite{warner1965randomized}, where $e^\infty/(1+e^\infty):=1$. In this paper, we use the output $-1$ instead of $0$.

\begin{notation}[$R^b_l$ and $\rho^b_l$]\label{not:rr}
Throughout this paper, for $l\in[0,\infty]$ and $b\in\zo$, we denote by $R^b_l$ a random variable with values in $\{-1,+1\}$ that is distributed as the output of $l$-randomized response on input $b$. Specifically, we have
\[
\Pr[R^0_l=-1]=\Pr[R^1_l=+1]=\frac{e^l}{1+e^l}\qquad\text{for }l<\infty,
\]
and $R^0_\infty=-1$ and $R^1_\infty=+1$ deterministically. We denote the distribution of $R^b_l$ by $\rho^b_l:=\Law(R^b_l)$.
\end{notation}

\begin{observation}\label{obs:rr-sum}
Let $l\in[0,\infty]$. Then $\rho^0_l(\{r\})+\rho^1_l(\{r\})=1$ for every $r\in\{-1,+1\}$.
\end{observation}

\begin{notation}[$f_{\mathrm{RR},l}$ and $\hsc{\mathrm{RR},l}$]\label{not:rr-tradeoff}
For $l\in[0,\infty]$, we denote the tradeoff function and the hockey-stick curve of $\rho^0_l$ and $\rho^1_l$ by
\[
f_{\mathrm{RR},l}:=T(\rho^0_l,\rho^1_l)\qquad\text{and}\qquad\hsc{\mathrm{RR},l}:=\hsc{f_{\mathrm{RR},l}}.
\]
\end{notation}

\begin{lemma}[Randomized response]\label{lem:rr}
Let $l\in[0,\infty]$. Then $f_{\mathrm{RR},l}$ is symmetric, and $f_{\mathrm{RR},l}$ is the tradeoff function $f_{\eps,\delta}$ of Definition~\ref{def:eps-delta-dp} with $\eps=l$ and $\delta=0$ if $l<\infty$, and $f_{\mathrm{RR},\infty}=0$ otherwise. Moreover, for every $\gamma\geq1$,
\[
\HS_\gamma(\rho^0_l\Vert\rho^1_l)=\HS_\gamma(\rho^1_l\Vert\rho^0_l)=\hsc{\mathrm{RR},l}(\gamma)=
\begin{cases}
\dfrac{(e^l-\gamma)_+}{1+e^l}, & l<\infty,\\
1, & l=\infty,
\end{cases}
\]
and, for every $\gamma\geq1$, the function $l\mapsto\hsc{\mathrm{RR},l}(\gamma)$ is nondecreasing and continuous on $[0,\infty]$.
\end{lemma}

We prove Lemma~\ref{lem:rr} in Appendix~\ref{app:missing-prelim}.

Regehr et al.~\cite{regehr2026residues} generalize $l$-randomized response by letting the randomized mapping sample $l$ from a public distribution over finitely many values, and then output the pair of $l$ and the output of $l$-randomized response. We allow arbitrary distributions.

\begin{definition}[Generalized randomized response]\label{def:grr}
Let $\lambda$ be a probability distribution on $[0,\infty]$, called the \emph{level distribution}. The \emph{$\lambda$-generalized randomized response} is the randomized mapping $\mathrm{GRR}_\lambda:\zo\to[0,\infty]\times\{-1,+1\}$ that takes a bit $b$ as input, samples $l\sim\lambda$ and $r\sim\rho^b_l$, and outputs $(l,r)$.
\end{definition}

\begin{notation}[$\mu^b_{\mathrm{GRR},\lambda}$, $f_{\mathrm{GRR},\lambda}$ and $\hsc{\mathrm{GRR},\lambda}$]\label{not:grr}
Throughout this paper, we denote the distribution of $\mathrm{GRR}_\lambda(b)$ by $\mu^b_{\mathrm{GRR},\lambda}:=\lambda\otimes\rho^b$, where $\rho^b$ is the kernel $l\mapsto\rho^b_l$ and $\otimes$ is the joint law of Definition~\ref{def:joint-law}.\footnote{The probability measure $\mu^b_{\mathrm{GRR},\lambda}$ is well defined because $l\mapsto\rho^b_l$ is a kernel, as $l\mapsto e^l/(1+e^l)$ is continuous on $[0,\infty]$.} For a random variable $\Lambda\sim\lambda$, we write $R^b_\Lambda$ for a random variable that, conditioned on $\Lambda=l$, is distributed as $R^b_l$. We have $(\Lambda,R^b_\Lambda)\sim\mu^b_{\mathrm{GRR},\lambda}$. We denote the tradeoff function and the hockey-stick curve of $\mu^0_{\mathrm{GRR},\lambda}$ and $\mu^1_{\mathrm{GRR},\lambda}$ by
\[
f_{\mathrm{GRR},\lambda}:=T(\mu^0_{\mathrm{GRR},\lambda},\mu^1_{\mathrm{GRR},\lambda})\qquad\text{and}\qquad\hsc{\mathrm{GRR},\lambda}:=\hsc{f_{\mathrm{GRR},\lambda}}.
\]
\end{notation}

The map $(l,r)\mapsto(l,-r)$ maps $\mu^0_{\mathrm{GRR},\lambda}$ to $\mu^1_{\mathrm{GRR},\lambda}$ and vice versa. Therefore, by the definition of generalized randomized response, Lemmas~\ref{lem:inverse}, \ref{lem:hs-conditioning} and~\ref{lem:rr}, and Observation~\ref{obs:hs-curve}, we have:

\begin{lemma}[Generalized randomized response]\label{lem:grr}
Let $\lambda$ be a probability distribution on $[0,\infty]$ and $\Lambda\sim\lambda$. Then $f_{\mathrm{GRR},\lambda}$ is symmetric, and, for every $\gamma\geq1$,
\[
\hsc{\mathrm{GRR},\lambda}(\gamma)=\E_\Lambda\bigl[\hsc{\mathrm{RR},\Lambda}(\gamma)\bigr].
\]
\end{lemma}

\subsection{Stochastic order}\label{subsec:prelim-stochastic}
In this subsection, we define how two real-valued random variables can be compared using their cumulative distribution functions. This will be later used to compare the level random variables of two generalized randomized response mechanisms. The proofs of Lemmas~\ref{lem:cdf} and~\ref{lem:stochastic-order} are provided in Appendix~\ref{app:missing-prelim}.

\begin{definition}[Cumulative distribution function]\label{def:cdf}
The \emph{cumulative distribution function (CDF)} of a probability distribution $\mu$ on $[0,\infty]$ is the function $F_\mu:[0,\infty)\to[0,1]$ given by $F_\mu(x):=\mu([0,x])$. For a random variable $X$ with values in $[0,\infty]$, we write $F_X:=F_{\Law(X)}$, i.e., $F_X(x)=\Pr[X\leq x]$ for $x\in[0,\infty)$.
\end{definition}

\begin{lemma}[CDF characterization]\label{lem:cdf}
Let $F:[0,\infty)\to\R$. Then there is a probability distribution $\mu$ on $[0,\infty]$ with $F=F_\mu$ if and only if $F$ is nondecreasing, right-continuous\footnote{A function $g:[0,\infty)\to\R$ is \emph{right-continuous} if $\lim_{x'\downarrow x}g(x')=g(x)$ for every $x\in[0,\infty)$.} and takes values in $[0,1]$. In this case, $\mu$ is unique, and $\mu(\{\infty\})=1-\lim_{x\to\infty}F(x)$.
\end{lemma}

\begin{definition}[Stochastic order]\label{def:stochastic-order}
Let $X$ and $X'$ be random variables with values in $[0,\infty]$. We say that $X'$ is \emph{stochastically larger than or equal to} $X$ if $\Pr[X'>x]\geq\Pr[X>x]$ for every $x\in[0,\infty)$. Since $\Pr[X>x]=1-F_X(x)$, this holds if and only if $F_{X'}(x)\leq F_X(x)$ for every $x\in[0,\infty)$.
\end{definition}

\begin{lemma}[Expectations under the stochastic order]\label{lem:stochastic-order}
Let $X$ and $X'$ be random variables with values in $[0,\infty]$ such that $X'$ is stochastically larger than or equal to $X$. Then, for every bounded, nondecreasing, Borel function $\psi:[0,\infty]\to\R$, we have $\E_X[\psi(X)]\leq\E_{X'}[\psi(X')]$.
\end{lemma}

\section{Privacy Level}\label{sec:privacy-level}
In this section, we show that every symmetric tradeoff function $f=T(\mu^0,\mu^1)$ is the tradeoff function of a generalized randomized response (Definition~\ref{def:grr}), i.e.,
\[
f=T\bigl((\Lambda,R^0_\Lambda),(\Lambda,R^1_\Lambda)\bigr),\qquad\Lambda\sim\lambda,
\]
where $\lambda$ is a distribution on $[0,\infty]$ and $R_\Lambda^b$ denotes the output of the $\Lambda$-DP randomized response mechanism with input $b$. We take $\lambda$ to be the distribution of the \emph{privacy level}, i.e., of the absolute value of the log-likelihood ratio between $\mu^0$ and $\mu^1$ (Definition~\ref{def:privacy-level} and Theorem~\ref{thm:grr-representation}), and call it the \emph{privacy-level distribution} of $f$. We show that $\lambda$ is unique, i.e., any distribution $\lambda'$ satisfying $f=f_{\mathrm{GRR},\lambda'}$ is identical to $\lambda$ (Theorem~\ref{thm:level-unique}). As a result, we can represent any symmetric tradeoff function equivalently by its privacy-level distribution.

This representation was known in special cases. Kairouz, Oh and Viswanath~\cite{KairouzOV15} show that, for every $(\eps,\delta)$-differentially private mechanism and every pair of neighboring datasets, the two output distributions of the mechanism can be obtained by post-processing $(\eps,\delta)$-randomized response. This randomized response is the generalized randomized response $(\Lambda_{\eps,\delta},R^b_{\Lambda_{\eps,\delta}})$, where $\Lambda_{\eps,\delta}$ is $\infty$ with probability $\delta$ and $\eps$ otherwise. Fernandes, McIver and Sadeghi~\cite{fernandes2025composition} show that every symmetric tradeoff function whose graph consists of finitely many line segments is the tradeoff function of a generalized randomized response with finitely many levels, and Regehr et al.~\cite{regehr2026residues} bound symmetric privacy-loss distributions from above and below by generalized randomized responses with finitely many levels. That the privacy-level distribution depends only on $f$ also follows from a formula of Zhu et al.~\cite{zhu2022optimal} for the distribution of the privacy loss (see Lemma~\ref{lem:nu-determined}). In coding theory, the log-likelihood ratio and its absolute value are standard tools for analyzing binary-input memoryless symmetric channels~\cite{richardson2008modern}.

By Blackwell's comparison theorem~\cite{blackwell1951comparison} (see also~\cite{dong2022gaussian}), our representation implies that every pair of distributions on a standard Borel space whose tradeoff function is at least $f$ can be obtained by post-processing the generalized randomized response with level distribution $\lambda$. This generalizes the result of Kairouz, et al. mentioned above.

\subsection{Formalization}\label{subsec:level-formalization}
Throughout this section, we fix a symmetric tradeoff function $f=T(\mu^0,\mu^1)$, where $\mu^0$ and $\mu^1$ are probability measures on a measurable space $\mathcal X$. Since the pair $(\mu^0,\mu^1)$ is arbitrary, all results of this section hold for every pair of probability measures whose tradeoff function is symmetric, and in some proofs we apply them to such pairs.

\begin{definition}[Extended log-likelihood ratio $\ell$ and distribution $\nu^b$]\label{def:llr}
Let $\mu_+:=\frac12(\mu^0+\mu^1)$, and, for $b\in\zo$, let $p^b$ be a density of $\mu^b$ with respect to $\mu_+$, which exists by Section~\ref{sec:measure-theory}. The \emph{extended log-likelihood ratio} of $(\mu^0,\mu^1)$ is the function $\ell:\mathcal X\to[-\infty,\infty]$ given by
\[
\ell(x):=
\begin{cases}
\log\dfrac{p^1(x)}{p^0(x)}, & p^0(x)>0,\ p^1(x)>0,\\[1.5ex]
+\infty, & p^0(x)=0,\ p^1(x)>0,\\
-\infty, & p^0(x)>0,\ p^1(x)=0,\\
0, & p^0(x)=p^1(x)=0.
\end{cases}
\]
For $b\in\zo$, we denote the distribution of $\ell$ under $\mu^b$ by $\nu^b:=\mu^b\circ\ell^{-1}$, which is a probability measure on $[-\infty,\infty]$.
\end{definition}
The value $\ell(x)$ measures how much more likely the outcome $x$ is under $\mu^1$ than under $\mu^0$. The function $\ell$ is measurable because $p^0$ and $p^1$ are measurable. The densities $p^0$ and $p^1$ are only unique up to $\mu_+$-null sets, and so is $\ell$. The distributions $\nu^0$ and $\nu^1$, however, do not depend on the choice of the densities: if $\ell'$ is computed from other densities, then $\ell$ and $\ell'$ agree outside a set $N$ with $\mu_+(N)=0$, hence with $\mu^0(N)=\mu^1(N)=0$, and therefore $\mu^b(\ell^{-1}(A))=\mu^b(\ell'^{-1}(A))$ for every Borel set $A\subseteq[-\infty,\infty]$ and $b\in\zo$.

For $A\subseteq[-\infty,\infty]$, we write $-A:=\{-t:t\in A\}$, where $-(+\infty):=-\infty$ and $-(-\infty):=+\infty$. We also use the conventions $|{\pm\infty}|:=\infty$, $e^{-\infty}:=0$, $e^{+\infty}:=\infty$, $(+1)\cdot\infty:=+\infty$ and $(-1)\cdot\infty:=-\infty$.

\begin{definition}[Privacy level]\label{def:privacy-level}
Let $X\sim\mu^0$. The \emph{privacy level} of $(\mu^0,\mu^1)$ is the random variable $\Lambda:=|\ell(X)|$ with values in $[0,\infty]$, and its distribution $\lambda:=\mu^0\circ|\ell|^{-1}$ is the \emph{privacy-level distribution} of $(\mu^0,\mu^1)$. We denote the cumulative distribution function of $\lambda$ by
\[
F_\lambda(m):=\lambda([0,m]),\qquad m\in[0,\infty).
\]
\end{definition}

Note that the distribution $\lambda$ on $[0,\infty]$ is determined by its cumulative distribution function on $[0,\infty)$ since $\lambda(\{\infty\})$ can be computed as $1-\lim_{m\to\infty}F_\lambda(m)$. In Lemma~\ref{lem:level}, we show that $\Lambda$ has the same distribution if $X\sim\mu^1$, and in Theorem~\ref{thm:level-unique}, we show that $\lambda$ depends only on the tradeoff function $f$ and not on the pair $(\mu^0,\mu^1)$. From that point on, we use $F_f$ to denote the CDF function $F_\lambda$.

\paragraph{Generalized randomized response.}
We recall that, for $l\in[0,\infty]$ and $b\in\zo$, $R^b_l$ is the output of $l$-randomized response on input $b$, with values in $\{-1,+1\}$, and $\rho^b_l$ is its law, i.e., $\rho^0_l(\{-1\})=\rho^1_l(\{+1\})=e^l/(1+e^l)$ for $l<\infty$, and $\rho^0_\infty(\{-1\})=\rho^1_\infty(\{+1\})=1$. The tradeoff function and the hockey-stick curve of $l$-randomized response are $f_{\mathrm{RR},l}$ and $\hsc{\mathrm{RR},l}$. 
For a probability distribution $\lambda'$ on $[0,\infty]$ and $\Lambda'\sim\lambda'$, the generalized randomized response with level distribution $\lambda'$ is the pair of random variables $(\Lambda',R^0_{\Lambda'})$ and $(\Lambda',R^1_{\Lambda'})$, where $R^b_{\Lambda'}$ has the law $\rho^b_l$ conditioned on $\Lambda'=l$. We denote the joint distribution of $(\Lambda',R^b_{\Lambda'})$ by $\mu^b_{\mathrm{GRR},\lambda'}:=\lambda'\otimes\rho^b$. The tradeoff function and the hockey-stick curve of the generalized randomized response are denoted by $f_{\mathrm{GRR},\lambda'}=T(\mu^0_{\mathrm{GRR},\lambda'},\mu^1_{\mathrm{GRR},\lambda'})$ and $\hsc{\mathrm{GRR},\lambda'}$. 

Throughout this section, we use the above notations on generalized randomized response as well as $p^b$, $\ell$ and $\nu^b$ from Definition~\ref{def:llr} and $\lambda$ and $\Lambda\sim \lambda$ from Definition~\ref{def:privacy-level} without referring to their definitions.

\subsection{The privacy level gives a canonical representation of \texorpdfstring{$f$}{f}}\label{subsec:level-representation}
Recall that we defined $f$ to be a symmetric tradeoff function for two arbitrary probability measures on a measurable space $\mathcal X$.
In this subsection, we show that any such $f$ is the tradeoff function of the generalized randomized response whose level distribution is the privacy-level distribution $\lambda$ of $(\mu^0,\mu^1)$.

\begin{theorem}\label{thm:grr-representation}
We have $f=f_{\mathrm{GRR},\lambda}$, i.e., $T(\mu^0,\mu^1)=T(\mu^0_{\mathrm{GRR},\lambda},\mu^1_{\mathrm{GRR},\lambda})$.
\end{theorem}

To prove Theorem~\ref{thm:grr-representation}, we need the following properties of the extended log-likelihood ratio. Recall that for $b\in\zo$, we denote the distribution of $\ell$ under $\mu^b$ by $\nu^b:=\mu^b\circ\ell^{-1}$, which is a probability measure on $[-\infty,\infty]$.

The first lemma shows that $\nu^0$ and $\nu^1$ have the same tradeoff function as $\mu^0$ and $\mu^1$. This is shown in~\cite[Lemma~4]{pandey2025infinitely}.

\begin{lemma}\label{lem:llr-tradeoff}
We have $T(\mu^0,\mu^1)=T(\nu^0,\nu^1)$.
\end{lemma}

The following lemma is a standard fact about log-likelihood distributions defined on $\R$. Since we use the extended version, potentially taking values $\pm\infty$, we include a proof for it in Appendix~\ref{app:missing-proofs-privacy-level} for completeness.

\begin{lemma}\label{lem:tilt}
For every Borel set $A\subseteq\R$,
\[
\nu^1(A)=\int_{t\in A}e^t\,\nu^0(\dd t).
\]
Moreover, $\nu^0(\{+\infty\})=\nu^1(\{-\infty\})=0$.
\end{lemma}

The next lemma shows that $\nu^0$ depends only on the tradeoff function $f$ and not on the pair $(\mu^0,\mu^1)$ because regardless of the choice of $\mu'^0$ and $\mu'^1$ with $T(\mu'^0,\mu'^1)=f$, we get the same distributions $\nu'^0=\nu^0$. This lemma also follows from~\cite{zhu2022optimal}, which expresses the cumulative distribution function of $\nu^0$ in terms of the derivative of the hockey-stick curve of $f$. For completeness, we give a proof in Appendix~\ref{app:missing-proofs-privacy-level}.

\begin{lemma}\label{lem:nu-determined}
Let $\mu'^0$ and $\mu'^1$ be probability measures on a measurable space $\mathcal X'$ with $T(\mu'^0,\mu'^1)=f$, let $\ell'$ be their extended log-likelihood ratio (Definition~\ref{def:llr}), and let $\nu'^0=\mu'^0\circ\ell'^{-1}$ be the distribution of $\ell'$ under $\mu'^0$. Then $\nu'^0=\nu^0$.
\end{lemma}

Since $f$ is symmetric, $\nu^1$ is the reflection of $\nu^0$, as the following lemma shows. This lemma follows from~\cite{regehr2026residues}, stated for Borel intervals. For completeness, we prove it in Appendix~\ref{app:missing-proofs-privacy-level}.

\begin{lemma}\label{lem:nu-reflection}
For every Borel set $A\subseteq[-\infty,\infty]$, $\nu^0(A)=\nu^1(-A)$.
\end{lemma}

The next lemma shows that the privacy level has the same distribution under $\mu^0$ and $\mu^1$, and it expresses $\lambda$ in terms of $\nu^0$.

\begin{lemma}\label{lem:level}
We have
\[
\mu^0\circ|\ell|^{-1}=\mu^1\circ|\ell|^{-1}=\lambda.
\]
Moreover, $\lambda(\{0\})=\nu^0(\{0\})$, $\lambda(\{\infty\})=\nu^0(\{-\infty\})=\nu^1(\{+\infty\})$, and, for every Borel set $A\subseteq(0,\infty)$,
\[
\lambda(A)=\nu^0(A)+\nu^1(A)=\int_{t\in A}(1+e^t)\,\nu^0(\dd t).
\]
\end{lemma}

\begin{proof}
We will show that $\mu^0\circ|\ell|^{-1}$ and $\mu^1\circ|\ell|^{-1}$ agree on $\{0\}$, on every Borel subset of $(0,\infty)$, and on $\{\infty\}$. Since every Borel subset of $[0,\infty]$ is the disjoint union of such sets, it follows then that the two measures are equal.

\smallskip
\noindent\underline{\emph{The set $\{0\}$.}}
Since $|\ell|^{-1}(\{0\})=\ell^{-1}(\{0\})$, we have $\mu^b\circ|\ell|^{-1}(\{0\})=\nu^b(\{0\})$ for $b\in\zo$. By Lemma~\ref{lem:nu-reflection}, $\nu^0(\{0\})=\nu^1(\{0\})$, and therefore
\[
\lambda(\{0\})=\mu^0\circ|\ell|^{-1}(\{0\})=\mu^1\circ|\ell|^{-1}(\{0\})=\nu^0(\{0\}).
\]

\smallskip
\noindent\underline{\emph{Borel subsets of $(0,\infty)$.}}
Let $A\subseteq(0,\infty)$ be a Borel set. Since $|\ell|^{-1}(A)$ is the disjoint union of $\ell^{-1}(A)$ and $\ell^{-1}(-A)$, we have
\[
\mu^b\circ|\ell|^{-1}(A)=\mu^b\bigl(\ell^{-1}(A)\bigr)+\mu^b\bigl(\ell^{-1}(-A)\bigr)=\nu^b(A)+\nu^b(-A)\qquad\text{for }b\in\zo.
\]
By Lemma~\ref{lem:nu-reflection}, $\nu^0(-A)=\nu^1(A)$ and $\nu^1(-A)=\nu^0(A)$, so both measures assign the value $\nu^0(A)+\nu^1(A)$ to $A$, i.e., $\mu^0\circ|\ell|^{-1}(A)=\mu^1\circ|\ell|^{-1}(A)$. Consequently,
\[
\lambda(A)=\nu^0(A)+\nu^1(A)=\int_{t\in A}\nu^0(\dd t)+\int_{t\in A}e^t\,\nu^0(\dd t)=\int_{t\in A}(1+e^t)\,\nu^0(\dd t),
\]
where the second equality holds by Lemma~\ref{lem:tilt}.

\smallskip
\noindent\underline{\emph{The set $\{\infty\}$.}}
The set $|\ell|^{-1}(\{\infty\})$ is the disjoint union of $\ell^{-1}(\{-\infty\})$ and $\ell^{-1}(\{+\infty\})$. Since $\nu^0(\{+\infty\})=0$ and $\nu^1(\{-\infty\})=0$ by Lemma~\ref{lem:tilt}, we have
\begin{align*}
\mu^0\circ|\ell|^{-1}(\{\infty\})&=\nu^0(\{-\infty\})+\nu^0(\{+\infty\})=\nu^0(\{-\infty\}),\\
\mu^1\circ|\ell|^{-1}(\{\infty\})&=\nu^1(\{-\infty\})+\nu^1(\{+\infty\})=\nu^1(\{+\infty\}).
\end{align*}
By Lemma~\ref{lem:nu-reflection}, $\nu^0(\{-\infty\})=\nu^1(\{+\infty\})$. Therefore,
\[
\lambda(\{\infty\})=\mu^0\circ|\ell|^{-1}(\{\infty\})=\mu^1\circ|\ell|^{-1}(\{\infty\})=\nu^0(\{-\infty\})=\nu^1(\{+\infty\}).
\]
\end{proof}

Finally, we compute the extended log-likelihood ratio of a generalized randomized response.

\begin{lemma}\label{lem:grr-llr}
Let $\lambda'$ be a probability distribution on $[0,\infty]$. For $b\in\zo$, the function $(l,r)\mapsto2\rho^b_l(\{r\})$, where $(l, r)\in [0,\infty]\times \{-1,+1\}$, is a density of $\mu^b_{\mathrm{GRR},\lambda'}$ with respect to $\frac12(\mu^0_{\mathrm{GRR},\lambda'}+\mu^1_{\mathrm{GRR},\lambda'})$, and the extended log-likelihood ratio of $(\mu^0_{\mathrm{GRR},\lambda'},\mu^1_{\mathrm{GRR},\lambda'})$ computed from these densities is the function $\ell_{\mathrm{GRR}}:[0,\infty]\times\{-1,+1\}\to[-\infty,\infty]$ given by
\[
\ell_{\mathrm{GRR}}(l,r)=r\cdot l.
\]
Consequently, $|\ell_{\mathrm{GRR}}(l,r)|=l$, and thus the privacy-level distribution of $(\mu^0_{\mathrm{GRR},\lambda'},\mu^1_{\mathrm{GRR},\lambda'})$ is $\lambda'$.
\end{lemma}

\begin{proof}
We first show that $\frac12(\mu^0_{\mathrm{GRR},\lambda'}+\mu^1_{\mathrm{GRR},\lambda'})$ is equal to a simpler distribution, and then we compute the density of $\mu^b_{\mathrm{GRR},\lambda'}$ with respect to that distribution instead and compare it with $(l,r)\mapsto2\rho^b_l(\{r\})$. We note that to show the equality of $\frac12(\mu^0_{\mathrm{GRR},\lambda'}+\mu^1_{\mathrm{GRR},\lambda'})$ and another measure, it suffices to show that their values are equal on sets $A\times\{r\}$, where $A\subseteq[0,\infty]$ is a Borel set and $r\in\{-1,+1\}$ because every Borel subset of $[0,\infty]\times\{-1,+1\}$ can be represented as the disjoint union of a set $A_{-1}\times\{-1\}$ and a set $A_{+1}\times\{+1\}$ for Borel sets $A_{-1},A_{+1}\subseteq[0,\infty]$. 

Fix Borel $A\subseteq[0,\infty]$ and $r\in\{-1,+1\}$.
By the definition of $\mu^b_{\mathrm{GRR},\lambda'}$, we have
\[
\tfrac12\bigl(\mu^0_{\mathrm{GRR},\lambda'}+\mu^1_{\mathrm{GRR},\lambda'}\bigr)(A\times\{r\})=\frac12\int_{l\in A}\bigl(\rho^0_l(\{r\})+\rho^1_l(\{r\})\bigr)\,\lambda'(\dd l)=\frac12\lambda'(A),
\]
where the last equality holds because $\rho^0_l(\{r\})+\rho^1_l(\{r\})=1$ by the definition of randomized response. Let $\mathrm u$ be the uniform distribution on $\{-1,+1\}$, i.e., $\mathrm u(\{-1\})=\mathrm u(\{+1\})=\frac12$. Then $\frac12\lambda'(A)=\lambda'(A)\,\mathrm u(\{r\})=(\lambda'\otimes\mathrm u)(A\times\{r\})$, and therefore
\[
\tfrac12\bigl(\mu^0_{\mathrm{GRR},\lambda'}+\mu^1_{\mathrm{GRR},\lambda'}\bigr)=\lambda'\otimes\mathrm u.
\]
Under this measure, the level is drawn from $\lambda'$, and the sign is drawn uniformly and independently of the level.

Next, let $b\in\zo$. Since $\mathrm u(\{r\})=\frac12$, the definition of $\mu^b_{\mathrm{GRR},\lambda'}$ gives
\begin{align*}
\mu^b_{\mathrm{GRR},\lambda'}(A\times\{r\})&=\int_{l\in A}\rho^b_l(\{r\})\,\lambda'(\dd l)=\int_{l\in A}2\rho^b_l(\{r\})\,\mathrm u(\{r\})\,\lambda'(\dd l)\\
&=\int_{(l,r')\in A\times\{r\}}2\rho^b_l(\{r'\})\,(\lambda'\otimes\mathrm u)(\dd(l,r')),
\end{align*}
where the last equality holds by Lemma~\ref{lem:joint-integral}. Consequently, $(l,r)\mapsto2\rho^b_l(\{r\})$ is a density of $\mu^b_{\mathrm{GRR},\lambda'}$ with respect to $\frac12(\mu^0_{\mathrm{GRR},\lambda'}+\mu^1_{\mathrm{GRR},\lambda'})$. We note that this function is measurable because $l\mapsto2\rho^b_l(\{r\})$ is measurable for every $r\in\{-1,+1\}$.

\medskip
We now compute the extended log-likelihood ratio $\ell_{\mathrm{GRR}}$ from these densities. For $l<\infty$, 
\begin{align*}
\ell_{\mathrm{GRR}}(l,+1)&=\log\frac{2\rho^1_l(\{+1\})}{2\rho^0_l(\{+1\})}=\log\frac{e^l/(1+e^l)}{1/(1+e^l)}=l,\\
\ell_{\mathrm{GRR}}(l,-1)&=\log\frac{2\rho^1_l(\{-1\})}{2\rho^0_l(\{-1\})}=\log\frac{1/(1+e^l)}{e^l/(1+e^l)}=-l.
\end{align*}
For $l=\infty$, we have $\rho^0_\infty(\{+1\})=0$ and $\rho^1_\infty(\{+1\})=1$, so $\ell_{\mathrm{GRR}}(\infty,+1)=+\infty$, and we have $\rho^0_\infty(\{-1\})=1$ and $\rho^1_\infty(\{-1\})=0$, so $\ell_{\mathrm{GRR}}(\infty,-1)=-\infty$. This proves
$$\ell_{\mathrm{GRR}}(l,r)=r\cdot l.$$

\medskip
Finally, $|\ell_{\mathrm{GRR}}(l,r)|=l$, so the privacy-level distribution $\mu^0_{\mathrm{GRR},\lambda'}\circ|\ell_{\mathrm{GRR}}|^{-1}$  is the distribution of the level under $\mu^0_{\mathrm{GRR},\lambda'}$, which is $\lambda'$ because $\mu^0_{\mathrm{GRR},\lambda'}(A\times\{-1,+1\})=\int_{l\in A}\rho^0_l(\{-1,+1\})\,\lambda'(\dd l)=\lambda'(A)$.
\end{proof}

We can now prove Theorem~\ref{thm:grr-representation}.

\begin{proof}[Proof of Theorem~\ref{thm:grr-representation}]
Let $\ell_{\mathrm{GRR}}(l,r)=r\cdot l$ be the extended log-likelihood ratio of $(\mu^0_{\mathrm{GRR},\lambda},\mu^1_{\mathrm{GRR},\lambda})$ from Lemma~\ref{lem:grr-llr}, and let $\nu^b_{\mathrm{GRR},\lambda}:=\mu^b_{\mathrm{GRR},\lambda}\circ\ell_{\mathrm{GRR}}^{-1}$ for $b\in\zo$ be its distributions.
The tradeoff function $f_{\mathrm{GRR},\lambda}$ is symmetric by Lemma~\ref{lem:grr}. Hence Lemma~\ref{lem:llr-tradeoff} applies to both $(\mu^0,\mu^1)$ and $(\mu^0_{\mathrm{GRR},\lambda},\mu^1_{\mathrm{GRR},\lambda})$ and gives $f=T(\nu^0,\nu^1)$ and $f_{\mathrm{GRR},\lambda}=T(\nu^0_{\mathrm{GRR},\lambda},\nu^1_{\mathrm{GRR},\lambda})$. Therefore, to show $f=f_{\mathrm{GRR},\lambda}$, it suffices to show $\nu^0_{\mathrm{GRR},\lambda}=\nu^0$ and $\nu^1_{\mathrm{GRR},\lambda}=\nu^1$. 

Every Borel subset of $[-\infty,\infty]$ is the disjoint union of a Borel subset of $(0,\infty)$, a set $-A$ for a Borel set $A\subseteq(0,\infty)$, and a subset of $\{-\infty,0,+\infty\}$. Hence, to prove $\nu^0_{\mathrm{GRR},\lambda}=\nu^0$, it suffices to show
\begin{enumerate}
    \item [(i)] $\nu^0_{\mathrm{GRR},\lambda}(A)=\nu^0(A)$ and $\nu^0_{\mathrm{GRR},\lambda}(-A)=\nu^0(-A)$ for every Borel subset $A$ of $(0,\infty)$.
    \item [(ii)] $\nu^0_{\mathrm{GRR},\lambda}(\{x\})=\nu^0(\{x\})$ for every $x\in\{-\infty,0,+\infty\}$.
\end{enumerate}
By Lemma~\ref{lem:nu-reflection}, applied to $(\mu^0,\mu^1)$ and to $(\mu^0_{\mathrm{GRR},\lambda},\mu^1_{\mathrm{GRR},\lambda})$, whose tradeoff functions are symmetric, proving (i) and (ii) also implies that $\nu^1(A)=\nu^0(-A)=\nu^0_{\mathrm{GRR},\lambda}(-A)=\nu^1_{\mathrm{GRR},\lambda}(A)$ and similarly $\nu^1(-A)=\nu^1_{\mathrm{GRR},\lambda}(-A)$ for every Borel $A\subseteq (0, \infty)$ and that $\nu^1_{\mathrm{GRR},\lambda}(\{x\})=\nu^1(\{x\})$ for every $x\in\{-\infty,0,+\infty\}$. Consequently, the measures $\nu^1_{\mathrm{GRR},\lambda}$ and $\nu^1$ are identical as well, which finishes the proof. In the rest of this proof, we will show (i) and (ii) hold.

\medskip
\noindent\textit{(i):}
Fix a Borel subset $A$ of $(0,\infty)$. We reformulate $\nu^0(A)$ and $\nu^0_{\mathrm{GRR},\lambda}(A)$ and then use their reformulation to show $\nu^0_{\mathrm{GRR},\lambda}(A)=\nu^0(A)$ and $\nu^0_{\mathrm{GRR},\lambda}(-A)=\nu^0(-A)$.

First, we reformulate $\nu^0(A)$.
By Lemma~\ref{lem:level}, $\lambda(A)=\int_{l\in A}(1+e^l)\,\nu^0(\dd l)$, i.e., on $(0,\infty)$, the distribution $\lambda$ has the density $l\mapsto1+e^l$ with respect to $\nu^0$. Formally, the restriction of $\lambda$ to the Borel subsets of $(0,\infty)$ has this density with respect to the restriction of $\nu^0$ to the Borel subsets of $(0,\infty)$. Hence, by Lemma~\ref{lem:density-integral}, for every measurable function $g:(0,\infty)\to[0,\infty)$,
\[
\int_{l\in A}g(l)\,(1+e^l)\,\nu^0(\dd l)=\int_{l\in A}g(l)\,\lambda(\dd l).
\]
For $g(l)=1/(1+e^l)$, the factor $1+e^l$ cancels, and for $g(l)=e^l/(1+e^l)$, it leaves $e^l$. Together with Lemma~\ref{lem:tilt}, this gives
\begin{equation}\label{eq:level-integrals}
\begin{aligned}
\int_{l\in A}\frac{1}{1+e^l}\,\lambda(\dd l)&=\int_{l\in A}1\,\nu^0(\dd l) = \nu^0(A),\\
\int_{l\in A}\frac{e^l}{1+e^l}\,\lambda(\dd l)&=\int_{l\in A}e^l\,\nu^0(\dd l)=\nu^1(A).
\end{aligned}
\end{equation}

Now, we reformulate $\nu^0_{\mathrm{GRR},\lambda}(A)$.
Since $\ell_{\mathrm{GRR}}(l,r)=r\cdot l$, the value of $\ell_{\mathrm{GRR}}$ lies in $A$ if and only if $r=+1$ and $l\in A$, and it lies in $-A$ if and only if $r=-1$ and $l\in A$. Since $\rho^0_l(\{+1\})=1/(1+e^l)$ and $\rho^0_l(\{-1\})=e^l/(1+e^l)$ for $l<\infty$, the definition of $\mu^0_{\mathrm{GRR},\lambda}$ and~\eqref{eq:level-integrals} give
\[
\nu^0_{\mathrm{GRR},\lambda}(A)=\mu^0_{\mathrm{GRR},\lambda}(A\times\{+1\})=\int_{l\in A}\frac{1}{1+e^l}\,\lambda(\dd l)=\nu^0(A),
\]
and, using Lemma~\ref{lem:nu-reflection} in the last step,
\[
\nu^0_{\mathrm{GRR},\lambda}(-A)=\mu^0_{\mathrm{GRR},\lambda}(A\times\{-1\})=\int_{l\in A}\frac{e^l}{1+e^l}\,\lambda(\dd l)=\nu^1(A)=\nu^0(-A).
\]

\medskip
\noindent\textit{(ii):}
It remains to show $\nu^0_{\mathrm{GRR},\lambda}=\nu^0$ on the points $0$, $-\infty$ and $+\infty$. The value of $\ell_{\mathrm{GRR}}$ is $0$ exactly on $\{0\}\times\{-1,+1\}$, it is $-\infty$ exactly at $(\infty,-1)$, and it is $+\infty$ exactly at $(\infty,+1)$. Since $\rho^0_\infty(\{-1\})=1$ and $\rho^0_\infty(\{+1\})=0$, Lemmas~\ref{lem:level} and~\ref{lem:tilt} give
\begin{align*}
\nu^0_{\mathrm{GRR},\lambda}(\{0\})&=\mu^0_{\mathrm{GRR},\lambda}(\{0\}\times\{-1,+1\})=\lambda(\{0\})=\nu^0(\{0\}),\\
\nu^0_{\mathrm{GRR},\lambda}(\{-\infty\})&=\mu^0_{\mathrm{GRR},\lambda}(\{(\infty,-1)\})=\lambda(\{\infty\})=\nu^0(\{-\infty\}),\\
\nu^0_{\mathrm{GRR},\lambda}(\{+\infty\})&=\mu^0_{\mathrm{GRR},\lambda}(\{(\infty,+1)\})=0=\nu^0(\{+\infty\}).
\end{align*}
\end{proof}

\subsection{Uniqueness of the privacy level}\label{subsec:level-uniqueness}
In this subsection, we show the uniqueness of the privacy level associated with the tradeoff function $f$: the privacy-level distribution $\lambda$ is the only distribution $\lambda'$ on $[0,\infty]$ with $f_{\mathrm{GRR},\lambda'}=f$, and every pair of probability measures with tradeoff function $f$ has the same privacy-level distribution:

\begin{theorem}[Uniqueness of the privacy-level distribution]\label{thm:level-unique}
Let $\lambda'$ be a probability distribution on $[0,\infty]$. Then $f_{\mathrm{GRR},\lambda'}=f$ if and only if $\lambda'=\lambda$, where $\lambda$ is the privacy level distribution in Definition~\ref{def:privacy-level} for $(\mu^0, \mu^1)$. Consequently, the privacy level of every pair of probability measures whose tradeoff function is $f$, computed the same way as in Definition~\ref{def:privacy-level}, results in the same distribution $\lambda$.
\end{theorem}

To prove this theorem, we define the level function of $f$ (Definition~\ref{def:level-function}) and then we use it to construct $\lambda$ from the hockey-stick curve of $f$ alone (Lemma~\ref{lem:hs-level}).

\begin{definition}[Level function]\label{def:level-function}
Let $f'$ be a symmetric tradeoff function and $\hsc{f'}$ its hockey-stick curve. For $\gamma>0$, we denote by
\[
\partial^+\hsc{f'}(\gamma):=\lim_{\epsilon\downarrow0}\frac{\hsc{f'}(\gamma+\epsilon)-\hsc{f'}(\gamma)}{\epsilon}
\]
the right derivative of the hockey-stick curve $\hsc{f'}$ at $\gamma$, which exists and is finite because $\hsc{f'}$ is convex (Observation~\ref{obs:hs-curve}). The \emph{level function} of $f'$ is the function $\lev_{f'}:[0,\infty)\to\R$ given by
\[
\lev_{f'}(m):=1-\hsc{f'}(e^m)+(1+e^m)\,\partial^+\hsc{f'}(e^m).
\]
\end{definition}

\begin{lemma}\label{lem:hs-level}
For every $\gamma\geq1$,
\[
\HS_\gamma(\mu^0\Vert\mu^1)=\HS_\gamma(\mu^1\Vert\mu^0)=\hsc{f}(\gamma)=\E\bigl[\hsc{\mathrm{RR},\Lambda}(\gamma)\bigr].
\]
Moreover, $F_\lambda=\lev_f$, i.e., for every $m\in[0,\infty)$,
\[
F_\lambda(m)=1-\hsc{f}(e^m)+(1+e^m)\,\partial^+\hsc{f}(e^m).
\]
\end{lemma}

\begin{proof}
Let $\gamma\geq1$. By Lemma~\ref{lem:hs-tradeoff} and Observation~\ref{obs:hs-curve}, and since $f$ is symmetric,
\[
\HS_\gamma(\mu^1\Vert\mu^0)=\hsc{f}(\gamma)\qquad\text{and}\qquad\HS_\gamma(\mu^0\Vert\mu^1)=\hsc{f^{-1}}(\gamma)=\hsc{f}(\gamma).
\]
By Theorem~\ref{thm:grr-representation}, $f=f_{\mathrm{GRR},\lambda}$. Hence, by Lemma~\ref{lem:grr},
\[
\hsc{f}(\gamma)=\hsc{\mathrm{GRR},\lambda}(\gamma)=\E\bigl[\hsc{\mathrm{RR},\Lambda}(\gamma)\bigr].
\]
Moreover, by Lemma~\ref{lem:rr}, $\hsc{\mathrm{RR},l}(\gamma)=(e^l-\gamma)_+/(1+e^l)$ for $l<\infty$ and $\hsc{\mathrm{RR},\infty}(\gamma)=1$. Hence, 
\[
\hsc{f}(\gamma)=\lambda(\{\infty\})+\int_{l\in[0,\infty)}\frac{(e^l-\gamma)_+}{1+e^l}\,\lambda(\dd l).
\]
For every $\epsilon>0$, it follows that
\[
\frac{\hsc{f}(\gamma+\epsilon)-\hsc{f}(\gamma)}{\epsilon}=-\int_{l\in[0,\infty)}\frac{(e^l-\gamma)_+-(e^l-\gamma-\epsilon)_+}{\epsilon\,(1+e^l)}\,\lambda(\dd l).
\]
The integrand takes values in $[0,1]$, and, as $\epsilon\downarrow0$, it converges to $1/(1+e^l)$ if $e^l>\gamma$ and to $0$ otherwise. By dominated convergence,
\[
\partial^+\hsc{f}(\gamma)=-\int_{l\in[0,\infty):\,e^l>\gamma}\frac{1}{1+e^l}\,\lambda(\dd l).
\]
Now let $m\in[0,\infty)$ and $\gamma=e^m\geq1$. Then $\{l\in[0,\infty):e^l>e^m\}=(m,\infty)$, and $(e^l-e^m)_+=0$ for $l\leq m$. Therefore,
\begin{align*}
&1-\hsc{f}(e^m)+(1+e^m)\,\partial^+\hsc{f}(e^m)\\
&\qquad=1-\lambda(\{\infty\})-\int_{l\in(m,\infty)}\frac{(e^l-e^m)+(1+e^m)}{1+e^l}\,\lambda(\dd l)\\
&\qquad=1-\lambda(\{\infty\})-\lambda\bigl((m,\infty)\bigr)=\lambda([0,m])=F_\lambda(m).
\end{align*}
\end{proof}

We can now prove Theorem~\ref{thm:level-unique}.

\begin{proof}[Proof of Theorem~\ref{thm:level-unique}]
If $\lambda'=\lambda$, then $f_{\mathrm{GRR},\lambda'}=f$ by Theorem~\ref{thm:grr-representation}. Conversely, suppose that $f_{\mathrm{GRR},\lambda'}=f$. By Lemma~\ref{lem:grr-llr}, the privacy-level distribution of the pair $(\mu^0_{\mathrm{GRR},\lambda'},\mu^1_{\mathrm{GRR},\lambda'})$ is $\lambda'$. Since the tradeoff function of this pair is the symmetric tradeoff function $f$, Lemma~\ref{lem:hs-level}, applied to this pair and to $(\mu^0,\mu^1)$, gives $F_{\lambda'}=\lev_f=F_\lambda$. Since a distribution on $[0,\infty]$ is determined by its cumulative distribution function on $[0,\infty)$, we conclude $\lambda'=\lambda$.

Now, let $(\mu'^0,\mu'^1)$ be a pair of probability measures with $T(\mu'^0,\mu'^1)=f$, and let $\lambda''$ be its privacy-level distribution. By Theorem~\ref{thm:grr-representation}, applied to $(\mu'^0,\mu'^1)$, we have $f_{\mathrm{GRR},\lambda''}=f$, and therefore $\lambda''=\lambda$ by the above argument.
\end{proof}

Theorem~\ref{thm:level-unique} shows that the symmetric tradeoff function $f$ has a unique privacy-level distribution. We use the following notation in the rest of the paper.

\begin{definition}[Privacy-level distribution of a tradeoff function]\label{def:level-of-f}
The \emph{privacy-level distribution} $\lambda_{f}$ of the symmetric tradeoff function $f$ is the privacy-level distribution of any pair of probability measures on a common measurable space whose tradeoff function is $f$. We write $\Lambda_{f}$ for a random variable with distribution $\lambda_{f}$.
\end{definition}

\begin{remark}[Privacy levels are canonical representations of symmetric tradeoff functions]
Let $f'$ be a symmetric tradeoff function. By Theorem~\ref{thm:level-unique}, $\lambda_{f'}$ is well defined, and it is the unique distribution on $[0,\infty]$ with $f'=f_{\mathrm{GRR},\lambda_{f'}}$. It can be computed from any pair of probability measures with tradeoff function $f'$ as in Definition~\ref{def:privacy-level}, and, by Lemma~\ref{lem:hs-level}, its cumulative distribution function $F_{f'}$ equals the level function $\lev_{f'}$, which depends only on the hockey-stick curve of $f'$. Conversely, $\lambda_{f'}$ determines $f'$: by Lemma~\ref{lem:hs-level},
\[
\hsc{f'}(\gamma)=\E\bigl[\hsc{\mathrm{RR},\Lambda_{f'}}(\gamma)\bigr]\qquad\text{for every }\gamma\geq1,
\]
by Lemma~\ref{lem:hs-swap}, the hockey-stick curve of the symmetric tradeoff function $f'$ on $(0,1)$ is determined by its values on $[1,\infty)$, and, by Lemma~\ref{lem:fdp-hs}, $f'$ is determined by its hockey-stick curve. For example, a direct computation shows that $\hsc{f_{\eps,\delta}}(\gamma)=\delta+(1-\delta)\,\hsc{\mathrm{RR},\eps}(\gamma)$ for every $\gamma\geq1$. This is $\E[\hsc{\mathrm{RR},\Lambda'}(\gamma)]$ for a random variable $\Lambda'$ that equals $\eps$ with probability $1-\delta$ and $\infty$ with probability $\delta$, and hence $\lambda_{f_{\eps,\delta}}$ assigns probability $1-\delta$ to $\eps$ and probability $\delta$ to $\infty$.
\end{remark}

\subsection{Comparing tradeoff functions via privacy levels}\label{subsec:level-comparison}
In this subsection, we use privacy levels to compare tradeoff functions. The next lemma shows that comparing two symmetric tradeoff functions is equivalent to comparing the expected hockey-stick curves of randomized response at their privacy levels.

\begin{lemma}[Comparing tradeoff functions via privacy levels]\label{lem:level-order}
Let $f'$ be a symmetric tradeoff function. Then $f'\leq f$ if and only if
\[
\E\bigl[\hsc{\mathrm{RR},\Lambda_f}(\gamma)\bigr]\leq\E\bigl[\hsc{\mathrm{RR},\Lambda_{f'}}(\gamma)\bigr]\qquad\text{for every }\gamma\geq1.
\]
\end{lemma}

\begin{proof}
Recall that $T(\mu^0,\mu^1)=f$. By Lemma~\ref{lem:hs-level}, applied to $(\mu^0,\mu^1)$ and to a pair of probability measures with tradeoff function $f'$, for every $\gamma\geq1$,
\[
\HS_\gamma(\mu^0\Vert\mu^1)=\HS_\gamma(\mu^1\Vert\mu^0)=\E\bigl[\hsc{\mathrm{RR},\Lambda_f}(\gamma)\bigr]\qquad\text{and}\qquad\hsc{f'}(\gamma)=\E\bigl[\hsc{\mathrm{RR},\Lambda_{f'}}(\gamma)\bigr].
\]
By Lemma~\ref{lem:symmetric-fdp-hs}, $f=T(\mu^0,\mu^1)\geq f'$ if and only if $\HS_\gamma(\mu^0\Vert\mu^1)\leq\hsc{f'}(\gamma)$ and $\HS_\gamma(\mu^1\Vert\mu^0)\leq\hsc{f'}(\gamma)$ for every $\gamma\geq1$. By the above equations, this is the claimed condition.
\end{proof}

For every $\gamma\geq1$, the function $l\mapsto\hsc{\mathrm{RR},l}(\gamma)$ on $[0,\infty]$ is nondecreasing and continuous, and hence Borel, and it takes values in $[0,1]$ (Lemma~\ref{lem:rr}). Hence, by Lemma~\ref{lem:stochastic-order}, if $\Lambda_{f'}$ is stochastically larger than or equal to $\Lambda_f$ (Definition~\ref{def:stochastic-order}), then $\E[\hsc{\mathrm{RR},\Lambda_f}(\gamma)]\leq\E[\hsc{\mathrm{RR},\Lambda_{f'}}(\gamma)]$ for every $\gamma\geq1$. Therefore, Lemma~\ref{lem:level-order} gives the following corollary.

\begin{corollary}[Stochastic order of privacy levels]\label{cor:stochastic-order}
Let $f'$ be a symmetric tradeoff function. If $\Lambda_{f'}$ is stochastically larger than or equal to $\Lambda_f$, i.e., $F_{f'}\leq F_f$ on $[0,\infty)$, then $f'\leq f$.
\end{corollary}

Next, we show that the opposite direction of Corollary~\ref{cor:stochastic-order} does not hold, i.e., $f'\leq f$ does not necessarily imply that $\Lambda_{f'}$ is stochastically larger than or equal to $\Lambda_f$. 

\begin{lemma}[The opposite direction does not hold]\label{lem:stochastic-converse}
Let $\eps>0$ and
\[
\delta:=\frac{e^{2\eps}-e^\eps}{1+e^{2\eps}}\in(0,1).
\]
Then $f_{\eps,\delta}\leq f_{2\eps,0}$, while $\Lambda_{f_{\eps,\delta}}$ is not stochastically larger than or equal to $\Lambda_{f_{2\eps,0}}$.
\end{lemma}

To prove this lemma, we need the privacy level and the hockey-stick curve of $(\eps,\delta)$-DP.

\begin{lemma}[Privacy level of $f_{\eps, \delta}$]\label{lem:level-eps-delta}
Let $\eps\geq0$ and $0\leq\delta\leq1$. Then $\Lambda_{f_{\eps,\delta}}$ equals $\eps$ with probability $1-\delta$ and $\infty$ with probability $\delta$, i.e.,
\begin{equation}\label{eq:level-eps-delta}
F_{f_{\eps,\delta}}(x)=(1-\delta)\,\mathbf 1\{x\geq\eps\}\qquad\text{for every }x\in[0,\infty),
\end{equation}
and, for every $\gamma\geq1$,
\begin{equation}\label{eq:hsc-eps-delta}
\hsc{f_{\eps,\delta}}(\gamma)=(1-\delta)\frac{(e^\eps-\gamma)_+}{1+e^\eps}+\delta.
\end{equation}
\end{lemma}

\begin{proof}
We first compute the hockey-stick curve. Let $\gamma\geq1$. If $\delta=1$, then $f_{\eps,1}=0$ (Definition~\ref{def:eps-delta-dp}), so $\hsc{f_{\eps,1}}(\gamma)=\sup_{x\in[0,1]}(1-\gamma x)=1$ by Notation~\ref{not:hs-curve}, which is~\eqref{eq:hsc-eps-delta}. Now let $\delta<1$. By Definition~\ref{def:eps-delta-dp}, $f_{\eps,\delta}$ is convex and piecewise linear with breakpoints $x^*:=(1-\delta)/(1+e^\eps)$ and $1-\delta$, where $f_{\eps,\delta}(x^*)=(1-\delta)/(1+e^\eps)$ and $f_{\eps,\delta}(1-\delta)=0$. Hence the concave function $x\mapsto1-f_{\eps,\delta}(x)-\gamma x$ in Notation~\ref{not:hs-curve} attains its supremum over $[0,1]$ at $0$, $x^*$ or $1-\delta$, and
\[
\hsc{f_{\eps,\delta}}(\gamma)=\max\Bigl\{\delta,\ 1-(1-\delta)\frac{1+\gamma}{1+e^\eps},\ 1-\gamma(1-\delta)\Bigr\}.
\]
The third term is at most the second one, since $\gamma(1+e^\eps)\geq1+\gamma$, and the second term is at least $\delta$ if and only if $\gamma\leq e^\eps$. Hence $\hsc{f_{\eps,\delta}}(\gamma)=1-(1-\delta)(1+\gamma)/(1+e^\eps)=(1-\delta)(e^\eps-\gamma)/(1+e^\eps)+\delta$ for $1\leq\gamma\leq e^\eps$, and $\hsc{f_{\eps,\delta}}(\gamma)=\delta$ for $\gamma\geq e^\eps$. This proves~\eqref{eq:hsc-eps-delta}.

Let $\lambda$ be the distribution on $[0,\infty]$ that assigns probability $1-\delta$ to $\eps$ and probability $\delta$ to $\infty$. By Lemmas~\ref{lem:grr} and~\ref{lem:rr}, for every $\gamma\geq1$,
\[
\hsc{f_{\mathrm{GRR},\lambda}}(\gamma)=(1-\delta)\,\hsc{\mathrm{RR},\eps}(\gamma)+\delta\,\hsc{\mathrm{RR},\infty}(\gamma)=(1-\delta)\frac{(e^\eps-\gamma)_+}{1+e^\eps}+\delta,
\]
which is~\eqref{eq:hsc-eps-delta}. Since $f_{\mathrm{GRR},\lambda}$ and $f_{\eps,\delta}$ are symmetric (Lemma~\ref{lem:grr} and Definition~\ref{def:eps-delta-dp}) and have the same hockey-stick curve on $[1,\infty)$, Lemma~\ref{lem:symmetric-fdp-hs}, applied once to a pair of probability measures with tradeoff function $f_{\mathrm{GRR},\lambda}$ and once to a pair with tradeoff function $f_{\eps,\delta}$, gives $f_{\mathrm{GRR},\lambda}\geq f_{\eps,\delta}$ and $f_{\eps,\delta}\geq f_{\mathrm{GRR},\lambda}$. Hence $f_{\eps,\delta}=f_{\mathrm{GRR},\lambda}$, and, by Theorem~\ref{thm:level-unique}, $\lambda_{f_{\eps,\delta}}=\lambda$, which is~\eqref{eq:level-eps-delta}.
\end{proof}

\begin{proof}[Proof of Lemma~\ref{lem:stochastic-converse}]
Let $\gamma\geq1$. By Lemmas~\ref{lem:hs-level} and~\ref{lem:level-eps-delta},
\begin{align*}
\E\bigl[\hsc{\mathrm{RR},\Lambda_{f_{2\eps,0}}}(\gamma)\bigr]&=\hsc{f_{2\eps,0}}(\gamma)=\frac{(e^{2\eps}-\gamma)_+}{1+e^{2\eps}},\\
\E\bigl[\hsc{\mathrm{RR},\Lambda_{f_{\eps,\delta}}}(\gamma)\bigr]&=\hsc{f_{\eps,\delta}}(\gamma)=(1-\delta)\frac{(e^\eps-\gamma)_+}{1+e^\eps}+\delta.
\end{align*}
If $\gamma\geq e^\eps$, then
\[
\hsc{f_{2\eps,0}}(\gamma)=\frac{(e^{2\eps}-\gamma)_+}{1+e^{2\eps}}\leq\frac{e^{2\eps}-e^\eps}{1+e^{2\eps}}=\delta=\hsc{f_{\eps,\delta}}(\gamma).
\]
If $1\leq\gamma<e^\eps$, then, since $1-\delta=(1+e^\eps)/(1+e^{2\eps})$,
\[
\hsc{f_{\eps,\delta}}(\gamma)=\frac{e^\eps-\gamma}{1+e^{2\eps}}+\frac{e^{2\eps}-e^\eps}{1+e^{2\eps}}=\frac{e^{2\eps}-\gamma}{1+e^{2\eps}}=\hsc{f_{2\eps,0}}(\gamma).
\]
Hence $\E[\hsc{\mathrm{RR},\Lambda_{f_{\eps,\delta}}}(\gamma)]\geq\E[\hsc{\mathrm{RR},\Lambda_{f_{2\eps,0}}}(\gamma)]$ for every $\gamma\geq1$, and thus, by Lemma~\ref{lem:level-order}, applied with $f_{2\eps,0}$ in place of $f$ and with $f':=f_{\eps,\delta}$, we have $f_{\eps,\delta}\leq f_{2\eps,0}$. However, by~\eqref{eq:level-eps-delta}, $F_{f_{\eps,\delta}}(\eps)=1-\delta>0=F_{f_{2\eps,0}}(\eps)$, so $\Lambda_{f_{\eps,\delta}}$ is not stochastically larger than or equal to $\Lambda_{f_{2\eps,0}}$.
\end{proof}
\section{Concurrent Parallel Composition of Fixed Mechanisms}\label{sec:parallel-fixed}
Let $\cM_1,\ldots,\cM_n$ be $n$ continual mechanisms, where each $\cM_j$ satisfies $f_{\cM_j}$-DP with respect to a verification function $\phi_{\cM_j}$ for a symmetric tradeoff function $f_{\cM_j}$. In the concurrent parallel composition of $\cM_1,\ldots,\cM_n$, an adversary adaptively and concurrently interacts with these mechanisms and, at some point, selects one of them to access the data that differs between the two worlds. The goal of the adversary is then to guess the secret bit $b$ indicating the world. In this section, the mechanisms, and hence their privacy guarantees $f_{\cM_1},\ldots,f_{\cM_n}$, are fixed in advance. In Section~\ref{sec:parallel-adaptive}, we allow the adversary to choose the mechanisms and their privacy guarantees adaptively. 

Using the formalization of~\cite{henzinger2026concurrent}, to analyze the privacy of the concurrent parallel composition of $\cM_1,\ldots,\cM_n$ and show that it is $f$-DP, we must model it by a verification function $\phi$ and then prove that the $\phi$-concurrent composition is $f$-DP, i.e., that $\extconcomp$ is $f$-DP w.r.t.\ $\phi$ against adaptive adversaries (see Section~\ref{subsec:prelim-concurrent}). Recall that $\extconcomp$ accepts two kinds of messages: a creation message $c_\cM=(\cM,s_\cM,f_\cM,\phi_\cM)$, requesting the creation of $\cM$ while claiming that $\cM$ is $f_\cM$-DP w.r.t.\ $\phi_\cM$, or a query-index pair $(q,j)$, requesting that $q$ be sent to the $j$-th created mechanism. In the definition of DP for $\extconcomp$, an adversary is expected to send pairs of such messages. Specifically, as discussed in Section~\ref{subsec:prelim-concurrent}, the verification function $\phi$ must reject every sequence of the adversary's messages that is not suitable, ensuring that every accepted message is either a creation pair $(c,c)$ for a creation message $c$ whose privacy claim is correct, or a query pair $((q_0,j),(q_1,j))$, which assigns the pair $(q_0,q_1)$ to the $j$-th created mechanism. To model parallel composition, $\phi$ should also reject every sequence in which pairs $(q_0,q_1)$ with $q_0\neq q_1$ are assigned to more than one mechanism. Finally, since the mechanisms $\cM_1,\ldots,\cM_n$ are fixed, $\phi$ can require the first $n$ messages to be the pairs of identical creation messages that create these mechanisms and prevent any other mechanism from being created later.

\begin{definition}[$\phi^{c_1,\ldots,c_n}_{\mathrm{par}}$]\label{def:ver-func-parallel-fixed-mechs}
Let $\cM_1,\ldots,\cM_n$ be $n$ continual mechanisms, where each $\cM_j$ with the initial state $s_{\cM_j}$ satisfies $f_{\cM_j}$-DP with respect to a verification function $\phi_{\cM_j}$, and let $c_j:=(\cM_j,s_{\cM_j},f_{\cM_j},\phi_{\cM_j})$ be the creation message of $\cM_j$. For every $t\in\N$, the verification function $\phi^{c_1,\ldots,c_n}_{\mathrm{par}}$ accepts a message sequence $m_1,\ldots,m_t$ if and only if all of the following conditions hold:
\begin{enumerate}[label=(\roman*),left=0pt]
    \item \label{it:phi-fixed-i} The sequence $m_1,\ldots,m_t$ is suitable.
    \item \label{it:phi-fixed-ii} If $m_1,\ldots,m_t$ contains two query pairs $((q_0,j),(q_1,j))$ and $((q'_0,j'),(q'_1,j'))$ with $q_0\neq q_1$ and $q'_0\neq q'_1$, then $j=j'$. In other words, pairs $(q_0,q_1)$ with $q_0\neq q_1$ are assigned to at most one created mechanism.
    \item \label{it:phi-fixed-iii} For every $1\leq j\leq\min\{n,t\}$, $m_j$ is the pair $(c_j,c_j)$ of identical creation messages, and, for every $n<i\leq t$, $m_i$ is not a pair of creation messages, i.e., it is a query pair of the form $((q_0,j),(q_1,j))$ with $1\leq j\leq n$.
\end{enumerate}
\end{definition}

\begin{theorem}\label{thm:parallel-comp-fixed-mechs}
Let $\cM_1,\ldots,\cM_n$ be $n$ continual mechanisms, where each $\cM_j$ with the initial state $s_{\cM_j}$ satisfies $f_{\cM_j}$-DP with respect to a verification function $\phi_{\cM_j}$ for a symmetric tradeoff function $f_{\cM_j}$, and let $c_1,\ldots,c_n$ be their creation messages as in Definition~\ref{def:ver-func-parallel-fixed-mechs}. Then, the $\phi^{c_1,\ldots,c_n}_{\mathrm{par}}$-concurrent composition of CMs is $f_{\mathrm{GRR},\lambda_{\max}}$-DP. In other words, the concurrent parallel composition of $\cM_1,\ldots,\cM_n$---where the pairs assigned to the mechanisms and the special mechanism receiving pairs of non-identical messages are all chosen adaptively---is $f_{\mathrm{GRR},\lambda_{\max}}$-DP, where $\lambda_{\max}$ is the distribution of $\Lambda_{\max}:=\max_{1\leq j\leq n}\Lambda_j$ for independent privacy levels $\Lambda_j:=\Lambda_{f_{\cM_j}}$.
\end{theorem}

In Theorem~\ref{thm:lower-bound}, we show that Theorem~\ref{thm:parallel-comp-fixed-mechs} is tight. There, for every symmetric tradeoff functions $f_1, \dots, f_n$ with corresponding privacy-level distributions $\lambda_1, \dots, \lambda_n$, we define each $\cM_j$ to be a $2$-step $\lambda_j$-generalized randomized response mechanism, defined in Definition~\ref{def:2grr}, and show that an adversary that first learns all privacy levels and then attacks a mechanism with the highest level achieves the tradeoff function $f_{\mathrm{GRR},\lambda_{\max}}$ exactly. Hence, $f_{\mathrm{GRR},\lambda_{\max}}$ is the best guarantee that only depends on $f_1,\ldots,f_n$. 

\paragraph{Organization.}
The proof formalizes the proof sketch of Theorem~\ref{thm:informal-fixed} in Section~\ref{subsec:intro-overview}.
In Section~\ref{subsec:fixed-notation}, we formally define the notations used in the proof sketch. In Section~\ref{subsec:fixed-diagonal}, we define the diagonal part of the view and the truncated histories, and we show that the distribution of the diagonal part does not depend on the secret bit. In Section~\ref{subsec:fixed-future-loss}, we define the future loss and bound the hockey-stick divergence between the views by the expected future loss of the attacked mechanism. In Sections~\ref{subsec:fixed-excess-loss} and~\ref{subsec:fixed-randomized-loss}, we define the excess future loss and the randomized excess future loss and prove their properties. In Section~\ref{subsec:fixed-supermartingale}, we construct the supermartingale, and in Section~\ref{subsec:fixed-proof}, we use it to prove Theorem~\ref{thm:parallel-comp-fixed-mechs}. In Section~\ref{subsec:fixed-lower-bound}, we prove the lower bound. The measure-theoretic details are deferred to Appendix~\ref{app:fixed-measurability}. We state many definitions and lemmas for an arbitrary created mechanism $\cM$, so that we can reuse them in Section~\ref{sec:parallel-adaptive}, where the privacy guarantees of the created mechanisms are chosen adaptively. We note that the proof sketch in Section~\ref{subsec:intro-overview} bounds $\HS_\gamma(V^0\Vert V^1)$ and obtains the other direction by an identical argument, whereas the formal proof of this section bounds $\HS_\gamma(V^b\Vert V^{1-b})$ for a fixed $b\in\zo$. Hence, here, the variables that depend on the direction of the divergence additionally carry the superscript $b$. 

\subsection{Basic notations}\label{subsec:fixed-notation}
In this subsection, we define some basic notations needed to prove Theorem~\ref{thm:parallel-comp-fixed-mechs}.

\begin{notation}[Verification function $\phi$]\label{not:fixed-phi}
Throughout this section, for short, we write $\phi$ instead of $\phi^{c_1,\ldots,c_n}_{\mathrm{par}}$ of Definition~\ref{def:ver-func-parallel-fixed-mechs}. While this verification function ensures that the created mechanisms are exactly $\cM_1,\ldots,\cM_n$, we sometimes more generally use a created mechanism $\cM$, so that later we can reuse the definitions without redefining them.
\end{notation}

\begin{definition}[Diagonal and nondiagonal pairs]\label{def:diagonal-pair}
A pair $(m_0,m_1)$ of messages is \emph{diagonal} if $m_0=m_1$, and \emph{nondiagonal} if $m_0\neq m_1$. A message that is not a pair is neither diagonal nor nondiagonal.
\end{definition}

\begin{definition}[Accepted diagonal history $h$, sequence $\queries(h)$ and history set $\mathcal H_{\cM,\phi_\cM}$]\label{def:accepted-history}
Let $\cM$ be a CM and $\phi_\cM$ be a verification function for it. An \emph{accepted diagonal history}, or a \emph{history} for short, is a finite sequence $h=(m_1,a_1,\ldots,m_t,a_t)$, where $t\in\N\cup\{0\}$, $m_1,\ldots,m_t$ are diagonal pairs such that every prefix of the sequence
\[
\queries(h):=(m_1,\ldots,m_t)
\]
is $\phi_\cM$-valid, $a_1,\ldots,a_t$ are in the answer set $A_\cM$ of $\cM$, and $a_1,\ldots,a_{t-1}\neq\varhalt$. The last condition holds since the communication halts right after the answer $\varhalt$, so only the last answer of a history can be $\varhalt$. This history describes the first $t$ query-answer exchanges of an interaction with $\V[\phi_\cM]\circstar\I(b)\circstar\cM$ in which the adversary sends $m_1,\ldots,m_t$, the verifier accepts them, and $a_i$ is the answer to $m_i$. When the verification function is clear from the context, we simply speak of a history of $\cM$ instead of a history of $\cM$ with verification function $\phi_\cM$. We note that since every $m_i$ is diagonal, the identifier forwards the same message for both values of $b$, and thus histories do not depend on $b$. For a message $m$ and an answer $a$, we write
\[
h\cdot(m,a):=(m_1,a_1,\ldots,m_t,a_t,m,a).
\]
We denote the set of all histories by $\mathcal H_{\cM,\phi_\cM}$.
\end{definition}


\begin{notation}[History set $\mathcal H_\phi$]\label{not:history-set}
For the special case of $\cM=\extconcomp$ with the verification function $\phi$, for short, we write
\[
\mathcal H_\phi:=\mathcal H_{\extconcomp,\phi}.
\]
\end{notation}

\begin{definition}[$\phi_\cM$-admissible message]\label{def:admissible}
Let $\cM$ be a CM and $\phi_\cM$ be a verification function for it. A message $m$ is \emph{$\phi_\cM$-admissible after} a history $h\in\mathcal H_{\cM,\phi_\cM}$ if the sequence $\queries(h)$ followed by $m$ is $\phi_\cM$-valid.
\end{definition}

\begin{definition}[Number of created mechanisms $n(h)$ and created mechanisms $\mechs(h)$]\label{def:created-mechanisms}
Let $h\in\mathcal H_\phi$. We define $n(h)$ to be the number of mechanisms created in $\queries(h)$, and $\mechs(h)$ to be the set of the created mechanisms $\cM$ themselves.\footnote{Without loss of generality, the created mechanisms are distinct, so that $\mechs(h)$ contains every created mechanism: if a mechanism is created several times, each instance encodes a different identifier in its description.}
\end{definition}

\begin{definition}[Local history $\pi_\cM(h)$]\label{def:local-history}
Let $h\in\mathcal H_\phi$. For every $\cM\in\mechs(h)$, the \emph{local history} of $\cM$ in $h$ is denoted by $\pi_\cM(h)$ and is defined as follows: If $\cM$ is the $j$-th created mechanism in $h$, then $\pi_\cM(h)$ is obtained from $h$ by keeping only the query pairs $((q,j),(q,j))$ addressed to $\cM$, each with its answer, and replacing each such pair by the pair $(q,q)$ without the index $j$.
\end{definition}

\begin{remark}[Assigning pairs to created mechanisms]\label{rem:assigning}
Suppose an adversary $\cA$ interacts with $\V[\phi]\circstar\I\circstar\extconcomp$ and generates the history $h\in\mathcal H_\phi$. Let $\cM\in\mechs(h)$ be the $j$-th mechanism created in $\queries(h)$. We say that $\cA$ \emph{assigns} the pair $(q_0,q_1)$ to $\cM$ when it sends the message $((q_0,j),(q_1,j))$ to $\V[\phi]\circstar\I\circstar\extconcomp$. The local history $\pi_\cM(h)$ is the history of $\cM$ in $h$ as if $\cA$ had sent the pairs assigned to $\cM$ directly to $\V[\phi_\cM]\circstar\I\circstar\cM$. By the suitability condition enforced by $\phi$, the pairs assigned to $\cM$ form a $\phi_\cM$-valid sequence, and hence $\pi_\cM(h)\in\mathcal H_{\cM,\phi_\cM}$.
\end{remark}

\begin{corollary}[Local histories after a query-answer exchange]\label{cor:local-history-transitions}
Let $h\in\mathcal H_\phi$ be a history that does not end with the answer $\varhalt$, let $m$ be a diagonal pair that is $\phi$-admissible after $h$, and let $a$ be an answer. By definition, the following hold.
\begin{enumerate}[label=(\roman*)]
    \item \label{it:lht-creation} If $m=(c,c)$ is a creation pair, then $\mechs(h\cdot(m,a))$ consists of the mechanisms in $\mechs(h)$ and the mechanism created by $c$, whose local history in $h\cdot(m,a)$ is $(\,)$. Moreover, $\pi_\cM(h\cdot(m,a))=\pi_\cM(h)$ for every $\cM\in\mechs(h)$.
    \item \label{it:lht-query} If $m=((q,j),(q,j))$ assigns $(q,q)$ to the $j$-th created mechanism $\cM\in\mechs(h)$, then $\mechs(h\cdot(m,a))=\mechs(h)$ and $\pi_\cM(h\cdot(m,a))=\pi_\cM(h)\cdot((q,q),a)$, while $\pi_{\cM'}(h\cdot(m,a))=\pi_{\cM'}(h)$ for every other $\cM'\in\mechs(h)$.
\end{enumerate}
\end{corollary}

\begin{definition}[Answer distribution $\Ans(h,(q,q);\cM,\phi_\cM)$]\label{def:answer-distribution}
Let $\cM$ be a CM, $\phi_\cM$ a verification function for $\cM$, and $h\in\mathcal H_{\cM,\phi_\cM}$ a history for $\cM$ that does not end with the answer $\varhalt$. Let $(q,q)$ be a diagonal pair that is $\phi_\cM$-admissible after $h$. The \emph{answer distribution} $\Ans(h,(q,q);\cM,\phi_\cM)$ is the distribution of the answer of $\V[\phi_\cM]\circstar\I(b)\circstar\cM$ to $(q,q)$ conditioned on the history $h$.
\end{definition}

We define the answer distribution formally in Definition~\ref{def:answer-kernel} in Appendix~\ref{subsubsec:app-answers}, and we show in Lemma~\ref{lem:answer-kernel} that, for every adversary, it is the conditional distribution of the answer described above.

\begin{observation}[Answers of $\extconcomp$]\label{obs:extconcomp-answers}
Let $h\in\mathcal H_\phi$ be a history that does not end with the answer $\varhalt$, and let $m$ be a diagonal pair that is $\phi$-admissible after $h$. By the suitability condition, either $m$ is a pair $(c,c)$ of creation messages, or it assigns a pair $(q,q)$ to a mechanism $\cM\in\mechs(h)$, i.e., $m=((q,j),(q,j))$, where $\cM$ is the $j$-th created mechanism. In the former case, the answer is the acknowledgment message $\top$ with probability $1$, i.e., $\Ans(h,(c,c);\extconcomp,\phi)=\delta_\top$. In the latter case, since the answer distribution of $\cM$ conditioned on its local history $\pi_\cM(h)$ is independent of the rest of $h$, we have
\[
\Ans\bigl(h,((q,j),(q,j));\extconcomp,\phi\bigr)=\Ans\bigl(\pi_\cM(h),(q,q);\cM,\phi_\cM\bigr).
\]
\end{observation}

We prove Observation~\ref{obs:extconcomp-answers} in Appendix~\ref{subsubsec:app-ecc-answers}.

\subsection{Diagonal part of the view}\label{subsec:fixed-diagonal}
In this subsection, we formalize the diagonal part of the view and show that its distribution is independent of the secret bit.

\begin{notation}[Fixed adversary $\cA$ and its view $V^b$]\label{not:fixed-adversary}
Until the end of Section~\ref{subsec:fixed-supermartingale}, we fix a deterministic adversary $\cA$ interacting with $\V[\phi]\circstar\I\circstar\extconcomp$, and we denote the view of this adversary by $V^b$ when $\I$ holds $b\in\zo$, i.e., $V^b:=\View(\cA,\V[\phi]\circstar\I(b)\circstar\extconcomp)$. Since $\cA$ is deterministic, $V^b$ is just the transcript of the messages sent by $\cA$, each followed by its answer (Remark~\ref{rem:deterministic-view}), and, by Remark~\ref{rem:halting}, it is either infinite or ends with the answer $\varhalt$. The variables defined next rely on $\cA$, but since $\cA$ is fixed, we do not put it in their notation. Whenever we later introduce an adversary $\cB$, it is an adversary that interacts with an arbitrary mechanism $\cM$, e.g., a mechanism created by $\cA$ in its interaction with $\V[\phi]\circstar\I\circstar\extconcomp$.
\end{notation}

\begin{definition}[Next message $\nextQ(h)$]\label{def:next-message}
Let $y$ be a finite sequence of messages, each followed by its answer, e.g., a history $h\in\mathcal H_\phi$. The \emph{next message} $\nextQ(y)$ is the message that $\cA$ sends after it has sent the messages in $y$ and received the answers in $y$. Since $\cA$ is deterministic, $\nextQ(y)$ is a deterministic value.
\end{definition}

\begin{definition}[Number of accepted diagonal pairs $\tau^b$ and truncated history $H^b_t$]\label{def:truncated-history}
For $b\in\zo$, the random variable $\tau^b\in\N\cup\{0,\infty\}$ is the largest $t$ such that the first $t$ messages of $\cA$ in $V^b$ are diagonal pairs accepted by the verifier. For $t\in\N\cup\{0\}$, the \emph{truncated history} $H^b_t$ is the sequence of the first $\min\{t,\tau^b\}$ messages of $\cA$ in $V^b$, each followed by its answer. In particular, $H^b_0=(\,)$.\footnote{For example, suppose that $\cA$ sends the messages $m_1,\ldots,m_8$, where $(m_1,\ldots,m_8)$ is $\phi$-valid, $m_1,\ldots,m_5$ are diagonal pairs and $m_6$ is a nondiagonal pair, and that it receives the answers $a_1,\ldots,a_8$. Then $\tau^b=5$ and $H_8^b=(m_1,a_1,\ldots,m_5,a_5)$.}
\end{definition}

Thus $H^b_t\in\mathcal H_\phi$ for every $t$, and $H^b_t=H^b_{\tau^b}$ if $\tau^b\leq t$. The following observation describes how the truncated histories evolve.

\begin{observation}[Transitions of truncated histories]\label{obs:transitions}
Let $b\in\zo$ and $t\in\N\cup\{0\}$, and suppose that $H^b_t=h$ for a history $h\in\mathcal H_\phi$. Then one of the following cases happens.
\begin{itemize}
    \item \textbf{Creation transition.} If $h$ does not end with the answer $\varhalt$ and $\nextQ(h)=(c,c)$ is a creation pair that is $\phi$-admissible after $h$, then $H^b_{t+1}=h\cdot((c,c),\top)$, where $\top$ is the acknowledgment response.
    \item \textbf{Query transition.} If $h$ does not end with the answer $\varhalt$ and $\nextQ(h)=((q,j),(q,j))$ is a diagonal pair that is $\phi$-admissible after $h$ and assigns $(q,q)$ to the $j$-th created mechanism $\cM\in\mechs(h)$, then $H^b_{t+1}=h\cdot(((q,j),(q,j)),a)$, where, conditioned on $H^b_0,\ldots,H^b_t$, the answer $a$ has the distribution $\Ans(h,\nextQ(h);\extconcomp,\phi)=\Ans(\pi_\cM(h),(q,q);\cM,\phi_\cM)$ (Observation~\ref{obs:extconcomp-answers}).
    \item \textbf{Stop transition.} Otherwise, i.e., if $h$ ends with the answer $\varhalt$ or $\nextQ(h)$ is not a diagonal pair that is $\phi$-admissible after $h$, we have $\tau^b\leq t$ and $H^b_{t+1}=h$.
\end{itemize}
We note that if $\tau^b>t$, then, since $\nextQ(h)$ is a diagonal pair that is $\phi$-admissible after $h$ and $\phi$ enforces suitability, one of the first two cases happens.
\end{observation}

The three cases define, for every $h\in\mathcal H_\phi$, a distribution $\Trans(h,\cdot)$ on $\mathcal H_\phi$, which does not depend on $b$ or $t$: the point mass at $h\cdot((c,c),\top)$ in a creation transition, the distribution of $h\cdot(((q,j),(q,j)),a)$ with $a\sim\Ans(\pi_\cM(h),(q,q);\cM,\phi_\cM)$ in a query transition, and the point mass at $h$ in a stop transition. Observation~\ref{obs:transitions} says that $\Trans(H^b_t,\cdot)$ is the conditional distribution of $H^b_{t+1}$ given $H^b_0,\ldots,H^b_t$, i.e., for every measurable set $E\subseteq\mathcal H_\phi$, we have $\Pr[H^b_{t+1}\in E\mid H^b_0,\ldots,H^b_t]=\Trans(H^b_t,E)$ almost surely. In Appendix~\ref{subsec:app-truncation}, we show that $\Trans$ is a kernel and prove Observation~\ref{obs:transitions}. We use this kernel to compute conditional expectations in Subsection~\ref{subsec:fixed-supermartingale}.

\begin{definition}[Diagonal part $D^b$ and remaining part $P^b$ of the view]\label{def:diagonal-part}
For $b\in\zo$, the \emph{diagonal part} of the view is
\[
D^b:=
\begin{cases}
H^b_{\tau^b}, & \text{if }\tau^b<\infty,\\
V^b, & \text{otherwise}.
\end{cases}
\]
If $\tau^b<\infty$, the \emph{remaining part} $P^b$ of the view is the part of $V^b$ after $D^b$. Otherwise, $P^b:=(\,)$.
\end{definition}

Thus $D^b$ consists of the query-answer exchanges of the view before the first message that is not a diagonal pair accepted by the verifier, and if the diagonal phase never ends, $D^b$ is the whole view, which then consists of infinitely many accepted diagonal pairs and their answers. In both cases, $V^b$ is the concatenation of $D^b$ and $P^b$.

\begin{lemma}[The diagonal part does not depend on the secret bit]\label{lem:diagonal-part-identical}
The random variables $D^0$ and $D^1$ are identically distributed.
\end{lemma}

To prove this lemma, we first show the following lemma.

\begin{lemma}[Truncation at the first message that is not a diagonal pair]\label{lem:diagonal-truncation}
For $b\in\zo$, let $T^b$ be the view $V^b$ truncated immediately after the first message of $\cA$ that is not a diagonal pair, or $V^b$ itself if there is no such message. Then $T^0$ and $T^1$ are identically distributed.
\end{lemma}

\begin{proof}
Before $\cA$ sends its first message that is not a diagonal pair, each of its messages is a pair $(m,m)$, of which the identifier forwards $m$ for both values of $b$. Whether the verifier accepts a message only depends on the messages of $\cA$ so far, and not on $b$. Hence, up to and including the first message of $\cA$ that is not a diagonal pair, the interaction of $\cA$ with $\V[\phi]\circstar\I(b)\circstar\extconcomp$, i.e., the messages of $\cA$, the decisions of the verifier, and the messages forwarded to $\extconcomp$ together with its answers, evolves with the same transition probabilities for both values of $b$. Thus $T^b$ has the same distribution for both values of $b$. Formally, the interaction is a Markov chain whose transition kernel, stopped at this message, does not depend on $b$, and the claim follows from the uniqueness of the distribution of a Markov chain with a given transition kernel. We give the formal proof in Appendix~\ref{subsec:app-truncation}.
\end{proof}

\begin{proof}[Proof of Lemma~\ref{lem:diagonal-part-identical}]
Let $T^b$ be as in Lemma~\ref{lem:diagonal-truncation}. Recall that if the verifier rejects a message from $\cA$, it answers with $\varhalt$ and the communication halts. By the definition of $T^b$, exactly one of the following cases happens.
\begin{enumerate}[label=(\alph*)]
    \item All messages of $\cA$ are diagonal pairs, and $T^b=V^b$. If all of them are accepted by the verifier, then $D^b=T^b$. Otherwise, the rejected message is the last message of $\cA$ in $T^b$, it is followed by the answer $\varhalt$, and $D^b$ equals $T^b$ with this last message and its answer removed.
    \item $\cA$ sends a message that is not a diagonal pair, and $T^b$ ends with the first such message, without its answer. All earlier messages of $\cA$ are diagonal pairs that are accepted by the verifier, since otherwise the communication would have halted before. Hence $D^b$ equals $T^b$ with its last message removed.
\end{enumerate}
Which case happens, and whether the last message of $\cA$ in $T^b$ is accepted, can be determined from $T^b$, because the verifier accepts a message if and only if the sequence of messages of $\cA$ up to this message is $\phi$-valid. Therefore, $D^b=\Psi(T^b)$ for a function $\Psi$ that does not depend on $b$, which is measurable by Lemma~\ref{lem:app-tau-measurable}. Since $T^0$ and $T^1$ are identically distributed by Lemma~\ref{lem:diagonal-truncation}, so are $D^0$ and $D^1$.
\end{proof}

\begin{notation}[Distribution $\mathcal D$ of the diagonal part]\label{not:diagonal-distribution}
We denote the common distribution of $D^0$ and $D^1$ by $\mathcal D$.\footnote{Recall that $\mathcal H_\phi$ only contains finite histories. If the diagonal phase never ends, then $D^b$ is an infinite sequence of accepted diagonal pairs, each followed by its answer. Hence, $\mathcal D$ is a distribution on the union of $\mathcal H_\phi$ and the set of such infinite sequences, and $h\sim\mathcal D$ may be infinite.}
\end{notation}

\subsection{Future loss}\label{subsec:fixed-future-loss}
In this subsection, we define the future loss and show that the hockey-stick divergence between the views $V^b$ and $V^{1-b}$ is at most the expected future loss of the attacked mechanism.

\begin{notation}[Fixed secret bit $b$ and order $\gamma$]\label{not:fixed-b-gamma}
From now on, we fix $b\in\zo$ and an order $\gamma\geq1$.
\end{notation}

\begin{definition}[Conditional view $V^b(h;\cB,\cM,\phi_\cM)$]\label{def:cond-view}
Let $\cM$ be a CM, $\phi_\cM$ a verification function for $\cM$, and $h\in\mathcal H_{\cM,\phi_\cM}$ a history for $\cM$. The \emph{conditional view} $V^b(h;\cB,\cM,\phi_\cM)$ is the view of an adversary $\cB$ interacting with a mechanism acting as $\V[\phi_\cM]\circstar\I(b)\circstar\cM$ after having the history $h$. If $h$ ends with the answer $\varhalt$, the communication has already halted, and the conditional view is defined to be the empty sequence $(\,)$. 
\end{definition}

We define conditional views formally in Definition~\ref{def:conditional-view} in Appendix~\ref{subsec:app-cond-D}. By definition, at the empty history $h=(\,)$, $V^b((\,);\cB,\cM,\phi_\cM)$ is distributed as $\View(\cB,\V[\phi_\cM]\circstar\I(b)\circstar\cM)$ (Lemma~\ref{lem:conditional-mechanism}~\ref{it:cm-equivalence}).
We write $(V^b\mid D^b=h)$ for a random variable with the conditional distribution of $V^b$ given $D^b=h$, and similarly $(P^b\mid D^b=h)$. Such conditional distributions are only determined for $\mathcal D$-almost every $h$; in Appendix~\ref{subsec:app-cond-D}, we fix a regular conditional distribution of $V^b$ given $D^b$ and prove that the following observation holds for every $h$.

\begin{observation}[Remaining part of the view]\label{obs:remaining-view}
Let $h\in\mathcal H_\phi$, and let $\cA\langle h\rangle$ be the deterministic adversary that behaves as $\cA$ after it has sent the messages in $\queries(h)$ and received the answers in $h$. (In particular, its first message is $\nextQ(h)$.) Conditioned on $D^b=h$, the adversary continues as $\cA\langle h\rangle$, and $\V[\phi]\circstar\I(b)\circstar\extconcomp$ acts as if its history were $h$. Hence $(P^b\mid D^b=h)$ is distributed as $V^b(h;\cA\langle h\rangle,\extconcomp,\phi)$, and $(V^b\mid D^b=h)$ is the concatenation of $h$ and $(P^b\mid D^b=h)$. If $D^b$ is infinite, then $V^b=D^b$, and $(V^b\mid D^b=h)=h$ for every infinite $h$.
\end{observation}

\begin{definition}[Future loss $\FL^b_\gamma(h;\cM,\phi_\cM)$]\label{def:future-loss}
Let $\cM$ be a CM, $\phi_\cM$ a verification function for $\cM$, and $h\in\mathcal H_{\cM,\phi_\cM}$ a history for $\cM$. The \emph{future loss} of order $\gamma$ of $\cM$ and $\phi_\cM$ at $h$ is
\[
\FL^b_\gamma(h;\cM,\phi_\cM):=\sup_\cB\HS_\gamma\bigl(V^b(h;\cB,\cM,\phi_\cM)\Vert V^{1-b}(h;\cB,\cM,\phi_\cM)\bigr),
\]
where the supremum is over all adversaries $\cB$. When $\phi_\cM$ is clear from the context, we just say the future loss of $\cM$.
\end{definition}

Let $h\in\mathcal H_\phi$. If $\cA$ attacks a created mechanism right after $h$, i.e., if its next message is a query pair that is $\phi$-admissible after $h$ and assigns a nondiagonal pair to this mechanism, then, by the definition of $\phi$, every later accepted nondiagonal pair is assigned to the same mechanism, and all other mechanisms are only assigned diagonal pairs. Therefore the remaining interaction can be simulated by an adversary that only interacts with the attacked mechanism:

\begin{lemma}[Simulation by an adversary of the attacked mechanism]\label{lem:simulation-adversary}
Let $h\in\mathcal H_\phi$ be such that $h$ does not end with the answer $\varhalt$ and $m_h:=\nextQ(h)$ is a nondiagonal pair that is $\phi$-admissible after $h$. By suitability, $m_h=((q_0,j^*),(q_1,j^*))$ for some $1\leq j^*\leq n(h)$ and some $q_0\neq q_1$. Denote the $j^*$-th created mechanism by $\cM^*$. Then there exists an adversary $\cB_h$ such that
\begin{align*}
&\HS_\gamma\bigl((V^b\mid D^b=h)\Vert(V^{1-b}\mid D^{1-b}=h)\bigr)\\
&\qquad\leq\HS_\gamma\bigl(V^b(\pi_{\cM^*}(h);\cB_h,\cM^*,\phi_{\cM^*})\Vert V^{1-b}(\pi_{\cM^*}(h);\cB_h,\cM^*,\phi_{\cM^*})\bigr).
\end{align*}
\end{lemma}

\begin{proof}
The simulator stores the transcript $y$ of $\cA$, initially $h$. Write $w(y)$ for its sequence of messages. For an instance $j\ne j^*$, its local history is read from $y$ by keeping the exchanges addressed to $j$ and deleting the index (Definition~\ref{def:local-history}). These exchanges are diagonal because the first nondiagonal pair is assigned to $j^*$.

We define the state of $\cB_h$ to consist of (i) a transcript $y$ of messages of $\cA$, each followed by its answer, initialized with $h$, and (ii) a list consisting of a local history $h_\cM$ for each created mechanism $\cM$ other than $\cM^*$, initialized with $h_\cM:=\pi_\cM(h)$ for $\cM\in\mechs(h)\setminus\{\cM^*\}$. 

Given a state $s$, consider the following procedure, which updates $s$ step by step. In each step, let $m:=\nextQ(y)$.
\begin{enumerate}[label=(P\arabic*)]
    \item \label{it:proc-reject} If $m$ is not $\phi$-admissible after $y$, append $(m,\varhalt)$ to $y$ and stop.
    \item \label{it:proc-create} If $m=(c,c)$ is a creation pair, add the mechanism $\cM$ created by $c$ to the list with $h_\cM:=(\,)$, append $(m,\top)$ to $y$, and continue with the next step (i.e., repeat the loop).
    \item \label{it:proc-other} If $m=((q,j),(q,j))$ assigns $(q,q)$ to the $j$-th created mechanism $\cM$ in $y$ and $\cM\neq\cM^*$, draw an answer $a$ from $\Ans(h_\cM,(q,q);\cM,\phi_\cM)$, append $((q,q),a)$ to $h_\cM$ and $(m,a)$ to $y$, and continue with the next step if $a\neq\varhalt$ and stop otherwise.
    \item \label{it:proc-attacked} If $m=((q'_0,j^*),(q'_1,j^*))$ assigns a pair to $\cM^*$, stop.
\end{enumerate}
In the first run of the procedure above, $y=h$ and $m=m_h$ falls into~\ref{it:proc-attacked}. In every later run, $y$ contains $m_h$, so, by suitability and Condition~\ref{it:phi-fixed-ii} of Definition~\ref{def:ver-func-parallel-fixed-mechs}, every message $m$ that is $\phi$-admissible after the messages in $y$ falls into one of the cases~\ref{it:proc-create}--\ref{it:proc-attacked}. By induction, $h_\cM=\pi_\cM(y)$ for every $\cM$ in the list, where Definition~\ref{def:local-history} extends verbatim to transcripts $y$ in which all pairs assigned to $\cM$ are diagonal. The procedure either stops after finitely many steps or runs forever. In the latter case, every step appends one exchange to $y$, so the transcripts $y$ converge to an infinite transcript $y_\infty$.

The local histories in the list are only needed to describe the answers in~\ref{it:proc-other}, and they are determined by $y$, since $h_\cM=\pi_\cM(y)$. Hence we may drop the list from the state and record instead how the procedure ended. Formally, after each of its messages, the state of $\cB_h$ is one of the following: a \emph{waiting} state $(y,0)$, which means that the procedure stopped in~\ref{it:proc-attacked} with the transcript $y$, so that $\cB_h$ waits for the answer to its message; a \emph{halted} state $(y,1)$, which means that the procedure stopped with the answer $\varhalt$ in~\ref{it:proc-reject} or~\ref{it:proc-other} with the transcript $y$; or an infinite transcript $y_\infty$, which means that the procedure ran forever. In Lemma~\ref{lem:app-simulation}, we show that there is a kernel $K$ such that, for every transcript $y$, the state drawn from $K((y,0),\cdot)$ is distributed as the outcome of the procedure started with the transcript $y$, i.e., as one of these three kinds of states. Thus, formally, $\cB_h$ does not run the procedure~\ref{it:proc-reject}--\ref{it:proc-attacked} step by step; instead, it takes one sample from $K$ in each of its steps.

The adversary $\cB_h$ interacts with a mechanism acting as $\V[\phi_{\cM^*}]\circstar\I(b)\circstar\cM^*$ after $\pi_{\cM^*}(h)$. Its first message is $m_h$: since $\nextQ(h)=m_h$, the procedure started with $h$ immediately stops in~\ref{it:proc-attacked}, so $K((h,0),\cdot)$ is the point mass at the waiting state $(h,0)$. Afterwards, on every answer $a$ to its last message, $\cB_h$ does the following, where $(y,0)$ is its current waiting state.
\begin{enumerate}[label=(B\arabic*)]
    \item It appends $(\nextQ(y),a)$ to $y$, i.e., it lets $y':=y\cdot(\nextQ(y),a)$. 
    \item If $a=\varhalt$, the communication halts. Otherwise, it draws its new state from $K((y',0),\cdot)$.
    \item If the new state is a waiting state $(y'',0)$, then $\nextQ(y'')=((q'_0,j^*),(q'_1,j^*))$ for some $q'_0,q'_1$, and $\cB_h$ sends $(q'_0,q'_1)$. Otherwise, i.e., if the new state is halted or an infinite transcript, it sends $\mhalt$.
\end{enumerate}
The first message of $\cB_h$ is $(q_0,q_1)$, where $m_h=((q_0,j^*),(q_1,j^*))$. Let $Y^b_h$ be the part after $h$ of the final transcript of the simulated interaction: if the view of $\cB_h$ is finite and its last state is a waiting state $(y,0)$, this is $y\cdot(\nextQ(y),a)$ for the last answer $a$; if its last state is a halted state $(y,1)$ or an infinite transcript $y$, this is $y$; and if $\cB_h$ sends infinitely many messages, this is the infinite transcript that has the transcripts of all states of $\cB_h$ as prefixes.

By construction, the transcript $y$ is generated as the transcript of $\cA\langle h\rangle$ in its interaction with $\V[\phi]\circstar\I(b)\circstar\extconcomp$ after $h$, and thus $Y^b_h$ is distributed as $V^b(h;\cA\langle h\rangle,\extconcomp,\phi)$, i.e., as $(P^b\mid D^b=h)$ by Observation~\ref{obs:remaining-view}. This argument uses the uniqueness of the distribution of a Markov chain with given transition kernels, and we make it formal in Lemma~\ref{lem:app-simulation}.

Finally, since the view of $\cB_h$ contains its states and $y$ is a component of its state, $Y^b_h$ is the image of $V^b(\pi_{\cM^*}(h);\cB_h,\cM^*,\phi_{\cM^*})$ under a measurable function that does not depend on $b$ (Lemma~\ref{lem:app-simulation}). By Observation~\ref{obs:remaining-view}, $(V^b\mid D^b=h)$ is the concatenation of the fixed sequence $h$ and $(P^b\mid D^b=h)$, which does not change the hockey-stick divergence by Lemma~\ref{lem:hs-post}. Hence, by Lemma~\ref{lem:hs-post} again,
\begin{align*}
&\HS_\gamma\bigl((V^b\mid D^b=h)\Vert(V^{1-b}\mid D^{1-b}=h)\bigr)\\
&=\HS_\gamma\bigl(Y^b_h\Vert Y^{1-b}_h\bigr)\\
&\leq\HS_\gamma\bigl(V^b(\pi_{\cM^*}(h);\cB_h,\cM^*,\phi_{\cM^*})\Vert V^{1-b}(\pi_{\cM^*}(h);\cB_h,\cM^*,\phi_{\cM^*})\bigr).
\end{align*}
\end{proof}

\begin{corollary}[Reduction to the future loss]\label{cor:reduction-future-loss}
We have
\begin{enumerate}[label=(\roman*)]
    \item \label{it:red-average} $\HS_\gamma(V^b\Vert V^{1-b})=\E_{h\sim\mathcal D}\bigl[\HS_\gamma\bigl((V^b\mid D^b=h)\Vert(V^{1-b}\mid D^{1-b}=h)\bigr)\bigr]$.
    \item \label{it:red-bound} For $\mathcal D$-almost every $h$, the following holds. If $h$ is infinite, or $h$ ends with the answer $\varhalt$, or $\nextQ(h)$ is not $\phi$-admissible after $h$, then $\HS_\gamma((V^b\mid D^b=h)\Vert(V^{1-b}\mid D^{1-b}=h))=0$. Otherwise, $\cA$ attacks a mechanism $\cM^*\in\mechs(h)$ right after $h$, and
    \[
    \HS_\gamma\bigl((V^b\mid D^b=h)\Vert(V^{1-b}\mid D^{1-b}=h)\bigr)\leq\FL^b_\gamma\bigl(\pi_{\cM^*}(h);\cM^*,\phi_{\cM^*}\bigr).
    \]
\end{enumerate}
\end{corollary}

\begin{proof}
For~\ref{it:red-average}, $D^b$ is the image of $V^b$ under a measurable function that does not depend on $b$ (Lemma~\ref{lem:app-tau-measurable}), so $V^b$ and $(D^b,V^b)$ are images of each other under measurable functions that do not depend on $b$. By Lemma~\ref{lem:hs-post}, $\HS_\gamma(V^b\Vert V^{1-b})=\HS_\gamma((D^b,V^b)\Vert(D^{1-b},V^{1-b}))$. Since, by Lemma~\ref{lem:diagonal-part-identical}, $D^b$ and $D^{1-b}$ both have the distribution $\mathcal D$, Lemma~\ref{lem:hs-conditioning} with the common part $D^b$ gives~\ref{it:red-average}.

For~\ref{it:red-bound}, by Observation~\ref{obs:remaining-view}, $(V^b\mid D^b=h)=h$ if $h$ is infinite or ends with $\varhalt$. Otherwise, if $\nextQ(h)$ is not $\phi$-admissible after $h$, $(V^b\mid D^b=h)=h\cdot (\nextQ(h), \varhalt)$. In all three cases, $(V^b\mid D^b=h)$ does not depend on $b$, and the divergence is $0$. By the definition of $D^b$, if $D^b=h$ for a finite $h$ that does not end with the answer $\varhalt$, then $\nextQ(h)$ is not a diagonal pair that is $\phi$-admissible after $h$. Hence, for $\mathcal D$-almost every $h$, in the remaining case, the message $\nextQ(h)$ is $\phi$-admissible after $h$ but not a diagonal pair. Since messages that are not pairs violate suitability, $\nextQ(h)$ is a nondiagonal pair, and, by suitability, it assigns a nondiagonal pair to a mechanism $\cM^*\in\mechs(h)$. By Lemma~\ref{lem:simulation-adversary} and Definition~\ref{def:future-loss}, the divergence is at most $\FL^b_\gamma(\pi_{\cM^*}(h);\cM^*,\phi_{\cM^*})$.
\end{proof}

\subsection{Excess future loss}\label{subsec:fixed-excess-loss}
In this subsection, we define the excess future loss and show its properties.

\begin{definition}[Attack flag $\mathrm{Att}^b(h;\cB,\cM,\phi_\cM)$]\label{def:attack-flag}
Let $\cM$ be a CM, $\phi_\cM$ a verification function for $\cM$, and $h\in\mathcal H_{\cM,\phi_\cM}$ a history for $\cM$. For an adversary $\cB$, the \emph{attack flag} $\mathrm{Att}^b(h;\cB,\cM,\phi_\cM)$ is the random variable that equals $1$ if $\cB$ sends at least one nondiagonal pair in its conditional view $V^b(h;\cB,\cM,\phi_\cM)$, and $0$ otherwise; $\mathrm{Att}^{1-b}(h;\cB,\cM,\phi_\cM)$ is defined in the same way. If the attack flag equals $1$, we say that $\cB$ \emph{attacks} $\cM$.
\end{definition}

In Lemma~\ref{lem:app-attack}, we show that the set of views that contain a nondiagonal pair is measurable, so the attack flag is indeed a random variable.

\begin{lemma}[Truncated conditional views]\label{lem:cond-view-truncation}
Let $\cM$ be a CM, $\phi_\cM$ a verification function for $\cM$, $h\in\mathcal H_{\cM,\phi_\cM}$ a history for $\cM$, and $\cB$ an adversary. For $b'\in\zo$, let $T^{b'}(h;\cB,\cM,\phi_\cM)$ be the conditional view $V^{b'}(h;\cB,\cM,\phi_\cM)$ truncated immediately after the first message of $\cB$ that is not a diagonal pair, or the whole conditional view if there is no such message. Then $T^0(h;\cB,\cM,\phi_\cM)$ and $T^1(h;\cB,\cM,\phi_\cM)$ are identically distributed.
\end{lemma}

\begin{proof}
The proof is identical to that of Lemma~\ref{lem:diagonal-truncation}, with $\cA$, $\V[\phi]\circstar\I(b')\circstar\extconcomp$ and the empty history replaced by $\cB$, $\V[\phi_\cM]\circstar\I(b')\circstar\cM$ and the history $h$, respectively. We give the formal proof in Appendix~\ref{subsec:app-cond-D}. 
\end{proof}

\begin{lemma}[The attack probability does not depend on the secret bit]\label{lem:attack-prob}
Let $\cM$ be a CM, $\phi_\cM$ a verification function for $\cM$, $h\in\mathcal H_{\cM,\phi_\cM}$ a history for $\cM$, and $\cB$ an adversary. Then
\[
\Pr\bigl[\mathrm{Att}^b(h;\cB,\cM,\phi_\cM)=1\bigr]=\Pr\bigl[\mathrm{Att}^{1-b}(h;\cB,\cM,\phi_\cM)=1\bigr].
\]
\end{lemma}

\begin{proof}
Let $N$ be the set of views that contain a nondiagonal pair sent by the adversary, which is measurable by Lemma~\ref{lem:app-attack}. Let $b'\in\zo$. Since a message that is not a pair is rejected and the communication halts right after it, all messages of $\cB$ before its first nondiagonal pair, if any, are diagonal pairs. Hence $\cB$ sends a nondiagonal pair in $V^{b'}(h;\cB,\cM,\phi_\cM)$ if and only if $T^{b'}(h;\cB,\cM,\phi_\cM)$ ends with a nondiagonal pair, i.e.,
\[
\mathrm{Att}^{b'}(h;\cB,\cM,\phi_\cM)=\mathbf 1\bigl\{T^{b'}(h;\cB,\cM,\phi_\cM)\in N\bigr\}.
\]
Since $T^0(h;\cB,\cM,\phi_\cM)$ and $T^1(h;\cB,\cM,\phi_\cM)$ are identically distributed by Lemma~\ref{lem:cond-view-truncation}, so are $\mathrm{Att}^0(h;\cB,\cM,\phi_\cM)$ and $\mathrm{Att}^1(h;\cB,\cM,\phi_\cM)$.
\end{proof}

\begin{lemma}[Conditioning on an attack]\label{lem:attack-conditioning}
Let $\cM$ be a CM, $\phi_\cM$ a verification function for $\cM$, $h\in\mathcal H_{\cM,\phi_\cM}$ a history for $\cM$, and $\cB$ an adversary. For $b'\in\zo$, we write $V^{b'}_{\cB,\cM}(h):=V^{b'}(h;\cB,\cM,\phi_\cM)$ and $\mathrm{Att}^{b'}_{\cB,\cM}(h):=\mathrm{Att}^{b'}(h;\cB,\cM,\phi_\cM)$ for short. If $\Pr[\mathrm{Att}^b_{\cB,\cM}(h)=1]>0$, then
\begin{align*}
&\HS_\gamma\bigl(V^b_{\cB,\cM}(h)\Vert V^{1-b}_{\cB,\cM}(h)\bigr)\\
&\qquad=\Pr\bigl[\mathrm{Att}^b_{\cB,\cM}(h)=1\bigr]\cdot\HS_\gamma\Bigl(\bigl(V^b_{\cB,\cM}(h)\bigm|\mathrm{Att}^b_{\cB,\cM}(h)=1\bigr)\Big\Vert\bigl(V^{1-b}_{\cB,\cM}(h)\bigm|\mathrm{Att}^{1-b}_{\cB,\cM}(h)=1\bigr)\Bigr).
\end{align*}
If $\Pr[\mathrm{Att}^b_{\cB,\cM}(h)=1]=0$, then $\HS_\gamma(V^b_{\cB,\cM}(h)\Vert V^{1-b}_{\cB,\cM}(h))=0$.
\end{lemma}

\begin{proof}
Let $N$ be the set of views that contain a nondiagonal pair sent by the adversary, which is measurable by Lemma~\ref{lem:app-attack}. For $b'\in\zo$, we have $\mathrm{Att}^{b'}_{\cB,\cM}(h)=\mathbf 1\{V^{b'}_{\cB,\cM}(h)\in N\}$, so the attack flag is a measurable function of the conditional view, and this function does not depend on $b'$. Hence, by Lemma~\ref{lem:hs-post},
\begin{align*}
&\HS_\gamma\bigl(V^b_{\cB,\cM}(h)\Vert V^{1-b}_{\cB,\cM}(h)\bigr)\\
&\qquad=\HS_\gamma\Bigl(\bigl(\mathrm{Att}^b_{\cB,\cM}(h),V^b_{\cB,\cM}(h)\bigr)\Big\Vert\bigl(\mathrm{Att}^{1-b}_{\cB,\cM}(h),V^{1-b}_{\cB,\cM}(h)\bigr)\Bigr).
\end{align*}
By Lemma~\ref{lem:attack-prob}, the attack flags $\mathrm{Att}^b_{\cB,\cM}(h)$ and $\mathrm{Att}^{1-b}_{\cB,\cM}(h)$ are identically distributed; they equal $1$ with probability $\Pr[\mathrm{Att}^b_{\cB,\cM}(h)=1]$ and $0$ with probability $1-\Pr[\mathrm{Att}^b_{\cB,\cM}(h)=1]$. Hence Lemma~\ref{lem:hs-conditioning}, applied with the attack flags as the common part, gives\footnote{The attack flag takes only the values $0$ and $1$. For a value of positive probability, every regular conditional distribution of the conditional view given the attack flag is the elementary conditional distribution given the corresponding event. A value of probability $0$ does not contribute to the expectation in Lemma~\ref{lem:hs-conditioning}, and we omit the corresponding term.}
\begin{align*}
&\HS_\gamma\bigl(V^b_{\cB,\cM}(h)\Vert V^{1-b}_{\cB,\cM}(h)\bigr)\\
&\qquad=\Pr\bigl[\mathrm{Att}^b_{\cB,\cM}(h)=1\bigr]\cdot\HS_\gamma\Bigl(\bigl(V^b_{\cB,\cM}(h)\bigm|\mathrm{Att}^b_{\cB,\cM}(h)=1\bigr)\Big\Vert\bigl(V^{1-b}_{\cB,\cM}(h)\bigm|\mathrm{Att}^{1-b}_{\cB,\cM}(h)=1\bigr)\Bigr)\\
&\qquad\quad+\Bigl(1-\Pr\bigl[\mathrm{Att}^b_{\cB,\cM}(h)=1\bigr]\Bigr)\cdot\HS_\gamma\Bigl(\bigl(V^b_{\cB,\cM}(h)\bigm|\mathrm{Att}^b_{\cB,\cM}(h)=0\bigr)\Big\Vert\bigl(V^{1-b}_{\cB,\cM}(h)\bigm|\mathrm{Att}^{1-b}_{\cB,\cM}(h)=0\bigr)\Bigr),
\end{align*}
where the first term is omitted if $\Pr[\mathrm{Att}^b_{\cB,\cM}(h)=1]=0$, and the second term is omitted if $\Pr[\mathrm{Att}^b_{\cB,\cM}(h)=1]=1$. In the remainder of the proof, we show that the second term is $0$ if $\Pr[\mathrm{Att}^b_{\cB,\cM}(h)=1]<1$. This proves both claims of the lemma.

Let $\Pr[\mathrm{Att}^b_{\cB,\cM}(h)=1]<1$. By the definition of the hockey-stick divergence, the hockey-stick divergence in the second term equals
\[
\sup_E\Bigl(\Pr\bigl[V^b_{\cB,\cM}(h)\in E\bigm|\mathrm{Att}^b_{\cB,\cM}(h)=0\bigr]-\gamma\Pr\bigl[V^{1-b}_{\cB,\cM}(h)\in E\bigm|\mathrm{Att}^{1-b}_{\cB,\cM}(h)=0\bigr]\Bigr),
\]
where the supremum is over all measurable sets $E$ of views. Fix $E$. Since $\{\mathrm{Att}^{b'}_{\cB,\cM}(h)=0\}=\{V^{b'}_{\cB,\cM}(h)\notin N\}$ is an event of probability $1-\Pr[\mathrm{Att}^{b'}_{\cB,\cM}(h)=1]>0$, we have, for $b'\in\zo$,
\begin{equation}\label{eq:no-attack-conditional}
\Pr\bigl[V^{b'}_{\cB,\cM}(h)\in E\bigm|\mathrm{Att}^{b'}_{\cB,\cM}(h)=0\bigr]=\frac{\Pr\bigl[V^{b'}_{\cB,\cM}(h)\in E\setminus N\bigr]}{1-\Pr\bigl[\mathrm{Att}^{b'}_{\cB,\cM}(h)=1\bigr]}.
\end{equation}

Recall the truncated conditional view $T^{b'}(h;\cB,\cM,\phi_\cM)$ of Lemma~\ref{lem:cond-view-truncation}. By definition, exactly one of the following cases happens: (a)~$\cB$ only sends diagonal pairs, and $T^{b'}(h;\cB,\cM,\phi_\cM)$ is the whole conditional view; (b)~$\cB$ sends at least one non-diagonal pair and~$T^{b'}(h;\cB,\cM,\phi_\cM)$ ends with the first one; (c)~$\cB$ does not send any non-diagonal pair, but~$T^{b'}(h;\cB,\cM,\phi_\cM)$ ends with a message of $\cB$ that is not a (diagonal) pair. In case~(c), this message is rejected, and the conditional view ends with the next entry, which is the answer $\varhalt$. Let $Z^{b'}$ be $T^{b'}(h;\cB,\cM,\phi_\cM)$ in cases~(a) and~(b), and $T^{b'}(h;\cB,\cM,\phi_\cM)$ followed by $\varhalt$ in case~(c). Since the case is determined by $T^{b'}(h;\cB,\cM,\phi_\cM)$, the random variable $Z^{b'}$ is the image of $T^{b'}(h;\cB,\cM,\phi_\cM)$ under a measurable function that does not depend on $b'$. Hence, by Lemma~\ref{lem:cond-view-truncation}, $Z^0$ and $Z^1$ are identically distributed.

If $V^{b'}_{\cB,\cM}(h)\notin N$, then case~(a) or~(c) happens, and $Z^{b'}=V^{b'}_{\cB,\cM}(h)$. If $V^{b'}_{\cB,\cM}(h)\in N$, then case~(b) happens, and $Z^{b'}\in N$. Therefore, $\{V^{b'}_{\cB,\cM}(h)\in E\setminus N\}=\{Z^{b'}\in E\setminus N\}$, and, since $Z^0$ and $Z^1$ are identically distributed,
\[
\Pr\bigl[V^b_{\cB,\cM}(h)\in E\setminus N\bigr]=\Pr\bigl[Z^b\in E\setminus N\bigr]=\Pr\bigl[Z^{1-b}\in E\setminus N\bigr]=\Pr\bigl[V^{1-b}_{\cB,\cM}(h)\in E\setminus N\bigr].
\]
By~\eqref{eq:no-attack-conditional} and Lemma~\ref{lem:attack-prob}, the two conditional probabilities in the supremum are therefore equal, and their difference is
\[
(1-\gamma)\Pr\bigl[V^b_{\cB,\cM}(h)\in E\bigm|\mathrm{Att}^b_{\cB,\cM}(h)=0\bigr]\leq0,
\]
since $\gamma\geq1$. For $E=\emptyset$, the difference is $0$. Hence the supremum, i.e., the hockey-stick divergence in the second term, is $0$.
\end{proof}
\begin{definition}[Excess future loss $\FL^b_\gamma(h,k;\cM,\phi_\cM)$]\label{def:excess-loss}
Let $\cM$ be a CM, $\phi_\cM$ a verification function for $\cM$, $h\in\mathcal H_{\cM,\phi_\cM}$ a history for $\cM$, and $k\in[0,1]$. The \emph{excess future loss} of order $\gamma$ of $\cM$ and $\phi_\cM$ at $h$ over $k$ is
\[
\FL^b_\gamma(h,k;\cM,\phi_\cM):=\sup_\cB\Bigl(\HS_\gamma\bigl(V^b(h;\cB,\cM,\phi_\cM)\Vert V^{1-b}(h;\cB,\cM,\phi_\cM)\bigr)-k\Pr\bigl[\mathrm{Att}^b(h;\cB,\cM,\phi_\cM)=1\bigr]\Bigr),
\]
where the supremum is over all adversaries $\cB$.
\end{definition}

By Lemma~\ref{lem:attack-conditioning}, the divergence $\HS_\gamma(V^b(h;\cB,\cM,\phi_\cM)\Vert V^{1-b}(h;\cB,\cM,\phi_\cM))$ is the probability that $\cB$ attacks $\cM$ times the divergence between the views of $\cB$ conditioned on an attack; the views conditioned on no attack contribute nothing. Suppose that, in addition, $\cB$ receives $k$ whenever it does not attack $\cM$. Then, as argued in Step~4 of the proof sketch in Section~\ref{subsec:intro-overview}, $\cB$ obtains
\[
\HS_\gamma\bigl(V^b(h;\cB,\cM,\phi_\cM)\Vert V^{1-b}(h;\cB,\cM,\phi_\cM)\bigr)+\Bigl(1-\Pr\bigl[\mathrm{Att}^b(h;\cB,\cM,\phi_\cM)=1\bigr]\Bigr)\,k,
\]
which is $k$ plus the term of $\cB$ in Definition~\ref{def:excess-loss}. Thus $k+\FL^b_\gamma(h,k;\cM,\phi_\cM)$ is the supremum, over all adversaries, of what they obtain in this way.

\begin{lemma}[Basic properties of the excess future loss]\label{lem:excess-basic}
Let $\cM$ be a CM, $\phi_\cM$ a verification function for $\cM$, and $h\in\mathcal H_{\cM,\phi_\cM}$ a history for $\cM$. Then, for every $k\in[0,1]$, the following hold.
\begin{enumerate}[label=(\roman*)]
    \item \label{it:eb-range} $0\leq\FL^b_\gamma(h,k;\cM,\phi_\cM)\leq1-k$.
    \item \label{it:eb-zero} $\FL^b_\gamma(h,0;\cM,\phi_\cM)=\FL^b_\gamma(h;\cM,\phi_\cM)$.
    \item \label{it:eb-max} $\max\{k,\FL^b_\gamma(h;\cM,\phi_\cM)\}\leq k+\FL^b_\gamma(h,k;\cM,\phi_\cM)$.
\end{enumerate}
\end{lemma}

\begin{proof}
For~\ref{it:eb-range}, an adversary $\cB$ that immediately halts by sending $\mhalt$ never attacks $\cM$, i.e., $\Pr[\mathrm{Att}^b(h;\cB,\cM,\phi_\cM)=1]=0$, and its two views are identically distributed, implying $\HS_\gamma(V^b(h;\cB,\cM,\phi_\cM)\Vert V^{1-b}(h;\cB,\cM,\phi_\cM))=0$. Therefore, the term 
\[
\HS_\gamma\bigl(V^b(h;\cB,\cM,\phi_\cM)\Vert V^{1-b}(h;\cB,\cM,\phi_\cM)\bigr)-k\Pr\bigl[\mathrm{Att}^b(h;\cB,\cM,\phi_\cM)=1\bigr]
\]
in Definition~\ref{def:excess-loss} is $0$ for this adversary, and $\FL^b_\gamma(h,k;\cM,\phi_\cM)\geq0$. For every adversary $\cB$, by Lemma~\ref{lem:attack-conditioning} and since a hockey-stick divergence of order $\gamma\geq1$ is at most $1$, we have
\[
\HS_\gamma\bigl(V^b(h;\cB,\cM,\phi_\cM)\Vert V^{1-b}(h;\cB,\cM,\phi_\cM)\bigr)\leq\Pr\bigl[\mathrm{Att}^b(h;\cB,\cM,\phi_\cM)=1\bigr].
\]
Hence the term of $\cB$ is at most $(1-k)\Pr[\mathrm{Att}^b(h;\cB,\cM,\phi_\cM)=1]\leq1-k$, which proves the upper bound. Part~\ref{it:eb-zero} follows from Definitions~\ref{def:excess-loss} and~\ref{def:future-loss} with $k=0$. For~\ref{it:eb-max}, we have $k\leq k+\FL^b_\gamma(h,k;\cM,\phi_\cM)$ by~\ref{it:eb-range}, and, since an attack probability is at most $1$, the term of every adversary $\cB$ is at least
\[
\HS_\gamma\bigl(V^b(h;\cB,\cM,\phi_\cM)\Vert V^{1-b}(h;\cB,\cM,\phi_\cM)\bigr)-k,
\]
so $\FL^b_\gamma(h,k;\cM,\phi_\cM)\geq\FL^b_\gamma(h;\cM,\phi_\cM)-k$.
\end{proof}

Next we show that a diagonal pair cannot increase the excess future loss on average, because an adversary may always first send this pair and then continue in the best possible way.

\begin{lemma}[Bellman inequality for the excess future loss]\label{lem:bellman-excess}
Let $\cM$ be a CM, $\phi_\cM$ a verification function for $\cM$, and $h\in\mathcal H_{\cM,\phi_\cM}$ a history for $\cM$. Suppose $h$ does not end with the answer $\varhalt$, and let $(q,q)$ be a diagonal pair that is $\phi_\cM$-admissible after $h$. Then, for every $k\in[0,1]$,
\[
\FL^b_\gamma(h,k;\cM,\phi_\cM)\geq\int_{a}\FL^b_\gamma\bigl(h\cdot((q,q),a),k;\cM,\phi_\cM\bigr)\,\Ans\bigl(h,(q,q);\cM,\phi_\cM\bigr)(\dd a).
\]
\end{lemma}
\begin{proof}
The integrand is a universally measurable function of $a$ by Lemma~\ref{lem:app-excess-measurable}~\ref{it:aem-answer}, so the integral is well defined. Intuitively, an adversary can first send $(q,q)$ and, after receiving the answer $a$, continue as an adversary that nearly attains the supremum in Definition~\ref{def:excess-loss} for $h\cdot((q,q),a)$. Since $(q,q)$ is diagonal, its answer has the same distribution $\Ans(h,(q,q);\cM,\phi_\cM)$ in both worlds, and this adversary attacks $\cM$ after $h$ if and only if its continuation attacks $\cM$ after $h\cdot((q,q),a)$. Hence, by Lemma~\ref{lem:hs-conditioning}, it obtains the right-hand side up to an arbitrarily small error. Formalizing this argument directly requires choosing the continuation measurably in $a$. We avoid this and prove the lemma by dynamic programming in Lemma~\ref{lem:app-bellman}.
\end{proof}
Setting $k=0$ in Lemma~\ref{lem:bellman-excess} and applying Lemma~\ref{lem:excess-basic}~\ref{it:eb-zero}, we get the same property for the future loss.

\begin{corollary}[Bellman inequality for the future loss]\label{cor:bellman-fl}
Let $\cM$ be a CM, $\phi_\cM$ a verification function for $\cM$, and $h\in\mathcal H_{\cM,\phi_\cM}$ a history for $\cM$. Suppose $h$ does not end with the answer $\varhalt$, and let $(q,q)$ be a diagonal pair that is $\phi_\cM$-admissible after $h$. Then
\[
\FL^b_\gamma(h;\cM,\phi_\cM)\geq\int_{a}\FL^b_\gamma\bigl(h\cdot((q,q),a);\cM,\phi_\cM\bigr)\,\Ans\bigl(h,(q,q);\cM,\phi_\cM\bigr)(\dd a).
\]
\end{corollary}

Next, we bound the excess future loss of a mechanism at the empty history.

\begin{lemma}[Excess future loss at the empty history]\label{lem:excess-empty}
Let $\cM$ be a CM that is $f_\cM$-DP w.r.t.\ a verification function $\phi_\cM$ for a symmetric tradeoff function $f_\cM$. Then, for every $k\in[0,1]$,
\[
\FL^b_\gamma\bigl((\,),k;\cM,\phi_\cM\bigr)\leq\E\bigl[(\hsc{\mathrm{RR},\Lambda_{f_\cM}}(\gamma)-k)_+\bigr].
\]
\end{lemma}

To prove this lemma, we need the following technical lemmas.

\begin{lemma}[Excess randomized response]\label{lem:truncated-rr}
For $k\in[0,1)$, let
\[
\gamma_k:=\frac{\gamma+k}{1-k}\geq\gamma.
\]
For every $l\in[0,\infty]$,
\[
\bigl(\hsc{\mathrm{RR},l}(\gamma)-k\bigr)_+=(1-k)\,\hsc{\mathrm{RR},l}(\gamma_k).
\]
More generally, for every symmetric tradeoff function $f'$ with the privacy level random variable $\Lambda_{f'}$,
\[
\E\bigl[(\hsc{\mathrm{RR},\Lambda_{f'}}(\gamma)-k)_+\bigr]=(1-k)\,\hsc{f'}(\gamma_k).
\]
\end{lemma}

\begin{proof}
Recall from Lemma~\ref{lem:rr} that $\hsc{\mathrm{RR},l}(\gamma')=(e^l-\gamma')_+/(1+e^l)$ for $l<\infty$ and $\hsc{\mathrm{RR},\infty}(\gamma')=1$, for every $\gamma'\geq1$. For $l=\infty$, both sides of the first equation equal $1-k$. For $l<\infty$ with $e^l<\gamma$, both sides are $0$, because $e^l<\gamma\leq\gamma_k$. For $l<\infty$ with $e^l\geq\gamma$, we have
\[
\hsc{\mathrm{RR},l}(\gamma)-k=\frac{e^l-\gamma-k(1+e^l)}{1+e^l}=\frac{(1-k)e^l-(\gamma+k)}{1+e^l}=(1-k)\,\frac{e^l-\gamma_k}{1+e^l},
\]
and taking positive parts gives the first equation, since $1-k>0$. Taking expectations in the first equation with $l=\Lambda_{f'}$ and applying Lemma~\ref{lem:hs-level} at the order $\gamma_k\geq1$ gives the second equation.
\end{proof}

\begin{lemma}[Excess hockey-stick inequality]\label{lem:truncated-hs}
Let $f'$ be a symmetric tradeoff function with the privacy level random variable $\Lambda_{f'}$, and let $X^0$ and $X^1$ be random variables with values in a measurable space $\mathcal X$ such that $T(X^0,X^1)\geq f'$. Let $E\subseteq G\subseteq\mathcal X$ be measurable sets with $\Pr[X^0\in G]=\Pr[X^1\in G]$. Then, for every $b'\in\zo$ and $k\in[0,1)$,
\[
\E\bigl[(\hsc{\mathrm{RR},\Lambda_{f'}}(\gamma)-k)_+\bigr]\geq\Pr[X^{b'}\in E]-\gamma\Pr[X^{1-b'}\in E]-k\Pr[X^{b'}\in G].
\]
\end{lemma}

\begin{proof}
By Lemma~\ref{lem:truncated-rr}, the left-hand side of the claim equals $(1-k)\hsc{f'}(\gamma_k)$. Let $\mu^0:=\Law(X^0)$ and $\mu^1:=\Law(X^1)$. If $k=0$, the claim follows from
\[
\mu^{b'}(E)-\gamma\mu^{1-b'}(E)\leq\HS_\gamma(\mu^{b'}\Vert\mu^{1-b'})\leq\hsc{f'}(\gamma),
\]
where the last inequality is Lemma~\ref{lem:symmetric-fdp-hs}. So let $k>0$, and let $G':=G\setminus E$. Since $G$ is the disjoint union of $E$ and $G'$, we have $\mu^{b'}(G)=\mu^{b'}(E)+\mu^{b'}(G')$, so the right-hand side of the claim equals
\[
(1-k)\mu^{b'}(E)-\gamma\mu^{1-b'}(E)-k\mu^{b'}(G').
\]
For a constant $\eta\geq0$, since $\mu^0(G)=\mu^1(G)$, we can add the following term to the right-hand side without changing its value:
\[
0=\eta\bigl(\mu^{1-b'}(G)-\mu^{b'}(G)\bigr)=\eta\mu^{1-b'}(E)+\eta\mu^{1-b'}(G')-\eta\mu^{b'}(E)-\eta\mu^{b'}(G').
\]
Therefore, the right-hand side of the claim becomes
\begin{equation}\label{eq:excess-hs-split}
\Bigl((1-k-\eta)\mu^{b'}(E)-(\gamma-\eta)\mu^{1-b'}(E)\Bigr)+\Bigl(\eta\mu^{1-b'}(G')-(k+\eta)\mu^{b'}(G')\Bigr).
\end{equation}
Recall that the left-hand side of the claim equals $(1-k)\hsc{f'}(\gamma_k)$, which can be reformulated as
\begin{equation}\label{eq:excess-hs-split-lhs}
(1-k-\eta)\hsc{f'}(\gamma_k)+\eta\,\hsc{f'}(\gamma_k).
\end{equation}
We now choose $\eta$ such that
\begin{enumerate}[label=(\roman*)]
    \item \label{it:eta-nonneg} both $\eta$ and $1-k-\eta$ are nonnegative,
    \item \label{it:eta-E} $(1-k-\eta)\mu^{b'}(E)-(\gamma-\eta)\mu^{1-b'}(E)\leq(1-k-\eta)\hsc{f'}(\gamma_k)$, and
    \item \label{it:eta-G} $\eta\mu^{1-b'}(G')-(k+\eta)\mu^{b'}(G')\leq\eta\,\hsc{f'}(\gamma_k)$.
\end{enumerate}
Then~\eqref{eq:excess-hs-split} is at most~\eqref{eq:excess-hs-split-lhs}, which proves the claim. Since $T(X^0,X^1)\geq f'$ and $\gamma_k\geq\gamma\geq1$, by Definition~\ref{def:hs} and Lemma~\ref{lem:symmetric-fdp-hs}, applied in both directions, for every measurable set $E'\subseteq\mathcal X$ we have
\begin{equation}\label{eq:excess-hs-forward}
\mu^{b'}(E')-\gamma_k\mu^{1-b'}(E')\leq\HS_{\gamma_k}(\mu^{b'}\Vert\mu^{1-b'})\leq\hsc{f'}(\gamma_k)
\end{equation}
and
\begin{equation}\label{eq:excess-hs-backward}
\mu^{1-b'}(E')-\gamma_k\mu^{b'}(E')\leq\HS_{\gamma_k}(\mu^{1-b'}\Vert\mu^{b'})\leq\hsc{f'}(\gamma_k).
\end{equation}
Setting $E'$ to $E$ in~\eqref{eq:excess-hs-forward} and multiplying by $1-k-\eta$, and setting $E'$ to $G'$ in~\eqref{eq:excess-hs-backward} and multiplying by $\eta$, we see that, given~\ref{it:eta-nonneg}, conditions~\ref{it:eta-E} and~\ref{it:eta-G} hold if
\begin{equation}\label{eq:excess-hs-eta}
\gamma_k=\frac{\gamma-\eta}{1-k-\eta}\qquad\text{and}\qquad\gamma_k=\frac{k+\eta}{\eta}.
\end{equation}
Set
\[
\eta:=\frac{k}{\gamma_k-1}=\frac{k(1-k)}{\gamma+2k-1},
\]
which is well defined since $\gamma+2k-1\geq2k>0$. Condition~\ref{it:eta-nonneg} is satisfied, because $\eta>0$ and
\[
1-k-\eta=(1-k)\Bigl(1-\frac{k}{\gamma+2k-1}\Bigr)=\frac{(1-k)(\gamma+k-1)}{\gamma+2k-1}>0,
\]
where we used $k\in(0,1)$ and $\gamma\geq1$. Moreover, both equations in~\eqref{eq:excess-hs-eta} hold: the second one holds since $(k+\eta)/\eta=k/\eta+1=\gamma_k$, and the first one holds since, by the second one and $\gamma_k(1-k)=\gamma+k$,
\[
\gamma_k(1-k-\eta)=\gamma_k(1-k)-\gamma_k\eta=(\gamma+k)-(k+\eta)=\gamma-\eta.
\]
Hence conditions~\ref{it:eta-nonneg}--\ref{it:eta-G} hold, which finishes the proof.

\end{proof}
We can now prove Lemma~\ref{lem:excess-empty}.

\begin{proof}[Proof of Lemma~\ref{lem:excess-empty}]
For $k=1$, both sides are $0$ by Lemma~\ref{lem:excess-basic}~\ref{it:eb-range}, so let $k<1$. Fix an adversary $\cB$. As in Lemma~\ref{lem:attack-conditioning}, for $b'\in\zo$, we write $V^{b'}_{\cB,\cM}((\,)):=V^{b'}((\,);\cB,\cM,\phi_\cM)$ and $\mathrm{Att}^{b'}_{\cB,\cM}((\,)):=\mathrm{Att}^{b'}((\,);\cB,\cM,\phi_\cM)$. For simplicity, we drop the argument $(\,)$ and write them as $V^{b'}_{\cB,\cM}$ and $\mathrm{Att}^{b'}_{\cB,\cM}$. By Definition~\ref{def:cond-view}, $V^{b'}_{\cB,\cM}$ is distributed as the unconditional view $\View(\cB,\V[\phi_\cM]\circstar\I(b')\circstar\cM)$. We show that
\[
\HS_\gamma\bigl(V^b_{\cB,\cM}\Vert V^{1-b}_{\cB,\cM}\bigr)-k\Pr\bigl[\mathrm{Att}^b_{\cB,\cM}=1\bigr]\leq\E\bigl[(\hsc{\mathrm{RR},\Lambda_{f_\cM}}(\gamma)-k)_+\bigr].
\]
Since $\cB$ is arbitrary, taking the supremum over all adversaries $\cB$ then proves the lemma by Definition~\ref{def:excess-loss}.

Let $G$ be the set of views that contain a nondiagonal pair sent by the adversary. By Definition~\ref{def:attack-flag}, $\{V^{b'}_{\cB,\cM}\in G\}=\{\mathrm{Att}^{b'}_{\cB,\cM}=1\}$ for $b'\in\zo$, so, by Lemma~\ref{lem:attack-prob},
\[
\Pr\bigl[V^0_{\cB,\cM}\in G\bigr]=\Pr\bigl[V^1_{\cB,\cM}\in G\bigr]=\Pr\bigl[\mathrm{Att}^b_{\cB,\cM}=1\bigr].
\]
If $\Pr[\mathrm{Att}^b_{\cB,\cM}=1]=0$, then $\HS_\gamma(V^b_{\cB,\cM}\Vert V^{1-b}_{\cB,\cM})=0$ by Lemma~\ref{lem:attack-conditioning}, and the claim holds, since its right-hand side is nonnegative. So let $\Pr[\mathrm{Att}^b_{\cB,\cM}=1]>0$, and, for $b'\in\zo$, let $C^{b'}:=(V^{b'}_{\cB,\cM}\mid\mathrm{Att}^{b'}_{\cB,\cM}=1)$ be the view conditioned on an attack. For every measurable set $E$ of views, we have
\[
\Pr\bigl[C^{b'}\in E\bigr]=\frac{\Pr\bigl[V^{b'}_{\cB,\cM}\in E\cap G\bigr]}{\Pr\bigl[\mathrm{Att}^{b'}_{\cB,\cM}=1\bigr]}.
\]
Hence, by Lemma~\ref{lem:attack-conditioning} and Definition~\ref{def:hs},
\begin{align*}
&\HS_\gamma\bigl(V^b_{\cB,\cM}\Vert V^{1-b}_{\cB,\cM}\bigr)-k\Pr\bigl[\mathrm{Att}^b_{\cB,\cM}=1\bigr]\\
&\quad=\Pr\bigl[\mathrm{Att}^b_{\cB,\cM}=1\bigr]\cdot\HS_\gamma\bigl(C^b\Vert C^{1-b}\bigr)-k\Pr\bigl[\mathrm{Att}^b_{\cB,\cM}=1\bigr]\\
&\quad=\Pr\bigl[\mathrm{Att}^b_{\cB,\cM}=1\bigr]\cdot\sup_E\Bigl(\Pr\bigl[C^b\in E\bigr]-\gamma\Pr\bigl[C^{1-b}\in E\bigr]\Bigr)-k\Pr\bigl[\mathrm{Att}^b_{\cB,\cM}=1\bigr]\\
&\quad=\sup_E\Bigl(\Pr\bigl[V^b_{\cB,\cM}\in E\cap G\bigr]-\gamma\Pr\bigl[V^{1-b}_{\cB,\cM}\in E\cap G\bigr]\Bigr)-k\Pr\bigl[V^b_{\cB,\cM}\in G\bigr]\\
&\quad=\sup_E\Bigl(\Pr\bigl[V^b_{\cB,\cM}\in E\cap G\bigr]-\gamma\Pr\bigl[V^{1-b}_{\cB,\cM}\in E\cap G\bigr]-k\Pr\bigl[V^b_{\cB,\cM}\in G\bigr]\Bigr),
\end{align*}
where the suprema are over all measurable sets $E$ of views. In the third equality, we used that $\Pr[\mathrm{Att}^b_{\cB,\cM}=1]=\Pr[\mathrm{Att}^{1-b}_{\cB,\cM}=1]$ by Lemma~\ref{lem:attack-prob}, and that $\Pr[\mathrm{Att}^b_{\cB,\cM}=1]=\Pr[V^b_{\cB,\cM}\in G]$.

Fix a measurable set $E$ of views. We apply Lemma~\ref{lem:truncated-hs} with $f'=f_\cM$, $X^0=V^0_{\cB,\cM}$, $X^1=V^1_{\cB,\cM}$, $b'=b$, and the sets $E\cap G\subseteq G$. Its conditions hold: Since $\cM$ is $f_\cM$-DP w.r.t.\ $\phi_\cM$, and thus $T(V^0_{\cB,\cM},V^1_{\cB,\cM})\geq f_\cM$. Moreover, $\Pr[V^0_{\cB,\cM}\in G]=\Pr[V^1_{\cB,\cM}\in G]$. Lemma~\ref{lem:truncated-hs} shows that the term of $E$ in the last supremum is at most $\E[(\hsc{\mathrm{RR},\Lambda_{f_\cM}}(\gamma)-k)_+]$. Since $E$ is arbitrary, the supremum is also at most $\E[(\hsc{\mathrm{RR},\Lambda_{f_\cM}}(\gamma)-k)_+]$, finishing the proof.
\end{proof}
Setting $k=0$ in Lemma~\ref{lem:excess-empty} and applying Lemmas~\ref{lem:excess-basic}~\ref{it:eb-zero} and~\ref{lem:hs-level}, we get the following.

\begin{corollary}[Future loss at the empty history]\label{cor:fl-empty}
Let $\cM$ be a CM that is $f_\cM$-DP w.r.t.\ a verification function $\phi_\cM$ for a symmetric tradeoff function $f_\cM$. Then $\FL^b_\gamma((\,);\cM,\phi_\cM)\leq\hsc{f_\cM}(\gamma)$.
\end{corollary}

\subsection{Randomized excess future loss}\label{subsec:fixed-randomized-loss}
In this subsection, we design a random variable $W^b_\gamma(h;\cM,\phi_\cM)$ satisfying $\E[(W^b_\gamma(h;\cM,\phi_\cM)-k)_+]=\FL^b_\gamma(h,k;\cM,\phi_\cM)$ for every $k\in[0,1]$. For this, we show that the mapping $k\mapsto\FL^b_\gamma(h,k;\cM,\phi_\cM)$ is a stop-loss function, defined below, and then we use the properties of stop-loss functions to define $W^b_\gamma(h;\cM,\phi_\cM)$ and to compare expected maxima of such random variables.

\begin{definition}[Stop-loss transform $g_\omega$ and stop-loss function]\label{def:stop-loss}
Let $\omega$ be a probability distribution on $[0,1]$. The \emph{stop-loss transform} of $\omega$ is the function $g_\omega:[0,1]\to[0,1]$ given by
\[
g_\omega(k):=\E_{W\sim\omega}\bigl[(W-k)_+\bigr].
\]
A function $g:[0,1]\to[0,1]$ is a \emph{stop-loss function} if $g=g_\omega$ for some probability distribution $\omega$ on $[0,1]$.
\end{definition}

\begin{lemma}[Characterization of stop-loss functions]\label{lem:stop-loss-char}
Let $g:[0,1]\to[0,1]$ be a convex, nonincreasing and $1$-Lipschitz\footnote{A function $g:[0,1]\to\R$ is \emph{$1$-Lipschitz} if $|g(k)-g(k')|\leq|k-k'|$ for all $k,k'\in[0,1]$.} function with $g(1)=0$. Then $g$ is a stop-loss function. More precisely, let $\omega_g$ be the probability distribution on $[0,1]$ whose cumulative distribution function is $k\mapsto1+\partial^+g(k)$ for $k\in[0,1)$ and $1$ at $k=1$, where $\partial^+g$ denotes the right derivative of $g$. Then $g=g_{\omega_g}$, and $\omega_g$ is the only probability distribution $\omega$ on $[0,1]$ with $g=g_\omega$. In particular, $\E_{W\sim\omega_g}[W]=g(0)$.
\end{lemma}

The proof of Lemma~\ref{lem:stop-loss-char} is given in Appendix~\ref{subsec:app-stop-loss}; see also~\cite{mueller2002comparison} for stop-loss transforms of general distributions.

\begin{lemma}[The excess future loss is a stop-loss function]\label{lem:excess-stop-loss}
Let $\cM$ be a CM, $\phi_\cM$ a verification function for $\cM$, and $h\in\mathcal H_{\cM,\phi_\cM}$ a history for $\cM$. Then the mapping $k\mapsto\FL^b_\gamma(h,k;\cM,\phi_\cM)$ on $[0,1]$ is convex, nonincreasing and $1$-Lipschitz, and it is a stop-loss function.
\end{lemma}

\begin{proof}
By Lemma~\ref{lem:excess-basic}~\ref{it:eb-range}, the mapping $k\mapsto\FL^b_\gamma(h,k;\cM,\phi_\cM)$ takes values in $[0,1]$ and vanishes at $k=1$. For an adversary $\cB$, define the function $\ell_\cB:[0,1]\to\R$ by
\[
\ell_\cB(k):=\HS_\gamma\bigl(V^b(h;\cB,\cM,\phi_\cM)\Vert V^{1-b}(h;\cB,\cM,\phi_\cM)\bigr)-k\Pr\bigl[\mathrm{Att}^b(h;\cB,\cM,\phi_\cM)=1\bigr].
\]
We have $\FL^b_\gamma(h,k;\cM,\phi_\cM)=\sup_\cB\ell_\cB(k)$ by Definition~\ref{def:excess-loss}. Each $\ell_\cB$ is an affine function of $k$ with slope $-\Pr[\mathrm{Att}^b(h;\cB,\cM,\phi_\cM)=1]\in[-1,0]$. We now show that the supremum of these functions is convex, nonincreasing and $1$-Lipschitz. 
\begin{itemize}
    \item The supremum is convex: Every $\ell_\cB$ is affine, and hence convex, and the pointwise supremum of convex functions is convex as proved in~\cite[Section~3.2.3]{boyd2004convex}.
    \item The supremum is nonincreasing: Let $k\leq k'$. For every adversary $\cB$, since the slope of $\ell_\cB$ is nonpositive,
    \[
    \ell_\cB(k')\leq\ell_\cB(k)\leq\FL^b_\gamma(h,k;\cM,\phi_\cM).
    \]
    Taking the supremum over $\cB$ on the left-hand side gives $\FL^b_\gamma(h,k';\cM,\phi_\cM)\leq\FL^b_\gamma(h,k;\cM,\phi_\cM)$.
    \item The supremum is $1$-Lipschitz: Let $k,k'\in[0,1]$. For every adversary $\cB$, since the slope of $\ell_\cB$ is at least $-1$ and at most $0$,
    \begin{align*}
        \ell_\cB(k)&=\ell_\cB(k')+(k'-k)\Pr\bigl[\mathrm{Att}^b(h;\cB,\cM,\phi_\cM)=1\bigr]\\
        &\leq\ell_\cB(k')+|k-k'|\leq\FL^b_\gamma(h,k';\cM,\phi_\cM)+|k-k'|.
    \end{align*}
    Taking the supremum over $\cB$ on the left-hand side gives $\FL^b_\gamma(h,k;\cM,\phi_\cM)\leq\FL^b_\gamma(h,k';\cM,\phi_\cM)+|k-k'|$. Exchanging the roles of $k$ and $k'$ gives the reverse inequality, so $|\FL^b_\gamma(h,k;\cM,\phi_\cM)-\FL^b_\gamma(h,k';\cM,\phi_\cM)|\leq|k-k'|$.
\end{itemize}
Thus, by Lemma~\ref{lem:stop-loss-char}, the mapping $k\mapsto\FL^b_\gamma(h,k;\cM,\phi_\cM)$ is a stop-loss function.
\end{proof}

\begin{definition}[Randomized excess future loss $W^b_\gamma(h;\cM,\phi_\cM)$]\label{def:randomized-excess}
Let $\cM$ be a CM, $\phi_\cM$ a verification function for $\cM$, and $h\in\mathcal H_{\cM,\phi_\cM}$ a history for $\cM$. We define the \emph{randomized excess future loss} $W^b_\gamma(h;\cM,\phi_\cM)$ to be a random variable with the distribution $\omega_g$ given by Lemma~\ref{lem:stop-loss-char} for the mapping $g(k):=\FL^b_\gamma(h,k;\cM,\phi_\cM)$, which is shown to be a stop-loss function in Lemma~\ref{lem:excess-stop-loss}. By that lemma, for every $k\in[0,1]$,
\[
\E\bigl[(W^b_\gamma(h;\cM,\phi_\cM)-k)_+\bigr]=\FL^b_\gamma(h,k;\cM,\phi_\cM),
\]
and, by Lemma~\ref{lem:excess-basic}~\ref{it:eb-zero}, $\E[W^b_\gamma(h;\cM,\phi_\cM)]=\FL^b_\gamma(h;\cM,\phi_\cM)$.
\end{definition}

\begin{corollary}[Randomized excess future loss at the empty history]\label{cor:randomized-empty}
Let $\cM$ be a CM that is $f_\cM$-DP w.r.t.\ a verification function $\phi_\cM$ for a symmetric tradeoff function $f_\cM$, and let $\overline W$ be a random variable with values in $[0,1]$ that is independent of $W^b_\gamma((\,);\cM,\phi_\cM)$ and of $\Lambda_{f_\cM}$. Then
\[
\E_{\overline W,W^b_\gamma((\,);\cM,\phi_\cM)}\Bigl[\max\bigl\{\overline W,W^b_\gamma((\,);\cM,\phi_\cM)\bigr\}\Bigr]\leq\E_{\overline W,\Lambda_{f_\cM}}\Bigl[\max\bigl\{\overline W,\hsc{\mathrm{RR},\Lambda_{f_\cM}}(\gamma)\bigr\}\Bigr].
\]
\end{corollary}

\begin{proof}
For short, write $W:=W^b_\gamma((\,);\cM,\phi_\cM)$. Since $\max\{w,\bar w\}=\bar w+(w-\bar w)_+$ for all reals $w$ and $\bar w$,
\[
\E_{\overline W,W}\bigl[\max\{\overline W,W\}\bigr]=\E_{\overline W}\bigl[\overline W\bigr]+\E_{\overline W,W}\bigl[(W-\overline W)_+\bigr].
\]
Since $W$ and $\overline W$ are independent, their joint distribution is the product of their distributions. Hence, by Fubini's theorem (Lemma~\ref{lem:joint-integral}), we can first take the expectation over $W$ for a fixed value $k$ of $\overline W$, which is $\E_W[(W-k)_+]=\FL^b_\gamma((\,),k;\cM,\phi_\cM)$ by Definition~\ref{def:randomized-excess}, and then the expectation over $\overline W$. This gives
\[
\E_{\overline W,W}\bigl[\max\{\overline W,W\}\bigr]=\E_{\overline W}\bigl[\overline W\bigr]+\E_{\overline W}\bigl[\FL^b_\gamma((\,),\overline W;\cM,\phi_\cM)\bigr].
\]
For $k\in[0,1]$, let $g(k):=\E_{\Lambda_{f_\cM}}[(\hsc{\mathrm{RR},\Lambda_{f_\cM}}(\gamma)-k)_+]$. By Lemma~\ref{lem:excess-empty}, applied with $k$ equal to the value of $\overline W$, we have $\FL^b_\gamma((\,),\overline W;\cM,\phi_\cM)\leq g(\overline W)$. Since $\overline W$ and $\Lambda_{f_\cM}$ are independent, by Fubini's theorem (Lemma~\ref{lem:joint-integral}), $\E_{\overline W}[g(\overline W)]=\E_{\overline W,\Lambda_{f_\cM}}[(\hsc{\mathrm{RR},\Lambda_{f_\cM}}(\gamma)-\overline W)_+]$. Together with the same equation for the maximum, with $\hsc{\mathrm{RR},\Lambda_{f_\cM}}(\gamma)$ in place of $W$, we get
\[
\E_{\overline W,W}\bigl[\max\{\overline W,W\}\bigr]\leq\E_{\overline W}\bigl[\overline W\bigr]+\E_{\overline W,\Lambda_{f_\cM}}\bigl[(\hsc{\mathrm{RR},\Lambda_{f_\cM}}(\gamma)-\overline W)_+\bigr]=\E_{\overline W,\Lambda_{f_\cM}}\Bigl[\max\bigl\{\overline W,\hsc{\mathrm{RR},\Lambda_{f_\cM}}(\gamma)\bigr\}\Bigr].
\]
All functions involved are measurable, since $(w,k)\mapsto(w-k)_+$ is continuous, $l\mapsto\hsc{\mathrm{RR},l}(\gamma)$ is nondecreasing, and $k\mapsto\FL^b_\gamma((\,),k;\cM,\phi_\cM)$ and $g$ are $1$-Lipschitz, by Lemma~\ref{lem:excess-stop-loss} and since $k\mapsto(w-k)_+$ is $1$-Lipschitz for every $w$.
\end{proof}

\subsection{Designing a supermartingale}\label{subsec:fixed-supermartingale}
In this subsection, we design a supermartingale that upper bounds the future loss $\FL^b_\gamma(\pi_{\cM^*}(h);\cM^*,\phi_{\cM^*})$ of the attacked mechanism in Corollary~\ref{cor:reduction-future-loss}. Using the properties of supermartingales and that corollary, we then bound $\HS_\gamma(V^b\Vert V^{1-b})$ in Subsection~\ref{subsec:fixed-proof}.

\begin{notation}[Target tradeoff function $f$ and created mechanisms $\cM_j$]\label{not:fixed-target}
In the remainder of this section, for short, we write $f:=f_{\mathrm{GRR},\lambda_{\max}}$. Recall that, for a history $h\in \mathcal H_\phi$, a local history $\pi_\cM(h)$ was defined only for mechanisms $\cM\in\mechs(h)$. For convention, we set $\pi_{\cM}(h):=(\,)$ for $\cM\notin\mechs(h)$.
\end{notation}

\begin{definition}[Largest future loss $\upb^b_\gamma(h)$]\label{def:largest-fl}
For $h\in\mathcal H_\phi$ of finite length, the \emph{largest future loss} is
\[
\upb^b_\gamma(h):=\max_{\cM\in\mechs(h)}\FL^b_\gamma(\pi_\cM(h);\cM,\phi_\cM),
\]
where $\upb^b_\gamma(h):=0$ if $\mechs(h)=\emptyset$. For an infinite sequence $h$ of accepted diagonal pairs, each followed by its answer, e.g., a value of $D^b$ on the event $\{\tau^b=\infty\}$, we set $\upb^b_\gamma(h):=0$.
\end{definition}

In Lemma~\ref{lem:app-upb-measurable} in Appendix~\ref{app:fixed-measurability}, we show that $\upb^b_\gamma$ is universally measurable, and thus we can take expectations over it. By the definition of $\upb^b_\gamma$ and Corollary~\ref{cor:reduction-future-loss}, we have the following.

\begin{corollary}[Reduction to the largest future loss]\label{cor:hs-largest-fl}
$\HS_\gamma(V^b\Vert V^{1-b})\leq\E_{h\sim\mathcal D}\bigl[\upb^b_\gamma(h)\bigr]=\E\bigl[\upb^b_\gamma(D^b)\bigr]$.
\end{corollary}

\begin{definition}[Function $\hat\upb^b_\gamma(h)$]\label{def:hat-upb}
For $h\in\mathcal H_\phi$, define
\[
\hat\upb^b_\gamma(h):=\E\Bigl[\max_{1\leq j\leq n}W^b_\gamma\bigl(\pi_{\cM_j}(h);\cM_j,\phi_{\cM_j}\bigr)\Bigr],
\]
where the expectation is over the random variables in the maximum, which are independent.
\end{definition}

\begin{lemma}[$\hat\upb^b_\gamma$ upper bounds $\upb^b_\gamma$]\label{lem:hat-upb-dominates}
For every $h\in\mathcal H_\phi$, we have $\upb^b_\gamma(h)\leq\hat\upb^b_\gamma(h)\leq1$.
\end{lemma}

\begin{proof}
Every $\cM\in\mechs(h)$ is $\cM_j$ for some $j\leq n(h)$. The maximum in Definition~\ref{def:hat-upb} is at least $W^b_\gamma(\pi_{\cM_j}(h);\cM_j,\phi_{\cM_j})$. Hence $\hat\upb^b_\gamma(h)\geq\E[W^b_\gamma(\pi_{\cM_j}(h);\cM_j,\phi_{\cM_j})]=\FL^b_\gamma(\pi_{\cM_j}(h);\cM_j,\phi_{\cM_j})$ by Definition~\ref{def:randomized-excess}. Taking the maximum over $\cM\in\mechs(h)$, which is a subset of $\{\cM_1, \dots,\cM_n\}$, gives $\upb^b_\gamma(h)\leq\hat\upb^b_\gamma(h)$. This also holds trivially when $\mechs(h)=\emptyset$, since all randomized excess future losses are nonnegative. Moreover, $\hat\upb^b_\gamma(h)\leq1$ because these random variables take values in $[0,1]$.
\end{proof}

\begin{definition}[Supermartingale]\label{def:supermartingale}
Let $X_0,X_1,\ldots$ be random variables on a common probability space. A sequence $Z_0,Z_1,\ldots$ of real-valued random variables is a \emph{supermartingale with respect to $X_0,X_1,\ldots$} if, for every $t\in\N\cup\{0\}$,
\begin{enumerate}[label=(\roman*)]
    \item $Z_t$ is a function of $X_0,\ldots,X_t$, i.e., $Z_t=g_t(X_0,\ldots,X_t)$ for a universally measurable function $g_t$,
    \item $\E[|Z_t|]<\infty$, and
    \item $\E[Z_{t+1}\mid X_0,\ldots,X_t]\leq Z_t$ almost surely.
\end{enumerate}
\end{definition}

We apply this definition to $X_t:=H^b_t$ and $Z_t:=\hat\upb^b_\gamma(H^b_t)$, i.e., $g_t(h_0,\ldots,h_t):=\hat\upb^b_\gamma(h_t)$. In Lemma~\ref{lem:app-upb-measurable}, we show that these are random variables on a common probability space and that $g_t$ is universally measurable.

\begin{lemma}[Expectations of supermartingales~{\cite[Chapter~10]{williams1991probability}}]\label{lem:supermartingale-mean}
If $Z_0,Z_1,\ldots$ is a supermartingale with respect to $X_0,X_1,\ldots$, then $\E[Z_t]\leq\E[Z_0]$ for every $t\in\N\cup\{0\}$.
\end{lemma}

\begin{lemma}[$\hat\upb^b_\gamma(H^b_t)$ is a supermartingale]\label{lem:hat-upb-super}
The sequence $\hat\upb^b_\gamma(H^b_0),\hat\upb^b_\gamma(H^b_1),\ldots$ is a supermartingale with respect to $H^b_0,H^b_1,\ldots$.
\end{lemma}

\begin{proof}
We check the three conditions of Definition~\ref{def:supermartingale} with $X_t:=H^b_t$ and $Z_t:=\hat\upb^b_\gamma(H^b_t)$. Condition~(i) holds since $Z_t$ is the function $\hat\upb^b_\gamma$ of $H^b_t$, which is universally measurable by Lemma~\ref{lem:app-upb-measurable}. Condition~(ii) holds since $Z_t$ takes values in $[0,1]$ by Lemma~\ref{lem:hat-upb-dominates}. It remains to show condition~(iii), i.e., that
\[
\E\bigl[\hat\upb^b_\gamma(H^b_{t+1})\bigm|H^b_0,\ldots,H^b_t\bigr]\leq\hat\upb^b_\gamma(H^b_t)\qquad\text{almost surely.}
\]
By Observation~\ref{obs:transitions}, conditioned on $H^b_0,\ldots,H^b_t$, the next truncated history $H^b_{t+1}$ has the distribution $\Trans(H^b_t,\cdot)$. Hence, by Lemma~\ref{lem:app-upb-measurable},
\[
\E\bigl[\hat\upb^b_\gamma(H^b_{t+1})\bigm|H^b_0,\ldots,H^b_t\bigr]=\int_{h''\in\mathcal H_\phi}\hat\upb^b_\gamma(h'')\,\Trans(H^b_t,\dd h'')\qquad\text{almost surely.}
\]
Therefore, it suffices to show that, for every history $h\in\mathcal H_\phi$,
\begin{equation}\label{eq:hat-upb-one-step}
\int_{h''\in\mathcal H_\phi}\hat\upb^b_\gamma(h'')\,\Trans(h,\dd h'')\leq\hat\upb^b_\gamma(h),
\end{equation}
i.e., that the expected value of $\hat\upb^b_\gamma$ after the transition from $h$ is at most its value at $h$. We distinguish the three cases of Observation~\ref{obs:transitions}.

\smallskip\textit{Creation transition.} If $h$ does not end with the answer $\varhalt$ and $\nextQ(h)=(c_{n(h)+1},c_{n(h)+1})$ is a pair of creation messages that is $\phi$-admissible after $h$, then $\Trans(h,\cdot)$ is the point mass at $h'':=h\cdot(\nextQ(h),\top)$. The local history of $\cM_{n(h)+1}$ is $(\,)$ in $h''$ by Corollary~\ref{cor:local-history-transitions}~\ref{it:lht-creation}, and it is also $(\,)$ in $h$ by Notation~\ref{not:fixed-target}, since $\cM_{n(h)+1}\notin\mechs(h)$. The local histories of all other mechanisms are the same in $h$ and $h''$. Hence $\hat\upb^b_\gamma(h'')=\hat\upb^b_\gamma(h)$, and~\eqref{eq:hat-upb-one-step} holds with equality.

\smallskip\textit{Query transition.} If $h$ does not end with the answer $\varhalt$ and $\nextQ(h)=((q,j),(q,j))$ is $\phi$-admissible after $h$, assigning a diagonal pair $(q,q)$ to $\cM_j\in\mechs(h)$, then, by suitability, $(q,q)$ is $\phi_{\cM_j}$-admissible after $h'$. For short, write $h':=\pi_{\cM_j}(h)$ and $\nu:=\Ans(h',(q,q);\cM_j,\phi_{\cM_j})$. The distribution $\Trans(h,\cdot)$ is then the distribution of $h\cdot(\nextQ(h),a)$ with $a\sim\nu$. By Corollary~\ref{cor:local-history-transitions}~\ref{it:lht-query}, for every answer $a$, the local history of $\cM_j$ in $h\cdot(\nextQ(h),a)$ is $h'\cdot((q,q),a)$, and the local histories of all other mechanisms are the same as in $h$. Hence, in Definition~\ref{def:hat-upb}, only the randomized excess future loss of $\cM_j$ changes in the transition. Let
\[
\overline W:=\max_{j'\in\{1,\ldots,n\}\setminus\{j\}}W^b_\gamma\bigl(\pi_{\cM_{j'}}(h);\cM_{j'},\phi_{\cM_{j'}}\bigr)
\]
be the maximum of the randomized excess future losses of the other mechanisms, where all random variables are independent. Then
\[
\hat\upb^b_\gamma(h)=\E\Bigl[\max\bigl\{W^b_\gamma(h';\cM_j,\phi_{\cM_j}),\overline W\bigr\}\Bigr]
\]
and, for every answer $a$,
\[
\hat\upb^b_\gamma\bigl(h\cdot(\nextQ(h),a)\bigr)=\E\Bigl[\max\bigl\{W^b_\gamma(h'\cdot((q,q),a);\cM_j,\phi_{\cM_j}),\overline W\bigr\}\Bigr],
\]
where $\overline W$ is independent of the randomized excess future loss of $\cM_j$. As in Step~6 of the proof sketch in Section~\ref{subsec:intro-overview}, we split the maximum. Since $\max\{w,\bar w\}=\bar w+(w-\bar w)_+$ for all reals $w$ and $\bar w$, we have $\hat\upb^b_\gamma(h)=\E[\overline W]+\E[(W^b_\gamma(h';\cM_j,\phi_{\cM_j})-\overline W)_+]$, where the last expectation is over both random variables. Since $\overline W$ and $W^b_\gamma(h';\cM_j,\phi_{\cM_j})$ are independent, by Fubini's theorem (Lemma~\ref{lem:joint-integral}), we can first take the expectation over $W^b_\gamma(h';\cM_j,\phi_{\cM_j})$ for a fixed value $k$ of $\overline W$, which is $\FL^b_\gamma(h',k;\cM_j,\phi_{\cM_j})$ by Definition~\ref{def:randomized-excess}. Hence
\[
\hat\upb^b_\gamma(h)=\E\bigl[\overline W\bigr]+\E_{\overline W}\bigl[\FL^b_\gamma(h',\overline W;\cM_j,\phi_{\cM_j})\bigr].
\]
In the same way, for every answer $a$,
\[
\hat\upb^b_\gamma\bigl(h\cdot(\nextQ(h),a)\bigr)=\E\bigl[\overline W\bigr]+\E_{\overline W}\bigl[\FL^b_\gamma(h'\cdot((q,q),a),\overline W;\cM_j,\phi_{\cM_j})\bigr].
\]
We now integrate the last equation over $a\sim\nu$ and exchange the integral over $a$ with the expectation over $\overline W$, which is possible by Fubini's theorem (Lemma~\ref{lem:joint-integral}) and the measurability shown in Lemma~\ref{lem:app-upb-measurable}~\ref{it:au-mono}. This gives
\begin{align*}
\int_{h''\in\mathcal H_\phi}\hat\upb^b_\gamma(h'')\,\Trans(h,\dd h'')&=\int_a\hat\upb^b_\gamma\bigl(h\cdot(\nextQ(h),a)\bigr)\,\nu(\dd a)\\
&=\E\bigl[\overline W\bigr]+\E_{\overline W}\Bigl[\int_a\FL^b_\gamma\bigl(h'\cdot((q,q),a),\overline W;\cM_j,\phi_{\cM_j}\bigr)\,\nu(\dd a)\Bigr]\\
&\leq\E\bigl[\overline W\bigr]+\E_{\overline W}\bigl[\FL^b_\gamma(h',\overline W;\cM_j,\phi_{\cM_j})\bigr]=\hat\upb^b_\gamma(h),
\end{align*}
where the inequality is Lemma~\ref{lem:bellman-excess}, applied to $\cM_j$, $\phi_{\cM_j}$ and $h'$, with $k$ equal to each value of $\overline W$. This proves~\eqref{eq:hat-upb-one-step}.

\smallskip\textit{Stop transition.} Otherwise, we have $\Trans(h,\cdot)=\delta_h$, so~\eqref{eq:hat-upb-one-step} holds with equality.
\end{proof}

\begin{lemma}[Initial value]\label{lem:hat-upb-initial}
We have $\hat\upb^b_\gamma(H^b_0)=\hat\upb^b_\gamma((\,))\leq\E[\hsc{\mathrm{RR},\Lambda_{\max}}(\gamma)]=\hsc{f}(\gamma)$.
\end{lemma}

\begin{proof}
Let $W^b_\gamma((\,);\cM_1,\phi_{\cM_1}),\ldots,W^b_\gamma((\,);\cM_n,\phi_{\cM_n}),\Lambda_1,\ldots,\Lambda_n$ be independent random variables with $\Lambda_j\sim\lambda_j=\lambda_{f_{\cM_j}}$ for $1\leq j\leq n$. For $0\leq j\leq n$, define
\[
Z_j:=\max\Bigl\{\hsc{\mathrm{RR},\Lambda_1}(\gamma),\ldots,\hsc{\mathrm{RR},\Lambda_j}(\gamma),W^b_\gamma((\,);\cM_{j+1},\phi_{\cM_{j+1}}),\ldots,W^b_\gamma((\,);\cM_n,\phi_{\cM_n})\Bigr\},
\]
so that $\E[Z_0]=\hat\upb^b_\gamma((\,))$ and $\E[Z_n]=\E[\max_j\hsc{\mathrm{RR},\Lambda_j}(\gamma)]$. For $1\leq j\leq n$, the mechanism $\cM_j$ is $f_{\cM_j}$-DP w.r.t.\ $\phi_{\cM_j}$ for the symmetric tradeoff function $f_{\cM_j}$, and the maximum $\overline W_j$ of all random variables in the definition of $Z_j$ except $\hsc{\mathrm{RR},\Lambda_j}(\gamma)$ is independent of $W^b_\gamma((\,);\cM_j,\phi_{\cM_j})$ and of $\Lambda_j$. Hence Corollary~\ref{cor:randomized-empty}, applied to $\cM_j$ with $\overline W:=\overline W_j$, gives $\E[Z_{j-1}]\leq\E[Z_j]$. Chaining these inequalities for $j=1,\ldots,n$ gives $\hat\upb^b_\gamma((\,))\leq\E[Z_n]$. Since $l\mapsto\hsc{\mathrm{RR},l}(\gamma)$ is nondecreasing (Lemma~\ref{lem:rr}), we have $Z_n=\hsc{\mathrm{RR},\max_j\Lambda_j}(\gamma)$, and $\max_j\Lambda_j\sim\lambda_{\max}$. Hence $\hat\upb^b_\gamma((\,))\leq\E[\hsc{\mathrm{RR},\Lambda_{\max}}(\gamma)]$, which equals $\hsc{f}(\gamma)$ by Lemma~\ref{lem:grr}.
\end{proof}

\begin{corollary}[Expectation of $\hat\upb^b_\gamma(H^b_t)$]\label{cor:hat-upb-mean}
For every $t\in\N\cup\{0\}$, we have $\E[\hat\upb^b_\gamma(H^b_t)]\leq\hsc{f}(\gamma)$.
\end{corollary}

\begin{proof}
By Lemmas~\ref{lem:hat-upb-super} and~\ref{lem:supermartingale-mean}, $\E[\hat\upb^b_\gamma(H^b_t)]\leq\E[\hat\upb^b_\gamma(H^b_0)]$, and the right-hand side is at most $\hsc{f}(\gamma)$ by Lemma~\ref{lem:hat-upb-initial}.
\end{proof}

\subsection{Proof of Theorem~\ref{thm:parallel-comp-fixed-mechs}}\label{subsec:fixed-proof}
\begin{proof}[Proof of Theorem~\ref{thm:parallel-comp-fixed-mechs}]
By Lemma~\ref{lem:deterministic-suffice}, it suffices to show that $T(V^0,V^1)\geq f$ for the deterministic adversary $\cA$ fixed in Notation~\ref{not:fixed-adversary}, which is arbitrary. Since $f$ is symmetric (Lemma~\ref{lem:grr}), by Lemma~\ref{lem:symmetric-fdp-hs}, it suffices to show that $\HS_\gamma(V^b\Vert V^{1-b})\leq\hsc{f}(\gamma)$ for the order $\gamma\geq1$ and the secret bit $b\in\zo$ fixed in Notation~\ref{not:fixed-b-gamma}, which are arbitrary.

By Corollary~\ref{cor:hs-largest-fl}, $\HS_\gamma(V^b\Vert V^{1-b})\leq\E[\upb^b_\gamma(D^b)]$. If $\tau^b=\infty$, then $D^b$ is infinite, and $\upb^b_\gamma(D^b)=0$ by Definition~\ref{def:largest-fl}. Hence
\[
\E\bigl[\upb^b_\gamma(D^b)\bigr]=\E\bigl[\upb^b_\gamma(D^b)\,\mathbf 1\{\tau^b<\infty\}\bigr].
\]
By Lemma~\ref{lem:app-tau-measurable}, the events $\{\tau^b\leq t\}$, $t\in\N\cup\{0\}$, are measurable, and they form a nondecreasing sequence whose union is $\{\tau^b<\infty\}$. On the event $\{\tau^b\leq t\}$, we have $D^b=H^b_{\tau^b}=H^b_t$. Hence, for every $t$, since $\upb^b_\gamma\geq0$, by Lemma~\ref{lem:hat-upb-dominates} and Corollary~\ref{cor:hat-upb-mean},
\[
\E\bigl[\upb^b_\gamma(D^b)\,\mathbf 1\{\tau^b\leq t\}\bigr]=\E\bigl[\upb^b_\gamma(H^b_t)\,\mathbf 1\{\tau^b\leq t\}\bigr]\leq\E\bigl[\upb^b_\gamma(H^b_t)\bigr]\leq\E\bigl[\hat\upb^b_\gamma(H^b_t)\bigr]\leq\hsc{f}(\gamma).
\]
The random variables $\upb^b_\gamma(D^b)\,\mathbf 1\{\tau^b\leq t\}$ are nonnegative and nondecreasing in $t$, and they converge to $\upb^b_\gamma(D^b)\,\mathbf 1\{\tau^b<\infty\}$ as $t\to\infty$. By monotone convergence (Lemma~\ref{lem:convergence}),
\[
\HS_\gamma\bigl(V^b\Vert V^{1-b}\bigr)\leq\E\bigl[\upb^b_\gamma(D^b)\,\mathbf 1\{\tau^b<\infty\}\bigr]=\lim_{t\to\infty}\E\bigl[\upb^b_\gamma(D^b)\,\mathbf 1\{\tau^b\leq t\}\bigr]\leq\hsc{f}(\gamma).
\]
\end{proof}

\subsection{Lower bound}\label{subsec:fixed-lower-bound}
In this subsection, we show that the result of Theorem~\ref{thm:parallel-comp-fixed-mechs} is tight. Recall the generalized randomized response with level distribution $\lambda$ (Definition~\ref{def:grr}), which releases a privacy level $\Lambda\sim\lambda$ and the output $R^b_\Lambda$ of $\Lambda$-randomized response on the secret bit $b$ at once. The following mechanism is a 2-step version of it that releases $\Lambda$ and $R^b_\Lambda$ in response to two queries, instead of releasing both at once.\footnote{In this subsection, we assume that $[0,\infty]\cup\{-1,+1\}$ is a Borel subset of $\Univ$, so that the answers of this mechanism are messages.}

\begin{definition}[2-step generalized randomized response $\cM^{\mathrm{2GRR}}_\lambda$, verification function $\phi^{\mathrm{2GRR}}$ and creation message $c^{\mathrm{2GRR}}_\lambda$]\label{def:2grr}
Let $\lambda$ be a probability distribution on $[0,\infty]$. The \emph{2-step generalized randomized response} mechanism $\cM^{\mathrm{2GRR}}_\lambda$, with query set $\zo$, answer set $[0,\infty]\cup\{-1,+1\}\cup\{\varhalt\}$, and state space $[0,\infty]\cup\{-1,-2\}$, is defined as follows. Its initial state is $s=-1$. Upon receiving its first query $q$, regardless of its value, $\cM^{\mathrm{2GRR}}_\lambda$ samples $l\sim\lambda$, sets $s\leftarrow l$, and returns $l$ as the answer. Upon receiving its second query $q$, it returns a sample of $R^q_l$, i.e., the output of $l$-randomized response on input $q$, where $l\leftarrow s$ is its current state and sets its state $s\leftarrow-2$. Upon receiving a third query, it halts the communication, sending $\varhalt$. Note that $\cM^{\mathrm{2GRR}}_\lambda$ recognizes whether a query is the first, the second, or a later one from whether its current state is $-1$, in $[0,\infty]$, or $-2$, respectively. We define $\phi^{\mathrm{2GRR}}$ to accept a message sequence if and only if it consists of at most two pairs of bits, where the first pair, if it exists, equals $(0,0)$, while the second one, if it exists, can be an arbitrary pair in $\zo^2$. Finally, the creation message of $\cM^{\mathrm{2GRR}}_\lambda$ is $c^{\mathrm{2GRR}}_\lambda:=(\cM^{\mathrm{2GRR}}_\lambda,-1,f_{\mathrm{GRR},\lambda},\phi^{\mathrm{2GRR}})$.
\end{definition}

\begin{observation}[$\cM^{\mathrm{2GRR}}_\lambda$ is $f_{\mathrm{GRR},\lambda}$-DP]\label{obs:2grr-dp}
For every probability distribution $\lambda$ on $[0,\infty]$, the mechanism $\cM^{\mathrm{2GRR}}_\lambda$ in Definition~\ref{def:2grr} is $f_{\mathrm{GRR},\lambda}$-DP w.r.t.\ $\phi^{\mathrm{2GRR}}$, i.e., the creation message $c^{\mathrm{2GRR}}_\lambda$ claims a correct guarantee. In particular, for every symmetric tradeoff function $f'$, the mechanism $\cM^{\mathrm{2GRR}}_{\lambda_{f'}}$ is $f'$-DP w.r.t.\ $\phi^{\mathrm{2GRR}}$, since $f_{\mathrm{GRR},\lambda_{f'}}=f'$ (Theorem~\ref{thm:grr-representation}).
\end{observation}

\begin{proof}
Let $\cM:=\cM^{\mathrm{2GRR}}_\lambda$ and $\phi_\cM=\phi^{\mathrm{2GRR}}$ for short. For every deterministic adversary $\cB$, denote by $V_\cB'$ its view in the interaction with $\V[\phi_\cM]\circstar\I(b')\circstar\cM$ for each $b'\in \zo$. To prove $\cM$ is $f_{\mathrm{GRR},\lambda}$-DP w.r.t. $\phi_\cM$, by Lemma~\ref{lem:deterministic-suffice}, we must show that $T(V^{b'}_\cB, V^{1-b'}_\cB)\geq f_{\mathrm{GRR},\lambda}$ for every deterministic adversary $\cB$ and $b'\in \zo$. Fix such $\cB$. By Remark~\ref{rem:deterministic-view}, the view of $\cB$ is the transcript of exchanged messages. Since $f_{\mathrm{GRR},\lambda}$ is symmetric (Lemma~\ref{lem:grr}), by Lemma~\ref{lem:symmetric-fdp-hs}, it suffices to show that $\HS_\gamma(V_\cB^{b'}\Vert V_\cB^{1-b'})\leq\hsc{\mathrm{GRR},\lambda}(\gamma)$ for every $\gamma\geq1$ and $b'\in\zo$. Fix $\gamma\geq1$ and $b'\in\zo$. 

Let $m_1$ be the first message of $\cB$, which does not depend on $b'$. If $m_1\neq(0,0)$, then $m_1$ is rejected, $V_\cB^{b'}=V_\cB^{1-b'}=(m_1,\varhalt)$, and $\HS_\gamma(V_\cB^{b'}\Vert V_\cB^{1-b'})=0$. Suppose $m_1=(0,0)$. The identifier forwards $0$, and $\cM$ answers with a level $\Lambda\sim\lambda$, for both values of the secret bit. Since $\cB$ is deterministic, its second message is $g(\Lambda)$ for a measurable function $g$ (Remark~\ref{rem:deterministic-view}). Let $A^{b'}$ be the answer to this message. If $g(\Lambda)=(q_0,q_1)\in\zo^2$, then the sequence $(m_1,g(\Lambda))$ is $\phi_\cM$-valid, the identifier forwards $q_{b'}$, and $A^{b'}$ is the output of $\Lambda$-randomized response on $q_{b'}$; the next message of $\cB$ is then a third message, which $\phi_\cM$ rejects, so the communication halts with the answer $\varhalt$. Otherwise, $g(\Lambda)$ is rejected, and $A^{b'}=\varhalt$. Hence, $V_\cB^{b'}$ consists of $m_1$, $\Lambda$, $g(\Lambda)$ and $A^{b'}$, followed, if $A^{b'}\neq\varhalt$, by the third message of $\cB$, which is a measurable function of $(\Lambda,A^{b'})$, and the answer $\varhalt$. Therefore, $V_\cB^{b'}$ and $(\Lambda,A^{b'})$ are images of each other under measurable functions that do not depend on $b'$, and, by Lemma~\ref{lem:hs-post},
\[
\HS_\gamma\bigl(V_\cB^{b'}\Vert V_\cB^{1-b'}\bigr)=\HS_\gamma\bigl((\Lambda,A^{b'})\Vert(\Lambda,A^{1-b'})\bigr).
\]
The level $\Lambda$ has the distribution $\lambda$ for both values of the secret bit, and $A^{b'}$ takes values in the finite set $\{-1,+1,\varhalt\}$. Hence, by Lemma~\ref{lem:hs-conditioning},
\[
\HS_\gamma\bigl(V_\cB^{b'}\Vert V_\cB^{1-b'}\bigr)=\E_{l\sim\lambda}\Bigl[\HS_\gamma\bigl((A^{b'}\mid\Lambda=l)\Vert(A^{1-b'}\mid\Lambda=l)\bigr)\Bigr].
\]
Fix $l\in[0,\infty]$. If $g(l)\notin\zo^2$, then $(A^{b'}\mid\Lambda=l)$ and $(A^{1-b'}\mid\Lambda=l)$ both equal $\varhalt$. If $g(l)=(q,q)$ for some $q\in\zo$, then both have the distribution $\rho^q_l$. In both cases, the divergence is $0$. If $g(l)=(0,1)$, then $(A^{b''}\mid\Lambda=l)$ has the distribution $\rho^{b''}_l$ for $b''\in\zo$, and if $g(l)=(1,0)$, then it has the distribution $\rho^{1-b''}_l$. In both cases, the divergence is $\hsc{\mathrm{RR},l}(\gamma)$ by Lemma~\ref{lem:rr}. Hence, the divergence is at most $\hsc{\mathrm{RR},l}(\gamma)$ for every $l$, and, by Lemma~\ref{lem:grr},
\[
\HS_\gamma\bigl(V_\cB^{b'}\Vert V_\cB^{1-b'}\bigr)\leq\E_{\Lambda\sim\lambda}\bigl[\hsc{\mathrm{RR},\Lambda}(\gamma)\bigr]=\hsc{\mathrm{GRR},\lambda}(\gamma).
\]
The second claim follows from the first one, since $f_{\mathrm{GRR},\lambda_{f'}}=f'$ by Theorem~\ref{thm:grr-representation}.
\end{proof}

The following theorem shows that, for all symmetric tradeoff functions $f_1,\ldots,f_n$, there exist mechanisms $\cM_1,\ldots,\cM_n$ such that every $\cM_j$ is $f_j$-DP and the concurrent parallel composition of these mechanisms attains exactly the bound given by Theorem~\ref{thm:parallel-comp-fixed-mechs}. Therefore, any composition theorem that only uses the privacy guarantees of the composed mechanisms, and not their internal design, cannot do better than $f_{\mathrm{GRR},\lambda_{\max}}$.

\begin{theorem}[Lower bound]\label{thm:lower-bound}
Let $n\in\N$, and let $f_1,\ldots,f_n$ be symmetric tradeoff functions. For every $1\leq j\leq n$, let $\lambda_j:=\lambda_{f_j}$ be the privacy-level distribution of $f_j$, and let $c_j:=c^{\mathrm{2GRR}}_{\lambda_j}$ be the creation message of $\cM^{\mathrm{2GRR}}_{\lambda_j}$, as defined in Definition~\ref{def:2grr}. Let $\lambda_{\max}$ be the distribution of the random variable $\Lambda_{\max}:=\max_{1\leq j\leq n}\Lambda_j$, where $\Lambda_1,\ldots,\Lambda_n$ are independent and $\Lambda_j\sim\lambda_j$. Then there exists a deterministic adversary $\cA^*$ interacting with $\V[\phi^{c_1,\ldots,c_n}_{\mathrm{par}}]\circstar\I(b')\circstar\extconcomp$, for $b'\in\zo$, such that its view, denoted by $V^{b'}_{\cA^*}$, satisfies
\[
T\bigl(V^0_{\cA^*},V^1_{\cA^*}\bigr)=T\bigl(V^1_{\cA^*},V^0_{\cA^*}\bigr)=f_{\mathrm{GRR},\lambda_{\max}}.
\]
\end{theorem}

\begin{proof}
By Observation~\ref{obs:2grr-dp} and Theorem~\ref{thm:grr-representation}, $\cM^{\mathrm{2GRR}}_{\lambda_j}$ is $f_j$-DP w.r.t.\ $\phi^{\mathrm{2GRR}}$, and the creation message $c_j$ claims the tradeoff function $f_{\mathrm{GRR},\lambda_j}=f_j$. We define the adversary $\cA^*$ to first send the creation pairs $(c_1,c_1),\ldots,(c_n,c_n)$. Then, for $j=1,\ldots,n$, it sends the query pair $((0,j),(0,j))$, which assigns the diagonal pair $(0,0)$ to the $j$-th created mechanism, and it receives the answers $l_1,\ldots,l_n$. Then it sends $((0,j^*),(1,j^*))$, which assigns the nondiagonal pair $(0,1)$ to the $j^*$-th created mechanism, where $j^*$ is the smallest index with $l_{j^*}=\max_jl_j$. Finally, it sends $\mhalt$, so that $\V[\phi^{c_1,\ldots,c_n}_{\mathrm{par}}]\circstar\I(b')\circstar\extconcomp$ halts the communication. It is straightforward to see that, before $\cA^*$ sends $\mhalt$, every prefix of the sequence of messages sent by $\cA^*$ is $\phi^{c_1,\ldots,c_n}_{\mathrm{par}}$-valid, and thus $\phi^{c_1,\ldots,c_n}_{\mathrm{par}}$ does not halt the communication earlier.

For $b'\in\zo$, suppose that $\cA^*$ interacts with $\V[\phi^{c_1,\ldots,c_n}_{\mathrm{par}}]\circstar\I(b')\circstar\extconcomp$. The first $n$ creation pairs are answered with $\top$; the answers $\Lambda_1,\ldots,\Lambda_n$ to the next pairs $((0,j),(0,j))$ are independent with $\Lambda_j\sim\lambda_j$; conditioned on $(\Lambda_1,\ldots,\Lambda_n)$, the answer $R^{b'}_{\Lambda_{j^*}}$ to $((0,j^*),(1,j^*))$, for which $b'$ is sent to the $j^*$-th created mechanism, is distributed as $\rho^{b'}_{\Lambda_{j^*}}=\rho^{b'}_{\max_j\Lambda_j}$, which is the randomized response distribution defined in Section~\ref{subsec:prelim-grr}; and the answer to the last message $\mhalt$ is $\varhalt$. Since $\cA^*$ is deterministic, its view $V^{b'}_{\cA^*}$ is the transcript of exchanged messages (Remark~\ref{rem:deterministic-view}), i.e.,
\begin{align*}
V^{b'}_{\cA^*}={}&((c_1,c_1),\top)\cdots((c_n,c_n),\top)\cdot(((0,1),(0,1)),\Lambda_1)\cdots(((0,n),(0,n)),\Lambda_n)\\
&\cdot\bigl(((0,j^*),(1,j^*)),R^{b'}_{\Lambda_{j^*}}\bigr)\cdot(\mhalt,\varhalt),
\end{align*}
where $j^*$ is a function of $(\Lambda_1,\ldots,\Lambda_n)$. Since $j^*$ and the deterministic entries of the view are functions of $(\Lambda_1,\ldots,\Lambda_n)$, the view $V^{b'}_{\cA^*}$ and the tuple $(\Lambda_1,\ldots,\Lambda_n,R^{b'}_{\Lambda_{j^*}})$ are images of each other under measurable functions that do not depend on $b'$. Moreover, $\Lambda_{j^*}=\max_j\Lambda_j=:\Lambda_{\max}\sim\lambda_{\max}$. Hence, for every $\gamma'>0$,
\begin{align*}
\HS_{\gamma'}\bigl(V^1_{\cA^*}\Vert V^0_{\cA^*}\bigr)&=\HS_{\gamma'}\bigl((\Lambda_1,\ldots,\Lambda_n,R^1_{\Lambda_{\max}})\Vert(\Lambda_1,\ldots,\Lambda_n,R^0_{\Lambda_{\max}})\bigr)&&\text{by Lemma~\ref{lem:hs-post}}\\
&=\E_{\Lambda_1,\ldots,\Lambda_n}\bigl[\HS_{\gamma'}\bigl(R^1_{\Lambda_{\max}}\Vert R^0_{\Lambda_{\max}}\bigr)\bigr]&&\text{by Lemma~\ref{lem:hs-conditioning}}\\
&=\E_{\Lambda_{\max}}\bigl[\HS_{\gamma'}\bigl(R^1_{\Lambda_{\max}}\Vert R^0_{\Lambda_{\max}}\bigr)\bigr]&&\text{}\\
&=\HS_{\gamma'}\bigl((\Lambda_{\max},R^1_{\Lambda_{\max}})\Vert(\Lambda_{\max},R^0_{\Lambda_{\max}})\bigr)&&\text{by Lemma~\ref{lem:hs-conditioning}}\\
&=\hsc{f_{\mathrm{GRR},\lambda_{\max}}}(\gamma')&&\text{by Notation~\ref{not:grr}}\\
& &&\text{and Observation~\ref{obs:hs-curve}},
\end{align*}
where the second equality applies Lemma~\ref{lem:hs-conditioning} with the common part $(\Lambda_1,\ldots,\Lambda_n)$, the third one holds since the term inside the expectation only depends on $\Lambda_{\max}$, and the fourth one applies Lemma~\ref{lem:hs-conditioning} with the common part $\Lambda_{\max}$. In the last equality, we used that $(\Lambda_{\max},R^{b'}_{\Lambda_{\max}})\sim\mu^{b'}_{\mathrm{GRR},\lambda_{\max}}$ (Notation~\ref{not:grr}) and that $\HS_{\gamma'}(\mu^1_{\mathrm{GRR},\lambda_{\max}}\Vert\mu^0_{\mathrm{GRR},\lambda_{\max}})=\hsc{T(\mu^0_{\mathrm{GRR},\lambda_{\max}},\mu^1_{\mathrm{GRR},\lambda_{\max}})}(\gamma')$ (Observation~\ref{obs:hs-curve}~\ref{it:hsc-hs}).
Reformulating the left-hand side by $\hsc{T(V^0_{\cA^*},V^1_{\cA^*})}$ using Observation~\ref{obs:hs-curve}~\ref{it:hsc-hs}, we have
\[
\hsc{T(V^0_{\cA^*},V^1_{\cA^*})}(\gamma')=\hsc{f_{\mathrm{GRR},\lambda_{\max}}}(\gamma')\qquad\text{for every }\gamma'>0.
\]
By Lemma~\ref{lem:fdp-hs}, a tradeoff function is determined by its hockey-stick curve on $(0,\infty)$, so $T(V^0_{\cA^*},V^1_{\cA^*})=f_{\mathrm{GRR},\lambda_{\max}}$. Finally, by Lemma~\ref{lem:inverse} and since $f_{\mathrm{GRR},\lambda_{\max}}$ is symmetric (Lemma~\ref{lem:grr}), $T(V^1_{\cA^*},V^0_{\cA^*})=T(V^0_{\cA^*},V^1_{\cA^*})^{-1}=f_{\mathrm{GRR},\lambda_{\max}}^{-1}=f_{\mathrm{GRR},\lambda_{\max}}$.

\end{proof}
\section{Concurrent Parallel Composition of Adaptively Created Mechanisms}\label{sec:parallel-adaptive}
In Section~\ref{sec:parallel-fixed}, the created mechanisms and their privacy guarantees were fixed in advance. In this section, we consider scenarios in which the created mechanisms and their privacy guarantees are not known in advance, and the adversary adaptively creates new mechanisms over time. This is the setting studied by Henzinger, Safavi and Vadhan~\cite{henzinger2026concurrent}. They only considered created mechanisms $\cM$ with guarantees $f_{\eps_\cM,\delta_\cM}$, i.e., $(\eps_\cM,\delta_\cM)$-DP mechanisms, while we allow arbitrary symmetric tradeoff functions $f_\cM$. As in Section~\ref{sec:parallel-fixed}, we model the composition by a verification function $\phi$ for $\extconcomp$. We do not change Conditions~\ref{it:phi-fixed-i} and~\ref{it:phi-fixed-ii} of Definition~\ref{def:ver-func-parallel-fixed-mechs}: $\phi$ rejects every sequence that is not suitable, and every sequence in which nondiagonal pairs are assigned to more than one created mechanism. However, we replace Condition~\ref{it:phi-fixed-iii}, which fixes the created mechanisms, by a condition on the tradeoff functions $f_\cM$ of the created mechanisms $\cM$, which ensures that the composition is $f$-DP for a given symmetric tradeoff function $f$.

Our new condition is inspired by Theorem~\ref{thm:parallel-comp-fixed-mechs}. There, we showed that the concurrent parallel composition of fixed mechanisms $\cM_1,\ldots,\cM_n$ with privacy guarantees $f_{\cM_1},\ldots,f_{\cM_n}$ is $f_{\mathrm{GRR},\lambda_{\max}}$-DP. Here, $\lambda_{\max}$ is the distribution of $\Lambda_{\max}:=\max_{1\leq j\leq n}\Lambda_{f_{\cM_j}}$, where $\Lambda_{f_{\cM_1}},\ldots,\Lambda_{f_{\cM_n}}$ are independent privacy levels with $\Lambda_{f_{\cM_j}}\sim\lambda_{f_{\cM_j}}$. Now let $f$ be a symmetric tradeoff function. The tradeoff function $f_{\mathrm{GRR},\lambda_{\max}}$ is symmetric (Lemma~\ref{lem:grr}), and its privacy-level distribution is $\lambda_{\max}$ (Theorem~\ref{thm:level-unique}). Hence, if $\Lambda_f$ is stochastically larger than or equal to $\Lambda_{\max}$ (Definition~\ref{def:stochastic-order}), then $f_{\mathrm{GRR},\lambda_{\max}}\geq f$ by Corollary~\ref{cor:stochastic-order}, so this composition is also $f$-DP. Inspired by this, for adaptively created mechanisms, we require $\Lambda_f$ to be stochastically larger than or equal to $\max_\cM\Lambda_{f_\cM}$, where the maximum is taken over independent privacy levels $\Lambda_{f_\cM}\sim\lambda_{f_\cM}$ of the mechanisms $\cM$ created so far. Recall that $F_{f'}$ denotes the cumulative distribution function of $\Lambda_{f'}$ (Definitions~\ref{def:cdf} and~\ref{def:level-of-f}). Since $\Pr[\max_\cM\Lambda_{f_\cM}\leq x]=\prod_\cM F_{f_\cM}(x)$ for every $x\in[0,\infty)$, this condition is equivalent to
\begin{equation}\label{eq:cond-lev}
\prod_\cM F_{f_\cM}(x)\geq F_f(x)\qquad\text{for every }x\in[0,\infty).
\end{equation}

\begin{definition}[$\phi^f_{\mathrm{par},\mathrm{ad}}$]\label{def:ver-func-lev}
Let $f$ be a symmetric tradeoff function. For every $t\in\N$, the verification function $\phi^f_{\mathrm{par},\mathrm{ad}}$ accepts a message sequence $m_1,\ldots,m_t$ if and only if all of the following conditions hold:
\begin{enumerate}[label=(\roman*),left=0pt]
    \item \label{it:phi-lev-i} The sequence $m_1,\ldots,m_t$ is suitable.
    \item \label{it:phi-lev-ii} Pairs $(q_0,q_1)$ with $q_0\neq q_1$ are assigned to at most one created mechanism, as in Condition~\ref{it:phi-fixed-ii} of Definition~\ref{def:ver-func-parallel-fixed-mechs}.
    \item \label{it:phi-lev-iii} For every mechanism $\cM$ created in $m_1,\ldots,m_t$, the tradeoff function $f_\cM$ associated with $\cM$ at its creation is symmetric, and the privacy level $\Lambda_f$ is stochastically larger than or equal to $\max_\cM\Lambda_{f_\cM}$, where the maximum is taken over independent privacy levels $\Lambda_{f_\cM}\sim\lambda_{f_\cM}$ of all mechanisms $\cM$ created in $m_1,\ldots,m_t$. Equivalently,~\eqref{eq:cond-lev} holds.
\end{enumerate}
\end{definition}

In this section, we show the following.

\begin{theorem}\label{thm:parallel-lev}
Let $f$ be a symmetric tradeoff function. Then the $\phi^f_{\mathrm{par},\mathrm{ad}}$-concurrent composition of CMs is $f$-DP. In other words, the concurrent parallel composition of CMs---where the created mechanisms with their symmetric privacy guarantees, the pairs assigned to them, and the mechanism receiving nondiagonal pairs are all chosen adaptively---is $f$-DP, under the assumption that, after every creation, $\Lambda_f$ is stochastically larger than or equal to the maximum of the independent privacy levels of the mechanisms created so far.
\end{theorem}

\paragraph{Organization.}
The proof formalizes the proof sketch of Theorem~\ref{thm:informal-adaptive} in Section~\ref{subsec:intro-overview}. In Subsection~\ref{subsec:adaptive-remaining}, we define the remaining privacy level and prove its properties~\ref{it:in-R1} and~\ref{it:in-R2}. In Subsection~\ref{subsec:adaptive-hat-upb}, we reprove the lemmas of Subsection~\ref{subsec:fixed-supermartingale} for the new definition of $\hat\upb^b_\gamma$. In Subsection~\ref{subsec:adaptive-proof-lev}, we prove Theorem~\ref{thm:parallel-lev}, and in Subsection~\ref{subsec:adaptive-hsv}, we prove the statement of Henzinger et al.

\subsection{The remaining privacy level}\label{subsec:adaptive-remaining}

\begin{notation}[Fixed $f$ and $\phi$]\label{not:adaptive-fixed}
Until the end of Subsection~\ref{subsec:adaptive-proof-lev}, we fix a symmetric tradeoff function $f$ and let $\phi:=\phi^f_{\mathrm{par},\mathrm{ad}}$. As in Notation~\ref{not:history-set}, we denote by $\mathcal H_\phi$ the set of histories of $\extconcomp$ with $\phi$, and, for $h\in\mathcal H_\phi$, by $\mechs(h)$ the set of the mechanisms created in $h$ (Definition~\ref{def:created-mechanisms}). For $\cM\in\mechs(h)$, we denote by $f_\cM$ and $\phi_\cM$ the tradeoff function and the verification function in the creation message of $\cM$. Since the sequence of messages in $h$ is $\phi$-valid, these tradeoff functions are symmetric, and, by~\eqref{eq:cond-lev},
\begin{equation}\label{eq:cond-lev-h}
P_h(x):=\prod_{\cM\in\mechs(h)}F_{f_\cM}(x)\geq F_f(x)\qquad\text{for every }x\in[0,\infty),
\end{equation}
where the empty product is $1$.
\end{notation}

We first define the operation $(\cdot)^\uparrow$ and show its properties.

\begin{lemma}[Smallest nondecreasing right-continuous upper bound]\label{lem:envelope}
Let $g:[0,\infty)\to[0,1]$. For $x\in[0,\infty)$, let
\[
\bar g(x):=\sup_{x'\in[0,x]}g(x')\qquad\text{and}\qquad g^\uparrow(x):=\lim_{x''\downarrow x}\bar g(x'').
\]
Then the following hold.
\begin{enumerate}[label=(\roman*)]
    \item \label{it:env-basic} The function $g^\uparrow$ is well defined, nondecreasing and right-continuous, it takes values in $[0,1]$, and $g^\uparrow\geq g$.
    \item \label{it:env-min} Every nondecreasing right-continuous function $g':[0,\infty)\to\R$ with $g'\geq g$ satisfies $g'\geq g^\uparrow$.
    \item \label{it:env-id} If $g$ is nondecreasing and right-continuous, then $g^\uparrow=g$.
\end{enumerate}
\end{lemma}

\begin{proof}
For~\ref{it:env-basic}, since $g$ takes values in $[0,1]$, so does $\bar g$. Moreover, $\bar g$ is nondecreasing: if $x_1\leq x_2$, then the supremum defining $\bar g(x_2)$ is taken over the larger set $[0,x_2]\supseteq[0,x_1]$. Let $x\in[0,\infty)$. The values $\bar g(x'')$ for $x''>x$ are bounded from below by $\bar g(x)$, and they do not increase as $x''$ decreases to $x$. Hence their limit as $x''\downarrow x$ exists and equals their infimum, i.e.,
\begin{equation}\label{eq:env-inf}
g^\uparrow(x)=\inf_{x''>x}\bar g(x'')\in[0,1].
\end{equation}
For every $x''>x$, we have $\bar g(x'')\geq\bar g(x)$, since $\bar g$ is nondecreasing, and $\bar g(x)\geq g(x)$, since $x$ belongs to the set $[0,x]$ over which the supremum defining $\bar g(x)$ is taken. Taking the infimum over $x''>x$ in~\eqref{eq:env-inf} gives $g^\uparrow(x)\geq\bar g(x)\geq g(x)$. Next, $g^\uparrow$ is nondecreasing: if $x_1\leq x_2$, then every $x''>x_2$ also satisfies $x''>x_1$, so the infimum in~\eqref{eq:env-inf} for $x_1$ is taken over a larger set than for $x_2$, and hence $g^\uparrow(x_1)\leq g^\uparrow(x_2)$. For the right-continuity, let $x\in[0,\infty)$ and $\eta>0$. By~\eqref{eq:env-inf} and the definition of the infimum, there is $x''>x$ with $\bar g(x'')\leq g^\uparrow(x)+\eta$. Let $\tilde x\in(x,x'')$. Since $x''>\tilde x$,~\eqref{eq:env-inf} for $\tilde x$ gives $g^\uparrow(\tilde x)\leq\bar g(x'')$. Together with the monotonicity of $g^\uparrow$, we get $g^\uparrow(x)\leq g^\uparrow(\tilde x)\leq g^\uparrow(x)+\eta$ for every $\tilde x\in(x,x'')$. Since $\eta>0$ is arbitrary, $\lim_{\tilde x\downarrow x}g^\uparrow(\tilde x)=g^\uparrow(x)$.

For~\ref{it:env-min}, let $g'$ be as in the statement, and let $x\in[0,\infty)$ and $x''>x$. For every $x'\in[0,x'']$, we have $g'(x'')\geq g'(x')\geq g(x')$, since $g'$ is nondecreasing and $g'\geq g$. Taking the supremum over $x'\in[0,x'']$ gives $g'(x'')\geq\bar g(x'')$. Letting $x''\downarrow x$, the left-hand side converges to $g'(x)$, since $g'$ is right-continuous, and the right-hand side converges to $g^\uparrow(x)$. Hence $g'(x)\geq g^\uparrow(x)$.

For~\ref{it:env-id}, Part~\ref{it:env-min} with $g':=g$ gives $g\geq g^\uparrow$, and Part~\ref{it:env-basic} gives $g^\uparrow\geq g$.
\end{proof}

We now show that the function $\widetilde F_h$ of the proof sketch in Section~\ref{subsec:intro-overview} is well defined, and that $\widetilde F_h^\uparrow$ is a cumulative distribution function.

\begin{lemma}[$\widetilde F_h^\uparrow$ is a cumulative distribution function]\label{lem:tilde-F}
Let $h\in\mathcal H_\phi$, and let $P_h$ be as in~\eqref{eq:cond-lev-h}. For $x\in[0,\infty)$, let $\widetilde F_h(x):=F_f(x)/P_h(x)$ if $F_f(x)>0$, and $\widetilde F_h(x):=0$ otherwise. Then $\widetilde F_h$ is a well-defined function from $[0,\infty)$ to $[0,1]$, and $\widetilde F_h^\uparrow$ is nondecreasing, right-continuous and takes values in $[0,1]$. In particular, $\widetilde F_h^\uparrow$ is the cumulative distribution function of exactly one probability distribution on $[0,\infty]$.
\end{lemma}

\begin{proof}
Let $x\in[0,\infty)$. If $F_f(x)>0$, then $P_h(x)\geq F_f(x)>0$ by~\eqref{eq:cond-lev-h}, so $\widetilde F_h(x)=F_f(x)/P_h(x)$ is well defined and lies in $(0,1]$. Otherwise, $\widetilde F_h(x)=0$. Hence $\widetilde F_h$ is a function from $[0,\infty)$ to $[0,1]$, and Lemma~\ref{lem:envelope}~\ref{it:env-basic} shows that $\widetilde F_h^\uparrow$ is nondecreasing, right-continuous and takes values in $[0,1]$. The last claim follows from Lemma~\ref{lem:cdf}.
\end{proof}

\begin{definition}[Remaining privacy level $\Lambda^{\mathrm{rem}}_h$]\label{def:remaining-level}
Let $h\in\mathcal H_\phi$, and let $\widetilde F_h$ be as in Lemma~\ref{lem:tilde-F}. We define $F^{\mathrm{rem}}_h:=\widetilde F_h^\uparrow$, and we denote by $\lambda^{\mathrm{rem}}_h$ the probability distribution on $[0,\infty]$ with the cumulative distribution function $F^{\mathrm{rem}}_h$ (Lemma~\ref{lem:tilde-F}). We call a random variable $\Lambda^{\mathrm{rem}}_h\sim\lambda^{\mathrm{rem}}_h$ the \emph{remaining privacy level} after $h$.
\end{definition}

The next lemma shows the properties~\ref{it:in-R1} and~\ref{it:in-R2} of the proof sketch in Section~\ref{subsec:intro-overview}.

\begin{lemma}[Properties of the remaining privacy level]\label{lem:remaining-level}
The following hold.
\begin{enumerate}[label=(\roman*)]
    \item \label{it:rl-empty} $F^{\mathrm{rem}}_{(\,)}=F_f$, and hence $\lambda^{\mathrm{rem}}_{(\,)}=\lambda_f$.
    \item \label{it:rl-step} Let $h\in\mathcal H_\phi$, and let $h':=h\cdot((c,c),\top)\in\mathcal H_\phi$ for a creation pair $(c,c)$ that creates a mechanism $\cM$. Then $F_{f_\cM}\cdot F^{\mathrm{rem}}_{h'}\geq F^{\mathrm{rem}}_h$ on $[0,\infty)$.
\end{enumerate}
\end{lemma}

\begin{proof}
For~\ref{it:rl-empty}, we have $\mechs((\,))=\emptyset$, so $P_{(\,)}=1$, and hence $\widetilde F_{(\,)}=F_f$. The function $F_f$ is the cumulative distribution function of $\lambda_f$ (Definition~\ref{def:level-of-f}), so it is nondecreasing and right-continuous by Lemma~\ref{lem:cdf}. Hence $F^{\mathrm{rem}}_{(\,)}=F_f^\uparrow=F_f$ by Lemma~\ref{lem:envelope}~\ref{it:env-id}. Since both $\lambda^{\mathrm{rem}}_{(\,)}$ and $\lambda_f$ have the cumulative distribution function $F_f$, they are equal by the uniqueness in Lemma~\ref{lem:cdf}.

For~\ref{it:rl-step}, the mechanisms created in $h'$ are the mechanisms created in $h$ together with $\cM$, so $P_{h'}=F_{f_\cM}\cdot P_h$. We first show $F_{f_\cM}\cdot\widetilde F_{h'}=\widetilde F_h$. Let $x\in[0,\infty)$. If $F_f(x)>0$, then $P_{h'}(x)>0$ and $P_h(x)>0$ by~\eqref{eq:cond-lev-h}, so $F_{f_\cM}(x)\widetilde F_{h'}(x)=F_{f_\cM}(x)F_f(x)/(F_{f_\cM}(x)P_h(x))=F_f(x)/P_h(x)=\widetilde F_h(x)$. If $F_f(x)=0$, then $\widetilde F_{h'}(x)=\widetilde F_h(x)=0$. Next, $F^{\mathrm{rem}}_{h'}=\widetilde F_{h'}^\uparrow\geq\widetilde F_{h'}$ by Lemma~\ref{lem:envelope}~\ref{it:env-basic}, and $F_{f_\cM}\geq0$, so
\[
F_{f_\cM}\cdot F^{\mathrm{rem}}_{h'}\geq F_{f_\cM}\cdot\widetilde F_{h'}=\widetilde F_h.
\]
The function $F_{f_\cM}$ is nondecreasing and right-continuous by Lemma~\ref{lem:cdf}, since it is the cumulative distribution function of $\lambda_{f_\cM}$, and so is $F^{\mathrm{rem}}_{h'}$ by Lemma~\ref{lem:tilde-F}. Both functions are nonnegative, so their product $F_{f_\cM}\cdot F^{\mathrm{rem}}_{h'}$ is nondecreasing and right-continuous as well. Hence Lemma~\ref{lem:envelope}~\ref{it:env-min}, applied with $g:=\widetilde F_h$ and $g':=F_{f_\cM}\cdot F^{\mathrm{rem}}_{h'}$, gives $F_{f_\cM}\cdot F^{\mathrm{rem}}_{h'}\geq\widetilde F_h^\uparrow=F^{\mathrm{rem}}_h$.
\end{proof}

\subsection{The upper bound \texorpdfstring{$\hat\upb^b_\gamma$}{hat-u} with a remaining privacy level}\label{subsec:adaptive-hat-upb}

\begin{notation}[Reusing Section~\ref{sec:parallel-fixed}]\label{not:adaptive-reuse}
Until the end of Subsection~\ref{subsec:adaptive-proof-lev}, in addition to $f$ and $\phi=\phi^f_{\mathrm{par},\mathrm{ad}}$ of Notation~\ref{not:adaptive-fixed}, we fix a deterministic adversary $\cA$, $b\in\zo$ and $\gamma\geq1$. We use the notation of Subsections~\ref{subsec:fixed-notation}--\ref{subsec:fixed-randomized-loss}, as well as Definition~\ref{def:largest-fl}, with the new definition $\phi=\phi^f_{\mathrm{par},\mathrm{ad}}$ instead of $\phi=\phi^{c_1,\ldots,c_n}_{\mathrm{par}}$ in Section~\ref{sec:parallel-fixed}. All definitions and results of Subsections~\ref{subsec:fixed-notation}--\ref{subsec:fixed-randomized-loss}, as well as Definition~\ref{def:largest-fl} and Corollary~\ref{cor:hs-largest-fl}, hold verbatim, since they only use that $\phi$ satisfies Conditions~\ref{it:phi-lev-i} and~\ref{it:phi-lev-ii}. Where they use Condition~\ref{it:phi-fixed-ii} of Definition~\ref{def:ver-func-parallel-fixed-mechs}, e.g., in the proof of Lemma~\ref{lem:simulation-adversary}, Condition~\ref{it:phi-lev-ii} of Definition~\ref{def:ver-func-lev} takes its place; the two conditions coincide. The measurability statements of Appendix~\ref{app:fixed-measurability} that they use hold for $\phi$ by Appendix~\ref{app:parallel-adaptive}. In particular, $H^b_0,H^b_1,\ldots$ are the truncated histories, and $\Trans$ is the kernel of their transitions (Observation~\ref{obs:transitions}): after a history $h\in\mathcal H_\phi$ that does not end with the answer $\varhalt$, if the next message $\nextQ(h)$ is a $\phi$-admissible creation pair, then the next history is $h\cdot(\nextQ(h),\top)$ (creation transition); if $\nextQ(h)$ is a $\phi$-admissible diagonal pair assigned to a created mechanism, then the next history is $h\cdot(\nextQ(h),a)$ for a random answer $a$ of this mechanism (query transition); and otherwise the history does not change (stop transition).
\end{notation}

\begin{definition}[Function $\hat\upb^b_\gamma(h)$ with a remaining privacy level]\label{def:hat-upb-adaptive}
For $h\in\mathcal H_\phi$, define
\[
\hat\upb^b_\gamma(h):=\E\Bigl[\max\Bigl\{\max_{\cM\in\mechs(h)}W^b_\gamma\bigl(\pi_\cM(h);\cM,\phi_\cM\bigr),\,\hsc{\mathrm{RR},\Lambda^{\mathrm{rem}}_h}(\gamma)\Bigr\}\Bigr],
\]
where $\Lambda^{\mathrm{rem}}_h\sim\lambda^{\mathrm{rem}}_h$ (Definition~\ref{def:remaining-level}), the maximum of the empty set is $0$, and the expectation is over the random variables in the maximum, which are independent. In Subsections~\ref{subsec:adaptive-hat-upb} and~\ref{subsec:adaptive-proof-lev}, $\hat\upb^b_\gamma$ denotes this function and not the function of Definition~\ref{def:hat-upb}.
\end{definition}

\begin{lemma}[$\hat\upb^b_\gamma$ upper bounds $\upb^b_\gamma$]\label{lem:hat-upb-adaptive-dominates}
For every $h\in\mathcal H_\phi$, we have $\upb^b_\gamma(h)\leq\hat\upb^b_\gamma(h)\leq1$.
\end{lemma}

\begin{proof}
For every $\cM\in\mechs(h)$, the maximum in Definition~\ref{def:hat-upb-adaptive} is at least $W^b_\gamma(\pi_\cM(h);\cM,\phi_\cM)$. Hence, by Definition~\ref{def:randomized-excess}, $\hat\upb^b_\gamma(h)\geq\FL^b_\gamma(\pi_\cM(h);\cM,\phi_\cM)$. Taking the maximum over $\cM\in\mechs(h)$ gives $\upb^b_\gamma(h)\leq\hat\upb^b_\gamma(h)$, which also holds if $\mechs(h)=\emptyset$, since $\hsc{\mathrm{RR},\Lambda^{\mathrm{rem}}_h}(\gamma)\geq0$. Moreover, $\hat\upb^b_\gamma(h)\leq1$, because all random variables in the maximum take values in $[0,1]$.
\end{proof}

\begin{lemma}[$\hat\upb^b_\gamma(H^b_t)$ is a supermartingale]\label{lem:hat-upb-adaptive-super}
The sequence $\hat\upb^b_\gamma(H^b_0),\hat\upb^b_\gamma(H^b_1),\ldots$ is a supermartingale with respect to $H^b_0,H^b_1,\ldots$.
\end{lemma}

\begin{proof}
As in the proof of Lemma~\ref{lem:hat-upb-super}, Conditions~(i) and~(ii) of Definition~\ref{def:supermartingale} hold by Lemma~\ref{lem:hat-upb-adaptive-dominates} and the measurability of $\hat\upb^b_\gamma$ (Lemma~\ref{lem:app-ad-upb}), and Condition~(iii) follows if, for every history $h\in\mathcal H_\phi$,
\begin{equation}\label{eq:hat-upb-adaptive-one-step}
\int_{h''\in\mathcal H_\phi}\hat\upb^b_\gamma(h'')\,\Trans(h,\dd h'')\leq\hat\upb^b_\gamma(h).
\end{equation}
Let $h\in\mathcal H_\phi$. In the following, all random variables in a maximum are independent. We distinguish the three cases of Observation~\ref{obs:transitions}.

\textbf{Creation transition.} Suppose $h$ does not end with the answer $\varhalt$ and $\nextQ(h)=(c,c)$ is a creation pair that is $\phi$-admissible after $h$. Then $\Trans(h,\cdot)$ is the point mass at $h':=h\cdot((c,c),\top)$, so~\eqref{eq:hat-upb-adaptive-one-step} reads $\hat\upb^b_\gamma(h')\leq\hat\upb^b_\gamma(h)$. Let $\cM$ be the mechanism created by $c$. By Corollary~\ref{cor:local-history-transitions}~\ref{it:lht-creation}, the local histories of the mechanisms created in $h$ are the same in $h$ and $h'$, and the local history of $\cM$ in $h'$ is $(\,)$. Let
\[
W_{\max}:=\max_{\cM'\in\mechs(h)}W^b_\gamma\bigl(\pi_{\cM'}(h);\cM',\phi_{\cM'}\bigr),
\]
with $W_{\max}:=0$ if $\mechs(h)=\emptyset$. Then
\[
\hat\upb^b_\gamma(h')=\E\Bigl[\max\bigl\{W_{\max},W^b_\gamma((\,);\cM,\phi_\cM),\hsc{\mathrm{RR},\Lambda^{\mathrm{rem}}_{h'}}(\gamma)\bigr\}\Bigr]
\]
and
\[
\hat\upb^b_\gamma(h)=\E\Bigl[\max\bigl\{W_{\max},\hsc{\mathrm{RR},\Lambda^{\mathrm{rem}}_h}(\gamma)\bigr\}\Bigr].
\]
Since $(c,c)$ is $\phi$-admissible after $h$, the sequence $\queries(h')$ is $\phi$-valid. By suitability, $\cM$ is $f_\cM$-DP w.r.t.\ $\phi_\cM$, and $f_\cM$ is symmetric by Condition~\ref{it:phi-lev-iii}. Let $\Lambda_{f_\cM}\sim\lambda_{f_\cM}$ be independent of $W_{\max}$, $W^b_\gamma((\,);\cM,\phi_\cM)$ and $\Lambda^{\mathrm{rem}}_{h'}$. The random variable $\max\{W_{\max},\hsc{\mathrm{RR},\Lambda^{\mathrm{rem}}_{h'}}(\gamma)\}$ takes values in $[0,1]$ and is independent of $W^b_\gamma((\,);\cM,\phi_\cM)$ and of $\Lambda_{f_\cM}$. Hence Corollary~\ref{cor:randomized-empty}, applied to $\cM$ with this random variable in place of $\overline W$, and the monotonicity of $l\mapsto\hsc{\mathrm{RR},l}(\gamma)$ (Lemma~\ref{lem:rr}) give
\begin{equation}\label{eq:ad-formal-step1}
\hat\upb^b_\gamma(h')\leq\E\Bigl[\max\bigl\{W_{\max},\hsc{\mathrm{RR},\Lambda_{f_\cM}}(\gamma),\hsc{\mathrm{RR},\Lambda^{\mathrm{rem}}_{h'}}(\gamma)\bigr\}\Bigr]=\E\Bigl[\max\bigl\{W_{\max},\hsc{\mathrm{RR},L}(\gamma)\bigr\}\Bigr],
\end{equation}
where $L:=\max\{\Lambda_{f_\cM},\Lambda^{\mathrm{rem}}_{h'}\}$. Since $\Lambda_{f_\cM}$ and $\Lambda^{\mathrm{rem}}_{h'}$ are independent, for every $x\in[0,\infty)$,
\[
F_L(x)=\Pr\bigl[\Lambda_{f_\cM}\leq x\bigr]\Pr\bigl[\Lambda^{\mathrm{rem}}_{h'}\leq x\bigr]=F_{f_\cM}(x)\,F^{\mathrm{rem}}_{h'}(x)\geq F^{\mathrm{rem}}_h(x)=\Pr\bigl[\Lambda^{\mathrm{rem}}_h\leq x\bigr],
\]
where the inequality is Lemma~\ref{lem:remaining-level}~\ref{it:rl-step}. That is, $\Lambda^{\mathrm{rem}}_h$ is stochastically larger than or equal to $L$ (Definition~\ref{def:stochastic-order}). Let $w\in[0,1]$. The function $\psi(l):=\max\{w,\hsc{\mathrm{RR},l}(\gamma)\}$ on $[0,\infty]$ is bounded, nondecreasing and continuous, and hence Borel, by Lemma~\ref{lem:rr}. Hence Lemma~\ref{lem:stochastic-order} gives
\begin{equation}\label{eq:ad-formal-step2}
\E_L\bigl[\max\{w,\hsc{\mathrm{RR},L}(\gamma)\}\bigr]\leq\E_{\Lambda^{\mathrm{rem}}_h}\bigl[\max\{w,\hsc{\mathrm{RR},\Lambda^{\mathrm{rem}}_h}(\gamma)\}\bigr]\qquad\text{for every }w\in[0,1].
\end{equation}
Since $W_{\max}$ is independent of $L$ and of $\Lambda^{\mathrm{rem}}_h$, we can write the right-hand side of~\eqref{eq:ad-formal-step1} and $\hat\upb^b_\gamma(h)$ as
\[
\E_{W_{\max}}\Bigl[\E_L\bigl[\max\{W_{\max},\hsc{\mathrm{RR},L}(\gamma)\}\bigr]\Bigr]\qquad\text{and}\qquad\E_{W_{\max}}\Bigl[\E_{\Lambda^{\mathrm{rem}}_h}\bigl[\max\{W_{\max},\hsc{\mathrm{RR},\Lambda^{\mathrm{rem}}_h}(\gamma)\}\bigr]\Bigr],
\]
respectively, where the inner expectations are taken for a fixed value of $W_{\max}$. Applying~\eqref{eq:ad-formal-step2} with $w$ equal to each value of $W_{\max}$ to the inner expectations, and using~\eqref{eq:ad-formal-step1}, we get
\[
\hat\upb^b_\gamma(h')\leq\E\Bigl[\max\bigl\{W_{\max},\hsc{\mathrm{RR},L}(\gamma)\bigr\}\Bigr]\leq\E\Bigl[\max\bigl\{W_{\max},\hsc{\mathrm{RR},\Lambda^{\mathrm{rem}}_h}(\gamma)\bigr\}\Bigr]=\hat\upb^b_\gamma(h),
\]
which proves~\eqref{eq:hat-upb-adaptive-one-step}.

\textbf{Query transition.} Suppose $h$ does not end with the answer $\varhalt$ and $\nextQ(h)=((q,j),(q,j))$ is $\phi$-admissible after $h$, assigning the diagonal pair $(q,q)$ to the $j$-th created mechanism $\cM$. For every answer $a$, the mechanisms created in $h$ and in $h\cdot(\nextQ(h),a)$ are the same, so $\lambda^{\mathrm{rem}}_{h\cdot(\nextQ(h),a)}=\lambda^{\mathrm{rem}}_h$. Moreover, by Corollary~\ref{cor:local-history-transitions}~\ref{it:lht-query}, only the local history of $\cM$ changes. Hence the proof of the query transition in Lemma~\ref{lem:hat-upb-super} applies verbatim, with
\[
\overline W:=\max\Bigl\{\max_{\cM'\in\mechs(h)\setminus\{\cM\}}W^b_\gamma\bigl(\pi_{\cM'}(h);\cM',\phi_{\cM'}\bigr),\,\hsc{\mathrm{RR},\Lambda^{\mathrm{rem}}_h}(\gamma)\Bigr\}.
\]
This random variable is independent of $W^b_\gamma(\pi_\cM(h);\cM,\phi_\cM)$, and its distribution is the same at $h$ and at $h\cdot(\nextQ(h),a)$ for every answer $a$.

\textbf{Stop transition.} Otherwise, $\Trans(h,\cdot)=\delta_h$, and~\eqref{eq:hat-upb-adaptive-one-step} holds with equality.
\end{proof}

\begin{lemma}[Initial value of $\hat\upb^b_\gamma$]\label{lem:hat-upb-adaptive-initial}
We have $\hat\upb^b_\gamma((\,))=\hsc{f}(\gamma)$.
\end{lemma}

\begin{proof}
Since $\mechs((\,))=\emptyset$, we have $\hat\upb^b_\gamma((\,))=\E_{\Lambda^{\mathrm{rem}}_{(\,)}}[\hsc{\mathrm{RR},\Lambda^{\mathrm{rem}}_{(\,)}}(\gamma)]$. By Lemma~\ref{lem:remaining-level}~\ref{it:rl-empty}, $\Lambda^{\mathrm{rem}}_{(\,)}$ has the distribution $\lambda_f$. Hence $\hat\upb^b_\gamma((\,))=\E_{\Lambda_f}[\hsc{\mathrm{RR},\Lambda_f}(\gamma)]=\hsc{f}(\gamma)$ by Lemma~\ref{lem:hs-level}.
\end{proof}

\subsection{Proof of Theorem~\ref{thm:parallel-lev}}\label{subsec:adaptive-proof-lev}
\begin{proof}[Proof of Theorem~\ref{thm:parallel-lev}]
By Lemma~\ref{lem:deterministic-suffice}, it suffices to show that $T(V^0,V^1)\geq f$ for an arbitrary deterministic adversary $\cA$, where
\[
V^b:=\View\bigl(\cA,\V[\phi]\circstar\I(b)\circstar\extconcomp\bigr).
\]
Let $b\in\zo$ and $\gamma\geq1$. By Lemmas~\ref{lem:hat-upb-adaptive-initial},~\ref{lem:hat-upb-adaptive-super} and~\ref{lem:supermartingale-mean}, we have $\E[\hat\upb^b_\gamma(H^b_t)]\leq\hsc{f}(\gamma)$ for every $t\in\N\cup\{0\}$. By Corollary~\ref{cor:hs-largest-fl}, $\HS_\gamma(V^b\Vert V^{1-b})\leq\E[\upb^b_\gamma(D^b)]=\E[\upb^b_\gamma(D^b)\,\mathbf 1\{\tau^b<\infty\}]$. As in the proof of Theorem~\ref{thm:parallel-comp-fixed-mechs} in Subsection~\ref{subsec:fixed-proof}, with Lemma~\ref{lem:hat-upb-adaptive-dominates} in place of Lemma~\ref{lem:hat-upb-dominates}, for every $t$,
\[
\E\bigl[\upb^b_\gamma(D^b)\,\mathbf 1\{\tau^b\leq t\}\bigr]=\E\bigl[\upb^b_\gamma(H^b_t)\,\mathbf 1\{\tau^b\leq t\}\bigr]\leq\E\bigl[\hat\upb^b_\gamma(H^b_t)\bigr]\leq\hsc{f}(\gamma).
\]
Letting $t\to\infty$, monotone convergence (Lemma~\ref{lem:convergence}) gives $\HS_\gamma(V^b\Vert V^{1-b})\leq\hsc{f}(\gamma)$. Since this holds for every $\gamma\geq1$ and both $b\in\zo$, and $f$ is symmetric, Lemma~\ref{lem:symmetric-fdp-hs} gives $T(V^0,V^1)\geq f$.
\end{proof}

\subsection{Proving the statement of Henzinger et al.}\label{subsec:adaptive-hsv}
In this subsection, we show that Theorem~\ref{thm:parallel-lev} proves the statement of Henzinger et al.~\cite{henzinger2026concurrent}. Let $\eps\geq0$ and $\delta\in[0,1]$. In their concurrent parallel composition, the adversary adaptively creates mechanisms $\cM$ with guarantees $f_{\eps_\cM,\delta_\cM}$, i.e., every created mechanism $\cM$ is $(\eps_\cM,\delta_\cM)$-DP, where $\eps_\cM\geq0$ and $\delta_\cM\in[0,1]$ may differ between mechanisms. As in our setting, the composition requires suitability, and nondiagonal pairs may be assigned to at most one created mechanism. In addition, $\prod_\cM(1-\delta_\cM)\geq1-\delta$, where the product is over all created mechanisms, and the mechanism that receives nondiagonal pairs must have $\eps_\cM=\eps$. Henzinger et al.\ state that this composition is $(\eps,\delta)$-DP. Since $f_{\eps',\delta'}(0)=1-\delta'$ (Definition~\ref{def:eps-delta-dp}), the number $\delta_\cM=1-f_\cM(0)$ is determined by $f_\cM$. Formally, their composition is modeled by the following verification function.

\begin{definition}[$\phi^{\eps,\delta}_{\mathrm{par},\mathrm{HSV},\mathrm{orig}}$]\label{def:ver-func-hsv-orig}
Let $\eps\geq0$ and $\delta\in[0,1]$. For every $t\in\N$, the verification function $\phi^{\eps,\delta}_{\mathrm{par},\mathrm{HSV},\mathrm{orig}}$ accepts a message sequence $m_1,\ldots,m_t$ if and only if Conditions~\ref{it:phi-lev-i} and~\ref{it:phi-lev-ii} of Definition~\ref{def:ver-func-lev} hold, and
\begin{enumerate}[label=(\roman*$'$),left=0pt,start=3]
    \item \label{it:phi-orig-iii} every mechanism $\cM$ created in $m_1,\ldots,m_t$ has a tradeoff function $f_\cM=f_{\eps_\cM,\delta_\cM}$ for some $\eps_\cM\geq0$ and $\delta_\cM\in[0,1]$; every created mechanism that is assigned a nondiagonal pair satisfies $\eps_\cM=\eps$; and $\prod_\cM(1-\delta_\cM)\geq1-\delta$, where the product is taken over the mechanisms $\cM$ created in $m_1,\ldots,m_t$.
\end{enumerate}
\end{definition}

We write ``$\mathrm{orig}$'' in the subscript because $\phi^{\eps,\delta}_{\mathrm{par},\mathrm{HSV},\mathrm{orig}}$ models the original formulation of~\cite{henzinger2026concurrent}. Their statement is that the $\phi^{\eps,\delta}_{\mathrm{par},\mathrm{HSV},\mathrm{orig}}$-concurrent composition of CMs is $(\eps,\delta)$-DP. We do not prove this directly. Instead, we introduce the verification function $\phi^{\eps,\delta}_{\mathrm{par},\mathrm{HSV}}$ in Definition~\ref{def:ver-func-hsv} below. It is defined in the same way as $\phi^{\eps,\delta}_{\mathrm{par},\mathrm{HSV},\mathrm{orig}}$, except that every created mechanism $\cM$, not only the one that is assigned nondiagonal pairs, must have $\eps_\cM=\eps$. In Lemma~\ref{lem:hsv-orig}, we show for every tradeoff function $f$: if the $\phi^{\eps,\delta}_{\mathrm{par},\mathrm{HSV}}$-concurrent composition of CMs is $f$-DP, then so is the $\phi^{\eps,\delta}_{\mathrm{par},\mathrm{HSV},\mathrm{orig}}$-concurrent composition. In Corollary~\ref{cor:HSV}, we then prove that the $\phi^{\eps,\delta}_{\mathrm{par},\mathrm{HSV}}$-concurrent composition is $(\eps,\delta)$-DP. The idea behind Lemma~\ref{lem:hsv-orig} is that, in a valid message sequence, a created mechanism $\cM$ with $\eps_\cM\neq\eps$ is only assigned diagonal pairs. Hence it receives the same queries in both worlds, and the adversary can run it itself without knowing the secret bit. The adversary then sends only the remaining messages, with the indices of the created mechanisms renumbered. This sequence is $\phi^{\eps,\delta}_{\mathrm{par},\mathrm{HSV}}$-valid, since dropping mechanisms keeps suitability and Condition~\ref{it:phi-lev-ii}, and it can only increase the product $\prod_\cM(1-\delta_\cM)$. We give the formal proof in Appendix~\ref{subsec:app-ad-compare}.

\begin{definition}[$\phi^{\eps,\delta}_{\mathrm{par},\mathrm{HSV}}$]\label{def:ver-func-hsv}
Let $\eps\geq0$ and $\delta\in[0,1]$. For every $t\in\N$, the verification function $\phi^{\eps,\delta}_{\mathrm{par},\mathrm{HSV}}$ accepts a message sequence $m_1,\ldots,m_t$ if and only if Conditions~\ref{it:phi-lev-i} and~\ref{it:phi-lev-ii} of Definition~\ref{def:ver-func-lev} hold, and
\begin{enumerate}[label=(\roman*),left=0pt,start=3]
    \item \label{it:phi-hsv-iii} For every mechanism $\cM$ created in $m_1,\ldots,m_t$, the tradeoff function $f_\cM$ associated with $\cM$ at its creation equals $f_{\eps,\delta_\cM}$ for some $\delta_\cM\in[0,1]$. Moreover, $\prod_\cM(1-\delta_\cM)\geq1-\delta$, where the product is taken over the mechanisms $\cM$ created in $m_1,\ldots,m_t$.
\end{enumerate}
\end{definition}

\begin{lemma}[Reduction to $\eps_\cM=\eps$]\label{lem:hsv-orig}
Let $\eps\geq0$, $\delta\in[0,1]$, and let $f$ be a tradeoff function. If the $\phi^{\eps,\delta}_{\mathrm{par},\mathrm{HSV}}$-concurrent composition of CMs is $f$-DP, then so is the $\phi^{\eps,\delta}_{\mathrm{par},\mathrm{HSV},\mathrm{orig}}$-concurrent composition of CMs.
\end{lemma}

To deduce the privacy of the $\phi^{\eps,\delta}_{\mathrm{par},\mathrm{HSV}}$-concurrent composition from Theorem~\ref{thm:parallel-lev}, we use the following lemma, which we also prove in Appendix~\ref{subsec:app-ad-compare}. It says that rejecting more message sequences can only improve the privacy of the composition.

\begin{lemma}[Restricting a verification function]\label{lem:restrict-ver}
Let $\phi$ and $\phi'$ be verification functions for $\extconcomp$ that reject every sequence that is not suitable, such that every $\phi$-valid sequence is $\phi'$-valid, and let $f$ be a tradeoff function. If the $\phi'$-concurrent composition of CMs is $f$-DP, then so is the $\phi$-concurrent composition of CMs.
\end{lemma}

We also need the cumulative distribution function of the privacy level of $f_{\eps',\delta'}$, where $\eps'\geq0$ and $\delta'\in[0,1]$. By~\eqref{eq:level-eps-delta}, for every $x\in[0,\infty)$,
\begin{equation}\label{eq:hsv-cdf}
F_{f_{\eps',\delta'}}(x)=(1-\delta')\,\mathbf 1\{x\geq\eps'\}.
\end{equation}

\begin{corollary}[The statement of Henzinger et al.]\label{cor:HSV}
Let $\eps\geq0$ and $\delta\in[0,1]$. Then the $\phi^{\eps,\delta}_{\mathrm{par},\mathrm{HSV}}$-concurrent composition and the $\phi^{\eps,\delta}_{\mathrm{par},\mathrm{HSV},\mathrm{orig}}$-concurrent composition of CMs are $(\eps,\delta)$-DP. In other words, the concurrent parallel composition of CMs---where the created $(\eps_\cM,\delta_\cM)$-DP mechanisms, the pairs assigned to them, and the mechanism receiving nondiagonal pairs are all chosen adaptively, and the latter has $\eps_\cM=\eps$---is $(\eps,\delta)$-DP, under the assumption that, after every creation, $\prod_\cM(1-\delta_\cM)\geq1-\delta$, where the product is over the mechanisms created so far.
\end{corollary}

\begin{proof}
If $\delta=1$, then $f_{\eps,\delta}=0$, and every pair of random variables has a tradeoff function at least $0$, so the claim holds. Let $\delta<1$ and $f:=f_{\eps,\delta}$. We show that every $\phi^{\eps,\delta}_{\mathrm{par},\mathrm{HSV}}$-valid sequence is $\phi^f_{\mathrm{par},\mathrm{ad}}$-valid. Then the claim for $\phi^{\eps,\delta}_{\mathrm{par},\mathrm{HSV}}$ follows from Theorem~\ref{thm:parallel-lev} and Lemma~\ref{lem:restrict-ver}, since both verification functions reject every sequence that is not suitable, and the claim for $\phi^{\eps,\delta}_{\mathrm{par},\mathrm{HSV},\mathrm{orig}}$ follows from Lemma~\ref{lem:hsv-orig}. Let $m_1,\ldots,m_t$ be a $\phi^{\eps,\delta}_{\mathrm{par},\mathrm{HSV}}$-valid sequence. Conditions~\ref{it:phi-lev-i} and~\ref{it:phi-lev-ii} of Definition~\ref{def:ver-func-lev} hold. By Condition~\ref{it:phi-hsv-iii}, for every mechanism $\cM$ created in $m_1,\ldots,m_t$, we have $f_\cM=f_{\eps,\delta_\cM}$, which is symmetric, and $\prod_\cM(1-\delta_\cM)\geq1-\delta$. Hence, by~\eqref{eq:hsv-cdf}, for every $x\in[0,\infty)$, if at least one mechanism is created in $m_1,\ldots,m_t$, then
\[
\prod_\cM F_{f_\cM}(x)=\mathbf 1\{x\geq\eps\}\prod_\cM(1-\delta_\cM)\geq\mathbf 1\{x\geq\eps\}(1-\delta)=F_f(x),
\]
and otherwise $\prod_\cM F_{f_\cM}(x)=1\geq F_f(x)$, since the empty product is $1$. This is~\eqref{eq:cond-lev}. Hence Condition~\ref{it:phi-lev-iii} of Definition~\ref{def:ver-func-lev} holds as well.
\end{proof}

\section*{Acknowledgements}
\noindent\begin{minipage}[t]{\dimexpr\linewidth-5.5cm\relax}%
\vspace{0pt}%
\indent This research was supported by the European Research Council (ERC) under the European Union's Horizon 2020 research and innovation programme (Grant agreement No.\ 101019564), and the Austrian Science Fund (FWF) under grant DOI 10.55776/Z422.
\end{minipage}
\begin{minipage}[t]{5cm}%
\vspace{0pt}%
\includegraphics[width=5cm]{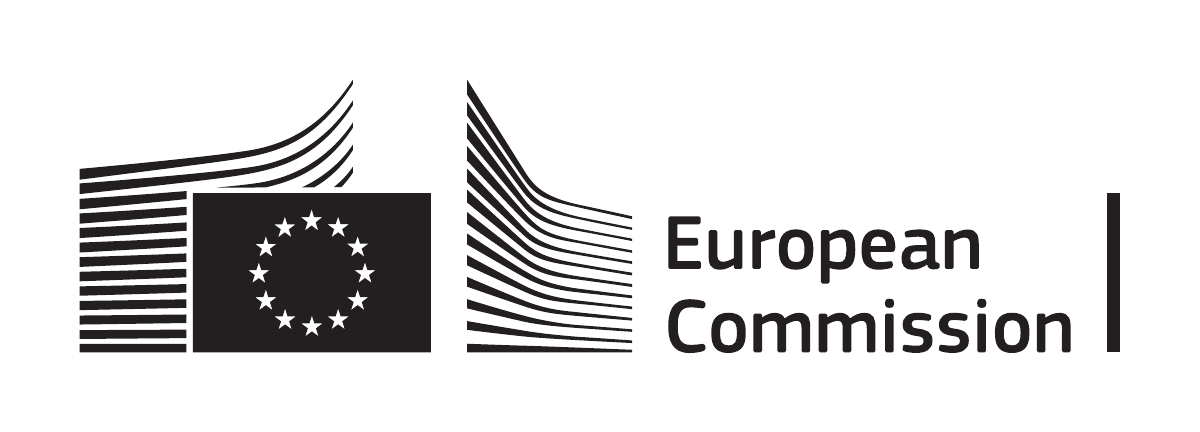}%
\end{minipage}

\bibliographystyle{ACM-Reference-Format}
\bibliography{ref}
\appendix
\section{Preliminaries on Measure Theory}\label{sec:measure-theory}
In this section, we recall the definitions and standard results from measure theory that we use to show that all objects in this paper, such as views, conditional views and future losses, are well defined. Readers who are willing to take the measurability of all objects for granted can skip the next sections.

\paragraph{Measurable spaces and measurable functions.}
A \emph{$\sigma$-algebra} on a set $\mathcal X$ is a collection of subsets of $\mathcal X$ that contains $\mathcal X$ and is closed under complements and countable unions. A \emph{measurable space} is a pair $(\mathcal X,\mathcal F)$ of a set $\mathcal X$ and a $\sigma$-algebra $\mathcal F$ on $\mathcal X$, whose elements are called \emph{measurable sets}. Usually, the $\sigma$-algebra is clear from the context. Therefore, whenever $\mathcal F$ is not explicitly needed, we call $\mathcal X$ itself the measurable space, and instead of ``for every $E\in\mathcal F$'' we say ``for every measurable set $E\subseteq\mathcal X$''. Given a collection $\mathcal J$ of subsets of $\mathcal X$, we define the $\sigma$-algebra \emph{generated} by $\mathcal J$ as the smallest $\sigma$-algebra on $\mathcal X$ containing all sets in $\mathcal J$.

Let $\mathcal X$ and $\mathcal Y$ be measurable spaces. A function $h:\mathcal X\to\mathcal Y$ is called \emph{measurable} if $h^{-1}(E)\subseteq\mathcal X$ is measurable for every measurable set $E\subseteq\mathcal Y$. Let $\mathcal F$ and $\mathcal G$ denote the $\sigma$-algebras of $\mathcal X$ and $\mathcal Y$, respectively. Then the \emph{product $\sigma$-algebra} $\mathcal F\otimes\mathcal G$ on $\mathcal X\times\mathcal Y$ is the $\sigma$-algebra generated by the sets $E\times F$ for all $E\in\mathcal F$ and $F\in\mathcal G$, i.e., the smallest $\sigma$-algebra containing them. Measurable sets are the events to which probabilities are assigned, and measurable functions are the functions that map random variables to random variables. (The formal definition of random variables is given below.) In the discrete setting, every subset of a countable set is considered to be measurable. With uncountably many possible answers, it is in general not possible to assign a probability to every subset in a consistent way. Therefore, the query, answer and state spaces of a randomized mechanism must come with $\sigma$-algebras. See Section~\ref{sec:measurability-assumptions} for more details.

\paragraph{Topological spaces and Borel sets.}
A \emph{topological space} is a pair $(\mathcal X,\mathcal O)$ of a set $\mathcal X$ and a collection $\mathcal O$ of subsets of $\mathcal X$, called \emph{open sets}, that contains $\emptyset$ and $\mathcal X$ and is closed under (possibly uncountable) unions and finite intersections. The collection $\mathcal O$ is called a \emph{topology} on $\mathcal X$. A \emph{metric} on $\mathcal X$ is a function $d:\mathcal X\times\mathcal X\to[0,\infty)$ that measures the distance between two points: $d(x,y)=0$ if and only if $x=y$, $d(x,y)=d(y,x)$, and $d(x,z)\leq d(x,y)+d(y,z)$ for all $x,y,z\in\mathcal X$. For example, $d(x,y)=|x-y|$ is a metric on $\R$. For $x\in\mathcal X$ and $r>0$, the \emph{open ball} $B(x,r):=\{y\in\mathcal X:d(x,y)<r\}$ is the set of points at distance less than $r$ from $x$. Every metric $d$ defines a topology, called the topology \emph{induced} by $d$: a set $U\subseteq\mathcal X$ is open if around each of its points there is a small ball inside $U$, i.e., for every $x\in U$ there is $r>0$ with $B(x,r)\subseteq U$. The usual open sets of $\R^k$ are defined in this way from the Euclidean metric. On a countable set $\mathcal X$, the metric with $d(x,y)=1$ for all $x\neq y$ induces the \emph{discrete topology}, in which every subset is open, because $B(x,1/2)=\{x\}$ and arbitrary unions are allowed.

The \emph{Borel $\sigma$-algebra} of a topological space $(\mathcal X,\mathcal O)$ is the $\sigma$-algebra generated by $\mathcal O$, i.e., the smallest $\sigma$-algebra containing all open sets. Its elements are called \emph{Borel sets}. It contains all open and all closed sets, and every set obtained from these by countably many unions, intersections and complements. If the topology is induced by a metric, every single point is a closed set, so every countable set is a Borel set. The Borel $\sigma$-algebra is the standard choice of $\sigma$-algebra on spaces such as $\R^k$.

\paragraph{Standard Borel spaces.}
A topological space is \emph{separable} if it has a countable dense subset, i.e., a countable subset that intersects every nonempty open set (for example, $\mathbb Q^k$ in $\R^k$). A sequence $x_1,x_2,\ldots$ is a \emph{Cauchy sequence} for a metric $d$ if its points get arbitrarily close to each other, i.e., for every $\epsilon>0$ there is $N$ with $d(x_n,x_m)<\epsilon$ for all $n,m\geq N$, and $d$ is \emph{complete} if every Cauchy sequence converges to a point of $\mathcal X$. A topological space is \emph{Polish} if it is separable and its topology is induced by a complete metric. For example, countable sets with the discrete topology, $\R^k$, closed subsets of $\R^k$, and $[0,\infty]$ are Polish spaces.

A measurable space $(\mathcal X,\mathcal F)$ is \emph{standard Borel} if $\mathcal F$ is the $\sigma$-algebra generated by a topology $\mathcal O$ on $\mathcal X$ such that $(\mathcal X,\mathcal O)$ is a Polish space. As for general measurable spaces, we usually drop $\mathcal F$ and simply say that $\mathcal X$ is a standard Borel space. Note that the set $\mathcal O$ of open sets and the set $\mathcal F$ of measurable sets are two different collections of subsets of $\mathcal X$. The topology $\mathcal O$ is closed under arbitrary unions and finite intersections but not under complements, while the $\sigma$-algebra $\mathcal F$ is closed under complements and countable unions and is in general much larger than $\mathcal O$. For example, for $\mathcal X=\R$, $\mathcal O$ consists of the usual open sets, while $\mathcal F$ also contains sets such as $[0,1]$, single points and the set $\mathbb Q$ of rational numbers, none of which is open. The topology $\mathcal O$ is only used to show that $\mathcal F$ is well behaved. Events and probabilities only involve the measurable sets in $\mathcal F$.

To get an intuition, we note that there are essentially only two kinds of standard Borel spaces. Either $\mathcal X$ is countable and every subset of $\mathcal X$ is measurable, or $\mathcal X$ is uncountable and, by Kuratowski's theorem~\cite{kechris1995classical}, the points of $\mathcal X$ can be relabeled as real numbers so that measurable sets correspond exactly to the Borel sets of $\R$: there is a bijection $h:\mathcal X\to\R$ such that a set $E\subseteq\mathcal X$ is measurable if and only if $h(E)$ is a Borel set of $\R$.

By definition, the $\sigma$-algebra of a standard Borel space $\mathcal X$ is the Borel $\sigma$-algebra of a Polish topology on $\mathcal X$, so its measurable sets are called Borel sets. A function $h:\mathcal X\to\mathcal Y$ is called a \emph{Borel function} if both $\mathcal X$ and $\mathcal Y$ are standard Borel spaces and $h$ is measurable, i.e., if $h^{-1}(E)$ is a Borel set of $\mathcal X$ for every Borel set $E\subseteq\mathcal Y$.

In DP proofs, it is sometimes needed to condition the view of an adversary on the event that its transcript starts with a given history. When answers are continuous, for example Gaussian, every single history has probability zero, so the elementary formula $\Pr[V\in E\mid H=x]=\Pr[V\in E,\,H=x]/\Pr[H=x]$, where $V$ is the view, $H$ is its prefix and $x$ is a fixed history, cannot be used. Conditioning on a random variable whose values have probability zero is still possible via regular conditional distributions (defined below). Such conditional distributions are guaranteed to exist when the random variable whose conditional distribution is computed (here, the view) takes values in a standard Borel space. On general measurable spaces, they may fail to exist. Assuming that query, answer and state spaces are standard Borel is standard, and to the best of our knowledge it covers every space used in the DP literature. We note that this assumption is stronger than what is needed for the view to be a well-defined random variable. See Section~\ref{sec:measurability-assumptions} for more details.

\paragraph{Sequences and distributions.}
Let $\mathcal X$ be a standard Borel space. Let $\mathcal X^*:=\bigcup_{n\geq0}\mathcal X^n$ be the set of finite sequences over $\mathcal X$, where $\mathcal X^0=\{()\}$ contains only the empty sequence, and let $\mathcal X^{\N}$ be the set of infinite sequences $(x_1,x_2,\ldots)$ over $\mathcal X$. The $\sigma$-algebras of these sets are defined as follows.
\begin{itemize}
    \item A set $E\subseteq\mathcal X^*$ is measurable if, for every $n\geq0$, the set of sequences in $E$ of length $n$ is a measurable subset of $\mathcal X^n$ (with the product $\sigma$-algebra, defined earlier).
    \item A set $E\subseteq\mathcal X^{\N}$ is a \emph{cylinder set} if there are $n\geq0$ and measurable sets $E_1,\ldots,E_n\subseteq\mathcal X$ such that $E=\{(x_1,x_2,\ldots)\in\mathcal X^{\N}:x_1\in E_1,\ldots,x_n\in E_n\}$. The $\sigma$-algebra of $\mathcal X^{\N}$ is the $\sigma$-algebra generated by the cylinder sets.
\end{itemize}
A transcript of an interaction is a finite sequence if the communication halts, and an infinite sequence otherwise.

We often build functions on sequences by selecting entries of a sequence, or components of an entry, and combining them. The following observation shows that such functions are measurable.

\begin{observation}[Coordinates of sequences]\label{obs:coordinates}
Let $\mathcal X$ be a standard Borel space. Then the following functions are measurable.
\begin{enumerate}[label=(\roman*)]
    \item\label{it:coord-length} The function that maps a sequence $x\in\mathcal X^*$ to its length. In particular, for every $n\geq0$, the set $\mathcal X^n$ of sequences of length $n$ is a measurable subset of $\mathcal X^*$.
    \item\label{it:coord-entry} For $i\geq1$, the function that maps a sequence $(x_1,x_2,\ldots)$ of length at least $i$ to its $i$-th entry $x_i$. If $\mathcal X=\mathcal Y\times\mathcal Z$ is a product, then also the functions that map $(y,z)\in\mathcal X$ to $y$ and to $z$.
    \item\label{it:coord-build} Every function $g:\mathcal X^*\times\mathcal Y\to\mathcal X^*$, where $\mathcal Y$ is a standard Borel space, such that, for every $n\geq0$, there are $k\geq0$ and Borel functions $g_1,\ldots,g_k:\mathcal X^n\times\mathcal Y\to\mathcal X$ with $g(x,y)=(g_1(x,y),\ldots,g_k(x,y))$ for all $(x,y)\in\mathcal X^n\times\mathcal Y$. For example, this includes deleting, replacing, reordering or appending entries at positions that depend only on the length of the sequence, where every replaced or appended entry is a Borel function of $(x,y)$, e.g., a component of $y$.
\end{enumerate}
\end{observation}

\begin{proof}
    For~\ref{it:coord-length}, the preimage of a set $N\subseteq\N\cup\{0\}$ of lengths is the union of the sets $\mathcal X^n$, $n\in N$, which is measurable by the definition of the $\sigma$-algebra of $\mathcal X^*$. For~\ref{it:coord-entry}, on sequences of length $n\geq i$, the preimage of a measurable set $E\subseteq\mathcal X$ is $\mathcal X^{i-1}\times E\times\mathcal X^{n-i}$, which is measurable in $\mathcal X^n$ by the definition of the product $\sigma$-algebra, and similarly for infinite sequences and for the components $y$ and $z$. 
    
    For~\ref{it:coord-build}, fix $n\geq0$. On $\mathcal X^n\times\mathcal Y$, the function $g$ takes values in $\mathcal X^k$ for some fixed $k\geq0$, and each of its coordinate functions $g_1,\ldots,g_k$ is measurable. Thus, function $g$ with its domain restricted to $\mathcal X^n\times\mathcal Y$ (and its outputs in $\mathcal X^k$) is measurable by the definition of the product $\sigma$-algebra. This also covers $k=0$, since $\mathcal X^0$ is a singleton. Now let $E\subseteq\mathcal X^*$ be measurable. For every $n\geq0$, the set
    \[
        g^{-1}(E)\cap(\mathcal X^n\times\mathcal Y)
    \]
    is measurable: it is the preimage of the measurable set $E\cap\mathcal X^k$ under the restricted version of $g$ above. Taking the union over all $n\geq0$ shows that $g^{-1}(E)$ is measurable, and hence so is $g$.
\end{proof}

Consequently, any set specified by finitely many conditions requiring fixed entries, or components of fixed entries, to lie in given measurable sets is measurable. Indeed, a condition requiring the $i$-th entry to lie in a measurable set $A\subseteq\mathcal X$ defines the set
\[
    \bigcup_{n\geq i}
    \left(\mathcal X^{i-1}\times A\times\mathcal X^{n-i}\right),
\]
which is measurable. Conditions on components of entries give measurable sets in the same way, using the coordinate projections. Imposing finitely many such conditions amounts to taking a finite intersection of these measurable sets.

Let $\Prob(\mathcal X)$ be the set of all probability measures on $\mathcal X$. The $\sigma$-algebra of $\Prob(\mathcal X)$ is the $\sigma$-algebra generated by the sets $\{\mu\in\Prob(\mathcal X):\mu(E)\leq r\}$ for every measurable set $E\subseteq\mathcal X$ and $r\in[0,1]$. Equivalently, it is the smallest $\sigma$-algebra for which the function $\mu\mapsto\mu(E)$ is measurable for every measurable set $E\subseteq\mathcal X$. We use $\Prob(\mathcal X)$ to treat distributions, such as the conditional distribution of the internal state of a mechanism given a history, as points of a measurable space. The following lemma shows that $\mathcal X^*$, $\mathcal X^{\N}$ and $\Prob(\mathcal X)$ are standard Borel.

\begin{lemma}[Properties of standard Borel spaces~\cite{kechris1995classical}]
\label{lem:standard-borel-properties}
Let $(\mathcal X,\mathcal F)$ and $(\mathcal X_i,\mathcal F_i)$, $i\in I$, be standard Borel spaces, where $I$ is finite or countable. Then the following spaces, with the stated $\sigma$-algebras, are standard Borel.
\begin{enumerate}[label=(\roman*)]
    \item A set $\mathcal Y\in\mathcal F$, with the $\sigma$-algebra $\{E\in\mathcal F:E\subseteq\mathcal Y\}$.
    \item The product set $\prod_{i\in I}\mathcal X_i$ with the \emph{product $\sigma$-algebra}, i.e., the $\sigma$-algebra generated by the sets $\prod_{i\in I}E_i$ with $E_i\in\mathcal F_i$ for every $i\in I$ and, if $I$ is infinite, $E_i=\mathcal X_i$ for all but finitely many $i\in I$. In particular, $\mathcal X^n$ and $\mathcal X^{\N}$ with the $\sigma$-algebras defined above are standard Borel.
    \item The union $\bigcup_{i\in I}\mathcal X_i$ of pairwise disjoint sets $\mathcal X_i$, with the $\sigma$-algebra consisting of the sets $E\subseteq\bigcup_{i\in I}\mathcal X_i$ such that $E\cap\mathcal X_i\in\mathcal F_i$ for every $i\in I$. In particular, $\mathcal X^*$ with the $\sigma$-algebra defined above is standard Borel, since $\mathcal X^0$ is a single point and each $\mathcal X^n$ with $n\geq1$ is standard Borel by~(ii).
    \item The set $\Prob(\mathcal X)$, with the $\sigma$-algebra defined above.
\end{enumerate}
\end{lemma}

\paragraph{Probability measures, random variables and laws.}
Let $(\mathcal X,\mathcal F)$ be a measurable space. A \emph{probability measure} on $\mathcal X$ is a function $\mu:\mathcal F\to[0,1]$ with $\mu(\mathcal X)=1$ that is countably additive, i.e., $\mu(\bigcup_nE_n)=\sum_n\mu(E_n)$ for pairwise disjoint measurable sets $E_1,E_2,\ldots$. The triple $(\mathcal X,\mathcal F,\mu)$ is then called a \emph{probability space}. A \emph{finite measure} on $\mathcal X$ is defined in the same way, except that $\mu(\mathcal X)$ can be any number in $[0,\infty)$. For example, if $\mu$ is a probability measure on $\mathcal X$ and $S\subseteq\mathcal X$ is a measurable set, then the restriction of $\mu$ to the measurable subsets of $S$ is a finite measure on $S$. A measurable set $E$ with $\mu(E)=0$ is called a \emph{$\mu$-null set}, and a property of points $x\in\mathcal X$ holds for \emph{$\mu$-almost every} $x$ if the set of points where it fails is contained in a $\mu$-null set.

Formally, a \emph{random variable} $Z$ with values in a measurable space $\mathcal Y$ is a measurable function $Z:\mathcal X\to\mathcal Y$. We write $\Pr[Z\in E]:=\mu(\{x\in\mathcal X:Z(x)\in E\})$ to denote the probability that $Z$ lies in a measurable set $E\subseteq\mathcal Y$. The \emph{law} (or \emph{distribution}) of $Z$ is the probability measure $\Law(Z)$ on $\mathcal Y$, defined as $\Law(Z)(E):=\Pr[Z\in E]$ for every measurable set $E\subseteq\mathcal Y$. In this paper, the underlying probability space $(\mathcal X,\mathcal F,\mu)$ plays no role, and for a probability measure $\nu$ on $\mathcal Y$ we simply write $Z\sim\nu$ to say that $Z$ is a random variable with law $\nu$, i.e., $\Pr[Z\in E]=\nu(E)$ for every measurable set $E\subseteq\mathcal Y$. Two random variables are \emph{identically distributed} if they have the same law. A property of a random variable holds \emph{almost surely} if it holds with probability $1$.

For probability measures $\mu$ on $\mathcal X$ and $\nu$ on $\mathcal Y$, the \emph{product measure} $\mu\otimes\nu$ is the unique probability measure on $\mathcal X\times\mathcal Y$ (with the product $\sigma$-algebra) such that
\[
(\mu\otimes\nu)(E\times F)=\mu(E)\,\nu(F)\qquad\text{for all measurable sets }E\subseteq\mathcal X,\ F\subseteq\mathcal Y.
\]
It is the law of $(Y,Z)$ when $Y\sim\mu$ and $Z\sim\nu$ are \emph{independent}.

\paragraph{Integrals.}
For a set $E$, the \emph{indicator function} $\mathbf 1_E$ is given by $\mathbf 1_E(x):=1$ if $x\in E$ and $\mathbf 1_E(x):=0$ otherwise; for a condition $C$, we also write $\mathbf 1\{C\}$, which is $1$ if $C$ holds and $0$ otherwise. Let $\mu$ be a finite measure on $\mathcal X$. For a measurable function $g:\mathcal X\to[0,\infty]$, and also for a bounded measurable function $g:\mathcal X\to\R$, we write
\[
\int_{x\in E}g(x)\,\mu(\dd x)
\]
for the integral of $g$ with respect to $\mu$ over a measurable set $E\subseteq\mathcal X$, which can be $\infty$ in the first case. Equivalently, it is the integral of $\mathbf 1_E\,g$ over $\mathcal X$. We use the convention $0\cdot\infty:=0$. If $E$ is given by a condition on $x$, we write this condition below the integral sign; for example, $\int_{x:g(x)=0}\mu(\dd x)=\mu(\{x\in\mathcal X:g(x)=0\})$. In particular, $\mu(E)=\int_{x\in E}\mu(\dd x)$. When the points of the space are pairs $(x,y)$, we write $\int_{(x,y)\in E}g(x,y)\,\mu(\dd(x,y))$. If $\mu$ is a probability measure, the integral over the whole space is the expectation of $g(Z)$ for $Z\sim\mu$:
\[
\E[g(Z)]=\int_{x\in\mathcal X}g(x)\,\mu(\dd x).
\]
In particular, $\E[Y]=\int_{y\in\R}y\,\Law(Y)(\dd y)$ for a bounded real random variable $Y$, and $\E[Y]=\int_{y\in[0,\infty]}y\,\Law(Y)(\dd y)$ for a random variable $Y$ with values in $[0,\infty]$. We use the following standard facts to exchange limits and integrals.

\begin{lemma}[Convergence theorems~\cite{kallenberg2021foundations}]\label{lem:convergence}
Let $\mu$ be a finite measure on $\mathcal X$, and let $g,g_1,g_2,\ldots$ be measurable functions on $\mathcal X$ such that $g_n(x)\to g(x)$ as $n\to\infty$ for every $x\in\mathcal X$.
\begin{enumerate}[label=(\roman*)]
    \item\label{it:conv-monotone} (Monotone convergence.) If $g_1,g_2,\ldots$ take values in $[0,\infty]$ and $g_1\leq g_2\leq\ldots$, then
    \[
    \lim_{n\to\infty}\int_{x\in\mathcal X}g_n(x)\,\mu(\dd x)=\int_{x\in\mathcal X}g(x)\,\mu(\dd x).
    \]
    \item\label{it:conv-dominated} (Dominated convergence.) If $g_1,g_2,\ldots$ take values in $\R$ and there is a measurable function $G:\mathcal X\to[0,\infty)$ with $\int_{x\in\mathcal X}G(x)\,\mu(\dd x)<\infty$ and $|g_n(x)|\leq G(x)$ for all $n$ and $x$, then the same conclusion holds. In particular, this is the case if $|g_n(x)|\leq c$ for a constant $c$ and all $n$ and $x$.
\end{enumerate}
\end{lemma}

The next lemma shows that a measure is determined by its values on a collection of sets that generates the $\sigma$-algebra, provided that this collection is closed under finite intersections.

\begin{lemma}[Uniqueness of measures~\cite{kallenberg2021foundations}]\label{lem:measure-uniqueness}
Let $\mathcal J$ be a collection of measurable subsets of $\mathcal X$ that contains $\mathcal X$, is closed under finite intersections, and generates the $\sigma$-algebra of $\mathcal X$. If two finite measures $\mu$ and $\nu$ on $\mathcal X$ satisfy $\mu(E)=\nu(E)$ for every $E\in\mathcal J$, then $\mu=\nu$. In particular, a probability measure $\mu$ on $[0,\infty]$ is determined by its \emph{cumulative distribution function} $m\mapsto\mu([0,m])$, $m\in[0,\infty)$, and a finite measure $\mu$ on $\R$ is determined by $\mu(\R)$ and the values $\mu((s,\infty))$, $s\in\R$.
\end{lemma}

For the two special cases, the collections $\{[0,m]:m\in[0,\infty)\}\cup\{[0,\infty]\}$ and $\{(s,\infty):s\in\R\}\cup\{\R\}$ satisfy the conditions of Lemma~\ref{lem:measure-uniqueness}. Note that the cumulative distribution function of a probability measure $\mu$ on $[0,\infty]$ determines $\mu(\{\infty\})=1-\lim_{m\to\infty}\mu([0,m])$.

\paragraph{Pushforwards.}
For a probability measure $\mu$ on $\mathcal X$ and a measurable function $h:\mathcal X\to\mathcal Y$, the \emph{pushforward} of $\mu$ under $h$ is the probability measure $\mu\circ h^{-1}$ on $\mathcal Y$, defined as
\[
(\mu\circ h^{-1})(F):=\mu(h^{-1}(F))
\]
for every measurable set $F\subseteq\mathcal Y$. This is the distribution of $h(Z)$, where $Z\sim\mu$. Integrals with respect to the pushforward can be computed by the following change of variables.

\begin{lemma}[Change of variables]\label{lem:pushforward-integral}
Let $\mu$ be a probability measure on $\mathcal X$, let $h:\mathcal X\to\mathcal Y$ be a measurable function, and let $\nu:=\mu\circ h^{-1}$. Then, for every measurable function $g:\mathcal Y\to[0,\infty]$ and every measurable set $F\subseteq\mathcal Y$,
\[
\int_{x\in h^{-1}(F)}g(h(x))\,\mu(\dd x)=\int_{y\in F}g(y)\,\nu(\dd y).
\]
The same holds for every bounded measurable function $g:\mathcal Y\to\R$. In particular, $\int_{y\in\mathcal Y}g(y)\,\nu(\dd y)=\int_{x\in\mathcal X}g(h(x))\,\mu(\dd x)=\E[g(h(Z))]$ for $Z\sim\mu$.
\end{lemma}

\begin{proof}
First, let $g=\mathbf 1_G$ for a measurable set $G\subseteq\mathcal Y$. Both sides of the claimed identity then equal $\mu(h^{-1}(F\cap G))=\nu(F\cap G)$. By linearity, the identity also holds for every nonnegative simple function, that is, every finite sum of indicators of measurable sets with nonnegative coefficients.
Now let $g:\mathcal Y\to[0,\infty]$ be measurable. Every such function admits a sequence of nonnegative simple functions $(g_n)_{n\geq1}$ such that
\[
    g_n(y)\uparrow g(y)
    \qquad\text{for every }y\in\mathcal Y.
\]
It follows that $g_n(h(x))\uparrow g(h(x))$ for every $x\in\mathcal X$. Applying monotone convergence (Lemma~\ref{lem:convergence}~\ref{it:conv-monotone}) to both integrals gives
\[
\begin{aligned}
    \int_{h^{-1}(F)} g(h(x))\,\mu(\dd x)
    &=\lim_{n\to\infty}
      \int_{h^{-1}(F)} g_n(h(x))\,\mu(\dd x)\\
    &=\lim_{n\to\infty}
      \int_F g_n(y)\,\nu(\dd y)\\
    &=\int_F g(y)\,\nu(\dd y).
\end{aligned}
\]
Finally, if $g:\mathcal Y\to\R$ is bounded and measurable, write
$g=g^+-g^-$, where $g^+=\max\{g,0\}$ and
$g^-=\max\{-g,0\}$. Both functions are nonnegative,
measurable, and bounded, so the identity holds for each
of them and all the integrals are finite. Subtracting
the two identities proves the claim for $g$.
\end{proof}

\paragraph{Densities.}
Let $\mu$ and $\nu$ be finite measures on $\mathcal X$. A \emph{density} of $\mu$ with respect to $\nu$ is a measurable function $p:\mathcal X\to[0,\infty)$ such that
\[
\mu(E)=\int_{x\in E}p(x)\,\nu(\dd x)\qquad\text{for every measurable set }E\subseteq\mathcal X.
\]
By the Radon--Nikodym theorem~\cite{kallenberg2021foundations}, such a density exists if $\mu(E)=0$ for every measurable set $E$ with $\nu(E)=0$. Densities are unique up to $\nu$-null sets: if $p$ and $p'$ are densities of $\mu$ with respect to $\nu$, then $\nu(\{x\in\mathcal X:p(x)\neq p'(x)\})=0$~\cite{kallenberg2021foundations}. For example, if $\mu^0$ and $\mu^1$ are probability measures on $\mathcal X$ and $\mu_+:=\frac12(\mu^0+\mu^1)$, then $\mu^b(E)\leq2\mu_+(E)$ for every measurable set $E$, so $\mu^b$ has a density with respect to $\mu_+$ for $b\in\zo$.

\begin{lemma}[Integration against a density]\label{lem:density-integral}
Let $\mu$ and $\nu$ be finite measures on $\mathcal X$, and let $p$ be a density of $\mu$ with respect to $\nu$. Then, for every measurable function $g:\mathcal X\to[0,\infty]$ and every measurable set $E\subseteq\mathcal X$,
\[
\int_{x\in E}g(x)\,p(x)\,\nu(\dd x)=\int_{x\in E}g(x)\,\mu(\dd x).
\]
The same holds for every bounded measurable function $g:\mathcal X\to\R$.
\end{lemma}

\begin{proof}
First, let $g=\mathbf 1_G$ for a measurable set $G\subseteq\mathcal X$. Then both sides equal $\mu(E\cap G)$ by the definition of a density. By linearity, the equation holds for every simple function $g$. If $g:\mathcal X\to[0,\infty]$ is measurable and $g_1\leq g_2\leq\ldots$ are simple functions that converge pointwise to $g$, then $g_n\,p$ converges pointwise and nondecreasingly to $g\,p$, and the equation follows from Lemma~\ref{lem:convergence}~\ref{it:conv-monotone}, applied to both sides. Finally, if $g$ is bounded, then the integrals of $\max\{g,0\}$ and $\max\{-g,0\}$ with respect to $\mu$ and of $\max\{g,0\}\,p$ and $\max\{-g,0\}\,p$ with respect to $\nu$ are at most $\sup_{x\in\mathcal X}|g(x)|\,\mu(\mathcal X)<\infty$, and the equation follows by linearity.
\end{proof}

\paragraph{Markov kernels and post-processing.}
Let $\mathcal X$ and $\mathcal Y$ be measurable spaces, and let $\mathcal G$ be the $\sigma$-algebra of $\mathcal Y$. A \emph{Markov kernel} (or simply a \emph{kernel}) from $\mathcal X$ to $\mathcal Y$ is a function $K:\mathcal X\times\mathcal G\to[0,1]$ such that (i)~$K(x,\cdot)$ is a probability measure on $\mathcal Y$ for every $x\in\mathcal X$, and (ii)~$x\mapsto K(x,E)$ is measurable for every measurable set $E\subseteq\mathcal Y$. For a measurable function $g:\mathcal Y\to[0,\infty]$, and also for a bounded measurable function $g:\mathcal Y\to\R$, we write $\int_{y\in E}g(y)\,K(x,\dd y)$ for the integral of $g$ over a measurable set $E\subseteq\mathcal Y$ with respect to the probability measure $K(x,\cdot)$. For example, $K(x,E)=\int_{y\in E}K(x,\dd y)$. By the definition of the $\sigma$-algebra of $\Prob(\mathcal Y)$, the function $x\mapsto K(x,\cdot)$ from $\mathcal X$ to $\Prob(\mathcal Y)$ is measurable if and only if $K$ is a kernel. Every measurable function $h:\mathcal X\to\mathcal Y$ is the deterministic kernel $K(x,\cdot):=\delta_{h(x)}$, where $\delta_y$ is the point mass at $y$. More generally, a kernel models a randomized mapping: we write $K(x)$ for a random variable with law $K(x,\cdot)$, drawn independently of everything else. For a probability measure $\mu$ on $\mathcal X$, the \emph{post-processing} of $\mu$ by $K$ is the probability measure $\mu K$ on $\mathcal Y$ defined as
\[
(\mu K)(E):=\int_{x\in\mathcal X}K(x,E)\,\mu(\dd x)\qquad\text{for measurable sets }E\subseteq\mathcal Y.
\]
This is the law of $K(Z)$ when $Z\sim\mu$.

\begin{definition}[Joint law]\label{def:joint-law}
Let $\mu$ be a probability measure on $\mathcal X$, and let $K$ be a kernel from $\mathcal X$ to $\mathcal Y$. The \emph{joint law} $\mu\otimes K$ is the unique probability measure on $\mathcal X\times\mathcal Y$ such that, for all measurable sets $E\subseteq\mathcal X$ and $F\subseteq\mathcal Y$,
\[
(\mu\otimes K)(E\times F)=\int_{x\in E}K(x,F)\,\mu(\dd x).
\]
\end{definition}

The joint law $\mu\otimes K$ is the law of $(Z,K(Z))$ when $Z\sim\mu$. Unlike the product measure $\mu\otimes\nu$ of two independent random variables, the second coordinate of $\mu\otimes K$ depends on the first: it is drawn from $K(x,\cdot)$ after the first coordinate $x$ has been drawn from $\mu$. The product measure is the special case of this where the kernel ignores its first input, i.e., $\mu\otimes K=\mu\otimes\nu$ if $K(x,\cdot)=\nu$ for all $x$.

When randomized post-processing steps are performed sequentially, the following standard facts are needed to combine them. Part~(i) says that if, given $x$, a sample $y$ is drawn from $K(x,\cdot)$ and then a deterministic function $g(x,y)$ is computed, then the expected outcome is a measurable function of $x$. For example, for a measurable set $E\subseteq\mathcal X\times\mathcal Y$ and $g=\mathbf 1_E$, this is the probability that the input together with the outcome lies in $E$. Part~(ii) says that if, given $x$, first $y$ is drawn from $K(x,\cdot)$ and then $z$ is drawn from $L((x,y),\cdot)$, where the second step may depend on both $x$ and the first outcome $y$, then the joint distribution of $(y,z)$ is a kernel in $x$. Part~(iii) says that if, given $x$, first $y$ is sampled from a probability measure $\mu$ on $\mathcal Y$ and then $z$ is drawn from $L((x,y),\cdot)$, then the distribution of $z$ is a kernel in the pair $(\mu,x)$, i.e., it also depends measurably on $\mu$. We use this to treat the distribution of the internal state of a mechanism as a variable. Part~(iv) says that if, for every $x$, the probability measure $K(x,\cdot)$ has a density with respect to $L(x,\cdot)$ that is at most $c$, then these densities can be chosen such that the density at $y$ is a measurable function of the pair $(x,y)$. We use this to compute posterior probabilities of the secret bit (Appendix~\ref{app:fixed-measurability}).

\begin{lemma}[Operations on kernels~\cite{kallenberg2021foundations}]\label{lem:kernel-operations}
Let $\mathcal X$, $\mathcal Y$ and $\mathcal Z$ be measurable spaces.
\begin{enumerate}[label=(\roman*)]
    \item\label{it:ko-integral} Let $K$ be a kernel from $\mathcal X$ to $\mathcal Y$, and let $g:\mathcal X\times\mathcal Y\to\R$ be a bounded measurable function. Then $x\mapsto\int_{y\in\mathcal Y}g(x,y)\,K(x,\dd y)$ is measurable.
    \item\label{it:ko-composition} Let $K$ be a kernel from $\mathcal X$ to $\mathcal Y$ and $L$ a kernel from $\mathcal X\times\mathcal Y$ to $\mathcal Z$. Then the function that maps $x\in\mathcal X$ and a measurable set $E\subseteq\mathcal Y\times\mathcal Z$ to
    \[
    \int_{y\in\mathcal Y}\int_{z\in\mathcal Z}\mathbf 1_E(y,z)\,L((x,y),\dd z)\,K(x,\dd y)
    \]
    is a kernel from $\mathcal X$ to $\mathcal Y\times\mathcal Z$. In particular, for a probability measure $\mu$ on $\mathcal X$, the joint law $\mu\otimes K$ is a well-defined probability measure.
    \item\label{it:ko-measures} Let $\mu$ be a probability measure on $\mathcal Y$, and let $L$ be a kernel from $\mathcal X\times\mathcal Y$ to $\mathcal Z$. Then the probability measure $\int_{y\in\mathcal Y}L((x,y),\cdot)\,\mu(\dd y)$ on $\mathcal Z$ depends measurably on $(\mu,x)$, i.e., the function $(\mu,x)\mapsto\int_{y\in\mathcal Y}L((x,y),\cdot)\,\mu(\dd y)$ is a kernel from $\Prob(\mathcal Y)\times\mathcal X$ to $\mathcal Z$. In particular, $(\mu,x)\mapsto\int_{y\in\mathcal Y}g(x,y)\,\mu(\dd y)$ is measurable for every bounded measurable function $g:\mathcal X\times\mathcal Y\to\R$.
    \item\label{it:ko-density} Suppose that $\mathcal Y$ is standard Borel, let $c\geq0$, and let $K$ and $L$ be kernels from $\mathcal X$ to $\mathcal Y$ such that $K(x,E)\leq c\,L(x,E)$ for every $x\in\mathcal X$ and every measurable set $E\subseteq\mathcal Y$. Then there is a measurable function $k:\mathcal X\times\mathcal Y\to[0,c]$ such that, for every $x\in\mathcal X$, $k(x,\cdot)$ is a density of $K(x,\cdot)$ with respect to $L(x,\cdot)$.
\end{enumerate}
\end{lemma}

\begin{proof}
Parts~\ref{it:ko-integral} and~\ref{it:ko-composition} are standard~\cite{kallenberg2021foundations}. For~\ref{it:ko-measures}, if $g=\mathbf 1_{A\times B}$ for measurable sets $A\subseteq\mathcal X$ and $B\subseteq\mathcal Y$, then
\[
\int_{y\in\mathcal Y}g(x,y)\,\mu(\dd y)=\mathbf 1_A(x)\,\mu(B),
\]
which is a measurable function of $(\mu,x)$ by the definition of the $\sigma$-algebra of $\Prob(\mathcal Y)$. By the monotone class theorem, it is measurable for every bounded measurable $g$, and applying this to $g(x,y)=L((x,y),E)$ proves the first claim. For~\ref{it:ko-density}, since $\mathcal Y$ is standard Borel, its $\sigma$-algebra is generated by a sequence of sets, and hence by an increasing sequence of finite partitions $\mathcal P_1,\mathcal P_2,\ldots$ of $\mathcal Y$ into measurable sets. Let $k_n(x,y):=K(x,A)/L(x,A)$ for $y\in A\in\mathcal P_n$, where $0/0:=0$, and let $k:=\min\{c,\limsup_nk_n\}$. Then $k_n$, and hence $k$, is measurable and takes values in $[0,c]$. For fixed $x$, under $L(x,\cdot)$, the function $k_n(x,\cdot)$ is the conditional expectation of a density of $K(x,\cdot)$ with respect to $L(x,\cdot)$ given the $\sigma$-algebra generated by $\mathcal P_n$. By the martingale convergence theorem, it converges $L(x,\cdot)$-almost everywhere to this density, so $k(x,\cdot)$ is a density of $K(x,\cdot)$ with respect to $L(x,\cdot)$.
\end{proof}

Integrals with respect to a joint law can be computed in two steps, first over the second coordinate and then over the first. For product measures, this is Fubini's theorem.

\begin{lemma}[Integration against a joint law~\cite{kallenberg2021foundations}]\label{lem:joint-integral}
Let $\mu$ be a probability measure on $\mathcal X$, let $K$ be a kernel from $\mathcal X$ to $\mathcal Y$, and let $g:\mathcal X\times\mathcal Y\to[0,\infty]$ be a measurable function. Then $x\mapsto\int_{y\in\mathcal Y}g(x,y)\,K(x,\dd y)$ is measurable, and
\[
\int_{(x,y)\in\mathcal X\times\mathcal Y}g(x,y)\,(\mu\otimes K)(\dd(x,y))=\int_{x\in\mathcal X}\int_{y\in\mathcal Y}g(x,y)\,K(x,\dd y)\,\mu(\dd x).
\]
The same holds for every bounded measurable function $g:\mathcal X\times\mathcal Y\to\R$. In particular, for a probability measure $\nu$ on $\mathcal Y$,
\begin{align*}
\int_{(x,y)\in\mathcal X\times\mathcal Y}g(x,y)\,(\mu\otimes\nu)(\dd(x,y))&=\int_{x\in\mathcal X}\int_{y\in\mathcal Y}g(x,y)\,\nu(\dd y)\,\mu(\dd x)\\
&=\int_{y\in\mathcal Y}\int_{x\in\mathcal X}g(x,y)\,\mu(\dd x)\,\nu(\dd y).
\end{align*}
\end{lemma}

\paragraph{Regular conditional distributions.}
Let $Z$ and $Y$ be random variables with values in measurable spaces $\mathcal Z$ and $\mathcal Y$. A \emph{regular conditional distribution} of $Y$ given $Z$ is a kernel $K$ from $\mathcal Z$ to $\mathcal Y$ such that, for all measurable sets $E\subseteq\mathcal Z$ and $F\subseteq\mathcal Y$,
\[
\Pr[Z\in E,\ Y\in F]=\int_{z\in E}K(z,F)\,\Law(Z)(\dd z),
\]
i.e., $\Law(Z,Y)=\Law(Z)\otimes K$. Indeed, $K(z,\cdot)$ is the distribution of $Y$ conditioned on $Z=z$. We write $(Y\mid Z=z)$ for a random variable with law $K(z,\cdot)$. The following theorem shows that such conditional distributions exist when $\mathcal Y$ is a standard Borel space.

\begin{theorem}[Existence and uniqueness~\cite{kallenberg2021foundations}]
\label{thm:rcd}
If $\mathcal Y$ is standard Borel, then a regular conditional distribution of $Y$ given $Z$ exists. Any two regular conditional distributions $K,K'$ of $Y$ given $Z$ satisfy $K(z,\cdot)=K'(z,\cdot)$ for $\Law(Z)$-almost every $z$.
\end{theorem}

The next theorem is useful when dealing with kernels from $\mathcal X$ to a product space $\mathcal Y\times\mathcal Z$. For example, the output of a randomized mechanism, which is represented by a kernel, is a pair of a new state and an answer. This theorem allows us to update the distribution of the state of a mechanism after it returns an answer.

\begin{theorem}[Disintegration of kernels~\cite{kallenberg2017random}]
\label{thm:kernel-disintegration}
Let $\mathcal X$, $\mathcal Y$ and $\mathcal Z$ be standard Borel spaces, and let $K$ be a kernel from $\mathcal X$ to $\mathcal Y\times\mathcal Z$. Define $K_{\mathcal Y}$ to be the kernel from $\mathcal X$ to $\mathcal Y$ given by $K_{\mathcal Y}(x,E):=K(x,E\times\mathcal Z)$. Then there is a kernel $K'$ from $\mathcal X\times\mathcal Y$ to $\mathcal Z$ such that, for all $x\in\mathcal X$ and all measurable sets $E\subseteq\mathcal Y$ and $F\subseteq\mathcal Z$,
\[
K(x,E\times F)=\int_{y\in E}K'((x,y),F)\,K_{\mathcal Y}(x,\dd y).
\]
For every $x$, the kernel $y\mapsto K'((x,y),\cdot)$ is a regular conditional distribution of the $\mathcal Z$-component given the $\mathcal Y$-component under $K(x,\cdot)$.
\end{theorem}

\paragraph{Conditional expectations.}
Let $Y$ be a random variable with values in an interval $[-c,c]\subseteq\R$ for a constant $c\geq0$, and let $Z$ be a random variable with values in a measurable space $\mathcal Z$. A \emph{conditional expectation} of $Y$ given $Z$ is a random variable $g(Z)$, where $g:\mathcal Z\to\R$ is a bounded measurable function such that
\[
\E\bigl[Y\,\mathbf 1_E(Z)\bigr]=\E\bigl[g(Z)\,\mathbf 1_E(Z)\bigr]\qquad\text{for every measurable set }E\subseteq\mathcal Z.
\]
A conditional expectation exists, and any two conditional expectations are equal almost surely~\cite{kallenberg2021foundations}. We write $\E[Y\mid Z]$ for a conditional expectation of $Y$ given $Z$, and $\E[Y\mid Z_0,\ldots,Z_t]:=\E[Y\mid(Z_0,\ldots,Z_t)]$. If $K$ is a regular conditional distribution of $Y$ given $Z$, then $g(z):=\int_{y\in[-c,c]}y\,K(z,\dd y)$ is such a function by Lemma~\ref{lem:joint-integral}, because $\Law(Z,Y)=\Law(Z)\otimes K$. That is, the conditional expectation is the expectation of the conditional distribution. Taking $E=\mathcal Z$ gives the \emph{tower property} $\E[\E[Y\mid Z]]=\E[Y]$.

\paragraph{Sequences of kernels.}
The following theorem constructs the law of an interaction that may last forever.

\begin{theorem}[Ionescu-Tulcea~\cite{kallenberg2021foundations}]
\label{thm:ionescu-tulcea}
Let $\mathcal X_0,\mathcal X_1,\ldots$ be measurable spaces, let $\mu_0$ be a probability measure on $\mathcal X_0$, and for every $n\geq1$ let $K_n$ be a kernel from $\mathcal X_0\times\cdots\times\mathcal X_{n-1}$ to $\mathcal X_n$. Then there is a unique probability measure on $\prod_{n\geq0}\mathcal X_n$ that is the law of a sequence $(X_0,X_1,\ldots)$ with the following property: $X_0\sim\mu_0$, and for every $n\geq1$, $K_n$ is a regular conditional distribution of $X_n$ given $(X_0,\ldots,X_{n-1})$. In other words, $X_0$ is drawn from $\mu_0$, and each $X_n$ is drawn from $K_n((X_0,\ldots,X_{n-1}),\cdot)$.
\end{theorem}

If $\mathcal X_n=\mathcal X$ and $K_n((x_0,\ldots,x_{n-1}),\cdot)=K(x_{n-1},\cdot)$ for all $n$, then the resulting sequence is a \emph{Markov chain} with transition kernel $K$. For $x\in\mathcal X$, let $P_x$ denote the law of this Markov chain started at $X_0=x$. Then $x\mapsto P_x$ is a kernel from $\mathcal X$ to $\mathcal X^{\N\cup\{0\}}$, and the law of the chain with $X_0\sim\mu_0$ is the post-processing of $\mu_0$ by this kernel, i.e., it assigns the probability $\int_{x\in\mathcal X}P_x(E)\,\mu_0(\dd x)$ to every measurable set $E\subseteq\mathcal X^{\N\cup\{0\}}$~\cite{kallenberg2021foundations}. A random variable $\tau$ with values in $\N\cup\{0,\infty\}$ is a \emph{stopping time} if, for every $t\in\N\cup\{0\}$, the event $\{\tau=t\}$ is determined by $(X_0,\ldots,X_t)$. The chain has the \emph{strong Markov property}~\cite{kallenberg2021foundations}: for every stopping time $\tau$, conditioned on $\tau$ and $(X_0,\ldots,X_\tau)$, on the event $\{\tau<\infty\}$, the shifted sequence $(X_\tau,X_{\tau+1},\ldots)$ has law $P_{X_\tau}$. That is, given the past up to a stopping time, the future of the chain behaves like a fresh chain started at the current point.

\paragraph{Universally measurable functions.}
To integrate a function $g$ with respect to a probability measure $\mu$, the function $g$ must be measurable; otherwise, $\int_{x\in\mathcal X}g(x)\,\mu(\dd x)$ is not defined. In this paper, we define functions as suprema over the uncountable set of all adversaries, and we need to integrate these suprema with respect to some probability distributions. Consider a supremum of functions $g_\cA$, one for each adversary $\cA$. Even if each of the functions $g_\cA$ is Borel, a supremum of uncountably many Borel functions need not be Borel, so it is not clear a priori that integrals of $\sup_\cA g_\cA$ are defined. We resolve this issue by considering a class of functions that is slightly larger than the class of all measurable functions but whose members can still be integrated with respect to every probability measure.

Let $\mathcal X$ be a standard Borel space with $\sigma$-algebra $\mathcal F$, and let $\mu$ be a probability measure on $\mathcal X$. A set $E\subseteq\mathcal X$ belongs to the \emph{completion} of $\mathcal F$ with respect to $\mu$ if it differs from a measurable set only by part of a probability-zero set, i.e., if there are $A,B\in\mathcal F$ with $A\subseteq E\subseteq B$ and $\mu(B\setminus A)=0$. Such a set $E$ has a well-defined probability $\mu(E):=\mu(A)=\mu(B)$, even though $E$ itself need not be measurable. A set $E\subseteq\mathcal X$ is \emph{universally measurable} if it belongs to the completion of $\mathcal F$ with respect to every probability measure $\mu$ on $\mathcal X$. Thus, the probability of every universally measurable set is well defined under every distribution. Let $\mathcal Y$ be a standard Borel space, e.g., $\R$ or $[-\infty,\infty]$, where $[-\infty,\infty]$ carries the Borel $\sigma$-algebra of its usual topology, under which it is homeomorphic to $[-1,1]$. For a universally measurable set $D\subseteq\mathcal X$, a function $g:D\to\mathcal Y$ is \emph{universally measurable} if $g^{-1}(E)$ is universally measurable for every Borel set $E\subseteq\mathcal Y$. The next lemma shows that, for every probability measure $\mu$, a universally measurable function $g:\mathcal X\to[-\infty,\infty]$ agrees with a Borel function outside a set of $\mu$-probability zero, and thus $\int_{x\in\mathcal X}g(x)\,\mu(\dd x)$ is well defined if $g$ is bounded or takes values in $[0,\infty]$, which is all we need.

\begin{lemma}[Universally measurable functions~\cite{bertsekas1978stochastic}]
\label{lem:universally-measurable}
Let $\mathcal X$ and $\mathcal Y$ be standard Borel spaces. For every universally measurable $g:\mathcal X\to[-\infty,\infty]$ and every probability measure $\mu$ on $\mathcal X$, there is a Borel function $\tilde g:\mathcal X\to[-\infty,\infty]$ with $\mu(\{x:g(x)\neq\tilde g(x)\})=0$. Therefore, $\int_{x\in\mathcal X}g(x)\,\mu(\dd x)$ is well defined if $g$ is bounded or takes values in $[0,\infty]$. Moreover, every Borel function is universally measurable, and if $h:\mathcal X\to\mathcal Y$ and $g:\mathcal Y\to\R$ are universally measurable, then $g\circ h$ is universally measurable~\cite[Proposition~7.44]{bertsekas1978stochastic}.
\end{lemma}

\paragraph{Analytic sets and upper semianalytic functions.}
The above lemma shows that universal measurability suffices to integrate. Later, we define functions that are built from simpler functions by a few operations, and we require them to be universally measurable. Next, we define a subclass of universally measurable functions that is closed under all of these operations. Then, to ensure integrability, we just need to check whether the simpler functions are in this subclass. The challenging operation to deal with is the supremum.

Let $\mathcal X$ and $\mathcal Y$ be standard Borel spaces, let $g:\mathcal X\times\mathcal Y\to\R$ be a function, and consider the function $x\mapsto\sup_yg(x,y)$. To integrate this function, the sets $\{x:\sup_yg(x,y)>c\}$ must be universally measurable for every $c\in\R$. Such a set equals $\{x:\text{there is }y\text{ with }g(x,y)>c\}$, which is the projection of the set $\{(x,y):g(x,y)>c\}$ onto the first coordinate. Projections of Borel sets are not necessarily Borel~\cite{kechris1995classical}, so even if $g$ is a Borel function, $x\mapsto\sup_yg(x,y)$ need not be Borel. The following class of sets is designed to contain such projections.

A set $A\subseteq\mathcal X$ is \emph{analytic} if there is a standard Borel space $\mathcal Y$, a Borel set $B\subseteq\mathcal Y$ and a Borel function $h:\mathcal Y\to\mathcal X$ such that $A=h(B)$. For example, the projection of a Borel set $B\subseteq\mathcal X\times\mathcal Y$ onto $\mathcal X$ is analytic, since the projection $(x,y)\mapsto x$ is a Borel function. Analytic sets have the following properties~\cite{kechris1995classical,bertsekas1978stochastic}: every Borel set is analytic, every analytic set is universally measurable, the preimage of an analytic set under a Borel function is analytic, and countable unions of analytic sets are analytic. Unlike Borel sets, the complement of an analytic set need not be analytic~\cite{kechris1995classical}.

Let $D\subseteq\mathcal X$ be analytic. A function $g:D\to[-\infty,\infty]$ is \emph{upper semianalytic} if the set $\{x\in D:g(x)>c\}$ is analytic for every $c\in\R$. Since analytic sets are universally measurable and the sets $\{g>c\}$, for $c\in\R$, generate the Borel sets of $[-\infty,\infty]$ under preimages, every upper semianalytic function is universally measurable. Lemma~\ref{lem:usa} below shows that upper semianalytic functions are preserved by the operations needed in this paper. It also provides a second tool we need: when a supremum over $y$ is taken, a nearly optimal choice $y^*(x)$ can be selected as a universally measurable function of $x$. This allows us to glue nearly optimal adversaries together in a measurable way. The reference~\cite{bertsekas1978stochastic} works with \emph{lower semianalytic} functions, i.e., functions $g$ such that $-g$ is upper semianalytic, and minimizes instead of maximizes. Lemma~\ref{lem:usa} is obtained by applying the results of~\cite{bertsekas1978stochastic} to $-g$.

\begin{lemma}[Upper semianalytic functions~\cite{bertsekas1978stochastic}]
\label{lem:usa}
Let $\mathcal X$ and $\mathcal Y$ be standard Borel spaces.
\begin{enumerate}[label=(\roman*)]
    \item\label{it:usa-basic} Every Borel function is upper semianalytic. If $g$ is upper semianalytic on $\mathcal Y$ and $h:\mathcal X\to\mathcal Y$ is a Borel function, then $g\circ h$ is upper semianalytic~\cite[Lemma~7.30(3)]{bertsekas1978stochastic}. If $g_1,g_2,\ldots$ are upper semianalytic on $\mathcal X$, then so is $\sup_ng_n$ (because $\{\sup_ng_n>c\}=\bigcup_n\{g_n>c\}$).
    \item\label{it:usa-integral} If $g$ is bounded and upper semianalytic on $\mathcal X\times\mathcal Y$ and $K$ is a kernel from $\mathcal X$ to $\mathcal Y$, then $x\mapsto\int_{y\in\mathcal Y}g(x,y)\,K(x,\dd y)$ is upper semianalytic~\cite[Proposition~7.48]{bertsekas1978stochastic}.
    \item\label{it:usa-sup} Let $D\subseteq\mathcal X\times\mathcal Y$ be a Borel set, let $g$ be bounded and upper semianalytic on $D$, and let $D_x:=\{y:(x,y)\in D\}$ for $x\in\mathcal X$. Then the function $g^*(x):=\sup_{y\in D_x}g(x,y)$, with $\sup\emptyset:=-\infty$, is upper semianalytic on $\mathcal X$~\cite[Proposition~7.47]{bertsekas1978stochastic}. Moreover, for every $\eta>0$, there is a universally measurable function $y^*$, defined on $\{x:D_x\neq\emptyset\}$, such that $y^*(x)\in D_x$ and $g(x,y^*(x))\geq g^*(x)-\eta$ for all such $x$~\cite[Proposition~7.50]{bertsekas1978stochastic}.
\end{enumerate}
\end{lemma}
\section{Measurability Assumptions}\label{sec:measurability-assumptions}
For the view of an adversary interacting with a CM $\cM$ to be a well-defined random variable, and for the view conditioned on a history of the interaction to exist, we need a few standard measurability assumptions on IMs. The sets that define an IM, i.e., its state space, query space and answer space, must be standard Borel spaces, and the randomized function that maps a state-query pair to a state-answer pair must be a kernel, so that we can track the distribution of the states and answers at each step. Since all messages are elements of the universal set $\Univ$, also $\Univ$ must be a standard Borel space, and the query space and the answer space of $\cM$ must be Borel subsets of $\Univ$.

For the definition of DP to be well defined, we need two more assumptions, which ensure that the identifier and the verifier are measurable. As in~\cite{henzinger2026concurrent}, every pair $(m_0,m_1)$ of messages $m_0,m_1\in\Univ$ is itself a message, i.e., $\Univ\times\Univ\subseteq\Univ$, and we denote by $\Univ_{\mathrm{pair}}$ this set of pairs, viewed as a subset of $\Univ$. The identifier $\I(b)$ maps every pair $(m_0,m_1)$ to its component $m_b$. For $\I(b)$ to be measurable, we need $\Univ_{\mathrm{pair}}$ to be a Borel subset of $\Univ$ and, for $b\in\zo$, the function $(m_0,m_1)\mapsto m_b$ from $\Univ_{\mathrm{pair}}$ to $\Univ$ to be Borel. 
We also need the verification function $\phi_\cM$, which maps every finite sequence of messages in $\Univ^*$ to $\top$ or $\bot$, to be measurable. This is equivalent to the set of $\phi_\cM$-valid message sequences being a Borel subset of $\Univ^*$. To our knowledge, all mechanisms and neighboring notions in the literature satisfy these assumptions. In Lemma~\ref{lem:view-well-defined}, we use them to show that the view of an adversary interacting with $\V[\phi_\cM]\circstar\I(b)\circstar\cM$ is a well-defined random variable.

For $\extconcomp$ and the verification functions that model different types of composition, it is not obvious whether these assumptions hold, and thus whether DP for such compositions is well defined. The adversary chooses which mechanisms $\extconcomp$ creates, possibly from an uncountable set of creation messages. So it is not enough that every mechanism that can be created satisfies the assumptions above on its own, and we also need some measurability assumptions on the creation messages, so that we can track the created mechanisms. More specifically, we need the following.

Upon receiving a message, $\extconcomp$ must decide whether it is a creation message $c=(\cM_c,s_c,f_c,\phi_c)$ or a query-index pair $(q,j)$ with $q\in\Univ$ and $j\in\N$. Every query-index pair is a message, and we denote by $\Univ_{\mathrm{index}}\subseteq\Univ$ the set of all query-index pairs. In each case, $\extconcomp$ must extract components of the message and use them: it creates an instance of $\cM_c$ with the initial state $s_c$, or it sends $q$ to the $j$-th created mechanism. So we need the set $\mathcal C$ of creation messages and the set $\Univ_{\mathrm{index}}$ to be Borel subsets of $\Univ$, and we need the functions $(q,j)\mapsto q$, $(q,j)\mapsto j$ and $c\mapsto s_c$ to be Borel. The mechanism $\cM_c$ is not an element of a standard Borel space, so for it we need a different formulation: the transitions of all mechanisms that can be created must together form one kernel that also takes $c$ as an input. The other two components of $c$, namely $f_c$ and $\phi_c$, are not used by $\extconcomp$ itself but by its verification functions, and we discuss them below. For technical reasons, we also partition $\mathcal C$ into the set $\CComp$ of creation messages that create instances of $\extconcomp$ and the set $\CMech:=\mathcal C\setminus\CComp$ of all other creation messages, and we need $\CComp$, and consequently $\CMech$, to be Borel. 
The reason is that $\extconcomp$ can create instances of itself, so its state space is defined recursively. We construct it by recursion on the depth of nesting: a state of $\extconcomp$ lists the creation messages and the current states of the created mechanisms, where the state of a created instance of $\extconcomp$ is again such a list, with a smaller depth of nesting. This construction treats creation messages in $\CComp$ differently from those in $\CMech$ (Section~\ref{sec:measurable-compositions}), so it needs $\CComp$ to be Borel. For the same reason, we assume the joint kernel above only for the creation messages in $\CMech$: for $c\in\CComp$, the created mechanism is $\extconcomp$ itself, whose state space and transition we want to construct, so assuming them would be circular. Using this construction, we prove that the state space of $\extconcomp$ is a standard Borel space and that its transition is a kernel (Lemma~\ref{lem:extconcomp-kernel}).

A verification function for $\extconcomp$ usually performs three kinds of checks. It checks that the message sequence is suitable; it checks that the tradeoff functions of the mechanisms created so far satisfy some condition, e.g., a privacy budget; and it may distinguish the mechanisms that are only assigned diagonal pairs from those that are assigned a nondiagonal pair. Suitability includes two checks for every creation message $c$: $\cM_c$ must be $f_c$-DP w.r.t.\ $\phi_c$, and the pairs assigned to $\cM_c$ must be $\phi_c$-valid. For the verification function to be measurable, each of these checks must be measurable. For the first check of suitability, let $\CDP\subseteq\mathcal C$ be the set of creation messages $c$ such that $\cM_c$ is $f_c$-DP w.r.t.\ $\phi_c$. We need $\CDP$ to be a Borel subset of $\Univ$. 

For the second check of suitability, let $\mathsf{Suit}_{\mathrm{ii}}$ be the set of message sequences that pass this check. For the verification function to be measurable, $\mathsf{Suit}_{\mathrm{ii}}$ must be Borel. Whether a sequence $w$ passes the check depends on the creation messages in $w$, since the pairs assigned to $\cM_c$ are checked using $\phi_c$. Ignoring the other checks, consider the sequences that consist of one creation pair $(c,c)$ followed by pairs $u_1,\ldots,u_k$ assigned to $\cM_c$. Such a sequence is in $\mathsf{Suit}_{\mathrm{ii}}$ if and only if $(u_1,\ldots,u_k)$ is $\phi_c$-valid. So the set of these sequences in $\mathsf{Suit}_{\mathrm{ii}}$ corresponds to the set $\{(c,u):c\in\mathcal C,\ u\text{ is $\phi_c$-valid}\}$. This set is the union, over all $c\in\mathcal C$, of the sets $\{c\}\times\{u:u\text{ is $\phi_c$-valid}\}$. Each of these sets is Borel if $\phi_c$ satisfies the assumption above, but the union is over all possible creation messages, of which there may be uncountably many, and an uncountable union of Borel sets need not be Borel. (Note that the set $\mathsf{Suit}_{\mathrm{ii}}$ collects the sequences of all possible interactions at once, and together they contain every $c\in\mathcal C$ and not just the countably many creation messages in one specific iteration.) Therefore, we need to assume that the union itself, i.e., the set of pairs $(c,u)$ such that $u$ is $\phi_c$-valid, is a Borel subset of $\mathcal C\times\Univ^*$. 

For the budget condition on the tradeoff functions of the created mechanisms, the verification function must extract $f_c$ from $c$, so we need the function $c\mapsto f_c$ to be Borel. This function maps $\mathcal C$ to the set $\TF$ of all tradeoff functions. In Lemma~\ref{lem:tradeoff-space}, we show that $\TF$, with the metric $d(f,f'):=\sup_{x\in[0,1]}|f(x)-f'(x)|$, is a standard Borel space. For the last check, to distinguish the mechanisms that are assigned a nondiagonal pair from those that are only assigned diagonal ones, we only need that the set of diagonal pairs is Borel, which we show in Lemma~\ref{lem:message-formats}.

Finally, in Lemma~\ref{lem:f-borel}, we show that, under these assumptions, every verification function that performs these three kinds of checks is measurable, and thus DP w.r.t.\ it is well defined. To summarize, we make the following assumptions.

\begin{enumerate}[label=(A\arabic*),ref=(A\arabic*),leftmargin=*]
    \item\label{as:im} Every CM $\cM$ used in this paper, including adversaries, satisfies the following. (The same holds for IPMs.)
    \begin{enumerate}[label=(A\arabic{enumi}.\arabic*),ref=(A\arabic{enumi}.\arabic*),leftmargin=*]
        \item\label{as:im-spaces} The state space $S_\cM$ is a standard Borel space, and the query space $Q_\cM$ and the answer space $A_\cM$ are Borel subsets of $\Univ$, which is standard Borel by~\ref{as:univ}. In particular, $Q_\cM$ and $A_\cM$ are standard Borel spaces (Lemma~\ref{lem:standard-borel-properties}).
        \item\label{as:im-kernel} The randomized map $\cM:S_\cM\times Q_\cM\to S_\cM\times A_\cM$ is a kernel from $S_\cM\times Q_\cM$ to $S_\cM\times A_\cM$ (Definition~\ref{def:prelim-kernel}).
    \end{enumerate}
    \item\label{as:ver} We assume that every pair of messages is itself a message, i.e., $\Univ\times\Univ\subseteq\Univ$. We write $\Univ_{\mathrm{pair}}$ for the set $\Univ\times\Univ$ viewed as a subset of $\Univ$, i.e., with the $\sigma$-algebra induced by $\Univ$ instead of the product $\sigma$-algebra. Every verification function $\phi_\cM:\Univ^*\to\{\top,\bot\}$ associated with a CM $\cM$ satisfies the following.
    \begin{enumerate}[label=(A\arabic{enumi}.\arabic*),ref=(A\arabic{enumi}.\arabic*),leftmargin=*]
        \item\label{as:univ} The set $\Univ$ is a standard Borel space.
        \item\label{as:pairs} The set $\Univ_{\mathrm{pair}}$ is a Borel subset of $\Univ$, and, for $b\in\zo$, the function $(m_0,m_1)\mapsto m_b$ from $\Univ_{\mathrm{pair}}$ to $\Univ$ is Borel.
        \item\label{as:ver-borel} The set of $\phi_\cM$-valid message sequences is a Borel subset of $\Univ^*$.
    \end{enumerate}
    \item\label{as:creation} Let $\mathcal C\subseteq\Univ$ denote the set of all creation messages. For $c\in\mathcal C$, we denote by $\cM_c$, $s_c$, $\phi_c$ and $f_c$ the mechanism created by $c$, its initial state, its verification function and its tradeoff function, respectively. Let $\CComp\subseteq\mathcal C$ be the set of creation messages that create an instance of $\extconcomp$, and let $\CMech:=\mathcal C\setminus\CComp$. For $c\in\CComp$, we have $\cM_c=\extconcomp$, and $s_c$ is the empty list. We denote by $\TF$ the set of all tradeoff functions, which is a standard Borel space by Lemma~\ref{lem:tradeoff-space}. Let $\CDP\subseteq\mathcal C$ be the set of creation messages $c$ whose claim is correct, i.e., such that $\cM_c$ is $f_c$-DP w.r.t.\ $\phi_c$. Every query-index pair $(q,j)$ with $q\in\Univ$ and $j\in\N$ is a message, i.e., $\Univ\times\N\subseteq\Univ$, and we write $\Univ_{\mathrm{index}}$ for the set $\Univ\times\N$ viewed as a subset of $\Univ$. Creation messages and query-index pairs are different messages. The following hold.
    \begin{enumerate}[label=(A\arabic{enumi}.\arabic*),ref=(A\arabic{enumi}.\arabic*),leftmargin=*]        
        \item\label{as:creation-formats} The sets $\mathcal C$, $\CComp$ and $\Univ_{\mathrm{index}}$ are Borel subsets of $\Univ$, and the functions $(q,j)\mapsto q$ from $\Univ_{\mathrm{index}}$ to $\Univ$ and $(q,j)\mapsto j$ from $\Univ_{\mathrm{index}}$ to $\N$ are Borel.
        \item\label{as:creation-kernel} There are a standard Borel space $\SMech$ that contains the state spaces of all mechanisms $\cM_c$, $c\in\CMech$, as Borel subsets, and a kernel $\mathbf M$ from $\CMech\times\SMech\times\Univ$ to $\SMech\times\Univ$ such that $\mathbf M((c,s,q),\cdot)=\cM_c(s,q;\cdot)$ whenever $s$ is a state and $q$ a query of $\cM_c$. Moreover, the function $c\mapsto s_c$ from $\CMech$ to $\SMech$ is Borel.
        \item\label{as:creation-tradeoff} The function $c\mapsto f_c$ from $\mathcal C$ to $\TF$ is Borel.
        \item\label{as:creation-ver} The set $\{(c,w)\in\mathcal C\times\Univ^*:w\text{ is $\phi_c$-valid}\}$ is Borel.
        \item\label{as:creation-adm} The set $\CDP$ is Borel.
    \end{enumerate}
\end{enumerate}

We note that all assumptions above hold automatically if $\Univ$ and the state spaces of all IMs in~\ref{as:im} are countable. In this paper, we additionally assume that $\Univ$ contains the special messages $\varnothing$, $\varhalt$, $\top$ and $\mhalt$, which we use as the empty message, to announce a halt of the communication, to acknowledge a creation, and to request a halt of the communication, respectively. The message $\mhalt$ is not a pair, so every verification function rejects every message sequence that contains $\mhalt$ (Section~\ref{subsec:prelim-dp-cm}). 

Assumption~\ref{as:pairs} says that reading the components of a pair is measurable. Our proofs also need two related operations. First, they form pairs from their components. For example, a verification function for $\extconcomp$ checks whether the pairs $(q_0,q_1)$ assigned to a created mechanism are valid for its verification function, so it must form the pair $(q_0,q_1)$ from the two messages $(q_0,j)$ and $(q_1,j)$. Second, to decide whether a mechanism is attacked, they check whether a pair is diagonal, i.e., of the form $(m,m)$. The next lemma shows that both operations are measurable.

\begin{lemma}[Forming pairs and diagonal pairs]\label{lem:message-formats}
The following hold.
\begin{enumerate}[label=(\roman*)]
    \item\label{it:mf-form} The function that maps $(m_0,m_1)\in\Univ\times\Univ$ to the pair $(m_0,m_1)\in\Univ_{\mathrm{pair}}$ is Borel.
    \item\label{it:mf-diagonal} The set of diagonal pairs $(m,m)$, $m\in\Univ$, is a Borel subset of $\Univ$.
\end{enumerate}
\end{lemma}

\begin{proof}
Let $g:\Univ_{\mathrm{pair}}\to\Univ\times\Univ$ be the identity function, i.e., $g(m_0,m_1):=(m_0,m_1)$. Since $\Univ_{\mathrm{pair}}$ and $\Univ\times\Univ$ are the same set, $g$ is a bijection, and its inverse $g^{-1}$ is the function in~\ref{it:mf-form}. We show below that $g$ is Borel. Since the inverse of a Borel bijection between two standard Borel spaces is Borel~\cite[Corollary~15.2]{kechris1995classical}, it follows that $g^{-1}$ is Borel, which proves~\ref{it:mf-form}.

Although $g$ maps every pair to itself, its domain and its range carry different $\sigma$-algebras, so its measurability does not follow automatically. By~\ref{as:pairs}, $\Univ_{\mathrm{pair}}$ is a Borel subset of $\Univ$, so, by Lemma~\ref{lem:standard-borel-properties}, it is a standard Borel space whose Borel subsets are the Borel subsets of $\Univ$ that are contained in $\Univ_{\mathrm{pair}}$. To show that $g$ is Borel, we must show that $g^{-1}(E)$ is a Borel subset of $\Univ_{\mathrm{pair}}$ for every Borel subset $E$ of $\Univ\times\Univ$. Since $g^{-1}(E)\subseteq\Univ_{\mathrm{pair}}$, this holds if and only if $g^{-1}(E)$ is a Borel subset of $\Univ$.

The space $\Univ\times\Univ$ is a standard Borel space with the product $\sigma$-algebra by Lemma~\ref{lem:standard-borel-properties}, i.e., its Borel subsets are the sets in the $\sigma$-algebra generated by the sets $E_0\times E_1$ for Borel subsets $E_0,E_1$ of $\Univ$. Let $\mathcal G$ be the collection of sets $E\subseteq\Univ\times\Univ$ for which $g^{-1}(E)$ is a Borel subset of $\Univ$. Then $\mathcal G$ is a $\sigma$-algebra. Indeed, $\Univ\times\Univ\in\mathcal G$, since $g^{-1}(\Univ\times\Univ)=\Univ_{\mathrm{pair}}$ is a Borel subset of $\Univ$ by~\ref{as:pairs}. If $E\in\mathcal G$, then its complement $(\Univ\times\Univ)\setminus E$ is in $\mathcal G$, since $g^{-1}((\Univ\times\Univ)\setminus E)=\Univ_{\mathrm{pair}}\setminus g^{-1}(E)$ is the difference of two Borel subsets of $\Univ$. If $E_1,E_2,\ldots\in\mathcal G$, then $\bigcup_nE_n\in\mathcal G$, since $g^{-1}(\bigcup_nE_n)=\bigcup_ng^{-1}(E_n)$ is a countable union of Borel subsets of $\Univ$. So it suffices to show that $\mathcal G$ contains every set $E_0\times E_1$, since then it contains every Borel subset of $\Univ\times\Univ$. Let $E_0,E_1$ be Borel subsets of $\Univ$. The preimage $g^{-1}(E_0\times E_1)$ is the set of pairs $(m_0,m_1)\in\Univ_{\mathrm{pair}}$ with $m_0\in E_0$ and $m_1\in E_1$, i.e., the intersection of the preimage of $E_0$ under $(m_0,m_1)\mapsto m_0$ and the preimage of $E_1$ under $(m_0,m_1)\mapsto m_1$. By~\ref{as:pairs}, both functions are Borel, so both preimages are Borel subsets of $\Univ_{\mathrm{pair}}$, and hence of $\Univ$. Therefore, their intersection $g^{-1}(E_0\times E_1)$ is a Borel subset of $\Univ$, and $g$ is Borel.

For~\ref{it:mf-diagonal}, let $\Delta:=\{(u,u):u\in\Univ\}\subseteq\Univ\times\Univ$. A pair $(m_0,m_1)$ is diagonal if and only if $m_0=m_1$, i.e., if and only if $g(m_0,m_1)\in\Delta$. So the set of diagonal pairs is $g^{-1}(\Delta)$. Since $g$ is Borel, it suffices to show that $\Delta$ is in the product $\sigma$-algebra. We will write the complement $(\Univ\times\Univ)\setminus\Delta$ as a countable union of sets $E_0\times E_1$ with Borel sets $E_0,E_1\subseteq\Univ$. Such a union is in the product $\sigma$-algebra, and hence so is its complement $\Delta$.

Since $\Univ$ is standard Borel, its Borel sets are generated by a Polish topology. By the definition of a Polish space, this topology is induced by a metric $d$, and it has a countable dense subset $\{x_1,x_2,\ldots\}$, i.e., every nonempty open set contains some $x_n$. For $n\in\N$ and a rational number $\rho>0$, consider the open ball $B(x_n,\rho)=\{u\in\Univ:d(u,x_n)<\rho\}$ and the set $B'(x_n,\rho):=\{u\in\Univ:d(u,x_n)>\rho\}$ of points outside the closed ball. Both sets are open. Indeed, recall that a set is open if, around each of its points, it contains a small ball. If $d(u,x_n)<\rho$, then, by the triangle inequality, the ball around $u$ of radius $\rho-d(u,x_n)$ is contained in $B(x_n,\rho)$. If $d(u,x_n)>\rho$, then, by the triangle inequality, the ball around $u$ of radius $d(u,x_n)-\rho$ is contained in $B'(x_n,\rho)$. Since every open set is Borel, both sets are Borel. We will show that
\begin{equation}\label{eq:mf-diagonal}
(\Univ\times\Univ)\setminus\Delta=\bigcup_{n\in\N}\ \bigcup_{\rho\in\mathbb Q,\,\rho>0}\bigl((B(x_n,\rho)\times B'(x_n,\rho))\cup(B'(x_n,\rho)\times B(x_n,\rho))\bigr).
\end{equation}
The right-hand side is a countable union of sets $E_0\times E_1$ with Borel sets $E_0,E_1$, so this proves~\ref{it:mf-diagonal}.

First, let $(u,v)$ be in the right-hand side. Then $d(u,x_n)<\rho<d(v,x_n)$ or $d(v,x_n)<\rho<d(u,x_n)$ for some $n$ and $\rho$, so $d(u,x_n)\neq d(v,x_n)$, and hence $u\neq v$. Conversely, let $u\neq v$, and let $r:=d(u,v)$, which is positive since $d$ is a metric. The ball $B(u,r/3)$ is open, by the same argument as for $B(x_n,\rho)$, and it contains $u$, so it contains some $x_n$, i.e., $d(u,x_n)<r/3$. Let $\rho$ be a rational number with $d(u,x_n)<\rho<r/3$. By the triangle inequality, $d(v,x_n)\geq d(u,v)-d(u,x_n)>r-r/3>\rho$. Hence $u\in B(x_n,\rho)$ and $v\in B'(x_n,\rho)$, so $(u,v)$ is in the right-hand side of~\eqref{eq:mf-diagonal}.
\end{proof}

We now show that the view is well defined.

\begin{lemma}[The view is well defined]\label{lem:view-well-defined}
Let $\cM$ be a CM that satisfies~\ref{as:im}, let $\phi_\cM$ be a verification function for $\cM$ that satisfies~\ref{as:ver}, let $\cA$ be an adversary that satisfies~\ref{as:im}, and let $b\in\zo$. Then the view $\View(\cA,\V[\phi_\cM]\circstar\I(b)\circstar\cM)$ is a well-defined random variable with values in a standard Borel space.
\end{lemma}

\begin{proof}
We describe the interaction by a Markov chain whose state, which we call a \emph{configuration}, records everything that is needed for the next step of the interaction. We first define the chain, then show that its transition is a kernel, so that, by Theorem~\ref{thm:ionescu-tulcea}, the chain has a well-defined law, and finally show that the view is a measurable function of the chain.

\emph{The chain.} Let $S_\cA$ and $s_\cA$ be the state space and the initial state of $\cA$, and let $S_\cM$ and $s_\cM$ be those of $\cM$. The set of configurations is
\[
\mathcal X:=S_\cA\times\Univ^*\times S_\cM\times\Univ\times Q_\cA\times\zo,
\]
which is a standard Borel space by Lemma~\ref{lem:standard-borel-properties}. The query space $Q_\cA$ contains every answer that $\cA$ can receive, i.e., $\varnothing$, $\varhalt$ and the elements of $A_\cM$, since $\cA$ computes its first message from $\varnothing$ and its query space matches the answer space of $\V[\phi_\cM]\circstar\I(b)\circstar\cM$ (Section~\ref{subsec:prelim-dp-cm}). A configuration $x=(s_{\mathrm{adv}},w,s_{\mathrm{mech}},m,a,\mathit{halted})\in\mathcal X$ consists of the current state $s_{\mathrm{adv}}$ of the adversary, the sequence $w$ of messages that the verifier has accepted so far, the current state $s_{\mathrm{mech}}$ of $\cM$, the last message $m$ of the adversary, the last answer $a$ that the adversary has received, and a bit $\mathit{halted}$ that is $1$ if and only if the communication has halted. The chain starts at the configuration $X_0:=(s_\cA,(\,),s_\cM,\varnothing,\varnothing,0)$. If $\mathit{halted}=1$, the chain stays at $x$. If $\mathit{halted}=0$, the next configuration is drawn as follows.
\begin{enumerate}[label=(\alph*)]
    \item\label{it:vwd-adv} The adversary draws its new state $s'_{\mathrm{adv}}$ and its next message $m'$ from $\cA(s_{\mathrm{adv}},a;\cdot)$.
    \item\label{it:vwd-reject} If $w\cdot m'$ is not $\phi_\cM$-valid, the verifier halts the communication, and the next configuration is
    \[
    (s'_{\mathrm{adv}},w,s_{\mathrm{mech}},m',\varhalt,1).
    \]
    \item\label{it:vwd-accept} Otherwise, $m'$ is a pair $(m'_0,m'_1)$ with $m'_0,m'_1\in Q_\cM$ (Section~\ref{subsec:prelim-dp-cm}), and the identifier forwards $m'_b$ to $\cM$. The new state $s'_{\mathrm{mech}}$ of $\cM$ and its answer $a'$ are drawn from $\cM(s_{\mathrm{mech}},m'_b;\cdot)$, and the next configuration is
    \[
    (s'_{\mathrm{adv}},w\cdot m',s'_{\mathrm{mech}},m',a',\mathit{halted}'),
    \]
    where $\mathit{halted}':=1$ if $a'=\varhalt$ and $\mathit{halted}':=0$ otherwise.
\end{enumerate}

\emph{The transition is a kernel.} We use two simple facts about kernels. First, a measurable function $g:\mathcal Y\to\mathcal X$ defines the kernel that maps $y\in\mathcal Y$ to the point mass $\delta_{g(y)}$ at $g(y)$. Indeed, for a measurable set $E\subseteq\mathcal X$, the number $\delta_{g(y)}(E)$ is $1$ if $g(y)\in E$ and $0$ otherwise, so the function $y\mapsto\delta_{g(y)}(E)$ is the indicator function of the set $g^{-1}(E)$. This set is measurable since $g$ is measurable, and the indicator function of a measurable set is measurable. Second, let $D$ be a measurable subset of a measurable space $\mathcal Y$, and let $K_1$ be a kernel from $D$ to $\mathcal X$ and $K_2$ a kernel from $\mathcal Y\setminus D$ to $\mathcal X$. Then the function $K$ that agrees with $K_1$ on $D$ and with $K_2$ on $\mathcal Y\setminus D$ is a kernel from $\mathcal Y$ to $\mathcal X$. Indeed, for a measurable set $E\subseteq\mathcal X$ and a Borel set $B\subseteq[0,1]$, the set of $y\in\mathcal Y$ with $K(y,E)\in B$ is the union of the set of $y\in D$ with $K_1(y,E)\in B$ and the set of $y\in\mathcal Y\setminus D$ with $K_2(y,E)\in B$. The first set is a measurable subset of $D$ and the second a measurable subset of $\mathcal Y\setminus D$, and both are measurable subsets of $\mathcal Y$ since $D$ is measurable.

By the second fact, it suffices to show that the transition is a kernel on the set of configurations with $\mathit{halted}=1$ and on the set of configurations with $\mathit{halted}=0$. On the former, the transition is the point mass at $x$, which is a kernel by the first fact. On the latter, the transition consists of two steps: the adversary step~\ref{it:vwd-adv}, and the update step~\ref{it:vwd-reject} or~\ref{it:vwd-accept}, which depends on the configuration and on the outcome of the adversary step. We show that each of the two steps is given by a kernel, and conclude by Lemma~\ref{lem:kernel-operations}~\ref{it:ko-integral} that performing them one after the other is given by a kernel.

\emph{The adversary step.} The function that maps a configuration $x$ to the pair $(s_{\mathrm{adv}},a)$ is Borel by Observation~\ref{obs:coordinates}, and $\cA$ is a kernel by~\ref{as:im-kernel}, which we view as a kernel from $S_\cA\times Q_\cA$ to $S_\cA\times\Univ$, since $A_\cA$ is a Borel subset of $\Univ$ by~\ref{as:im-spaces}. Hence, for every measurable set $F\subseteq S_\cA\times\Univ$, the function $x\mapsto\cA(s_{\mathrm{adv}},a;F)$ is the composition of two measurable functions and thus measurable. So $K_{\mathrm{adv}}(x,\cdot):=\cA(s_{\mathrm{adv}},a;\cdot)$ is a kernel from $\mathcal X$ to $S_\cA\times\Univ$.

\emph{The update step.} The update step takes as input a configuration $x\in\mathcal X$, a new state of the adversary and a message. So let $\mathcal Y:=\mathcal X\times S_\cA\times\Univ$. When Step~\ref{it:vwd-adv} is run, the current configuration, before it is updated, together with the outcome $(s'_{\mathrm{adv}},m')$ of Step~\ref{it:vwd-adv} is a point $y=(x,s'_{\mathrm{adv}},m')\in\mathcal Y$. For $y\in\mathcal Y$, let $K_{\mathrm{upd}}(y,\cdot)$ be the distribution of the next configuration in Steps~\ref{it:vwd-reject} and~\ref{it:vwd-accept}. We will show that $K_{\mathrm{upd}}$ is a kernel from $\mathcal Y$ to $\mathcal X$. Let $D_{\mathrm{acc}}\subseteq\mathcal Y$ be the set of $y=(x,s'_{\mathrm{adv}},m')$ with $x=(s_{\mathrm{adv}},w,s_{\mathrm{mech}},m,a,\mathit{halted})$ such that $w\cdot m'$ is $\phi_\cM$-valid, i.e., the set of inputs on which the verifier accepts $m'$. By the second fact, it suffices to show that $K_{\mathrm{upd}}$ is a kernel on $\mathcal Y\setminus D_{\mathrm{acc}}$ and on $D_{\mathrm{acc}}$, and that $D_{\mathrm{acc}}$ is Borel.
\begin{itemize}
    \item \emph{$D_{\mathrm{acc}}$ is Borel.} Consider the function $\mathrm{app}:\mathcal Y\to\Univ^*$ that maps $y$ to $w\cdot m'$, i.e., appends $m'$ to $w$. It is Borel by Observation~\ref{obs:coordinates}. The set $D_{\mathrm{acc}}$ is the preimage under $\mathrm{app}$ of the set of $\phi_\cM$-valid sequences, which is Borel by~\ref{as:ver-borel}. Since $\mathrm{app}$ is Borel, $D_{\mathrm{acc}}$ is Borel.
    \item \emph{Rejected messages.} On $\mathcal Y\setminus D_{\mathrm{acc}}$, the next configuration is given by Step~\ref{it:vwd-reject}, which is deterministic. It is formed from components of $y$ and the fixed values $\varhalt$ and $1$, so it is a Borel function of $y$ by Observation~\ref{obs:coordinates}. By the first fact, $K_{\mathrm{upd}}$ is a kernel on $\mathcal Y\setminus D_{\mathrm{acc}}$.
    \item \emph{Accepted messages.} On $D_{\mathrm{acc}}$, Step~\ref{it:vwd-accept} first computes the input $(s_{\mathrm{mech}},m'_b)$ of $\cM$, then draws the outcome $(s'_{\mathrm{mech}},a')$ of $\cM$, and finally computes the next configuration from $y$ and this outcome. The function $\mathrm{inp}:D_{\mathrm{acc}}\to S_\cM\times Q_\cM$ that maps $y$ to $(s_{\mathrm{mech}},m'_b)$ is Borel by Observation~\ref{obs:coordinates} and~\ref{as:pairs}, where $S_\cM\times Q_\cM$ is a Borel subset of $S_\cM\times\Univ$ by~\ref{as:im-spaces}. As in the adversary step, since $\cM$ is a kernel by~\ref{as:im-kernel}, the function $y\mapsto\cM(\mathrm{inp}(y);\cdot)$ is a kernel from $D_{\mathrm{acc}}$ to $S_\cM\times A_\cM$. The function $\mathrm{next}$ that maps $y$ and the outcome $(s'_{\mathrm{mech}},a')$ to the next configuration in Step~\ref{it:vwd-accept} is Borel by Observation~\ref{obs:coordinates}, since $\mathit{halted}'$ is the indicator function of the Borel set $\{\varhalt\}$ evaluated at $a'$. For a measurable set $E\subseteq\mathcal X$, the probability that the next configuration is in $E$ is
    \[
    K_{\mathrm{upd}}(y,E)=\int_{(s'_{\mathrm{mech}},a')\in S_\cM\times A_\cM}\mathbf 1_E\bigl(\mathrm{next}(y,s'_{\mathrm{mech}},a')\bigr)\,\cM\bigl(\mathrm{inp}(y);\dd(s'_{\mathrm{mech}},a')\bigr).
    \]
    The integrand is a bounded measurable function of $y$ and $(s'_{\mathrm{mech}},a')$, so, by Lemma~\ref{lem:kernel-operations}~\ref{it:ko-integral}, $y\mapsto K_{\mathrm{upd}}(y,E)$ is measurable. Hence $K_{\mathrm{upd}}$ is a kernel on $D_{\mathrm{acc}}$.
\end{itemize}

\emph{Both steps together.} For a configuration $x$ with $\mathit{halted}=0$ and a measurable set $E\subseteq\mathcal X$, the probability that the next configuration is in $E$ is
\[
K(x,E)=\int_{(s'_{\mathrm{adv}},m')\in S_\cA\times\Univ}K_{\mathrm{upd}}\bigl((x,s'_{\mathrm{adv}},m'),E\bigr)\,K_{\mathrm{adv}}\bigl(x,\dd(s'_{\mathrm{adv}},m')\bigr).
\]
Since $K_{\mathrm{upd}}$ is a kernel, the integrand is a bounded measurable function of $x$ and $(s'_{\mathrm{adv}},m')$, so $x\mapsto K(x,E)$ is measurable by Lemma~\ref{lem:kernel-operations}~\ref{it:ko-integral}. Hence the transition is a kernel on the configurations with $\mathit{halted}=0$, and, by the plan above, it is a kernel $K$ from $\mathcal X$ to $\mathcal X$.

\emph{The law of the chain.} By Theorem~\ref{thm:ionescu-tulcea}, applied with the initial distribution $\delta_{X_0}$ and the kernel $K$ in every step, the sequence $X_0,X_1,\ldots$ of configurations has a unique law on $\mathcal X^{\N\cup\{0\}}$.

\emph{The view.} For $k\geq0$, let $s_{\mathrm{adv},k}$, $m_k$, $a_k$ and $\mathit{halted}_k$ be the state of the adversary, its last message, its last answer and the halting bit in the configuration $X_k$. Then $s_{\mathrm{adv},k}$ is the state of the adversary after it has sent its $k$-th message $m_k$, and $a_k$ is the answer to $m_k$. Let $\tau:=\inf\{k\geq1:\mathit{halted}_k=1\}$ be the step in which the communication halts, where $\inf\emptyset:=\infty$. By Definition~\ref{def:view}, the view is
\[
V:=\begin{cases}\bigl((s_{\mathrm{adv},0},\ldots,s_{\mathrm{adv},\tau}),\,(m_1,a_1,\ldots,m_\tau,a_\tau)\bigr)&\text{if }\tau<\infty,\\\bigl((s_{\mathrm{adv},0},s_{\mathrm{adv},1},\ldots),\,(m_1,a_1,m_2,a_2,\ldots)\bigr)&\text{if }\tau=\infty.\end{cases}
\]
It takes values in the space $\mathcal V$ of pairs of a finite or infinite sequence of states of the adversary and a finite or infinite sequence of messages, which is standard Borel by Lemma~\ref{lem:standard-borel-properties}. It remains to show that $V$ is a measurable function of the chain. We split the sequences of configurations according to the value of $\tau$ and show that $V$ is measurable on each part. For every $t\in\N$, the event $\{\tau=t\}$ is the set of sequences with $\mathit{halted}_1=\cdots=\mathit{halted}_{t-1}=0$ and $\mathit{halted}_t=1$, which is measurable by Observation~\ref{obs:coordinates}. On this event, $V$ is formed from finitely many components of $X_0,\ldots,X_t$, so it is measurable by Observation~\ref{obs:coordinates}. On the event $\{\tau=\infty\}$, every entry of the two sequences in $V$ is a component of some $X_k$, so $V$ is measurable there, since the $\sigma$-algebra of infinite sequences is generated by the cylinder sets. These countably many events cover all sequences of configurations, so $V$ is a measurable function of the chain. Hence $V$ is a random variable with values in $\mathcal V$.
\end{proof}
\section{Measurability of \texorpdfstring{$\extconcomp$}{ExtConComp}}\label{sec:measurable-compositions}
In this section, we show that $\extconcomp$ satisfies Assumption~\ref{as:im}. Its query space and its answer space are $\Univ$, which is a standard Borel space by~\ref{as:univ}. So it remains to define its state space, show that it is a standard Borel space, and show that the transition of $\extconcomp$ is a kernel.

The state of $\extconcomp$ stores, for every created mechanism, its creation message and its current state. A created mechanism may itself be an instance of $\extconcomp$, so the state of a created mechanism may again be a state of $\extconcomp$. However, every state arises after finitely many creations, so this nesting has finite depth. Hence we define the states of nesting depth at most $d$ by induction on $d$:
\[
S^{(0)}:=(\CMech\times\SMech)^*,\qquad S^{(d+1)}:=\bigl((\CMech\times\SMech)\cup(\CComp\times S^{(d)})\bigr)^*\quad\text{for }d\geq0.
\]
That is, a state of depth at most $d+1$ is a list of pairs, each consisting of a creation message and a state of the created mechanism, where the created mechanism is either a mechanism $\cM_c$ with $c\in\CMech$ or an instance of $\extconcomp$ with a state of depth at most $d$. The two sets in the union are disjoint, since $\CMech\cap\CComp=\emptyset$, and a subset of their union is measurable if its intersections with both sets are measurable. By Lemma~\ref{lem:standard-borel-properties}, every $S^{(d)}$ is a standard Borel space, and $S^{(0)}\subseteq S^{(1)}\subseteq\cdots$.

We also need that $S^{(d)}$ is a Borel subset of $S^{(d+1)}$ whose $\sigma$-algebra is the restriction of the $\sigma$-algebra of $S^{(d+1)}$. We show this by induction on $d$. For $d=0$, $S^{(0)}$ is the set of sequences in $S^{(1)}$ all of whose entries are in $\CMech\times\SMech$. If the claim holds for $d-1$, then $\CComp\times S^{(d-1)}$ is such a subset of $\CComp\times S^{(d)}$, and hence $S^{(d)}$ is such a subset of $S^{(d+1)}$. The state set of $\extconcomp$ is
\[
S_\extconcomp:=\bigcup_{d\geq0}S^{(d)},
\]
where a set is measurable if its intersections with $S^{(0)}$ and with the sets $S^{(d+1)}\setminus S^{(d)}$, $d\geq0$, are measurable. These sets are Borel subsets of standard Borel spaces, so $S_\extconcomp$ is standard Borel by Lemma~\ref{lem:standard-borel-properties}, and every $S^{(d)}$ is a measurable subset of $S_\extconcomp$. The initial state is the empty list $(\,)$. In a state $((c_1,s_1),\ldots,(c_k,s_k))$ and on a query $q$, the mechanism $\extconcomp$ behaves as follows.
\begin{itemize}
    \item If $q\in\mathcal C$, it returns the acknowledgment $\top$ and appends $(q,s_q)$ to its state, where $s_q=(\,)$ for $q\in\CComp$.
    \item If $q=(q',j)$ with $j\leq k$, it forwards $q'$ to the $j$-th created mechanism. If $c_j\in\CMech$, the new state and the answer of this mechanism are drawn from $\mathbf M((c_j,s_j,q'),\cdot)$. If $c_j\in \CComp$, they are drawn from the transition of $\extconcomp$ at the state $s_j$ and the query $q'$. Then $\extconcomp$ returns the answer and replaces $s_j$ by the new state.
    \item On every other query, the state does not change, and the answer is a fixed error message. The verifiers we consider never forward such queries.
\end{itemize}

\begin{lemma}[$\extconcomp$ is given by a kernel]\label{lem:extconcomp-kernel}
The transition of $\extconcomp$ is a kernel from $S_\extconcomp\times\Univ$ to $S_\extconcomp\times\Univ$. In particular, $\extconcomp$ satisfies Assumption~\ref{as:im}.
\end{lemma}

\begin{proof}
Write $\extconcomp(s,q;\cdot)$ for the joint distribution of the new state and the answer in the state $s$ on the query $q$. By construction, it is a probability measure on $S_\extconcomp\times\Univ$. It remains to show that, for every measurable set $E\subseteq S_\extconcomp\times\Univ$, the function $g_E(s,q):=\extconcomp(s,q;E)$ is measurable. We repeatedly use the following fact: if a measurable space is the union of countably many measurable sets and the restriction of a function to each of them is measurable, then the function is measurable.

By this fact, it suffices to show that the restriction of $g_E$ to $S^{(d)}\times\Univ$ is measurable for every $d$ and every measurable $E$. We show this by induction on $d$. We split $S^{(d)}\times\Univ$ into the following countably many sets, according to the length $k$ of the state $s=((c_1,s_1),\ldots,(c_k,s_k))$ and the type of the query $q$. For $k\geq0$ and $1\leq j\leq k$, let
\begin{itemize}
    \item $D_k$ be the set of pairs $(s,q)$ such that $s$ has length $k$ and $q\in\mathcal C$,
    \item $D^{\mathrm{mech}}_{k,j}$ be the set of pairs $(s,q)$ such that $s$ has length $k$, $q$ is a pair $(q',j)$ with the index $j$, and $c_j\in\CMech$,
    \item $D^{\mathrm{comp}}_{k,j}$ be the set of pairs $(s,q)$ such that $s$ has length $k$, $q$ is a pair $(q',j)$ with the index $j$, and $c_j\in\CComp$,
\end{itemize}
and let $D_{\mathrm{rest}}$ be the set of the remaining pairs. We show that these sets are Borel. Each of them, except $D_{\mathrm{rest}}$, is the set of pairs $(s,q)$ such that $s$ is in a set of states and $q$ is in a set of queries. So it suffices to show that these sets of states and sets of queries are Borel. A state $s$ is a finite sequence, and its entries are pairs $(c_i,s_i)$. By Observation~\ref{obs:coordinates}~\ref{it:coord-length}, the set of states of length $k$ is Borel. On this set, by Observation~\ref{obs:coordinates}~\ref{it:coord-entry}, the function $s\mapsto c_j$, which takes the $j$-th entry of $s$ and then its first component, is Borel. Hence the set of states of length $k$ with $c_j\in\CMech$ is the preimage of the Borel set $\CMech=\mathcal C\setminus\CComp$ (it is Borel by \ref{as:creation-formats}) under a Borel function, and hence it is Borel. The same holds for $\CComp$. For the queries, the set $\mathcal C$ is Borel by~\ref{as:creation-formats}. Moreover, the set $\Univ_{\mathrm{index}}$ of query-index pairs and the function $(q',j)\mapsto j$ on it are Borel by~\ref{as:creation-formats}, so the set of query-index pairs with the index $j$ is the preimage of $\{j\}$ under a Borel function, and hence it is Borel. Finally, $D_{\mathrm{rest}}$ is the complement of the union of the other sets, which is a countable union of Borel sets. By the fact above, it suffices to show that the restriction of $g_E$ to each of these sets is measurable.

\emph{Creation queries.} On $D_k$, the transition is deterministic: the new state and the answer are
\[
\bigl(((c_1,s_1),\ldots,(c_k,s_k),(q,s_q)),\ \top\bigr).
\]
This is a Borel function of $(s,q)$ by Observation~\ref{obs:coordinates}~\ref{it:coord-build}, since it appends the entry $(q,s_q)$ to $s$, and $q\mapsto s_q$ is Borel on $\CMech$ by~\ref{as:creation-kernel} and constant on $\CComp$. Hence $g_E$ is measurable on $D_k$.

\emph{Queries to a mechanism $\cM_{c_j}$ with $c_j\in\CMech$.} Let $(s,q)\in D^{\mathrm{mech}}_{k,j}$ with $q=(q',j)$. The $j$-th created mechanism draws its new state $s'_j$ and the answer $a$ from $\mathbf M((c_j,s_j,q'),\cdot)$, and the new state $s'$ of $\extconcomp$ is obtained from $s$ by replacing its $j$-th entry $(c_j,s_j)$ by $(c_j,s'_j)$. Hence
\[
g_E(s,q)=\int_{(s'_j,a)\in\SMech\times\Univ}\mathbf 1_E(s',a)\,\mathbf M\bigl((c_j,s_j,q'),\dd(s'_j,a)\bigr),
\]
where $s'$ is the function of $s$ and $s'_j$ described above. The map $(s,q)\mapsto(c_j,s_j,q')$ is Borel by Observation~\ref{obs:coordinates}~\ref{it:coord-entry} and~\ref{as:creation-formats}, since it takes the components of the $j$-th entry of $s$ and a component of $q$. Hence $(s,q)\mapsto\mathbf M((c_j,s_j,q'),\cdot)$ is a kernel by~\ref{as:creation-kernel}. The map $(s,s'_j)\mapsto s'$ replaces an entry of $s$, so it is Borel by Observation~\ref{obs:coordinates}~\ref{it:coord-build}. Hence the integrand is a measurable function of $((s,q),(s'_j,a))$, and $g_E$ is measurable on $D^{\mathrm{mech}}_{k,j}$ by Lemma~\ref{lem:kernel-operations}~\ref{it:ko-integral}.

\emph{Queries to an instance of $\extconcomp$.} Let $(s,q)\in D^{\mathrm{comp}}_{k,j}$ with $q=(q',j)$. Then $d\geq1$ and $s_j\in S^{(d-1)}$. The $j$-th created mechanism draws its new state $s'_j$ and the answer $a$ from $\extconcomp(s_j,q';\cdot)$, and, as before, the new state $s'$ of $\extconcomp$ is obtained from $s$ by replacing $(c_j,s_j)$ by $(c_j,s'_j)$. Hence
\[
g_E(s,q)=\int_{(s'_j,a)\in S_\extconcomp\times\Univ}\mathbf 1_E(s',a)\,\extconcomp\bigl(s_j,q';\dd(s'_j,a)\bigr).
\]
By the induction hypothesis, the restriction of $\extconcomp$ to $S^{(d-1)}\times\Univ$ is a kernel, and hence so is $(s,q)\mapsto\extconcomp(s_j,q';\cdot)$. The map $(s,s'_j)\mapsto s'$ is measurable by the fact above, since, for every $e\geq0$, on the set of $s'_j\in S^{(e)}$, it replaces an entry of $s$ (Observation~\ref{obs:coordinates}~\ref{it:coord-build}) and takes values in $S^{(\max\{d,e+1\})}$. Hence $g_E$ is measurable on $D^{\mathrm{comp}}_{k,j}$ by Lemma~\ref{lem:kernel-operations}~\ref{it:ko-integral}.

\emph{Remaining pairs.} On $D_{\mathrm{rest}}$, the state does not change and the answer is the fixed error message, so $g_E$ is measurable on $D_{\mathrm{rest}}$.
\end{proof}

\section{Measurability of Composition Verification Functions}\label{sec:measurable-verification}
In this section, we show that the verification functions that model compositions satisfy Assumption~\ref{as:ver}. Since the query space and the answer space of $\extconcomp$ are $\Univ$, Assumptions~\ref{as:univ} and~\ref{as:pairs} hold for them, and it remains to show~\ref{as:ver-borel}. We first show that the set $\TF$ of tradeoff functions, which we use in Assumption~\ref{as:creation}, is a standard Borel space.

\begin{lemma}[The space of tradeoff functions]\label{lem:tradeoff-space}
For $f,f'\in\TF$, let $d(f,f'):=\sup_{x\in[0,1]}|f(x)-f'(x)|$. Then $d$ is a metric on $\TF$, and the topology it induces is Polish. Hence $\TF$, with the Borel $\sigma$-algebra of this topology, is a standard Borel space.
\end{lemma}

\begin{proof}
The space of continuous functions from $[0,1]$ to $\R$ with the metric $d$ is Polish~\cite{kechris1995classical}, and a closed subset of a Polish space is Polish~\cite{kechris1995classical}. Therefore, it suffices to show that $\TF$ is closed in this space. Let $f_1,f_2,\ldots\in\TF$, and let $f:[0,1]\to\R$ be a continuous function with $d(f_n,f)\to0$. Since $|f_n(x)-f(x)|\leq d(f_n,f)$, we have $f_n(x)\to f(x)$ for every $x\in[0,1]$. Each of the conditions $f(tx+(1-t)y)\leq tf(x)+(1-t)f(y)$ for $t\in[0,1]$ (convexity), $f(x)\geq f(y)$ for $x\leq y$ (monotonicity), $0\leq f(x)\leq1$, and $f(x)\leq1-x$ is a non-strict inequality between finitely many values of $f$. So it holds for $f$, because it holds for every $f_n$. Since $f$ is continuous, we obtain $f\in\TF$ by Lemma~\ref{lem:tradeoff-characterization}.
\end{proof}

A verification function $\phi$ for $\extconcomp$ determines the type of composition. Every such $\phi$ that we consider performs three kinds of checks. First, the message sequence must be suitable (Definition~\ref{def:suitable}). This includes that the claim of every creation message is correct, i.e., that every creation message is in $\CDP$, and that the pairs assigned to every created mechanism $\cM_c$ form a $\phi_c$-valid sequence. Second, the tradeoff functions of the created mechanisms must satisfy some condition, such as a privacy budget. Third, this condition may depend on which created mechanisms are assigned nondiagonal pairs. To formalize the second and third kinds of checks, let $w$ be a suitable sequence with $n$ creation pairs. For $j\leq n$, let $c_j(w)$ be the $j$-th creation message of $w$, let $\iota_j(w):=1$ if $w$ contains a query pair $((q_0,j),(q_1,j))$ with $q_0\neq q_1$, and let $\iota_j(w):=0$ otherwise. Let
\[
\beta(w):=\bigl((f_{c_1(w)},\iota_1(w)),\ldots,(f_{c_n(w)},\iota_n(w))\bigr)\in(\TF\times\zo)^*
\]
be the sequence of the tradeoff functions in the creation messages, each marked by whether the corresponding mechanism is assigned a nondiagonal pair.

\begin{definition}[Composition verification function]\label{def:comp-ver-func}
Let $B\subseteq(\TF\times\zo)^*$ be a Borel set, called a \emph{budget rule}. The \emph{composition verification function with the budget rule $B$} is the verification function $\phi_B$ such that a message sequence $w$ is $\phi_B$-valid if and only if
\begin{enumerate}[label=(C\arabic*)]
    \item\label{it:cv-suitable} $w$ is suitable, and
    \item\label{it:cv-budget} $\beta(w)\in B$.
\end{enumerate}
\end{definition}

For example, the rule that at most $k$ mechanisms are created and that the $j$-th created mechanism is $f_j$-DP, for fixed tradeoff functions $f_1,\ldots,f_k$, is the set of all $((f'_1,\iota_1),\ldots,(f'_n,\iota_n))$ with $n\leq k$ and $f'_j\geq f_j$ for all $j\leq n$. This set is Borel, since, for each $n$, it is a finite intersection of sets of the form $\{f'_j\geq f_j\}$, which are closed with respect to the metric of Lemma~\ref{lem:tradeoff-space}.

Let $\mathsf{Suit}$ be the set of suitable message sequences, and let $\mathsf{Val}_B$ be the set of $\phi_B$-valid message sequences.

\begin{lemma}[Composition verification functions are measurable]\label{lem:f-borel}
Let $B\subseteq(\TF\times\zo)^*$ be a Borel set. Then $\mathsf{Suit}$ and $\mathsf{Val}_B$ are Borel subsets of $\Univ^*$. In particular, the composition verification function $\phi_B$ satisfies Assumption~\ref{as:ver}, and so does the verification function whose valid sequences are exactly the suitable sequences.
\end{lemma}

\begin{proof}
We first reduce the claim to sequences of a fixed form. Let $\mathrm{Cr}\subseteq\Univ$ be the set of pairs $(c,c)$ with $c\in\mathcal C$, and, for $j\in\N$, let $Q_j\subseteq\Univ$ be the set of query pairs $((q_0,j),(q_1,j))$. A \emph{pattern} of length $t$ is a sequence $\varsigma=(\varsigma_1,\ldots,\varsigma_t)\in(\{\mathsf{cr}\}\cup\N)^t$. It is \emph{admissible} if, for every $i$ with $\varsigma_i=j\in\N$, at least $j$ of the entries $\varsigma_1,\ldots,\varsigma_{i-1}$ are $\mathsf{cr}$. For a pattern $\varsigma$ of length $t$, let
\[
P_\varsigma:=A_1\times\cdots\times A_t\subseteq\Univ^t,\qquad\text{where }A_i:=\mathrm{Cr}\text{ if }\varsigma_i=\mathsf{cr}\text{ and }A_i:=Q_j\text{ if }\varsigma_i=j.
\]
By the definition of suitable sequences, every $w\in\mathsf{Suit}$ is in $P_\varsigma$ for some admissible pattern $\varsigma$. Since $\mathsf{Val}_B\subseteq \mathsf{Suit}$ and there are countably many patterns, $\mathsf{Suit}$ and $\mathsf{Val}_B$ are the unions of the sets $\mathsf{Suit}\cap P_\varsigma$ and $\mathsf{Val}_B\cap P_\varsigma$, respectively, over all admissible patterns $\varsigma$. Hence it suffices to show that $P_\varsigma$ is Borel (Step~1) and that $\mathsf{Suit}\cap P_\varsigma$ and $\mathsf{Val}_B\cap P_\varsigma$ are Borel (Steps~2 and~3). For the rest of the proof, we fix an admissible pattern $\varsigma$ of length $t$, and we let $n_\varsigma$ be the number of entries $\mathsf{cr}$ in $\varsigma$.

\emph{Step 1: $P_\varsigma$ is Borel.} The set $\mathrm{Cr}$ is the set of diagonal pairs $m=(m_0,m_1)$ with $m_0\in\mathcal C$. The set of diagonal pairs is Borel by Lemma~\ref{lem:message-formats}~\ref{it:mf-diagonal}, $m\mapsto m_0$ is Borel on it by~\ref{as:pairs}, and $\mathcal C$ is Borel by~\ref{as:creation-formats}. Hence $\mathrm{Cr}$ is Borel. The set $Q_j$ is the set of pairs $m=(m_0,m_1)$ such that $m_0$ and $m_1$ are query-index pairs with the index $j$, so it is Borel by~\ref{as:pairs} and~\ref{as:creation-formats}. Hence $P_\varsigma$ is a product of Borel sets and therefore Borel.

\emph{Step 2: $\mathsf{Suit}\cap P_\varsigma$ is Borel.} Let $w=(m_1,\ldots,m_t)\in P_\varsigma$ and $j\leq n_\varsigma$. The $j$-th creation message $c_j(w)$ is the first component of $m_i$, where $i$ is the position of the $j$-th entry $\mathsf{cr}$ of $\varsigma$. Let $w_j$ be the sequence of the pairs $(q_0,q_1)$ obtained from the messages $m_i=((q_0,j),(q_1,j))$ at the positions $i$ with $\varsigma_i=j$. The function $w\mapsto(c_j(w),w_j)$ selects entries of $w$, extracts their components and forms pairs of them, so it is Borel by Observation~\ref{obs:coordinates},~\ref{as:pairs},~\ref{as:creation-formats} and Lemma~\ref{lem:message-formats}~\ref{it:mf-form}. Since $\varsigma$ is admissible, $w$ is suitable if and only if, for every $j\leq n_\varsigma$, the creation message $c_j(w)$ is in $\CDP$ and $w_j$ is $\phi_{c_j(w)}$-valid. By~\ref{as:creation-ver}, the set $\mathsf{Val}_{\mathcal C}$ of pairs $(c,v)\in\mathcal C\times\Univ^*$ such that $v$ is $\phi_c$-valid is Borel, and $\CDP$ is Borel by~\ref{as:creation-adm}. Hence
\[
\mathsf{Suit}\cap P_\varsigma=\bigcap_{j\leq n_\varsigma}\bigl\{w\in P_\varsigma:c_j(w)\in\CDP\text{ and }(c_j(w),w_j)\in\mathsf{Val}_{\mathcal C}\bigr\}
\]
is Borel.

\emph{Step 3: $\mathsf{Val}_B\cap P_\varsigma$ is Borel.} We have $\mathsf{Val}_B\cap P_\varsigma=(\mathsf{Suit}\cap P_\varsigma)\cap\{w\in P_\varsigma:\beta(w)\in B\}$, so it suffices to show that $\beta$ is a Borel function from $P_\varsigma$ to $(\TF\times\zo)^{n_\varsigma}$. The function $w\mapsto f_{c_j(w)}$ is Borel as the composition of the Borel function $c_j$ (Step~2) and the Borel function $c\mapsto f_c$ (\ref{as:creation-tradeoff}). Moreover, $\iota_j(w)=0$ if and only if, for every position $i$ with $\varsigma_i=j$, the queries $q_0$ and $q_1$ of $m_i=((q_0,j),(q_1,j))$ satisfy $q_0=q_1$, i.e., the pair $(q_0,q_1)$ is diagonal. The map $m_i\mapsto(q_0,q_1)$ is Borel by~\ref{as:pairs},~\ref{as:creation-formats} and Lemma~\ref{lem:message-formats}~\ref{it:mf-form}, and the set of diagonal pairs is Borel by Lemma~\ref{lem:message-formats}~\ref{it:mf-diagonal}. Hence the set of such $w$ is Borel, so $\iota_j$ is a Borel function.
\end{proof}

The verification function $\phi^{c_1,\ldots,c_n}_{\mathrm{par}}$ of Definition~\ref{def:ver-func-parallel-fixed-mechs} is not a composition verification function, since it also fixes the created mechanisms. The next corollary shows that it is measurable too. Its proof only uses Steps~1--3 of the proof of Lemma~\ref{lem:f-borel}.

\begin{corollary}[$\phi^{c_1,\ldots,c_n}_{\mathrm{par}}$ is measurable]\label{cor:phi-par-borel}
Let $c_1,\ldots,c_n\in\CDP$, and let $\phi:=\phi^{c_1,\ldots,c_n}_{\mathrm{par}}$. Then the set of $\phi$-valid sequences is Borel. Hence $\phi$ satisfies Assumption~\ref{as:ver}.
\end{corollary}

\begin{proof}
We use the notation of the proof of Lemma~\ref{lem:f-borel}. Every $\phi$-valid sequence is suitable, so, as in that proof, it suffices to show that, for every admissible pattern $\varsigma$ of length $t$, the set of $\phi$-valid sequences in $P_\varsigma$ is Borel. Condition~\ref{it:phi-fixed-iii} of Definition~\ref{def:ver-func-parallel-fixed-mechs} says that the first $\min\{n,t\}$ entries of $\varsigma$ are $\mathsf{cr}$, that no later entry of $\varsigma$ is $\mathsf{cr}$, and that $c_j(w)=c_j$ for every $j\leq\min\{n,t\}$. If $\varsigma$ does not satisfy the first two conditions, then no sequence in $P_\varsigma$ is $\phi$-valid. So suppose that it satisfies them. Then $n_\varsigma=\min\{n,t\}$. Then a sequence $w\in P_\varsigma$ is $\phi$-valid if and only if the following hold.
\begin{itemize}
    \item For every $j\leq n_\varsigma$, $c_j(w)=c_j$. The set of such $w$ is the preimage of the single point $\{c_j\}$, which is Borel, under the Borel function $w\mapsto c_j(w)$ (Step~2), so it is Borel.
    \item For every $j\leq n_\varsigma$, $w_j$ is $\phi_{c_j}$-valid. The set of such $w$ is the preimage of the Borel set $\mathsf{Val}_{\mathcal C}$ of Step~2 under the Borel function $w\mapsto(c_j,w_j)$, so it is Borel. Together with the previous condition and $c_j\in\CDP$, this is equivalent to suitability (Condition~\ref{it:phi-fixed-i}). Note that we do not need Assumption~\ref{as:creation-adm} here, because the creation messages are fixed and have correct claims.
    \item There is at most one $j\leq n_\varsigma$ with $\iota_j(w)=1$ (Condition~\ref{it:phi-fixed-ii}). The set of such $w$ is the preimage of a subset of the finite set $\zo^{n_\varsigma}$ under the function $w\mapsto(\iota_1(w),\ldots,\iota_{n_\varsigma}(w))$, which is Borel by Step~3, so it is Borel.
\end{itemize}
Hence the set of $\phi$-valid sequences in $P_\varsigma$ is the intersection of these Borel sets, and thus Borel.
\end{proof}

Finally, we give a simple sufficient condition for Assumption~\ref{as:creation-adm}. If the set $\mathcal C$ of creation messages is countable, then $\CDP$ is Borel, since every subset of a countable subset of $\Univ$ is Borel. However, $\mathcal C$ is uncountable when an adversary can claim an arbitrary tradeoff function for a created mechanism, as in compositions where the privacy guarantees of the created mechanisms are chosen adaptively. In such compositions, usually only countably many different mechanisms, with their initial states and verification functions, can be created, while each of them can be created with uncountably many claimed tradeoff functions. The next lemma shows that, in this case, $\CDP$ is Borel. For this, we describe which mechanism a creation message requests by a function $\kappa$ with countably many values: two creation messages $c$ and $c'$ with $\kappa(c)=\kappa(c')$ request the same mechanism with the same initial state and the same verification function, and they may only differ in their claimed tradeoff functions. The lemma only uses Assumption~\ref{as:creation-tradeoff} from Assumption~\ref{as:creation}.

\begin{lemma}[Sets of correct claims are Borel]\label{lem:adm-borel}
Let $\mathcal K$ be a countable set, and let $\kappa:\mathcal C\to\mathcal K$ be a function such that, for every $k\in\mathcal K$, the set $\{c\in\mathcal C:\kappa(c)=k\}$ is Borel. Suppose that, for all $c,c'\in\mathcal C$ with $\kappa(c)=\kappa(c')$, we have $\cM_c=\cM_{c'}$, $s_c=s_{c'}$ and $\phi_c=\phi_{c'}$. Then $\CDP$ is Borel.
\end{lemma}

\begin{proof}
Fix $k\in\mathcal K$, and let $\cM$, $s$ and $\phi$ be the common mechanism, initial state and verification function of the creation messages $c$ with $\kappa(c)=k$. For $x\in[0,1]$, let
\[
g_k(x):=\inf_\cA T\bigl(\View(\cA,\V[\phi]\circstar\I(0)\circstar\cM),\View(\cA,\V[\phi]\circstar\I(1)\circstar\cM)\bigr)(x),
\]
where the infimum is over all adversaries $\cA$. That is, $g_k(x)$ is the smallest type~II error at the type~I error $x$ that any adversary achieves. By Definition~\ref{def:fdp-cm}, $\cM$ is $f$-DP w.r.t.\ $\phi$ if and only if $f(x)\leq g_k(x)$ for every $x\in[0,1]$. Let
\[
G_k:=\bigl\{f\in\TF:f(x)\leq g_k(x)\text{ for every }x\in[0,1]\bigr\}
\]
be the set of tradeoff functions that are correct claims for $\cM$. For every $x$, the function $f\mapsto f(x)$ is continuous with respect to the metric $d$ of Lemma~\ref{lem:tradeoff-space}, so the set $\{f\in\TF:f(x)\leq g_k(x)\}$ is closed. Hence $G_k$, as an intersection of closed sets, is closed, and in particular Borel. A creation message $c$ with $\kappa(c)=k$ is in $\CDP$ if and only if $f_c\in G_k$. Therefore,
\[
\CDP=\bigcup_{k\in\mathcal K}\bigl\{c\in\mathcal C:\kappa(c)=k\text{ and }f_c\in G_k\bigr\}.
\]
Each set in this union is the intersection of the Borel set $\{c:\kappa(c)=k\}$ with the preimage of the Borel set $G_k$ under the Borel function $c\mapsto f_c$ (\ref{as:creation-tradeoff}). Since $\mathcal K$ is countable, $\CDP$ is a countable union of Borel sets, and hence Borel.
\end{proof}
\section{Missing Proofs in Preliminaries}\label{app:missing-prelim}
In this appendix, we prove Lemmas~\ref{lem:fdp-hs}, \ref{lem:hs-conditioning}, \ref{lem:deterministic-suffice}, \ref{lem:rr}, \ref{lem:cdf} and~\ref{lem:stochastic-order} of Section~\ref{sec:preliminaries}.

\begin{lemma*}[Restatement of Lemma~\ref{lem:fdp-hs}]
Let $f$ be a tradeoff function. Then, for probability measures $\mu^0$ and $\mu^1$, we have $T(\mu^0,\mu^1)\geq f$ if and only if $\HS_\gamma(\mu^1\Vert\mu^0)\leq\hsc{f}(\gamma)$ for every $\gamma>0$. Moreover,
\[
f(x)=\sup_{\gamma>0}\bigl(1-\gamma x-\hsc{f}(\gamma)\bigr)\qquad\text{for every }x\in[0,1].
\]
\end{lemma*}

\begin{proof}
By Lemma~\ref{lem:tradeoff-characterization}, $f$ is convex, continuous and nonincreasing, $0\leq f\leq1$, and $f(1)=0$. We first show the equation of the lemma. For that, we fix $x\in[0,1]$ and prove
\begin{align}
f(x)&\geq\sup_{\gamma>0}\bigl(1-\gamma x-\hsc{f}(\gamma)\bigr)\qquad\text{and}\label{eq:app-hs-lower}\\
f(x)&\leq\sup_{\gamma>0}\bigl(1-\gamma x-\hsc{f}(\gamma)\bigr).\label{eq:app-hs-upper}
\end{align}

By Notation~\ref{not:hs-curve}, for every $\gamma>0$, $\hsc{f}(\gamma)$ is the supremum of $1-f(x')-\gamma x'$ over $x'\in[0,1]$, so the term for $x'=x$ gives $\hsc{f}(\gamma)\geq1-f(x)-\gamma x$, i.e.,
\[
f(x)\geq1-\gamma x-\hsc{f}(\gamma).
\]
Taking the supremum over $\gamma>0$ gives exactly~\eqref{eq:app-hs-lower}.

For~\eqref{eq:app-hs-upper}, it suffices to show that
\[
\forall\epsilon>0\ \exists\gamma>0\text{ such that }1-\gamma x-\hsc{f}(\gamma)\geq f(x)-\epsilon.
\]
Indeed, for each fixed $\epsilon>0$, the existential statement implies
\[
\sup_{\gamma'>0}\bigl(1-\gamma'x-\hsc{f}(\gamma')\bigr)\geq1-\gamma x-\hsc{f}(\gamma)\geq f(x)-\epsilon,
\]
and letting $\epsilon\to0$ gives~\eqref{eq:app-hs-upper}. By Notation~\ref{not:hs-curve}, for fixed $\epsilon$ and $\gamma$, the inequality $1-\gamma x-\hsc{f}(\gamma)\geq f(x)-\epsilon$ is equivalent to $\hsc{f}(\gamma)\leq1-\gamma x-f(x)+\epsilon$, i.e., to $1-f(y)-\gamma y\leq1-\gamma x-f(x)+\epsilon$ for every $y\in[0,1]$, since $\hsc{f}(\gamma)$ is the supremum of $1-f(y)-\gamma y$ over $y\in[0,1]$. Rearranging the last inequality gives $f(y)\geq f(x)-\epsilon-\gamma(y-x)$. Hence, we will show
\begin{equation}\label{eq:app-line-below}
\forall\epsilon>0\ \exists\gamma>0\text{ such that }f(y)\geq f(x)-\epsilon-\gamma(y-x)\qquad\text{for every }y\in[0,1].
\end{equation}
In words, the line through the point $(x,f(x)-\epsilon)$ with the slope $-\gamma$ lies below the graph of $f$. Recall that $x$ is a fixed value in $[0,1]$, and fix $\epsilon>0$. Since $f(1)=0$, every $x$ with $f(x)>0$ is smaller than $1$, so any choice of $x$ falls into one of the following cases.
\begin{itemize}
    \item \textit{Case 1: $f(x)=0$.} Let $\gamma:=\epsilon$. For every $y\in[0,1]$, we have $y-x\geq-x\geq-1$, so $f(x)-\epsilon-\gamma(y-x)\leq-\epsilon+\epsilon=0\leq f(y)$. Hence~\eqref{eq:app-line-below} holds.
    \item \textit{Case 2: $f(x)>0$ and $0<x<1$.} For $y\in[0,1]\setminus\{x\}$, let $\sigma(y):=(f(y)-f(x))/(y-x)$ be the slope of the line through $(x,f(x))$ and $(y,f(y))$. Since $f$ is convex, $\sigma$ is nondecreasing on $[0,1]\setminus\{x\}$. To see this, recall that, for points $z_1<z_2<z_3$ in $[0,1]$, we can write $z_2=tz_1+(1-t)z_3$ with $t=(z_3-z_2)/(z_3-z_1)\in(0,1)$, and convexity gives $f(z_2)\leq tf(z_1)+(1-t)f(z_3)$. Rearranging this inequality shows that the slope of the line through $(z_1,f(z_1))$ and $(z_2,f(z_2))$ is at most the slope of the line through $(z_1,f(z_1))$ and $(z_3,f(z_3))$, which is at most the slope of the line through $(z_2,f(z_2))$ and $(z_3,f(z_3))$. For $y<y'$ in $[0,1]\setminus\{x\}$, we apply this to the three points $x$, $y$ and $y'$ in increasing order. In each of the three possible orders, $\sigma(y)$ and $\sigma(y')$ are two of the three slopes, and $\sigma(y)\leq\sigma(y')$.

    Let $s:=\inf_{y\in(x,1]}\sigma(y)$. This infimum is finite, since $\sigma(y)\geq\sigma(0)$ for every $y>x$. For $y>x$, we have $\sigma(y)\geq s$, i.e., $f(y)\geq f(x)+s(y-x)$. For $y<x$, we have $\sigma(y)\leq\sigma(y')$ for every $y'>x$, so $\sigma(y)\leq s$, and, since $y-x<0$, again $f(y)\geq f(x)+s(y-x)$. Moreover, $s\leq\sigma(1)=-f(x)/(1-x)<0$. Let $\gamma:=-s>0$. Then $f(y)\geq f(x)-\gamma(y-x)$ for every $y\in[0,1]$, which implies~\eqref{eq:app-line-below}.
    \item \textit{Case 3: $f(x)>0$ and $x=0$.} Since $f$ is continuous, there is $\delta\in(0,1]$ such that $f(y)\geq f(0)-\epsilon$ for every $y\in[0,\delta]$. Let $\gamma:=1/\delta$. For $y\in[0,\delta]$, we have $f(y)\geq f(0)-\epsilon\geq f(0)-\epsilon-\gamma y$. For $y\in(\delta,1]$, we have $\gamma y>1\geq f(0)$, so $f(0)-\epsilon-\gamma y<0\leq f(y)$. Hence~\eqref{eq:app-line-below} holds for $x=0$.
\end{itemize}
By the three cases, \eqref{eq:app-line-below} holds. Therefore, for every $\epsilon>0$, there is $\gamma>0$ with $1-\gamma x-\hsc{f}(\gamma)\geq f(x)-\epsilon$, and therefore~\eqref{eq:app-hs-upper} holds. We have also shown~\eqref{eq:app-hs-lower}. Thus, $f(x)=\sup_{\gamma>0}(1-\gamma x-\hsc{f}(\gamma))$, and, since $x\in[0,1]$ is arbitrary, the equation of the lemma holds for every tradeoff function $f$.

\medskip

We now show that, for probability measures $\mu^0$ and $\mu^1$ and the tradeoff function $f$, we have $T(\mu^0,\mu^1)\geq f$ if and only if $\HS_\gamma(\mu^1\Vert\mu^0)\leq\hsc{f}(\gamma)$ for every $\gamma>0$. Let $f':=T(\mu^0,\mu^1)$. By Observation~\ref{obs:hs-curve}~\ref{it:hsc-hs}, $\HS_\gamma(\mu^1\Vert\mu^0)=\hsc{f'}(\gamma)$ for every $\gamma>0$. If $f'\geq f$, then $\hsc{f'}\leq\hsc{f}$ by Observation~\ref{obs:hs-curve}~\ref{it:hsc-mono}, so $\HS_\gamma(\mu^1\Vert\mu^0)\leq\hsc{f}(\gamma)$ for every $\gamma>0$. Conversely, suppose that $\HS_\gamma(\mu^1\Vert\mu^0)\leq\hsc{f}(\gamma)$ for every $\gamma>0$, i.e., $\hsc{f'}(\gamma)\leq\hsc{f}(\gamma)$ for every $\gamma>0$. Since $f'$ is a tradeoff function, the equation of the lemma holds for both $f'$ and $f$. Hence, for every $x\in[0,1]$,
\[
f'(x)=\sup_{\gamma>0}\bigl(1-\gamma x-\hsc{f'}(\gamma)\bigr)\geq\sup_{\gamma>0}\bigl(1-\gamma x-\hsc{f}(\gamma)\bigr)=f(x).\qedhere
\]
\end{proof}

\begin{lemma*}[Restatement of Lemma~\ref{lem:hs-conditioning}]
Let $(X^0,Y^0)$ and $(X^1,Y^1)$ be random variables with values in $\mathcal X\times\mathcal Y$, where $\mathcal Y$ is standard Borel, such that $X^0$ and $X^1$ are identically distributed as $\mu$. Then, for every $\gamma\geq0$,
\[
\HS_\gamma\bigl((X^0,Y^0)\Vert(X^1,Y^1)\bigr)=\E_{x\sim\mu}\Bigl[\HS_\gamma\bigl((Y^0\mid X^0=x)\Vert(Y^1\mid X^1=x)\bigr)\Bigr].
\]
\end{lemma*}

\begin{proof}
The hockey-stick divergence is, up to an additive constant, a special case of $g$-divergences, which Polyanskiy and Wu~\cite{polyanskiy2025information} call $f$-divergences, and thus the result of~\cite[Proposition~7.2]{polyanskiy2025information} applies. We first recall the definition of $g$-divergences and this result. Then, we construct different functions $g$ for the cases $\gamma\geq1$ and $\gamma\in[0,1)$, and show the relation between the hockey-stick divergence and the $g$-divergence. Using this relation, we apply the result of~\cite{polyanskiy2025information} and prove the lemma.

\paragraph{$g$-divergences.} Let $g:(0,\infty)\to\R$ be a convex function with $g(1)=0$. Let $g(0):=\lim_{t\downarrow0}g(t)$. This limit exists in $(-\infty,\infty]$: for $0<t<t'<1$, we can write $t'$ as a convex combination of $t$ and $1$, and convexity together with $g(1)=0$ gives $g(t')\leq\frac{1-t'}{1-t}\,g(t)$. So $t\mapsto g(t)/(1-t)$ is nonincreasing on $(0,1)$, and, as $t\downarrow0$, it converges either to a finite value or to $\infty$. Since $1-t\to1$, so does $g(t)$. Let $g'(\infty):=\lim_{t\to\infty}g(t)/t$. Similarly, for $1<t<t'$, convexity together with $g(1)=0$ gives $g(t)\leq\frac{t-1}{t'-1}\,g(t')$. So $t\mapsto g(t)/(t-1)$ is nondecreasing on $(1,\infty)$, and, as $t\to\infty$, it converges either to a finite value or to $\infty$. Since $(t-1)/t\to1$, so does $g(t)/t$. Therefore, $g'(\infty)\in(-\infty,\infty]$. For probability measures $\mu^0$ and $\mu^1$ on $\mathcal X$, let $\mu_+:=\frac{\mu^0+\mu^1}{2}$, and let $p^0$ and $p^1$ be densities of $\mu^0$ and $\mu^1$ with respect to $\mu_+$. The \emph{$g$-divergence} of $\mu^0$ and $\mu^1$ is
\[
D_g(\mu^0\Vert\mu^1):=\int_{x\in\{p^1>0\}}p^1(x)\,g\Bigl(\frac{p^0(x)}{p^1(x)}\Bigr)\,\mu_+(\dd x)+g'(\infty)\,\mu^0\bigl(\{p^1=0\}\bigr),
\]
where $0\cdot\infty:=0$. The first term compares $\mu^0$ and $\mu^1$ where $\mu^1$ has positive density, and the second term accounts for the part of $\mu^0$ where $\mu^1$ has density $0$.

\paragraph{Result of~\cite{polyanskiy2025information}.} For $b\in\zo$, let $K^b$ be a regular conditional distribution of $Y^b$ given $X^b$, which exists since $\mathcal Y$ is standard Borel. That is, $(Y^b\mid X^b=x)$ in the lemma is distributed as $K^b(x,\cdot)$. Polyanskiy and Wu show that the function $x\mapsto D_g(K^0(x,\cdot)\Vert K^1(x,\cdot))$ is measurable and that
\begin{equation}\label{eq:g-conditioning}
D_g\bigl(\Law(X^0,Y^0)\Vert\Law(X^1,Y^1)\bigr)=\int_{x\in\mathcal X}D_g\bigl(K^0(x,\cdot)\Vert K^1(x,\cdot)\bigr)\,\mu(\dd x).
\end{equation}

\paragraph{The case $\gamma\geq1$.} Let $g(t):=(t-\gamma)_+$. Then $g$ is convex, since it is the maximum of the two affine functions $t\mapsto0$ and $t\mapsto t-\gamma$. Moreover, $g(1)=(1-\gamma)_+=0$, since $\gamma\geq1$, and $g'(\infty)=\lim_{t\to\infty}(t-\gamma)/t=1$. We show that $D_g(\mu^0\Vert\mu^1)=\HS_\gamma(\mu^0\Vert\mu^1)$ for all probability measures $\mu^0$ and $\mu^1$. For $x$ with $p^1(x)>0$, we can move the positive factor $p^1(x)$ into the positive part:
\[
p^1(x)\,g\Bigl(\frac{p^0(x)}{p^1(x)}\Bigr)=p^1(x)\Bigl(\frac{p^0(x)}{p^1(x)}-\gamma\Bigr)_+=\bigl(p^0(x)-\gamma p^1(x)\bigr)_+.
\]
For $x$ with $p^1(x)=0$, we have $(p^0(x)-\gamma p^1(x))_+=p^0(x)$, since $p^0(x)\geq0$. Hence the second term of $D_g(\mu^0\Vert\mu^1)$ is
\[
g'(\infty)\,\mu^0\bigl(\{p^1=0\}\bigr)=\int_{x\in\{p^1=0\}}p^0(x)\,\mu_+(\dd x)=\int_{x\in\{p^1=0\}}\bigl(p^0(x)-\gamma p^1(x)\bigr)_+\,\mu_+(\dd x).
\]
Adding the two terms gives
\[
D_g(\mu^0\Vert\mu^1)=\int\bigl(p^0-\gamma p^1\bigr)_+\,\dd\mu_+=\HS_\gamma(\mu^0\Vert\mu^1),
\]
where the last equation is Lemma~\ref{lem:hs-forms}. Applying this to both sides of~\eqref{eq:g-conditioning} proves the lemma for $\gamma\geq1$.

\paragraph{The case $\gamma\in[0,1)$.} Now $(t-\gamma)_+$ is not a valid choice of $g$, since its value at $t=1$ is $1-\gamma\neq0$. We subtract this value and let $g(t):=(t-\gamma)_+-(1-\gamma)$. Then $g$ is convex, $g(1)=0$, and $g'(\infty)=1$ as before. For $x$ with $p^1(x)>0$, we have
\[
p^1(x)\,g\Bigl(\frac{p^0(x)}{p^1(x)}\Bigr)=\bigl(p^0(x)-\gamma p^1(x)\bigr)_+-(1-\gamma)\,p^1(x).
\]
Moreover, $\int_{x\in\{p^1>0\}}p^1(x)\,\mu_+(\dd x)=\mu^1(\{p^1>0\})=1$, since $\mu^1(\{p^1=0\})=\int_{x\in\{p^1=0\}}p^1(x)\,\mu_+(\dd x)=0$. Hence the first term of $D_g(\mu^0\Vert\mu^1)$ is the first term in the case $\gamma\geq1$ minus $1-\gamma$, while the second term is the same as there. Thus
\[
D_g(\mu^0\Vert\mu^1)=\HS_\gamma(\mu^0\Vert\mu^1)-(1-\gamma)
\]
for all probability measures $\mu^0$ and $\mu^1$. Applying this to both sides of~\eqref{eq:g-conditioning} gives
\[
\HS_\gamma\bigl((X^0,Y^0)\Vert(X^1,Y^1)\bigr)-(1-\gamma)=\int_{x\in\mathcal X}\Bigl(\HS_\gamma\bigl(K^0(x,\cdot)\Vert K^1(x,\cdot)\bigr)-(1-\gamma)\Bigr)\,\mu(\dd x).
\]
Since $\mu$ is a probability measure, the integral of the constant $1-\gamma$ is $1-\gamma$, and adding $1-\gamma$ to both sides proves the lemma for $\gamma\in[0,1)$. In both cases, $x\mapsto\HS_\gamma(K^0(x,\cdot)\Vert K^1(x,\cdot))$ is measurable, since it differs from the measurable function $x\mapsto D_g(K^0(x,\cdot)\Vert K^1(x,\cdot))$ by a constant.
\end{proof}

\begin{lemma*}[Restatement of Lemma~\ref{lem:deterministic-suffice}]
Let $\cM$ be a CM, $\phi_\cM$ a verification function for $\cM$, and $f$ a tradeoff function. If the condition of Definition~\ref{def:fdp-cm} holds for every deterministic adversary $\cA$, then $\cM$ is $f$-DP w.r.t.\ $\phi_\cM$.
\end{lemma*}

\begin{proof}
Fix an adversary $\cA$, and, for $b\in\zo$, denote by
\[
V^b:=\View\bigl(\cA,\V[\phi_\cM]\circstar\I(b)\circstar\cM\bigr)
\]
for short its view in the interaction with $\V[\phi_\cM]\circstar\I(b)\circstar\cM$. The next claim shows that $V^b$ can be obtained from the view of an adversary $\cA_y$, where $\cA_y$ is chosen randomly from a set of deterministic adversaries. That is, denoting the view of $\cA_y$ by $V^b_y$, the random variable $V^b$ is distributed as $\mathrm{rec}(Y,V^b_Y)$, where $Y\sim\nu$ for a distribution $\nu$, and $\mathrm{rec}$ is a function that reconstructs the states of $\cA$ from $Y$ and the messages in $V^b_Y$.

\begin{claim}
There are a probability measure $\nu$ on a standard Borel space $\mathcal Y$, deterministic adversaries $\cA_y$ for $y\in\mathcal Y$, and a Borel function $\mathrm{rec}$ such that, for $b\in\zo$, the following properties hold for $V^b_y:=\View(\cA_y,\V[\phi_\cM]\circstar\I(b)\circstar\cM)$.
\begin{enumerate}[label=(\roman*)]
    \item\label{it:derand-kernel} The function $y\mapsto\Law(V^b_y)$ is a kernel from $\mathcal Y$ to the range of views.
    \item\label{it:derand-dist} Let $Y\sim\nu$, and let $V^b_Y$ be a random variable that, conditioned on $Y=y$, is distributed as $V^b_y$. Then $\mathrm{rec}(Y,V^b_Y)$ is distributed as $V^b$.
\end{enumerate}
\end{claim}

\begin{proof}[Proof of the claim]
We simulate $\cA$ by deterministic adversaries that receive the random numbers of $\cA$ as a parameter $y$. We first simulate one step of $\cA$ by one random number, then define $\nu$ and the adversaries $\cA_y$ and show~\ref{it:derand-kernel}, and finally define $\mathrm{rec}$ and show~\ref{it:derand-dist}.

\emph{One step of $\cA$.} Let $S_\cA$ be the state space and $s_\cA$ the initial state of $\cA$. Since $S_\cA\times Q_\cA$ and $S_\cA\times\Univ$ are standard Borel (Assumptions~\ref{as:im-spaces} and~\ref{as:univ}), the randomization lemma for kernels~\cite{kallenberg2021foundations} gives a Borel function $\mathrm{sim}:S_\cA\times Q_\cA\times[0,1]\to S_\cA\times\Univ$ such that, for every $s\in S_\cA$ and $a\in Q_\cA$, if $U$ is uniformly distributed on $[0,1]$, then $\mathrm{sim}(s,a,U)$ is distributed as $\cA(s,a;\cdot)$. That is, $\mathrm{sim}$ simulates one step of $\cA$ using one uniform random number.

\emph{The adversaries $\cA_y$.} Let $\mathcal Y:=[0,1]^{\N}$, which is standard Borel by Lemma~\ref{lem:standard-borel-properties}~(ii), and let $\nu$ be the law of a sequence of independent random variables that are uniformly distributed on $[0,1]$. For $y=(y_1,y_2,\ldots)\in\mathcal Y$, let $\cA_y$ be the following deterministic adversary. Its state space is $S_\cA\times\N$, and its initial state is $(s_\cA,1)$. In the state $(s,k)$ and on the input $a$, it computes $(s',m):=\mathrm{sim}(s,a,y_k)$, moves to the state $(s',k+1)$, and sends $m$. That is, $\cA_y$ simulates $\cA$, using $y_k$ as the random number of its $k$-th step. All $\cA_y$ have the same state space, which is standard Borel by Lemma~\ref{lem:standard-borel-properties}~(ii), and the same initial state, and the function that maps $(y,(s,k),a)$ to the new state and the message of $\cA_y$ is Borel. Indeed, for each fixed $k$, it is the composition of the Borel functions $(y,s,a)\mapsto(s,a,y_k)$ and $\mathrm{sim}$, followed by $s'\mapsto(s',k+1)$, and a function on $\mathcal Y\times S_\cA\times\N\times Q_\cA$ is Borel if it is Borel for each fixed $k\in\N$. Hence the kernels of the adversaries $\cA_y$, which are point masses at the values of this function, together form a kernel from $\mathcal Y\times S_\cA\times\N\times Q_\cA$ to $S_\cA\times\N\times\Univ$. We extend this kernel to all inputs $a\in\Univ$ by the convention in Subsection~\ref{subsec:app-transcripts}, i.e., for $a\notin Q_\cA$, the adversary keeps its state and sends $\mhalt$. The extension is again a kernel, so the adversaries $\cA_y$, $y\in\mathcal Y$, depend measurably on $y$ in the sense of Definition~\ref{def:measurable-family}, since their initial state $(s_\cA,1)$ does not depend on $y$. This is the condition of Lemma~\ref{lem:conditional-mechanism}~\ref{it:cm-kernel}. By this lemma and Lemma~\ref{lem:conditional-mechanism}~\ref{it:cm-equivalence}, applied at the empty history, $y\mapsto\Law(V^b_y)$ is a kernel, which proves~\ref{it:derand-kernel}.

\emph{The function $\mathrm{rec}$.} Since $\cA_y$ is deterministic, its view $V^b_y$ is the transcript $(m_1,m_2,\ldots)$ of the exchanged messages (Remark~\ref{rem:deterministic-view}). From $y$ and this transcript, we compute the states of $\cA$ in the simulation as follows. Let $s^0:=s_\cA$ and $m_0:=\varnothing$, and, for $k\geq1$, let $s^k$ be the first component of $\mathrm{sim}(s^{k-1},m_{2k-2},y_k)$. Let
\[
\mathrm{rec}\bigl(y,(m_1,m_2,\ldots)\bigr):=\bigl((s^0,s^1,\ldots),(m_1,m_2,\ldots)\bigr),
\]
where the sequence of states has one entry more than the number of messages of the adversary in the transcript, as in Definition~\ref{def:view}. Each $s^k$ is obtained by applying the Borel function $\mathrm{sim}$ finitely many times, so $\mathrm{rec}$ is Borel.

\emph{Proof of~\ref{it:derand-dist}.} Let $Y\sim\nu$. Consider the Markov chain of the proof of Lemma~\ref{lem:view-well-defined} for the interaction of $\cA_Y$ with $\V[\phi_\cM]\circstar\I(b)\circstar\cM$, i.e., conditioned on $Y=y$, the chain for $\cA_y$. Its configurations have the form $((s,k),w,s_{\mathrm{mech}},m,a,\hflag)$. Let $\tilde X_0,\tilde X_1,\ldots$ be this chain with every adversary state $(s,k)$ replaced by $s$. Then $\tilde X_t$ is a configuration of the chain for $\cA$. We show that $\tilde X_0,\tilde X_1,\ldots$ is distributed as the chain $X_0,X_1,\ldots$ for $\cA$. Both chains start at the same configuration $x_{\mathrm{init}}$. By the uniqueness part of Theorem~\ref{thm:ionescu-tulcea}, it suffices to show that, for every $t$, conditioned on $Y_1,\ldots,Y_t$ and the first $t+1$ configurations of the chain for $\cA_Y$, the next configuration $\tilde X_{t+1}$ is distributed as $K(\tilde X_t,\cdot)$, where $K$ is the transition of the chain for $\cA$. If the communication has halted, both transitions keep the configuration. Otherwise, the adversary has sent $t$ messages so far, so it is in a state $(s,t+1)$, and the next transition works as follows.
\begin{itemize}
    \item \emph{Adversary step.} $\cA_Y$ draws its new state and message as $\mathrm{sim}(s,a,Y_{t+1})$. The first $t$ transitions use only $Y_1,\ldots,Y_t$, and, under $\nu$, the coordinate $Y_{t+1}$ is uniformly distributed on $[0,1]$ and independent of $Y_1,\ldots,Y_t$. Hence $Y_{t+1}$ is independent of $Y_1,\ldots,Y_t$ and the first $t+1$ configurations, so, conditioned on them, it is still uniformly distributed on $[0,1]$, and, by the choice of $\mathrm{sim}$, the new state and message are distributed as $\cA(s,a;\cdot)$. This is the adversary step of $\cA$.
    \item \emph{Mechanism step.} It uses only the components $w$, $s_{\mathrm{mech}}$ and the new message, and not the state of the adversary. So it is the same as in the chain for $\cA$.
\end{itemize}
This conditional distribution depends only on $\tilde X_t$, so it is also the conditional distribution of $\tilde X_{t+1}$ given $\tilde X_0,\ldots,\tilde X_t$. Hence $\tilde X$ and $X$ are identically distributed. By Lemma~\ref{lem:view-well-defined}, $V^b=v(X)$ for the Borel function $v$ of its proof. Moreover, $\mathrm{rec}(Y,V^b_Y)=v(\tilde X)$, since the states that $\mathrm{rec}$ computes from $Y$ and the transcript are exactly the first components $s$ of the adversary states $(s,k)$ in the chain for $\cA_Y$. Therefore, $\mathrm{rec}(Y,V^b_Y)$ is distributed as $V^b$.
\end{proof}

Let $\nu$, $\cA_y$, $V^b_y$, $\mathrm{rec}$, $Y$ and $V^b_Y$ be as in the claim. Let $\gamma>0$. By the claim, $V^b$ is distributed as $\mathrm{rec}(Y,V^b_Y)$ for both $b\in\zo$. Hence
\begin{align*}
\HS_\gamma\bigl(V^1\Vert V^0\bigr)&=\HS_\gamma\bigl(\mathrm{rec}(Y,V^1_Y)\Vert\mathrm{rec}(Y,V^0_Y)\bigr)\\
&\leq\HS_\gamma\bigl((Y,V^1_Y)\Vert(Y,V^0_Y)\bigr)&&\text{by Lemma~\ref{lem:hs-post}}\\
&=\E_{y\sim\nu}\bigl[\HS_\gamma(V^1_y\Vert V^0_y)\bigr]&&\text{by Lemma~\ref{lem:hs-conditioning}}\\
&\leq\hsc{f}(\gamma).
\end{align*}
Here, Lemma~\ref{lem:hs-conditioning} applies since $Y$ has the distribution $\nu$ for both values of the secret bit, $y\mapsto\Law(V^b_y)$ is a regular conditional distribution of $V^b_Y$ given $Y$ by the claim, and views take values in a standard Borel space (Lemma~\ref{lem:view-well-defined}). For the last inequality, every $\cA_y$ is a deterministic adversary, so, by assumption, $T(V^0_y,V^1_y)\geq f$, and hence $\HS_\gamma(V^1_y\Vert V^0_y)\leq\hsc{f}(\gamma)$ by Lemma~\ref{lem:fdp-hs}. Since $\gamma>0$ is arbitrary, Lemma~\ref{lem:fdp-hs} gives $T(V^0,V^1)\geq f$. Since $\cA$ is arbitrary, $\cM$ is $f$-DP w.r.t.\ $\phi_\cM$.
\end{proof}

\begin{lemma*}[Restatement of Lemma~\ref{lem:rr}]
Let $l\in[0,\infty]$. Then $f_{\mathrm{RR},l}$ is symmetric, and $f_{\mathrm{RR},l}$ is the tradeoff function $f_{\eps,\delta}$ of Definition~\ref{def:eps-delta-dp} with $\eps=l$ and $\delta=0$ if $l<\infty$, and $f_{\mathrm{RR},\infty}=0$ otherwise. Moreover, for every $\gamma\geq1$,
\[
\HS_\gamma(\rho^0_l\Vert\rho^1_l)=\HS_\gamma(\rho^1_l\Vert\rho^0_l)=\hsc{\mathrm{RR},l}(\gamma)=
\begin{cases}
\dfrac{(e^l-\gamma)_+}{1+e^l}, & l<\infty,\\
1, & l=\infty,
\end{cases}
\]
and, for every $\gamma\geq1$, the function $l\mapsto\hsc{\mathrm{RR},l}(\gamma)$ is nondecreasing and continuous on $[0,\infty]$.
\end{lemma*}

\begin{proof}
Fix $l\in[0,\infty]$.

\paragraph{$f_{\mathrm{RR},l}$ is symmetric.} For every test $\psi$, define the test $\psi'(r):=\psi(-r)$. It follows directly from the definition of $\rho^0_l$ and $\rho^1_l$ (Notation~\ref{not:rr}) that
\[
\int\psi'(r)\,\rho^1_l(\dd r)=\int\psi(r)\,\rho^0_l(\dd r)\qquad\text{and}\qquad\int\psi'(r)\,\rho^0_l(\dd r)=\int\psi(r)\,\rho^1_l(\dd r).
\]
Hence, for every test $\psi$, there exists a corresponding test $\psi'$ such that the type~I and type~II errors of $\psi$ for $(\rho^0_l,\rho^1_l)$ are the type~I and type~II errors of $\psi'$ for $(\rho^1_l,\rho^0_l)$. Therefore, by Definition~\ref{def:tradeoff}, $T(\rho^1_l,\rho^0_l)\leq T(\rho^0_l,\rho^1_l)$, since the infimum in the definition of $T(\rho^1_l,\rho^0_l)$ is over a set that contains the set in the definition of $T(\rho^0_l,\rho^1_l)$. By an identical argument with the roles of $\rho^0_l$ and $\rho^1_l$ exchanged, $T(\rho^0_l,\rho^1_l)\leq T(\rho^1_l,\rho^0_l)$. Therefore,
\[
f_{\mathrm{RR},l}=T(\rho^0_l,\rho^1_l)=T(\rho^1_l,\rho^0_l)=f_{\mathrm{RR},l}^{-1},
\]
where the last equation is Lemma~\ref{lem:inverse}, and $f_{\mathrm{RR},l}$ is symmetric.

\paragraph{The hockey-stick curve $\hsc{\mathrm{RR},l}$.} Let $\gamma\geq1$. By Observation~\ref{obs:rr-sum}, the probability measure $\mu_+:=\frac12(\rho^0_l+\rho^1_l)$ of Lemma~\ref{lem:hs-forms} gives the probability $\frac12$ to each of $-1$ and $+1$. Hence the densities of $\rho^0_l$ and $\rho^1_l$ with respect to $\mu_+$ are $p^0(r)=2\rho^0_l(\{r\})$ and $p^1(r)=2\rho^1_l(\{r\})$, and Lemma~\ref{lem:hs-forms} gives
\[
\HS_\gamma(\rho^0_l\Vert\rho^1_l)=\sum_{r\in\{-1,+1\}}\frac12\bigl(2\rho^0_l(\{r\})-2\gamma\rho^1_l(\{r\})\bigr)_+=\sum_{r\in\{-1,+1\}}\bigl(\rho^0_l(\{r\})-\gamma\rho^1_l(\{r\})\bigr)_+.
\]
If $l<\infty$, then, by Notation~\ref{not:rr}, $\rho^0_l(\{-1\})=\rho^1_l(\{+1\})=e^l/(1+e^l)$ and $\rho^0_l(\{+1\})=\rho^1_l(\{-1\})=1/(1+e^l)$. So the term for $r=-1$ is $(e^l-\gamma)_+/(1+e^l)$, and the term for $r=+1$ is $(1-\gamma e^l)_+/(1+e^l)=0$, since $\gamma e^l\geq1$. Hence $\HS_\gamma(\rho^0_l\Vert\rho^1_l)=(e^l-\gamma)_+/(1+e^l)$. If $l=\infty$, then $\rho^0_l(\{-1\})=1$ and $\rho^1_l(\{-1\})=0$, so the term for $r=-1$ is $1$ and the term for $r=+1$ is $(0-\gamma)_+=0$, and $\HS_\gamma(\rho^0_l\Vert\rho^1_l)=1$. Exchanging the roles of $-1$ and $+1$ in this computation gives the same values for $\HS_\gamma(\rho^1_l\Vert\rho^0_l)$. Finally, $\HS_\gamma(\rho^1_l\Vert\rho^0_l)=\hsc{\mathrm{RR},l}(\gamma)$ by Observation~\ref{obs:hs-curve}~\ref{it:hsc-hs} and Notation~\ref{not:rr-tradeoff}.

\paragraph{The tradeoff function $f_{\mathrm{RR},l}$.} If $l=\infty$, the test $\psi(r):=\mathbf 1\{r=+1\}$ has the type~I error $\rho^0_\infty(\{+1\})=0$ and the type~II error $1-\rho^1_\infty(\{+1\})=0$. Hence $T(\rho^0_\infty,\rho^1_\infty)(x)=0$ for every $x\in[0,1]$, i.e., $f_{\mathrm{RR},\infty}=0$. Now let $l<\infty$, and let $f':=f_{l,0}$ be the tradeoff function of Definition~\ref{def:eps-delta-dp} with $\eps=l$ and $\delta=0$, i.e., $f'(x)=\max\{0,1-e^lx,e^{-l}(1-x)\}$ for every $x\in[0,1]$. Let $x_0:=1/(1+e^l)$. We have $1-e^lx\geq e^{-l}(1-x)$ if and only if $(e^l-1)\geq(e^{2l}-1)x$, which holds if and only if $x\leq x_0$ (for $l=0$, the two expressions are equal). Moreover, for every $x\in[0,1]$, we have $e^{-l}(1-x)\geq0$, so the term $0$ in the maximum never matters. Hence $f'(x)=1-e^lx$ for $x\in[0,x_0]$ and $f'(x)=e^{-l}(1-x)$ for $x\in[x_0,1]$. Let $\gamma\geq1$. We next compute $\hsc{f'}(\gamma)=\sup_{x\in[0,1]}(1-f'(x)-\gamma x)$ at each range.
\begin{itemize}
    \item For every $x\in[0,x_0]$, we have $1-f'(x)-\gamma x=(e^l-\gamma)x$. Its maximum is $(e^l-\gamma)x_0$ at $x=x_0$ if $e^l\geq\gamma$, and $0$ at $x=0$ otherwise, i.e.,
    \[
    \sup_{x\in[0,x_0]}\bigl(1-f'(x)-\gamma x\bigr)=\frac{(e^l-\gamma)_+}{1+e^l}.
    \]
    \item For every $x\in[x_0,1]$, we have $1-f'(x)-\gamma x=1-e^{-l}+(e^{-l}-\gamma)x$, which is nonincreasing in $x$ since $\gamma\geq1\geq e^{-l}$. Its maximum is at $x=x_0$, where it equals $(e^l-\gamma)x_0$ as in the previous case, which is at most $(e^l-\gamma)_+/(1+e^l)$.
\end{itemize}
Hence $\hsc{f'}(\gamma)=(e^l-\gamma)_+/(1+e^l)=\hsc{\mathrm{RR},l}(\gamma)$ for every $\gamma\geq1$. Both $f'$ and $f_{\mathrm{RR},l}$ are symmetric. For a symmetric tradeoff function $g$ and $\gamma\in(0,1)$, Lemma~\ref{lem:hs-swap} gives $\hsc{g}(\gamma)=1-\gamma+\gamma\,\hsc{g}(1/\gamma)$, where $1/\gamma>1$. So the hockey-stick curve of a symmetric tradeoff function on $(0,\infty)$ is determined by its values on $[1,\infty)$. Therefore, $\hsc{f'}(\gamma)=\hsc{\mathrm{RR},l}(\gamma)$ for every $\gamma\in(0,\infty)$, and Lemma~\ref{lem:fdp-hs} gives $f_{\mathrm{RR},l}=f'$.

\paragraph{Properties of $l\mapsto\hsc{\mathrm{RR},l}(\gamma)$.} Let $\gamma\geq1$. For $l\in[0,\infty)$, we have $\hsc{\mathrm{RR},l}(\gamma)=0$ if $e^l\leq\gamma$, and $\hsc{\mathrm{RR},l}(\gamma)=(e^l-\gamma)/(1+e^l)=1-(1+\gamma)/(1+e^l)$ if $e^l\geq\gamma$. Both expressions are continuous and nondecreasing in $l$, and they both equal $0$ at $e^l=\gamma$. Hence, $l\mapsto\hsc{\mathrm{RR},l}(\gamma)$ is continuous and nondecreasing on $[0,\infty)$, and it tends to $1=\hsc{\mathrm{RR},\infty}(\gamma)$ as $l\to\infty$. Therefore, it is nondecreasing and continuous on $[0,\infty]$.
\end{proof}

\begin{lemma*}[Restatement of Lemma~\ref{lem:cdf}]
Let $F:[0,\infty)\to\R$. Then there is a probability distribution $\mu$ on $[0,\infty]$ with $F=F_\mu$ if and only if $F$ is nondecreasing, right-continuous and takes values in $[0,1]$. In this case, $\mu$ is unique, and $\mu(\{\infty\})=1-\lim_{x\to\infty}F(x)$.
\end{lemma*}

\begin{proof}
We use the following two properties of a measure $\nu$, which follow from its countable additivity (see, e.g.,~\cite{billingsley1995probability}).
\begin{itemize}
    \item \emph{Continuity from below:} if $E_1\subseteq E_2\subseteq\cdots$ are measurable sets, then $\nu(\bigcup_kE_k)=\lim_{k\to\infty}\nu(E_k)$.
    \item \emph{Continuity from above:} if $E_1\supseteq E_2\supseteq\cdots$ are measurable sets and $\nu(E_1)<\infty$, then $\nu(\bigcap_kE_k)=\lim_{k\to\infty}\nu(E_k)$.
\end{itemize}

Suppose $F=F_\mu$ for a probability distribution $\mu$ on $[0,\infty]$. Then $F$ takes values in $[0,1]$. If $x\leq x'$, then $[0,x]\subseteq[0,x']$, so $F(x)\leq F(x')$. Let $x\in[0,\infty)$, and let $x_1\geq x_2\geq\cdots$ be a sequence in $[0,\infty)$ with $\lim_kx_k=x$. Then the sets $[0,x_k]$ are decreasing and their intersection is $[0,x]$, so $F(x_k)=\mu([0,x_k])\to\mu([0,x])=F(x)$ by the continuity of $\mu$ from above. Since $F$ is nondecreasing, this shows that $F$ is right-continuous.

Conversely, suppose $F$ is nondecreasing, right-continuous and takes values in $[0,1]$. Since $F$ is nondecreasing and bounded, the limit $c:=\lim_{x\to\infty}F(x)$ exists, and $c\in[0,1]$. We extend $F$ to the function $\bar F:\R\to[0,1]$ that is $0$ on $(-\infty,0)$ and equals $F$ on $[0,\infty)$. Then $\bar F$ is nondecreasing, since $F\geq0$. It also follows directly from the definition of $\bar F$ and the right-continuity of $F$ that $\bar F$ is right-continuous. By~\cite[Theorem~12.4]{billingsley1995probability}, there is a measure $\nu$ on $\R$ with $\nu((x,x'])=\bar F(x')-\bar F(x)$ for all $x<x'$. We now compute $\nu$ on the sets that we need.
\begin{itemize}
    \item By the definition of $\bar F$, $\nu((-k,-1/k])=\bar F(-1/k)-\bar F(-k)=0$ for every $k\in\N$. The sets $(-k,-1/k]$, $k\in\N$, are increasing and their union is $(-\infty,0)$, so, by the continuity of $\nu$ from below, $\nu((-\infty,0))=\lim_{k\to\infty}\nu((-k,-1/k])=0$.
    \item Let $x\in[0,\infty)$. For every $k\in\N$, we have $\nu((-1/k,x])=\bar F(x)-\bar F(-1/k)=F(x)$. The sets $(-1/k,x]$, $k\in\N$, are decreasing, their intersection is $[0,x]$, and $\nu((-1,x])=F(x)<\infty$. So, by the continuity of $\nu$ from above, $\nu([0,x])=\lim_{k\to\infty}\nu((-1/k,x])=F(x)$.
    \item The sets $[0,k]$, $k\in\N$, are increasing and their union is $[0,\infty)$. So, by the continuity of $\nu$ from below and the previous item, $\nu([0,\infty))=\lim_{k\to\infty}F(k)=c$, where the last equation holds since $F$ is nondecreasing.
\end{itemize}
Let $\mu(A):=\nu(A\cap[0,\infty))+(1-c)\mathbf 1_A(\infty)$ for every Borel set $A\subseteq[0,\infty]$. Then $\mu$ is a probability distribution on $[0,\infty]$ with $F_\mu=F$:
\begin{itemize}
    \item $\mu$ is a measure, since it is the sum of the restriction of $\nu$ to $[0,\infty)$ and the point mass at $\infty$ multiplied by $1-c\geq0$, and its total mass is $\mu([0,\infty])=\nu([0,\infty))+(1-c)=c+1-c=1$.
    \item For every $x\in[0,\infty)$, we have $\infty\notin[0,x]$, so $F_\mu(x)=\mu([0,x])=\nu([0,x])=F(x)$ by the second item above.
\end{itemize}

By Lemma~\ref{lem:measure-uniqueness}, the probability measure $\mu$ is unique, since a probability measure on $[0,\infty]$ is determined by its cumulative distribution function. Finally, we show $\mu(\{\infty\})=1-\lim_{x\to\infty}F(x)$. Since $[0,\infty]$ is the disjoint union of $[0,\infty)$ and $\{\infty\}$, and $\mu([0,\infty])=1$, we have $\mu(\{\infty\})=1-\mu([0,\infty))$. The sets $[0,k]$, $k\in\N$, are increasing and their union is $[0,\infty)$, so, by the continuity of $\mu$ from below, $\mu([0,\infty))=\lim_{k\to\infty}\mu([0,k])=\lim_{k\to\infty}F(k)$. Since $F$ is nondecreasing, $\lim_{k\to\infty}F(k)=\lim_{x\to\infty}F(x)$.
\end{proof}

\begin{lemma*}[Restatement of Lemma~\ref{lem:stochastic-order}]
Let $X$ and $X'$ be random variables with values in $[0,\infty]$ such that $X'$ is stochastically larger than or equal to $X$. Then, for every bounded, nondecreasing, Borel function $\psi:[0,\infty]\to\R$, we have $\E_X[\psi(X)]\leq\E_{X'}[\psi(X')]$.
\end{lemma*}

\begin{proof}
By Lemma~\ref{lem:cdf}, $F_X$ and $F_{X'}$ are nondecreasing and right-continuous. For $u\in(0,1)$, let
\[
F_X^{-1}(u):=\inf\{x\in[0,\infty):F_X(x)\geq u\}\qquad\text{and}\qquad F_{X'}^{-1}(u):=\inf\{x\in[0,\infty):F_{X'}(x)\geq u\},
\]
where $\inf\emptyset:=\infty$. These infima exist in $[0,\infty]$, since every nonempty subset of $[0,\infty)$ is bounded below by $0$ and thus has an infimum in $[0,\infty)$, and the empty set has the infimum $\infty$ by convention. The function $F_X^{-1}$ is nondecreasing, since a larger $u$ gives a smaller set in its definition, and the infimum over a smaller set is larger. Hence $F_X^{-1}$ is Borel: for every $x\in[0,\infty)$, the set $\{u\in(0,1):F_X^{-1}(u)\leq x\}$ is an interval, since, with every $u$, it contains every $u'<u$, and the sets $[0,x]$, $x\in[0,\infty)$, generate the Borel $\sigma$-algebra of $[0,\infty]$. The same holds for $F_{X'}^{-1}$.

Let $U$ be uniformly distributed on $(0,1)$. By Definition~\ref{def:stochastic-order}, $F_X\geq F_{X'}$, so, for every $u\in(0,1)$, the set in the definition of $F_{X'}^{-1}(u)$ is contained in the set in the definition of $F_X^{-1}(u)$, and hence $F_X^{-1}(u)\leq F_{X'}^{-1}(u)$. Since $\psi$ is nondecreasing, we get
\[
\psi\bigl(F_X^{-1}(U)\bigr)\leq\psi\bigl(F_{X'}^{-1}(U)\bigr).
\]
We next prove that $F_X^{-1}(U)$ is distributed as $X$ and $F_{X'}^{-1}(U)$ is distributed as $X'$. Then, taking the expectation over $U$ of the above inequality, which is finite since $\psi$ is bounded, gives
\[
\E_X[\psi(X)]=\E_U\bigl[\psi(F_X^{-1}(U))\bigr]\leq\E_U\bigl[\psi(F_{X'}^{-1}(U))\bigr]=\E_{X'}[\psi(X')],
\]
which proves the lemma.

To show that $F_X^{-1}(U)$ is distributed as $X$, we show that their cumulative distribution functions are identical. Then they have the same distribution by the uniqueness in Lemma~\ref{lem:cdf}. Fix $x\in[0,\infty)$. Since $U$ is uniformly distributed on $(0,1)$ and $F_X(x)\in[0,1]$, the probability that $U\leq F_X(x)$ is the length of the interval $(0,F_X(x)]$, i.e., $F_X(x)=\Pr_U[U\leq F_X(x)]$. We will show that, for every fixed $u\in(0,1)$,
\begin{equation}\label{eq:app-quantile}
F_X^{-1}(u)\leq x\quad\Longleftrightarrow\quad u\leq F_X(x).
\end{equation}
This implies that the events $\{F_X^{-1}(U)\leq x\}$ and $\{U\leq F_X(x)\}$ are equal, and hence $\Pr_U[F_X^{-1}(U)\leq x]=\Pr_U[U\leq F_X(x)]=F_X(x)$, i.e., $F_X^{-1}(U)$ and $X$ have the same cumulative distribution function. The same argument applies to $F_{X'}^{-1}(U)$ and $X'$.

It remains to show~\eqref{eq:app-quantile}. If $F_X(x)\geq u$, then $x$ belongs to the set in the definition of $F_X^{-1}(u)$, so $F_X^{-1}(u)\leq x$. Conversely, suppose $x^*:=F_X^{-1}(u)\leq x$. Then $x^*<\infty$, so the set $\{x'\in[0,\infty):F_X(x')\geq u\}$ is nonempty, and, by the definition of the infimum, it contains points $x'_1,x'_2,\ldots$ with $x'_k\geq x^*$ and $x'_k\to x^*$. By the right-continuity of $F_X$ (and trivially if $x'_k=x^*$ for some $k$), we have $F_X(x^*)=\lim_kF_X(x'_k)\geq u$. Since $F_X$ is nondecreasing and $x\geq x^*$, we get $F_X(x)\geq F_X(x^*)\geq u$.
\end{proof}
\section{Missing proofs in Section~\ref{sec:privacy-level}}\label{app:missing-proofs-privacy-level}
As in Section~\ref{sec:privacy-level}, we fix a symmetric tradeoff function $f=T(\mu^0,\mu^1)$, where $\mu^0$ and $\mu^1$ are probability measures on a measurable space $\mathcal X$, and we use $\mu_+$, $p^b$, $\ell$ and $\nu^b$ of Definition~\ref{def:llr} for the pair $(\mu^0,\mu^1)$.

\begin{lemma*}[Restatement of Lemma~\ref{lem:tilt}]
For every Borel set $A\subseteq\R$,
\[
\nu^1(A)=\int_{t\in A}e^t\,\nu^0(\dd t).
\]
Moreover, $\nu^0(\{+\infty\})=\nu^1(\{-\infty\})=0$.
\end{lemma*}

\begin{proof}
Since $\ell^{-1}(\{+\infty\})\subseteq\{x\in\mathcal X:p^0(x)=0\}$, we have
\begin{align*}
\nu^0(\{+\infty\})&=\mu^0\bigl(\ell^{-1}(\{+\infty\})\bigr)\leq\mu^0\bigl(\{x\in\mathcal X:p^0(x)=0\}\bigr)\\
&=\int_{x:p^0(x)=0}p^0(x)\,\mu_+(\dd x)=0,
\end{align*}
and, in the same way, $\nu^1(\{-\infty\})\leq\int_{x:p^1(x)=0}p^1(x)\,\mu_+(\dd x)=0$. Now let $A\subseteq\R$ be a Borel set. For every $x\in\ell^{-1}(\R)$, either $p^0(x)>0$ and $p^1(x)>0$, or $p^0(x)=p^1(x)=0$; in both cases, $p^1(x)=e^{\ell(x)}p^0(x)$. Hence
\begin{align*}
\nu^1(A)&=\mu^1\bigl(\ell^{-1}(A)\bigr)=\int_{x\in\ell^{-1}(A)}p^1(x)\,\mu_+(\dd x)=\int_{x\in\ell^{-1}(A)}e^{\ell(x)}p^0(x)\,\mu_+(\dd x)\\
&=\int_{x\in\ell^{-1}(A)}e^{\ell(x)}\,\mu^0(\dd x)=\int_{t\in A}e^t\,\nu^0(\dd t),
\end{align*}
where the fourth equality holds by Lemma~\ref{lem:density-integral} and the last equality holds by Lemma~\ref{lem:pushforward-integral}, applied to $\nu^0=\mu^0\circ\ell^{-1}$ and the function $t\mapsto e^t$.
\end{proof}

\begin{lemma*}[Restatement of Lemma~\ref{lem:nu-determined}]
Let $\mu'^0$ and $\mu'^1$ be probability measures on a measurable space $\mathcal X'$ with $T(\mu'^0,\mu'^1)=f$, let $\ell'$ be their extended log-likelihood ratio (Definition~\ref{def:llr}), and let $\nu'^0=\mu'^0\circ\ell'^{-1}$ be the distribution of $\ell'$ under $\mu'^0$. Then $\nu'^0=\nu^0$.
\end{lemma*}

\begin{proof}
By Lemma~\ref{lem:hs-tradeoff}, $\HS_\gamma(\mu^1\Vert\mu^0)=\hsc{f}(\gamma)$ for every $\gamma>0$. We show that $\nu^0$ can be computed from the hockey-stick curve $\hsc{f}$. Since $\HS_\gamma(\mu'^1\Vert\mu'^0)=\hsc{f}(\gamma)$ as well, the same computation for $(\mu'^0,\mu'^1)$ gives $\nu'^0=\nu^0$.

Let $\gamma>0$. By Lemma~\ref{lem:hs-forms},
\[
\HS_\gamma(\mu^1\Vert\mu^0)=\int_{x\in\mathcal X}\bigl(p^1(x)-\gamma p^0(x)\bigr)_+\,\mu_+(\dd x).
\]
We split $\mathcal X$ into $\ell^{-1}(\R)$, $\ell^{-1}(\{+\infty\})$ and $\ell^{-1}(\{-\infty\})$. As in the proof of Lemma~\ref{lem:tilt}, $p^1(x)=e^{\ell(x)}p^0(x)$ for $x\in\ell^{-1}(\R)$, so the integrand equals $(e^{\ell(x)}-\gamma)_+\,p^0(x)$ for these $x$. For $x\in\ell^{-1}(\{+\infty\})$, we have $p^0(x)=0$, so the integrand equals $p^1(x)$. For $x\in\ell^{-1}(\{-\infty\})$, we have $p^1(x)=0$, so the integrand equals $0$. Therefore,
\begin{align*}
\hsc{f}(\gamma)&=\int_{x\in\ell^{-1}(\R)}\bigl(e^{\ell(x)}-\gamma\bigr)_+\,p^0(x)\,\mu_+(\dd x)+\int_{x\in\ell^{-1}(\{+\infty\})}p^1(x)\,\mu_+(\dd x)\\
&=\int_{x\in\ell^{-1}(\R)}\bigl(e^{\ell(x)}-\gamma\bigr)_+\,\mu^0(\dd x)+\mu^1\bigl(\ell^{-1}(\{+\infty\})\bigr)\\
&=\int_{t\in\R}\bigl(e^t-\gamma\bigr)_+\,\nu^0(\dd t)+\nu^1(\{+\infty\}),
\end{align*}
where the second equality holds by Lemma~\ref{lem:density-integral} and the definition of $p^1$, and the third equality holds by Lemma~\ref{lem:pushforward-integral} and the definition of $\nu^1$. All terms are finite because $\hsc{f}(\gamma)\leq1$. Hence, for every $\epsilon>0$,
\[
\frac{\hsc{f}(\gamma)-\hsc{f}(\gamma+\epsilon)}{\epsilon}=\int_{t\in\R}\frac{(e^t-\gamma)_+-(e^t-\gamma-\epsilon)_+}{\epsilon}\,\nu^0(\dd t).
\]
The integrand takes values in $[0,1]$, and, as $\epsilon\downarrow0$, it converges to $1$ if $e^t>\gamma$ and to $0$ otherwise. By dominated convergence,
\[
\lim_{\epsilon\downarrow0}\frac{\hsc{f}(\gamma)-\hsc{f}(\gamma+\epsilon)}{\epsilon}=\nu^0\bigl((\log\gamma,\infty)\bigr),
\]
where $(\log\gamma,\infty)\subseteq\R$. Therefore, for every $s\in\R$, the value $\nu^0((s,\infty))$ can be computed from $\hsc{f}$, and so can $\nu^0(\R)=\lim_{s\to-\infty}\nu^0((s,\infty))$. The sets $(s,\infty)$, for every $s\in\R$, together with $\R$, are closed under finite intersections and generate the Borel $\sigma$-algebra of $\R$, so two finite measures on $\R$ that agree on these sets agree on all Borel subsets of $\R$~\cite{kallenberg2021foundations}. Hence $\nu^0(A)$ can be computed from $\hsc{f}$ for every Borel set $A\subseteq\R$. Finally, $\nu^0(\{+\infty\})=0$ by Lemma~\ref{lem:tilt}, and $\nu^0(\{-\infty\})=1-\nu^0(\R)-\nu^0(\{+\infty\})=1-\nu^0(\R)$. Thus the whole distribution $\nu^0$ on $[-\infty,\infty]$ can be computed from $\hsc{f}$.
\end{proof}

\begin{lemma*}[Restatement of Lemma~\ref{lem:nu-reflection}]
For every Borel set $A\subseteq[-\infty,\infty]$, $\nu^0(A)=\nu^1(-A)$.
\end{lemma*}

\begin{proof}
Consider the pair $(\mu'^0,\mu'^1):=(\mu^1,\mu^0)$, i.e., the same two measures with the roles of $\mu^0$ and $\mu^1$ exchanged. We have $\frac12(\mu'^0+\mu'^1)=\mu_+=\frac12(\mu^0+\mu^1)$. Therefore, densities of $\mu'^0$ and $\mu'^1$ with respect to $\mu_+$, denoted by $p'^0$ and $p'^1$, equal $p^1$ and $p^0$, respectively. Let $\ell'$ be the extended log-likelihood ratio of $(\mu'^0,\mu'^1)$ computed from these densities. Checking the four cases of Definition~\ref{def:llr} shows that $\ell'(x)=-\ell(x)$ for every $x\in\mathcal X$. Hence $\ell'^{-1}(A)=\ell^{-1}(-A)$ for every Borel set $A\subseteq[-\infty,\infty]$, and the distribution of $\ell'$ under $\mu'^0=\mu^1$ is
\[
\nu'^0(A)=\mu^1\bigl(\ell'^{-1}(A)\bigr)=\mu^1\bigl(\ell^{-1}(-A)\bigr)=\nu^1(-A).
\]
Since $f$ is symmetric, Lemma~\ref{lem:inverse} gives $T(\mu'^0,\mu'^1)=T(\mu^1,\mu^0)=f^{-1}=f$. Therefore, Lemma~\ref{lem:nu-determined} gives $\nu'^0=\nu^0$, i.e., $\nu^0(A)=\nu^1(-A)$ for every Borel set $A\subseteq[-\infty,\infty]$.
\end{proof}
\section{Missing Proofs of Section~\ref{sec:parallel-fixed}}\label{app:fixed-measurability}
In this appendix, we prove the measure-theoretic statements used in Section~\ref{sec:parallel-fixed}. As there, we write $\phi:=\phi^{c_1,\ldots,c_n}_{\mathrm{par}}$, and we fix the deterministic adversary $\cA$, the bit $b\in\zo$ and the order $\gamma\geq1$ of Notations~\ref{not:fixed-adversary} and~\ref{not:fixed-b-gamma}. By Corollary~\ref{cor:phi-par-borel}, $\phi$ satisfies Assumption~\ref{as:ver}.

\paragraph{Organization.} In Subsection~\ref{subsec:app-techniques}, we list a few arguments that we use repeatedly, so that later proofs can refer to them. In Subsection~\ref{subsec:app-histories}, we show that the sets of diagonal sequences and of histories are Borel and that created mechanisms and local histories depend measurably on the history, and we formally define the answer distributions. In Subsection~\ref{subsec:app-transcripts}, we describe an interaction step by step by a Markov chain that only contains what the adversary observes, and we show how an adversary can run a part of an interaction internally. These are the main tools of this appendix. Subsections~\ref{subsec:app-truncation}--\ref{subsec:app-upb} then prove the remaining measure-theoretic statements of Subsections~\ref{subsec:fixed-diagonal}--\ref{subsec:fixed-supermartingale}, in the same order.

\paragraph{Which properties of $\phi$ we use.} Except in Lemma~\ref{lem:app-created}~\ref{it:ac-fixed} and Subsection~\ref{subsec:app-upb}, we only use the following properties of $\phi$: it satisfies Assumption~\ref{as:ver}, it rejects every message sequence that is not suitable (Condition~\ref{it:phi-fixed-i} of Definition~\ref{def:ver-func-parallel-fixed-mechs}), and it satisfies Condition~\ref{it:phi-fixed-ii}. In particular, we never use there that $\phi$ fixes the created mechanisms, and we write the $j$-th created mechanism as $\cM_{c_j(h)}$, where $c_j(h)$ is the $j$-th creation message in the history $h$ (Notation~\ref{not:app-created}). This allows us to reuse these results in Appendix~\ref{app:parallel-adaptive}.

\subsection{Recurring arguments}\label{subsec:app-techniques}
All spaces in this appendix are standard Borel (Section~\ref{sec:measure-theory}), and all functions are Borel unless we say otherwise. We use the following arguments repeatedly and refer to them as~\ref{it:t-preimage}--\ref{it:t-limit}.

\begin{enumerate}[label=(T\arabic*),ref=(T\arabic*),leftmargin=*]
    \item\label{it:t-preimage} \emph{Preimages and compositions.} If $g:\mathcal X\to\mathcal X'$ and $g':\mathcal X'\to\mathcal X''$ are Borel, then $g'\circ g$ is Borel, and $g^{-1}(B)$ is Borel for every Borel set $B\subseteq\mathcal X'$. We use this to show that a set defined by a condition on $x$ is Borel: we find a Borel function $g$, often a composition of simpler Borel functions, and a Borel set $B$ such that $x$ satisfies the condition if and only if $g(x)\in B$. Then the set is $\{x:g(x)\in B\}=g^{-1}(B)$, which is Borel. Since countable intersections, countable unions and complements of Borel sets are Borel, conditions that are combined by ``and'', ``or'', ``not'', ``for every $i\in\N$'' and ``for some $i\in\N$'' again define Borel sets.
    \item\label{it:t-partition} \emph{Countable partitions.} Let $\mathcal X=\bigcup_{i\in I}\mathcal X_i$ be a partition of $\mathcal X$ into countably many Borel sets. By Lemma~\ref{lem:standard-borel-properties}~(i), every $\mathcal X_i$ is standard Borel, and its Borel sets are the Borel sets of $\mathcal X$ contained in it. Then
    \begin{enumerate}[label=(\alph*)]
        \item a set $E\subseteq\mathcal X$ is Borel if and only if $E\cap\mathcal X_i$ is Borel for every $i$, since $E=\bigcup_i(E\cap\mathcal X_i)$;
        \item a function $g$ on $\mathcal X$ is Borel if and only if its restriction $g|_{\mathcal X_i}$ is Borel for every $i$, since $g^{-1}(B)=\bigcup_i(g|_{\mathcal X_i})^{-1}(B)$;
        \item a function $K$ that assigns a probability measure $K(x,\cdot)$ on $\mathcal X'$ to every $x\in\mathcal X$ is a kernel if and only if its restriction to every $\mathcal X_i$ is a kernel, since $\{x:K(x,F)\in B\}=\bigcup_i\{x\in\mathcal X_i:K(x,F)\in B\}$.
    \end{enumerate}
    We mostly use the partition of $\Univ^*$ into the sets $\Univ^k$, $k\in\N\cup\{0\}$, of sequences of length $k$, refined according to finitely many Borel conditions on the entries.
    \item\label{it:t-coord} \emph{Coordinates, tuples and message formats.} By Observation~\ref{obs:coordinates}, the length of a sequence is a Borel function of it, and functions on sequences that select entries, take components of entries, or delete, reorder or append entries at positions that only depend on the length of the sequence are Borel; by Observation~\ref{obs:coordinates}~\ref{it:coord-build}, an appended entry may also be a Borel function of an additional argument, e.g., the map $(u,m)\mapsto u\cdot m$ that appends $m$ to $u$ is Borel. If $g_1,\ldots,g_k$ are Borel functions on $\mathcal X$, then so is $x\mapsto(g_1(x),\ldots,g_k(x))$, since the $\sigma$-algebra of a finite product is generated by the maps to its components. By Assumption~\ref{as:pairs} and Lemma~\ref{lem:message-formats}, the set of pairs and the set of diagonal pairs are Borel subsets of $\Univ$, the maps $(m_0,m_1)\mapsto m_{b'}$ from pairs to $\Univ$ are Borel, and the map from $\Univ\times\Univ$ to $\Univ$ that forms the pair $(m_0,m_1)$ is Borel. By Assumption~\ref{as:creation-formats}, the set $\mathcal C$ of creation messages, the set $\CComp$, the set of query-index pairs and the maps $(q,j)\mapsto q$ and $(q,j)\mapsto j$ are Borel. Every single point and every countable subset of a standard Borel space is Borel; e.g., $\{\varhalt\}$ is a Borel subset of $\Univ$, and so is its complement $\Univ\setminus\{\varhalt\}$ by~\ref{it:t-preimage}.
    \item\label{it:t-kernel} \emph{Kernels.} (a) If $g:\mathcal X\to\mathcal X'$ is Borel, then $x\mapsto\delta_{g(x)}$ is a kernel (first fact in the proof of Lemma~\ref{lem:view-well-defined}). (b) If $K$ is a kernel from $\mathcal X'$ to $\mathcal X''$ and $g:\mathcal X\to\mathcal X'$ is Borel, then $x\mapsto K(g(x),\cdot)$ is a kernel, since $x\mapsto K(g(x),F)$ is the composition of two measurable functions. (c) If $K$ is a kernel from $\mathcal X$ to $\mathcal X'$ and $G:\mathcal X\times\mathcal X'\to\mathcal X''$ is Borel, then the map that assigns to $x$ the distribution of $G(x,U)$ for $U\sim K(x,\cdot)$, i.e., $F\mapsto\int\mathbf 1_F(G(x,u))\,K(x,\dd u)$, is a kernel by Lemma~\ref{lem:kernel-operations}~\ref{it:ko-integral}. (d) Two randomized steps performed one after the other form a kernel by Lemma~\ref{lem:kernel-operations}~\ref{it:ko-composition}.
    \item\label{it:t-cond} \emph{Conditional distributions.} Let $X$, $U$ and $W$ be random variables on a common probability space. For a Borel set $A$ of values of $X$, we say that a kernel $K$ gives the conditional distribution of $U$ given $X$ \emph{on the event $\{X\in A\}$} if $\Pr[X\in E,\ U\in F]=\E[\mathbf 1_E(X)\,K(X,F)]$ for all Borel sets $E\subseteq A$ and $F$. If $X$ takes values in a countable union of Borel sets $A_i$ and this holds on every event $\{X\in A_i\}$, then it holds for $X$ without restriction, since every Borel set $E$ of values of $X$ is the disjoint union of the sets $E\cap(A_i\setminus\bigcup_{i'<i}A_{i'})$, each of which is contained in $A_i$, i.e., $K(X,\cdot)$ is a regular conditional distribution of $U$ given $X$.
    \begin{enumerate}[label=(\alph*)]
        \item \emph{Coarsening.} Suppose that $K(X,\cdot)$ is a regular conditional distribution of $U$ given $X$, that $X'=G(X)$ for a Borel function $G$, and that $K(X,\cdot)=K'(X',\cdot)$ for a kernel $K'$, i.e., the conditional distribution depends on $X$ only through $X'$. Then $K'(X',\cdot)$ is a regular conditional distribution of $U$ given $X'$, since $\Pr[X'\in E,U\in F]=\Pr[X\in G^{-1}(E),U\in F]=\E[\mathbf 1_E(X')K'(X',F)]$. In particular, if $X$ and $X'$ are Borel functions of each other, then conditioning on $X$ and conditioning on $X'$ give the same conditional distributions.
        \item \emph{Two stages.} If $K(X,\cdot)$ is a regular conditional distribution of $U$ given $X$ and $L((X,U),\cdot)$ is a regular conditional distribution of $W$ given $(X,U)$, then the kernel of~\ref{it:t-kernel}~(d) that first draws $u$ from $K(x,\cdot)$ and then $w$ from $L((x,u),\cdot)$ gives the regular conditional distribution of $(U,W)$ given $X$. This follows from Lemma~\ref{lem:joint-integral}.
    \end{enumerate}
    \item\label{it:t-process} \emph{Laws of random sequences.} By the uniqueness part of Theorem~\ref{thm:ionescu-tulcea}, the law of a random sequence $(Z_0,Z_1,\ldots)$ is determined by the law of $Z_0$ and by regular conditional distributions of $Z_{n+1}$ given $(Z_0,\ldots,Z_n)$, $n\in\N\cup\{0\}$. In particular, if $Z_0=z_0$ and $K(Z_n,\cdot)$ is a regular conditional distribution of $Z_{n+1}$ given $(Z_0,\ldots,Z_n)$ for every $n$, then $Z$ is a Markov chain with transition kernel $K$, and its law is the law $P^K_{z_0}$ of the Markov chain with kernel $K$ started at $z_0$. The map $z\mapsto P^K_z$ is a kernel, and Markov chains have the strong Markov property (both after Theorem~\ref{thm:ionescu-tulcea}). We also use it at a fixed time $t$: conditioned on $(Z_0,\ldots,Z_t)$, the shifted sequence $(Z_t,Z_{t+1},\ldots)$ has law $P^K_{Z_t}$. This is the strong Markov property for the stopping time that always equals $t$.
    \item\label{it:t-image} \emph{Images of Markov chains.} Let $V$ be a Markov chain on a space $\mathcal V$ with kernel $K$ started at $v_0$, and let $\mathcal V_{\mathrm{reach}}\subseteq\mathcal V$ be a Borel set with $v_0\in\mathcal V_{\mathrm{reach}}$ and $K(v,\mathcal V_{\mathrm{reach}})=1$ for every $v\in\mathcal V_{\mathrm{reach}}$, i.e., a set of states that contains the initial state and that the chain cannot leave. (a) Then $V_n\in\mathcal V_{\mathrm{reach}}$ almost surely for every $n$, by induction on $n$. (b) Let $\varUpsilon:\mathcal V\to\mathcal V'$ be Borel, and let $K'$ be a kernel on $\mathcal V'$ such that, for every $v\in\mathcal V_{\mathrm{reach}}$, the distribution of $\varUpsilon(V')$ for $V'\sim K(v,\cdot)$ is $K'(\varUpsilon(v),\cdot)$. Then $\varUpsilon(V_0),\varUpsilon(V_1),\ldots$ is a Markov chain with kernel $K'$ started at $\varUpsilon(v_0)$. Indeed, by~(a), \ref{it:t-kernel}~(c) and the Markov property, $K'(\varUpsilon(V_n),\cdot)$ is a regular conditional distribution of $\varUpsilon(V_{n+1})$ given $(V_0,\ldots,V_n)$, so, by~\ref{it:t-cond}~(a), also given $(\varUpsilon(V_0),\ldots,\varUpsilon(V_n))$, and the claim follows from~\ref{it:t-process}. For $\varUpsilon$ the identity, (b) says that two kernels that agree on $\mathcal V_{\mathrm{reach}}$ give the same law of the chain started at $v_0$.
    \item\label{it:t-limit} \emph{Limits of growing sequences.} Let $\mathcal X$ be a standard Borel space, and let $G_1,G_2,\ldots:\mathcal X\to\Univ^*$ be Borel functions such that, for every $x\in\mathcal X$ and $i\in\N$, $G_i(x)$ is a prefix of $G_{i+1}(x)$ and has length at least $i$. For $x\in\mathcal X$, let $G_\infty(x)\in\Univ^{\N}$ be the infinite sequence that has every $G_i(x)$ as a prefix, i.e., whose $i$-th entry is the $i$-th entry of $G_i(x)$. Then $G_\infty$ is Borel, since the $\sigma$-algebra of $\Univ^{\N}$ is generated by the cylinder sets, i.e., by the maps to single entries, and the $i$-th entry of $G_\infty$ is a Borel function of $x$ by~\ref{it:t-coord}. We apply this on Borel subsets of a space, which are standard Borel by~\ref{it:t-partition}.
\end{enumerate}

\subsection{Basic notations}\label{subsec:app-histories}
In this subsection, we show that the sets and functions of Subsection~\ref{subsec:fixed-notation} are measurable, and we formally define the answer distributions of Definition~\ref{def:answer-distribution}.

\subsubsection{Diagonal sequences}\label{subsubsec:app-diagonal}
A history of a CM $\cM$ (Definition~\ref{def:accepted-history}) is a finite sequence of diagonal pairs, each followed by its answer, that satisfies two conditions: every prefix of the sequence of its diagonal pairs is $\phi_\cM$-valid, and only its last answer can be $\varhalt$. In this appendix, we also need such sequences without these two conditions. For example, the answer distributions of Subsubsection~\ref{subsubsec:app-ecc-answers} are defined on all of them.

\begin{definition}[Diagonal sequences $\mathcal H^\Delta_\cM$]\label{def:diagonal-sequences}
Let $\cM$ be a CM. A \emph{diagonal sequence} of $\cM$ is a finite sequence
\[
h=\bigl((q_1,q_1),a_1,\ldots,(q_t,q_t),a_t\bigr)
\]
with $t\in\N\cup\{0\}$, $q_1,\ldots,q_t\in Q_\cM$ and $a_1,\ldots,a_t\in A_\cM$. We call $t$ the number of \emph{exchanges} of $h$; the length of $h$ as a sequence is $2t$. We denote by $\mathcal H^\Delta_\cM$ the set of diagonal sequences of $\cM$. As in Definition~\ref{def:accepted-history}, we write $\queries(h):=((q_1,q_1),\ldots,(q_t,q_t))$, and $h\cdot(m,a)$ for $h$ followed by a message $m$ and an answer $a$.
\end{definition}

Since diagonal pairs and answers are elements of $\Univ$, we have $\mathcal H^\Delta_\cM\subseteq\Univ^*$. Moreover, every history is a diagonal sequence, i.e., $\mathcal H_{\cM,\phi_\cM}\subseteq\mathcal H^\Delta_\cM$: by Definition~\ref{def:accepted-history}, a history consists of diagonal pairs $(q_i,q_i)$ and answers in $A_\cM$, and $q_i\in Q_\cM$, since $\queries(h)$ is $\phi_\cM$-valid and $\phi_\cM$ rejects every sequence that contains a message outside $Q_\cM\times Q_\cM$ (Section~\ref{subsec:prelim-dp-cm}).

\begin{lemma}[Diagonal sequences and histories are measurable]\label{lem:app-histories}
Let $\cM$ be a CM and $\phi_\cM$ a verification function for $\cM$ that satisfies Assumption~\ref{as:ver}. Then the following hold.
\begin{enumerate}[label=(\roman*)]
    \item \label{it:ah-sets} The sets $\mathcal H^\Delta_\cM$ and $\mathcal H_{\cM,\phi_\cM}$ are Borel subsets of $\Univ^*$.
    \item \label{it:ah-queries} The function $h\mapsto\queries(h)$ on $\mathcal H^\Delta_\cM$ is Borel.
    \item \label{it:ah-admissible} The set of pairs $(h,m)\in\mathcal H_{\cM,\phi_\cM}\times\Univ$ such that the message $m$ is $\phi_\cM$-admissible after the history $h$ is Borel.
    \item \label{it:ah-halt} The set of histories $h\in\mathcal H_{\cM,\phi_\cM}$ that end with the answer $\varhalt$ is Borel.
\end{enumerate}
In particular, these hold for $\extconcomp$ and $\phi$, i.e., for $\mathcal H^\Delta_\extconcomp$ and $\mathcal H_\phi$.
\end{lemma}

\begin{proof}
Throughout the proof, we use the partition of $\Univ^*$ into the sets $\Univ^k$, $k\in\N\cup\{0\}$, and~\ref{it:t-partition}: it suffices to prove each claim on the sequences of a fixed length.

\emph{Proof of~\ref{it:ah-sets} for $\mathcal H^\Delta_\cM$.} Let $D_\cM\subseteq\Univ$ be the set of diagonal pairs $(q,q)$ with $q\in Q_\cM$. It is the set of diagonal pairs $m$ whose first component lies in $Q_\cM$, i.e., the intersection of the Borel set of diagonal pairs with the preimage of the Borel set $Q_\cM$ (Assumption~\ref{as:im-spaces}) under the Borel map $(m_0,m_1)\mapsto m_0$. Hence $D_\cM$ is Borel by~\ref{it:t-coord} and~\ref{it:t-preimage}. A diagonal sequence with $t$ exchanges consists of $t$ diagonal pairs and $t$ answers, so its length is the even number $2t$. Hence no diagonal sequence has odd length, i.e., $\mathcal H^\Delta_\cM\cap\Univ^{2t+1}=\emptyset$, and the diagonal sequences of length $2t$ are exactly the sequences whose entries at odd positions lie in $D_\cM$ and whose entries at even positions lie in $A_\cM$, i.e.,
\[
\mathcal H^\Delta_\cM\cap\Univ^{2t}=(D_\cM\times A_\cM)^t.
\]
This is a product of Borel sets and hence a Borel subset of $\Univ^{2t}$. By~\ref{it:t-partition}~(a), $\mathcal H^\Delta_\cM$ is Borel.

\emph{Proof of~\ref{it:ah-queries}.} On $\mathcal H^\Delta_\cM\cap\Univ^{2t}$, the function $h\mapsto\queries(h)$ selects the entries at the odd positions $1,3,\ldots,2t-1$. Hence it is Borel by~\ref{it:t-coord}, and it is Borel on $\mathcal H^\Delta_\cM$ by~\ref{it:t-partition}~(b).

\emph{Proof of~\ref{it:ah-sets} for $\mathcal H_{\cM,\phi_\cM}$.} Since every history is a diagonal sequence (see the paragraph before the lemma), a diagonal sequence $h=((q_1,q_1),a_1,\ldots,(q_t,q_t),a_t)$ is a history if and only if it satisfies the two conditions of Definition~\ref{def:accepted-history}:
\begin{enumerate}[label=(H\arabic*)]
    \item\label{it:ah-c1} for every $0\leq i\leq t$, the sequence $((q_1,q_1),\ldots,(q_i,q_i))$ of the first $i$ pairs is $\phi_\cM$-valid;
    \item\label{it:ah-c2} none of the answers $a_1,\ldots,a_{t-1}$ is $\varhalt$.
\end{enumerate}
Fix $t$. We show that the set of $h\in\mathcal H^\Delta_\cM\cap\Univ^{2t}$ that satisfy~\ref{it:ah-c1} is Borel. Let $\mathsf{Val}\subseteq\Univ^*$ be the set of $\phi_\cM$-valid sequences, which is Borel by Assumption~\ref{as:ver-borel}. For $0\leq i\leq t$, let $g_i(h)$ be the sequence of the first $i$ entries of $\queries(h)$, which is a Borel function of $h$ by~\ref{it:ah-queries} and~\ref{it:t-coord}. Then $h$ satisfies~\ref{it:ah-c1} if and only if $g_i(h)\in\mathsf{Val}$ for every $i\leq t$. Hence the set of such $h$ is $\bigcap_{i\leq t}g_i^{-1}(\mathsf{Val})$, which is Borel by~\ref{it:t-preimage}. Next, we show that the set of $h\in\mathcal H^\Delta_\cM\cap\Univ^{2t}$ that satisfy~\ref{it:ah-c2} is Borel. The set $\Univ\setminus\{\varhalt\}$ is Borel by~\ref{it:t-coord}. For $1\leq i\leq t-1$, the map $h\mapsto a_i$, which selects the $2i$-th entry, is Borel by~\ref{it:t-coord}. Hence the set of such $h$ is the intersection of the preimages of $\Univ\setminus\{\varhalt\}$ under these maps, which is Borel by~\ref{it:t-preimage}. Thus $\mathcal H_{\cM,\phi_\cM}\cap\Univ^{2t}$ is the intersection of two Borel sets, and $\mathcal H_{\cM,\phi_\cM}$ is Borel by~\ref{it:t-partition}~(a).

\emph{Proof of~\ref{it:ah-admissible}.} By Definition~\ref{def:admissible}, $m$ is $\phi_\cM$-admissible after $h$ if and only if $\queries(h)\cdot m\in\mathsf{Val}$. The map $(h,m)\mapsto\queries(h)\cdot m$ on $\mathcal H^\Delta_\cM\times\Univ$ is Borel. Indeed, on $(\mathcal H^\Delta_\cM\cap\Univ^{2t})\times\Univ$, it maps $(h,m)$ to the sequence of the entries of $h$ at the odd positions $1,3,\ldots,2t-1$, followed by $m$; so it selects entries of $h$ and appends the additional argument $m$, and it is Borel by~\ref{it:t-coord}. It is Borel on $\mathcal H^\Delta_\cM\times\Univ$ by~\ref{it:t-partition}~(b). Hence the set in~\ref{it:ah-admissible} is the intersection of the Borel set $\mathcal H_{\cM,\phi_\cM}\times\Univ$ with the preimage of $\mathsf{Val}$ under a Borel map on $\mathcal H^\Delta_\cM\times\Univ$, and it is Borel by~\ref{it:ah-sets} and~\ref{it:t-preimage}.

\emph{Proof of~\ref{it:ah-halt}.} On $\mathcal H_{\cM,\phi_\cM}\cap\Univ^{2t}$ with $t\geq1$, the set is the preimage of $\{\varhalt\}$ under the Borel map that selects the last entry. For $t=0$, it is empty.

The last claim holds since the query space and the answer space of $\extconcomp$ are $\Univ$, and $\phi$ satisfies Assumption~\ref{as:ver}.
\end{proof}

Recall from Definitions~\ref{def:created-mechanisms} and~\ref{def:local-history} that, for a history $h\in\mathcal H_\phi$, $n(h)$ is the number of mechanisms created in $h$, and, for a created mechanism $\cM$, the local history $\pi_\cM(h)$ is obtained from $h$ by keeping only the query pairs addressed to $\cM$, each with its answer, and by removing the index of $\cM$ from them. To show that these objects depend measurably on $h$, it is easier to index the created mechanisms by the order in which they are created. Moreover, we extend these notions to all diagonal sequences of $\extconcomp$, since the answer distributions of $\extconcomp$ in Subsubsection~\ref{subsubsec:app-ecc-answers} are defined on all diagonal sequences.

\begin{notation}[Creation messages $c_j(h)$ and local histories $\pi_j(h)$]\label{not:app-created}
Let $h=((q_1,q_1),a_1,\ldots,(q_t,q_t),a_t)\in\mathcal H^\Delta_\extconcomp$. We denote by $n(h)$ the number of indices $i$ with $q_i\in\mathcal C$. For $1\leq j\leq n(h)$, we denote by $c_j(h)$ the $j$-th such query $q_i$, and by $\pi_j(h)$ the diagonal sequence obtained from $h$ by keeping, in their order, the exchanges $((q_i,q_i),a_i)$ that come after the exchange of $c_j(h)$ and in which $q_i$ is a query-index pair $(q',j)$ with the index $j$, and by replacing each such $(q_i,q_i)$ by $(q',q')$.
\end{notation}

On histories, these notations agree with those of Subsection~\ref{subsec:fixed-notation}. Let $h\in\mathcal H_\phi$ and $1\leq j\leq n(h)$, and let $\cM$ be the $j$-th mechanism created in $h$. Then $n(h)$ is the number of created mechanisms of Definition~\ref{def:created-mechanisms}, $c_j(h)$ is the creation message of $\cM$, so $\cM=\cM_{c_j(h)}$, and $\pi_j(h)=\pi_\cM(h)$, since, by suitability, all query pairs with the index $j$ in $h$ come after the $j$-th creation pair. For $\phi=\phi^{c_1,\ldots,c_n}_{\mathrm{par}}$, Condition~\ref{it:phi-fixed-iii} of Definition~\ref{def:ver-func-parallel-fixed-mechs} gives, in addition, $c_j(h)=c_j$ and $\cM=\cM_j$. Hence, with the convention $\pi_{\cM_j}(h)=(\,)$ for $\cM_j\notin\mechs(h)$ of Notation~\ref{not:fixed-target}, we have $\pi_{\cM_j}(h)=\pi_j(h)$ if $n(h)\geq j$, and $\pi_{\cM_j}(h)=(\,)$ otherwise. Note that $\pi_j(h)$ is again a diagonal sequence of $\extconcomp$, since the query space and the answer space of $\extconcomp$ are $\Univ$.

\begin{lemma}[Creation messages and local histories are measurable]\label{lem:app-created}
The following hold.
\begin{enumerate}[label=(\roman*)]
    \item \label{it:ac-borel} The function $h\mapsto n(h)$ on $\mathcal H^\Delta_\extconcomp$ is Borel. For every $j\in\N$, the set $\{h\in\mathcal H^\Delta_\extconcomp:n(h)\geq j\}$ is Borel, and the functions $h\mapsto c_j(h)$ and $h\mapsto\pi_j(h)$ are Borel on it.
    \item \label{it:ac-fixed} For every $1\leq j\leq n$, the function $h\mapsto\pi_{\cM_j}(h)$ on $\mathcal H_\phi$ is Borel.
\end{enumerate}
\end{lemma}

\begin{proof}
For~\ref{it:ac-borel}, we partition $\mathcal H^\Delta_\extconcomp$ into countably many Borel sets on which $n(h)$ is constant and on which $c_j(h)$ and $\pi_j(h)$ are formed from entries of $h$ at fixed positions. Then we apply~\ref{it:t-partition}.

\emph{Step 1: The partition.} We use that no message is both a creation message and a query-index pair, i.e., $\mathcal C\cap\Univ_{\mathrm{index}}=\emptyset$; this is implicit in Definition~\ref{def:extconcomp}, which prescribes different actions for the two kinds of messages. For a message $q\in\Univ$, let its \emph{type} $\vartheta(q)$ be $\mathsf{cr}$ if $q\in\mathcal C$, be $j$ if $q$ is a query-index pair with the index $j\in\N$, and be $\mathsf{o}$ otherwise. For a type $\vartheta'\in\{\mathsf{cr},\mathsf{o}\}\cup\N$, let $T_{\vartheta'}:=\{q\in\Univ:\vartheta(q)=\vartheta'\}$ be the set of messages of this type. Each of the sets $T_{\mathsf{cr}}=\mathcal C$ and $T_j$, $j\in\N$, is Borel: the latter is the preimage of the point $j$ under the Borel map $(q',j')\mapsto j'$ on the Borel set of query-index pairs~\ref{it:t-coord}. Hence also $T_{\mathsf{o}}$, the complement of their union, is Borel. For $t\in\N\cup\{0\}$ and a vector $\varsigma=(\varsigma_1,\ldots,\varsigma_t)\in(\{\mathsf{cr},\mathsf{o}\}\cup\N)^t$, let $H_\varsigma$ be the set of diagonal sequences $h=((q_1,q_1),a_1,\ldots,(q_t,q_t),a_t)\in\mathcal H^\Delta_\extconcomp$ with $t$ exchanges and $\vartheta(q_i)=\varsigma_i$ for every $i\leq t$. On the set $\mathcal H^\Delta_\extconcomp\cap\Univ^{2t}$ of diagonal sequences with $t$ exchanges, which is Borel by Lemma~\ref{lem:app-histories}~\ref{it:ah-sets} and~\ref{it:t-coord}, the map $g_i:h\mapsto q_i$ is Borel, since it selects the $(2i-1)$-st entry and takes its first component~\ref{it:t-coord}. Hence
\[
H_\varsigma=\bigcap_{i=1}^tg_i^{-1}\bigl(T_{\varsigma_i}\bigr)
\]
is the intersection of the preimages of the Borel sets $T_{\varsigma_1},\ldots,T_{\varsigma_t}$ under the Borel maps $g_1,\ldots,g_t$ on $\mathcal H^\Delta_\extconcomp\cap\Univ^{2t}$, and it is Borel by~\ref{it:t-preimage}. (For $t=0$, $H_\varsigma=\{(\,)\}$.) There are countably many vectors $\varsigma$, and the sets $H_\varsigma$ form a partition of $\mathcal H^\Delta_\extconcomp$.

\emph{Step 2: The functions on $H_\varsigma$.} Fix $\varsigma$ of length $t$. On $H_\varsigma$, the number $n(h)$ is the number $n_\varsigma$ of entries $\mathsf{cr}$ of $\varsigma$, which does not depend on $h$. Let $j\leq n_\varsigma$, and let $i_j$ be the position of the $j$-th entry $\mathsf{cr}$ of $\varsigma$. Then $c_j(h)=q_{i_j}$ for every $h\in H_\varsigma$, which is a Borel function of $h$ by Step~1. Let $i'_1<\cdots<i'_r$ be the positions $i>i_j$ with $\varsigma_i=j$. For $h\in H_\varsigma$, every $q_{i'_l}$ is a query-index pair $(q'_{i'_l},j)$, and
\[
\pi_j(h)=\bigl((q'_{i'_1},q'_{i'_1}),a_{i'_1},\ldots,(q'_{i'_r},q'_{i'_r}),a_{i'_r}\bigr).
\]
Each entry of the right-hand side is obtained from an entry of $h$ at a fixed position by Borel maps: $q_i\mapsto q'_i$ is the map $(q',j)\mapsto q'$, and $q'\mapsto(q',q')$ forms a pair~\ref{it:t-coord}. Hence $h\mapsto\pi_j(h)$ is Borel on $H_\varsigma$ by Observation~\ref{obs:coordinates}~\ref{it:coord-build}.

\emph{Step 3: Conclusion.} By Step~2 and~\ref{it:t-partition}~(b), $h\mapsto n(h)$ is Borel. The set $\{h:n(h)\geq j\}$ is the union of the countably many sets $H_\varsigma$ with $n_\varsigma\geq j$, so it is Borel, and, by Step~2 and~\ref{it:t-partition}~(b), $h\mapsto c_j(h)$ and $h\mapsto\pi_j(h)$ are Borel on it.

For~\ref{it:ac-fixed}, the set $\mathcal H_\phi\subseteq\mathcal H^\Delta_\extconcomp$ is Borel by Lemma~\ref{lem:app-histories}~\ref{it:ah-sets}. As shown before this lemma, $\pi_{\cM_j}(h)=\pi_j(h)$ on the set of $h\in\mathcal H_\phi$ with $n(h)\geq j$, which is Borel by~\ref{it:ac-borel}, and on which $\pi_j$ is Borel by~\ref{it:ac-borel}. On its complement in $\mathcal H_\phi$, where $n(h)<j$, the function $\pi_{\cM_j}(h)=(\,)$ is constant. Hence $h\mapsto\pi_{\cM_j}(h)$ is Borel by~\ref{it:t-partition}~(b).
\end{proof}

\subsubsection{Answer distributions}\label{subsubsec:app-answers}
Definition~\ref{def:answer-distribution} describes the answer distribution informally as the distribution of the answer of $\V[\phi_\cM]\circstar\I(b)\circstar\cM$ to a diagonal pair $(q,q)$ conditioned on a history $h$. A conditional distribution given the history depends on the adversary that produced the history, and it is only determined up to sets of probability zero (Theorem~\ref{thm:rcd}). In this subsubsection, we define the answer distribution directly, without an adversary, by following the state of $\cM$: we first define the distribution of the state of $\cM$ after a diagonal sequence $h$ by updating it after every answer (Definitions~\ref{def:state-answer} and~\ref{def:posterior-state}), and then we draw the state from this distribution and apply the kernel of $\cM$ (Definition~\ref{def:answer-kernel}). In Lemma~\ref{lem:answer-kernel}, we show that, for every adversary, this distribution is a regular conditional distribution of the next answer in the view of the adversary, given the part of its view up to and including the message that it answers. Throughout this subsubsection, every CM satisfies Assumption~\ref{as:im}.

\begin{definition}[State-answer distribution $\xi_{\sigma,q}$]\label{def:state-answer}
Let $\cM$ be a CM, and let $\Prob(S_\cM)$ be the set of probability measures on $S_\cM$, with the $\sigma$-algebra of Section~\ref{sec:measure-theory}. For $\sigma\in\Prob(S_\cM)$ and $q\in Q_\cM$, the \emph{state-answer distribution} $\xi_{\sigma,q}$ is the joint distribution of the new state and the answer of $\cM$ when its current state is drawn from $\sigma$ and it receives $q$, i.e., the probability measure on $S_\cM\times A_\cM$ given by
\[
\xi_{\sigma,q}(E):=\int_{s\in S_\cM}\cM(s,q;E)\,\sigma(\dd s)\qquad\text{for every measurable set }E\subseteq S_\cM\times A_\cM.
\]
\end{definition}

By Lemma~\ref{lem:kernel-operations}~\ref{it:ko-measures}, applied to the kernel that maps $(q,s)$ to $\cM(s,q;\cdot)$, the map $(\sigma,q)\mapsto\xi_{\sigma,q}$ is a kernel from $\Prob(S_\cM)\times Q_\cM$ to $S_\cM\times A_\cM$. Moreover, $\Prob(S_\cM)\times Q_\cM$ is standard Borel by Lemma~\ref{lem:standard-borel-properties}~(ii) and~(iv). Hence Theorem~\ref{thm:kernel-disintegration} applies to this kernel, which we use in the next definition.

\begin{definition}[Posterior state kernel $\kappa_\cM$ and posterior state distribution $\sigma_\cM(h)$]\label{def:posterior-state}
Let $\cM$ be a CM. By Theorem~\ref{thm:kernel-disintegration}, applied to the kernel $(\sigma,q)\mapsto\xi_{\sigma,q}$ with the answer as the first component and the new state as the second component, there is a kernel $\kappa_\cM$ from $\Prob(S_\cM)\times Q_\cM\times A_\cM$ to $S_\cM$ such that, for every $\sigma\in\Prob(S_\cM)$, every $q\in Q_\cM$ and all measurable sets $E\subseteq A_\cM$ and $F\subseteq S_\cM$,
\begin{equation}\label{eq:posterior-disintegration}
\xi_{\sigma,q}(F\times E)=\int_{a\in E}\kappa_\cM\bigl((\sigma,q,a),F\bigr)\,\xi_{\sigma,q}(S_\cM\times\dd a).
\end{equation}
We fix such a kernel $\kappa_\cM$ and call it the \emph{posterior state kernel} of $\cM$. That is, $\kappa_\cM((\sigma,q,a),\cdot)$ is the distribution of the new state of $\cM$ given that its answer is $a$, when its current state is drawn from $\sigma$ and it receives $q$. The \emph{posterior state distribution} $\sigma_\cM(h)$ of $\cM$ after a diagonal sequence $h\in\mathcal H^\Delta_\cM$ is defined by recursion on the number of exchanges of $h$:
\[
\sigma_\cM\bigl((\,)\bigr):=\delta_{s_\cM}\qquad\text{and}\qquad\sigma_\cM\bigl(h\cdot((q,q),a)\bigr):=\kappa_\cM\bigl((\sigma_\cM(h),q,a),\cdot\bigr).
\]
\end{definition}

\begin{definition}[Answer distribution $\Ans(h,(q,q);\cM,\phi_\cM)$]\label{def:answer-kernel}
Let $\cM$ be a CM and $\phi_\cM$ a verification function for $\cM$. For $h\in\mathcal H^\Delta_\cM$ and $q\in Q_\cM$, the \emph{answer distribution} of $\cM$ to $(q,q)$ after $h$ is the distribution of the answer when the state of $\cM$ is drawn from $\sigma_\cM(h)$ and $\cM$ receives $q$, i.e.,
\[
\Ans\bigl(h,(q,q);\cM,\phi_\cM\bigr):=\xi_{\sigma_\cM(h),q}(S_\cM\times\cdot).
\]
\end{definition}

This definition does not depend on $\phi_\cM$. We keep $\phi_\cM$ in the notation, since, in Definition~\ref{def:answer-distribution}, $\phi_\cM$ determines for which $h$ and $q$ the answer distribution is used, namely for histories $h\in\mathcal H_{\cM,\phi_\cM}$ and pairs $(q,q)$ that are $\phi_\cM$-admissible after $h$. We define it for all diagonal sequences, since the conditional mechanisms of Subsection~\ref{subsec:app-cond-D} use it there. For $\extconcomp$ and the created mechanisms $\cM_c$, $c\in\mathcal C$, we use specific versions of the posterior state distributions and the answer distributions, which we define in Subsubsection~\ref{subsubsec:app-ecc-answers}.

In Subsubsection~\ref{subsubsec:app-ecc-answers} and Subsection~\ref{subsec:app-cond-D}, we use other kernels in place of $\sigma_\cM$ and $\Ans$. All that we need from such a pair of kernels $(\sigma,\alpha)$ is the following property, which $(\sigma_\cM,\Ans)$ has by Lemma~\ref{lem:posterior-kernels} below: if the state of $\cM$ is drawn from $\sigma(h)$ and $\cM$ receives the query $q$, then the answer has the distribution $\alpha(h,q)$, and, given that the answer is $a$, the new state of $\cM$ has the distribution $\sigma(h\cdot((q,q),a))$. We call a pair of kernels with this property a posterior pair.

\begin{definition}[Posterior pair and answer kernel]\label{def:posterior-pair}
Let $\cM$ be a CM. A pair $(\sigma,\alpha)$, where $\sigma$ is a kernel from $\mathcal H^\Delta_\cM$ to $S_\cM$ and $\alpha$ is a kernel from $\mathcal H^\Delta_\cM\times Q_\cM$ to $A_\cM$, is a \emph{posterior pair} of $\cM$ if $\sigma((\,))=\delta_{s_\cM}$ and, for every $h\in\mathcal H^\Delta_\cM$, every $q\in Q_\cM$, and all measurable sets $F\subseteq S_\cM$ and $E\subseteq A_\cM$,
\begin{equation}\label{eq:posterior-pair}
\int_{s\in S_\cM}\cM(s,q;F\times E)\,\sigma(h)(\dd s)=\int_{a\in E}\sigma\bigl(h\cdot((q,q),a)\bigr)(F)\,\alpha(h,q)(\dd a).
\end{equation}
We call $\alpha$ the \emph{answer kernel} of the posterior pair.
\end{definition}

The left-hand side of~\eqref{eq:posterior-pair} is the probability that the new state lies in $F$ and the answer lies in $E$ when the state of $\cM$ is drawn from $\sigma(h)$ and $\cM$ receives $q$. For $F=S_\cM$, \eqref{eq:posterior-pair} says that the answer has the distribution $\alpha(h,q)$, and, for general $F$, it says that, given the answer $a$, the new state has the distribution $\sigma(h\cdot((q,q),a))$.

\begin{lemma}[Posterior state distributions and answer distributions]\label{lem:posterior-kernels}
Let $\cM$ be a CM and $\phi_\cM$ a verification function for $\cM$. Then the following hold.
\begin{enumerate}[label=(\roman*)]
    \item \label{it:pk-kernel} The function $h\mapsto\sigma_\cM(h)$ is a kernel from $\mathcal H^\Delta_\cM$ to $S_\cM$, and the function $(h,q)\mapsto\Ans(h,(q,q);\cM,\phi_\cM)$ is a kernel from $\mathcal H^\Delta_\cM\times Q_\cM$ to $A_\cM$.
    \item \label{it:pk-pair} The pair $(\sigma_\cM,\alpha)$ with $\alpha(h,q):=\Ans(h,(q,q);\cM,\phi_\cM)$ is a posterior pair of $\cM$.
\end{enumerate}
\end{lemma}

\begin{proof}
For~\ref{it:pk-kernel}, recall that a kernel $K$ from a measurable space $\mathcal X$ to a measurable space $\mathcal Y$ is the same as a measurable function $x\mapsto K(x,\cdot)$ from $\mathcal X$ to $\Prob(\mathcal Y)$, since the $\sigma$-algebra of $\Prob(\mathcal Y)$ is the smallest one for which $\mu\mapsto\mu(F)$ is measurable for every measurable set $F$. We show by induction on $t$ that $h\mapsto\sigma_\cM(h)$ is a kernel on the diagonal sequences with $t$ exchanges. For $t=0$, the only such sequence is $(\,)$, and $\sigma_\cM((\,))=\delta_{s_\cM}$. For the induction step, let $h$ have $t+1$ exchanges, and write $h=h'\cdot((q,q),a)$. The maps $h\mapsto h'$, $h\mapsto q$ and $h\mapsto a$ are Borel by~\ref{it:t-coord}, since $h'$ consists of the first $2t$ entries of $h$, $q$ is the first component of its $(2t+1)$-st entry, and $a$ is its last entry. By the induction hypothesis, $h'\mapsto\sigma_\cM(h')$ is a measurable map into $\Prob(S_\cM)$. Hence $h\mapsto(\sigma_\cM(h'),q,a)$ is measurable, and $h\mapsto\sigma_\cM(h)=\kappa_\cM((\sigma_\cM(h'),q,a),\cdot)$ is a kernel by~\ref{it:t-kernel}~(b). By~\ref{it:t-partition}~(c), applied to the partition of $\mathcal H^\Delta_\cM$ according to the number of exchanges, $h\mapsto\sigma_\cM(h)$ is a kernel on $\mathcal H^\Delta_\cM$. In the same way, $(h,q)\mapsto(\sigma_\cM(h),q)$ is measurable, so $(h,q)\mapsto\xi_{\sigma_\cM(h),q}$ is a kernel by~\ref{it:t-kernel}~(b), and so is its marginal $(h,q)\mapsto\xi_{\sigma_\cM(h),q}(S_\cM\times\cdot)=\Ans(h,(q,q);\cM,\phi_\cM)$.

For~\ref{it:pk-pair}, we have $\sigma_\cM((\,))=\delta_{s_\cM}$ by Definition~\ref{def:posterior-state}. Let $h\in\mathcal H^\Delta_\cM$ and $q\in Q_\cM$, and let $F\subseteq S_\cM$ and $E\subseteq A_\cM$ be measurable. By Definition~\ref{def:state-answer}, the left-hand side of~\eqref{eq:posterior-pair} with $\sigma=\sigma_\cM$ is $\xi_{\sigma_\cM(h),q}(F\times E)$. By~\eqref{eq:posterior-disintegration} with $\sigma=\sigma_\cM(h)$, Definition~\ref{def:posterior-state} and Definition~\ref{def:answer-kernel},
\begin{align*}
\xi_{\sigma_\cM(h),q}(F\times E)&=\int_{a\in E}\kappa_\cM\bigl((\sigma_\cM(h),q,a),F\bigr)\,\xi_{\sigma_\cM(h),q}(S_\cM\times\dd a)\\
&=\int_{a\in E}\sigma_\cM\bigl(h\cdot((q,q),a)\bigr)(F)\,\Ans\bigl(h,(q,q);\cM,\phi_\cM\bigr)(\dd a),
\end{align*}
which is the right-hand side of~\eqref{eq:posterior-pair}.
\end{proof}

Next, we show that, for every adversary, the answer kernel of a posterior pair gives the conditional distribution of the next answer in the view of the adversary, given the part of its view up to and including the message that contains the corresponding query. To apply the answer kernel, we first read off the queries and the answers of the mechanism from the messages and answers in the view. Consider an adversary interacting with $\V[\phi_\cM]\circstar\I(b')\circstar\cM$. Before the communication halts, the verifier has accepted every message of the adversary, since it halts the communication at the first message that it rejects. Hence every message of the adversary so far is a pair, the identifier has forwarded its $b'$-th component to $\cM$, and the answers of $\cM$ have been forwarded unchanged to the adversary. We define the \emph{forwarded message} of a message $m$ as $\mathrm{fwd}_{b'}(m):=m_{b'}$ if $m=(m_0,m_1)$ is a pair, and $\mathrm{fwd}_{b'}(m):=m$ otherwise; this is a Borel function of $m$ by~\ref{it:t-coord} and~\ref{it:t-partition}~(b). For a finite sequence $w=(m_1,a_1,\ldots,m_k,a_k,m_{k+1})$ of messages and answers, we define
\[
\mathrm{hist}_{b'}(w):=\bigl((\mathrm{fwd}_{b'}(m_1),\mathrm{fwd}_{b'}(m_1)),a_1,\ldots,(\mathrm{fwd}_{b'}(m_k),\mathrm{fwd}_{b'}(m_k)),a_k\bigr)
\]
and
\[
\mathrm{query}_{b'}(w):=\mathrm{fwd}_{b'}(m_{k+1}).
\]
We use the same notation $\mathrm{hist}_{b'}(w)$ for sequences $w=(m_1,a_1,\ldots,m_k,a_k)$ that end with an answer. If $w$ is the sequence of messages and answers exchanged so far in the interaction above, then $\mathrm{hist}_{b'}(w)$ is the diagonal sequence of the first $k$ queries of $\cM$, recorded as diagonal pairs, and their answers, and $\mathrm{query}_{b'}(w)$ is the $(k+1)$-st query of $\cM$. These are Borel functions of $w$ by~\ref{it:t-coord} and~\ref{it:t-partition}~(b), applied to the partition of $\Univ^*$ by length.

\begin{lemma}[Answers given the past]\label{lem:answer-kernel}
Let $\cM$ be a CM, $\phi_\cM$ a verification function for $\cM$ that satisfies Assumption~\ref{as:ver}, $(\sigma,\alpha)$ a posterior pair of $\cM$, $\cB$ an adversary, and $b'\in\zo$. Consider the interaction of $\cB$ with $\V[\phi_\cM]\circstar\I(b')\circstar\cM$, and let $k\in\N\cup\{0\}$. Let $E_k$ be the event that $\cM$ receives at least $k+1$ queries. Let $s^0,s^1,\ldots$ be the states of $\cB$ in its view (Definition~\ref{def:view}), i.e., $s^0$ is its initial state and $s^i$ is its state after its $i$-th message, and let $m_1,a_1,m_2,a_2,\ldots$ be the messages of $\cB$ and their answers. Let $E'_k$ be the event that $\cM$ gives at least $k$ answers and that the communication has not halted after its $k$-th answer, i.e., that $\cB$ sends its $(k+1)$-st message $m_{k+1}$; then $E_k\subseteq E'_k$ is the subevent on which the verifier accepts $m_{k+1}$. On $E'_k$, we define the \emph{past} before the $(k+1)$-st answer as the part of the view of $\cB$ up to and including $m_{k+1}$, i.e.,
\[
\mathrm{Past}_k:=\bigl((s^0,\ldots,s^{k+1}),\,w_k\bigr),\qquad\text{where }w_k:=(m_1,a_1,\ldots,m_k,a_k,m_{k+1}).
\]
If $\Pr[E_k]>0$, then, conditioned on $E_k$, the kernel
\[
\bigl((s^0,\ldots,s^{k+1}),w\bigr)\mapsto\alpha\bigl(\mathrm{hist}_{b'}(w),\mathrm{query}_{b'}(w)\bigr),
\]
which only depends on the second component $w$, gives a regular conditional distribution of the $(k+1)$-st answer $a_{k+1}$ of $\cM$ given $\mathrm{Past}_k$. In particular, this holds for $\alpha(h,q):=\Ans(h,(q,q);\cM,\phi_\cM)$, by Lemma~\ref{lem:posterior-kernels}~\ref{it:pk-pair}.
\end{lemma}

\begin{proof}
\emph{Idea.} The adversary does not see the state of $\cM$. We follow the conditional distribution of this state given the view of $\cB$ so far: we show by induction that it is $\sigma(h)$, where $h$ is the diagonal sequence of the queries and answers of $\cM$ so far. Then~\eqref{eq:posterior-pair} gives the conditional distribution of the next answer. In this proof, for a pair $u=((s^0,\ldots,s^j),w)$ of a sequence of states of $\cB$ and a sequence $w$ of messages and answers, we write $\mathrm{hist}_{b'}(u):=\mathrm{hist}_{b'}(w)$ and $\mathrm{query}_{b'}(u):=\mathrm{query}_{b'}(w)$.

\emph{Notation.} For $i\in\N\cup\{0\}$, let $S^{\cM}_i$ be the state of $\cM$ after its $i$-th answer, where $S^{\cM}_0:=s_\cM$, and let $E'_i$ be as in the lemma; then $E'_0$ is the whole probability space. On $E'_i$, we define the part of the view of $\cB$ up to and including the $i$-th answer as
\[
\mathrm{Past}'_i:=\bigl((s^0,\ldots,s^i),\,(m_1,a_1,\ldots,m_i,a_i)\bigr).
\]
As explained before the lemma, on $E'_i$, all messages $m_1,\ldots,m_i$ are accepted pairs, and $\mathrm{hist}_{b'}(\mathrm{Past}'_i)$ is the diagonal sequence of the first $i$ queries of $\cM$ and their answers.

\emph{Induction claim.} We show by induction on $i$ that, on the event $E'_i$, $\sigma(\mathrm{hist}_{b'}(\mathrm{Past}'_i))$ is a regular conditional distribution of $S^{\cM}_i$ given $\mathrm{Past}'_i$. Along the way, we show the lemma for $k=i$. (If an event has probability zero, there is nothing to show.)

\emph{Base case $i=0$.} We have $S^\cM_0=s_\cM$ and $\mathrm{hist}_{b'}(\mathrm{Past}'_0)=(\,)$, and $\sigma((\,))=\delta_{s_\cM}$ since $(\sigma,\alpha)$ is a posterior pair.

\emph{Induction step.} Suppose that the claim holds for $i=k$, and let $h:=\mathrm{hist}_{b'}(\mathrm{Past}'_k)$. We proceed in three steps.
\begin{enumerate}[label=(\alph*)]
    \item \emph{From $\mathrm{Past}'_k$ to $\mathrm{Past}_k$.} On $E'_k$, the adversary $\cB$ has received the answer $a_k$ (where $a_0:=\varnothing$ is its initial input), and it draws its new state $s^{k+1}$ and its next message $m_{k+1}$ from its kernel $\cB(s^k,a_k;\cdot)$. Both $s^k$ and $a_k$ are part of $\mathrm{Past}'_k$, and this draw uses fresh randomness of $\cB$, which is independent of the state $S^\cM_k$ of $\cM$. Hence, given $\mathrm{Past}'_k$, the pair $(S^\cM_k,(s^{k+1},m_{k+1}))$ has the conditional distribution $\sigma(h)\otimes\cB(s^k,a_k;\cdot)$, the product of the two conditional distributions. Since $\mathrm{Past}_k=(\mathrm{Past}'_k,s^{k+1},m_{k+1})$ up to reordering entries, it follows that $\sigma(h)$ is also a regular conditional distribution of $S^\cM_k$ given $\mathrm{Past}_k$ on $E'_k$. Moreover, $E_k\subseteq E'_k$ is the event that the verifier accepts $m_{k+1}$, i.e., that the sequence $(m_1,\ldots,m_{k+1})$ is $\phi_\cM$-valid, and this is determined by $\mathrm{Past}_k$. Hence $\sigma(h)$ is a regular conditional distribution of $S^\cM_k$ given $\mathrm{Past}_k$ on $E_k$, and $h=\mathrm{hist}_{b'}(\mathrm{Past}_k)$.
    \item \emph{The $(k+1)$-st answer.} On $E_k$, let $q:=\mathrm{query}_{b'}(\mathrm{Past}_k)$ be the $(k+1)$-st query of $\cM$. Given $\mathrm{Past}_k$ and $S^\cM_k$, the new state $S^\cM_{k+1}$ and the answer $a_{k+1}$ of $\cM$ are drawn from $\cM(S^\cM_k,q;\cdot)$. Combining this with~(a) by~\ref{it:t-cond}~(b), given $\mathrm{Past}_k$, on $E_k$, the pair $(S^\cM_{k+1},a_{k+1})$ has the conditional distribution $\int_{s\in S_\cM}\cM(s,q;\cdot)\,\sigma(h)(\dd s)$. By~\eqref{eq:posterior-pair}, it follows that $a_{k+1}$ has the conditional distribution $\alpha(h,q)$, which proves the lemma for $k$, and that, given $\mathrm{Past}_k$ and $a_{k+1}=a$, the new state $S^\cM_{k+1}$ has the conditional distribution $\sigma(h\cdot((q,q),a))$.
    \item \emph{From $\mathrm{Past}_k$ to $\mathrm{Past}'_{k+1}$.} The answer $a_{k+1}$ is forwarded unchanged to $\cB$. The event $E'_{k+1}$ is the subevent of $E_k$ on which $a_{k+1}\neq\varhalt$, which is determined by $(\mathrm{Past}_k,a_{k+1})$, and, on this event, $\mathrm{Past}'_{k+1}$ consists of $\mathrm{Past}_k$ and $a_{k+1}$, so $\mathrm{hist}_{b'}(\mathrm{Past}'_{k+1})=h\cdot((q,q),a_{k+1})$. Hence, by~(b), the claim holds for $i=k+1$, which completes the induction.
\end{enumerate}
\end{proof}

\subsubsection{Answer distributions of \texorpdfstring{$\extconcomp$}{ExtConComp}}\label{subsubsec:app-ecc-answers}
Recall how $\extconcomp$ generates its answers (Definition~\ref{def:extconcomp} and Section~\ref{sec:measurable-compositions}). Its state is a list of pairs $(c_i,s_i)$, $1\leq i\leq k$, where $c_i$ is the creation message of the $i$-th created mechanism and $s_i$ is its current state. On a creation message $c$, it answers $\top$ and appends $(c,s_c)$ to the list. On a query-index pair $(q,j)$ with $j\leq k$, it forwards $q$ to the $j$-th created mechanism, which draws its new state and its answer from its kernel, and $\extconcomp$ returns this answer. On every other message, it returns a fixed error message and does not change its state. In Definition~\ref{def:extconcomp-answers}, we formalize this and define the posterior state distributions and the answer distributions of $\extconcomp$, which we denote by $\sigma_{\mathrm{ECC}}$ and $\Ans_{\mathrm{ECC}}$.

We do not apply Definitions~\ref{def:posterior-state} and~\ref{def:answer-kernel} to $\extconcomp$ directly. The reason is that the posterior state kernel of $\extconcomp$ is only determined up to sets of probability zero, so, for an arbitrary choice of this kernel, Observation~\ref{obs:extconcomp-answers} would only hold for almost every history. Instead, we build the posterior state distributions of $\extconcomp$ from those of the created mechanisms. Then Observation~\ref{obs:extconcomp-answers} holds for every history by construction (Lemma~\ref{lem:app-factor}).

In the definitions of $\sigma_{\mathrm{ECC}}$ and $\Ans_{\mathrm{ECC}}$, we need the following. Assumption~\ref{as:creation-kernel} provides a single kernel $\mathbf M$ that gives the transitions of all mechanisms $\cM_c$, $c\in\CMech$. It is a kernel from $\CMech\times\SMech\times\Univ$ to $\SMech\times\Univ$, where $\SMech$ is a standard Borel space that contains all their state spaces: $\mathbf M((c,s,q),\cdot)=\cM_c(s,q;\cdot)$ whenever $s$ is a state and $q$ a query of $\cM_c$. Accordingly, in this appendix, we regard each $\cM_c$, $c\in\CMech$, as the CM with the state space $\SMech$, the query space and the answer space $\Univ$, the initial state $s_c$, and the kernel $(s,q)\mapsto\mathbf M((c,s,q),\cdot)$. This does not change its interactions: $\phi_c$ rejects every message that is not in $Q_{\cM_c}\times Q_{\cM_c}$, so $\cM_c$ only receives queries in $Q_{\cM_c}$, and, starting from $s_c$, its states stay in $S_{\cM_c}$, where $\mathbf M$ agrees with the kernel of $\cM_c$. In particular, the diagonal sequences of $\cM_c$ are the diagonal sequences of $\extconcomp$, and we write $\mathcal H^\Delta$ for the set $\mathcal H^\Delta_\extconcomp$ of diagonal sequences with queries and answers in $\Univ$.

We apply Definitions~\ref{def:state-answer} and~\ref{def:posterior-state} to all mechanisms $\cM_c$, $c\in\CMech$, at once, with $c$ as an additional argument. This makes the resulting distributions depend measurably on $c$, which we need, since the created mechanisms depend on the history of $\extconcomp$. By Lemma~\ref{lem:kernel-operations}~\ref{it:ko-measures}, applied to the kernel that maps $((c,q),s)$ to $\mathbf M((c,s,q),\cdot)$, the map
\[
(c,\sigma,q)\mapsto\xi^{\mathrm{mech}}_{c,\sigma,q}:=\int_{s\in\SMech}\mathbf M\bigl((c,s,q),\cdot\bigr)\,\sigma(\dd s)
\]
is a kernel from $\CMech\times\Prob(\SMech)\times\Univ$ to $\SMech\times\Univ$. That is, $\xi^{\mathrm{mech}}_{c,\sigma,q}$ is the state-answer distribution of $\cM_c$ (Definition~\ref{def:state-answer}). Moreover, $\CMech\times\Prob(\SMech)\times\Univ$ is standard Borel by Assumption~\ref{as:creation-formats} and Lemma~\ref{lem:standard-borel-properties}. Hence Theorem~\ref{thm:kernel-disintegration} applies to this kernel.

\begin{definition}[Posterior state distributions $\sigma_{\cM_c}(h)$ and answer distributions $\Ans(h,(q,q);\cM_c,\phi_c)$ for $c\in\CMech$]\label{def:mech-answers}
By Theorem~\ref{thm:kernel-disintegration}, we fix a kernel $\kappa_{\mathrm{mech}}$ from $\CMech\times\Prob(\SMech)\times\Univ\times\Univ$ to $\SMech$ such that~\eqref{eq:posterior-disintegration} holds with $\xi^{\mathrm{mech}}_{c,\sigma,q}$ and $\kappa_{\mathrm{mech}}((c,\sigma,q,a),\cdot)$ in place of $\xi_{\sigma,q}$ and $\kappa_\cM((\sigma,q,a),\cdot)$, for every $c\in\CMech$. For $c\in\CMech$, $h\in\mathcal H^\Delta$ and $q,a\in\Univ$, we define
\begin{align*}
\sigma_{\cM_c}\bigl((\,)\bigr)&:=\delta_{s_c},\qquad\sigma_{\cM_c}\bigl(h\cdot((q,q),a)\bigr):=\kappa_{\mathrm{mech}}\bigl((c,\sigma_{\cM_c}(h),q,a),\cdot\bigr),\qquad\text{and}\\
\Ans\bigl(h,(q,q);\cM_c,\phi_c\bigr)&:=\xi^{\mathrm{mech}}_{c,\sigma_{\cM_c}(h),q}(\SMech\times\cdot).
\end{align*}
\end{definition}

That is, for each fixed $c\in\CMech$, these are Definitions~\ref{def:posterior-state} and~\ref{def:answer-kernel} for $\cM_c$, with the posterior state kernel $(\sigma,q,a)\mapsto\kappa_{\mathrm{mech}}((c,\sigma,q,a),\cdot)$. For $c\in\CComp$, the created mechanism $\cM_c$ is $\extconcomp$, and we use the following definition.

\begin{definition}[Posterior state and answer distributions $\sigma_{\mathrm{ECC}}(h)$ and $\Ans_{\mathrm{ECC}}(h,(q,q))$]\label{def:extconcomp-answers}
By recursion on the number of exchanges of $h\in\mathcal H^\Delta$, we define a probability measure $\sigma_{\mathrm{ECC}}(h)$ on $S_\extconcomp$ and, for every $q\in\Univ$, a probability measure $\Ans_{\mathrm{ECC}}(h,(q,q))$ on $\Univ$ as follows. Since $\cM_c=\extconcomp$ for $c\in\CComp$, we write $\sigma_{\cM_c}:=\sigma_{\mathrm{ECC}}$ and $\Ans(\cdot,\cdot;\cM_c,\phi_c):=\Ans_{\mathrm{ECC}}$ for such $c$.
\begin{itemize}
    \item $\sigma_{\mathrm{ECC}}(h)$ is the law of the list $((c_1(h),X_1),\ldots,(c_{n(h)}(h),X_{n(h)}))$, where $X_1,\ldots,X_{n(h)}$ are independent random variables and $X_j\sim\sigma_{\cM_{c_j(h)}}(\pi_j(h))$ for every $j\leq n(h)$.
    \item If $q\in\mathcal C$, then $\Ans_{\mathrm{ECC}}(h,(q,q)):=\delta_\top$. If $q=(q',j)$ is a query-index pair with $j\leq n(h)$, then
    \[
    \Ans_{\mathrm{ECC}}\bigl(h,(q,q)\bigr):=\Ans\bigl(\pi_j(h),(q',q');\cM_{c_j(h)},\phi_{c_j(h)}\bigr).
    \]
    For every other $q\in\Univ$, $\Ans_{\mathrm{ECC}}(h,(q,q))$ is the point mass at the fixed error message of $\extconcomp$.
\end{itemize}
The recursion is well founded. Indeed, if $c_j(h)\in\CComp$, then the distributions of $\cM_{c_j(h)}$ at $\pi_j(h)$ above are those of $\extconcomp$ at the diagonal sequence $\pi_j(h)$, which has fewer exchanges than $h$, since the exchange of $c_j(h)$ is in $h$ but not in $\pi_j(h)$.
\end{definition}

\begin{notation}[Answer distributions of $\extconcomp$ and of the created mechanisms]\label{not:app-answers}
Throughout this appendix, for $\extconcomp$ and for the mechanisms $\cM_c$, $c\in\mathcal C$, we use the following posterior state distributions and answer distributions instead of those of Definitions~\ref{def:posterior-state} and~\ref{def:answer-kernel}.
\begin{itemize}
    \item For $\extconcomp$ and every verification function $\phi'$ for $\extconcomp$, we use $\sigma_{\mathrm{ECC}}$ and $\Ans(h,(q,q);\extconcomp,\phi'):=\Ans_{\mathrm{ECC}}(h,(q,q))$.
    \item For $c\in\CMech$, we use $\sigma_{\cM_c}$ and $\Ans(h,(q,q);\cM_c,\phi_c)$ of Definition~\ref{def:mech-answers}.
    \item For $c\in\CComp$, i.e., for $\cM_c=\extconcomp$, we use $\sigma_{\mathrm{ECC}}$ and $\Ans(h,(q,q);\cM_c,\phi_c):=\Ans_{\mathrm{ECC}}(h,(q,q))$.
\end{itemize}
\end{notation}

The next lemma shows that these are kernels and posterior pairs, so that Lemma~\ref{lem:answer-kernel} and the results of Subsection~\ref{subsec:app-transcripts} apply to them.

\begin{lemma}[Answer distributions of $\extconcomp$ and of the created mechanisms are kernels and posterior pairs]\label{lem:extconcomp-answers}
The following hold.
\begin{enumerate}[label=(\roman*)]
    \item\label{it:eca-kernel} The function $(c,h)\mapsto\sigma_{\cM_c}(h)$ is a kernel from $\CMech\times\mathcal H^\Delta$ to $\SMech$, and $h\mapsto\sigma_{\mathrm{ECC}}(h)$ is a kernel from $\mathcal H^\Delta$ to $S_\extconcomp$. The function $(c,h,q)\mapsto\Ans(h,(q,q);\cM_c,\phi_c)$ is a kernel from $\mathcal C\times\mathcal H^\Delta\times\Univ$ to $\Univ$, and $(h,q)\mapsto\Ans_{\mathrm{ECC}}(h,(q,q))$ is a kernel from $\mathcal H^\Delta\times\Univ$ to $\Univ$.
    \item\label{it:eca-answer-kernel} For every $c\in\CMech$, the pair $(\sigma_{\cM_c},(h,q)\mapsto\Ans(h,(q,q);\cM_c,\phi_c))$ is a posterior pair of $\cM_c$, and $(\sigma_{\mathrm{ECC}},(h,q)\mapsto\Ans_{\mathrm{ECC}}(h,(q,q)))$ is a posterior pair of $\extconcomp$.
\end{enumerate}
\end{lemma}

\begin{proof}
\emph{Proof of~\ref{it:eca-kernel} for $c\in\CMech$.} The proof of Lemma~\ref{lem:posterior-kernels}~\ref{it:pk-kernel} applies with the additional argument $c$. For the sequence $(\,)$, the function $c\mapsto\delta_{s_c}$ is a kernel by~\ref{it:t-kernel}~(a), since $c\mapsto s_c$ is Borel by Assumption~\ref{as:creation-kernel}. For the induction step, if $(c,h')\mapsto\sigma_{\cM_c}(h')$ is a kernel on the diagonal sequences with $t$ exchanges, then, for $h=h'\cdot((q,q),a)$ with $t+1$ exchanges, the function $(c,h)\mapsto(c,\sigma_{\cM_c}(h'),q,a)$ is measurable, and hence $(c,h)\mapsto\kappa_{\mathrm{mech}}((c,\sigma_{\cM_c}(h'),q,a),\cdot)$ is a kernel by~\ref{it:t-kernel}~(b). Similarly, $(c,h,q)\mapsto\xi^{\mathrm{mech}}_{c,\sigma_{\cM_c}(h),q}(\SMech\times\cdot)$ is a kernel.

\emph{Proof of~\ref{it:eca-kernel} for $\extconcomp$.} We show by induction on $t$ that $h\mapsto\sigma_{\mathrm{ECC}}(h)$ and $(h,q)\mapsto\Ans_{\mathrm{ECC}}(h,(q,q))$ are kernels on the diagonal sequences with fewer than $t$ exchanges. For $t=0$, there is nothing to show. For the induction step, consider the diagonal sequences with $t$ exchanges. We partition them into the countably many Borel sets $H_\varsigma$ of the proof of Lemma~\ref{lem:app-created}, and we further split each of these sets according to whether each creation message in $h$ is in $\CMech$ or in $\CComp$, which gives Borel sets by Assumption~\ref{as:creation-formats} and~\ref{it:t-preimage}. By~\ref{it:t-partition}~(c), it suffices to consider one of the resulting sets $H$. On $H$, $n(h)=n'$ is constant, the functions $h\mapsto c_j(h)$ and $h\mapsto\pi_j(h)$ are Borel, and, for every $j\leq n'$, whether $c_j(h)\in\CMech$ does not depend on $h$.
\begin{itemize}
    \item \emph{The law of $X_j$ is a kernel in $h$ for every $j\leq n'$.} If $c_j(h)\in\CMech$, it is the kernel $(c,h')\mapsto\sigma_{\cM_c}(h')$ evaluated at the Borel function $h\mapsto(c_j(h),\pi_j(h))$, which is a kernel by~\ref{it:t-kernel}~(b). If $c_j(h)\in\CComp$, it is $\sigma_{\mathrm{ECC}}(\pi_j(h))$, which is a kernel in $h$ by the induction hypothesis and~\ref{it:t-kernel}~(b), since $\pi_j(h)$ has fewer exchanges than $h$.
    \item \emph{The law of the list is a kernel in $h$.} By~\ref{it:t-kernel}~(d), applied $n'-1$ times, the joint law of the independent random variables $X_1,\ldots,X_{n'}$ is a kernel in $h$. The function that maps $(h,x_1,\ldots,x_{n'})$ to the list $((c_1(h),x_1),\ldots,(c_{n'}(h),x_{n'}))$ is Borel by~\ref{it:t-coord}. Hence $h\mapsto\sigma_{\mathrm{ECC}}(h)$, the law of this list, is a kernel on $H$ by~\ref{it:t-kernel}~(c).
    \item \emph{$\Ans_{\mathrm{ECC}}$ is a kernel.} We partition the pairs $(h,q)$ with $h\in H$ further into four Borel sets (Assumption~\ref{as:creation-formats}): $q\in\mathcal C$; $q$ is a query-index pair $(q',j)$ with $j\leq n'$ and $c_j(h)\in\CMech$; $q=(q',j)$ with $j\leq n'$ and $c_j(h)\in\CComp$; and all other $(h,q)$. On these sets, $\Ans_{\mathrm{ECC}}(h,(q,q))$ is, respectively, the constant $\delta_\top$; the kernel $(c,h',q')\mapsto\Ans(h',(q',q');\cM_c,\phi_c)$ for $c\in\CMech$ evaluated at the Borel function $(h,q)\mapsto(c_j(h),\pi_j(h),q')$; the kernel $\Ans_{\mathrm{ECC}}$ evaluated at $(\pi_j(h),q')$, which is a kernel by the induction hypothesis; and the constant point mass at the error message. By~\ref{it:t-kernel}~(b) and~\ref{it:t-partition}~(c), it is a kernel on the pairs $(h,q)$ with $h\in H$.
\end{itemize}
This completes the induction. Finally, $(c,h,q)\mapsto\Ans(h,(q,q);\cM_c,\phi_c)$ is a kernel on $\mathcal C\times\mathcal H^\Delta\times\Univ$ by~\ref{it:t-partition}~(c), since it is a kernel on $\CMech\times\mathcal H^\Delta\times\Univ$, it equals $\Ans_{\mathrm{ECC}}(h,(q,q))$ on $\CComp\times\mathcal H^\Delta\times\Univ$, and both sets are Borel.

\emph{Proof of~\ref{it:eca-answer-kernel} for $c\in\CMech$.} We have $\sigma_{\cM_c}((\,))=\delta_{s_c}$, and~\eqref{eq:posterior-pair} for $\cM_c$ follows from the choice of $\kappa_{\mathrm{mech}}$ in Definition~\ref{def:mech-answers}, as in the proof of Lemma~\ref{lem:posterior-kernels}~\ref{it:pk-pair}.

\emph{Proof of~\ref{it:eca-answer-kernel} for $\extconcomp$.} We have $\sigma_{\mathrm{ECC}}((\,))=\delta_{(\,)}$, since $n((\,))=0$, and the empty list is the initial state of $\extconcomp$. We show~\eqref{eq:posterior-pair} for $\extconcomp$ by induction on the number of exchanges of $h\in\mathcal H^\Delta$. Let $q\in\Univ$, and let the state $s=((c_1,X_1),\ldots,(c_{n'},X_{n'}))$ be drawn from $\sigma_{\mathrm{ECC}}(h)$, where $n'=n(h)$ and $c_j=c_j(h)$. We show that the answer $a$ of $\extconcomp$ to $q$ has the distribution $\Ans_{\mathrm{ECC}}(h,(q,q))$, and that, conditioned on $a$, the new state has the distribution $\sigma_{\mathrm{ECC}}(h\cdot((q,q),a))$. This is~\eqref{eq:posterior-pair}. We consider three cases.
\begin{itemize}
    \item If $q\in\mathcal C$, the answer is $\top$, and the new state is $s$ followed by $(q,s_q)$. In $h\cdot((q,q),\top)$, there are $n'+1$ creation messages, $c_{n'+1}(h\cdot((q,q),\top))=q$, $\pi_j(h\cdot((q,q),\top))=\pi_j(h)$ for $j\leq n'$, and $\pi_{n'+1}(h\cdot((q,q),\top))=(\,)$. Moreover, $\sigma_{\cM_q}((\,))=\delta_{s_q}$ for $q\in\CMech$, and $\sigma_{\cM_q}((\,))=\sigma_{\mathrm{ECC}}((\,))=\delta_{(\,)}=\delta_{s_q}$ for $q\in\CComp$. Hence the new state has the distribution $\sigma_{\mathrm{ECC}}(h\cdot((q,q),\top))$, and the answer has the distribution $\delta_\top=\Ans_{\mathrm{ECC}}(h,(q,q))$.
    \item If $q=(q',j)$ is a query-index pair with $j\leq n'$, then the new state $X'_j$ of the $j$-th created mechanism and the answer $a$ are drawn from the kernel of $\cM_{c_j}$ at $(X_j,q')$, and the other entries of the state do not change. Since $X_j\sim\sigma_{\cM_{c_j}}(\pi_j(h))$, and since $(\sigma_{\cM_{c_j}},\Ans(\cdot,\cdot;\cM_{c_j},\phi_{c_j}))$ is a posterior pair of $\cM_{c_j}$ (by the first part of~\ref{it:eca-answer-kernel} if $c_j\in\CMech$, and by the induction hypothesis for the diagonal sequence $\pi_j(h)$, which has fewer exchanges, if $c_j\in\CComp$),~\eqref{eq:posterior-pair} at $\pi_j(h)$ and $q'$ shows the following. The answer $a$ has the distribution $\Ans(\pi_j(h),(q',q');\cM_{c_j},\phi_{c_j})=\Ans_{\mathrm{ECC}}(h,(q,q))$, and, conditioned on $a$, the new state $X'_j$ has the distribution $\sigma_{\cM_{c_j}}(\pi_j(h)\cdot((q',q'),a))=\sigma_{\cM_{c_j}}(\pi_j(h\cdot((q,q),a)))$. The other entries $X_i$, $i\neq j$, are independent of $(X_j,a,X'_j)$ and do not change, and we have $n(h\cdot((q,q),a))=n'$, $c_i(h\cdot((q,q),a))=c_i$ for all $i\leq n'$, and $\pi_i(h\cdot((q,q),a))=\pi_i(h)$ for $i\neq j$. Hence, conditioned on $a$, the new state has the distribution $\sigma_{\mathrm{ECC}}(h\cdot((q,q),a))$.
    \item For every other $q$, the answer is the error message, and the state does not change. In this case, $n(h\cdot((q,q),a))=n(h)$, and the functions $c_j(\cdot)$ and $\pi_j(\cdot)$ do not change either, since $q$ is neither a creation message nor a query-index pair with an index $j$ whose creation message is already in $h$. Hence $\sigma_{\mathrm{ECC}}(h\cdot((q,q),a))=\sigma_{\mathrm{ECC}}(h)$.\qedhere
\end{itemize}
\end{proof}

\begin{lemma}[Factorization of the answer distributions of $\extconcomp$]\label{lem:app-factor}
Let $h\in\mathcal H^\Delta$, and let $\phi'$ be a verification function for $\extconcomp$. For every creation message $c$, we have $\Ans(h,(c,c);\extconcomp,\phi')=\delta_\top$. For every $1\leq j\leq n(h)$ and every $q'\in\Univ$, we have
\[
\Ans\bigl(h,((q',j),(q',j));\extconcomp,\phi'\bigr)=\Ans\bigl(\pi_j(h),(q',q');\cM_{c_j(h)},\phi_{c_j(h)}\bigr).
\]
\end{lemma}

\begin{proof}
This holds by Definition~\ref{def:extconcomp-answers} and Notation~\ref{not:app-answers}.
\end{proof}

\begin{observation*}[Restatement of Observation~\ref{obs:extconcomp-answers}]
Let $h\in\mathcal H_\phi$ be a history that does not end with the answer $\varhalt$, and let $m$ be a diagonal pair that is $\phi$-admissible after $h$. By the suitability condition, either $m$ is a pair $(c,c)$ of creation messages, or it assigns a pair $(q,q)$ to a mechanism $\cM\in\mechs(h)$, i.e., $m=((q,j),(q,j))$, where $\cM$ is the $j$-th created mechanism. In the former case, the answer is the acknowledgment message $\top$ with probability $1$, i.e., $\Ans(h,(c,c);\extconcomp,\phi)=\delta_\top$. In the latter case, since the answer distribution of $\cM$ conditioned on its local history $\pi_\cM(h)$ is independent of the rest of $h$, we have
\[
\Ans\bigl(h,((q,j),(q,j));\extconcomp,\phi\bigr)=\Ans\bigl(\pi_\cM(h),(q,q);\cM,\phi_\cM\bigr).
\]
\end{observation*}

\begin{proof}
The first case is Lemma~\ref{lem:app-factor}. In the second case, $c_j(h)$ is the creation message of $\cM$, so $\cM=\cM_{c_j(h)}$ and $\phi_\cM=\phi_{c_j(h)}$, and $\pi_j(h)=\pi_\cM(h)$ (see after Notation~\ref{not:app-created}). Hence the claim is Lemma~\ref{lem:app-factor}.
\end{proof}

\subsection{Transcript processes}\label{subsec:app-transcripts}
Several proofs below compare two interactions, e.g., the interaction of $\cA$ with $\V[\phi]\circstar\I(b)\circstar\extconcomp$ after a history and the interaction of an adversary with a single created mechanism. The interaction is a Markov chain whose configurations contain the hidden states of the mechanism (Lemma~\ref{lem:view-well-defined}), and these hidden states differ between the two interactions. In this subsection, we therefore describe an interaction by a Markov chain that contains only what the adversary observes: its states, its messages and the answers. Lemma~\ref{lem:app-observable} shows that this \emph{observable process} is a Markov chain whose kernel depends on the mechanism only through an answer kernel (Definition~\ref{def:posterior-pair}). For a deterministic adversary, already the sequence of its transcripts is a Markov chain, whose kernel depends on the adversary only through its next messages (Corollary~\ref{cor:app-transcript}). Finally, Lemma~\ref{lem:app-internal-simulation} constructs an adversary that runs a part of an interaction internally, and it formalizes the kernel $K$ of the proof of Lemma~\ref{lem:simulation-adversary}.

\begin{definition}[Transcripts, transcript states and the limit map $\Gamma$]\label{def:app-transcripts}
Let $\mathcal Y:=\bigcup_{t\geq0}\Univ^{2t}$, which is a Borel subset of $\Univ^*$. An element $y=(m_1,a_1,\ldots,m_t,a_t)\in\mathcal Y$ is a \emph{finite transcript} with $t$ \emph{exchanges}: $m_i$ is the $i$-th message of an adversary, and $a_i$ is its answer. We write $\msgs(y):=(m_1,\ldots,m_t)$, $\lastans(y):=a_t$ if $t\geq1$ and $\lastans((\,)):=\varnothing$, and, for $t\geq1$, $y^-:=(m_1,a_1,\ldots,m_{t-1},a_{t-1})$ for $y$ without its last exchange. Let $\overline{\mathcal Y}:=\mathcal Y\cup\Univ^{\N}$ be the standard Borel space of finite and infinite transcripts (Lemma~\ref{lem:standard-borel-properties}~(iii)). The maps $\msgs$, $\lastans$, $y\mapsto y^-$ and $\mathrm{hist}_{b'}$ are Borel by~\ref{it:t-coord} and~\ref{it:t-partition}. The map $\msgs$ extends $\queries$ (Definition~\ref{def:accepted-history}) from diagonal sequences to all transcripts, whose messages need not be diagonal pairs: $\msgs(h)=\queries(h)$ for every $h\in\mathcal H^\Delta_\cM$.

A \emph{transcript state} is a pair $z=(y,\hflag)\in\mathcal Z:=\mathcal Y\times\zo$, where $\hflag=1$ means that the communication has halted. The \emph{limit map} $\Gamma:\mathcal Z^{\N\cup\{0\}}\to\overline{\mathcal Y}$ maps a sequence $((y_n,\hflag_n))_{n\geq0}$ to
\begin{enumerate}[label=(\alph*)]
    \item\label{it:gamma-halt} $y_{n^*}$, if $\hflag_n=1$ for some $n$, where $n^*$ is the smallest such $n$;
    \item\label{it:gamma-inf} otherwise, if $y_{n+1}$ is $y_n$ followed by one exchange for every $n$, the infinite transcript that has every $y_n$ as a prefix;
    \item otherwise, $y_0$.
\end{enumerate}
\end{definition}

That is, $\Gamma$ returns the final transcript of a run: the transcript at the first halted state, or the infinite limit of the transcripts if the run never halts. The third case only makes $\Gamma$ defined on all sequences. The map $\Gamma$ is Borel by~\ref{it:t-partition}: the sets of sequences on which~\ref{it:gamma-halt} holds with a given $n^*$, and the set on which~\ref{it:gamma-inf} holds, are Borel by~\ref{it:t-preimage} and~\ref{it:t-coord}, on the former $\Gamma$ selects a coordinate, and on the latter $\Gamma$ is Borel by~\ref{it:t-limit}, since $y_n$ has length at least $2n$.

The transcript chains with the kernels $K^{\mathrm{tr}}$ (Definition~\ref{def:app-transcript-kernel}) and $K^{\mathrm{sim}}$ (Definition~\ref{def:app-internal-run}) append one exchange in every step until they reach a state with $\hflag=1$, at which they stay. (The internal kernel $K^{\mathrm{int}}$ of Definition~\ref{def:app-internal-run} can also stay at a state with $\hflag=0$; we do not apply $\Gamma$ to its chains.) Hence, almost surely, their paths are of the following two kinds: of the form~\ref{it:gamma-halt} with $z_n=z_{n^*}$ for every $n\geq n^*$, or of the form~\ref{it:gamma-inf}. For a path of one of these two kinds, $\Gamma$ only depends on the tail, i.e.,
\begin{equation}\label{eq:gamma-tail}
\Gamma\bigl((z_{n+m})_{n\geq0}\bigr)=\Gamma\bigl((z_n)_{n\geq0}\bigr)\qquad\text{for every }m\in\N\cup\{0\}.
\end{equation}
Indeed, for a path of the first kind, the first state with $\hflag=1$ in the tail $(z_{n+m})_{n\geq0}$ is $z_{n^*}$ if $m\leq n^*$ and $z_m=z_{n^*}$ if $m>n^*$, and, for a path of the second kind, the tail is again of the second kind and has the same limit. For other sequences,~\eqref{eq:gamma-tail} can fail; e.g., if $\hflag_0=1$ and $z_1\neq z_0$.

\paragraph{Extending kernels.} In the transition kernels below, we sometimes evaluate a kernel at arguments outside its domain, e.g., an answer kernel $\alpha$ at a sequence that is not a diagonal sequence. Such arguments only occur at states that the chain never visits, and to keep the kernels defined everywhere, we use the following convention: we regard an answer kernel $\alpha$ of a posterior pair of a CM $\cM$ as a kernel into $\Univ\supseteq A_\cM$, and we extend it by $\alpha(h,q):=\delta_\varhalt$ for $(h,q)\notin\mathcal H^\Delta_\cM\times Q_\cM$ (note that $\varhalt\in\Univ$ need not be in $A_\cM$), and the kernel of an adversary $\cB$ is extended by $\cB(s,a;\cdot):=\delta_{(s,\mhalt)}$ for $a\notin Q_\cB$. By~\ref{it:t-partition}~(c), the extensions are again kernels.

\subsubsection{Deterministic adversaries}
\begin{lemma}[Deterministic adversaries]\label{lem:app-deterministic}
Let $\cA'$ be a deterministic adversary with the state space $S_{\cA'}$ and the initial state $s_{\cA'}$. Then the following hold.
\begin{enumerate}[label=(\roman*)]
    \item \label{it:ad-map} There is a Borel function $t_{\cA'}:S_{\cA'}\times\Univ\to S_{\cA'}\times\Univ$ such that $\cA'(s,a;\cdot)$ is the point mass at $t_{\cA'}(s,a)$ for all $s$ and $a$.
    \item \label{it:ad-next} For $y=(m_1,a_1,\ldots,m_t,a_t)\in\mathcal Y$, let $s^0:=s_{\cA'}$ and $a_0:=\varnothing$, and let $(s^i,m'_i):=t_{\cA'}(s^{i-1},a_{i-1})$ for $1\leq i\leq t+1$. Let $s_{\cA'}(y):=s^t$ and $\nextQ_{\cA'}(y):=m'_{t+1}$. If $\cA'$ has received the answers $a_1,\ldots,a_t$ to its first $t$ messages, then $s_{\cA'}(y)$ is its state after its $t$-th message, and $\nextQ_{\cA'}(y)$ is its next message. The functions $y\mapsto s_{\cA'}(y)$ and $y\mapsto\nextQ_{\cA'}(y)$ are Borel, and they depend on $y$ only through the answers in $y$. Moreover, for every $y\in\mathcal Y$ and all $m,a\in\Univ$,
    \begin{equation}\label{eq:ad-consistent}
    t_{\cA'}\bigl(s_{\cA'}(y),\lastans(y)\bigr)=\bigl(s_{\cA'}(y\cdot(m,a)),\ \nextQ_{\cA'}(y)\bigr).
    \end{equation}
    In particular, for $\cA'=\cA$, the next message $\nextQ(y)=\nextQ_\cA(y)$ of Definition~\ref{def:next-message} is Borel, and the view of $\cA'$ is a Borel function of its transcript (Remark~\ref{rem:deterministic-view}).
\end{enumerate}
\end{lemma}

\begin{proof}
For~\ref{it:ad-map}, since $\cA'$ is deterministic, $\cA'(s,a;\cdot)$ is the point mass at some point $t_{\cA'}(s,a)$, where we use the convention above for $a\notin Q_{\cA'}$. For a measurable set $E\subseteq S_{\cA'}\times\Univ$, the preimage $t_{\cA'}^{-1}(E)$ is the set of $(s,a)$ with $\cA'(s,a;E)=1$, which is measurable, since $(s,a)\mapsto\cA'(s,a;E)$ is measurable by Assumption~\ref{as:im-kernel}. Hence $t_{\cA'}$ is Borel.

For~\ref{it:ad-next}, the first claim holds by the definition of a deterministic adversary. On the transcripts with $t$ exchanges, $s_{\cA'}(y)$ and $\nextQ_{\cA'}(y)$ are obtained by applying the Borel function $t_{\cA'}$ finitely many times to entries of $y$, so they are Borel by~\ref{it:t-coord} and~\ref{it:t-preimage}, and hence Borel on $\mathcal Y$ by~\ref{it:t-partition}~(b). Only the answers $a_0,\ldots,a_t$ enter this computation. For~\eqref{eq:ad-consistent}, let $y$ have $t$ exchanges. Then $\lastans(y)=a_t$, and $t_{\cA'}(s^t,a_t)=(s^{t+1},m'_{t+1})$, where $s^{t+1}$ is computed from $a_0,\ldots,a_t$ and hence equals $s_{\cA'}(y\cdot(m,a))$ for all $m$ and $a$. Finally, the view of $\cA'$ consists of its states and its transcript, and each of its states is $s_{\cA'}$ of a prefix of the transcript. Hence, as in the proof of Lemma~\ref{lem:view-well-defined}, the view is a Borel function of the transcript.
\end{proof}

\subsubsection{The observable process}
\begin{definition}[Observable kernel $K^{\mathrm{obs}}$]\label{def:app-observable-kernel}
Let $\cM$ be a CM, $\alpha$ the answer kernel of a posterior pair of $\cM$, $\phi_\cM$ a verification function for $\cM$ that satisfies Assumption~\ref{as:ver} and rejects every sequence that contains a message outside $Q_\cM\times Q_\cM$, $\cB$ an adversary with the state space $S_\cB$, and $b'\in\zo$. Let $\mathsf{Val}_{\phi_\cM}\subseteq\Univ^*$ be the Borel set of $\phi_\cM$-valid sequences. The \emph{observable kernel} $K^{\mathrm{obs}}=K^{\mathrm{obs}}[\cB;\alpha,\phi_\cM,b']$ is the kernel on $\mathcal O_\cB:=S_\cB\times\mathcal Y\times\zo$ that, at a state $(s,y,\hflag)$, does the following.
\begin{itemize}
    \item If $\hflag=1$, the state does not change.
    \item If $\hflag=0$, it draws $(s',m)$ from $\cB(s,\lastans(y);\cdot)$. If $\msgs(y)\cdot m\notin\mathsf{Val}_{\phi_\cM}$, the new state is $(s',y\cdot(m,\varhalt),1)$. Otherwise, it draws $a$ from $\alpha(\mathrm{hist}_{b'}(y),\mathrm{fwd}_{b'}(m))$, and the new state is $(s',y\cdot(m,a),\mathbf 1\{a=\varhalt\})$.
\end{itemize}
\end{definition}

The observable kernel is a kernel by~\ref{it:t-partition}~(c) and~\ref{it:t-kernel}: the cases are given by Borel sets (by~\ref{it:t-preimage} and Assumption~\ref{as:ver-borel}), and in each case the new state is a Borel function of the old state and of one or two samples from kernels evaluated at Borel functions of the old state. We define the map $\Gamma_{\mathrm{obs}}$, which reads off the view of $\cB$, on sequences $((s_n,y_n,\hflag_n))_{n\geq0}$ in $\mathcal O_\cB$ as follows. If $n^*$ is the smallest $n$ with $\hflag_n=1$, it returns the finite view $((s_0,\ldots,s_{n^*}),y_{n^*})$. If there is no such $n$ and every $y_{n+1}$ is $y_n$ followed by one exchange, it returns the infinite view $((s_0,s_1,\ldots),y_\infty)$, where $y_\infty$ is the infinite transcript that has every $y_n$ as a prefix, i.e., $y_\infty=\Gamma((y_n,\hflag_n)_{n\geq0})$. Otherwise, which does not happen for the observable process below, it returns a fixed view. As for $\Gamma$, the map $\Gamma_{\mathrm{obs}}$ is Borel.

\begin{lemma}[The observable process is a Markov chain]\label{lem:app-observable}
Let $\cM$, $\alpha$, $\phi_\cM$, $\cB$ and $b'$ be as in Definition~\ref{def:app-observable-kernel}, where $\cM$ and $\cB$ satisfy Assumption~\ref{as:im}, and consider the interaction of $\cB$ with $\V[\phi_\cM]\circstar\I(b')\circstar\cM$. For $k\in\N\cup\{0\}$, let $S_k$ be the state of $\cB$ after its $k$-th message ($S_0:=s_\cB$), let $Y_k\in\mathcal Y$ be the transcript of the first $k$ exchanges, and let $\hflag_k:=1$ if the communication has halted within the first $k$ exchanges and $\hflag_k:=0$ otherwise. If the communication halts after $j<k$ exchanges, let $(S_k,Y_k,\hflag_k):=(S_j,Y_j,1)$. Then the \emph{observable process} $O_k:=(S_k,Y_k,\hflag_k)$, $k\in\N\cup\{0\}$, is a Markov chain with kernel $K^{\mathrm{obs}}[\cB;\alpha,\phi_\cM,b']$ started at $(s_\cB,(\,),0)$, and the view of $\cB$ is $\Gamma_{\mathrm{obs}}(O_0,O_1,\ldots)$. In particular, the law of the view of $\cB$ depends on $\cM$ only through $\alpha$.
\end{lemma}

\begin{proof}
By~\ref{it:t-process}, to show that $O$ is a Markov chain with kernel $K^{\mathrm{obs}}$ started at $(s_\cB,(\,),0)$, we need that $O_0=(s_\cB,(\,),0)$, which holds by definition, and that $K^{\mathrm{obs}}(O_k,\cdot)$ is a regular conditional distribution of $O_{k+1}$ given $(O_0,\ldots,O_k)$ for every $k$. We first express $O$ by the configurations of the interaction, and then we compute the transition.

\emph{The random variables.} Let $X_0,X_1,\ldots$ be the Markov chain of the proof of Lemma~\ref{lem:view-well-defined} for this interaction, whose states are the configurations of the interaction. In the configuration $X_k$, the adversary component is $S_k$, the last message and the last answer are the $k$-th exchange, and the halting bit is $\hflag_k$. Hence $O_k$ is a Borel function of $(X_0,\ldots,X_k)$ by~\ref{it:t-coord}, and the view of $\cB$ is $\Gamma_{\mathrm{obs}}(O_0,O_1,\ldots)$ by Definition~\ref{def:view}.

\emph{The transition.} Fix $k$. By~\ref{it:t-cond}, we may show this separately on the events $\{\hflag_k=1\}$ and $\{\hflag_k=0\}$. On $\{\hflag_k=1\}$, we have $O_{k+1}=O_k$, as in $K^{\mathrm{obs}}$. On $\{\hflag_k=0\}$, the next exchange is generated in two stages.
\begin{itemize}
    \item \emph{The step of $\cB$.} In the chain $X$, given $(X_0,\ldots,X_k)$, the new state $S_{k+1}$ and the message $m_{k+1}$ of $\cB$ are drawn from $\cB(S_k,\lastans(Y_k);\cdot)$, since $S_k$ and $\lastans(Y_k)$ are the adversary component and the last answer of $X_k$. By~\ref{it:t-cond}~(a), $\cB(S_k,\lastans(Y_k);\cdot)$ is also the conditional distribution of $(S_{k+1},m_{k+1})$ given $(O_0,\ldots,O_k)$.
    \item \emph{The answer.} On the event that $\msgs(Y_k)\cdot m_{k+1}\notin\mathsf{Val}_{\phi_\cM}$, the verifier rejects $m_{k+1}$ and the answer $a_{k+1}$ is $\varhalt$. On the event that $\msgs(Y_k)\cdot m_{k+1}\in\mathsf{Val}_{\phi_\cM}$, all of the first $k+1$ messages are accepted, so $\cM$ receives at least $k+1$ queries, i.e., the event $E_k$ of Lemma~\ref{lem:answer-kernel} happens, and the past $\mathrm{Past}_k$ of that lemma is the part of the view up to and including $m_{k+1}$. The past $\mathrm{Past}_k$ and $(O_0,\ldots,O_k,S_{k+1},m_{k+1})$ are Borel functions of each other, and $\mathrm{hist}_{b'}(\mathrm{Past}_k)=\mathrm{hist}_{b'}(Y_k)$ and $\mathrm{query}_{b'}(\mathrm{Past}_k)=\mathrm{fwd}_{b'}(m_{k+1})$. Hence, by Lemma~\ref{lem:answer-kernel} and~\ref{it:t-cond}~(a), $\alpha(\mathrm{hist}_{b'}(Y_k),\mathrm{fwd}_{b'}(m_{k+1}))$ is the conditional distribution of $a_{k+1}$ given $(O_0,\ldots,O_k,S_{k+1},m_{k+1})$ on this event.
\end{itemize}
By~\ref{it:t-cond}~(b), the two stages together give the conditional distribution of $(S_{k+1},m_{k+1},a_{k+1})$ given $(O_0,\ldots,O_k)$ on $\{\hflag_k=0\}$. Since the communication halts if and only if the answer is $\varhalt$ (Remark~\ref{rem:halting}), we have $O_{k+1}=(S_{k+1},Y_k\cdot(m_{k+1},a_{k+1}),\mathbf 1\{a_{k+1}=\varhalt\})$, so, by~\ref{it:t-kernel}~(c), the conditional distribution of $O_{k+1}$ is $K^{\mathrm{obs}}(O_k,\cdot)$.
\end{proof}

For a deterministic adversary, its states are functions of its transcript, and the observable process reduces to the transcripts.

\begin{definition}[Transcript kernel $K^{\mathrm{tr}}$]\label{def:app-transcript-kernel}
Let $\cM$, $\alpha$, $\phi_\cM$ and $b'$ be as in Definition~\ref{def:app-observable-kernel}, and let $\chi:\mathcal Y\to\Univ$ be a Borel function. The \emph{transcript kernel} $K^{\mathrm{tr}}=K^{\mathrm{tr}}[\chi;\alpha,\phi_\cM,b']$ is the kernel on $\mathcal Z$ that does not change a state $(y,1)$, and that, at a state $(y,0)$, lets $m:=\chi(y)$ and moves to $(y\cdot(m,\varhalt),1)$ if $\msgs(y)\cdot m\notin\mathsf{Val}_{\phi_\cM}$, and otherwise draws $a$ from $\alpha(\mathrm{hist}_{b'}(y),\mathrm{fwd}_{b'}(m))$ and moves to $(y\cdot(m,a),\mathbf 1\{a=\varhalt\})$. It is a kernel for the same reasons as $K^{\mathrm{obs}}$.
\end{definition}

\begin{corollary}[The transcripts of a deterministic adversary form a Markov chain]\label{cor:app-transcript}
In the setting of Lemma~\ref{lem:app-observable}, let $\cB=\cA'$ be a deterministic adversary. Then $Z_k:=(Y_k,\hflag_k)$, $k\in\N\cup\{0\}$, is a Markov chain with kernel $K^{\mathrm{tr}}[\nextQ_{\cA'};\alpha,\phi_\cM,b']$ started at $((\,),0)$, and the transcript of $\cA'$, i.e., its view (Remark~\ref{rem:deterministic-view}), is $\Gamma(Z_0,Z_1,\ldots)$. In particular, the law of the view of $\cA'$ depends on $\cA'$ only through its next-message function $\nextQ_{\cA'}$.
\end{corollary}

\begin{proof}
We apply~\ref{it:t-image} to the observable process $O$ of Lemma~\ref{lem:app-observable} with the map $\varUpsilon(s,y,\hflag):=(y,\hflag)$ and the Borel set $\mathcal O_{\mathrm{reach}}:=\{(s,y,\hflag):s=s_{\cA'}(y)\}$ (Lemma~\ref{lem:app-deterministic}). The initial state $(s_{\cA'},(\,),0)$ is in $\mathcal O_{\mathrm{reach}}$, since $s_{\cA'}((\,))=s_{\cA'}$. Let $o=(s_{\cA'}(y),y,\hflag)\in\mathcal O_{\mathrm{reach}}$. If $\hflag=1$, both kernels do not change the state. If $\hflag=0$, then, by~\eqref{eq:ad-consistent}, the step of $\cA'$ in $K^{\mathrm{obs}}(o,\cdot)$ produces the message $\nextQ_{\cA'}(y)$ and the state $s_{\cA'}(y')$, where $y'$ is the new transcript. Hence $K^{\mathrm{obs}}(o,\mathcal O_{\mathrm{reach}})=1$, and the image of $K^{\mathrm{obs}}(o,\cdot)$ under $\varUpsilon$ is $K^{\mathrm{tr}}((y,0),\cdot)$. By~\ref{it:t-image}~(b), $Z=\varUpsilon(O)$ is a Markov chain with kernel $K^{\mathrm{tr}}$, and the transcript in $\Gamma_{\mathrm{obs}}(O)$ is $\Gamma(Z)$.
\end{proof}

\subsubsection{Running a part of an interaction internally}
In the proofs of Lemma~\ref{lem:simulation-adversary} and Lemma~\ref{lem:hsv-orig}, an adversary simulates a deterministic adversary and answers some of its messages itself, while it forwards the other messages to an external mechanism. Between two forwarded messages, the simulated adversary may send arbitrarily many messages that are answered internally, possibly infinitely many. In this subsubsection, we describe such a simulation in general. Definition~\ref{def:app-sim-data} lists the data of a simulation. Definition~\ref{def:app-internal-run} defines the kernel that runs the internal part until the next forwarded message, and Definition~\ref{def:app-sim-adversary} defines the simulating adversary. Lemma~\ref{lem:app-internal-simulation} shows that the simulated transcript has the intended law.

\begin{definition}[Simulation data]\label{def:app-sim-data}
\emph{Simulation data} consist of the following.
\begin{enumerate}[label=(D\arabic*)]
    \item\label{it:is-ext} \emph{An external mechanism:} a CM $\cM_{\mathrm{ext}}$ that satisfies Assumption~\ref{as:im}, the answer kernel $\alpha_{\mathrm{ext}}$ of a posterior pair of $\cM_{\mathrm{ext}}$ (Definition~\ref{def:posterior-pair}), a verification function $\phi_{\mathrm{ext}}$ for $\cM_{\mathrm{ext}}$ that satisfies Assumption~\ref{as:ver} and rejects every sequence that contains a message outside $Q_{\cM_{\mathrm{ext}}}\times Q_{\cM_{\mathrm{ext}}}$, and $b'\in\zo$.
    \item\label{it:is-sim} \emph{A simulated adversary:} an initial transcript $y_0\in\mathcal Y$ and a Borel function $\chi:\mathcal Y\to\Univ$, which gives the next message after a transcript.
    \item\label{it:is-live} \emph{Live transcripts:} a Borel set $\mathcal Y_{\mathrm{live}}\subseteq\mathcal Y$ with $y_0\in\mathcal Y_{\mathrm{live}}$ such that $y\cdot(\chi(y),a)\in\mathcal Y_{\mathrm{live}}$ for every $y\in\mathcal Y_{\mathrm{live}}$ and every $a\in\Univ$. Only transcripts in $\mathcal Y_{\mathrm{live}}$ occur in the simulation.
    \item\label{it:is-split} \emph{A split into internal and external messages:} a Borel set $\mathcal Y_{\mathrm{int}}\subseteq\mathcal Y$ of transcripts after which the next message is answered internally; a kernel $\alpha_{\mathrm{int}}$ from $\mathcal Y_{\mathrm{int}}$ to $\Univ$ that gives these internal answers; a Borel function $\mathrm{em}:\mathcal Y\setminus\mathcal Y_{\mathrm{int}}\to\Univ$ that gives the message sent to $\cM_{\mathrm{ext}}$ in place of $\chi(y)$; and a Borel function $\mathrm{ex}:\mathcal Y\to\mathcal Y$, the transcript of the external interaction, such that $\mathrm{ex}(y_0)=(\,)$ and, for every $y\in\mathcal Y_{\mathrm{live}}$ and every $a\in\Univ\setminus\{\varhalt\}$,
    \begin{equation}\label{eq:is-ex}
    \mathrm{ex}\bigl(y\cdot(\chi(y),a)\bigr)=
    \begin{cases}
    \mathrm{ex}(y), & y\in\mathcal Y_{\mathrm{int}},\\
    \mathrm{ex}(y)\cdot(\mathrm{em}(y),a), & y\notin\mathcal Y_{\mathrm{int}}.
    \end{cases}
    \end{equation}
\end{enumerate}
\end{definition}

We name the transcript states $(y,\hflag)\in\mathcal Z$ (Definition~\ref{def:app-transcripts}) according to what happens next in the simulation. A state $(y,0)$ is \emph{internal} if $y\in\mathcal Y_{\mathrm{int}}$, and \emph{waiting} if $y\notin\mathcal Y_{\mathrm{int}}$, i.e., if the next message is sent to $\cM_{\mathrm{ext}}$ and the simulation waits for its answer. A state $(y,1)$ is \emph{halted}. An infinite transcript $y_\infty\in\Univ^{\N}$ stands for a simulation that runs forever, and we let $\overline{\mathcal Z}:=\mathcal Z\cup\Univ^{\N}$, which is standard Borel by Lemma~\ref{lem:standard-borel-properties}. The sets of internal, waiting and halted states are Borel.

\begin{definition}[Target kernel, internal kernel and internal-run kernel]\label{def:app-internal-run}
Let simulation data be given.
\begin{itemize}
    \item The \emph{target kernel} $K^{\mathrm{sim}}$ is the kernel on $\mathcal Z$ that does not change halted states, and that, at a state $(y,0)$, draws an answer $a$ and moves to $(y\cdot(\chi(y),a),\mathbf 1\{a=\varhalt\})$, where $a$ is drawn as follows. If $(y,0)$ is internal, then $a\sim\alpha_{\mathrm{int}}(y,\cdot)$. If $(y,0)$ is waiting, then $a:=\varhalt$ if $\msgs(\mathrm{ex}(y))\cdot\mathrm{em}(y)\notin\mathsf{Val}_{\phi_{\mathrm{ext}}}$, and otherwise $a\sim\alpha_{\mathrm{ext}}(\mathrm{hist}_{b'}(\mathrm{ex}(y)),\mathrm{fwd}_{b'}(\mathrm{em}(y)))$; i.e., $a$ is drawn as $\cM_{\mathrm{ext}}$ answers $\mathrm{em}(y)$ after the external transcript $\mathrm{ex}(y)$. We denote by $Z^{\mathrm{sim}}$ a Markov chain with kernel $K^{\mathrm{sim}}$ started at $(y_0,0)$; its final transcript $\Gamma(Z^{\mathrm{sim}})$ is the transcript that the simulation should produce.
    \item The \emph{internal kernel} $K^{\mathrm{int}}$ is the kernel on $\mathcal Z$ that agrees with $K^{\mathrm{sim}}$ at internal states and does not change the other states, i.e., the waiting and the halted states. Thus one step of $K^{\mathrm{int}}$ answers one internal message.
    \item The \emph{outcome} of a sequence $(z_n)_{n\geq0}$ in $\mathcal Z$, with $z_n=(y_n,\hflag_n)$, is $\mathrm{End}((z_n)_{n\geq0}):=z_{n^*}$ if $n^*$ is the smallest $n$ such that $z_n$ is not internal. If there is no such $n$ and $y_{n+1}$ is $y_n$ followed by one exchange for every $n$, it is the infinite transcript that has every $y_n$ as a prefix. Otherwise, it is $z_0$. As for $\Gamma$, the map $\mathrm{End}$ from $\mathcal Z^{\N\cup\{0\}}$ to $\overline{\mathcal Z}$ is Borel.
    \item The \emph{internal-run kernel} $K^{\mathrm{run}}$ from $\mathcal Z$ to $\overline{\mathcal Z}$ is given by letting $K^{\mathrm{run}}(z,\cdot)$ be the distribution of $\mathrm{End}(W)$ for a Markov chain $W$ with kernel $K^{\mathrm{int}}$ started at $z\in\mathcal Z$. It is a kernel by~\ref{it:t-process} and~\ref{it:t-kernel}~(c).
\end{itemize}
\end{definition}

At an internal state, $K^{\mathrm{int}}$ appends exactly one exchange, and it does not change the other states. Hence a path of the chain with kernel $K^{\mathrm{int}}$ either reaches a state that is not internal or appends one exchange in every step, so the last case in the definition of $\mathrm{End}$ does not occur for such paths, almost surely. Therefore, $K^{\mathrm{run}}(z,\cdot)$ is concentrated on the waiting states, the halted states and the infinite transcripts, and it is the distribution of where the internal part of the simulation started at $z$ ends: at the next external message, at a halt, or never. If $z$ is waiting or halted, then $K^{\mathrm{run}}(z,\cdot)=\delta_z$.

\begin{definition}[Simulating adversary $\cB^{\mathrm{sim}}$]\label{def:app-sim-adversary}
Let simulation data be given. The \emph{simulating adversary} $\cB^{\mathrm{sim}}=\cB^{\mathrm{sim}}[y_0,\chi,\mathcal Y_{\mathrm{int}},\alpha_{\mathrm{int}},\mathrm{em}]$ has the state space $\{\mathsf{init}\}\cup\overline{\mathcal Z}$, where $\mathsf{init}$ is a new point, and the initial state $\mathsf{init}$. In a state $\zeta$, on an input $a$, it does the following.
\begin{enumerate}[label=(B\arabic*)]
    \item\label{it:bs-append} \emph{Record the external answer.} If $\zeta=\mathsf{init}$, it lets $z:=(y_0,0)$; else, if $\zeta=(y,0)$ is a waiting state, then $a$ is the answer of the external mechanism to $\mathrm{em}(y)$, and it lets $z:=(y\cdot(\chi(y),a),\mathbf 1\{a=\varhalt\})$; otherwise, it lets $z:=\zeta$.
    \item\label{it:bs-run} \emph{Run the internal part.} If $z\in\mathcal Z$, it draws $\zeta'$ from $K^{\mathrm{run}}(z,\cdot)$. If $z\in\Univ^{\N}$, it lets $\zeta':=z$.
    \item\label{it:bs-send} \emph{Send the next external message.} It moves to the state $\zeta'$, and it sends $\mathrm{em}(y')$ if $\zeta'=(y',0)$ is a waiting state, and $\mhalt$ otherwise.
\end{enumerate}
\end{definition}

In words, the state of $\cB^{\mathrm{sim}}$ after each of its messages is the transcript state of the simulation at the moment it waits for the next external answer, or the final state of the simulation (a halted state or an infinite transcript). The adversary $\cB^{\mathrm{sim}}$ does not use the external mechanism or $b'$, i.e., the data~\ref{it:is-ext}. Its view consists of its states and its transcript (Definition~\ref{def:view}), and the proof of Lemma~\ref{lem:app-internal-simulation} uses the states.

\begin{lemma}[Running a part of an interaction internally]\label{lem:app-internal-simulation}
Let simulation data be given, and let $K^{\mathrm{sim}}$, $Z^{\mathrm{sim}}$ and $K^{\mathrm{run}}$ be as in Definition~\ref{def:app-internal-run} and $\cB^{\mathrm{sim}}$ as in Definition~\ref{def:app-sim-adversary}. Then the following hold.
\begin{enumerate}[label=(\roman*)]
    \item\label{it:is-adv} $\cB^{\mathrm{sim}}$ is an adversary that satisfies Assumption~\ref{as:im}. If the data~\ref{it:is-sim} and~\ref{it:is-split} do not depend on $b'$, then neither does $\cB^{\mathrm{sim}}$.
    \item\label{it:is-law} There is a Borel function $\mathrm{ext}$ from the views of $\cB^{\mathrm{sim}}$ to $\overline{\mathcal Y}$ that only depends on $y_0$ and $\chi$, such that the simulated transcript $\mathrm{ext}(\View(\cB^{\mathrm{sim}},\V[\phi_{\mathrm{ext}}]\circstar\I(b')\circstar\cM_{\mathrm{ext}}))$ has the same distribution as $\Gamma(Z^{\mathrm{sim}})$.
\end{enumerate}
Explicitly, $\mathrm{ext}$ is the following function, almost surely on the views of $\cB^{\mathrm{sim}}$. If the view is finite and its last state is a waiting state $(y,0)$, then the view ends with the answer $a$ to $\mathrm{em}(y)$, and $\mathrm{ext}$ returns $y\cdot(\chi(y),a)$. If the view is finite and its last state is a halted state $(y,1)$ or an infinite transcript $y$, then $\mathrm{ext}$ returns $y$. If the view is infinite, i.e., $\cB^{\mathrm{sim}}$ sends infinitely many messages, then $\mathrm{ext}$ returns the infinite transcript that has the transcripts of all states of $\cB^{\mathrm{sim}}$ as prefixes.
\end{lemma}

\begin{proof}
\emph{Proof of~\ref{it:is-adv}.} The state space $\{\mathsf{init}\}\cup\overline{\mathcal Z}$ is standard Borel by Lemma~\ref{lem:standard-borel-properties}. Each of the steps~\ref{it:bs-append}--\ref{it:bs-send} is either a Borel function, by~\ref{it:t-coord} and~\ref{it:t-partition}~(b) applied to the Borel sets of waiting, halted and internal states, or a sample from the kernel $K^{\mathrm{run}}$ evaluated at a Borel function of the current values. Hence the transition of $\cB^{\mathrm{sim}}$ is a kernel by~\ref{it:t-kernel} and~\ref{it:t-partition}~(c). None of these steps uses $b'$ or the data~\ref{it:is-ext}.

\emph{Idea of the proof of~\ref{it:is-law}.} The chain $Z^{\mathrm{sim}}$ produces the simulated transcript one exchange at a time, while $\cB^{\mathrm{sim}}$ produces it one \emph{round} at a time, where a round consists of all internal exchanges until the next external message, followed by this external exchange. We therefore observe both processes after every round, and we show that both observed processes are Markov chains with the same kernel $K^{\mathrm{round}}$, the \emph{round kernel}. We define $K^{\mathrm{round}}$ on $\overline{\mathcal Z}$ as follows. Let $K^{\mathrm{ext}}$ be the kernel from $\overline{\mathcal Z}$ to $\overline{\mathcal Z}$ with $K^{\mathrm{ext}}(\zeta,\cdot):=K^{\mathrm{sim}}(\zeta,\cdot)$ if $\zeta$ is a waiting state, which performs the external exchange, and $K^{\mathrm{ext}}(\zeta,\cdot):=\delta_\zeta$ otherwise. Let
\[
K^{\mathrm{round}}(z,\cdot):=\int_{\zeta\in\overline{\mathcal Z}}K^{\mathrm{ext}}(\zeta,\cdot)\,K^{\mathrm{run}}(z,\dd\zeta)\,\text{for }z\in\mathcal Z,\quad\text{and}\quad K^{\mathrm{round}}(y_\infty,\cdot):=\delta_{y_\infty}\quad\text{for }y_\infty\in\Univ^{\N}.
\]
That is, $K^{\mathrm{round}}$ runs the internal part and then performs the next external exchange, if any. In particular, $K^{\mathrm{round}}(z,\cdot)=\delta_z$ for a halted state $z$. The kernels $K^{\mathrm{ext}}$ and $K^{\mathrm{round}}$ are kernels by~\ref{it:t-partition}~(c) and~\ref{it:t-kernel}~(d).

\emph{Step 1: One round of the target chain.} For a sequence $w=(w_n)_{n\geq0}$ in $\mathcal Z$, let $\tau_{\mathrm{wait}}(w)$ be the smallest $n$ such that $w_n$ is waiting ($\tau_{\mathrm{wait}}(w):=\infty$ if there is no such $n$), and let the \emph{result of the first round} be
\[
\mathrm{Res}(w):=\begin{cases}
w_{\tau_{\mathrm{wait}}(w)+1}, &\text{if }\tau_{\mathrm{wait}}(w)<\infty,\\
\mathrm{End}(w), &\text{otherwise}.
\end{cases}
\]
This is a Borel function by~\ref{it:t-partition}~(b) and~\ref{it:t-coord}. We show that, for every $z\in\mathcal Z$, if $W$ is a Markov chain with kernel $K^{\mathrm{sim}}$ started at $z$, then $\mathrm{Res}(W)$ has the distribution $K^{\mathrm{round}}(z,\cdot)$.

Let $\tau_{\mathrm{exit}}$ be the smallest $n$ such that $W_n$ is not internal ($\tau_{\mathrm{exit}}:=\infty$ if there is no such $n$), which is a stopping time. First, $\mathrm{End}(W)$ has the distribution $K^{\mathrm{run}}(z,\cdot)$. Indeed, the stopped chain $(W_{\min\{n,\tau_{\mathrm{exit}}\}})_{n\geq0}$ is a Markov chain with kernel $K^{\mathrm{int}}$ started at $z$: by~\ref{it:t-process}, it suffices to show that $K^{\mathrm{int}}(W_{\min\{n,\tau_{\mathrm{exit}}\}},\cdot)$ is a regular conditional distribution of $W_{\min\{n+1,\tau_{\mathrm{exit}}\}}$ given $(W_{\min\{0,\tau_{\mathrm{exit}}\}},\ldots,W_{\min\{n,\tau_{\mathrm{exit}}\}})$, and, by~\ref{it:t-cond}, we may show this separately on the event that $W_{\min\{n,\tau_{\mathrm{exit}}\}}$ is internal, where $\tau_{\mathrm{exit}}>n$ and the stopped and the unstopped chain agree up to time $n+1$, and on its complement, where $\tau_{\mathrm{exit}}\leq n$ and both sides do not change the state. Moreover, $\mathrm{End}(W)=\mathrm{End}((W_{\min\{n,\tau_{\mathrm{exit}}\}})_{n\geq0})$, since both sequences agree up to the first state that is not internal, and they are equal if there is no such state. Next, we consider the three possible kinds of outcomes.
\begin{itemize}
    \item If $\tau_{\mathrm{exit}}<\infty$ and $W_{\tau_{\mathrm{exit}}}$ is waiting, then $\tau_{\mathrm{wait}}(W)=\tau_{\mathrm{exit}}$ and $\mathrm{Res}(W)=W_{\tau_{\mathrm{exit}}+1}$. By the strong Markov property at $\tau_{\mathrm{exit}}$, the conditional distribution of $W_{\tau_{\mathrm{exit}}+1}$ given $(\tau_{\mathrm{exit}},W_0,\ldots,W_{\tau_{\mathrm{exit}}})$ is $K^{\mathrm{sim}}(W_{\tau_{\mathrm{exit}}},\cdot)=K^{\mathrm{ext}}(\mathrm{End}(W),\cdot)$.
    \item If $\tau_{\mathrm{exit}}<\infty$ and $W_{\tau_{\mathrm{exit}}}$ is halted, then $W$ stays at $W_{\tau_{\mathrm{exit}}}$, since $K^{\mathrm{sim}}$ does not change halted states. Hence $W$ never visits a waiting state, so $\tau_{\mathrm{wait}}(W)=\infty$ and $\mathrm{Res}(W)=\mathrm{End}(W)=W_{\tau_{\mathrm{exit}}}$, whose point mass is $K^{\mathrm{ext}}(W_{\tau_{\mathrm{exit}}},\cdot)$.
    \item If $\tau_{\mathrm{exit}}=\infty$, then $W$ never visits a waiting state, and $\mathrm{Res}(W)=\mathrm{End}(W)$, which is almost surely an infinite transcript $y_\infty$, with $K^{\mathrm{ext}}(y_\infty,\cdot)=\delta_{y_\infty}$.
\end{itemize}
In all three cases, $K^{\mathrm{ext}}(\mathrm{End}(W),\cdot)$ is the conditional distribution of $\mathrm{Res}(W)$ given $(\tau_{\mathrm{exit}},W_0,\ldots,W_{\tau_{\mathrm{exit}}})$ on $\{\tau_{\mathrm{exit}}<\infty\}$ and given $\mathrm{End}(W)$ on $\{\tau_{\mathrm{exit}}=\infty\}$, where $\mathrm{End}(W)$ is a Borel function of $(\tau_{\mathrm{exit}},W_0,\ldots,W_{\tau_{\mathrm{exit}}})$ on $\{\tau_{\mathrm{exit}}<\infty\}$. By~\ref{it:t-cond}, $K^{\mathrm{ext}}(\mathrm{End}(W),\cdot)$ is a regular conditional distribution of $\mathrm{Res}(W)$ given $\mathrm{End}(W)$. Hence the distribution of $\mathrm{Res}(W)$ is $\int K^{\mathrm{ext}}(\zeta,\cdot)\,K^{\mathrm{run}}(z,\dd\zeta)=K^{\mathrm{round}}(z,\cdot)$.

\emph{Step 2: The target chain after every round.} Write $Z:=Z^{\mathrm{sim}}$, and, for a time $n$, let $\mathrm{sh}_nZ:=(Z_{n+n'})_{n'\geq0}$ be the shifted sequence. Let $\tau^{\mathrm{rd}}_0:=0$, and, for $k\in\N\cup\{0\}$, let $\tau^{\mathrm{rd}}_{k+1}:=\tau^{\mathrm{rd}}_k+\tau_{\mathrm{wait}}(\mathrm{sh}_{\tau^{\mathrm{rd}}_k}Z)+1$ if $\tau^{\mathrm{rd}}_k<\infty$, where $\tau^{\mathrm{rd}}_{k+1}:=\infty$ if $\tau^{\mathrm{rd}}_k=\infty$ or $\tau_{\mathrm{wait}}(\mathrm{sh}_{\tau^{\mathrm{rd}}_k}Z)=\infty$. Thus $\tau^{\mathrm{rd}}_{k+1}$ is the time right after the first external exchange at or after time $\tau^{\mathrm{rd}}_k$. These are stopping times. We define the \emph{target chain after every round} $\widehat Z_0:=Z_0=(y_0,0)$ and, for $k\in\N\cup\{0\}$,
\[
\widehat Z_{k+1}:=\begin{cases}
\mathrm{Res}(\mathrm{sh}_{\tau^{\mathrm{rd}}_k}Z), &\text{if }\tau^{\mathrm{rd}}_k<\infty,\\
\widehat Z_k, &\text{otherwise}.
\end{cases}
\]
If $\tau^{\mathrm{rd}}_{k+1}<\infty$, then $\widehat Z_{k+1}=Z_{\tau^{\mathrm{rd}}_{k+1}}$. We show that $\widehat Z$ is a Markov chain with kernel $K^{\mathrm{round}}$ started at $(y_0,0)$. By~\ref{it:t-process}, it suffices to show that $K^{\mathrm{round}}(\widehat Z_k,\cdot)$ is a regular conditional distribution of $\widehat Z_{k+1}$ given $(\widehat Z_0,\ldots,\widehat Z_k)$ for every $k$. By~\ref{it:t-cond}, we may show this separately on the following two events.
\begin{itemize}
    \item \emph{The event that $\widehat Z_k$ is halted or infinite.} Then $\widehat Z_{k+1}=\widehat Z_k$ almost surely: if $\tau^{\mathrm{rd}}_k=\infty$, by definition; if $\tau^{\mathrm{rd}}_k<\infty$, then $\widehat Z_k=Z_{\tau^{\mathrm{rd}}_k}$ is halted, $Z$ stays there, and $\mathrm{Res}(\mathrm{sh}_{\tau^{\mathrm{rd}}_k}Z)=Z_{\tau^{\mathrm{rd}}_k}$. This agrees with $K^{\mathrm{round}}(\widehat Z_k,\cdot)=\delta_{\widehat Z_k}$.
    \item \emph{The event that $\widehat Z_k=(y,0)$ for some $y$.} On this event, $\tau^{\mathrm{rd}}_k<\infty$ almost surely. Indeed, if $\tau^{\mathrm{rd}}_k=\infty$, let $k'<k$ be the largest index with $\tau^{\mathrm{rd}}_{k'}<\infty$, which exists since $\tau^{\mathrm{rd}}_0=0$. Then $\tau_{\mathrm{wait}}(\mathrm{sh}_{\tau^{\mathrm{rd}}_{k'}}Z)=\infty$, so $\widehat Z_k=\widehat Z_{k'+1}=\mathrm{End}(\mathrm{sh}_{\tau^{\mathrm{rd}}_{k'}}Z)$ is not waiting, and, by Step~1 (applied to the chain $\mathrm{sh}_{\tau^{\mathrm{rd}}_{k'}}Z$, by the strong Markov property), it is almost surely halted or infinite. By the strong Markov property at $\tau^{\mathrm{rd}}_k$, conditioned on $(\tau^{\mathrm{rd}}_k,Z_0,\ldots,Z_{\tau^{\mathrm{rd}}_k})$, the shifted sequence $\mathrm{sh}_{\tau^{\mathrm{rd}}_k}Z$ is a Markov chain with kernel $K^{\mathrm{sim}}$ started at $Z_{\tau^{\mathrm{rd}}_k}=\widehat Z_k$. By Step~1 and~\ref{it:t-kernel}~(c), the conditional distribution of $\widehat Z_{k+1}=\mathrm{Res}(\mathrm{sh}_{\tau^{\mathrm{rd}}_k}Z)$ given $(\tau^{\mathrm{rd}}_k,Z_0,\ldots,Z_{\tau^{\mathrm{rd}}_k})$ is $K^{\mathrm{round}}(\widehat Z_k,\cdot)$. Since $\widehat Z_0,\ldots,\widehat Z_k$ are Borel functions of $(\tau^{\mathrm{rd}}_k,Z_0,\ldots,Z_{\tau^{\mathrm{rd}}_k})$ on $\{\tau^{\mathrm{rd}}_k<\infty\}$, the claim follows by~\ref{it:t-cond}~(a).
\end{itemize}

\emph{Step 3: The simulating adversary after every round.} Let $O$ be the observable process (Lemma~\ref{lem:app-observable}) of the interaction of $\cB^{\mathrm{sim}}$ with $\V[\phi_{\mathrm{ext}}]\circstar\I(b')\circstar\cM_{\mathrm{ext}}$. By Lemma~\ref{lem:app-observable}, $O$ is a Markov chain with kernel $K^{\mathrm{obs}}:=K^{\mathrm{obs}}[\cB^{\mathrm{sim}};\alpha_{\mathrm{ext}},\phi_{\mathrm{ext}},b']$ (Definition~\ref{def:app-observable-kernel}) started at $(\mathsf{init},(\,),0)$. Its $k$-th state $O_k=(\zeta,x,\hflag)$ consists of the state $\zeta$ of $\cB^{\mathrm{sim}}$ after its $k$-th message, the external transcript $x$ of the first $k$ exchanges, and the halting flag. We define the map $\varUpsilon$ from the state space $\mathcal O_{\cB^{\mathrm{sim}}}$ of $O$ to $\overline{\mathcal Z}$ by
\[
\varUpsilon(\zeta,x,\hflag):=\begin{cases}
(y_0,0), &\text{if }\zeta=\mathsf{init},\\
\bigl(y\cdot(\chi(y),\lastans(x)),\mathbf 1\{\lastans(x)=\varhalt\}\bigr), &\text{if }\zeta=(y,0),\\
\zeta, &\text{otherwise, i.e., if }\zeta\text{ is halted or infinite}.
\end{cases}
\]
That is, $\varUpsilon$ maps the state of $\cB^{\mathrm{sim}}$ together with the last external answer to the transcript state of the simulation right after this external exchange, which is the state at which the next round starts. It is Borel by~\ref{it:t-partition}~(b). We show that $\varUpsilon(O)$ is a Markov chain with kernel $K^{\mathrm{round}}$ started at $\varUpsilon(O_0)=(y_0,0)$, by~\ref{it:t-image}~(b). To apply it, let $\mathcal O_{\mathrm{reach}}$ be the set of states $o=(\zeta,x,\hflag)$ of one of the following three forms:
\begin{enumerate}[label=(R\arabic*)]
    \item\label{it:or-init} $o=(\mathsf{init},(\,),0)$;
    \item\label{it:or-wait} $\zeta=(y,0)$ is a waiting state with $y\in\mathcal Y_{\mathrm{live}}$, $x=\mathrm{ex}(y)\cdot(\mathrm{em}(y),a)$ for some $a\in\Univ$, and $\hflag=\mathbf 1\{a=\varhalt\}$;
    \item\label{it:or-halt} $\zeta$ is halted or infinite, $x$ ends with the exchange $(\mhalt,\varhalt)$, and $\hflag=1$.
\end{enumerate}
This set is Borel by~\ref{it:t-preimage},~\ref{it:t-coord} and~\ref{it:t-partition}, and it contains $O_0$. Let $o\in\mathcal O_{\mathrm{reach}}$. We show that $K^{\mathrm{obs}}(o,\mathcal O_{\mathrm{reach}})=1$ and that the image of $K^{\mathrm{obs}}(o,\cdot)$ under $\varUpsilon$ is $K^{\mathrm{round}}(\varUpsilon(o),\cdot)$.

If $\hflag=1$, then $K^{\mathrm{obs}}$ does not change $o$, and $\varUpsilon(o)$ is halted or infinite, so $K^{\mathrm{round}}$ does not change $\varUpsilon(o)$ either. Now let $\hflag=0$. Then $o$ is of the form~\ref{it:or-init} or~\ref{it:or-wait} with $a\neq\varhalt$, and $z:=\varUpsilon(o)$ is of the form $(\hat y,0)$ with $\hat y\in\mathcal Y_{\mathrm{live}}$ and $\mathrm{ex}(\hat y)=x$. Indeed, for~\ref{it:or-init}, $\hat y=y_0\in\mathcal Y_{\mathrm{live}}$ and $\mathrm{ex}(y_0)=(\,)=x$. For~\ref{it:or-wait}, $\hat y=y\cdot(\chi(y),a)\in\mathcal Y_{\mathrm{live}}$ by~\ref{it:is-live}, and $\mathrm{ex}(\hat y)=\mathrm{ex}(y)\cdot(\mathrm{em}(y),a)=x$ by~\eqref{eq:is-ex}, since $y\in\mathcal Y_{\mathrm{live}}\setminus\mathcal Y_{\mathrm{int}}$ and $a\neq\varhalt$. In $K^{\mathrm{obs}}(o,\cdot)$, the adversary receives the input $\lastans(x)$, which is $\varnothing$ for~\ref{it:or-init} and $a$ for~\ref{it:or-wait}, so its step~\ref{it:bs-append} computes exactly this $z$, and step~\ref{it:bs-run} draws $\zeta'$ from $K^{\mathrm{run}}(z,\cdot)$. Let $W$ be a Markov chain with kernel $K^{\mathrm{int}}$ started at $z$. By~\ref{it:t-image}~(a), applied to the Borel set of states $(y'',\hflag'')$ with $y''\in\mathcal Y_{\mathrm{live}}$ and, if $\hflag''=0$, $\mathrm{ex}(y'')=x$, which $K^{\mathrm{int}}$ cannot leave by~\ref{it:is-live} and~\eqref{eq:is-ex}, every state $W_n$ almost surely has these properties, and hence so does $\mathrm{End}(W)$ if it is waiting. Hence, almost surely, $\zeta'$ is of one of the following kinds.
\begin{itemize}
    \item \emph{$\zeta'=(y',0)$ is a waiting state with $y'\in\mathcal Y_{\mathrm{live}}$ and $\mathrm{ex}(y')=x$.} Then $\cB^{\mathrm{sim}}$ sends $\mathrm{em}(y')$. In $K^{\mathrm{obs}}$, the answer $a'$ is $\varhalt$ if $\msgs(x)\cdot\mathrm{em}(y')\notin\mathsf{Val}_{\phi_{\mathrm{ext}}}$, and it is drawn from $\alpha_{\mathrm{ext}}(\mathrm{hist}_{b'}(x),\mathrm{fwd}_{b'}(\mathrm{em}(y')))$ otherwise. Since $x=\mathrm{ex}(y')$, this is the answer distribution of $K^{\mathrm{sim}}((y',0),\cdot)$. The new state of $O$ is $(\zeta',x\cdot(\mathrm{em}(y'),a'),\mathbf 1\{a'=\varhalt\})$, which is of the form~\ref{it:or-wait}, and its image under $\varUpsilon$ is $(y'\cdot(\chi(y'),a'),\mathbf 1\{a'=\varhalt\})$, which has the distribution $K^{\mathrm{sim}}((y',0),\cdot)=K^{\mathrm{ext}}(\zeta',\cdot)$.
    \item \emph{$\zeta'$ is halted or infinite.} Then $\cB^{\mathrm{sim}}$ sends $\mhalt$, which $\phi_{\mathrm{ext}}$ rejects, since $\mhalt$ is not a pair (Remark~\ref{rem:halting}). Hence the new state of $O$ is $(\zeta',x\cdot(\mhalt,\varhalt),1)$, which is of the form~\ref{it:or-halt}, and its image under $\varUpsilon$ is $\zeta'$, whose point mass is $K^{\mathrm{ext}}(\zeta',\cdot)$.
\end{itemize}
Hence $K^{\mathrm{obs}}(o,\mathcal O_{\mathrm{reach}})=1$, and the image of $K^{\mathrm{obs}}(o,\cdot)$ under $\varUpsilon$ is $\int K^{\mathrm{ext}}(\zeta',\cdot)\,K^{\mathrm{run}}(z,\dd\zeta')=K^{\mathrm{round}}(z,\cdot)=K^{\mathrm{round}}(\varUpsilon(o),\cdot)$. By~\ref{it:t-image}~(b), $\varUpsilon(O)$ is a Markov chain with kernel $K^{\mathrm{round}}$ started at $(y_0,0)$.

\emph{Step 4: Conclusion.} By Steps~2 and~3 and~\ref{it:t-process}, $\widehat Z$ and $\varUpsilon(O)$ have the same distribution. We define $\Gamma_{\mathrm{round}}$ on sequences $(v_k)_{k\geq0}$ in $\overline{\mathcal Z}$, which reads off the final transcript, as follows. If some $v_k$ is halted or infinite, let $\Gamma_{\mathrm{round}}((v_k)_{k\geq0})$ be the transcript of the first such $v_k$, i.e., $y$ if $v_k=(y,1)$, and $v_k$ itself if $v_k$ is infinite. Otherwise, if $v_k\in\mathcal Z$ for every $k$ and the transcript of every $v_{k+1}$ extends the transcript of $v_k$ by at least one exchange, let $\Gamma_{\mathrm{round}}((v_k)_{k\geq0})$ be the infinite transcript that has the transcripts of all $v_k$ as prefixes. Otherwise, let it be the transcript of $v_0$. As for $\Gamma$, the map $\Gamma_{\mathrm{round}}$ is Borel by~\ref{it:t-partition} and~\ref{it:t-limit}.

We have $\Gamma_{\mathrm{round}}(\widehat Z)=\Gamma(Z)$ almost surely. Indeed, if $Z$ reaches a halted state, then $\widehat Z$ reaches the same halted state, either at the end of a round, if the halt answers an external message, or as the result $\mathrm{Res}(\mathrm{sh}_{\tau^{\mathrm{rd}}_k}Z)$ of a round, and all earlier entries of $\widehat Z$ are not halted and not infinite. If $Z$ does not halt and has only finitely many external exchanges, then $\widehat Z$ reaches the infinite transcript $\Gamma(Z)$ as the result of its last round. If $Z$ has infinitely many external exchanges, then $\widehat Z_k=Z_{\tau^{\mathrm{rd}}_k}$ for every $k$, and the transcripts of these states are prefixes of $\Gamma(Z)$ that grow by at least one exchange in every step.

By Lemma~\ref{lem:app-observable}, the view of $\cB^{\mathrm{sim}}$ is $\Gamma_{\mathrm{obs}}(O)$, and, conversely, $O$ is a Borel function of the view: if the view consists of the states $\zeta_0,\ldots,\zeta_{n^*}$ and a transcript with $n^*$ exchanges, then $O_k$ consists of $\zeta_{\min\{k,n^*\}}$, the first $\min\{k,n^*\}$ exchanges of the transcript and the flag $\mathbf 1\{k\geq n^*\}$, and, if the view is infinite, then $O_k$ consists of $\zeta_k$, the first $k$ exchanges and the flag $0$. Let $\mathrm{ext}$ map a view to $\Gamma_{\mathrm{round}}(\varUpsilon(O_0),\varUpsilon(O_1),\ldots)$, where $O$ is read off from the view. This is a Borel function that only depends on $y_0$ and $\chi$, and, on the views of $\cB^{\mathrm{sim}}$, it is almost surely the function described after the lemma. Hence $\mathrm{ext}(\View(\cB^{\mathrm{sim}},\V[\phi_{\mathrm{ext}}]\circstar\I(b')\circstar\cM_{\mathrm{ext}}))=\Gamma_{\mathrm{round}}(\varUpsilon(O))$ has the same distribution as $\Gamma_{\mathrm{round}}(\widehat Z)=\Gamma(Z^{\mathrm{sim}})$.
\end{proof}

\subsection{Diagonal part of the view}\label{subsec:app-truncation}
In this subsection, we prove Lemma~\ref{lem:diagonal-truncation} and Observation~\ref{obs:transitions}, and we show that the truncated histories and the diagonal part are random variables. We prove Lemma~\ref{lem:diagonal-truncation} more generally, for every CM, verification function and adversary, since we also apply it to conditional views (Lemma~\ref{lem:cond-view-truncation}).

\begin{lemma}[Truncated views]\label{lem:app-truncation}
Let $\cM$ be a CM that satisfies Assumption~\ref{as:im}, let $\alpha$ be the answer kernel of a posterior pair of $\cM$, let $\phi_\cM$ be a verification function for $\cM$ that satisfies Assumption~\ref{as:ver}, and let $\cB$ be an adversary. For $b'\in\zo$, we define the \emph{truncated view} $T^{b'}_{\cB,\cM}$ as the view $\View(\cB,\V[\phi_\cM]\circstar\I(b')\circstar\cM)$ truncated immediately after the first message of $\cB$ that is not a diagonal pair, i.e., consisting of the states of $\cB$ up to and including its state after this message and of the transcript up to and including this message, or as the whole view if there is no such message. Then $T^0_{\cB,\cM}$ and $T^1_{\cB,\cM}$ are identically distributed.
\end{lemma}

\begin{proof}
\emph{Idea.} We stop the observable process of Lemma~\ref{lem:app-observable} at the first message that is not a diagonal pair, and we show that the stopped process is a Markov chain whose kernel and initial state do not depend on $b'$. Hence the law of the stopped process does not depend on $b'$. The truncated view $T^{b'}_{\cB,\cM}$ is a Borel function of the stopped process that does not depend on $b'$, so its law does not depend on $b'$ either.

\emph{The stopped kernel.} Recall that the observable process takes values in $\mathcal O_\cB=S_\cB\times\mathcal Y\times\zo$ (Definition~\ref{def:app-observable-kernel}). Let $\mathcal O':=S_\cB\times\Univ^*\times\zo$, which contains $\mathcal O_\cB$ and also allows transcripts that end with an unanswered message. For $b'\in\zo$, we define the \emph{stopped kernel} $K^{\mathrm{stop}}_{b'}$ as the kernel on $\mathcal O'$ that acts as follows at a state $(s,y,\hflag)$. If $\hflag=1$ or $y\notin\mathcal Y$, the state does not change. Otherwise, it draws $(s',m)$ from $\cB(s,\lastans(y);\cdot)$. If $m$ is not a diagonal pair, it moves to $(s',y\cdot m,1)$, i.e., it records $m$ without its answer and stops. If $m$ is a diagonal pair, it answers $m$ as $K^{\mathrm{obs}}[\cB;\alpha,\phi_\cM,b']$ does: it moves to $(s',y\cdot(m,\varhalt),1)$ if $\msgs(y)\cdot m\notin\mathsf{Val}_{\phi_\cM}$, and otherwise it draws $a$ from $\alpha(\mathrm{hist}_{b'}(y),\mathrm{fwd}_{b'}(m))$ and moves to $(s',y\cdot(m,a),\mathbf 1\{a=\varhalt\})$, where $\mathrm{hist}_{b'}$ and $\mathrm{fwd}_{b'}$ are as defined before Lemma~\ref{lem:answer-kernel}. It is a kernel by~\ref{it:t-partition}~(c) and~\ref{it:t-kernel}, since the set of diagonal pairs is Borel.

\emph{$K^{\mathrm{stop}}_0$ and $K^{\mathrm{stop}}_1$ agree on the reachable states.} Let $\mathcal O_{\mathrm{diag}}\subseteq\mathcal O'$ be the Borel set of states $(s,y,\hflag)$ such that all messages in $y$ are diagonal pairs, except possibly a last entry of $y$ that is not followed by an answer. Let $(s,y,0)\in\mathcal O_{\mathrm{diag}}$ with $y\in\mathcal Y$, and let $m=(q,q)$ be a diagonal pair. Then $\mathrm{hist}_0(y)=\mathrm{hist}_1(y)$ and $\mathrm{fwd}_0(m)=\mathrm{fwd}_1(m)=q$, and whether $\msgs(y)\cdot m$ is $\phi_\cM$-valid does not depend on $b'$. Hence $K^{\mathrm{stop}}_0((s,y,0),\cdot)=K^{\mathrm{stop}}_1((s,y,0),\cdot)$, and both kernels map $\mathcal O_{\mathrm{diag}}$ into itself. By~\ref{it:t-image}~(b), applied with the identity map and $\mathcal V_{\mathrm{reach}}:=\mathcal O_{\mathrm{diag}}$, the Markov chains with the kernels $K^{\mathrm{stop}}_0$ and $K^{\mathrm{stop}}_1$ started at $(s_\cB,(\,),0)\in\mathcal O_{\mathrm{diag}}$ have the same law.

\emph{The stopped process is a Markov chain with kernel $K^{\mathrm{stop}}_{b'}$.} Fix $b'$, and let $O_k=(S_k,Y_k,\hflag_k)$, $k\in\N\cup\{0\}$, be the observable process of Lemma~\ref{lem:app-observable} for the interaction of $\cB$ with $\V[\phi_\cM]\circstar\I(b')\circstar\cM$, which is a Markov chain with kernel $K^{\mathrm{obs}}:=K^{\mathrm{obs}}[\cB;\alpha,\phi_\cM,b']$. Let $\theta$ be the smallest $k\geq1$ such that the $k$-th message $m_k$ of $\cB$ exists and is not a diagonal pair, where $\theta=\infty$ if there is no such $k$. We define the \emph{stopped process} by $\widetilde O_k:=O_k$ for $k<\theta$, and $\widetilde O_k:=(S_\theta,Y_{\theta-1}\cdot m_\theta,1)$ for $k\geq\theta$. To show that $\widetilde O$ is a Markov chain with kernel $K^{\mathrm{stop}}_{b'}$, by~\ref{it:t-process}, we need that $\widetilde O_0=(s_\cB,(\,),0)$, which holds, and that $K^{\mathrm{stop}}_{b'}(\widetilde O_k,\cdot)$ is a regular conditional distribution of $\widetilde O_{k+1}$ given $(\widetilde O_0,\ldots,\widetilde O_k)$ for every $k$. For states $o=(s,y,\hflag)$ and $o'=(s',y',\hflag')$ in $\mathcal O_\cB$ such that $y'$ is $y$ followed by an exchange $(m,a)$, let $\mathrm{cut}(o,o'):=(s',y\cdot m,1)$ if $m$ is not a diagonal pair, and $\mathrm{cut}(o,o'):=o'$ otherwise. Fix $k$. On the event $\{\theta\leq k\}$, we have $\widetilde O_{k+1}=\widetilde O_k$ with the flag $1$. On the event $\{\theta>k\}$, we have $\widetilde O_k=O_k$, and either $\hflag_k=1$ and $\widetilde O_{k+1}=O_k$, or $\hflag_k=0$ and $\widetilde O_{k+1}=\mathrm{cut}(O_k,O_{k+1})$, where $O_{k+1}$ has the conditional distribution $K^{\mathrm{obs}}(O_k,\cdot)$ given $(O_0,\ldots,O_k)$. The image of $K^{\mathrm{obs}}(O_k,\cdot)$ under $\mathrm{cut}(O_k,\cdot)$ is $K^{\mathrm{stop}}_{b'}(O_k,\cdot)$ by the definitions, and the event $\{\theta>k\}$ is determined by $(O_0,\ldots,O_k)$. Hence $K^{\mathrm{stop}}_{b'}(\widetilde O_k,\cdot)$ is a regular conditional distribution of $\widetilde O_{k+1}$ given $(O_0,\ldots,O_k)$ by~\ref{it:t-cond}, and hence given $(\widetilde O_0,\ldots,\widetilde O_k)$ by~\ref{it:t-cond}~(a). By~\ref{it:t-process}, $\widetilde O$ is a Markov chain with kernel $K^{\mathrm{stop}}_{b'}$ started at $(s_\cB,(\,),0)$.

\emph{Conclusion.} Let $\Gamma_{\mathrm{stop}}$ map a sequence $((s_n,y_n,\hflag_n))_{n\geq0}$ in $\mathcal O'$ to $((s_0,\ldots,s_{n^*}),y_{n^*})$ if $n^*$ is the smallest $n$ with $\hflag_n=1$; otherwise, to $\Gamma_{\mathrm{obs}}$ of the sequence if all its entries are in $\mathcal O_\cB$, i.e., if all $y_n$ are in $\mathcal Y$; and to a fixed view otherwise. It is Borel as $\Gamma_{\mathrm{obs}}$, since the set of sequences in $\mathcal O_\cB$ is Borel. If $\theta<\infty$, then $\widetilde O$ stops at $\theta$ with the state $(S_\theta,Y_{\theta-1}\cdot m_\theta,1)$, and $\Gamma_{\mathrm{stop}}(\widetilde O)$ is the view up to and including $m_\theta$. If $\theta=\infty$, then $\widetilde O=O$, and $\Gamma_{\mathrm{stop}}(\widetilde O)=\Gamma_{\mathrm{obs}}(O)$ is the whole view. Hence $T^{b'}_{\cB,\cM}=\Gamma_{\mathrm{stop}}(\widetilde O)$, and, since the law of $\widetilde O$ does not depend on $b'$, neither does the law of $T^{b'}_{\cB,\cM}$.
\end{proof}

\begin{lemma*}[Restatement of Lemma~\ref{lem:diagonal-truncation}]
For $b\in\zo$, let $T^b$ be the view $V^b$ truncated immediately after the first message of $\cA$ that is not a diagonal pair, or $V^b$ itself if there is no such message. Then $T^0$ and $T^1$ are identically distributed.
\end{lemma*}

\begin{proof}
This is the special case of Lemma~\ref{lem:app-truncation} with $\cM=\extconcomp$, the answer kernel of the posterior pair of Lemma~\ref{lem:extconcomp-answers}~\ref{it:eca-answer-kernel}, $\phi_\cM=\phi$ and $\cB=\cA$, i.e., $T^b=T^b_{\cA,\extconcomp}$. Here, $\extconcomp$ satisfies Assumption~\ref{as:im} by Lemma~\ref{lem:extconcomp-kernel}.
\end{proof}

\begin{lemma}[Truncated histories and the diagonal part are random variables]\label{lem:app-tau-measurable}
Let $\mathcal H^{\mathrm{stop}}_\phi\subseteq\mathcal H_\phi$ be the set of histories $h$ that end with the answer $\varhalt$ or for which $\nextQ(h)$ is not a diagonal pair that is $\phi$-admissible after $h$. Then the following hold.
\begin{enumerate}[label=(\roman*)]
    \item \label{it:at-tau} The set $\mathcal H^{\mathrm{stop}}_\phi$ is Borel. For every $t\in\N\cup\{0\}$, we have $H^b_t=\Psi_t(V^b)$ for a Borel function $\Psi_t$ that does not depend on $b$; in particular, $H^b_0,H^b_1,\ldots$ are random variables with values in $\mathcal H_\phi$ on the probability space of $V^b$. Moreover, $\tau^b$ is a random variable, and $\{\tau^b\leq t\}=\{H^b_t\in\mathcal H^{\mathrm{stop}}_\phi\}$ for every $t$.
    \item \label{it:at-D} Let $T^b$ be as in Lemma~\ref{lem:diagonal-truncation}. Then $D^b=\Psi(T^b)$ for a Borel function $\Psi$ that does not depend on $b$. In particular, $D^b$ is a random variable with values in $\overline{\mathcal Y}$, and it is the image of $V^b$ under a Borel function that does not depend on $b$.
\end{enumerate}
\end{lemma}

\begin{proof}
Since $\cA$ is deterministic, $V^b$ is its transcript (Remark~\ref{rem:deterministic-view}), which is a random variable with values in $\overline{\mathcal Y}$ (Lemma~\ref{lem:view-well-defined} and Lemma~\ref{lem:app-deterministic}).

\emph{The set $\mathcal H^{\mathrm{stop}}_\phi$.} It is the union of the Borel set of histories that end with $\varhalt$ (Lemma~\ref{lem:app-histories}~\ref{it:ah-halt}) and of the set of histories $h$ such that $\nextQ(h)$ is not a diagonal pair or $(h,\nextQ(h))$ is not in the Borel set of Lemma~\ref{lem:app-histories}~\ref{it:ah-admissible}. The latter set is Borel by~\ref{it:t-preimage}, since $h\mapsto(h,\nextQ(h))$ is Borel (Lemma~\ref{lem:app-deterministic}) and the set of diagonal pairs is Borel.

\emph{The random variable $\tau^b$.} For $r\in\N\cup\{0\}$, let $G_r\subseteq\overline{\mathcal Y}$ be the set of transcripts whose first $r$ messages exist, are diagonal pairs and form a sequence all of whose prefixes are $\phi$-valid, and whose first $r-1$ answers are not $\varhalt$. The set $G_r$ is Borel by~\ref{it:t-preimage},~\ref{it:t-coord} and~\ref{it:t-partition}, as in the proof of Lemma~\ref{lem:app-histories}. A message of $\cA$ is accepted by the verifier if and only if the communication has not halted before it, i.e., no earlier answer is $\varhalt$, and the sequence of messages up to it is $\phi$-valid. Hence $\{\tau^b\geq r\}=\{V^b\in G_r\}$, and $\tau^b$ is a random variable.

\emph{The truncated histories.} The events $\{\tau^b=r\}=\{V^b\in G_r\setminus G_{r+1}\}$, $r\in\N\cup\{0\}$, and $\{\tau^b=\infty\}=\{V^b\in\bigcap_{r'}G_{r'}\}$ are described by countably many Borel sets of transcripts that do not depend on $b$. On each of these sets, $H^b_t$ consists of the first $\min\{t,r\}$ exchanges of $V^b$, which is a Borel function of $V^b$ by~\ref{it:t-coord}. Hence $H^b_t=\Psi_t(V^b)$ for a Borel function $\Psi_t$ by~\ref{it:t-partition}~(b).

\emph{The event $\{\tau^b\leq t\}$.} Suppose that $\tau^b\leq t$. Then $H^b_t=H^b_{\tau^b}$. Since the communication only halts after the answer $\varhalt$ (Remark~\ref{rem:halting}), either the answer to the $\tau^b$-th message is $\varhalt$, or the $(\tau^b+1)$-st message $\nextQ(H^b_t)$ exists and is not a diagonal pair accepted by the verifier, i.e., it is not a diagonal pair that is $\phi$-admissible after $H^b_t$. In both cases, $H^b_t\in\mathcal H^{\mathrm{stop}}_\phi$. Now suppose that $\tau^b>t$. Then $H^b_t$ consists of $t$ exchanges, none of its answers is $\varhalt$, and the $(t+1)$-st message $\nextQ(H^b_t)$ is a diagonal pair that is $\phi$-admissible after $H^b_t$. Hence $H^b_t\notin\mathcal H^{\mathrm{stop}}_\phi$. This proves~\ref{it:at-tau}.

For~\ref{it:at-D}, the first $r$ messages of $V^b$ are diagonal pairs if and only if they are contained in $T^b$ and are diagonal pairs. Hence $\{\tau^b\geq r\}=\{T^b\in G'_r\}$ for every $r$, where $G'_r$ is defined as $G_r$ on the space of possibly truncated transcripts, and $\tau^b$ is a Borel function of $T^b$ that does not depend on $b$. On $\{\tau^b<\infty\}$, $D^b$ consists of the first $\tau^b$ exchanges of $T^b$, and on $\{\tau^b=\infty\}$, we have $D^b=V^b=T^b$. Since $\tau^b$ takes countably many values, this defines a Borel function $\Psi$ with $D^b=\Psi(T^b)$ by~\ref{it:t-partition}~(b). Since $T^b$ is the image of $V^b$ under a Borel function that does not depend on $b$, so is $D^b$.
\end{proof}

\begin{lemma}[Transitions of truncated histories]\label{lem:app-transition-kernel}
For $h\in\mathcal H_\phi$, let $\Trans(h,\cdot):=\delta_h$ if $h\in\mathcal H^{\mathrm{stop}}_\phi$, and otherwise let $\Trans(h,\cdot)$ be the distribution of $h\cdot(\nextQ(h),a)$ for $a\sim\Ans(h,\nextQ(h);\extconcomp,\phi)$. Then $\Trans$ is the map described after Observation~\ref{obs:transitions}, it is a kernel from $\mathcal H_\phi$ to $\mathcal H_\phi$, and, for every $t\in\N\cup\{0\}$, $\Trans(H^b_t,\cdot)$ is a regular conditional distribution of $H^b_{t+1}$ given $(H^b_0,\ldots,H^b_t)$.
\end{lemma}

\begin{proof}
\emph{$\Trans$ is the map of Section~\ref{sec:parallel-fixed} and a kernel.} Let $h\notin\mathcal H^{\mathrm{stop}}_\phi$. Then $\nextQ(h)$ is a diagonal pair that is $\phi$-admissible after $h$, so, by suitability, it is a creation pair $(c,c)$ or a pair $((q,j),(q,j))$ with $j\leq n(h)$. By Lemma~\ref{lem:app-factor}, $\Ans(h,\nextQ(h);\extconcomp,\phi)$ is $\delta_\top$ in the former case and $\Ans(\pi_j(h),(q,q);\cM_{c_j(h)},\phi_{c_j(h)})=\Ans(\pi_\cM(h),(q,q);\cM,\phi_\cM)$ for the $j$-th created mechanism $\cM$ in the latter case. Hence $\Trans$ is the map described after Observation~\ref{obs:transitions}. It is a kernel by~\ref{it:t-partition}~(c): on the Borel set $\mathcal H^{\mathrm{stop}}_\phi$ (Lemma~\ref{lem:app-tau-measurable}), it is $\delta_h$, and on its complement, it is the image of the kernel $(h,q)\mapsto\Ans(h,(q,q);\extconcomp,\phi)$ (Lemma~\ref{lem:extconcomp-answers}~\ref{it:eca-kernel}), evaluated at the Borel function $h\mapsto(h,\mathrm{fwd}_0(\nextQ(h)))$, under the Borel map $(h,a)\mapsto h\cdot(\nextQ(h),a)$, which is a kernel by~\ref{it:t-kernel}~(b) and~(c).

\emph{The conditional distribution.} By Corollary~\ref{cor:app-transcript}, applied to $\cA$, $\extconcomp$ with the answer kernel $\alpha_{\mathrm{ECC}}(h',q):=\Ans(h',(q,q);\extconcomp,\phi)$ of Lemma~\ref{lem:extconcomp-answers}~\ref{it:eca-answer-kernel}, $\phi_\cM=\phi$ and $b'=b$, the transcript states $Z_k=(Y_k,\hflag_k)$ of the interaction of $\cA$ with $\V[\phi]\circstar\I(b)\circstar\extconcomp$ form a Markov chain with kernel $K^{\mathrm{tr}}:=K^{\mathrm{tr}}[\nextQ;\alpha_{\mathrm{ECC}},\phi,b]$. For $y\in\mathcal Y$, let $g(y)$ consist of the first $j$ exchanges of $y$, where $j$ is the largest number such that the first $j$ messages of $y$ are diagonal pairs, all prefixes of $(m_1,\ldots,m_j)$ are $\phi$-valid, and none of the first $j-1$ answers is $\varhalt$. As in the proof of Lemma~\ref{lem:app-tau-measurable}, $g$ is Borel, and, since $Y_k$ is the transcript of the first $k$ exchanges, $g(Y_k)=H^b_k$ for every $k$. Fix $t$. We compute the conditional distribution of $H^b_{t+1}$ given $(Z_0,\ldots,Z_t)$ on the events $\{\tau^b\leq t\}$ and $\{\tau^b>t\}$, which are determined by $H^b_t$ by Lemma~\ref{lem:app-tau-measurable}. On $\{\tau^b\leq t\}$, we have $H^b_{t+1}=H^b_t$ and $\Trans(H^b_t,\cdot)=\delta_{H^b_t}$. On $\{\tau^b>t\}$, we have $Z_t=(H^b_t,0)$, and the next message $\nextQ(H^b_t)=(q,q)$ is a diagonal pair that is $\phi$-admissible after $H^b_t$. Hence, under $K^{\mathrm{tr}}(Z_t,\cdot)$, the answer $a$ is drawn from $\alpha_{\mathrm{ECC}}(\mathrm{hist}_b(H^b_t),q)=\Ans(H^b_t,(q,q);\extconcomp,\phi)$, since $\mathrm{hist}_b(H^b_t)=H^b_t$ for a sequence of diagonal pairs, and the new transcript is $Y_{t+1}=H^b_t\cdot((q,q),a)=g(Y_{t+1})=H^b_{t+1}$. Hence, on both events, $\Trans(H^b_t,\cdot)$ is the conditional distribution of $H^b_{t+1}$ given $(Z_0,\ldots,Z_t)$, by~\ref{it:t-kernel}~(c) and~\ref{it:t-cond}. Since $(H^b_0,\ldots,H^b_t)=(g(Y_0),\ldots,g(Y_t))$ is a Borel function of $(Z_0,\ldots,Z_t)$, the claim follows from~\ref{it:t-cond}~(a).
\end{proof}

\begin{observation*}[Restatement of Observation~\ref{obs:transitions}]
Let $b\in\zo$ and $t\in\N\cup\{0\}$, and suppose that $H^b_t=h$ for a history $h\in\mathcal H_\phi$. Then one of the following cases happens.
\begin{itemize}
    \item \textbf{Creation transition.} If $h$ does not end with the answer $\varhalt$ and $\nextQ(h)=(c,c)$ is a creation pair that is $\phi$-admissible after $h$, then $H^b_{t+1}=h\cdot((c,c),\top)$, where $\top$ is the acknowledgment response.
    \item \textbf{Query transition.} If $h$ does not end with the answer $\varhalt$ and $\nextQ(h)=((q,j),(q,j))$ is a diagonal pair that is $\phi$-admissible after $h$ and assigns $(q,q)$ to the $j$-th created mechanism $\cM\in\mechs(h)$, then $H^b_{t+1}=h\cdot(((q,j),(q,j)),a)$, where, conditioned on $H^b_0,\ldots,H^b_t$, the answer $a$ has the distribution $\Ans(h,\nextQ(h);\extconcomp,\phi)=\Ans(\pi_\cM(h),(q,q);\cM,\phi_\cM)$ (Observation~\ref{obs:extconcomp-answers}).
    \item \textbf{Stop transition.} Otherwise, i.e., if $h$ ends with the answer $\varhalt$ or $\nextQ(h)$ is not a diagonal pair that is $\phi$-admissible after $h$, we have $\tau^b\leq t$ and $H^b_{t+1}=h$.
\end{itemize}
\end{observation*}

\begin{proof}
The stop transition is the case $h\in\mathcal H^{\mathrm{stop}}_\phi$, in which $\tau^b\leq t$ by Lemma~\ref{lem:app-tau-measurable}~\ref{it:at-tau}, and the other two cases are the two cases for $h\notin\mathcal H^{\mathrm{stop}}_\phi$ in the proof of Lemma~\ref{lem:app-transition-kernel}. Hence the observation is Lemma~\ref{lem:app-transition-kernel}, together with Observation~\ref{obs:extconcomp-answers} for the equation in the query transition.
\end{proof}

\subsection{Future loss}\label{subsec:app-cond-D}
In this subsection, we formalize the conditional views of Definition~\ref{def:cond-view}, show that their laws depend measurably on the history, and prove the measure-theoretic statements behind Observation~\ref{obs:remaining-view} and Lemma~\ref{lem:simulation-adversary}. The conditional view is the view of an adversary that interacts with $\cM$ after $\cM$ has had the history $h$. We formalize it by a mechanism that, instead of a state of $\cM$, stores the diagonal sequence of the queries it has received and its answers, and that answers using the answer distributions of Subsection~\ref{subsec:app-histories}.

\begin{definition}[Conditional mechanism $\cM\langle h\rangle$, residual verification function $\phi_\cM\langle w\rangle$ and formal conditional view]\label{def:conditional-view}
Let $\cM$ be a CM and $\phi_\cM$ a verification function for $\cM$. For $h\in\mathcal H^\Delta_\cM$, the \emph{conditional mechanism} $\cM\langle h\rangle$ is the CM with the state space $\mathcal H^\Delta_\cM$, the initial state $h$, the query space $Q_\cM$ and the answer space $A_\cM$ that, in a state $h'$ and on a query $q$, draws an answer $a\sim\Ans(h',(q,q);\cM,\phi_\cM)$, returns $a$, and moves to the state $h'\cdot((q,q),a)$. For $w\in\Univ^*$, the \emph{residual verification function} $\phi_\cM\langle w\rangle$ accepts the empty sequence, as every verification function does (Section~\ref{subsec:prelim-dp-cm}), and it accepts a nonempty message sequence $v$ if and only if $w\cdot v$ is $\phi_\cM$-valid. If $w$ is $\phi_\cM$-valid, then $\phi_\cM\langle w\rangle$ accepts $v$ if and only if $w\cdot v$ is $\phi_\cM$-valid, so that $\V[\phi_\cM\langle w\rangle]$ behaves as $\V[\phi_\cM]$ after it has accepted $w$. (For $w$ that is not $\phi_\cM$-valid, we only need $\phi_\cM\langle w\rangle$ in the kernel of Lemma~\ref{lem:conditional-mechanism}~\ref{it:cm-kernel}, which is defined on all diagonal sequences.) For a history $h\in\mathcal H_{\cM,\phi_\cM}$, an adversary $\cB$ and $b'\in\zo$, the conditional view of Definition~\ref{def:cond-view} is
\[
V^{b'}(h;\cB,\cM,\phi_\cM):=\View\bigl(\cB,\V[\phi_\cM\langle\queries(h)\rangle]\circstar\I(b')\circstar\cM\langle h\rangle\bigr)
\]
if $h$ does not end with the answer $\varhalt$, and the empty sequence $(\,)$ otherwise.
\end{definition}

That is, $\cM\langle h\rangle$ behaves as $\cM$ conditioned on its history being $h$, and $\V[\phi_\cM\langle\queries(h)\rangle]$ behaves as $\V[\phi_\cM]$ after it has accepted the diagonal pairs in $h$. For $\extconcomp$ and the created mechanisms $\cM_c$, the answer distributions are those of Notation~\ref{not:app-answers}. We show below that conditional views are well defined, that at the empty history they are distributed as the view, and that their laws are kernels in the history, also if the adversary depends on a parameter in the following sense.

\begin{definition}[Adversaries that depend measurably on a parameter]\label{def:measurable-family}
Let $\mathcal P$ be a standard Borel space, and, for every $p\in\mathcal P$, let $\cB_p$ be an adversary. The adversaries $\cB_p$, $p\in\mathcal P$, \emph{depend measurably on $p$} if they have a common state space $S_\cB$, the function $p\mapsto s_{\cB_p}$ that maps $p$ to the initial state of $\cB_p$ is Borel, and the function that maps $(p,s,a)\in\mathcal P\times S_\cB\times\Univ$ to $\cB_p(s,a;\cdot)$ is a kernel from $\mathcal P\times S_\cB\times\Univ$ to $S_\cB\times\Univ$.
\end{definition}

\begin{lemma}[Conditional mechanisms and conditional views]\label{lem:conditional-mechanism}
Let $\cM$ be a CM that satisfies Assumption~\ref{as:im} and $\phi_\cM$ a verification function for $\cM$ that satisfies Assumption~\ref{as:ver}. Then the following hold.
\begin{enumerate}[label=(\roman*)]
    \item\label{it:cm-answers} For every $h\in\mathcal H^\Delta_\cM$, the conditional mechanism $\cM\langle h\rangle$ satisfies Assumption~\ref{as:im}. For every $w\in\Univ^*$, the residual verification function $\phi_\cM\langle w\rangle$ satisfies Assumption~\ref{as:ver}, and it rejects every sequence that contains a message outside $Q_\cM\times Q_\cM$. Hence, by Lemma~\ref{lem:view-well-defined}, every conditional view $V^{b'}(h;\cB,\cM,\phi_\cM)$ is a well-defined random variable.
    \item\label{it:cm-equivalence} For every $h\in\mathcal H^\Delta_\cM$, the pair $(\sigma_h,\alpha_h)$ with $\sigma_h(h'):=\delta_{h\cdot h'}$ and $\alpha_h(h',q):=\Ans(h\cdot h',(q,q);\cM,\phi_\cM)$ is a posterior pair of $\cM\langle h\rangle$. Consequently, for every adversary $\cB$ and every $b'\in\zo$, the conditional view $V^{b'}((\,);\cB,\cM,\phi_\cM)$ is distributed as $\View(\cB,\V[\phi_\cM]\circstar\I(b')\circstar\cM)$.
    \item\label{it:cm-kernel} Let $\cB_p$, $p\in\mathcal P$, be adversaries that satisfy Assumption~\ref{as:im} and depend measurably on $p$ (Definition~\ref{def:measurable-family}), and let $b'\in\zo$. Then the law of $V^{b'}(h;\cB_p,\cM,\phi_\cM)$ is a kernel in $(p,h)$ from $\mathcal P\times\mathcal H_{\cM,\phi_\cM}$ to a standard Borel space.
\end{enumerate}
\end{lemma}

\begin{proof}
\emph{Proof of~\ref{it:cm-answers}.} The state space $\mathcal H^\Delta_\cM$ of $\cM\langle h\rangle$ is a Borel subset of $\Univ^*$ by Lemma~\ref{lem:app-histories}~\ref{it:ah-sets}, and hence a standard Borel space by Lemma~\ref{lem:standard-borel-properties}~(i). Its query space and its answer space are those of $\cM$. Its transition maps $(h',q)$ to the law of $(h'\cdot((q,q),a),a)$ for $a\sim\Ans(h',(q,q);\cM,\phi_\cM)$. This is a kernel by~\ref{it:t-kernel}~(c), since $(h',q,a)\mapsto(h'\cdot((q,q),a),a)$ is Borel by~\ref{it:t-coord}, and $(h',q)\mapsto\Ans(h',(q,q);\cM,\phi_\cM)$ is a kernel by Lemma~\ref{lem:posterior-kernels}~\ref{it:pk-kernel}, or by Lemma~\ref{lem:extconcomp-answers}~\ref{it:eca-kernel} for $\extconcomp$ and the mechanisms $\cM_c$. For $\phi_\cM\langle w\rangle$, Assumptions~\ref{as:univ} and~\ref{as:pairs} are the same as for $\phi_\cM$, and its set of valid sequences is the union of $\{(\,)\}$ and the intersection of the Borel set $\Univ^*\setminus\{(\,)\}$ with the preimage of the Borel set of $\phi_\cM$-valid sequences under the Borel function $v\mapsto w\cdot v$~\ref{it:t-coord}, so it is Borel by~\ref{it:t-preimage}. If $v$ contains a message outside $Q_\cM\times Q_\cM$, then $v$ is nonempty and $w\cdot v$ contains this message, so $w\cdot v$ is rejected by $\phi_\cM$, and hence $v$ is rejected by $\phi_\cM\langle w\rangle$.

\emph{Proof of~\ref{it:cm-equivalence}.} We have $\sigma_h((\,))=\delta_h$, and $h$ is the initial state of $\cM\langle h\rangle$. The map $h'\mapsto\sigma_h(h')$ is a kernel by~\ref{it:t-kernel}~(a), and $\alpha_h$ is a kernel by~\ref{it:t-kernel}~(b). For~\eqref{eq:posterior-pair}, let $h'\in\mathcal H^\Delta_\cM$, $q\in Q_\cM$, and let $F$ and $E$ be measurable. Since $\sigma_h(h')$ is the point mass at $h\cdot h'$, the left-hand side of~\eqref{eq:posterior-pair} is the probability that the transition of $\cM\langle h\rangle$ at the state $h\cdot h'$ on the query $q$ leads to a new state in $F$ and an answer in $E$, i.e., $\int_{a\in E}\mathbf 1_F(h\cdot h'\cdot((q,q),a))\,\Ans(h\cdot h',(q,q);\cM,\phi_\cM)(\dd a)$. This is the right-hand side of~\eqref{eq:posterior-pair}, since $\sigma_h(h'\cdot((q,q),a))(F)=\mathbf 1_F(h\cdot h'\cdot((q,q),a))$ and $\alpha_h(h',q)=\Ans(h\cdot h',(q,q);\cM,\phi_\cM)$. For the second claim, $\cM$ has the posterior pair of Lemma~\ref{lem:posterior-kernels}~\ref{it:pk-pair}, or of Lemma~\ref{lem:extconcomp-answers}~\ref{it:eca-answer-kernel} for $\extconcomp$ and the mechanisms $\cM_c$, whose answer kernel is $(h',q)\mapsto\Ans(h',(q,q);\cM,\phi_\cM)=\alpha_{(\,)}(h',q)$. Moreover, $\phi_\cM\langle(\,)\rangle=\phi_\cM$. Hence, by Lemma~\ref{lem:app-observable}, the views of $\cB$ in its interactions with $\V[\phi_\cM]\circstar\I(b')\circstar\cM$ and with $\V[\phi_\cM]\circstar\I(b')\circstar\cM\langle(\,)\rangle$ are the same Borel function $\Gamma_{\mathrm{obs}}$ of Markov chains with the same kernel $K^{\mathrm{obs}}[\cB;\alpha_{(\,)},\phi_\cM,b']$ and the same initial state, so they have the same distribution.

\emph{Proof of~\ref{it:cm-kernel}.} On the Borel set of histories that end with $\varhalt$ (Lemma~\ref{lem:app-histories}~\ref{it:ah-halt}), the conditional view is $(\,)$, and its law is a constant kernel. By~\ref{it:t-partition}~(c), it remains to consider the histories $h$ that do not end with $\varhalt$. By~\ref{it:cm-answers},~\ref{it:cm-equivalence} and Lemma~\ref{lem:app-observable}, $V^{b'}(h;\cB_p,\cM,\phi_\cM)=\Gamma_{\mathrm{obs}}(O)$ for a Markov chain $O$ with kernel $K_{p,h}:=K^{\mathrm{obs}}[\cB_p;\alpha_h,\phi_\cM\langle\queries(h)\rangle,b']$ started at $(s_{\cB_p},(\,),0)$. We add $(p,h)$ as a component of the state that never changes. That is, we consider the kernel $\widetilde K$ on $\mathcal P\times\mathcal H^\Delta_\cM\times\mathcal O_\cB$ that maps $(p,h,o)$ to the law of $(p,h,O')$ for $O'\sim K_{p,h}(o,\cdot)$, where $\mathcal O_\cB=S_\cB\times\mathcal Y\times\zo$. This is a kernel by~\ref{it:t-kernel} and~\ref{it:t-partition}~(c): the step of the adversary draws from the kernel $(p,s,a)\mapsto\cB_p(s,a;\cdot)$; the verifier checks whether $\queries(h)\cdot\msgs(y)\cdot m$ is $\phi_\cM$-valid, which is a Borel condition on $(h,y,m)$; and the answer is drawn from $\alpha_h(\mathrm{hist}_{b'}(y),\mathrm{fwd}_{b'}(m))=\Ans(h\cdot\mathrm{hist}_{b'}(y),(\mathrm{fwd}_{b'}(m),\mathrm{fwd}_{b'}(m));\cM,\phi_\cM)$, which is a kernel in $(h,y,m)$ by~\ref{it:t-kernel}~(b). By~\ref{it:t-process}, the law of the Markov chain with kernel $\widetilde K$ started at $x$ is a kernel in $x$. We evaluate it at the Borel function $(p,h)\mapsto(p,h,(s_{\cB_p},(\,),0))$ and take the image under $\Gamma_{\mathrm{obs}}$ of the last components, which gives the law of $V^{b'}(h;\cB_p,\cM,\phi_\cM)$, and which is a kernel in $(p,h)$ by~\ref{it:t-kernel}~(b) and~(c).
\end{proof}

\begin{lemma*}[Restatement of Lemma~\ref{lem:cond-view-truncation}]
Let $\cM$ be a CM, $\phi_\cM$ a verification function for $\cM$, $h\in\mathcal H_{\cM,\phi_\cM}$ a history for $\cM$, and $\cB$ an adversary. For $b'\in\zo$, let $T^{b'}(h;\cB,\cM,\phi_\cM)$ be the conditional view $V^{b'}(h;\cB,\cM,\phi_\cM)$ truncated immediately after the first message of $\cB$ that is not a diagonal pair, or the whole conditional view if there is no such message. Then $T^0(h;\cB,\cM,\phi_\cM)$ and $T^1(h;\cB,\cM,\phi_\cM)$ are identically distributed.
\end{lemma*}

\begin{proof}
If $h$ ends with the answer $\varhalt$, both conditional views are empty. Otherwise, $V^{b'}(h;\cB,\cM,\phi_\cM)$ is the view of $\cB$ in its interaction with $\V[\phi_\cM\langle\queries(h)\rangle]\circstar\I(b')\circstar\cM\langle h\rangle$. By Lemma~\ref{lem:conditional-mechanism}~\ref{it:cm-answers} and~\ref{it:cm-equivalence}, $\cM\langle h\rangle$ satisfies Assumption~\ref{as:im} and has a posterior pair, and $\phi_\cM\langle\queries(h)\rangle$ satisfies Assumption~\ref{as:ver}. Hence the claim is the special case of Lemma~\ref{lem:app-truncation} with the CM $\cM\langle h\rangle$ and the verification function $\phi_\cM\langle\queries(h)\rangle$.
\end{proof}

Observation~\ref{obs:remaining-view} uses the continuation $\cA\langle h\rangle$ of $\cA$ after a history $h$. We now define such continuations for every deterministic adversary. The state of the continuation is simply its own transcript so far, from which it computes the next message of the original adversary.

\begin{definition}[Continuation $\cA'\langle y\rangle$ of a deterministic adversary]\label{def:app-continuation}
Let $\cA'$ be a deterministic adversary, and let $y\in\mathcal Y$. The \emph{continuation} $\cA'\langle y\rangle$ is the deterministic adversary with the state space $\Univ^*$ and the initial state $(\,)$. Its state $u\in\Univ^*$ records its own messages and the answers it has received so far. In a state $u$ and on an input $a$, it does the following. If $u=(\,)$, i.e., $\cA'\langle y\rangle$ has not sent a message yet and $a$ is the input $\varnothing$ that starts the interaction, it lets $u':=(\,)$. Otherwise, $u$ ends with its last message and $a$ is the answer to this message, and it lets $u':=u\cdot a$. Then it sends the message $m:=\nextQ_{\cA'}(y\cdot u')$ and moves to the state $u'\cdot m$. Here, we let $\nextQ_{\cA'}(u''):=\mhalt$ for $u''\in\Univ^*\setminus\mathcal Y$; this only matters at states that $\cA'\langle y\rangle$ never reaches, since its reachable states are of the form $u'\cdot m$ with $u'\in\mathcal Y$.
\end{definition}

\begin{lemma}[Continuations]\label{lem:app-continuation}
Let $\cA'$ be a deterministic adversary that satisfies Assumption~\ref{as:im}. Then the following hold.
\begin{enumerate}[label=(\roman*)]
    \item\label{it:co-next} For every $y\in\mathcal Y$, $\cA'\langle y\rangle$ is a deterministic adversary that satisfies Assumption~\ref{as:im}, and $\nextQ_{\cA'\langle y\rangle}(u)=\nextQ_{\cA'}(y\cdot u)$ for every transcript $u\in\mathcal Y$. In words, $\cA'\langle y\rangle$ sends the messages that $\cA'$ sends after it has received the answers in $y$. In particular, $\cA\langle h\rangle$ is the adversary of Observation~\ref{obs:remaining-view}. Moreover, the adversaries $\cA'\langle y\rangle$, $y\in\mathcal Y$, depend measurably on $y$ (Definition~\ref{def:measurable-family}).
    \item\label{it:co-shift} Let $\cM$ be a CM that satisfies Assumption~\ref{as:im}, let $\phi_\cM$ be a verification function for $\cM$ that satisfies Assumption~\ref{as:ver}, let $\alpha(h',q):=\Ans(h',(q,q);\cM,\phi_\cM)$, let $b'\in\zo$, and let $h\in\mathcal H_{\cM,\phi_\cM}$ be a history that does not end with the answer $\varhalt$. Then $h\cdot V^{b'}(h;\cA'\langle h\rangle,\cM,\phi_\cM)$, i.e., the conditional view preceded by $h$, has the distribution of $\Gamma(Z)$ for a Markov chain $Z$ with kernel $K^{\mathrm{tr}}[\nextQ_{\cA'};\alpha,\phi_\cM,b']$ started at $(h,0)$.
\end{enumerate}
\end{lemma}

\begin{proof}
For~\ref{it:co-next}, the transition of $\cA'\langle y\rangle$ is the point mass at a Borel function of $(y,u,a)$ by~\ref{it:t-coord}, \ref{it:t-partition} and Lemma~\ref{lem:app-deterministic}, so it is a kernel in $(y,u,a)$ by~\ref{it:t-kernel}~(a). The state space $\Univ^*$ and the initial state $(\,)$ do not depend on $y$. This shows Assumption~\ref{as:im} and the measurable dependence on $y$. By induction on the number of exchanges, after $\cA'\langle y\rangle$ has received the answers to its messages $m_1,\ldots,m_t$ and has sent its next message, its state is the transcript $u=(m_1,a_1,\ldots,m_t,a_t)$ followed by this message, which is $\nextQ_{\cA'}(y\cdot u)$. Since $\nextQ_{\cA'}$ only depends on the answers (Lemma~\ref{lem:app-deterministic}), $\nextQ_{\cA'\langle y\rangle}(u)=\nextQ_{\cA'}(y\cdot u)$ for every $u\in\mathcal Y$, not only for the transcripts that actually occur.

For~\ref{it:co-shift}, by Lemma~\ref{lem:conditional-mechanism}~\ref{it:cm-answers} and~\ref{it:cm-equivalence} and Corollary~\ref{cor:app-transcript}, the conditional view $V^{b'}(h;\cA'\langle h\rangle,\cM,\phi_\cM)$ is $\Gamma(Z')$ for a Markov chain $Z'$ with kernel $K':=K^{\mathrm{tr}}[\nextQ_{\cA'\langle h\rangle};\alpha_h,\phi_\cM\langle\queries(h)\rangle,b']$ started at $((\,),0)$. Let $S_h(y,\hflag):=(h\cdot y,\hflag)$, and let $K:=K^{\mathrm{tr}}[\nextQ_{\cA'};\alpha,\phi_\cM,b']$. We show that the image of $K'(z,\cdot)$ under $S_h$ is $K(S_h(z),\cdot)$ for every $z\in\mathcal Z$. For $z=(y,1)$, both kernels do not change the state. For $z=(y,0)$, both kernels use the same message $m=\nextQ_{\cA'\langle h\rangle}(y)=\nextQ_{\cA'}(h\cdot y)$ by~\ref{it:co-next}. The message is accepted by $K'$ at $(y,0)$ if and only if $\queries(h)\cdot\msgs(y)\cdot m$ is $\phi_\cM$-valid, and by $K$ at $(h\cdot y,0)$ if and only if $\msgs(h\cdot y)\cdot m$ is $\phi_\cM$-valid; these are the same condition, since $\msgs(h)=\queries(h)$. If it is accepted, $K'$ draws the answer from $\alpha_h(\mathrm{hist}_{b'}(y),\mathrm{fwd}_{b'}(m))=\Ans(h\cdot\mathrm{hist}_{b'}(y),\ldots)$ and $K$ from $\alpha(\mathrm{hist}_{b'}(h\cdot y),\mathrm{fwd}_{b'}(m))$, and these are the same distribution, since $\mathrm{hist}_{b'}(h\cdot y)=h\cdot\mathrm{hist}_{b'}(y)$, as $h$ consists of diagonal pairs. In all cases, $S_h$ maps the new state of $K'$ to the new state of $K$. By~\ref{it:t-image}~(b), $S_h(Z')$ is a Markov chain with kernel $K$ started at $S_h((\,),0)=(h,0)$. Finally, $\Gamma(S_h(Z'))=h\cdot\Gamma(Z')$, which proves the claim.
\end{proof}

\begin{lemma}[Conditional distribution of the view given the diagonal part]\label{lem:app-cond-on-D}
The following hold.
\begin{enumerate}[label=(\roman*)]
    \item \label{it:acd-kernel} Let $\cM$ be a CM that satisfies Assumption~\ref{as:im}, $\phi_\cM$ a verification function for $\cM$ that satisfies Assumption~\ref{as:ver}, $\cB$ a deterministic adversary that satisfies Assumption~\ref{as:im}, and $b'\in\zo$. Then the map $h\mapsto\Law(V^{b'}(h;\cB,\cM,\phi_\cM))$ is a kernel from $\mathcal H_{\cM,\phi_\cM}$ to $\overline{\mathcal Y}$; here, the conditional view of the deterministic adversary $\cB$ is its transcript (Remark~\ref{rem:deterministic-view}). Moreover, the map $h\mapsto\Law(V^{b'}(h;\cA\langle h\rangle,\extconcomp,\phi))$ is a kernel from $\mathcal H_\phi$ to $\overline{\mathcal Y}$. (For a randomized adversary, whose view also contains its states, the corresponding statement is Lemma~\ref{lem:conditional-mechanism}~\ref{it:cm-kernel}.)
    \item \label{it:acd-rcd} Let $b'\in\zo$, and let $K:=K^{\mathrm{tr}}[\nextQ;\alpha_{\mathrm{ECC}},\phi,b']$, where $\alpha_{\mathrm{ECC}}(h',q):=\Ans(h',(q,q);\extconcomp,\phi)$. Let $\mathcal H^\infty_\phi\subseteq\Univ^{\N}$ be the set of infinite sequences $h$ all of whose prefixes of even length are histories in $\mathcal H_\phi$ that do not end with $\varhalt$, i.e., the infinite sequences of accepted diagonal pairs, each followed by its answer; it is Borel by~\ref{it:t-preimage},~\ref{it:t-coord} and Lemma~\ref{lem:app-histories}. For a finite history $h\in\mathcal H_\phi$, let $\kappa^{b'}(h,\cdot)$ be the distribution of $\Gamma(Z)$ for a Markov chain $Z$ with kernel $K$ started at $(h,\mathbf 1\{h\text{ ends with }\varhalt\})$, and, for $h\in\mathcal H^\infty_\phi$, let $\kappa^{b'}(h,\cdot):=\delta_h$. Then $\kappa^{b'}$ is a kernel from $\mathcal H_\phi\cup\mathcal H^\infty_\phi$ to $\overline{\mathcal Y}$, and it is a regular conditional distribution of $V^{b'}$ given $D^{b'}$. Moreover, for every finite $h\in\mathcal H_\phi$, $\kappa^{b'}(h,\cdot)$ is the distribution of the concatenation of $h$ and $V^{b'}(h;\cA\langle h\rangle,\extconcomp,\phi)$.
\end{enumerate}
We fix this regular conditional distribution. That is, $(V^{b'}\mid D^{b'}=h)$ denotes a random variable with the distribution $\kappa^{b'}(h,\cdot)$. Moreover, for a finite $h\in\mathcal H_\phi$, $(P^{b'}\mid D^{b'}=h)$ denotes a random variable distributed as $V^{b'}(h;\cA\langle h\rangle,\extconcomp,\phi)$, and, for an infinite $h$, it is the empty sequence.
\end{lemma}

\begin{proof}
\emph{Proof of~\ref{it:acd-kernel}.} The first claim is Lemma~\ref{lem:conditional-mechanism}~\ref{it:cm-kernel} for a parameter space with a single point, together with the fact that the transcript is a Borel function of the view (Lemma~\ref{lem:app-deterministic}), which we apply by~\ref{it:t-kernel}~(c). For the second claim, the continuations $\cA\langle p\rangle$, $p\in\mathcal H_\phi$, depend measurably on $p$ (Lemma~\ref{lem:app-continuation}~\ref{it:co-next}), $\extconcomp$ satisfies Assumption~\ref{as:im} (Lemma~\ref{lem:extconcomp-kernel}), and $\phi$ satisfies Assumption~\ref{as:ver}. Hence, by Lemma~\ref{lem:conditional-mechanism}~\ref{it:cm-kernel} with the parameter $p$, the law of $V^{b'}(h';\cA\langle p\rangle,\extconcomp,\phi)$ is a kernel in $(p,h')$, and we evaluate it at the Borel function $h\mapsto(h,h)$~\ref{it:t-kernel}~(b).

\emph{$\kappa^{b'}$ is a kernel and the last claim.} On the Borel set of finite histories, $\kappa^{b'}(h,\cdot)$ is the image under $\Gamma$ of the law of the Markov chain with kernel $K$ started at a Borel function of $h$, which is a kernel by~\ref{it:t-process} and~\ref{it:t-kernel}~(b) and~(c). On the Borel set $\mathcal H^\infty_\phi$, $h\mapsto\delta_h$ is a kernel by~\ref{it:t-kernel}~(a). Hence $\kappa^{b'}$ is a kernel by~\ref{it:t-partition}~(c). For the last claim, let $h\in\mathcal H_\phi$ be finite. If $h$ ends with $\varhalt$, the chain stays at $(h,1)$, so $\kappa^{b'}(h,\cdot)=\delta_h$, and the conditional view is empty by definition. Otherwise, the claim is Lemma~\ref{lem:app-continuation}~\ref{it:co-shift} with $\cA'=\cA$ and $\cM=\extconcomp$.

\emph{$\kappa^{b'}$ is a regular conditional distribution of $V^{b'}$ given $D^{b'}$.} By Corollary~\ref{cor:app-transcript}, the transcript states $Z_k=(Y_k,\hflag_k)$ of the interaction of $\cA$ with $\V[\phi]\circstar\I(b')\circstar\extconcomp$ form a Markov chain with kernel $K$ started at $((\,),0)$, and $V^{b'}=\Gamma(Z)$. We use the Markov property of $Z$ at fixed times $t$. For $t\in\N\cup\{0\}$, let $\mathcal H^{\mathrm{stop}}_t$ be the Borel set of histories in $\mathcal H^{\mathrm{stop}}_\phi$ (Lemma~\ref{lem:app-tau-measurable}) with exactly $t$ exchanges. Every finite value of $D^{b'}$ is $H^{b'}_{\tau^{b'}}$, which has $\tau^{b'}$ exchanges and lies in $\mathcal H^{\mathrm{stop}}_\phi$ by Lemma~\ref{lem:app-tau-measurable}. Every infinite value of $D^{b'}$ is in $\mathcal H^\infty_\phi$. Hence the distribution $\mathcal D$ of $D^{b'}$ is concentrated on the disjoint Borel sets $\mathcal H^{\mathrm{stop}}_t$, $t\in\N\cup\{0\}$, and $\mathcal H^\infty_\phi$. By~\ref{it:t-cond}, it suffices to show that
\begin{equation}\label{eq:acd-rcd}
\Pr\bigl[V^{b'}\in F,\ D^{b'}\in B\bigr]=\int_{h\in B}\kappa^{b'}(h,F)\,\mathcal D(\dd h)
\end{equation}
for every Borel set $F$ of views and every Borel set $B$ that is contained in one of these sets.

First, let $B\subseteq\mathcal H^{\mathrm{stop}}_t$. We claim that $\{D^{b'}\in B\}=\{Y_t\in B\}$. If $D^{b'}\in B$, then $D^{b'}$ has $t$ exchanges, so $\tau^{b'}=t$, and $Y_t$, the transcript of the first $t$ exchanges, is $H^{b'}_t=D^{b'}$. Conversely, if $Y_t\in B$, then $Y_t$ is a history with $t$ exchanges, so its $t$ messages are diagonal pairs accepted by the verifier and none of its first $t-1$ answers is $\varhalt$. Hence $\tau^{b'}\geq t$ and $H^{b'}_t=Y_t$, and, since $H^{b'}_t\in\mathcal H^{\mathrm{stop}}_\phi$, we get $\tau^{b'}\leq t$ by Lemma~\ref{lem:app-tau-measurable}~\ref{it:at-tau}. Hence $\tau^{b'}=t$ and $D^{b'}=H^{b'}_t=Y_t\in B$. On the event $\{Y_t\in B\}$, we have $Z_t=(Y_t,\mathbf 1\{Y_t\text{ ends with }\varhalt\})$, and $\hflag_{t'}=0$ for $t'<t$. By~\eqref{eq:gamma-tail}, which applies since the path of $Z$ is almost surely of one of the two kinds described before it, $V^{b'}=\Gamma(Z_t,Z_{t+1},\ldots)$ almost surely, and, by the Markov property at time $t$~\ref{it:t-process}, conditioned on $(Z_0,\ldots,Z_t)$, the sequence $(Z_t,Z_{t+1},\ldots)$ is a Markov chain with kernel $K$ started at $Z_t$. Hence
\[
\Pr\bigl[V^{b'}\in F,\ D^{b'}\in B\bigr]=\E\bigl[\mathbf 1_B(Y_t)\,\kappa^{b'}(Y_t,F)\bigr]=\E\bigl[\mathbf 1_B(D^{b'})\,\kappa^{b'}(D^{b'},F)\bigr],
\]
which is~\eqref{eq:acd-rcd}. Second, let $B\subseteq\mathcal H^\infty_\phi$ be Borel. Then $\{D^{b'}\in B\}\subseteq\{\tau^{b'}=\infty\}$, and $V^{b'}=D^{b'}$ on this event, so $\Pr[V^{b'}\in F,D^{b'}\in B]=\Pr[D^{b'}\in B\cap F]=\int_{h\in B}\delta_h(F)\,\mathcal D(\dd h)$, which is~\eqref{eq:acd-rcd}.
\end{proof}

\begin{observation*}[Restatement of Observation~\ref{obs:remaining-view}]
Let $h\in\mathcal H_\phi$, and let $\cA\langle h\rangle$ be the deterministic adversary that behaves as $\cA$ after it has sent the messages in $\queries(h)$ and received the answers in $h$. (In particular, its first message is $\nextQ(h)$.) Conditioned on $D^b=h$, the adversary continues as $\cA\langle h\rangle$, and $\V[\phi]\circstar\I(b)\circstar\extconcomp$ acts as if its history were $h$. Hence $(P^b\mid D^b=h)$ is distributed as $V^b(h;\cA\langle h\rangle,\extconcomp,\phi)$, and $(V^b\mid D^b=h)$ is the concatenation of $h$ and $(P^b\mid D^b=h)$. If $D^b$ is infinite, then $V^b=D^b$, and $(V^b\mid D^b=h)=h$ for every infinite $h$.
\end{observation*}

\begin{proof}
With the regular conditional distribution fixed in Lemma~\ref{lem:app-cond-on-D}, this holds for every $h$ by the last claim of Lemma~\ref{lem:app-cond-on-D}~\ref{it:acd-rcd} and the definition of $\kappa^b$ for infinite $h$, where $\cA\langle h\rangle$ is the continuation of Definition~\ref{def:app-continuation}, which is the adversary described in the observation by Lemma~\ref{lem:app-continuation}~\ref{it:co-next}.
\end{proof}

We now formalize the adversary $\cB_h$ of the proof of Lemma~\ref{lem:simulation-adversary} as the simulating adversary of Definition~\ref{def:app-sim-adversary} for suitable simulation data. In that proof, the state of $\cB_h$ contains a transcript $y$ of messages of $\cA$, each followed by its answer, and a list of local histories. The list is a function of $y$, since $h_\cM=\pi_\cM(y)$ for every $\cM$ in the list, so we do not store it. One step of the internal kernel $K^{\mathrm{int}}$ (Definition~\ref{def:app-internal-run}) is one step of the procedure~\ref{it:proc-reject}--\ref{it:proc-attacked} at a transcript after which the procedure does not stop in~\ref{it:proc-attacked}, and the kernel $K$ of the proof of Lemma~\ref{lem:simulation-adversary} is the internal-run kernel $K^{\mathrm{run}}$. Its outcome is a waiting state $(y',0)$ if the procedure stops in~\ref{it:proc-attacked} with the transcript $y'$, a halted state $(y',1)$ if it stops with the answer $\varhalt$ in~\ref{it:proc-reject} or~\ref{it:proc-other} with the transcript $y'$, and an infinite transcript if it runs forever.

\begin{lemma}[Simulation by an adversary of the attacked mechanism]\label{lem:app-simulation}
Let $h\in\mathcal H_\phi$ be such that $h$ does not end with the answer $\varhalt$ and $m_h=\nextQ(h)$ is a nondiagonal pair that is $\phi$-admissible after $h$, let $j^*$ and $\cM^*$ be as in Lemma~\ref{lem:simulation-adversary}, and let $h^*:=\pi_{j^*}(h)=\pi_{\cM^*}(h)$. For transcripts $y\in\mathcal Y$, we apply $n(\cdot)$, $c_j(\cdot)$ and $\pi_j(\cdot)$ to the diagonal sequence $\mathrm{hist}_0(y)$. Consider the following simulation data (Definition~\ref{def:app-sim-data}):
\begin{itemize}
    \item the external mechanism $\cM_{\mathrm{ext}}:=\cM^*\langle h^*\rangle$ with the answer kernel $\alpha_{h^*}$ of Lemma~\ref{lem:conditional-mechanism}~\ref{it:cm-equivalence}, the verification function $\phi_{\mathrm{ext}}:=\phi_{\cM^*}\langle\queries(h^*)\rangle$, and $b'\in\zo$;
    \item the initial transcript $y_0:=h$ and the next messages $\chi:=\nextQ$ of $\cA$;
    \item the set $\mathcal Y_{\mathrm{live}}$ of transcripts $y\in\mathcal Y$ that have $h$ as a prefix;
    \item the set $\mathcal Y_{\mathrm{int}}$ of transcripts $y$ such that $\nextQ(y)$ is not a query pair with the index $j^*$ that is $\phi$-admissible after $\msgs(y)$, i.e., the transcripts after which the procedure does not stop in~\ref{it:proc-attacked};
    \item for $y\in\mathcal Y_{\mathrm{int}}$, the internal answer distribution $\alpha_{\mathrm{int}}(y,\cdot)$, which is $\delta_\varhalt$ if $\msgs(y)\cdot\nextQ(y)$ is not $\phi$-valid (case~\ref{it:proc-reject}), $\delta_\top$ if it is $\phi$-valid and $\nextQ(y)$ is a creation pair (case~\ref{it:proc-create}), $\Ans(\pi_j(y),(q,q);\cM_{c_j(y)},\phi_{c_j(y)})$ if it is $\phi$-valid and $\nextQ(y)=((q,j),(q',j))$ with $j\leq n(y)$ (case~\ref{it:proc-other}), and $\delta_\varhalt$ otherwise;
    \item for $y\notin\mathcal Y_{\mathrm{int}}$ with $\nextQ(y)=((q'_0,j^*),(q'_1,j^*))$, the external message $\mathrm{em}(y):=(q'_0,q'_1)$;
    \item for $y\in\mathcal Y$ that has $h$ as a prefix, the external transcript $\mathrm{ex}(y)$, which consists of the exchanges of $y$ after $h$ whose message is a query pair $((q'_0,j^*),(q'_1,j^*))$ that is $\phi$-admissible after the messages before it, each with this message replaced by $(q'_0,q'_1)$; and $\mathrm{ex}(y):=(\,)$ for all other $y$.
\end{itemize}
Let $\cB_h:=\cB^{\mathrm{sim}}$ be the simulating adversary of Definition~\ref{def:app-sim-adversary} for these data, let $K:=K^{\mathrm{run}}$ be the internal-run kernel of Definition~\ref{def:app-internal-run}, let $\mathrm{ext}$ be the function of Lemma~\ref{lem:app-internal-simulation}~\ref{it:is-law}, and, for a view $v$ of $\cB_h$, let $\mathrm{ext}_h(v)$ be $\mathrm{ext}(v)$ without its prefix $h$ if $\mathrm{ext}(v)$ has the prefix $h$, and $\mathrm{ext}_h(v):=(\,)$ otherwise. Then the following hold.
\begin{enumerate}[label=(\roman*)]
    \item \label{it:as-kernel} $K$ is a kernel.
    \item \label{it:as-adversary} $\cB_h$ is an adversary that satisfies Assumption~\ref{as:im}, and it does not depend on $b'$.
    \item \label{it:as-law} For both $b'\in\zo$, $Y^{b'}_h:=\mathrm{ext}_h(V^{b'}(h^*;\cB_h,\cM^*,\phi_{\cM^*}))$ is distributed as $V^{b'}(h;\cA\langle h\rangle,\extconcomp,\phi)$, i.e., as $(P^{b'}\mid D^{b'}=h)$.
    \item \label{it:as-function} $\mathrm{ext}_h$ is a Borel function that does not depend on $b'$.
\end{enumerate}
\end{lemma}

\begin{proof}
\emph{The data are simulation data.} The mechanism $\cM^*\langle h^*\rangle$ satisfies Assumption~\ref{as:im}, $\alpha_{h^*}$ is the answer kernel of a posterior pair of it, and $\phi_{\mathrm{ext}}$ satisfies the conditions of Definition~\ref{def:app-observable-kernel}, by Lemma~\ref{lem:conditional-mechanism}~\ref{it:cm-answers} and~\ref{it:cm-equivalence}. The set $\mathcal Y_{\mathrm{int}}$ and the functions $\mathrm{em}$ and $\mathrm{ex}$ are Borel by~\ref{it:t-preimage},~\ref{it:t-coord} and~\ref{it:t-partition}, using Lemma~\ref{lem:app-histories}~\ref{it:ah-admissible} and Lemma~\ref{lem:app-deterministic}; for $\mathrm{ex}$, we partition $\mathcal Y$ according to the number of exchanges and to which of them are kept. The map $\alpha_{\mathrm{int}}$ is a kernel by~\ref{it:t-partition}~(c), since its cases are Borel sets (Lemma~\ref{lem:app-created}) and, in case~\ref{it:proc-other}, it is the kernel of Lemma~\ref{lem:extconcomp-answers}~\ref{it:eca-kernel} evaluated at the Borel function $y\mapsto(c_j(y),\pi_j(y),q)$. The set $\mathcal Y_{\mathrm{live}}$ is Borel by~\ref{it:t-coord}, it contains $h$, and every extension of a transcript with the prefix $h$ again has the prefix $h$, so~\ref{it:is-live} holds. We have $\mathrm{ex}(h)=(\,)$. For~\eqref{eq:is-ex}, let $y\in\mathcal Y_{\mathrm{live}}$. An exchange $(\nextQ(y),a)$ appended to $y$ is kept in $\mathrm{ex}$ if and only if $\nextQ(y)$ is a query pair with the index $j^*$ that is $\phi$-admissible after $\msgs(y)$, i.e., if and only if $y\notin\mathcal Y_{\mathrm{int}}$, and then its message is replaced by $\mathrm{em}(y)$. Moreover, the data in~\ref{it:is-sim} and~\ref{it:is-split} do not depend on $b'$.

\emph{Proof of~\ref{it:as-kernel},~\ref{it:as-adversary} and~\ref{it:as-function}.} Part~\ref{it:as-kernel} is shown in Definition~\ref{def:app-internal-run}. Parts~\ref{it:as-adversary} and~\ref{it:as-function} are Lemma~\ref{lem:app-internal-simulation}~\ref{it:is-adv} and~\ref{it:is-law}, together with the fact that $\mathrm{ext}_h$ is Borel by~\ref{it:t-coord} and~\ref{it:t-partition}~(b), applied to the Borel set of finite and infinite transcripts with the prefix $h$.

\emph{Proof of~\ref{it:as-law}.} By Lemma~\ref{lem:app-internal-simulation}~\ref{it:is-law}, $\mathrm{ext}(V^{b'}(h^*;\cB_h,\cM^*,\phi_{\cM^*}))$ is distributed as $\Gamma(Z^{\mathrm{sim}})$, where $Z^{\mathrm{sim}}$ is a Markov chain with the target kernel $K^{\mathrm{sim}}$ started at $(h,0)$. Here, we used that $V^{b'}(h^*;\cB_h,\cM^*,\phi_{\cM^*})$ is the view of $\cB_h$ in its interaction with $\V[\phi_{\mathrm{ext}}]\circstar\I(b')\circstar\cM_{\mathrm{ext}}$, since $h^*$ does not end with $\varhalt$. By Lemma~\ref{lem:app-cond-on-D}~\ref{it:acd-rcd}, $h\cdot V^{b'}(h;\cA\langle h\rangle,\extconcomp,\phi)$ is distributed as $\Gamma(Z)$ for a Markov chain $Z$ with the kernel $K^{\mathrm{tr}}:=K^{\mathrm{tr}}[\nextQ;\alpha_{\mathrm{ECC}},\phi,b']$ started at $(h,0)$. Hence, by~\ref{it:t-image}~(b) with the identity map, it suffices to show that $K^{\mathrm{sim}}$ and $K^{\mathrm{tr}}$ agree on a Borel set $\mathcal Z_{\mathrm{reach}}$ that contains $(h,0)$ and that both kernels map into itself. Let $\mathcal Z_{\mathrm{reach}}$ be the set of states $(y,\hflag)$ such that $y$ has the prefix $h$; if $y\neq h$, then the first message of $y$ after $h$ is $m_h$; and either $\hflag=0$, all prefixes of $\msgs(y)$ are $\phi$-valid and no answer in $y$ is $\varhalt$, or $\hflag=1$, the last answer of $y$ is $\varhalt$ and $y^-$ satisfies the conditions for $\hflag=0$. This set is Borel, contains $(h,0)$, and is mapped into itself by both kernels, since both append the exchange $(\nextQ(y),a)$ with the answer $\varhalt$ exactly if the message is rejected or answered with $\varhalt$, and since the first message after $h$ is $\nextQ(h)=m_h$.

Let $(y,0)\in\mathcal Z_{\mathrm{reach}}$ and $m:=\nextQ(y)$. Both kernels append the exchange $(m,a)$ for an answer $a$, so we compare the distributions of $a$. If $\msgs(y)\cdot m$ is not $\phi$-valid, both kernels give $a=\varhalt$. So suppose that it is $\phi$-valid. Then, by suitability, $m$ is a creation pair or a query pair $((q_0,j),(q_1,j))$ with $j\leq n(y)$, and, by Lemma~\ref{lem:app-factor}, $K^{\mathrm{tr}}$ draws $a$ from $\delta_\top$ in the former case and from $\Ans(\pi_j(\mathrm{hist}_{b'}(y)),(q_{b'},q_{b'});\cM_{c_j(y)},\phi_{c_j(y)})$ in the latter case; note that the creation pairs are diagonal, so $c_j(\mathrm{hist}_{b'}(y))=c_j(y)$.
\begin{itemize}
    \item \emph{Internal messages, $y\in\mathcal Y_{\mathrm{int}}$.} If $m$ is a creation pair, $K^{\mathrm{sim}}$ draws $a$ from $\alpha_{\mathrm{int}}(y,\cdot)=\delta_\top$. If $m=((q_0,j),(q_1,j))$, then $j\neq j^*$, and $y\neq h$, since $h\notin\mathcal Y_{\mathrm{int}}$. Hence $\msgs(y)\cdot m$ is a $\phi$-valid sequence that contains the nondiagonal pair $m_h$ assigned to the $j^*$-th mechanism, and, by Condition~\ref{it:phi-fixed-ii} of Definition~\ref{def:ver-func-parallel-fixed-mechs}, all pairs assigned to the $j$-th mechanism in it, including $m$, are diagonal. Hence $q_0=q_1$ and $\pi_j(\mathrm{hist}_{b'}(y))=\pi_j(y)$, so both kernels draw $a$ from $\Ans(\pi_j(y),(q_0,q_0);\cM_{c_j(y)},\phi_{c_j(y)})$.
    \item \emph{External messages, $y\notin\mathcal Y_{\mathrm{int}}$.} Then $m=((q'_0,j^*),(q'_1,j^*))$, $\mathrm{em}(y)=(q'_0,q'_1)$, and $\cM_{c_{j^*}(y)}=\cM^*$. Since all messages in $y$ are accepted, the pairs assigned to the $j^*$-th mechanism in $\msgs(y)\cdot m$ are the diagonal pairs of $\queries(h^*)$, followed by $\msgs(\mathrm{ex}(y))$ and $\mathrm{em}(y)$. By suitability, this sequence is $\phi_{\cM^*}$-valid, i.e., $\msgs(\mathrm{ex}(y))\cdot\mathrm{em}(y)$ is $\phi_{\mathrm{ext}}$-valid, so $K^{\mathrm{sim}}$ draws $a$ from $\alpha_{h^*}(\mathrm{hist}_{b'}(\mathrm{ex}(y)),q'_{b'})=\Ans(h^*\cdot\mathrm{hist}_{b'}(\mathrm{ex}(y)),(q'_{b'},q'_{b'});\cM^*,\phi_{\cM^*})$. Moreover, $\pi_{j^*}(\mathrm{hist}_{b'}(y))=\pi_{j^*}(h)\cdot\mathrm{hist}_{b'}(\mathrm{ex}(y))=h^*\cdot\mathrm{hist}_{b'}(\mathrm{ex}(y))$, since $\mathrm{hist}_{b'}(h)=h$. Hence both kernels draw $a$ from the same distribution.
\end{itemize}
Hence $\mathrm{ext}(V^{b'}(h^*;\cB_h,\cM^*,\phi_{\cM^*}))$ and $h\cdot V^{b'}(h;\cA\langle h\rangle,\extconcomp,\phi)$ have the same distribution. Since the latter has the prefix $h$, so does the former almost surely, and hence $Y^{b'}_h=\mathrm{ext}_h(V^{b'}(h^*;\cB_h,\cM^*,\phi_{\cM^*}))$ is distributed as $V^{b'}(h;\cA\langle h\rangle,\extconcomp,\phi)$. This proves~\ref{it:as-law}, together with Observation~\ref{obs:remaining-view} for the last equality in distribution.
\end{proof}

\subsection{Excess future loss}\label{subsec:app-excess}
In this subsection, we show that attack flags are random variables and that excess future losses are universally measurable functions of the history, and we prove Lemma~\ref{lem:bellman-excess}.

\begin{lemma}[Attack flags]\label{lem:app-attack}
The set $N$ of views that contain a nondiagonal pair sent by the adversary is Borel. Hence, for every CM $\cM$, every verification function $\phi_\cM$ for $\cM$, every history $h\in\mathcal H_{\cM,\phi_\cM}$, every adversary $\cB$ and every $b'\in\zo$, the attack flag $\mathrm{Att}^{b'}(h;\cB,\cM,\phi_\cM)=\mathbf 1\{V^{b'}(h;\cB,\cM,\phi_\cM)\in N\}$ is a random variable.
\end{lemma}

\begin{proof}
The set of nondiagonal pairs is the difference of the Borel set of pairs and the Borel set of diagonal pairs~\ref{it:t-coord}, so it is Borel. A view belongs to $N$ if and only if, for some $i\in\N$, its $i$-th message of the adversary exists and is a nondiagonal pair. For each $i$, the set of such views is the preimage of this Borel set under the Borel map that selects the $i$-th message~\ref{it:t-coord}. Hence $N$ is a countable union of Borel sets, and thus Borel by~\ref{it:t-preimage}.
\end{proof}

\paragraph{The term of an adversary.} Throughout the rest of this subsection, let $\cM$ be a CM that satisfies Assumption~\ref{as:im}, let $\phi_\cM$ be a verification function for $\cM$ that satisfies Assumption~\ref{as:ver}, and let $k\in[0,1]$. Recall from Definition~\ref{def:excess-loss} that the excess future loss $\FL^b_\gamma(h,k;\cM,\phi_\cM)$ is a supremum over all adversaries $\cB$. We denote the term of $\cB$ in this supremum by
\[
\FL^b_\gamma(h,k;\cB,\cM,\phi_\cM):=\HS_\gamma\bigl(V^b(h;\cB,\cM,\phi_\cM)\Vert V^{1-b}(h;\cB,\cM,\phi_\cM)\bigr)-k\Pr\bigl[\mathrm{Att}^b(h;\cB,\cM,\phi_\cM)=1\bigr],
\]
so that $\FL^b_\gamma(h,k;\cM,\phi_\cM)=\sup_\cB\FL^b_\gamma(h,k;\cB,\cM,\phi_\cM)$. (This is the function $\ell_\cB(k)$ in the proof of Lemma~\ref{lem:excess-stop-loss}.) If $h$ ends with the answer $\varhalt$, then all conditional views after $h$ are empty, every term is $0$, and $\FL^b_\gamma(h,k;\cM,\phi_\cM)=0$.

\paragraph{The approach.} The excess future loss is a supremum over the uncountable set of all adversaries, and such a supremum need not be measurable in $h$ (Section~\ref{sec:measure-theory}). To show that it is universally measurable, we describe it as the optimal value of a \emph{controlled Markov process}, also called a Markov decision process, to which the results of Bertsekas and Shreve~\cite{bertsekas1978stochastic} apply. In a controlled Markov process, a controller chooses an action in every step, based on the states so far, and the next state is drawn from a kernel that depends on the current state and the action. In our process, the actions are the messages of the adversary, and the state records everything that the term of the adversary depends on: the states of the conditional mechanism $\cM\langle h\rangle$ in both worlds, the accepted messages, the posterior probability that the secret bit is $b$ given what the adversary has seen, whether a nondiagonal pair has been sent, and whether the communication has halted (Definition~\ref{def:controlled-process}). An adversary $\cB$ then corresponds to a \emph{policy}, i.e., a rule that chooses the next action, here the next message of $\cB$, from the states and actions so far (Definition~\ref{def:mdp}). The term $\FL^b_\gamma(h,k;\cB,\cM,\phi_\cM)$ of $\cB$ is the \emph{value} of this policy, i.e., the limit of the expected rewards $\E[R(X_i)]$ of the controlled process after $i$ steps, where the reward $R$ is given in Definition~\ref{def:controlled-process} (Lemma~\ref{lem:app-value}). The results of~\cite{bertsekas1978stochastic} show that the optimal values over finitely many steps are upper semianalytic and satisfy a dynamic programming equation, and the excess future loss is their limit, which exists since these optimal values are nondecreasing in the number of steps.

\begin{definition}[Controlled Markov process~{\cite[Chapter~8]{bertsekas1978stochastic}}]\label{def:mdp}
Let $\mathcal X$ be a standard Borel space, the \emph{state space}, and let $\mathbf P$ be a kernel from $\mathcal X\times\Univ$ to $\mathcal X$, the \emph{transition kernel}, where $\Univ$ is the set of \emph{actions}. A \emph{policy} is a sequence $\varpi=(\varpi_i)_{i\geq0}$ of universally measurable kernels $\varpi_i$ from $\mathcal X\times(\Univ\times\mathcal X)^i$ to $\Univ$, i.e., the maps $\xi\mapsto\varpi_i(\xi,E)$ are universally measurable for every Borel set $E\subseteq\Univ$. A policy is \emph{Borel} if all its kernels are Borel kernels. For a policy $\varpi$ and a state $x\in\mathcal X$, by the Ionescu-Tulcea theorem for universally measurable kernels~\cite[Proposition~7.45]{bertsekas1978stochastic} (Theorem~\ref{thm:ionescu-tulcea} for Borel policies), there is a unique probability measure $P^\varpi_x$ on $\mathcal X\times(\Univ\times\mathcal X)^{\N}$ such that a random sequence $(X_0,m_1,X_1,m_2,X_2,\ldots)$ with the law $P^\varpi_x$ satisfies $X_0=x$, the action $m_{i+1}$ has the conditional distribution $\varpi_i((X_0,m_1,\ldots,X_i),\cdot)$ given $(X_0,m_1,\ldots,X_i)$, and the state $X_{i+1}$ has the conditional distribution $\mathbf P(X_i,m_{i+1};\cdot)$ given $(X_0,m_1,\ldots,X_i,m_{i+1})$. We call such a sequence the \emph{controlled process} under $\varpi$ started at $x$.
\end{definition}

\begin{definition}[Controlled process of the excess future loss]\label{def:controlled-process}
We define the following objects.
\begin{enumerate}[label=(\alph*)]
    \item \label{it:cp-density} \emph{Densities.} For $x_0,x_1\in\mathcal H^\Delta_\cM$ and $q_0,q_1\in Q_\cM$, let $\alpha_{b'}:=\Ans(x_{b'},(q_{b'},q_{b'});\cM,\phi_\cM)$ for $b'\in\zo$, and let $\bar\alpha(x_0,x_1,q_0,q_1):=\frac12\alpha_0+\frac12\alpha_1$. Let $\tilde\varrho_0(x_0,x_1,q_0,q_1,a)\in[0,2]$ be a measurable function such that $\tilde\varrho_0(x_0,x_1,q_0,q_1,\cdot)$ is a density of $\alpha_0$ with respect to $\bar\alpha(x_0,x_1,q_0,q_1)$; it exists by Lemma~\ref{lem:kernel-operations}~\ref{it:ko-density} with $c=2$, since $\alpha_0\leq2\bar\alpha(x_0,x_1,q_0,q_1)$. Let $D_{\mathrm{eq}}$ be the set of $(x_0,x_1,q_0,q_1)$ with $x_0=x_1$ and $q_0=q_1$. Let $\varrho_0:=1$ on $D_{\mathrm{eq}}\times A_\cM$ and $\varrho_0:=\tilde\varrho_0$ elsewhere, and let $\varrho_1:=2-\varrho_0$.
    \item \label{it:cp-update} \emph{Posterior update.} For $p\in[0,1]$ and $a\in A_\cM$, let
    \[
    \mathrm{upd}(x_0,x_1,p,q_0,q_1,a):=\frac{p\,\varrho_b(x_0,x_1,q_0,q_1,a)}{p\,\varrho_b(x_0,x_1,q_0,q_1,a)+(1-p)\,\varrho_{1-b}(x_0,x_1,q_0,q_1,a)},
    \]
    where $\mathrm{upd}(x_0,x_1,p,q_0,q_1,a):=p$ if the denominator is $0$.
    \item \label{it:cp-pred} \emph{Predictive distribution.} Let $\mathrm{pred}(x_0,x_1,p,q_0,q_1):=p\,\alpha_b+(1-p)\,\alpha_{1-b}$.
    \item \label{it:cp-state} \emph{States.} Let $\mathcal X_{\mathrm{ctrl}}$ be the standard Borel space of tuples $x=(x_0,x_1,w,p,e,\hflag)$ with $x_0,x_1\in\mathcal H^\Delta_\cM$, $w\in\Univ^*$, $p\in[0,1]$, $e\in\zo$ and $\hflag\in\zo$. For a state $x$, we write $p(x)$ and $e(x)$ for its components $p$ and $e$. The component $x_{b'}$ will be the state of $\cM\langle h\rangle$ in world $b'$, $w$ the sequence of accepted messages, $p$ the posterior probability that the secret bit is $b$, $e$ the attack flag, and $\hflag$ the halting flag.
    \item \label{it:cp-kernel} \emph{Transition kernel.} For $x\in\mathcal X_{\mathrm{ctrl}}$ and a message $m\in\Univ$, let $\mathbf P(x,m;\cdot)$ be the distribution of the next state, defined as follows. If $\hflag=1$, the state does not change. If $\hflag=0$ and $w\cdot m$ is not $\phi_\cM$-valid, then $\hflag$ is set to $1$, $e$ is set to $1$ if $m$ is a nondiagonal pair, and the other components do not change. Otherwise, $m=(q_0,q_1)$ is a pair with $q_0,q_1\in Q_\cM$, an answer $a$ is drawn from $\mathrm{pred}(x_0,x_1,p,q_0,q_1)$, and the new state is
    \[
    \bigl(x_0\cdot((q_0,q_0),a),\ x_1\cdot((q_1,q_1),a),\ w\cdot m,\ \mathrm{upd}(x_0,x_1,p,q_0,q_1,a),\ e',\ \hflag'\bigr),
    \]
    where $e':=e$ if $q_0=q_1$ and $e':=1$ otherwise, and $\hflag':=1$ if and only if $a=\varhalt$.
    \item \label{it:cp-init} \emph{Initial state.} For $h\in\mathcal H_{\cM,\phi_\cM}$, let $\bar x(h):=(h,h,\queries(h),\frac12,0,0)$.
    \item \label{it:cp-policy} \emph{Reward and values.} For $p\in[0,1]$, let $r(p):=2((1+\gamma)p-\gamma)_+$, and, for $x\in\mathcal X_{\mathrm{ctrl}}$, let $R(x):=r(p(x))-k\,e(x)$. For a policy $\varpi$ (Definition~\ref{def:mdp}) with the transition kernel $\mathbf P$ and a state $x$, the \emph{$i$-stage value} of $\varpi$ at $x$ is $\val_i(\varpi;x):=\E[R(X_i)]$, where $X_i$ is the $i$-th state of the controlled process under $\varpi$ started at $x$. The \emph{value} of $\varpi$ at $x$ is $\val(\varpi;x):=\lim_{i\to\infty}\val_i(\varpi;x)$, if this limit exists. The \emph{optimal $i$-stage value} at $x$ is $\val_i(x):=\sup_\varpi\val_i(\varpi;x)$, where the supremum is over all policies.
\end{enumerate}
\end{definition}

The function $\mathrm{upd}$ is Bayes' rule: if $p$ is the probability that the secret bit is $b$, then $\mathrm{upd}(\ldots,a)$ is this probability after observing the answer $a$ to $(q_0,q_1)$ (see Step~2 of the proof of Lemma~\ref{lem:app-value}). The predictive distribution is the distribution of this answer. The function $r$ appears because, if a probability measure has the density $2p$ and another one has the density $2(1-p)$ with respect to their average, then the integrand of their hockey-stick divergence in Lemma~\ref{lem:hs-forms} is $(2p-\gamma\cdot2(1-p))_+=r(p)$. Note that $r$ is continuous, that $0\leq r\leq2$, and that $r(\frac12)=(1-\gamma)_+=0$, since $\gamma\geq1$.

\begin{lemma}[The controlled process is well defined]\label{lem:app-cp-defined}
The following hold.
\begin{enumerate}[label=(\roman*)]
    \item\label{it:cpd-density} The set $D_{\mathrm{eq}}$ is Borel, the functions $\varrho_0$ and $\varrho_1$ are measurable and take values in $[0,2]$, and, for every $(x_0,x_1,q_0,q_1)$ and $b'\in\zo$, the function $\varrho_{b'}(x_0,x_1,q_0,q_1,\cdot)$ is a density of $\alpha_{b'}$ with respect to $\bar\alpha(x_0,x_1,q_0,q_1)$.
    \item\label{it:cpd-kernel} The function $\mathrm{upd}$ is Borel, $\mathrm{pred}$ is a kernel, $\mathbf P$ is a kernel from $\mathcal X_{\mathrm{ctrl}}\times\Univ$ to $\mathcal X_{\mathrm{ctrl}}$, and $h\mapsto\bar x(h)$ is Borel.
\end{enumerate}
\end{lemma}

\begin{proof}
For~\ref{it:cpd-density}, the set $D_{\mathrm{eq}}$ is the preimage of the diagonal of $\mathcal H^\Delta_\cM\times\mathcal H^\Delta_\cM$ and the diagonal of $Q_\cM\times Q_\cM$ under the Borel map that rearranges the coordinates. The diagonal $\{(u,u):u\in\mathcal X\}$ of $\mathcal X\times\mathcal X$ is Borel for every standard Borel space $\mathcal X$, by the proof of Lemma~\ref{lem:message-formats}~\ref{it:mf-diagonal}, which only uses a metric that induces a Polish topology. Hence $D_{\mathrm{eq}}$ is Borel, and $\varrho_0$ is measurable by~\ref{it:t-partition}~(b). On $D_{\mathrm{eq}}$, we have $\alpha_0=\alpha_1=\bar\alpha$, so the constant $1$ is a density of $\alpha_0$ with respect to $\bar\alpha$. Hence $\varrho_0(x_0,x_1,q_0,q_1,\cdot)$ is a density of $\alpha_0$ with respect to $\bar\alpha$ for every argument, and it takes values in $[0,2]$. Since $\alpha_0+\alpha_1=2\bar\alpha$, for every measurable set $E$,
\[
\int_{a\in E}\bigl(2-\varrho_0(x_0,x_1,q_0,q_1,a)\bigr)\,\bar\alpha(\dd a)=2\bar\alpha(E)-\alpha_0(E)=\alpha_1(E),
\]
so $\varrho_1=2-\varrho_0$, which takes values in $[0,2]$, is a density of $\alpha_1$ with respect to $\bar\alpha$.

For~\ref{it:cpd-kernel}, $\mathrm{upd}$ is Borel as a quotient of Borel functions with a Borel case distinction~\ref{it:t-partition}. The map $\mathrm{pred}$ is a kernel, since $(x_0,x_1,q_0,q_1)\mapsto\alpha_{b'}$ is a kernel by Lemma~\ref{lem:posterior-kernels}~\ref{it:pk-kernel} (or Lemma~\ref{lem:extconcomp-answers}~\ref{it:eca-kernel}) and~\ref{it:t-kernel}~(b), and so is a convex combination of kernels with coefficients that are Borel functions of the argument. The kernel $\mathbf P$ is given by three Borel cases (Assumption~\ref{as:ver-borel} and~\ref{it:t-coord}), and, in the last case, the new state is a Borel function of $(x,m)$ and a sample from $\mathrm{pred}$, so $\mathbf P$ is a kernel by~\ref{it:t-kernel} and~\ref{it:t-partition}~(c). The map $h\mapsto\bar x(h)$ is Borel by Lemma~\ref{lem:app-histories}~\ref{it:ah-queries}.
\end{proof}

The policies of Definition~\ref{def:mdp} have universally measurable kernels, because the measurable selection theorem (Lemma~\ref{lem:usa}~\ref{it:usa-sup}), on which the results of~\cite{bertsekas1978stochastic} rely, only provides universally measurable choices. Adversaries, however, must satisfy Assumption~\ref{as:im}, i.e., have Borel kernels. The next lemma shows that every policy can be replaced by a Borel policy without changing its controlled process, so that every policy will correspond to an adversary. We use the following result of~\cite{bertsekas1978stochastic}.

\begin{lemma}[Borel versions of universally measurable kernels~{\cite[Lemma~7.28(c)]{bertsekas1978stochastic}}]\label{lem:app-um-kernel}
Let $\mathcal X$ and $\mathcal X'$ be standard Borel spaces, let $q$ be a universally measurable kernel from $\mathcal X$ to $\mathcal X'$, and let $\mu$ be a probability measure on $\mathcal X$. Then there is a Borel kernel $q'$ from $\mathcal X$ to $\mathcal X'$ such that $q'(x,\cdot)=q(x,\cdot)$ for $\mu$-almost every $x$.
\end{lemma}

\begin{lemma}[Borel policies suffice]\label{lem:app-borel-policy}
In the setting of Definition~\ref{def:mdp}, for every policy $\varpi$ and every state $x$, there is a Borel policy $\varpi'$ with $P^{\varpi'}_x=P^\varpi_x$. (In Definition~\ref{def:mdp}, the kernels $\varpi_i$ of a policy are only required to be universally measurable, while the kernels $\varpi'_i$ here are Borel.) In particular, $\val_i(\varpi';x)=\val_i(\varpi;x)$ for every $i$.
\end{lemma}

\begin{proof}
For $i\in\N\cup\{0\}$, let $\mu_i$ be the distribution of $(X_0,m_1,\ldots,X_i)$ under $P^\varpi_x$, and let $\varpi'_i$ be a Borel kernel with $\varpi'_i(\xi,\cdot)=\varpi_i(\xi,\cdot)$ for $\mu_i$-almost every $\xi$ (Lemma~\ref{lem:app-um-kernel}). We show by induction on $i$ that $(X_0,m_1,\ldots,X_i)$ has the distribution $\mu_i$ under both $P^\varpi_x$ and $P^{\varpi'}_x$. For $i=0$, both are $\delta_x$. If this holds for $i$, then, under both measures, $(X_0,m_1,\ldots,X_i,m_{i+1},X_{i+1})$ is distributed as $\xi\sim\mu_i$, followed by $m\sim\varpi_i(\xi,\cdot)$, respectively $m\sim\varpi'_i(\xi,\cdot)$, and then by a sample of $\mathbf P(x_i,m;\cdot)$, where $x_i$ is the last state in $\xi$. Since the two kernels agree for $\mu_i$-almost every $\xi$, these distributions are equal. Hence the two measures agree on all cylinder sets, and they are equal by Lemma~\ref{lem:measure-uniqueness}.
\end{proof}

\begin{lemma}[The excess future loss as an optimal value]\label{lem:app-value}
Let $h\in\mathcal H_{\cM,\phi_\cM}$ be a history that does not end with the answer $\varhalt$. Then the following hold.
\begin{enumerate}[label=(\roman*)]
    \item \label{it:av-policy} For every adversary $\cB$, there is a Borel policy $\varpi^\cB$ such that $\val(\varpi^\cB;\bar x(h))$ exists and equals $\FL^b_\gamma(h,k;\cB,\cM,\phi_\cM)$. Conversely, for every Borel policy $\varpi$, the value $\val(\varpi;\bar x(h))$ exists, and there is an adversary $\cB^\varpi$ with $\FL^b_\gamma(h,k;\cB^\varpi,\cM,\phi_\cM)=\val(\varpi;\bar x(h))$. Hence $\FL^b_\gamma(h,k;\cM,\phi_\cM)$ is the supremum of $\val(\varpi;\bar x(h))$ over all Borel policies $\varpi$.
    \item \label{it:av-dp} For every $i\in\N\cup\{0\}$, the function $\val_i$ is upper semianalytic on $\mathcal X_{\mathrm{ctrl}}$, and, for every $x\in\mathcal X_{\mathrm{ctrl}}$,
    \begin{equation}\label{eq:app-dp}
    \val_{i+1}(x)=\sup_{m\in\Univ}\int_{x'\in\mathcal X_{\mathrm{ctrl}}}\val_i(x')\,\mathbf P(x,m;\dd x')\qquad\text{and}\qquad\val_i(x)\leq\val_{i+1}(x).
    \end{equation}
    Moreover, for every $i$ and every $\eta>0$, there is a policy $\varpi$ with $\val_i(\varpi;x)\geq\val_i(x)-\eta$ for every $x\in\mathcal X_{\mathrm{ctrl}}$.
    \item \label{it:av-limit} $\FL^b_\gamma(h,k;\cM,\phi_\cM)=\sup_i\val_i(\bar x(h))$.
\end{enumerate}
\end{lemma}

\begin{proof}
We first express the term of an adversary through the posterior probability of the secret bit (Step~1), then show that the information in this posterior evolves as the controlled process (Step~2), and use this to relate adversaries and policies (Steps~3--5). Finally, we apply the results of Bertsekas and Shreve~\cite{bertsekas1978stochastic} to finitely many steps (Step~6) and let the number of steps grow (Step~7).

\emph{Step 1: The term of $\cB$ via a random secret bit.} Let $\cB$ be an adversary. Let $\beta$ be a random bit that is uniform on $\zo$, and let $\bar V$ be a random variable whose conditional distribution given $\beta=b'$ is the distribution of $V^{b'}(h;\cB,\cM,\phi_\cM)$, i.e., $\bar V$ is the view of $\cB$ when the secret bit is drawn uniformly. Let $\Pi_\infty:=\Pr[\beta=b\mid\bar V]$, which is a Borel function of $\bar V$ (Section~\ref{sec:measure-theory}). For every measurable set $E$ of views, $\Pr[V^b(h;\cB,\cM,\phi_\cM)\in E]=2\Pr[\bar V\in E,\beta=b]=\E[\mathbf 1_E(\bar V)\,2\Pi_\infty]$, so $2\Pi_\infty$, as a function of $\bar V$, is a density of the law of $V^b(h;\cB,\cM,\phi_\cM)$ with respect to the law of $\bar V$, and, in the same way, $2(1-\Pi_\infty)$ is a density of the law of $V^{1-b}(h;\cB,\cM,\phi_\cM)$. The law of $\bar V$ is the average of these two laws. Hence, by Lemma~\ref{lem:hs-forms},
\[
\HS_\gamma\bigl(V^b(h;\cB,\cM,\phi_\cM)\Vert V^{1-b}(h;\cB,\cM,\phi_\cM)\bigr)=\E\bigl[r(\Pi_\infty)\bigr].
\]
Moreover, $\Pr[\mathrm{Att}^b(h;\cB,\cM,\phi_\cM)=1]=\Pr[\bar V\in N]$ by Lemma~\ref{lem:app-attack} and Lemma~\ref{lem:attack-prob}, since $\Pr[V^{b'}(h;\cB,\cM,\phi_\cM)\in N]$ does not depend on $b'$. Hence
\begin{equation}\label{eq:app-term}
\FL^b_\gamma(h,k;\cB,\cM,\phi_\cM)=\E\bigl[r(\Pi_\infty)\bigr]-k\Pr\bigl[\bar V\in N\bigr].
\end{equation}

\emph{Step 2: The posterior evolves as the controlled process.} By Lemma~\ref{lem:conditional-mechanism}~\ref{it:cm-equivalence} and Lemma~\ref{lem:app-observable}, conditioned on $\beta=b'$, the observable process $O$ of the interaction of $\cB$ with $\V[\phi_\cM\langle\queries(h)\rangle]\circstar\I(b')\circstar\cM\langle h\rangle$ is a Markov chain with kernel $K_{b'}:=K^{\mathrm{obs}}[\cB;\alpha_h,\phi_\cM\langle\queries(h)\rangle,b']$ started at $o_0:=(s_\cB,(\,),0)$, and $\bar V=\Gamma_{\mathrm{obs}}(O)$. Hence, for every $i$, $K_\beta(O_i,\cdot)$ is a regular conditional distribution of $O_{i+1}$ given $(\beta,O_0,\ldots,O_i)$. We write $O_i=(S_i,Y_i,\hflag_i)$, and we let $m_{i+1}$ be the $(i+1)$-st message of $\cB$ and $a_{i+1}$ its answer, if they exist. From $Y_i$, we define the following random variables by Borel functions~\ref{it:t-coord}: for $b'\in\zo$, let $\St^{b'}_i\in\mathcal H^\Delta_\cM$ be $h$ followed by $\mathrm{hist}_{b'}$ of the accepted exchanges of $Y_i$, which is the state of $\cM\langle h\rangle$ after $Y_i$ if the secret bit is $b'$; let $w_i$ be $\queries(h)$ followed by the accepted messages of $Y_i$; let $e_i:=1$ if $Y_i$ contains a nondiagonal pair, and $e_i:=0$ otherwise. Let $\Pi_0:=\frac12$, and, for $i\geq0$, let $\Pi_{i+1}:=\mathrm{upd}(\St^0_i,\St^1_i,\Pi_i,q_0,q_1,a_{i+1})$ if the message $m_{i+1}=(q_0,q_1)$ is accepted, and $\Pi_{i+1}:=\Pi_i$ otherwise. Finally, let $X_i:=(\St^0_i,\St^1_i,w_i,\Pi_i,e_i,\hflag_i)\in\mathcal X_{\mathrm{ctrl}}$, which is a Borel function of $(O_0,\ldots,O_i)$; note that $X_0=\bar x(h)$. Let $C_i:=(O_0,\ldots,O_i,S_{i+1},m_{i+1})$ on $\{\hflag_i=0\}$. We show by induction on $i$:
\begin{enumerate}[label=(\alph*)]
    \item\label{it:av-post} $\Pi_i=\Pr[\beta=b\mid O_0,\ldots,O_i]$ almost surely;
    \item\label{it:av-trans} on $\{\hflag_i=0\}$, $\mathbf P(X_i,m_{i+1};\cdot)$ is the conditional distribution of $X_{i+1}$ given $C_i$; on $\{\hflag_i=1\}$, $X_{i+1}=X_i$.
\end{enumerate}
For $i=0$, \ref{it:av-post} holds since $O_0=o_0$ is constant. Suppose that~\ref{it:av-post} holds for $i$. On $\{\hflag_i=1\}$, all variables stay the same, which shows~\ref{it:av-trans} and~\ref{it:av-post} for $i+1$ on this event. On $\{\hflag_i=0\}$, given $(\beta,O_0,\ldots,O_i)$, the pair $(S_{i+1},m_{i+1})$ is drawn from $\cB(S_i,\lastans(Y_i);\cdot)$, which does not depend on $\beta$. Hence $\Pr[\beta=b\mid C_i]=\Pi_i$. If $m_{i+1}$ is rejected, i.e., $w_i\cdot m_{i+1}$ is not $\phi_\cM$-valid, then $a_{i+1}=\varhalt$ is a function of $C_i$, the posterior does not change, and $X_{i+1}$ is the state given by $\mathbf P$ in this case. If $m_{i+1}=(q_0,q_1)$ is accepted, then, given $(\beta,C_i)$ with $\beta=b'$, the answer $a_{i+1}$ is drawn from $\alpha_h(\mathrm{hist}_{b'}(Y_i),q_{b'})=\Ans(\St^{b'}_i,(q_{b'},q_{b'});\cM,\phi_\cM)$ by the definition of $K_{b'}$. By Bayes' rule with the densities $\varrho_{b'}$ of Lemma~\ref{lem:app-cp-defined}~\ref{it:cpd-density}, the conditional distribution of $a_{i+1}$ given $C_i$ is $\mathrm{pred}(\St^0_i,\St^1_i,\Pi_i,q_0,q_1)$, and $\Pr[\beta=b\mid C_i,a_{i+1}]=\mathrm{upd}(\St^0_i,\St^1_i,\Pi_i,q_0,q_1,a_{i+1})=\Pi_{i+1}$ almost surely. (Bayes' rule here means the following identity, which follows by integrating the densities: for Borel sets $E$ of values of $C_i$ and $F$ of answers, $\Pr[C_i\in E,a_{i+1}\in F,\beta=b]=\E[\mathbf 1_E(C_i)\,\Pi_i\int_F\varrho_b\,\dd\bar\alpha]$ and $\Pr[C_i\in E,a_{i+1}\in F]=\E[\mathbf 1_E(C_i)\int_F(\Pi_i\varrho_b+(1-\Pi_i)\varrho_{1-b})\,\dd\bar\alpha]$, where $\varrho_{b'}$ and $\bar\alpha$ are evaluated at $(\St^0_i,\St^1_i,q_0,q_1)$.) Since $X_{i+1}$ arises from $X_i$, $m_{i+1}$ and $a_{i+1}$ exactly as in the last case of $\mathbf P$, this shows~\ref{it:av-trans}. Since $(O_0,\ldots,O_{i+1})$ and $(C_i,a_{i+1})$ are Borel functions of each other on $\{\hflag_i=0\}$, this also shows~\ref{it:av-post} for $i+1$.

\emph{Step 3: From adversaries to policies.} For $i\in\N\cup\{0\}$, let $\varpi^\cB_i$ be a regular conditional distribution of $m_{i+1}$ given $(X_0,m_1,\ldots,X_i)$ (Theorem~\ref{thm:rcd}), where we set $m_{i+1}:=\mhalt$ if the communication has halted; this is a Borel kernel, so $\varpi^\cB$ is a Borel policy. The sequence $(X_0,m_1,X_1,\ldots)$ starts at $\bar x(h)$, the conditional distribution of $m_{i+1}$ given $(X_0,m_1,\ldots,X_i)$ is $\varpi^\cB_i$ by definition, and, by Step~2~\ref{it:av-trans} and~\ref{it:t-cond}~(a), the conditional distribution of $X_{i+1}$ given $(X_0,m_1,\ldots,X_i,m_{i+1})$, which is a Borel function of $C_i$, is $\mathbf P(X_i,m_{i+1};\cdot)$; on $\{\hflag_i=1\}$, both $\mathbf P$ and the process do not change the state. By the uniqueness in Definition~\ref{def:mdp}, $(X_0,m_1,X_1,\ldots)$ is a controlled process under $\varpi^\cB$ started at $\bar x(h)$.

\emph{Step 4: The value of $\varpi^\cB$.} We have $\val_i(\varpi^\cB;\bar x(h))=\E[r(\Pi_i)]-k\E[e_i]$. By Step~2~\ref{it:av-post}, $\Pi_0,\Pi_1,\ldots$ is a bounded martingale with respect to $O_0,O_1,\ldots$. Since $\bar V=\Gamma_{\mathrm{obs}}(O)$ and $O$ is a Borel function of $\bar V$, the $\sigma$-algebra generated by $\bar V$ is generated by the $\sigma$-algebras generated by $(O_0,\ldots,O_i)$, $i\in\N$. Hence, by the martingale convergence theorem~\cite[Chapter~14]{williams1991probability}, $\Pi_i\to\Pi_\infty$ almost surely, and, by bounded convergence (Lemma~\ref{lem:convergence}), $\E[r(\Pi_i)]\to\E[r(\Pi_\infty)]$, since $r$ is continuous and bounded. Moreover, $e_i$ is nondecreasing in $i$ and converges to $\mathbf 1\{\bar V\in N\}$, so $\E[e_i]\to\Pr[\bar V\in N]$ by monotone convergence. Hence, by~\eqref{eq:app-term}, $\val(\varpi^\cB;\bar x(h))$ exists and equals $\FL^b_\gamma(h,k;\cB,\cM,\phi_\cM)$.

\emph{Step 5: From Borel policies to adversaries.} Let $\varpi$ be a Borel policy. We first show that we may assume that $\varpi$ sends $\mhalt$ at halted states, i.e., that $\varpi_i(\xi,\cdot)=\delta_{\mhalt}$ whenever the last state in $\xi$ has $\hflag=1$. Let $\tilde\varpi$ be the policy with $\tilde\varpi_i(\xi,\cdot):=\delta_{\mhalt}$ if the last state in $\xi$ has $\hflag=1$, and $\tilde\varpi_i(\xi,\cdot):=\varpi_i(\xi,\cdot)$ otherwise, which is a Borel policy by~\ref{it:t-partition}~(c). Let $(X_0,m_1,X_1,\ldots)$ be a controlled process under $\varpi$ started at $\bar x(h)$, and let $\tilde m_{i+1}:=m_{i+1}$ if $X_i$ has $\hflag=0$, and $\tilde m_{i+1}:=\mhalt$ otherwise. Since $\mathbf P$ never leaves a state with $\hflag=1$, on the event that $X_i$ has $\hflag=0$, also $X_0,\ldots,X_{i-1}$ have $\hflag=0$, so $(X_0,\tilde m_1,\ldots,X_i)=(X_0,m_1,\ldots,X_i)$ and $\tilde m_{i+1}=m_{i+1}$ there; on this event, $\tilde m_{i+1}$ has the conditional distribution $\varpi_i=\tilde\varpi_i$, and $X_{i+1}$ has the conditional distribution $\mathbf P(X_i,\tilde m_{i+1};\cdot)$. On the complementary event, $\tilde m_{i+1}=\mhalt$ and $X_{i+1}=X_i$ almost surely, and $\mathbf P(X_i,\mhalt;\cdot)=\delta_{X_i}$. By~\ref{it:t-cond} and the uniqueness in Definition~\ref{def:mdp}, $(X_0,\tilde m_1,X_1,\tilde m_2,\ldots)$ is a controlled process under $\tilde\varpi$, and it has the same states $X_i$. Hence $\val_i(\tilde\varpi;x)=\val_i(\varpi;x)$ for every $i$, and we may replace $\varpi$ by $\tilde\varpi$. For $x\in\mathcal X_{\mathrm{ctrl}}$, $m\in\Univ$ and $a\in\Univ$, let $\mathrm{Upd}(x,m,a)$ be defined as follows, following Definition~\ref{def:controlled-process}~\ref{it:cp-kernel}. If $x$ has $\hflag=1$, then $\mathrm{Upd}(x,m,a):=x$. If $x$ has $\hflag=0$ and $m$ is rejected, then $\mathrm{Upd}(x,m,a)$ is the new state of the rejection case of Definition~\ref{def:controlled-process}~\ref{it:cp-kernel}, which does not depend on $a$. If $x$ has $\hflag=0$ and $m$ is accepted, then $\mathrm{Upd}(x,m,a)$ is the new state of Definition~\ref{def:controlled-process}~\ref{it:cp-kernel} when the drawn answer is $a$, if $a\in A_\cM$, and it is $x$ with the halting flag set to $1$ if $a\notin A_\cM$, which happens with probability $0$, since $\mathrm{pred}$ is concentrated on $A_\cM$. Thus $\mathrm{Upd}$ is defined on all of $\mathcal X_{\mathrm{ctrl}}\times\Univ\times\Univ$ and takes values in $\mathcal X_{\mathrm{ctrl}}$. This is a Borel function by~\ref{it:t-coord} and~\ref{it:t-partition}~(b). Let $\cB^\varpi$ be the randomized adversary whose state is a sequence $(x_0,m_1,x_1,\ldots,x_i,m_{i+1})$, initially $(\bar x(h))$; its view contains these states (Definition~\ref{def:view}). In the initial state, it draws $m_1$ from $\varpi_0(\bar x(h),\cdot)$, moves to $(\bar x(h),m_1)$ and sends $m_1$. In a state $(x_0,m_1,\ldots,x_i,m_{i+1})$, on the answer $a$, it computes $x_{i+1}:=\mathrm{Upd}(x_i,m_{i+1},a)$, draws $m_{i+2}$ from $\varpi_{i+1}((x_0,m_1,\ldots,x_{i+1}),\cdot)$, appends $x_{i+1}$ and $m_{i+2}$ to its state, and sends $m_{i+2}$. Its state space is standard Borel, and its kernel is a Borel kernel by~\ref{it:t-kernel}, so $\cB^\varpi$ satisfies Assumption~\ref{as:im}. In its interaction, the states $x_i$ that it computes are the random variables $X_i$ of Step~2, since $\mathrm{Upd}$ mirrors the definition of $X_{i+1}$ from $(X_i,m_{i+1},a_{i+1})$. As in Step~3, we set $m_{i+1}:=\mhalt$ if the communication has halted. Hence the conditional distribution of $m_{i+1}$ given $(O_0,\ldots,O_i)$ is $\varpi_i((X_0,m_1,\ldots,X_i),\cdot)$: on $\{\hflag_i=0\}$ by the construction of $\cB^\varpi$, and on $\{\hflag_i=1\}$ since then $m_{i+1}=\mhalt$ and $\varpi_i((X_0,m_1,\ldots,X_i),\cdot)=\delta_{\mhalt}$, and, by~\ref{it:t-cond}~(a), so is its conditional distribution given $(X_0,m_1,\ldots,X_i)$. As in Step~3, $(X_0,m_1,X_1,\ldots)$ is then a controlled process under $\varpi$ started at $\bar x(h)$, and, as in Step~4, $\val(\varpi;\bar x(h))$ exists and equals $\FL^b_\gamma(h,k;\cB^\varpi,\cM,\phi_\cM)$.

Steps~3--5 prove~\ref{it:av-policy}: by Step~4, $\FL^b_\gamma(h,k;\cM,\phi_\cM)=\sup_\cB\FL^b_\gamma(h,k;\cB,\cM,\phi_\cM)$ is at most the supremum of $\val(\varpi;\bar x(h))$ over Borel policies, and by Step~5 it is at least this supremum.

\emph{Step 6: Finitely many steps.} Let $\tilde g(x,m):=\int(R(x')-R(x))\,\mathbf P(x,m;\dd x')$, which is a bounded Borel function by Lemma~\ref{lem:kernel-operations}~\ref{it:ko-integral}. For every policy, $\val_i(\varpi;x)=R(x)+\E[\sum_{i'<i}\tilde g(X_{i'},m_{i'+1})]$, since the sum telescopes in expectation. Hence $\val_0=R$, and $\val_i-R$ is the optimal value of the $i$-stage problem with the Borel state space $\mathcal X_{\mathrm{ctrl}}$, the Borel action space $\Univ$, the Borel transition kernel $\mathbf P$ and the bounded Borel rewards $\tilde g(x,m)$ per stage. By~\cite[Propositions~8.2 and~8.3]{bertsekas1978stochastic}, applied to the costs $-\tilde g$ (see also Lemma~\ref{lem:usa}), $\val_i-R$, and hence $\val_i$, is upper semianalytic, the first equation of~\eqref{eq:app-dp} holds, and, for every $\eta>0$, there is a policy whose $i$-stage value is at least $\val_i(x)-\eta$ for every $x$. Sending $\mhalt$, which is not a pair and hence is rejected by every verification function, halts the process without changing $p$ and $e$, i.e., $\mathbf P(x,\mhalt;\cdot)$ is concentrated on states $x'$ with $R(x')=R(x)$. Hence $\val_1\geq\val_0$, and, by induction using the first equation of~\eqref{eq:app-dp}, $\val_i\leq\val_{i+1}$ for every $i$. This proves~\ref{it:av-dp}.

\emph{Step 7: Infinitely many steps.} For every Borel policy $\varpi$ and every $i$, we have $\val_i(\varpi;\bar x(h))\leq\val_i(\bar x(h))\leq\sup_{i'}\val_{i'}(\bar x(h))$, so $\val(\varpi;\bar x(h))\leq\sup_{i'}\val_{i'}(\bar x(h))$, and, by~\ref{it:av-policy}, $\FL^b_\gamma(h,k;\cM,\phi_\cM)\leq\sup_i\val_i(\bar x(h))$. Conversely, let $i\in\N\cup\{0\}$ and $\eta>0$. By~\ref{it:av-dp} and Lemma~\ref{lem:app-borel-policy}, there is a Borel policy $\varpi$ with $\val_i(\varpi;\bar x(h))\geq\val_i(\bar x(h))-\eta$. Let $\varpi'$ be the Borel policy that follows $\varpi$ for the first $i$ actions and then always sends $\mhalt$. Its first $i$ states have the same distribution as those of $\varpi$, and afterwards its state does not change $R$, so $\val(\varpi';\bar x(h))=\val_i(\varpi;\bar x(h))\geq\val_i(\bar x(h))-\eta$. By~\ref{it:av-policy}, $\FL^b_\gamma(h,k;\cM,\phi_\cM)\geq\val_i(\bar x(h))-\eta$. Since $i$ and $\eta$ are arbitrary, this proves~\ref{it:av-limit}.
\end{proof}

\begin{lemma}[Measurability of excess future losses]\label{lem:app-excess-measurable}
The following hold.
\begin{enumerate}[label=(\roman*)]
    \item \label{it:aem-um} For every $k\in[0,1]$, the function $h\mapsto\FL^b_\gamma(h,k;\cM,\phi_\cM)$ is upper semianalytic, and hence universally measurable, on $\mathcal H_{\cM,\phi_\cM}$.
    \item \label{it:aem-joint} The function $(h,k)\mapsto\FL^b_\gamma(h,k;\cM,\phi_\cM)$ is measurable with respect to the product of the $\sigma$-algebra of universally measurable subsets of $\mathcal H_{\cM,\phi_\cM}$ and the Borel $\sigma$-algebra of $[0,1]$.
    \item \label{it:aem-answer} Let $h\in\mathcal H_{\cM,\phi_\cM}$ be a history that does not end with the answer $\varhalt$, and let $(q,q)$ be a diagonal pair that is $\phi_\cM$-admissible after $h$. Then the function $(a,k)\mapsto\FL^b_\gamma(h\cdot((q,q),a),k;\cM,\phi_\cM)$ on $A_\cM\times[0,1]$ is measurable with respect to the product of the $\sigma$-algebra of universally measurable subsets of $A_\cM$ and the Borel $\sigma$-algebra of $[0,1]$. In particular, for every $k$, it is a universally measurable function of $a\in A_\cM$.
\end{enumerate}
\end{lemma}

The answer space $A_\cM$ is a standard Borel space, but the function in~\ref{it:aem-answer} is in general only universally measurable in $a$, not Borel, since it is a supremum over all adversaries. This is why the product $\sigma$-algebras in~\ref{it:aem-joint} and~\ref{it:aem-answer} contain the universally measurable sets of histories or answers.

\begin{proof}
For~\ref{it:aem-um}, by Lemma~\ref{lem:app-value}~\ref{it:av-limit}, $\FL^b_\gamma(h,k;\cM,\phi_\cM)=\sup_i\val_i(\bar x(h))$ for every history $h$ that does not end with $\varhalt$, where every $\val_i$ is upper semianalytic by Lemma~\ref{lem:app-value}~\ref{it:av-dp} and $h\mapsto\bar x(h)$ is Borel (Lemma~\ref{lem:app-cp-defined}). Hence the claim follows from Lemma~\ref{lem:usa}~\ref{it:usa-basic} on this set. On the Borel set of histories that end with $\varhalt$ (Lemma~\ref{lem:app-histories}~\ref{it:ah-halt}), the function is $0$.

For~\ref{it:aem-joint}, for $N'\in\N$, let $g_{N'}(h,k):=\FL^b_\gamma(h,\lceil N'k\rceil/N';\cM,\phi_\cM)$. The interval $[0,1]$ is the union of finitely many Borel sets on which $\lceil N'k\rceil$ is constant, and, on each of them, $g_{N'}$ is a universally measurable function of $h$ by~\ref{it:aem-um}. Hence $g_{N'}$ is measurable with respect to the product $\sigma$-algebra. Since $k\mapsto\FL^b_\gamma(h,k;\cM,\phi_\cM)$ is continuous by Lemma~\ref{lem:excess-stop-loss} and $\lceil N'k\rceil/N'\to k$, the functions $g_{N'}$ converge pointwise to $(h,k)\mapsto\FL^b_\gamma(h,k;\cM,\phi_\cM)$ as $N'\to\infty$. Hence this function is measurable with respect to the product $\sigma$-algebra.

For~\ref{it:aem-answer}, the map $a\mapsto h\cdot((q,q),a)$ is a Borel map from $A_\cM$ to $\mathcal H_{\cM,\phi_\cM}$, since $h\cdot((q,q),a)$ is a history for every answer $a$. An upper semianalytic function composed with a Borel function is upper semianalytic (Lemma~\ref{lem:usa}~\ref{it:usa-basic}), so the proof of~\ref{it:aem-um} and~\ref{it:aem-joint} applies with $a$ in place of $h$.
\end{proof}

\begin{lemma}[Bellman inequality by dynamic programming]\label{lem:app-bellman}
Let $h\in\mathcal H_{\cM,\phi_\cM}$ be a history that does not end with the answer $\varhalt$, let $(q,q)$ be a diagonal pair that is $\phi_\cM$-admissible after $h$, and let $k\in[0,1]$. For $a\in A_\cM$, write $h_a:=h\cdot((q,q),a)$, and let $\nu:=\Ans(h,(q,q);\cM,\phi_\cM)$. Then
\[
\int_{a\in A_\cM}\FL^b_\gamma(h_a,k;\cM,\phi_\cM)\,\nu(\dd a)\leq\FL^b_\gamma(h,k;\cM,\phi_\cM).
\]
\end{lemma}

\begin{proof}
The integrand is a universally measurable function of $a$ by Lemma~\ref{lem:app-excess-measurable}~\ref{it:aem-answer}, so the integral is well defined (Lemma~\ref{lem:universally-measurable}). We use the controlled process of Definition~\ref{def:controlled-process} and consider the action $(q,q)$ at the state $\bar x(h)$. Since $(q,q)$ is $\phi_\cM$-admissible after $h$, the sequence $\queries(h)\cdot(q,q)$ is $\phi_\cM$-valid, so the answer $a$ is drawn from $\mathrm{pred}(h,h,\frac12,q,q)=\nu$. Since both histories in $\bar x(h)$ are $h$ and both components of $(q,q)$ are $q$, we have $\varrho_0=\varrho_1=1$ by the choice in Definition~\ref{def:controlled-process}~\ref{it:cp-density}, so the posterior stays $\frac12$, and $e$ stays $0$, since $(q,q)$ is diagonal. Hence the next state is $\bar x(h_a)$ if $a\neq\varhalt$, and the state $(h_a,h_a,\queries(h_a),\frac12,0,1)$ if $a=\varhalt$. At the latter state, the process does not change, so its optimal $i$-stage value is $R=r(\frac12)=0$ for every $i$. By~\eqref{eq:app-dp}, for every $i\in\N\cup\{0\}$,
\[
\val_{i+1}(\bar x(h))\geq\int_{x'}\val_i(x')\,\mathbf P\bigl(\bar x(h),(q,q);\dd x'\bigr)=\int_{a\in A_\cM\setminus\{\varhalt\}}\val_i\bigl(\bar x(h_a)\bigr)\,\nu(\dd a).
\]
For every $a\in A_\cM\setminus\{\varhalt\}$, the history $h_a$ does not end with $\varhalt$, so, by Lemma~\ref{lem:app-value}~\ref{it:av-dp} and~\ref{it:av-limit}, the values $\val_i(\bar x(h_a))$ are nondecreasing in $i$ and converge to $\FL^b_\gamma(h_a,k;\cM,\phi_\cM)$. Moreover, they are at least $-1$, since $r\geq0$ and $k\,e\leq1$. Hence, by monotone convergence (Lemma~\ref{lem:convergence}), applied to $\val_i(\bar x(h_a))+1$, and by Lemma~\ref{lem:app-value}~\ref{it:av-limit} for $h$,
\[
\FL^b_\gamma(h,k;\cM,\phi_\cM)=\sup_i\val_{i+1}(\bar x(h))\geq\int_{a\in A_\cM\setminus\{\varhalt\}}\FL^b_\gamma(h_a,k;\cM,\phi_\cM)\,\nu(\dd a).
\]
Finally, $\FL^b_\gamma(h_a,k;\cM,\phi_\cM)=0$ for $a=\varhalt$, since $h_a$ then ends with $\varhalt$. This proves the claim.
\end{proof}

\subsection{Randomized excess future loss}\label{subsec:app-stop-loss}
We recall two notions from real analysis. A function $g:I\to\R$ on an interval $I$ is \emph{right-continuous} at $k\in I$ if $g(k')\to g(k)$ as $k'\downarrow k$, i.e., as $k'$ tends to $k$ from above. Its \emph{right derivative} at $k$ is $\partial^+g(k):=\lim_{\epsilon\downarrow0}(g(k+\epsilon)-g(k))/\epsilon$, if this limit exists.

\begin{lemma*}[Restatement of Lemma~\ref{lem:stop-loss-char}]
Let $g:[0,1]\to[0,1]$ be a convex, nonincreasing and $1$-Lipschitz function with $g(1)=0$. Then $g$ is a stop-loss function. More precisely, let $\omega_g$ be the probability distribution on $[0,1]$ whose cumulative distribution function is $k\mapsto1+\partial^+g(k)$ for $k\in[0,1)$ and $1$ at $k=1$, where $\partial^+g$ denotes the right derivative of $g$. Then $g=g_{\omega_g}$, and $\omega_g$ is the only probability distribution $\omega$ on $[0,1]$ with $g=g_\omega$. In particular, $\E_{W\sim\omega_g}[W]=g(0)$.
\end{lemma*}

\begin{proof}
We first show that the right derivative of $g$ exists and has the properties of a cumulative distribution function (Step~1), then that $g$ is the integral of its right derivative (Step~2), and finally the claims (Steps~3 and~4).

\emph{Step 1: Properties of $\partial^+g$.} For $k\in[0,1)$ and $\epsilon\in(0,1-k]$, let $\sigma_k(\epsilon):=(g(k+\epsilon)-g(k))/\epsilon$ be the slope of $g$ between $k$ and $k+\epsilon$. Since $g$ is convex, slopes of $g$ are nondecreasing in both endpoints: for $u<v<w$ in $[0,1]$, the slope between $u$ and $v$ is at most the slope between $u$ and $w$, which is at most the slope between $v$ and $w$ (see Case~2 in the proof of Lemma~\ref{lem:fdp-hs} in Appendix~\ref{app:missing-prelim}). Hence $\sigma_k(\epsilon)$ is nondecreasing in $\epsilon$, and, since $g$ is $1$-Lipschitz, $\sigma_k(\epsilon)\geq-1$. Hence the limit $\partial^+g(k)=\lim_{\epsilon\downarrow0}\sigma_k(\epsilon)=\inf_\epsilon\sigma_k(\epsilon)$ exists, and $\partial^+g(k)\in[-1,0]$, since $g$ is nonincreasing. For $k<k'<1$ and small $\epsilon>0$, the slope between $k$ and $k+\epsilon$ is at most the slope between $k'$ and $k'+\epsilon$, so $\partial^+g(k)\leq\partial^+g(k')$, i.e., the right derivative is nondecreasing. It is also right-continuous: let $k\in[0,1)$ and $k_n\downarrow k$. Then $\partial^+g(k_n)$ is nonincreasing in $n$ and at least $\partial^+g(k)$, so it converges to some $L\geq\partial^+g(k)$. For every fixed $\epsilon\in(0,1-k)$ and $n$ large enough, $\partial^+g(k_n)\leq\sigma_{k_n}(\epsilon)$, which converges to $\sigma_k(\epsilon)$ as $n\to\infty$, since $g$ is continuous. Hence $L\leq\sigma_k(\epsilon)$ for every $\epsilon$, and $L\leq\partial^+g(k)$. Hence the function $F$ on $[0,\infty)$ that equals $1+\partial^+g(k)$ for $k\in[0,1)$ and $1$ for $k\geq1$ is nondecreasing, right-continuous and takes values in $[0,1]$. By Lemma~\ref{lem:cdf}, it is the cumulative distribution function of a unique probability distribution $\omega_g$ on $[0,\infty]$, which is concentrated on $[0,1]$, since $F(1)=1$.

\emph{Step 2: $g$ is the integral of $\partial^+g$.} Let $0\leq k<k'\leq1$, and let $k=s_0<s_1<\cdots<s_N=k'$ be a partition of $[k,k']$ into intervals of length $(k'-k)/N$. Let $\partial^+g(1):=0$; then $\partial^+g$ is nondecreasing on $[0,1]$. By the monotonicity of slopes in Step~1, for every $l<N$, the slope of $g$ between $s_l$ and $s_{l+1}$ is at least $\partial^+g(s_l)$, and it is at most $\partial^+g(s_{l+1})$: for $s_{l+1}<1$, it is at most the slope between $s_{l+1}$ and $s_{l+1}+\epsilon$ for every small $\epsilon>0$, and for $s_{l+1}=1$, it is at most $0$, since $g$ is nonincreasing. Multiplying by $s_{l+1}-s_l$ and summing over $l$, $g(k')-g(k)$ lies between the lower and upper Riemann sums $\sum_{l<N}\partial^+g(s_l)(s_{l+1}-s_l)$ and $\sum_{l<N}\partial^+g(s_{l+1})(s_{l+1}-s_l)$ of the nondecreasing function $\partial^+g$. The difference of these sums is at most $(\partial^+g(s_N)-\partial^+g(s_0))(k'-k)/N\to0$ as $N\to\infty$. Since a monotone function is Riemann integrable, and its Riemann integral equals its Lebesgue integral, we get
\begin{equation}\label{eq:sl-ftc}
g(k')-g(k)=\int_{s\in[k,k']}\partial^+g(s)\,\dd s.
\end{equation}

\emph{Step 3: $g=g_{\omega_g}$.} Let $W\sim\omega_g$ and $k\in[0,1]$. Since $W\in[0,1]$, we have $(W-k)_+=\int_{s\in[k,1]}\mathbf 1\{W>s\}\,\dd s$, and, by Fubini's theorem (Lemma~\ref{lem:joint-integral}), $\Pr[W>s]=1-F(s)=-\partial^+g(s)$ for $s\in[0,1)$, and~\eqref{eq:sl-ftc} with $k'=1$,
\[
g_{\omega_g}(k)=\E\bigl[(W-k)_+\bigr]=\int_{s\in[k,1]}\Pr[W>s]\,\dd s=-\int_{s\in[k,1]}\partial^+g(s)\,\dd s=g(k)-g(1)=g(k).
\]

\emph{Step 4: Uniqueness.} Let $\omega$ be a probability distribution on $[0,1]$ with $g=g_\omega$, and let $W\sim\omega$. For $k\in[0,1)$ and $\epsilon>0$, the random variable $((W-k-\epsilon)_+-(W-k)_+)/\epsilon$ takes values in $[-1,0]$ and converges to $-\mathbf 1\{W>k\}$ as $\epsilon\downarrow0$. Hence, by dominated convergence (Lemma~\ref{lem:convergence}), $\partial^+g(k)=\partial^+g_\omega(k)=-\Pr[W>k]$. Hence the cumulative distribution function of $\omega$ is $1+\partial^+g$ on $[0,1)$, i.e., $\omega=\omega_g$ by the uniqueness in Lemma~\ref{lem:cdf}. Finally, $\E_{W\sim\omega_g}[W]=g_{\omega_g}(0)=g(0)$, since $W\geq0$.
\end{proof}

Conversely, for every probability distribution $\omega$ on $[0,1]$, the stop-loss transform $g_\omega$ is convex, nonincreasing and $1$-Lipschitz, and $g_\omega(1)=0$, because $k\mapsto(w-k)_+$ has these properties for every $w\in[0,1]$. Hence the stop-loss functions are exactly the functions in Lemma~\ref{lem:stop-loss-char}.

\subsection{Designing a supermartingale}\label{subsec:app-upb}
In this subsection, we use that the created mechanisms are $\cM_1,\ldots,\cM_n$ (Condition~\ref{it:phi-fixed-iii} of Definition~\ref{def:ver-func-parallel-fixed-mechs}). The functions $\upb^b_\gamma$ and $\hat\upb^b_\gamma$ are only universally measurable, so $\upb^b_\gamma(D^b)$ and $\hat\upb^b_\gamma(H^b_t)$ need not be measurable functions on the probability space of $V^b$. They are measurable on its completion, which we recall now.

\paragraph{Completion of a probability space.} Let $(\Omega,\mathcal F,\Pr)$ be a probability space. Its \emph{completion} is the probability space $(\Omega,\overline{\mathcal F},\overline\Pr)$, where $\overline{\mathcal F}$ consists of the sets $A\subseteq\Omega$ for which there are $A_1,A_2\in\mathcal F$ with $A_1\subseteq A\subseteq A_2$ and $\Pr[A_2\setminus A_1]=0$, and $\overline\Pr[A]:=\Pr[A_1]$. This is a $\sigma$-algebra containing $\mathcal F$, and $\overline\Pr$ is a probability measure that extends $\Pr$; this is the same construction as the completion of a $\sigma$-algebra in Section~\ref{sec:measure-theory}. Since $\overline\Pr$ extends $\Pr$, random variables on $(\Omega,\mathcal F,\Pr)$ are also random variables on the completion, with the same distributions and expectations.

\begin{lemma}[Universally measurable functions of random variables]\label{lem:app-um-rv}
Let $X$ be a random variable on a probability space $(\Omega,\mathcal F,\Pr)$ with values in a standard Borel space $\mathcal X$, and let $g:\mathcal X\to[-\infty,\infty]$ be universally measurable. Then $g(X)$ is a random variable on the completion of $(\Omega,\mathcal F,\Pr)$. If $g$ is bounded, then $\E[g(X)]=\int g\,\dd\Law(X)$, and $g(X)=\tilde g(X)$ almost surely for a Borel function $\tilde g$.
\end{lemma}

\begin{proof}
Let $B\subseteq[-\infty,\infty]$ be Borel. The set $g^{-1}(B)$ is universally measurable, so there are Borel sets $A_1\subseteq g^{-1}(B)\subseteq A_2$ with $\Law(X)(A_2\setminus A_1)=0$. Then $X^{-1}(A_1)\subseteq(g\circ X)^{-1}(B)\subseteq X^{-1}(A_2)$ and $\Pr[X\in A_2\setminus A_1]=0$, so $(g\circ X)^{-1}(B)$ is in the completion. By Lemma~\ref{lem:universally-measurable}, there is a Borel function $\tilde g$ with $g=\tilde g$ outside a $\Law(X)$-null set, so $g(X)=\tilde g(X)$ almost surely, and $\E[g(X)]=\E[\tilde g(X)]=\int\tilde g\,\dd\Law(X)=\int g\,\dd\Law(X)$.
\end{proof}

\begin{lemma}[Measurability of $\upb^b_\gamma$ and $\hat\upb^b_\gamma$]\label{lem:app-upb-measurable}
The following hold.
\begin{enumerate}[label=(\roman*)]
    \item \label{it:au-space} The truncated histories $H^b_0,H^b_1,\ldots$ and the diagonal part $D^b$ are random variables on the probability space on which the view $V^b$ is defined (Lemma~\ref{lem:view-well-defined}). We work with the completion of this probability space. Then $\upb^b_\gamma(D^b)$, $\upb^b_\gamma(H^b_t)$ and $\hat\upb^b_\gamma(H^b_t)$, $t\in\N\cup\{0\}$, are random variables on this completed probability space. In particular, the expectations in Corollary~\ref{cor:hs-largest-fl} and in Subsection~\ref{subsec:fixed-proof} are well defined.
    \item \label{it:au-u} The function $\upb^b_\gamma$ is universally measurable on the union of $\mathcal H_\phi$ and the set of infinite sequences of accepted diagonal pairs, each followed by its answer.
    \item \label{it:au-hat} The function $\hat\upb^b_\gamma$ is universally measurable on $\mathcal H_\phi$.
    \item \label{it:au-condexp} For every $t\in\N\cup\{0\}$, almost surely,
    \[
    \E\bigl[\hat\upb^b_\gamma(H^b_{t+1})\bigm|H^b_0,\ldots,H^b_t\bigr]=\int_{h''\in\mathcal H_\phi}\hat\upb^b_\gamma(h'')\,\Trans(H^b_t,\dd h''),
    \]
    where $\Trans$ is the kernel of Lemma~\ref{lem:app-transition-kernel}.
    \item \label{it:au-mono} Let $h\in\mathcal H_\phi$, $1\leq j\leq n$, and $(q,q)$ a diagonal pair that is $\phi_{\cM_j}$-admissible after $\pi_{\cM_j}(h)$, where $\pi_{\cM_j}(h)$ does not end with the answer $\varhalt$. Then the function $(a,k)\mapsto\FL^b_\gamma(\pi_{\cM_j}(h)\cdot((q,q),a),k;\cM_j,\phi_{\cM_j})$ is measurable with respect to the product of the $\sigma$-algebra of universally measurable sets of answers and the Borel $\sigma$-algebra of $[0,1]$. Hence, for every probability distribution $\nu$ on answers and every probability distribution $\omega$ on $[0,1]$, Fubini's theorem (Lemma~\ref{lem:joint-integral}) applies to this function and the product of $\nu$, extended to the universally measurable sets, and $\omega$. In particular, it applies in the proof of Lemma~\ref{lem:hat-upb-super}, with $\nu=\Ans(\pi_{\cM_j}(h),(q,q);\cM_j,\phi_{\cM_j})$ and $\omega$ the distribution of $\overline W$.
\end{enumerate}
\end{lemma}

\begin{proof}
For~\ref{it:au-space}, by Lemma~\ref{lem:app-tau-measurable}, each $H^b_t$ and $D^b$ is a Borel function of $V^b$, and hence a random variable on the probability space of $V^b$. Hence~\ref{it:au-space} follows from~\ref{it:au-u},~\ref{it:au-hat} and Lemma~\ref{lem:app-um-rv}.

For~\ref{it:au-u}, consider the Borel sets $\{h\in\mathcal H_\phi:n(h)=n'\}$, $0\leq n'\leq n$ (Lemma~\ref{lem:app-created}~\ref{it:ac-borel}), which cover $\mathcal H_\phi$. On each of them, $\mechs(h)$ consists of $\cM_1,\ldots,\cM_{n'}$, so $\upb^b_\gamma$ is the maximum of the functions $h\mapsto\FL^b_\gamma(\pi_{\cM_j}(h);\cM_j,\phi_{\cM_j})$, $j\leq n'$. These functions are universally measurable, since $h\mapsto\FL^b_\gamma(h',0;\cM_j,\phi_{\cM_j})$ is universally measurable (Lemma~\ref{lem:app-excess-measurable}~\ref{it:aem-um} and Lemma~\ref{lem:excess-basic}~\ref{it:eb-zero}) and $h\mapsto\pi_{\cM_j}(h)$ is Borel (Lemma~\ref{lem:app-created}~\ref{it:ac-fixed}), and a composition of universally measurable functions is universally measurable (Lemma~\ref{lem:universally-measurable}). A maximum of finitely many universally measurable functions is universally measurable, and, by~\ref{it:t-partition}, so is $\upb^b_\gamma$ on $\mathcal H_\phi$. On the Borel set of infinite sequences, $\upb^b_\gamma=0$.

For~\ref{it:au-hat}, for $h\in\mathcal H_\phi$ and $1\leq j\leq n$, let $g^h_j(k):=\FL^b_\gamma(\pi_{\cM_j}(h),k;\cM_j,\phi_{\cM_j})$. By Definition~\ref{def:randomized-excess} and Lemma~\ref{lem:stop-loss-char}, the cumulative distribution function of $W^b_\gamma(\pi_{\cM_j}(h);\cM_j,\phi_{\cM_j})$ is $k\mapsto1+\partial^+g^h_j(k)$ on $[0,1)$. The random variables in Definition~\ref{def:hat-upb} are independent, so the cumulative distribution function of their maximum is the product of their cumulative distribution functions, and the expectation of a random variable with values in $[0,1]$ is the integral of its tail probabilities. Hence
\[
\hat\upb^b_\gamma(h)=\int_{k\in[0,1]}\Bigl(1-\prod_{j=1}^n\bigl(1+\partial^+g^h_j(k)\bigr)\Bigr)\,\dd k.
\]
The function $(h,k)\mapsto g^h_j(k)$ is measurable with respect to the product of the $\sigma$-algebra $\mathcal U_\phi$ of universally measurable subsets of $\mathcal H_\phi$ and the Borel $\sigma$-algebra of $[0,1]$. Indeed, it is the function of Lemma~\ref{lem:app-excess-measurable}~\ref{it:aem-joint} composed with $(h,k)\mapsto(\pi_{\cM_j}(h),k)$, and the preimage of a generating set $A\times B$ of the product $\sigma$-algebra, with $A$ universally measurable and $B$ Borel, is $\pi_{\cM_j}^{-1}(A)\times B$, where $\pi_{\cM_j}^{-1}(A)$ is universally measurable, since $\mathbf 1_A\circ\pi_{\cM_j}$ is universally measurable (Lemma~\ref{lem:universally-measurable}). Hence also $\partial^+g^h_j(k)=\lim_{N'\to\infty}N'(g^h_j(k+1/N')-g^h_j(k))$ is measurable with respect to this product $\sigma$-algebra, where we extend $g^h_j$ by $0$ to $(1,\infty)$. Thus the integrand is bounded and measurable with respect to this product $\sigma$-algebra, and $\hat\upb^b_\gamma$ is $\mathcal U_\phi$-measurable, i.e., universally measurable, by Fubini's theorem (Lemma~\ref{lem:joint-integral}), applied on the measurable space $(\mathcal H_\phi,\mathcal U_\phi)$ with the constant kernel given by the Lebesgue measure on $[0,1]$.

For~\ref{it:au-condexp}, let $\mu_{t+1}$ be the law of $H^b_{t+1}$. By Lemma~\ref{lem:universally-measurable}, there is a Borel function $\tilde\upb$ that agrees with $\hat\upb^b_\gamma$ outside a $\mu_{t+1}$-null set, and hence outside a Borel $\mu_{t+1}$-null set $N''$, since every null set of the completion is contained in a Borel null set. Hence $\hat\upb^b_\gamma(H^b_{t+1})=\tilde\upb(H^b_{t+1})$ almost surely, and the two random variables have the same conditional expectation given $H^b_0,\ldots,H^b_t$. By Lemma~\ref{lem:app-transition-kernel} and the relation between conditional expectations and regular conditional distributions (Section~\ref{sec:measure-theory}),
\[
\E\bigl[\tilde\upb(H^b_{t+1})\bigm|H^b_0,\ldots,H^b_t\bigr]=\int_{h''\in\mathcal H_\phi}\tilde\upb(h'')\,\Trans(H^b_t,\dd h'')\qquad\text{almost surely.}
\]
Moreover, $\int\Trans(h,N'')\,\Law(H^b_t)(\dd h)=\mu_{t+1}(N'')=0$, again by Lemma~\ref{lem:app-transition-kernel}. Hence, for $\Law(H^b_t)$-almost every $h$, the set $N''$ is a $\Trans(h,\cdot)$-null set, and $\int\tilde\upb(h'')\,\Trans(h,\dd h'')=\int\hat\upb^b_\gamma(h'')\,\Trans(h,\dd h'')$, where the right-hand side is well defined since $\hat\upb^b_\gamma$ is universally measurable and bounded.

For~\ref{it:au-mono}, the measurability is Lemma~\ref{lem:app-excess-measurable}~\ref{it:aem-answer}, applied to $\cM_j$, $\phi_{\cM_j}$ and the history $\pi_{\cM_j}(h)$. Every probability distribution $\nu$ on answers extends uniquely to the universally measurable sets, and Fubini's theorem holds for the product of the two resulting probability spaces.
\end{proof}
\section{Missing Proofs of Section~\ref{sec:parallel-adaptive}}\label{app:parallel-adaptive}
In this appendix, we prove Lemmas~\ref{lem:restrict-ver} and~\ref{lem:hsv-orig}, we show that the verification functions of Section~\ref{sec:parallel-adaptive} are measurable, and we prove the measure-theoretic statements used in Section~\ref{sec:parallel-adaptive}. We use the recurring arguments~\ref{it:t-preimage}--\ref{it:t-limit} of Appendix~\ref{subsec:app-techniques}.

\subsection{Comparing two compositions}\label{subsec:app-ad-compare}
Both Lemma~\ref{lem:restrict-ver} and Lemma~\ref{lem:hsv-orig} say that, if one composition is $f$-DP, then so is another one. We prove both in the same way: for every deterministic adversary $\cA$ for the second composition, we construct an adversary $\cA'$ for the first composition and a Borel function $G$ that does not depend on the secret bit, such that the view of $\cA$ is distributed as $G$ applied to the view of $\cA'$, for both values of the secret bit. Then the following consequence of Lemmas~\ref{lem:fdp-hs} and~\ref{lem:hs-post} shows that $\cA$ cannot distinguish the two worlds better than $\cA'$. Let $X^0$ and $X^1$ be random variables, and let $Y^{b'}=G(X^{b'})$ for both $b'\in\zo$ and a measurable function $G$. Then $\HS_\gamma(Y^1\Vert Y^0)\leq\HS_\gamma(X^1\Vert X^0)\leq\hsc{T(X^0,X^1)}(\gamma)$ for every $\gamma>0$, by Lemma~\ref{lem:hs-post} and Lemma~\ref{lem:fdp-hs} applied with $f=T(X^0,X^1)$. Hence, by Lemma~\ref{lem:fdp-hs} again,
\begin{equation}\label{eq:app-ad-post}
T(Y^0,Y^1)\geq T(X^0,X^1).
\end{equation}
In both proofs, the distribution of the view of $\cA$ is described by Corollary~\ref{cor:app-transcript}, i.e., by the Markov chain of its transcripts.

\begin{lemma*}[Restatement of Lemma~\ref{lem:restrict-ver}]
Let $\phi$ and $\phi'$ be verification functions for $\extconcomp$ that reject every sequence that is not suitable, such that every $\phi$-valid sequence is $\phi'$-valid, and let $f$ be a tradeoff function. If the $\phi'$-concurrent composition of CMs is $f$-DP, then so is the $\phi$-concurrent composition of CMs.
\end{lemma*}

\begin{proof}
By Lemma~\ref{lem:deterministic-suffice}, it suffices to show that $T(V^0,V^1)\geq f$ for every deterministic adversary $\cA$, where $V^{b'}:=\View(\cA,\V[\phi]\circstar\I(b')\circstar\extconcomp)$. Since $\cA$ is deterministic, $V^{b'}$ is its transcript (Remark~\ref{rem:deterministic-view}). Let $\mathsf{Val}_\phi$ be the Borel set of $\phi$-valid sequences (Assumption~\ref{as:ver-borel}).

\emph{The adversary $\cA'$.} The adversary $\cA'$ behaves as $\cA$, except that it replaces every message of $\cA$ that $\phi$ would reject by the message $\mhalt$, which every verification function rejects. Formally, for $y\in\mathcal Y$, let $\chi'(y):=\nextQ_\cA(y)$ if $\msgs(y)\cdot\nextQ_\cA(y)\in\mathsf{Val}_\phi$, and $\chi'(y):=\mhalt$ otherwise, and let $\chi'(u):=\mhalt$ for $u\in\Univ^*\setminus\mathcal Y$. This is a Borel function on $\Univ^*$ by Lemma~\ref{lem:app-deterministic},~\ref{it:t-preimage} and~\ref{it:t-partition}. Let $\cA'$ be the deterministic adversary with the state space $\Univ^*$ and the initial state $(\,)$ that, in a state $u$ and on an input $a$, lets $u':=(\,)$ if $u=(\,)$ and $u':=u\cdot a$ otherwise, sends $m:=\chi'(u')$, and moves to the state $u'\cdot m$. As in the proof of Lemma~\ref{lem:app-continuation}~\ref{it:co-next}, $\cA'$ satisfies Assumption~\ref{as:im}, and, after it has received the answers to its first $t$ messages, its state is its own transcript $u'$ of these $t$ exchanges, followed by its next message $\chi'(u')$. Hence $\nextQ_{\cA'}(y)=\chi'(y)$ for every $y=(m_1,a_1,\ldots,m_t,a_t)\in\mathcal Y$ whose messages are the messages of $\cA'$, i.e., with $m_i=\chi'(y_{<i})$ for every $i\leq t$, where $y_{<i}$ denotes the transcript of the first $i-1$ exchanges of $y$. (For other $y$, the two may differ, since $\chi'$ depends on the messages in $y$, while $\nextQ_{\cA'}$ only depends on the answers.) Let $V'^{b'}:=\View(\cA',\V[\phi']\circstar\I(b')\circstar\extconcomp)$.

\emph{The two transcript chains.} Let $\alpha_{\mathrm{ECC}}(h,q):=\Ans(h,(q,q);\extconcomp,\phi)$, which does not depend on the verification function (Notation~\ref{not:app-answers}), and is the answer kernel of a posterior pair of $\extconcomp$ (Lemma~\ref{lem:extconcomp-answers}~\ref{it:eca-answer-kernel}). By Corollary~\ref{cor:app-transcript}, $V^{b'}=\Gamma(Z)$ for a Markov chain $Z$ with kernel $K:=K^{\mathrm{tr}}[\nextQ_\cA;\alpha_{\mathrm{ECC}},\phi,b']$ started at $((\,),0)$, and $V'^{b'}=\Gamma(Z')$ for a Markov chain $Z'$ with kernel $K':=K^{\mathrm{tr}}[\nextQ_{\cA'};\alpha_{\mathrm{ECC}},\phi',b']$ started at $((\,),0)$.

\emph{Comparing the chains.} For $y\in\overline{\mathcal Y}$, let $\mathrm{repl}(y)$ be $y^-\cdot(\nextQ_\cA(y^-),\varhalt)$ if $y$ is finite and its last exchange is $(\mhalt,\varhalt)$, and $y$ otherwise; that is, $\mathrm{repl}$ replaces the message $\mhalt$ of $\cA'$ by the message of $\cA$ that $\phi$ rejects. Let $\varUpsilon(y,\hflag):=(\mathrm{repl}(y),\hflag)$. Both maps are Borel by~\ref{it:t-coord} and~\ref{it:t-partition}. Let $\mathcal Z'_{\mathrm{reach}}$ be the Borel set of states $(y,\hflag)$ such that the messages of $y$ are the messages of $\cA'$, i.e., $m_i=\chi'(y_{<i})$ for every $i$, and either $\hflag=0$, all prefixes of $\msgs(y)$ are $\phi$-valid and no answer in $y$ is $\varhalt$, or $\hflag=1$, $y^-$ satisfies the conditions for $\hflag=0$, and the last answer of $y$ is $\varhalt$. It contains $((\,),0)$. Let $(y,0)\in\mathcal Z'_{\mathrm{reach}}$ and $m:=\nextQ_\cA(y)$. Then $K'((y,0),\cdot)$ uses the message $\nextQ_{\cA'}(y)=\chi'(y)$, so the new state again has the messages of $\cA'$.
\begin{itemize}
    \item If $\msgs(y)\cdot m\in\mathsf{Val}_\phi$, then $\chi'(y)=m$, and $\msgs(y)\cdot m$ is also $\phi'$-valid. Hence $K'((y,0),\cdot)$ and $K((y,0),\cdot)$ both draw $a$ from $\alpha_{\mathrm{ECC}}(\mathrm{hist}_{b'}(y),\mathrm{fwd}_{b'}(m))$ and move to $(y\cdot(m,a),\mathbf 1\{a=\varhalt\})$, which is in $\mathcal Z'_{\mathrm{reach}}$ and is not changed by $\varUpsilon$, since $m\neq\mhalt$.
    \item Otherwise, $\chi'(y)=\mhalt$, which $\phi'$ rejects, so $K'((y,0),\cdot)$ is the point mass at $(y\cdot(\mhalt,\varhalt),1)\in\mathcal Z'_{\mathrm{reach}}$, which $\varUpsilon$ maps to $(y\cdot(m,\varhalt),1)$. This is the point mass of $K((y,0),\cdot)$, since $\phi$ rejects $m$.
\end{itemize}
At states with $\hflag=1$, both kernels do not change the state. Hence $K'(z,\mathcal Z'_{\mathrm{reach}})=1$ and the image of $K'(z,\cdot)$ under $\varUpsilon$ is $K(\varUpsilon(z),\cdot)$ for every $z\in\mathcal Z'_{\mathrm{reach}}$. By~\ref{it:t-image}~(b), $\varUpsilon(Z')$ is a Markov chain with kernel $K$ started at $((\,),0)$, i.e., it has the same distribution as $Z$. Moreover, $\Gamma(\varUpsilon(Z'))=\mathrm{repl}(\Gamma(Z'))$, since $\varUpsilon$ only changes the state at which the chain halts. Hence $V^{b'}=\Gamma(Z)$ has the same distribution as $\mathrm{repl}(V'^{b'})$ for both $b'\in\zo$.

\emph{Conclusion.} Since the $\phi'$-concurrent composition is $f$-DP and $\cA'$ is an adversary, $T(V'^0,V'^1)\geq f$. By~\eqref{eq:app-ad-post} with $G=\mathrm{repl}$, which does not depend on $b'$, we get $T(V^0,V^1)=T(\mathrm{repl}(V'^0),\mathrm{repl}(V'^1))\geq T(V'^0,V'^1)\geq f$.
\end{proof}

We now prove Lemma~\ref{lem:hsv-orig}. Recall that $E_\eps:=\{f_{\eps,\delta'}:\delta'\in[0,1]\}$ and $E:=\{f_{\eps',\delta'}:\eps'\geq0,\ \delta'\in[0,1]\}$ (Lemma~\ref{lem:tf-sym-borel}). The verification function $\phi^{\eps,\delta}_{\mathrm{par},\mathrm{HSV},\mathrm{orig}}$ of Definition~\ref{def:ver-func-hsv-orig} allows created mechanisms $\cM$ with any tradeoff function $f_\cM\in E$, but only those with $f_\cM\in E_\eps$ may be assigned nondiagonal pairs. We call a created mechanism with $f_\cM\notin E_\eps$ \emph{simulated}. A simulated mechanism is only assigned diagonal pairs $(q,q)$, for which the identifier forwards $q$ in both worlds. Hence an adversary can run a simulated mechanism itself, on the queries $q$ and with its own kernel, without knowing the secret bit. The adversary $\cA'$ in the proof below does exactly this: it runs the adversary $\cA$ and all simulated mechanisms internally, and it only forwards the creation messages of the other mechanisms and the pairs assigned to them, with their indices renumbered. Between two forwarded messages, $\cA$ may send arbitrarily many messages to simulated mechanisms, possibly infinitely many, so we use Lemma~\ref{lem:app-internal-simulation}.

\begin{lemma*}[Restatement of Lemma~\ref{lem:hsv-orig}]
Let $\eps\geq0$, $\delta\in[0,1]$, and let $f$ be a tradeoff function. If the $\phi^{\eps,\delta}_{\mathrm{par},\mathrm{HSV}}$-concurrent composition of CMs is $f$-DP, then so is the $\phi^{\eps,\delta}_{\mathrm{par},\mathrm{HSV},\mathrm{orig}}$-concurrent composition of CMs.
\end{lemma*}

\begin{proof}
Write $\phi_{\mathrm{orig}}:=\phi^{\eps,\delta}_{\mathrm{par},\mathrm{HSV},\mathrm{orig}}$ and $\phi_{\mathrm{HSV}}:=\phi^{\eps,\delta}_{\mathrm{par},\mathrm{HSV}}$. Both satisfy Assumption~\ref{as:ver} by Corollary~\ref{cor:adaptive-phi-borel}. By Lemma~\ref{lem:deterministic-suffice}, it suffices to show that $T(V^0,V^1)\geq f$ for every deterministic adversary $\cA$, where $V^{b'}:=\View(\cA,\V[\phi_{\mathrm{orig}}]\circstar\I(b')\circstar\extconcomp)$. Fix $\cA$ and $b'\in\zo$. For transcripts $y\in\mathcal Y$, we apply $n(\cdot)$, $c_j(\cdot)$ and $\pi_j(\cdot)$ (Notation~\ref{not:app-created}) to the diagonal sequence $\mathrm{hist}_0(y)$; these are Borel functions of $y$ by Lemma~\ref{lem:app-created}. Let $\mathcal C_{\mathrm{sim}}:=\{c\in\mathcal C:f_c\notin E_\eps\}$ be the set of creation messages of simulated mechanisms, which is Borel by Assumption~\ref{as:creation-tradeoff} and Lemma~\ref{lem:tf-sym-borel}~\ref{it:tsb-eps}. For $y\in\mathcal Y$ and $j\leq n(y)$, let $\iota_j(y)$ be the number of $i\leq j$ with $c_i(y)\notin\mathcal C_{\mathrm{sim}}$, i.e., the index of the $j$-th created mechanism among the mechanisms that are not simulated.

\emph{The simulation data.} We define simulation data (Definition~\ref{def:app-sim-data}) as follows. We use the external mechanism $\extconcomp$ with the answer kernel $\alpha_{\mathrm{ECC}}(h,q):=\Ans(h,(q,q);\extconcomp,\phi_{\mathrm{HSV}})$ of Lemma~\ref{lem:extconcomp-answers}~\ref{it:eca-answer-kernel}, the verification function $\phi_{\mathrm{ext}}:=\phi_{\mathrm{HSV}}$ and the bit $b'$; the initial transcript $y_0:=(\,)$ and the next messages $\chi:=\nextQ_\cA$; and the set $\mathcal Y_{\mathrm{live}}:=\mathcal Y$ of all transcripts. For $y\in\mathcal Y$, let $m:=\nextQ_\cA(y)$. Let $\mathcal Y_{\mathrm{int}}$ be the set of $y\in\mathcal Y$ such that $\msgs(y)\cdot m$ is not $\phi_{\mathrm{orig}}$-valid, or $m=(c,c)$ with $c\in\mathcal C_{\mathrm{sim}}$, or $m=((q_0,j),(q_1,j))$ with $j\leq n(y)$ and $c_j(y)\in\mathcal C_{\mathrm{sim}}$. For $y\in\mathcal Y_{\mathrm{int}}$, let $\alpha_{\mathrm{int}}(y,\cdot)$ be $\delta_\varhalt$ if $\msgs(y)\cdot m$ is not $\phi_{\mathrm{orig}}$-valid; otherwise, let it be $\delta_\top$ in the second case and $\Ans(\pi_j(y),(q_0,q_0);\cM_{c_j(y)},\phi_{c_j(y)})$ in the third case. For $y\notin\mathcal Y_{\mathrm{int}}$, let $\mathrm{em}(y):=m$ if $m$ is a creation pair, $\mathrm{em}(y):=((q_0,\iota_j(y)),(q_1,\iota_j(y)))$ if $m=((q_0,j),(q_1,j))$ with $j\leq n(y)$, and $\mathrm{em}(y):=\mhalt$ otherwise. (The last case does not occur: for $y\notin\mathcal Y_{\mathrm{int}}$, the sequence $\msgs(y)\cdot m$ is $\phi_{\mathrm{orig}}$-valid, so, by suitability, $m$ is a creation pair or a query pair $((q_0,j),(q_1,j))$ with $j\leq n(y)$.) Finally, for $y=(m_1,a_1,\ldots,m_t,a_t)$, let $\mathrm{ex}(y)$ consist of the exchanges $(\mathrm{em}(y_{<i}),a_i)$ for the indices $i$ with $y_{<i}\notin\mathcal Y_{\mathrm{int}}$, in their order, where $y_{<i}$ is the transcript of the first $i-1$ exchanges of $y$. The set $\mathcal Y_{\mathrm{int}}$ and the functions $\alpha_{\mathrm{int}}$, $\mathrm{em}$ and $\mathrm{ex}$ are Borel, respectively a kernel, by~\ref{it:t-preimage},~\ref{it:t-coord},~\ref{it:t-partition} and Lemma~\ref{lem:extconcomp-answers}~\ref{it:eca-kernel}; for $\mathrm{ex}$, we partition $\mathcal Y$ according to the number of exchanges and to the set of indices $i$ with $y_{<i}\notin\mathcal Y_{\mathrm{int}}$. By construction, $\mathrm{ex}((\,))=(\,)$, and~\eqref{eq:is-ex} holds for every $y\in\mathcal Y$: the exchange $(\nextQ_\cA(y),a)$ appended to $y$ contributes the exchange $(\mathrm{em}(y),a)$ to $\mathrm{ex}$ if $y\notin\mathcal Y_{\mathrm{int}}$, and nothing otherwise. Note that $\mathrm{ex}(y)$ is built from the messages $\nextQ_\cA(y_{<i})$ of $\cA$, not from the messages recorded in $y$; these coincide on the transcripts that occur, which we use below. The data that define the simulating adversary, i.e., \ref{it:is-sim} and~\ref{it:is-split}, do not depend on $b'$. Let $\cA':=\cB^{\mathrm{sim}}$ be the simulating adversary of Definition~\ref{def:app-sim-adversary} for these data, which is a randomized adversary that satisfies Assumption~\ref{as:im} and does not depend on $b'$ (Lemma~\ref{lem:app-internal-simulation}~\ref{it:is-adv}), and whose view contains its states, and let $V'^{b'}:=\View(\cA',\V[\phi_{\mathrm{HSV}}]\circstar\I(b')\circstar\extconcomp)$. By Lemma~\ref{lem:app-internal-simulation}~\ref{it:is-law}, $\mathrm{ext}(V'^{b'})$ is distributed as $\Gamma(Z^{\mathrm{sim}})$ for a Markov chain $Z^{\mathrm{sim}}$ with the target kernel $K^{\mathrm{sim}}$ of Definition~\ref{def:app-internal-run} started at $((\,),0)$.

\emph{The view of $\cA$.} By Corollary~\ref{cor:app-transcript}, $V^{b'}=\Gamma(Z)$ for a Markov chain $Z$ with kernel $K^{\mathrm{tr}}:=K^{\mathrm{tr}}[\nextQ_\cA;\alpha_{\mathrm{ECC}},\phi_{\mathrm{orig}},b']$ started at $((\,),0)$. Let $\mathcal Z_{\mathrm{reach}}$ be the Borel set of states $(y,\hflag)$ with $y=(m_1,a_1,\ldots,m_t,a_t)$ such that the messages of $y$ are the messages of $\cA$, i.e., $m_i=\nextQ_\cA(y_{<i})$ for every $i\leq t$, and either $\hflag=0$, all prefixes of $\msgs(y)$ are $\phi_{\mathrm{orig}}$-valid and no answer in $y$ is $\varhalt$, or $\hflag=1$, $y^-$ satisfies the conditions for $\hflag=0$, and the last answer of $y$ is $\varhalt$. It is Borel by~\ref{it:t-preimage},~\ref{it:t-coord} and~\ref{it:t-partition}, applied to the partition by the number of exchanges. It contains $((\,),0)$, and both $K^{\mathrm{tr}}$ and $K^{\mathrm{sim}}$ map it into itself: both append the message $\nextQ_\cA(y)$, and both append an exchange whose answer is $\varhalt$ exactly if the message is rejected or answered with $\varhalt$; for $K^{\mathrm{sim}}$, this uses the claim below that the external message is accepted. By~\ref{it:t-image}~(b) with the identity map, it suffices to show that $K^{\mathrm{sim}}$ and $K^{\mathrm{tr}}$ agree on $\mathcal Z_{\mathrm{reach}}$; then $V^{b'}=\Gamma(Z)$ is distributed as $\Gamma(Z^{\mathrm{sim}})$, and hence as $\mathrm{ext}(V'^{b'})$.

\emph{Comparing the kernels.} Let $(y,0)\in\mathcal Z_{\mathrm{reach}}$ and $m:=\nextQ_\cA(y)$. Both kernels append the exchange $(m,a)$ for an answer $a$, so we compare the distributions of $a$. If $\msgs(y)\cdot m$ is not $\phi_{\mathrm{orig}}$-valid, both kernels give $a=\varhalt$. So suppose that $w:=\msgs(y)\cdot m$ is $\phi_{\mathrm{orig}}$-valid. By suitability, $m$ is a creation pair or a query pair $((q_0,j),(q_1,j))$ with $j\leq n(y)$, and, by Lemma~\ref{lem:app-factor}, $K^{\mathrm{tr}}$ draws $a$ from $\delta_\top$ in the former case and from $\Ans(\pi_j(\mathrm{hist}_{b'}(y)),(q_{b'},q_{b'});\cM_{c_j(y)},\phi_{c_j(y)})$ in the latter case.
\begin{itemize}
    \item \emph{Simulated mechanisms, $y\in\mathcal Y_{\mathrm{int}}$.} If $m$ creates a simulated mechanism, $K^{\mathrm{sim}}$ draws $a$ from $\delta_\top$. If $m$ assigns a pair to a simulated mechanism $\cM_{c_j(y)}$, then, since $f_{c_j(y)}\notin E_\eps$ and $w$ is $\phi_{\mathrm{orig}}$-valid, all pairs assigned to the $j$-th mechanism in $w$, including $m$, are diagonal. Hence $q_0=q_1$ and $\pi_j(\mathrm{hist}_{b'}(y))=\pi_j(y)$, so $K^{\mathrm{sim}}$ draws $a$ from the same distribution $\alpha_{\mathrm{int}}(y,\cdot)$ as $K^{\mathrm{tr}}$.
    \item \emph{Other mechanisms, $y\notin\mathcal Y_{\mathrm{int}}$.} Since the messages of $y$ are the messages $\nextQ_\cA(y_{<i})$ of $\cA$ and all of them are accepted, the sequence $\msgs(\mathrm{ex}(y))\cdot\mathrm{em}(y)$ is obtained from $w$ by deleting the creation pairs of simulated mechanisms and the pairs assigned to simulated mechanisms, and by replacing the index $j$ of every remaining query pair by $\iota_j(y)$. We claim that this sequence is $\phi_{\mathrm{HSV}}$-valid. It is suitable: its creation pairs are creation pairs of $w$, whose claims are correct; the $\iota_j(y)$-th creation pair in it is the $j$-th creation pair of $w$, so a query pair with the new index $\iota_j(y)$ is preceded by enough creation pairs; and the pairs assigned to the $\iota_j(y)$-th mechanism in it are the pairs assigned to the $j$-th mechanism in $w$, which form a $\phi_{c_j(y)}$-valid sequence. Nondiagonal pairs are assigned to at most one mechanism, since this holds for $w$ and the renumbering $j\mapsto\iota_j(y)$ is injective on the indices $j$ of the mechanisms that are not simulated (it is strictly increasing on them). Every created mechanism $\cM$ in it is not simulated, so $f_\cM=f_{\eps,\delta_\cM}$ with $\delta_\cM=1-f_\cM(0)$. Finally, the product of the numbers $1-\delta_\cM$ over its created mechanisms is at least the product over all mechanisms created in $w$, since only factors that are at most $1$ are dropped, and the latter product is at least $1-\delta$, since $w$ is $\phi_{\mathrm{orig}}$-valid. This proves the claim, so $K^{\mathrm{sim}}$ draws $a$ from $\alpha_{\mathrm{ECC}}(\mathrm{hist}_{b'}(\mathrm{ex}(y)),\mathrm{fwd}_{b'}(\mathrm{em}(y)))$. If $m$ is a creation pair, this is $\delta_\top$ by Lemma~\ref{lem:app-factor}. If $m=((q_0,j),(q_1,j))$, then, with $j':=\iota_j(y)$, Lemma~\ref{lem:app-factor} gives $\Ans(\pi_{j'}(\mathrm{hist}_{b'}(\mathrm{ex}(y))),(q_{b'},q_{b'});\cM_{c_{j'}(\mathrm{ex}(y))},\phi_{c_{j'}(\mathrm{ex}(y))})$. Here $c_{j'}(\mathrm{ex}(y))=c_j(y)$, and $\pi_{j'}(\mathrm{hist}_{b'}(\mathrm{ex}(y)))=\pi_j(\mathrm{hist}_{b'}(y))$, since the exchanges assigned to the $j'$-th mechanism in $\mathrm{ex}(y)$ are exactly the exchanges assigned to the $j$-th mechanism in $y$, with the same pairs and answers. Hence both kernels draw $a$ from the same distribution.
\end{itemize}

\emph{Conclusion.} We have shown that $V^{b'}$ is distributed as $\mathrm{ext}(V'^{b'})$ for both $b'\in\zo$, where $\mathrm{ext}$ does not depend on $b'$. Since the $\phi_{\mathrm{HSV}}$-concurrent composition is $f$-DP and $\cA'$ is an adversary, $T(V'^0,V'^1)\geq f$, and~\eqref{eq:app-ad-post} gives $T(V^0,V^1)\geq T(V'^0,V'^1)\geq f$.
\end{proof}

\subsection{Measurability of the verification functions}\label{subsec:app-ad-ver}
In the rest of this appendix, $f$, $\phi$, $\cA$, $b$ and $\gamma$ are as in Notation~\ref{not:adaptive-reuse}. In particular, $\phi=\phi^f_{\mathrm{par},\mathrm{ad}}$ satisfies Conditions~\ref{it:phi-lev-i} and~\ref{it:phi-lev-ii} of Definition~\ref{def:ver-func-lev}. We first show that the verification functions of Section~\ref{sec:parallel-adaptive}, and in particular $\phi$, satisfy Assumption~\ref{as:ver}. For this, we show that they are composition verification functions (Definition~\ref{def:comp-ver-func}) with Borel budget rules, using the following Borel functions and sets of tradeoff functions. Let $\TF_{\mathrm{sym}}\subseteq\TF$ be the set of symmetric tradeoff functions.

\begin{lemma}[Borel functions of tradeoff functions]\label{lem:tf-sym-borel}
We equip $\TF$ with the metric $d$ of Lemma~\ref{lem:tradeoff-space}. Then the following hold.
\begin{enumerate}[label=(\roman*)]
    \item \label{it:tsb-lip} For every $\gamma>0$, the functions $f'\mapsto\hsc{f'}(\gamma)$ and $f'\mapsto f'(0)$ are $1$-Lipschitz on $\TF$.
    \item \label{it:tsb-sym} The set $\TF_{\mathrm{sym}}$ is closed.
    \item \label{it:tsb-cdf} For every $x\in[0,\infty)$, the function $f'\mapsto F_{f'}(x)$ is Borel on $\TF_{\mathrm{sym}}$.
    \item \label{it:tsb-eps} For every $\eps\geq0$, the map $\delta'\mapsto f_{\eps,\delta'}$ from $[0,1]$ to $\TF$ is continuous, and the set $E_\eps:=\{f_{\eps,\delta'}:\delta'\in[0,1]\}$ is closed.
    \item \label{it:tsb-all} The set $E:=\{f_{\eps',\delta'}:\eps'\geq0,\ \delta'\in[0,1]\}$ is Borel.
\end{enumerate}
\end{lemma}

\begin{proof}
For~\ref{it:tsb-lip}, let $f',f''\in\TF$. For every $x\in[0,1]$, we have $1-f'(x)-\gamma x\leq1-f''(x)-\gamma x+d(f',f'')$. Taking the supremum over $x$ gives $\hsc{f'}(\gamma)\leq\hsc{f''}(\gamma)+d(f',f'')$, and exchanging $f'$ and $f''$ gives the claim. Moreover, $|f'(0)-f''(0)|\leq d(f',f'')$ by the definition of $d$.

For~\ref{it:tsb-sym}, by Lemma~\ref{lem:hs-swap}, every symmetric $f'$ satisfies
\begin{equation}\label{eq:tsb-sym}
\hsc{f'}(\gamma)=1-\gamma+\gamma\,\hsc{f'}(1/\gamma)\qquad\text{for every }\gamma>0.
\end{equation}
Conversely, if $f'$ satisfies~\eqref{eq:tsb-sym}, then Lemma~\ref{lem:hs-swap} gives $\hsc{f'^{-1}}(\gamma)=1-\gamma+\gamma\,\hsc{f'}(1/\gamma)=\hsc{f'}(\gamma)$ for every $\gamma>0$, and hence $f'^{-1}=f'$ by Lemma~\ref{lem:fdp-hs}, since a tradeoff function is determined by its hockey-stick curve. Thus $\TF_{\mathrm{sym}}$ is the set of $f'$ that satisfy~\eqref{eq:tsb-sym}. For each $\gamma$, both sides of~\eqref{eq:tsb-sym} are continuous in $f'$ by~\ref{it:tsb-lip}, so this set is an intersection of closed sets, and hence closed.

For~\ref{it:tsb-cdf}, let $f'\in\TF_{\mathrm{sym}}$. By Lemma~\ref{lem:hs-level}, applied to any pair of probability measures with the tradeoff function $f'$, e.g., to the generalized randomized response with the level distribution $\lambda_{f'}$ (Theorem~\ref{thm:grr-representation}),
\[
F_{f'}(x)=1-\hsc{f'}(e^x)+(1+e^x)\,\partial^+\hsc{f'}(e^x),
\]
where the right derivative $\partial^+\hsc{f'}(e^x)$ is the limit of $N\bigl(\hsc{f'}(e^x+1/N)-\hsc{f'}(e^x)\bigr)$ as $N\to\infty$. By~\ref{it:tsb-lip}, $f'\mapsto F_{f'}(x)$ is a pointwise limit of continuous functions on $\TF_{\mathrm{sym}}$, and hence it is Borel.

For~\ref{it:tsb-eps}, for all $\delta',\delta''\in[0,1]$ and $x\in[0,1]$, each of the three terms in the maximum of Definition~\ref{def:eps-delta-dp} changes by at most $|\delta'-\delta''|$ if we replace $\delta'$ by $\delta''$, and hence so does their maximum. Thus the map $\delta'\mapsto f_{\eps,\delta'}$ is $1$-Lipschitz with respect to the metric $d$, and in particular continuous. Hence $E_\eps$ is the image of the compact set $[0,1]$ under a continuous map, which is compact and therefore closed.

For~\ref{it:tsb-all}, if we replace $\eps'$ by $\eps''$, the terms $1-\delta'-e^{\eps'}x$ and $e^{-\eps'}(1-\delta'-x)$ in the maximum of Definition~\ref{def:eps-delta-dp} change by at most $|e^{\eps'}-e^{\eps''}|$ and $|e^{-\eps'}-e^{-\eps''}|$, respectively, for every $x\in[0,1]$. Together with~\ref{it:tsb-eps} and the triangle inequality, the map $(\eps',\delta')\mapsto f_{\eps',\delta'}$ is continuous on $[0,\infty)\times[0,1]$. Hence $E$ is the union over $N\in\N$ of the images of the compact sets $[0,N]\times[0,1]$, each of which is compact and therefore closed, so $E$ is Borel.
\end{proof}

\begin{corollary}[The verification functions of Section~\ref{sec:parallel-adaptive} are measurable]\label{cor:adaptive-phi-borel}
Let $f$ be a symmetric tradeoff function, $\eps\geq0$ and $\delta\in[0,1]$. Then each of the verification functions $\phi^f_{\mathrm{par},\mathrm{ad}}$, $\phi^{\eps,\delta}_{\mathrm{par},\mathrm{HSV}}$ and $\phi^{\eps,\delta}_{\mathrm{par},\mathrm{HSV},\mathrm{orig}}$ of Definitions~\ref{def:ver-func-lev},~\ref{def:ver-func-hsv} and~\ref{def:ver-func-hsv-orig} is a composition verification function $\phi_B$ with a Borel budget rule $B$. Hence it satisfies Assumption~\ref{as:ver} by Lemma~\ref{lem:f-borel}.
\end{corollary}

\begin{proof}
Let $w$ be a suitable sequence, and let $\beta(w)=((f'_1,\iota_1),\ldots,(f'_n,\iota_n))$ (Section~\ref{sec:measurable-verification}). Then $f'_1,\ldots,f'_n$ are the tradeoff functions in the creation messages of $w$, $\iota_j=1$ if and only if the $j$-th created mechanism is assigned a nondiagonal pair, and Condition~\ref{it:phi-lev-ii} of Definition~\ref{def:ver-func-lev} holds if and only if $\sum_{j=1}^n\iota_j\leq1$. For each of the three verification functions, we define a set $B\subseteq(\TF\times\zo)^*$ such that a suitable $w$ is valid if and only if $\beta(w)\in B$. By~\ref{it:t-partition}~(a), it suffices to show that, for every $n$, the set $B_n$ of elements of $B$ of length $n$ is Borel. In each case, $B_n$ is the set of all $((f'_1,\iota_1),\ldots,(f'_n,\iota_n))$ with $\sum_{j=1}^n\iota_j\leq1$ that satisfy the following conditions.
\begin{itemize}
    \item For $\phi^f_{\mathrm{par},\mathrm{ad}}$: $f'_j\in\TF_{\mathrm{sym}}$ for every $j$, and $\prod_{j=1}^nF_{f'_j}(x)\geq F_f(x)$ for every $x\in[0,\infty)$. This is Condition~\ref{it:phi-lev-iii} of Definition~\ref{def:ver-func-lev}. Both sides of the inequality are right-continuous in $x$ by Lemma~\ref{lem:cdf}, since they are products of cumulative distribution functions, so it suffices to require it for rational $x\geq0$. For each $x$, both sides are Borel in $(f'_1,\ldots,f'_n)$ by Lemma~\ref{lem:tf-sym-borel}~\ref{it:tsb-cdf}.
    \item For $\phi^{\eps,\delta}_{\mathrm{par},\mathrm{HSV}}$: $f'_j\in E_\eps$ for every $j$, and $\prod_{j=1}^nf'_j(0)\geq1-\delta$. This is Condition~\ref{it:phi-hsv-iii} of Definition~\ref{def:ver-func-hsv}, since $f_{\eps,\delta'}(0)=1-\delta'$. For every $j$, the function $(f'_1,\ldots,f'_n)\mapsto f'_j(0)$ is continuous by Lemma~\ref{lem:tf-sym-borel}~\ref{it:tsb-lip}.
    \item For $\phi^{\eps,\delta}_{\mathrm{par},\mathrm{HSV},\mathrm{orig}}$: $f'_j\in E$ for every $j$, $f'_j\in E_\eps$ for every $j$ with $\iota_j=1$, and $\prod_{j=1}^nf'_j(0)\geq1-\delta$. These are the conditions of Definition~\ref{def:ver-func-hsv-orig}, since $f_{\eps',\delta'}(0)=1-\delta'$.
\end{itemize}
In each case, $B_n$ is a countable intersection of Borel sets by Lemma~\ref{lem:tf-sym-borel} and~\ref{it:t-preimage}, so it is Borel.
\end{proof}

\subsection{The measure-theoretic statements for adaptively created mechanisms}\label{subsec:app-ad-measurable}
Since $\phi$ satisfies Assumption~\ref{as:ver} (Corollary~\ref{cor:adaptive-phi-borel}), rejects every sequence that is not suitable, and satisfies Condition~\ref{it:phi-lev-ii} of Definition~\ref{def:ver-func-lev}, which is Condition~\ref{it:phi-fixed-ii} of Definition~\ref{def:ver-func-parallel-fixed-mechs}, all statements of Appendix~\ref{app:fixed-measurability} except Lemma~\ref{lem:app-created}~\ref{it:ac-fixed} and those of Subsection~\ref{subsec:app-upb} hold for our $\phi$, with the same proofs and with Corollary~\ref{cor:adaptive-phi-borel} in place of Corollary~\ref{cor:phi-par-borel} (see the beginning of Appendix~\ref{app:fixed-measurability}). In particular, Lemma~\ref{lem:app-transition-kernel} gives the kernel $\Trans$ of the transitions of the truncated histories, Lemma~\ref{lem:app-cond-on-D} the conditional distributions given the diagonal part, and Lemma~\ref{lem:app-simulation} the adversary $\cB_h$ of the proof of Lemma~\ref{lem:simulation-adversary}; all of them are stated with the created mechanisms $\cM_{c_j(h)}$ that depend on the history. It remains to prove the statements of Subsection~\ref{subsec:app-upb} for the function $\hat\upb^b_\gamma$ of Definition~\ref{def:hat-upb-adaptive}, in which the created mechanisms depend on the history. We use Notation~\ref{not:app-created}: for a history $h\in\mathcal H_\phi$, $n(h)$ is the number of created mechanisms, and, for $1\leq j\leq n(h)$, the $j$-th mechanism created in $h$ is $\cM_{c_j(h)}$, the tradeoff function and the verification function in its creation message are $f_{c_j(h)}$ and $\phi_{c_j(h)}$, and its local history (Definition~\ref{def:local-history}) is $\pi_j(h)$. For $j\in\N$, let $\mathcal H^{\geq j}_\phi:=\{h\in\mathcal H_\phi:n(h)\geq j\}$, which is Borel by Lemmas~\ref{lem:app-histories}~\ref{it:ah-sets} and~\ref{lem:app-created}~\ref{it:ac-borel}; the functions $h\mapsto c_j(h)$ and $h\mapsto\pi_j(h)$ are Borel on it.

\begin{lemma}[Tradeoff functions of the created mechanisms]\label{lem:app-ad-histories}
On each of the Borel sets $\{h\in\mathcal H_\phi:n(h)=n'\}$, $n'\in\N\cup\{0\}$, the function $h\mapsto(f_{c_1(h)},\ldots,f_{c_{n'}(h)})$ is Borel.
\end{lemma}

\begin{proof}
The set $\{h\in\mathcal H_\phi:n(h)=n'\}$ is Borel by Lemma~\ref{lem:app-created}~\ref{it:ac-borel}, and, for $j\leq n'$, the function $h\mapsto f_{c_j(h)}$ on it is the composition of the Borel functions $h\mapsto c_j(h)$ and $c\mapsto f_c$ (Assumption~\ref{as:creation-tradeoff}), so it is Borel by~\ref{it:t-preimage}.
\end{proof}

Lemma~\ref{lem:app-excess-measurable} shows that the excess future loss of a fixed mechanism is universally measurable in the history. We now need that the excess future loss of the $j$-th created mechanism is universally measurable in the history $h$ of $\extconcomp$, where the mechanism itself depends on $h$. For this, we add the creation message $c$ as a component of the state of the controlled process that never changes.

\begin{lemma}[Measurability of excess future losses of created mechanisms]\label{lem:app-ad-excess}
Let $j\in\N$. For $h\in\mathcal H^{\geq j}_\phi$ and $k\in[0,1]$, let $v_j(h,k):=\FL^b_\gamma(\pi_j(h),k;\cM_{c_j(h)},\phi_{c_j(h)})$. Then the following hold.
\begin{enumerate}[label=(\roman*)]
    \item \label{it:aae-um} For every $k\in[0,1]$, the function $h\mapsto v_j(h,k)$ is upper semianalytic, and hence universally measurable, on $\mathcal H^{\geq j}_\phi$.
    \item \label{it:aae-joint} The function $v_j$ is measurable with respect to the product of the $\sigma$-algebra of universally measurable subsets of $\mathcal H^{\geq j}_\phi$ and the Borel $\sigma$-algebra of $[0,1]$.
\end{enumerate}
\end{lemma}

\begin{proof}
For~\ref{it:aae-um}, fix $k$. For $c\in\mathcal C$, let $\mathcal X_{\mathrm{ctrl}}$, $\mathbf P_c$ and $R$ be the state space, the transition kernel and the reward of Definition~\ref{def:controlled-process} for the mechanism $\cM_c$ and the verification function $\phi_c$, where $\mathcal X_{\mathrm{ctrl}}$ is defined with the diagonal sequences $\mathcal H^\Delta$ of $\extconcomp$, which contain those of every $\cM_c$ (Subsubsection~\ref{subsubsec:app-ecc-answers}), and the reward $R$ does not depend on $c$. We consider the controlled Markov process (Definition~\ref{def:mdp}) with the state space $\mathcal C\times\mathcal X_{\mathrm{ctrl}}$, the reward $(c,x)\mapsto R(x)$, and the transition kernel $\widetilde{\mathbf P}((c,x),m;\cdot):=\delta_c\otimes\mathbf P_c(x,m;\cdot)$, which keeps $c$ fixed. This is a kernel by~\ref{it:t-kernel} and~\ref{it:t-partition}~(c), since the following hold: the set of $(c,w)$ such that $w$ is $\phi_c$-valid is Borel (Assumption~\ref{as:creation-ver}); the function $(c,h',q)\mapsto\Ans(h',(q,q);\cM_c,\phi_c)$ is a kernel (Lemma~\ref{lem:extconcomp-answers}~\ref{it:eca-kernel}); and, by Lemma~\ref{lem:kernel-operations}~\ref{it:ko-density}, applied to the kernels $(c,x_0,x_1,q_0,q_1)\mapsto\Ans(x_0,(q_0,q_0);\cM_c,\phi_c)$ and their averages, the densities $\tilde\varrho_0$ of Definition~\ref{def:controlled-process}~\ref{it:cp-density} can be chosen to be jointly measurable in $(c,x_0,x_1,q_0,q_1,a)$, and we define $\varrho_0$ and $\varrho_1$ from them as in Definition~\ref{def:controlled-process}~\ref{it:cp-density}, with $\varrho_0:=1$ on $\mathcal C\times D_{\mathrm{eq}}\times\Univ$; they are jointly measurable by the proof of Lemma~\ref{lem:app-cp-defined}~\ref{it:cpd-density}. For every fixed $c$, these are densities as in Definition~\ref{def:controlled-process}~\ref{it:cp-density} for $\cM_c$, and Lemma~\ref{lem:app-value} holds for every such choice of densities. For a fixed $c$, the controlled process of this model started at $(c,x)$ is the controlled process of Definition~\ref{def:controlled-process} for $\cM_c$ and $\phi_c$ started at $x$, with the constant component $c$ added, and every policy of one model gives a policy of the other with the same $i$-stage values. Hence the optimal $i$-stage values $\widetilde\val_i$ of this model satisfy $\widetilde\val_i(c,x)=\val_i^{(c)}(x)$, where $\val_i^{(c)}$ is the optimal $i$-stage value for $\cM_c$ and $\phi_c$. Step~6 of the proof of Lemma~\ref{lem:app-value} applies to this model and shows that $\widetilde\val_i$ is upper semianalytic on $\mathcal C\times\mathcal X_{\mathrm{ctrl}}$. By Lemma~\ref{lem:app-value}~\ref{it:av-limit},
\[
\FL^b_\gamma(h',k;\cM_c,\phi_c)=\sup_i\widetilde\val_i\bigl(c,\bar x(h')\bigr)
\]
for every $c\in\mathcal C$ and every history $h'\in\mathcal H_{\cM_c,\phi_c}$ that does not end with the answer $\varhalt$. For $h\in\mathcal H^{\geq j}_\phi$, we have $\pi_j(h)\in\mathcal H_{\cM_{c_j(h)},\phi_{c_j(h)}}$ (Remark~\ref{rem:assigning}). Let $N_j$ be the set of $h\in\mathcal H^{\geq j}_\phi$ such that $\pi_j(h)$ ends with the answer $\varhalt$, which is Borel, since $h\mapsto\pi_j(h)$ is Borel on $\mathcal H^{\geq j}_\phi$. On $N_j$, we have $v_j(h,k)=0$. On the complement of $N_j$, we have $v_j(h,k)=\sup_i\widetilde\val_i(c_j(h),\bar x(\pi_j(h)))$, where $h\mapsto(c_j(h),\bar x(\pi_j(h)))$ is Borel on $\mathcal H^{\geq j}_\phi$ by Lemma~\ref{lem:app-created}~\ref{it:ac-borel} and Lemma~\ref{lem:app-cp-defined}~\ref{it:cpd-kernel}. Hence the claim follows from Lemma~\ref{lem:usa}~\ref{it:usa-basic}.

Part~\ref{it:aae-joint} follows from~\ref{it:aae-um} as Lemma~\ref{lem:app-excess-measurable}~\ref{it:aem-joint} follows from Lemma~\ref{lem:app-excess-measurable}~\ref{it:aem-um}, since $k\mapsto v_j(h,k)$ is continuous by Lemma~\ref{lem:excess-stop-loss}.
\end{proof}

Next, we show that the remaining privacy level of Definition~\ref{def:remaining-level} depends measurably on the tradeoff functions of the created mechanisms. We use the metric $d$ of Lemma~\ref{lem:tradeoff-space} on $\TF$, the closed set $\TF_{\mathrm{sym}}$ of symmetric tradeoff functions, and the Borel functions of Lemma~\ref{lem:tf-sym-borel}.

\begin{lemma}[Measurability of the remaining privacy level]\label{lem:app-budget-kernels}
Let $n\in\N\cup\{0\}$, and let $\mathcal S_n$ be the set of tuples $\vec f=(f'_1,\ldots,f'_n)\in\TF_{\mathrm{sym}}^n$ with $\prod_{i=1}^nF_{f'_i}\geq F_f$ on $[0,\infty)$, where the empty product is $1$. For $\vec f\in\mathcal S_n$ and $x\in[0,\infty)$, let $\widetilde F_{\vec f}(x):=F_f(x)/\prod_{i=1}^nF_{f'_i}(x)$ if $F_f(x)>0$, and $\widetilde F_{\vec f}(x):=0$ otherwise. Let $\lambda^{\mathrm{rem}}_{\vec f}$ be the probability distribution on $[0,\infty]$ with the cumulative distribution function $\widetilde F_{\vec f}^\uparrow$ (Lemmas~\ref{lem:cdf} and~\ref{lem:envelope}). Then the following hold.
\begin{enumerate}[label=(\roman*)]
    \item \label{it:abk-set} The set $\mathcal S_n$ is Borel, and $\vec f\mapsto\lambda^{\mathrm{rem}}_{\vec f}$ is a kernel from $\mathcal S_n$ to $[0,\infty]$.
    \item \label{it:abk-history} For every $h\in\mathcal H_\phi$ with $n(h)=n$, we have $(f_{c_1(h)},\ldots,f_{c_n(h)})\in\mathcal S_n$ and $\lambda^{\mathrm{rem}}_h=\lambda^{\mathrm{rem}}_{(f_{c_1(h)},\ldots,f_{c_n(h)})}$.
\end{enumerate}
\end{lemma}

\begin{proof}
Part~\ref{it:abk-history} holds by~\eqref{eq:cond-lev-h}, Lemma~\ref{lem:tilde-F} and Definition~\ref{def:remaining-level}, since $\widetilde F_h=\widetilde F_{(f_{c_1(h)},\ldots,f_{c_n(h)})}$. As in the proof of Lemma~\ref{lem:tilde-F}, $\widetilde F_{\vec f}$ takes values in $[0,1]$ for every $\vec f\in\mathcal S_n$, so $\lambda^{\mathrm{rem}}_{\vec f}$ is well defined.

For~\ref{it:abk-set}, we first show that $\mathcal S_n$ is Borel. Both sides of the inequality $\prod_{i=1}^nF_{f'_i}(x)\geq F_f(x)$ are right-continuous in $x$ by Lemma~\ref{lem:cdf}, so it holds for every $x\in[0,\infty)$ if and only if it holds for every rational $x\geq0$. For each $x$, both sides are Borel functions of $\vec f$ by Lemma~\ref{lem:tf-sym-borel}~\ref{it:tsb-cdf}. Hence $\mathcal S_n$ is a countable intersection of Borel sets, and thus Borel.

Next, we show that, for every $x\in[0,\infty)$, the function $\vec f\mapsto\widetilde F_{\vec f}^\uparrow(x)$ is Borel on $\mathcal S_n$. For every $x'\in[0,\infty)$, $\widetilde F_{\vec f}(x')$ is a Borel function of $\vec f$ by Lemma~\ref{lem:tf-sym-borel}~\ref{it:tsb-cdf}, since the condition $F_f(x')>0$ does not depend on $\vec f$. For $x''\in[0,\infty)$, recall the running supremum $\overline{\widetilde F_{\vec f}}(x'')=\sup_{x'\in[0,x'']}\widetilde F_{\vec f}(x')$ of Lemma~\ref{lem:envelope}. We claim that $\overline{\widetilde F_{\vec f}}(x'')$ is the maximum of $\widetilde F_{\vec f}(x'')$ and the supremum of $\widetilde F_{\vec f}$ over the rational numbers in $[0,x'')$. Indeed, let $x'<x''$ with $\widetilde F_{\vec f}(x')>0$. Then $F_f(x')>0$, and, since $F_f$ and $\prod_iF_{f'_i}$ are right-continuous by Lemma~\ref{lem:cdf} and positive at $x'$, $\widetilde F_{\vec f}$ is right-continuous at $x'$. Hence $\widetilde F_{\vec f}(x')$ is a limit of values of $\widetilde F_{\vec f}$ at rational numbers in $(x',x'')$. Points $x'$ with $\widetilde F_{\vec f}(x')=0$ do not increase the supremum, since $\widetilde F_{\vec f}\geq0$. This proves the claim, so $\overline{\widetilde F_{\vec f}}(x'')$ is a Borel function of $\vec f$, as a supremum of countably many Borel functions. By the definition of $(\cdot)^\uparrow$ in Lemma~\ref{lem:envelope} and since $\overline{\widetilde F_{\vec f}}$ is nondecreasing, $\widetilde F_{\vec f}^\uparrow(x)=\lim_{N\to\infty}\overline{\widetilde F_{\vec f}}(x+1/N)$, which is a Borel function of $\vec f$ as well.

Hence, for every $x\in[0,\infty)$, the map $\vec f\mapsto\lambda^{\mathrm{rem}}_{\vec f}([0,x])=\widetilde F_{\vec f}^\uparrow(x)$ is Borel, and so is $\vec f\mapsto\lambda^{\mathrm{rem}}_{\vec f}([0,\infty])=1$. The sets $[0,x]$, $x\in[0,\infty)$, together with $[0,\infty]$, form a collection that is closed under finite intersections and generates the Borel $\sigma$-algebra of $[0,\infty]$, and the Borel sets $A\subseteq[0,\infty]$ for which $\vec f\mapsto\lambda^{\mathrm{rem}}_{\vec f}(A)$ is Borel are closed under complements and countable disjoint unions. Hence, by Dynkin's $\pi$-$\lambda$ theorem~\cite{kallenberg2021foundations}, $\vec f\mapsto\lambda^{\mathrm{rem}}_{\vec f}(A)$ is Borel for every Borel set $A\subseteq[0,\infty]$, i.e., $\vec f\mapsto\lambda^{\mathrm{rem}}_{\vec f}$ is a kernel from $\mathcal S_n$ to $[0,\infty]$.
\end{proof}

Finally, we combine these lemmas to show that the largest future loss and its upper bound $\hat\upb^b_\gamma$ of Definition~\ref{def:hat-upb-adaptive} are universally measurable.

\begin{lemma}[Measurability of $\upb^b_\gamma$ and $\hat\upb^b_\gamma$]\label{lem:app-ad-upb}
Lemma~\ref{lem:app-upb-measurable} holds for $\phi$, with the function $\hat\upb^b_\gamma$ of Definition~\ref{def:hat-upb-adaptive} in place of the function of Definition~\ref{def:hat-upb}, and with~\ref{it:au-mono} replaced by the following: Let $h\in\mathcal H_\phi$, $1\leq j\leq n(h)$, and $(q,q)$ a diagonal pair that is $\phi_{c_j(h)}$-admissible after $\pi_j(h)$, where $\pi_j(h)$ does not end with the answer $\varhalt$. Then the function $(a,k)\mapsto\FL^b_\gamma(\pi_j(h)\cdot((q,q),a),k;\cM_{c_j(h)},\phi_{c_j(h)})$ is measurable with respect to the product of the $\sigma$-algebra of universally measurable sets of answers and the Borel $\sigma$-algebra of $[0,1]$, and Fubini's theorem applies to it as in Lemma~\ref{lem:app-upb-measurable}~\ref{it:au-mono}. In particular, it applies in the proof of Lemma~\ref{lem:hat-upb-adaptive-super}.
\end{lemma}

\begin{proof}
Parts~\ref{it:au-space} and~\ref{it:au-condexp} are proved as in Lemma~\ref{lem:app-upb-measurable}, using~\ref{it:au-u} and~\ref{it:au-hat} below and Lemma~\ref{lem:app-transition-kernel}.

For~\ref{it:au-u}, consider the Borel sets $\{h\in\mathcal H_\phi:n(h)=n'\}$, $n'\in\N\cup\{0\}$. On each of them, $\upb^b_\gamma$ is the maximum of the functions $h\mapsto v_j(h,0)$, $j\leq n'$, of Lemma~\ref{lem:app-ad-excess}, by Lemma~\ref{lem:excess-basic}~\ref{it:eb-zero}. These functions are universally measurable by Lemma~\ref{lem:app-ad-excess}~\ref{it:aae-um}. Since there are countably many of these sets, $\upb^b_\gamma$ is universally measurable on $\mathcal H_\phi$ by~\ref{it:t-partition}. On the Borel set of infinite sequences, $\upb^b_\gamma=0$.

For~\ref{it:au-hat}, let $h\in\mathcal H_\phi$, and let $\Omega_h(k):=\Pr[\hsc{\mathrm{RR},\Lambda^{\mathrm{rem}}_h}(\gamma)\leq k]$ for $k\in[0,1]$ be the cumulative distribution function of $\hsc{\mathrm{RR},\Lambda^{\mathrm{rem}}_h}(\gamma)$. For $1\leq j\leq n(h)$, the cumulative distribution function of $W^b_\gamma(\pi_j(h);\cM_{c_j(h)},\phi_{c_j(h)})$ is $k\mapsto1+\partial^+v_j(h,k)$ on $[0,1)$ by Definition~\ref{def:randomized-excess} and Lemma~\ref{lem:stop-loss-char}, where $\partial^+$ is the right derivative in $k$. The random variables in Definition~\ref{def:hat-upb-adaptive} are independent, so the cumulative distribution function of their maximum is the product of their cumulative distribution functions, and the expectation of a random variable with values in $[0,1]$ is the integral of its tail probabilities. Hence
\[
\hat\upb^b_\gamma(h)=\int_{k\in[0,1]}\Bigl(1-\Omega_h(k)\prod_{j=1}^{n(h)}\bigl(1+\partial^+v_j(h,k)\bigr)\Bigr)\,\dd k.
\]
By Lemma~\ref{lem:app-ad-excess}~\ref{it:aae-joint}, each $v_j$ is measurable with respect to the product of the $\sigma$-algebra of universally measurable sets and the Borel $\sigma$-algebra, and hence so is $\partial^+v_j(h,k)=\lim_{N'\to\infty}N'(v_j(h,k+1/N')-v_j(h,k))$, where we extend $v_j(h,\cdot)$ by $0$ to $(1,\infty)$. On each of the Borel sets $\{h:n(h)=n'\}$, the map $h\mapsto\lambda^{\mathrm{rem}}_h$ is a kernel by Lemma~\ref{lem:app-budget-kernels}: by Lemma~\ref{lem:app-budget-kernels}~\ref{it:abk-history}, it is the kernel of Lemma~\ref{lem:app-budget-kernels}~\ref{it:abk-set} evaluated at the Borel function $h\mapsto(f_{c_1(h)},\ldots,f_{c_{n'}(h)})$ of Lemma~\ref{lem:app-ad-histories}. Hence, for every $k$, the function $h\mapsto\Omega_h(k)=\lambda^{\mathrm{rem}}_h(\{l\in[0,\infty]:\hsc{\mathrm{RR},l}(\gamma)\leq k\})$ is Borel, since $l\mapsto\hsc{\mathrm{RR},l}(\gamma)$ is continuous (Lemma~\ref{lem:rr}), so the set of $l$ in this expression is Borel. Since $\Omega_h$ is right-continuous, $\Omega_h(k)=\lim_{N'\to\infty}\Omega_h(\lceil N'k\rceil/N')$, and each function $(h,k)\mapsto\Omega_h(\lceil N'k\rceil/N')$ is Borel, since $\lceil N'k\rceil$ takes finitely many values on $[0,1]$. Hence $(h,k)\mapsto\Omega_h(k)$ is Borel. On each of the Borel sets $\{h:n(h)=n'\}$, the integrand is therefore bounded and measurable with respect to the product $\sigma$-algebra above, and $\hat\upb^b_\gamma$ is universally measurable by Fubini's theorem (Lemma~\ref{lem:joint-integral}), as in the proof of Lemma~\ref{lem:app-upb-measurable}~\ref{it:au-hat}.

For the replacement of~\ref{it:au-mono}, the measurability is Lemma~\ref{lem:app-excess-measurable}~\ref{it:aem-answer}, applied to the mechanism $\cM_{c_j(h)}$, the verification function $\phi_{c_j(h)}$ and the history $\pi_j(h)$, which are fixed since $h$ is fixed. The rest is as in Lemma~\ref{lem:app-upb-measurable}~\ref{it:au-mono}.
\end{proof}
\section{A Counterexample to the Simulation Lemma of \texorpdfstring{\cite{henzinger2026concurrent}}{HSV}}\label{app:counterexample}
In this appendix, we recall the simulation lemma of Henzinger, Safavi, and Vadhan~\cite[Lemma~5.6]{henzinger2026concurrent}, which they use to prove their concurrent parallel composition theorem for approximate DP, and we give a counterexample to one of its claims. The mechanisms that we construct have finite answer distributions; the interactive post-processing mechanism in Lemma~\ref{lem:counterexample}~\ref{it:ce-impossible} is arbitrary.

\paragraph{Randomized response and its interactive version.} For $\eps\geq0$, $\delta\in[0,1]$ and $b\in\zo$, the \emph{$(\eps,\delta)$-randomized response} $\mathrm{RR}_{\eps,\delta}(b)$~\cite{KairouzOV15} outputs a pair $(\mathsf{Out}^b_{\mathrm{RR},1},\mathsf{Out}^b_{\mathrm{RR},2})\in\{\top,\bot\}\times\zo$ of a \emph{flag} and a \emph{bit} as follows: with probability $\delta$, it outputs $(\bot,b)$, where $\bot$ indicates a privacy failure; otherwise, it outputs $(\top,b)$ with probability $e^\eps/(1+e^\eps)$ and $(\top,1-b)$ with probability $1/(1+e^\eps)$. It satisfies $T(\mathrm{RR}_{\eps,\delta}(0),\mathrm{RR}_{\eps,\delta}(1))\geq f_{\eps,\delta}$~\cite{KairouzOV15}. The flag $\mathsf{Out}^b_{\mathrm{RR},1}$ has the same distribution for both $b$, and, given that the flag is $\top$, the bit $\mathsf{Out}^b_{\mathrm{RR},2}$ is the output of $\eps$-randomized response on $b$. The \emph{interactive randomized response} $\mathrm{IRR}_{\eps,\delta}(b)$~\cite{henzinger2026concurrent} is the IM with the initial state $b$ and a single query symbol that samples $(\mathsf{Out}^b_{\mathrm{RR},1},\mathsf{Out}^b_{\mathrm{RR},2})\sim\mathrm{RR}_{\eps,\delta}(b)$, returns the flag on its first query and the bit on its second query, and halts the communication on its third query. (Up to renaming the answers, $\mathrm{IRR}_{\eps,\delta}(b)$ behaves as $\V[\phi^{\mathrm{2GRR}}]\circstar\I(b)\circstar\cM^{\mathrm{2GRR}}_\lambda$ of Definition~\ref{def:2grr} with the level distribution $\lambda:=(1-\delta)\,\delta_\eps+\delta\,\delta_\infty$, when its first query is the message $(0,0)$ and its second query is the message $(0,1)$: the first answer is the level, which is $\infty$, corresponding to $\bot$, with probability $\delta$, and $\eps$, corresponding to $\top$, otherwise, and the second answer is the output of randomized response at this level on $b$.) Two IMs are \emph{equivalent} if the view of every adversary has the same distribution in the interactions with both of them.

\paragraph{The simulation lemma.} Let $\eps>0$ and $\delta\in[0,1]$, and let $\cN(\cdot)$ be an $(\eps,\delta)$-DP IM with discrete answer distributions and two neighboring initial states $s_0$ and $s_1$. The simulation lemma of~\cite[Lemma~5.6]{henzinger2026concurrent} states that there is an IPM $\cP$ such that (i) $\cN(s_b)$ and $\cP\circstar\mathrm{IRR}_{\eps,\delta}(b)$ are equivalent for both $b\in\zo$, and (ii) for every query sequence $(q_1,\ldots,q_k)$ such that the answer distributions of $\cN(s_0)$ and $\cN(s_1)$ to this sequence are identical, $\cP$ interacts with $\mathrm{IRR}_{\eps,\delta}(b)$ only once while it answers this sequence. We use~(ii) with $k=1$: if the answer distributions of $\cN(s_0)$ and $\cN(s_1)$ to the first query are identical, then $\cP$ answers the first query after sending at most one query to $\mathrm{IRR}_{\eps,\delta}(b)$, i.e., using at most the flag $\mathsf{Out}^b_{\mathrm{RR},1}$ and not the bit $\mathsf{Out}^b_{\mathrm{RR},2}$. In the proof of their composition theorem, the lemma is applied to the IM $\cN(b):=\V[\phi_\cM]\circstar\I(b)\circstar\cM$ with the initial state $b$, for a created CM $\cM$ with the verification function $\phi_\cM$. Lemma~\ref{lem:counterexample} below gives a CM $\cM^{\mathrm{ce}}$ with finite answer distributions for which no such IPM exists, with $\eps=\log2>0$.

\paragraph{The construction.} We fix $\eps:=\log2$ and $\delta:=\frac14$. For $b\in\zo$, let $\mathsf{Out}^b_{\mathrm{RR}}:=(\mathsf{Out}^b_{\mathrm{RR},1},\mathsf{Out}^b_{\mathrm{RR},2})\sim\mathrm{RR}_{\eps,\delta}(b)$. Since $e^\eps/(1+e^\eps)=\frac23$,
\begin{equation}\label{eq:ce-rr}
\Pr\bigl[\mathsf{Out}^b_{\mathrm{RR}}=(\bot,b)\bigr]=\frac14,\qquad\Pr\bigl[\mathsf{Out}^b_{\mathrm{RR}}=(\top,b)\bigr]=\frac34\cdot\frac23=\frac12,\qquad\Pr\bigl[\mathsf{Out}^b_{\mathrm{RR}}=(\top,1-b)\bigr]=\frac34\cdot\frac13=\frac14,
\end{equation}
and $\Pr[\mathsf{Out}^b_{\mathrm{RR}}=(\bot,1-b)]=0$. Let $g:\{\top,\bot\}\times\zo\to\zo$ be given by $g(\bot,0)=g(\top,1)=1$ and $g(\bot,1)=g(\top,0)=0$. We define the two answers that our mechanism gives in world $b$ when its second query is $b$:
\[
\mathsf{Out}^b_{\mathrm{ce},1}:=g(\mathsf{Out}^b_{\mathrm{RR}})\qquad\text{and}\qquad\mathsf{Out}^b_{\mathrm{ce},2}:=\mathsf{Out}^b_{\mathrm{RR}}.
\]
By~\eqref{eq:ce-rr},
\begin{align*}
\Pr\bigl[\mathsf{Out}^0_{\mathrm{ce},1}=1\bigr]&=\Pr\bigl[\mathsf{Out}^0_{\mathrm{RR}}=(\bot,0)\bigr]+\Pr\bigl[\mathsf{Out}^0_{\mathrm{RR}}=(\top,1)\bigr]=\frac14+\frac14=\frac12,\\
\Pr\bigl[\mathsf{Out}^1_{\mathrm{ce},1}=1\bigr]&=\Pr\bigl[\mathsf{Out}^1_{\mathrm{RR}}=(\bot,0)\bigr]+\Pr\bigl[\mathsf{Out}^1_{\mathrm{RR}}=(\top,1)\bigr]=0+\frac12=\frac12.
\end{align*}
Hence the first answer has the same distribution in both worlds, namely
\[
\mathsf{Out}^0_{\mathrm{ce},1}\sim\mathsf{Out}^1_{\mathrm{ce},1}\sim\mathrm{Unif}(\zo).
\]
In words, $\mathsf{Out}^b_{\mathrm{ce},1}$ is the bit of $\mathsf{Out}^b_{\mathrm{RR}}$ if the flag is $\top$, and it is $1-b$ if the flag is $\bot$. Thus it is uniform in both worlds, but, together with $b$, it reveals a lot about whether a privacy failure occurs. For $a,y\in\zo$, let $\kappa_{a,y}$ be the conditional distribution of $\mathsf{Out}^y_{\mathrm{ce},2}$ given $\mathsf{Out}^y_{\mathrm{ce},1}=a$, which is well defined since $\Pr[\mathsf{Out}^y_{\mathrm{ce},1}=a]=\frac12>0$. Then, for every $b$, the pair $(\mathsf{Out}^b_{\mathrm{ce},1},\mathsf{Out}^b_{\mathrm{ce},2})$ is distributed as a uniform bit $a$, followed by a sample of $\kappa_{a,b}$.

\begin{definition}[Mechanism $\cM^{\mathrm{ce}}$ and verification function $\phi^{\mathrm{ce}}$]\label{def:ce}
The CM $\cM^{\mathrm{ce}}$ has the query space $\zo$ and the answer space $\zo\cup(\{\top,\bot\}\times\zo)$. Upon its first query, it samples a bit $a$ uniformly from $\zo$, stores it and returns it. Upon its second query $y\in\zo$, it samples $\mathsf{Out}\sim\kappa_{a,y}$ for the stored bit $a$ and returns $\mathsf{Out}$. Upon every later query, it returns $0$. The verification function $\phi^{\mathrm{ce}}$ accepts a message sequence if and only if it has at most two messages, its first message, if it exists, is $(0,0)$, and its second message, if it exists, is $(0,0)$, $(1,1)$ or $(0,1)$.
\end{definition}

In words, $\cM^{\mathrm{ce}}$ first answers a query that does not depend on the secret, and then it receives a data bit $y$. Its second answer is highly correlated with its first answer. In world $b$, if the second message is $(0,1)$, then the identifier forwards $y=b$, and the pair of answers is distributed as $(\mathsf{Out}^b_{\mathrm{ce},1},\mathsf{Out}^b_{\mathrm{ce},2})$. The proof of Lemma~\ref{lem:counterexample}~\ref{it:ce-dp} shows that, for every adversary, the interaction is a post-processing of $\mathrm{RR}_{\eps,\delta}(b)$, so $\cM^{\mathrm{ce}}$ is $(\eps,\delta)$-DP. The post-processing uses both components of $\mathsf{Out}^b_{\mathrm{RR}}$ to answer the first query, and Lemma~\ref{lem:counterexample}~\ref{it:ce-impossible} shows that this cannot be avoided.

\begin{lemma}\label{lem:counterexample}
Let $\eps=\log2$ and $\delta=\frac14$, and let $\cN(b):=\V[\phi^{\mathrm{ce}}]\circstar\I(b)\circstar\cM^{\mathrm{ce}}$ for $b\in\zo$. Then the following hold.
\begin{enumerate}[label=(\roman*)]
    \item \label{it:ce-dp} The CM $\cM^{\mathrm{ce}}$ is $(\eps,\delta)$-DP w.r.t.\ $\phi^{\mathrm{ce}}$.
    \item \label{it:ce-first} For every adversary, the answers of $\cN(0)$ and $\cN(1)$ to the first query have the same distribution.
    \item \label{it:ce-impossible} There is no IPM $\cP$ such that $\cN(b)$ and $\cP\circstar\mathrm{IRR}_{\eps,\delta}(b)$ are equivalent for both $b\in\zo$ and such that $\cP$ answers the first query after sending at most one query to $\mathrm{IRR}_{\eps,\delta}(b)$, i.e., using at most the flag $\mathsf{Out}^b_{\mathrm{RR},1}$ and not the bit $\mathsf{Out}^b_{\mathrm{RR},2}$.
\end{enumerate}
\end{lemma}

\begin{proof}
\emph{Proof of~\ref{it:ce-first}.} If the first message is $(0,0)$, it is accepted, and the answer is uniform on $\zo$ for both $b$. Otherwise, the verifier rejects it, and the answer is $\varhalt$ for both $b$.

\emph{Proof of~\ref{it:ce-dp}.} By Lemma~\ref{lem:deterministic-suffice}, it suffices to consider a deterministic adversary $\cA$. For $b\in\zo$, let $V^b$ be its view in the interaction with $\cN(b)$, which is its transcript (Remark~\ref{rem:deterministic-view}). We show that $V^b$ is distributed as $K(\mathsf{Out}^b_{\mathrm{RR}})$ for a kernel $K$ that does not depend on $b$, where $K(z)$ denotes a sample of $K(z,\cdot)$. For $z\in\{\top,\bot\}\times\zo$, let $K(z,\cdot)$ be the distribution of the transcript of $\cA$ when it interacts with the following simulator, which knows $z$ but not $b$.
\begin{itemize}
    \item A message that $\phi^{\mathrm{ce}}$ rejects is answered with $\varhalt$, and the communication halts.
    \item The accepted first message $(0,0)$ is answered with $a:=g(z)$.
    \item An accepted second message $(0,1)$ is answered with $z$, and an accepted second message $(y,y)$ is answered with a fresh sample of $\kappa_{a,y}$.
\end{itemize}
Since its input space $\{\top,\bot\}\times\zo$ has only four points, $K$ is a kernel. Let $z=\mathsf{Out}^b_{\mathrm{RR}}$. Then the first answer $a=g(z)=\mathsf{Out}^b_{\mathrm{ce},1}$ is uniform, as in $\cN(b)$. Since $\cA$ is deterministic, its second message is a function $m(a)$ of the first answer. Given $a$, the stored $z=\mathsf{Out}^b_{\mathrm{ce},2}$ has the distribution $\kappa_{a,b}$, by the definition of $\kappa_{a,b}$. Hence, given $a$, the second answer has the distribution $\kappa_{a,b}$ if $m(a)=(0,1)$ and $\kappa_{a,y}$ if $m(a)=(y,y)$, as in $\cN(b)$, where the identifier forwards $b$ and $y$, respectively. All later messages are rejected in both interactions. Hence $V^b$ is distributed as $K(\mathsf{Out}^b_{\mathrm{RR}})$. By Lemma~\ref{lem:hs-post}, for every $\gamma\geq1$ and both $b\in\zo$,
\[
\HS_\gamma\bigl(V^b\Vert V^{1-b}\bigr)\leq\HS_\gamma\bigl(\mathsf{Out}^b_{\mathrm{RR}}\Vert\mathsf{Out}^{1-b}_{\mathrm{RR}}\bigr)\leq\hsc{f_{\eps,\delta}}(\gamma),
\]
where the last inequality holds by Lemma~\ref{lem:symmetric-fdp-hs}, since $T(\mathsf{Out}^0_{\mathrm{RR}},\mathsf{Out}^1_{\mathrm{RR}})\geq f_{\eps,\delta}$ and $f_{\eps,\delta}$ is symmetric. By Lemma~\ref{lem:symmetric-fdp-hs} again, $T(V^0,V^1)\geq f_{\eps,\delta}$.

\emph{Proof of~\ref{it:ce-impossible}.} Suppose that such an IPM $\cP$ exists. We consider one adversary and derive a contradiction in four steps.

\emph{Step 1: The adversary.} Let $\cA^*$ be the deterministic adversary that sends $(0,0)$, then $(0,1)$, and then $\mhalt$. In its interaction with $\cN(b)$, its two answers are distributed as $(\mathsf{Out}^b_{\mathrm{ce},1},\mathsf{Out}^b_{\mathrm{ce},2})$: the first answer is a uniform bit $a$, and the second answer is a sample of $\kappa_{a,b}$, since the identifier forwards $b$. Since $\cN(b)$ and $\cP\circstar\mathrm{IRR}_{\eps,\delta}(b)$ are equivalent, the same holds in the interaction of $\cA^*$ with $\cP\circstar\mathrm{IRR}_{\eps,\delta}(b)$, which we consider from now on. In this interaction, $\mathsf{Out}^b_{\mathrm{RR}}=(\mathsf{Out}^b_{\mathrm{RR},1},\mathsf{Out}^b_{\mathrm{RR},2})\sim\mathrm{RR}_{\eps,\delta}(b)$ denotes the flag and the bit sampled by $\mathrm{IRR}_{\eps,\delta}(b)$. Let $W_1$ and $W_2$ be the first and the second answer of $\cP$ to $\cA^*$, and let $\Pr^b$ denote probabilities in world $b$. Hence
\begin{equation}\label{eq:ce-w}
\Pr\nolimits^b\bigl[W_1=a,\ W_2\in E\bigr]=\Pr\bigl[\mathsf{Out}^b_{\mathrm{ce},1}=a,\ \mathsf{Out}^b_{\mathrm{ce},2}\in E\bigr]\qquad\text{for all }a\in\zo\text{ and }E\subseteq\{\top,\bot\}\times\zo.
\end{equation}

\emph{Step 2: What $\cP$ knows when it answers the first query.} Let $S$ consist of the state of $\cP$ right after it sends $W_1$ to $\cA^*$, the answer $W_1$ itself, and the information whether $\cP$ has already received the flag $\mathsf{Out}^b_{\mathrm{RR},1}$ at this point. Up to this point, $\cP$ has received the message $(0,0)$ from $\cA^*$ and, by assumption, at most the flag $\mathsf{Out}^b_{\mathrm{RR},1}$ from $\mathrm{IRR}_{\eps,\delta}(b)$, which is its answer to the first query of $\cP$. Hence the distribution of $S$ given $\mathsf{Out}^b_{\mathrm{RR}}=(\upsilon,y)$ only depends on $\upsilon$: for all $\upsilon\in\{\top,\bot\}$ and $y\in\zo$ with $\Pr^b[\mathsf{Out}^b_{\mathrm{RR}}=(\upsilon,y)]>0$ and every measurable set $E'$ of values of $S$,
\[
\Pr\nolimits^b\bigl[S\in E'\mid\mathsf{Out}^b_{\mathrm{RR}}=(\upsilon,y)\bigr]=\mu_\upsilon(E')
\]
for a probability measure $\mu_\upsilon$ that does not depend on $b$ or $y$. Since $\Pr^b[\mathsf{Out}^b_{\mathrm{RR},1}=\bot]=\delta$ does not depend on $b$, the joint distribution of $(S,\mathsf{Out}^b_{\mathrm{RR},1})$ does not depend on $b$. In particular, since $W_1$ is part of $S$, the probability $\Pr^b[W_1=a,\mathsf{Out}^b_{\mathrm{RR},1}=\bot]$ does not depend on $b$, and thus we omit the superscript $b$ from $\Pr$ for such probabilities.

\emph{Step 3: The second answer.} After sending the first answer $W_1$, the state of $\cP$ is included in $S$. Upon receiving the second message $(0,1)$ from $\cA^*$, the IPM $\cP$ may interact with $\mathrm{IRR}_{\eps,\delta}(b)$, update its state, and generate the second answer $W_2$. The queries of $\cP$ to $\mathrm{IRR}_{\eps,\delta}(b)$ are answered with $\mathsf{Out}^b_{\mathrm{RR},1}$ and $\mathsf{Out}^b_{\mathrm{RR},2}$, in this order, and every further query only halts the communication. The IPM $\cP$ has no access to the secret bit $b$ other than through $\mathrm{IRR}_{\eps,\delta}(b)$. Therefore, $\cP$ generates its second answer $W_2$ based on $S$, $\mathsf{Out}^b_{\mathrm{RR},1}$ and $\mathsf{Out}^b_{\mathrm{RR},2}$. That is, $\cP$ possibly randomly post-processes those of these values that it has obtained and generates $W_2$, without knowing $b$. In other words, there is a kernel $K$, which does not depend on $b$, such that $K((s,\upsilon,y),\cdot)$ is the conditional distribution of $W_2$ given $S=s$ and $\mathsf{Out}^b_{\mathrm{RR}}=(\upsilon,y)$. Let $a\in\zo$ and $E\subseteq\{\top,\bot\}\times\zo$, and let $s\mapsto w_1(s)$ map $S$ to its component $W_1$. By Step~2, for both $b$,
\[
\Pr\nolimits^b\bigl[W_1=a,\ W_2\in E,\ \mathsf{Out}^b_{\mathrm{RR},1}=\top\bigr]=\sum_{y\in\zo}\Pr\nolimits^b\bigl[\mathsf{Out}^b_{\mathrm{RR}}=(\top,y)\bigr]\int\mathbf 1\{w_1(s)=a\}\,K\bigl((s,\top,y),E\bigr)\,\mu_\top(\dd s).
\]
Here, $\Pr^b[\mathsf{Out}^b_{\mathrm{RR}}=(\top,y)]=\frac34\cdot\frac23$ if $y=b$ and $\frac34\cdot\frac13$ if $y\neq b$, and the integral does not depend on $b$. Hence the coefficients in world $0$ are at most twice those in world $1$, and vice versa. Therefore,
\begin{equation}\label{eq:ce-ac}
\Pr\nolimits^0\bigl[W_1=a,\ W_2\in E,\ \mathsf{Out}^0_{\mathrm{RR},1}=\top\bigr]\leq2\Pr\nolimits^1\bigl[W_1=a,\ W_2\in E,\ \mathsf{Out}^1_{\mathrm{RR},1}=\top\bigr],
\end{equation}
and the same holds with the worlds $0$ and $1$ exchanged. In particular, an event of the form $\{W_1=a,W_2\in E,\mathsf{Out}^b_{\mathrm{RR},1}=\top\}$ has probability $0$ in one world if and only if it has probability $0$ in the other world.

\emph{Step 4: The contradiction.} Consider the event $\{W_1=1,W_2=(\bot,0)\}$. In world $1$, it has probability $0$ by~\eqref{eq:ce-w}, since $\Pr[\mathsf{Out}^1_{\mathrm{RR}}=(\bot,0)]=0$ by~\eqref{eq:ce-rr}. Hence, by~\eqref{eq:ce-ac}, $\Pr^0[W_1=1,W_2=(\bot,0),\mathsf{Out}^0_{\mathrm{RR},1}=\top]=0$. In world $0$, the event has probability $\Pr[\mathsf{Out}^0_{\mathrm{RR}}=(\bot,0)]=\frac14$ by~\eqref{eq:ce-w} and~\eqref{eq:ce-rr}, since $g(\bot,0)=1$. Hence
\[
\Pr\bigl[W_1=1,\ \mathsf{Out}^b_{\mathrm{RR},1}=\bot\bigr]\geq\Pr\nolimits^0\bigl[W_1=1,\ W_2=(\bot,0),\ \mathsf{Out}^0_{\mathrm{RR},1}=\bot\bigr]=\frac14.
\]
In the same way, with the worlds exchanged, the event $\{W_1=0,W_2=(\bot,1)\}$ has probability $0$ in world $0$ and probability $\Pr[\mathsf{Out}^1_{\mathrm{RR}}=(\bot,1)]=\frac14$ in world $1$, since $g(\bot,1)=0$, so $\Pr[W_1=0,\mathsf{Out}^b_{\mathrm{RR},1}=\bot]\geq\frac14$. Adding both inequalities gives $\Pr^b[\mathsf{Out}^b_{\mathrm{RR},1}=\bot]\geq\frac12$, which contradicts $\Pr^b[\mathsf{Out}^b_{\mathrm{RR},1}=\bot]=\delta=\frac14$.
\end{proof}

The proof shows the reason for the failure. Given the first answer $a$, the second answer is a privacy failure with probability $\frac12$ in one of the two worlds: $\kappa_{1,0}$ assigns probability $\frac12$ to $(\bot,0)$, and $\kappa_{0,1}$ assigns probability $\frac12$ to $(\bot,1)$. A simulator that answers the first query using at most the flag can only produce these failures from the flag $\bot$, which has probability $\frac14$. The simulator in the proof of~\ref{it:ce-dp} uses both the flag and the bit to answer the first query, and this is exactly what the simulation lemma excludes.

\end{document}